\documentclass[11pt]{article}
\usepackage[margin=1in]{geometry}
\usepackage[T1]{fontenc}
\usepackage{lmodern,microtype,amsmath,amssymb,amsthm,mathtools}
\usepackage{booktabs,array,xcolor,enumitem,hyperref,caption,tikz,placeins,float}
\floatstyle{ruled}
\newfloat{algorithm}{tbp}{loa}
\floatstyle{plain}
\floatname{algorithm}{Algorithm}

\newlist{pseudolines}{enumerate}{1}
\setlist[pseudolines]{label=\arabic*:,ref=\arabic*,leftmargin=2.5em,
  labelsep=.6em,itemsep=0pt,parsep=0pt,topsep=3pt}
\newcommand{\codeguide}{\vrule width .35pt\hspace{\dimexpr1em-.35pt\relax}}
\newcommand{\codeline}[2]{\item\leavevmode\hbox{%
  \ifnum#1>0 \codeguide\fi\ifnum#1>1 \codeguide\fi
  \parbox[t]{\dimexpr\linewidth-#1em\relax}{\raggedright\strut #2\strut}}}
\newcommand{\codephase}[1]{\item[]\textbf{\underline{#1}}}

\usetikzlibrary{arrows.meta,positioning,calc}
\hypersetup{pdftitle={The Complexity of Submodular Matching in Streams and Dynamic Graphs},
 pdfauthor={MohammadTaghi Hajiaghayi, Danny Mittal, Morteza Monemizadeh, Xinchen Yang},colorlinks=true,hypertexnames=false,
 linkcolor=blue!45!black,citecolor=blue!45!black,urlcolor=blue!45!black}
\setlist{topsep=4pt,itemsep=3pt}
\newtheorem{theorem}{Theorem}[section]
\newtheorem{lemma}[theorem]{Lemma}
\newtheorem{proposition}[theorem]{Proposition}
\newtheorem{corollary}[theorem]{Corollary}
\theoremstyle{definition}\newtheorem{definition}[theorem]{Definition}
\theoremstyle{remark}\newtheorem{remark}[theorem]{Remark}
\newcommand{\OPT}{\operatorname{OPT}}
\newcommand{\Ex}[2][]{\mathbb{E}\if\relax\detokenize{#1}\relax\else_{#1}\fi\!\left[#2\right]}
\newcommand{\Prb}{\mathbb P}
\newcommand{\1}{\mathbf 1}

\newcommand{\AND}{\end{tabular}\\[0.75em]\begin{tabular}[t]{c}}

\title{\textbf{The Complexity of Submodular Matching \\in Streams and Dynamic Graphs}}

\author{
MohammadTaghi Hajiaghayi\thanks{\texttt{hajiagha@umd.edu}}\\
UMD\\
\and 
Danny Mittal\thanks{University of Maryland, College Park. Email: \texttt{dannymittal@gmail.com}.}\\
UMD\\
\AND
Morteza Monemizadeh\thanks{\texttt{m.monemizadeh@tue.nl}}\\
TU/e
\and
Xinchen Yang\thanks{\texttt{xcyang@umd.edu}}\\
UMD
}

\date{\today}

\newcommand{\NMFactor}{4.727}
\newcommand{\NMDegree}{\tfrac{13}{40}}
\newcommand{\NMVertexTangent}{\tfrac15}
\newcommand{\NMEdgeTangent}{\tfrac{13}{20}}
\newcommand{\NMSlacks}{(1325,\,1741,\,2261,\,22477)}

\newsavebox{\matchingresultbox}
\newenvironment{mainresult}{%
  \par\addvspace{9pt}\noindent
  \begin{lrbox}{\matchingresultbox}%
  \begin{minipage}{\dimexpr\linewidth-19pt\relax}%
}{%
  \end{minipage}\end{lrbox}%
  \begin{tikzpicture}
    \node[fill=black!7,draw=black,inner xsep=7pt,inner ysep=5pt,
          line width=.5pt,outer sep=0pt] (result) {\usebox{\matchingresultbox}};
    \fill[black] (result.south west) -- ++(1.5pt,-1.5pt)
      -- ([shift={(1.5pt,-1.5pt)}]result.south east)
      -- ([shift={(1.5pt,-1.5pt)}]result.north east)
      -- (result.north east) -- (result.south east) -- cycle;
  \end{tikzpicture}\par\addvspace{9pt}%
}

\begin{document}
\date{\today}

\maketitle

\begin{abstract}
We study maximum submodular matching when the edges of a graph arrive in a
single pass in adversarial order, and when the graph changes by edge
insertions and deletions. For monotone objectives on general simple graphs,
we give a randomized one-pass semi-streaming $3.916$-approximation, improving
the factor $3+2\sqrt{2}\approx 5.828$ of Levin and Wajc~\cite{LW}, and we show
that no randomized one-pass semi-streaming algorithm achieves a factor below
$3.869$, even on simple bipartite graphs with unweighted coverage objectives
and unlimited value queries. This separates submodular matching from
cardinality matching, where greedy's factor of $2$ is optimal (Assadi, Jiang,
and Xiang~\cite{ajx2}), and from weighted matching, where factors arbitrarily
close to $2$ are possible (Paz and Schwartzman~\cite{pazschwartzman}).

The same constants govern the fully dynamic setting. Against an oblivious
adversary, we maintain a $3.978$-approximation with polylogarithmically many
value queries per update in the worst case, improving the factor
$8+\varepsilon$ of Banihashem et al.~\cite{DynamicMSM}, and we show that no
factor below $3.869$ can be maintained with polylogarithmically many queries
per update.

For nonnegative objectives that need not be monotone, we give a one-pass
$4.112$-approximation and a dynamic $5.317$-approximation, the first dynamic
constant factor with polylogarithmic query complexity. With polynomially many
queries, no one-pass algorithm achieves a factor below $3.956$, and no dynamic
algorithm with polylogarithmically many queries per update does either. We
also extend our results to $b$-matching, hypergraph matching, and multigraphs.

\end{abstract}

\newpage
\tableofcontents
\newpage

\section{Introduction}
\label{sec:introduction}

Maximum submodular matching (MSM) models one-to-one assignments with
diminishing returns, with applications in machine learning and resource
allocation. In a recommender system, for example, a platform may use
learned relevance scores to assign distinct items to users while also
rewarding the range of topics represented. Two items may each be highly
relevant to their respective users, yet recommending both adds less
value when their topics overlap. Thus, the value of an assignment depends on both its individual relevance and what the other selected assignments already contribute.

To formalize this dependence, let $G=(V,E)$ be an undirected graph and
let $f:2^E\to\mathbb{R}_{\geq 0}$ assign a value to each set of edges.
A \emph{matching} is a set of edges with pairwise disjoint endpoints.
The \emph{marginal gain} of adding an edge $e$ to a set $A$ is
$f_A(e)=f(A\cup\{e\})-f(A)$. In the recommendation example, this gain
includes the item's relevance score and a reward for any topics it adds
to those already represented. A function $f$ is \emph{submodular} if
$f_A(e)\geq f_B(e)$ whenever $A\subseteq B$ and $e\notin B$, and
\emph{monotone} if $f(A)\leq f(B)$ whenever $A\subseteq B$. In
\emph{maximum monotone submodular matching}, the goal is to find a
matching $M$ maximizing $f(M)$. We also study \emph{nonnegative}
submodular objectives, which need not be monotone. A cost for each
selected edge subtracted from a coverage term gives such an objective:
an extra edge may then lower the value.

When the objective is additive, MSM specializes to \emph{maximum weight
matching}, a classical problem in combinatorial optimization that models
assignments such as pairing workers with jobs or tasks with machines.
Each edge $e$ has a nonnegative weight $w(e)$, and the goal is to find a
matching $M$ maximizing $\sum_{e\in M}w(e)$.  Unit weights give \emph{maximum cardinality
matching}. Unlike additivity—where selecting an edge only rules out incident edges while keeping every remaining edge's marginal gain fixed at $w(e)$—a submodular objective allows selecting an edge to shift the relative value of remaining candidates, even edges disjoint from it. For example, suppose two ads compete for the same slot, and the second
has a smaller total audience than the first. If an ad chosen for another
slot already reaches many of the first ad's viewers but few of the
second's, the second ad may reach more new viewers than the first.

We study submodular matching when the graph is too large or changes too
often to be examined as a whole. In the one-pass semi-streaming
setting~\cite{FKMSZ}, the input is a stream. The edges of an $n$-vertex graph
arrive one at a time in adversarial order, and the algorithm processes
them in a single pass using $O(n\,\mathrm{polylog}\,n)$ bits of memory.
This space suffices to store a matching, but a dense graph can have
$\Theta(n^2)$ edges. The algorithm must therefore decide which edges to
retain without knowing how later arrivals will affect their marginal
gains. In the advertising example, it may discard one of the two
candidate placements before seeing the placement that reverses their
ranking.

In the \emph{fully dynamic} setting, the graph changes by insertions and
deletions of edges, and the algorithm must maintain a good matching after
every update while making few value queries per update. Recommendation
and advertising instances change continually, and recomputing a solution
after every change wastes most of the work. A deletion is harder to handle
than an arrival in a stream: removing a chosen edge can raise the marginal
gains of many other edges, even edges disjoint from it, so information
recorded about those edges may become wrong.

For maximum cardinality matching, the greedy algorithm achieves a factor
of $2$ in one pass. Assadi, Jiang, and Xiang~\cite{ajx2} proved that
this factor is optimal even for randomized semi-streaming algorithms on
bipartite graphs. Taking all edge weights equal to one gives the same
lower bound for maximum weight matching. Conversely, Paz and
Schwartzman~\cite{pazschwartzman} gave a deterministic one-pass
$(2+\varepsilon)$-approximation for every fixed $\varepsilon>0$.
Thus weighted matching admits approximation factors arbitrarily close
to the optimum factor for cardinality matching. Ghaffari and
Wajc~\cite{GW} subsequently simplified the analysis of the weighted
algorithm and reduced its space usage.

For general monotone submodular objectives, Chakrabarti and Kale~\cite{CK}
gave a $7.75$-approximation in one pass and a $(3+\varepsilon)$-approximation
using multiple passes. Levin and Wajc~\cite{LW} improved the one-pass
factor to $3+2\sqrt{2}\approx 5.828$.

The same primal-dual method gives $4+2\sqrt3\approx7.46$ for nonnegative
objectives~\cite{LW}. In the fully dynamic setting, Banihashem et
al.~\cite{DynamicMSM} maintain an $(8+\varepsilon)$-approximation for
monotone objectives with polylogarithmic expected amortized query
complexity against an oblivious adversary. For nonnegative objectives,
the dynamic algorithm of Banihashem et al.~\cite{NonmonotoneMatchoid} for
$p$-matchoids gives $5+2\sqrt6+\varepsilon\approx9.9$ for matching, with
a number of queries per update that grows with the size of the matching.

We determine the one-pass approximation factor for monotone submodular
matching up to $1.2\%$: it lies between $3.869$ and $3.916$. Thus
diminishing returns cost more than a factor of $3.86$ in one pass, while
a factor of $2$ suffices for cardinality matching and factors arbitrarily
close to $2$ suffice for weighted matching on the same graphs. The same
two constants govern fully dynamic algorithms with polylogarithmically
many queries per update: we give a dynamic $3.978$-approximation and
show that no factor below $3.869$ is possible with polylogarithmic query
complexity. For nonnegative objectives we give factors $4.112$ in one
pass and $5.317$ in the dynamic setting, and we show that with
polynomially many queries no one-pass algorithm achieves a factor below
$3.956$, which is larger than the lower bound for monotone objectives.
Table~\ref{tab:bounds} summarizes the bounds.

\begin{table}[htbp]
\centering\small
\caption{Approximation factors for submodular matching and its generalizations. An
algorithm with factor $R$ guarantees a $1/R$ fraction of the optimum in
expectation. A lower bound $R$ rules out every fixed factor smaller than $R$:
in one pass for semi-streaming algorithms, and in the dynamic setting for
algorithms with polylogarithmically many value queries per update. Lower
bounds marked $^*$ require polynomially many queries; the others hold with
unrestricted queries. Matching in simple bipartite graphs is a special case of
every other setting, so our lower bounds apply throughout. Dynamic algorithms
marked $^\dagger$ make a number of queries per update that grows polynomially
with the size of the largest feasible solution.}
\label{tab:bounds}
\begin{tabular}{@{}lllll@{}}
\toprule
& \multicolumn{2}{l}{Algorithm} & \multicolumn{2}{l}{Lower bound}\\
\cmidrule(r){2-3}\cmidrule(l){4-5}
Setting & Previous & This work & Previous & This work\\
\midrule
\multicolumn{5}{@{}l}{\emph{Matching in simple graphs}}\\
One pass, monotone & $3+2\sqrt2$~\cite{LW} & $3.916$ & $2$~\cite{ajx2} & $3.869$\\
One pass, nonnegative & $4+2\sqrt3$~\cite{LW} & $4.112$ & $2$~\cite{ajx2} & $3.956^*$\\
Dynamic, monotone & $8+\varepsilon$~\cite{DynamicMSM} & $3.978$ & --- & $3.869$\\
Dynamic, nonnegative & $5+2\sqrt6+\varepsilon^\dagger$~\cite{NonmonotoneMatchoid} & $5.317$ & --- & $3.956$\\
\midrule
\multicolumn{5}{@{}l}{\emph{$b$-matching in simple graphs}}\\
One pass, monotone & $3+2\sqrt2$~\cite{LW} & $3.916$ & $2$~\cite{ajx2} & $3.869$\\
One pass, nonnegative & $5+2\sqrt6$~\cite{FKK} & \NMFactor & $2$~\cite{ajx2} & $3.956^*$\\
Dynamic, monotone & $8+\varepsilon^\dagger$~\cite{NonmonotoneMatchoid} & $3+2\sqrt2+\varepsilon$ & --- & $3.869$\\
\midrule
\multicolumn{5}{@{}l}{\emph{Matching in hypergraphs with edges of size at most $p\ge2$}}\\
Dynamic, monotone & $4p+\varepsilon^\dagger$~\cite{NonmonotoneMatchoid} & $p+1+2\sqrt p+\varepsilon$ & --- & $3.869$\\
\midrule
\multicolumn{5}{@{}l}{\emph{Matching in multigraphs}}\\
One pass, monotone & $8$~\cite{CGQ,FKK} & $5.282$ & $2.692$~\cite{fnsz} & $3.869$\\
One pass, nonnegative & $5+2\sqrt6$~\cite{FKK} & $6.749$ & $2$~\cite{ajx2} & $3.956^*$\\
Dynamic, monotone & $8+\varepsilon$~\cite{DynamicMSM} & $5.239$ & --- & $3.869$\\
Dynamic, nonnegative & $5+2\sqrt6+\varepsilon^\dagger$~\cite{NonmonotoneMatchoid} & $6.749$ & --- & $3.956$\\
\bottomrule
\end{tabular}
\end{table}

\subsection{Our results}

Let $G=(V,E)$ be a finite undirected graph, let $n=\max\{2,|V|\}$, and let $\nu$ denote its
maximum matching cardinality. A simple graph has no loops and at most one edge between each
pair of vertices. In a multigraph, distinct edges may have the same endpoints. For a
nonnegative submodular function $f:2^E\to\mathbb R_{\ge0}$, write
$\OPT=\max\{f(M):M\text{ is a matching in }G\}$. An $R$-approximation returns a matching of
value at least $\OPT/R$ in the probabilistic sense specified in each theorem.
Objectives are monotone with $f(\varnothing)=0$ unless a result states otherwise.

\paragraph{Adversary.}
In a one-pass stream, before the algorithm draws any random bits, the adversary fixes the
graph, the objective, and the order of the edges. The algorithm then
sees each edge exactly once in that order. In particular, the adversary
cannot change later arrivals in response to the algorithm's choices.
For each fixed input, the expectation and success probability in our
theorems are over the algorithm's random choices.

\paragraph{Value-oracle access.}
The algorithm learns about $f$ by specifying a set $A$ of edges that
have already arrived and receiving the exact value $f(A)$. It may query
sets containing edges that share an endpoint. Its output must always be
a matching of arrived edges. All working storage counts toward the
space bound, including the workspace for queries, encoded summaries,
and candidate outputs. In the value-oracle arithmetic model used for
the algorithms, each original objective scale occupies one arithmetic
word, and indices relative to it use $O(\log n)$ bits. When each oracle
answer fits in $O(1)$ words of $O(\log n)$ bits each, the algorithms and
the lower bounds use the same finite-word model.

\paragraph{Fully dynamic graphs.}
In the dynamic setting the vertex set is fixed and the edge set changes by
insertions and deletions of single edges, starting from the empty graph.
An oblivious adversary fixes the whole sequence of updates, and the
objective, before the algorithm draws any random bits. After each update
the algorithm may query $f$ on sets of current edges, and it must hold a
matching $M_t$ of current edges that it can report without further
queries. We write $\OPT_t$ for the optimum at time $t$. A guarantee holds
at every fixed time $t$, in expectation over the algorithm's random
choices. The cost of an update is the number of value queries it makes.

\subsubsection*{Results for one-pass streams}

\begin{mainresult}
\begin{theorem}[One-pass algorithm]\label{thm:stream-mono}
On every simple graph, a randomized one-pass algorithm uses $O(n\log^2 n)$ words
and returns a matching $M$ satisfying
\[
 \Ex{f(M)}\ge\frac{\OPT}{3.916}
\]
for every monotone submodular $f$ with $f(\varnothing)=0$. For every fixed $c>0$,
a variant using $O_c(n\log^3 n)$ words also satisfies
$\Prb[f(M)\ge\OPT/3.916]\ge1-n^{-c}$. The algorithm runs in polynomial time and
makes polynomially many value queries.
\end{theorem}
\end{mainresult}

\begin{mainresult}
\begin{theorem}[One-pass algorithm, nonnegative objectives]\label{thm:stream-nonmono}
On every simple graph, a randomized one-pass algorithm uses $O(n\log n)$ words
and returns a matching $M$ satisfying
\[
 \Ex{f(M)}\ge\frac{\OPT}{4.112}
\]
for every nonnegative submodular $f$. For every fixed $c>0$, a variant using
$O_c(n\log^2 n)$ words also satisfies $\Prb[f(M)\ge\OPT/4.112]\ge1-n^{-c}$. The
algorithm runs in polynomial time and makes polynomially many value queries.
\end{theorem}
\end{mainresult}

\begin{mainresult}
\begin{theorem}[One-pass lower bound]\label{thm:stream-lower}
Fix $a\ge0$. No randomized one-pass algorithm using $O(n\log^a n)$ words of
$O(\log n)$ bits guarantees $\Ex{f(M)}\ge\OPT/3.869$ on every simple bipartite
graph, even for unweighted coverage functions given by a public table, with
unrestricted computation and value queries. Moreover, there are constants
$C,d_0>0$ such that for every fixed $0<\eta<1$, all large $n$, and
$d_0n\le m\le n^{1+\eta/C}$, every one-pass algorithm that on every stream of $m$
edges returns, with probability greater than $\exp(-n^{1-\eta})$, a matching $M$
of arrived edges with $f(M)\ge\OPT/3.854$ uses $\Omega(\eta m)$ words on some
such input. Section~\ref{sec:s-lower} gives a finer tradeoff between space,
stream length, and success probability.
\end{theorem}
\end{mainresult}

\begin{mainresult}
\begin{theorem}[Lower bound, nonnegative objectives]\label{thm:nonmono-lower}
Fix $a\ge0$. No randomized one-pass algorithm using $O(n\log^a n)$ words of
$O(\log n)$ bits and $2^{o(n)}$ value queries, in particular polynomially many,
guarantees $\Ex{f(M)}\ge\OPT/3.956$ for every nonnegative submodular $f$ with
$f(\varnothing)=0$ and integer values of $O(\log n)$ bits on every simple bipartite
graph, even with unrestricted computation.
\end{theorem}
\end{mainresult}

\subsubsection*{Results for dynamic graphs}

\begin{mainresult}
\begin{theorem}[Dynamic algorithm]\label{thm:dyn-mono}
Against an oblivious adversary, a randomized fully dynamic algorithm maintains a
matching $M_t$ of a simple graph with $\Ex{f(M_t)}\ge\OPT_t/3.978$ at every fixed
time $t$, for every monotone submodular $f$ with $f(\varnothing)=0$, using
$\log^{O(1)}n$ value queries per update in the worst case. Reporting the matching
takes $O(n)$ time and no queries.
\end{theorem}
\end{mainresult}

\begin{mainresult}
\begin{theorem}[Dynamic algorithm, nonnegative objectives]\label{thm:dyn-nonmono}
Against an oblivious adversary, a randomized fully dynamic algorithm maintains a
matching $M_t$ of a simple graph with $\Ex{f(M_t)}\ge\OPT_t/5.317$ at every fixed
time $t$, for every nonnegative submodular $f$, using $\log^{O(1)}n$ amortized value
queries per update.
\end{theorem}
\end{mainresult}

\begin{mainresult}
\begin{theorem}[Dynamic lower bound]\label{thm:dyn-lower}
Against an oblivious adversary on simple bipartite graphs, every randomized fully
dynamic algorithm that guarantees $\Ex{f(M_t)}\ge\OPT_t/3.869$ at every fixed time
for monotone submodular $f$ makes
$\exp\bigl(\Omega((\log\log n/\log\log\log n)^2)\bigr)$ expected amortized
value queries per update on some input, which exceeds every power of $\log n$.
The same holds for nonnegative submodular $f$ and the factor $3.956$.
\end{theorem}
\end{mainresult}

\subsubsection*{Extensions}

\begin{mainresult}
\begin{theorem}[Extensions]\label{thm:extensions}
On simple graphs with vertex capacities $b$, one-pass submodular $b$-matching admits the factor
$3.916$ for monotone objectives, using $O((n+N_b)\log^2n)$ words with
$N_b=\sum_v\min\{b_v,n-1\}$ and capacities known in advance, and the factor \NMFactor{} for
nonnegative objectives, using $O((\nu_b+1)\log^2n)$ words, where $\nu_b$ is the maximum
cardinality of a $b$-matching. Both algorithms run in polynomial time, and their guarantees hold in
expectation and, for variants, with probability $1-n^{-c}$. Against an oblivious adversary, fully
dynamic monotone submodular $b$-matching admits $3+2\sqrt2+\varepsilon$, and fully dynamic
monotone submodular matching in hypergraphs with edges of size at most $p$ admits
$p+1+2\sqrt p+\varepsilon$, in expectation at every fixed time, with
$O_p(\varepsilon^{-1}\log^6((n+2)/\varepsilon))$ amortized value queries per update.
\end{theorem}
\end{mainresult}

\begin{mainresult}
\begin{theorem}[Multigraphs]\label{thm:multigraph}
On loopless multigraphs, whose parallel edges are distinct elements, the following hold
for every fixed $\varepsilon,c>0$. For monotone submodular $f$ with $f(\varnothing)=0$, a
randomized one-pass algorithm with $O_{\varepsilon,c}(\nu+1)$ words achieves the factor
$84513/16000+\varepsilon\approx5.282$ in expectation and with probability at least
$1-n^{-c}$, and against an oblivious adversary a fully dynamic algorithm achieves $5.239$
at every fixed time with $O(\log^2n)$ worst-case queries per update. For nonnegative
submodular $f$, the factor $6.749$ is achieved by a one-pass algorithm with
$O_c(n\log n)$ words, in expectation and with probability at least $1-n^{-c}$, and by a
fully dynamic algorithm with $O(\log^2n)$ worst-case queries per update.
\end{theorem}
\end{mainresult}

\subsection{Related work}

The semi-streaming model permits nearly linear space in the number of vertices~\cite{FKMSZ}.
For maximum weight matching, Paz and Schwartzman~\cite{pazschwartzman} gave a one-pass
$(2+\varepsilon)$-approximation using local ratio. Ghaffari and Wajc~\cite{GW} simplified its
analysis and reduced its space use. For submodular matching, Chakrabarti and Kale~\cite{CK}
showed how to adapt weighted streaming methods to diminishing returns. Levin and Wajc~\cite{LW}
used endpoint potentials to decide which edges to keep. Our one-pass algorithms combine the weights obtained from this type of selection rule with fresh value queries on the retained edges. Related results cover $b$-matching~\cite{HS}, two matroid
constraints~\cite{GJS}, and more general or nonmonotone objectives~\cite{CGQ,FKK}.

Levin and Wajc~\cite{LW} derived a lower bound for polynomial-time streaming algorithms under
the Exponential Time Hypothesis (ETH). Building on one-way communication lower bounds for
submodular maximization~\cite{FNSZ2023}, Feldman et al.~\cite{fnsz} combined a hard
cardinality-matching instance with a submodular objective on parallel copies of each edge. In
their element-storage model, the algorithm queries sets of explicitly stored elements. Their
reduction adds nearly one to the cardinality hardness factor. Assadi, Jiang, and Xiang
introduced the blueprint framework~\cite{ajx1} and used it to prove that the greedy factor of
two for cardinality matching is optimal~\cite{ajx2}. Our lower bounds instead hide which candidate edges arrived behind
random price walks, and they permit queries on arbitrary arrived edges.

The multilinear extension and continuous greedy turn submodular maximization into an
optimization problem over fractional vectors~\cite{CCPV2011,CVZ}. We use Feldman's
time-dependent weight~\cite{FeldmanDistorted} to keep the full linear contribution. For
bipartite graphs, dependent rounding can preserve edge marginals and control correlations at a
vertex~\cite{GKPS2006}. Here the proof needs a bound on the expected value of an arbitrary
monotone submodular function on a general simple graph. Such comparisons and correlations of
unmatched vertices have also been studied in~\cite{QS,AASV}. We use the distribution from
Shearer's lemma~\cite{Shearer,GJL2019} for the first matching, and a Gibbs distribution for the
matching on the remaining vertices. The latter uses the matching-sampling framework
of~\cite{JS1989,JSV2004,CLV2026} and Sinclair's chain~\cite{sinclair1992}. Our samplers may
choose any stored edge. A contention resolution scheme has the additional requirement that the
output lie in a previously sampled set~\cite{CVZ,bz,NV}.

With offline access, local search gives a $(2+\varepsilon)$-approximation via $2$-exchange
systems~\cite{FNSW}. Multiple passes also help: Chakrabarti and Kale~\cite{CK} gave a
$(3+\varepsilon)$-approximation, and Huang, Thiery, and Ward~\cite{HTW} obtained this factor in
$O(1/\varepsilon)$ passes. Random-order streams allow different
algorithms~\cite{RandomOrder2026}. For cardinality matching in dynamic streams, Assadi et
al.~\cite{ABKNS2026} determine the pass complexity of constant-factor approximation. With edge
insertions and deletions, Banihashem et al.~\cite{DynamicMSM} maintain an expected
$(8+\varepsilon)$-approximation for submodular matching with polylogarithmic expected amortized
update time against an oblivious adversary. For a cardinality constraint, Banihashem et
al.~\cite{DynamicCardinality} obtain $2+\varepsilon$ with polylogarithmic amortized queries,
and Chen and Peng~\cite{dlbChenPeng} show that improving on $2$ requires polynomially many
queries per update. Over a matroid, Banihashem et al.~\cite{DynamicMatroid} obtain
$4+\varepsilon$ with polylogarithmic amortized update time. A matching is the intersection of
two partition matroids, so these results do not apply to it directly. For nonnegative objectives
and $p$-matchoid constraints, Banihashem et al.~\cite{NonmonotoneMatchoid} give a dynamic
algorithm whose query complexity depends on the rank.

\paragraph{Organization.}
Section~\ref{sec:techniques} outlines the proofs. Sections~\ref{sec:sm-alg}
and~\ref{sec:sn-alg} give the one-pass algorithms, and Sections~\ref{sec:s-lower}
and~\ref{sec:n-lower} prove the one-pass lower bounds. Sections~\ref{sec:dm-alg}
and~\ref{sec:dn-alg} give the dynamic algorithms, and Section~\ref{sec:d-lower} proves the
dynamic lower bound. Section~\ref{sec:extensions} treats $b$-matching and hypergraphs.
Appendix~\ref{sec:multigraph} covers multigraphs, and Appendices~\ref{sec:old-stream}
and~\ref{sec:old-dynamic} give the algorithms behind the extensions. The sections can be read
independently. Several results rely on exact computer checks; the programs are included as
ancillary files and described in the corresponding sections.

\section{Overview of the proofs}
\label{sec:techniques}

All our algorithms follow the primal-dual approach of Levin and Wajc~\cite{LW}. While the
edges are processed, vertex prices bound the value that the optimum could still obtain from
edges the algorithm did not keep. After the pass, or at the time of a query, the algorithm
builds a matching whose value it can compare with the recorded weights and prices. Our
improvements come from making both steps randomized: each kept edge records its expected
marginal value on a random sample of earlier kept edges, and the final matching is drawn from
distributions whose vertex occupancies we control precisely. The lower bounds hide which of
many candidate edges arrived behind random walks of prices, so that a matching built from
wrong guesses covers little of the optimum's value.

\subsection{One-pass algorithms}

\paragraph{A sampled history and two contributions.}
The algorithm of Theorem~\ref{thm:stream-mono} keeps a \emph{sampled history}. When an edge
is accepted, it records its expected marginal value with respect to a random sample, taken at
a small rate $p$, of the edges accepted before it. Vertex prices in the style of Levin and
Wajc charge every optimal edge the algorithm rejects. After the pass, the optimum is bounded by
two quantities on the stored graph: the value that a matching $T$ adds to a sample of the
history, and the linear value of the recorded weights. The task is to recover both in one
matching.

\paragraph{Priority layers.}
The matching $T$ is drawn in three \emph{priority layers}. The first two come from Shearer
distributions, which make the events that distinct vertices are matched nearly independent.
The last is a uniformly random member of a population of matchings that is a local optimum of
a time-weighted continuous-greedy potential. A test chosen so that a win in a later layer
erases the edges of earlier layers that touch it makes the expected value of $T$ a sum of
explicit contributions, one per layer. Bounded exchanges with an optimum, with deletion rates
that are equal on both sides, give the coefficient $1-e^{-c}/(1+a)$ for the last layer, where
$c$ is the intensity of the early sample and $a$ the thinning rate of the last layer.
Squared-covariance penalties decrease under these exchanges, and they pay for discarding the
few vertices where the random last layer is too strongly correlated.

\paragraph{Completion.}
On the vertices left free by $T$, the algorithm recovers the recorded weights. A linear packing
over a constant number of activation types converts the weights and prices into fractional
entries. A greedy scan with predicted vacancies rounds these entries. The scan is stable when
two vertices are deleted, which is exactly what the comparison with the history requires,
since an edge of the history interacts with $T$ only through its endpoints. A finite numerical
certificate, checked in exact arithmetic, shows that the combined guarantee exceeds
$\OPT/3.916$.

\paragraph{Nonnegative objectives.}
For objectives that are not monotone, adding random edges to a good solution can lower its
value, so every sample and every layer must include each edge with small probability. The
algorithm of Theorem~\ref{thm:stream-nonmono} keeps the same structure, but its prices must
pay for a richer packing after the pass: each vertex has an ordinary resource and fifteen
classes that are released with fixed probabilities, and the price update must work before it
is known which of these the first matching will use. Two rules for raising prices, mixed by a
minimax argument, pay simultaneously for every pattern of free, loaded, ordinary, and class
endpoints. An inequality for the multilinear extension along exponential paths compares the
optimum with a sample of the history and selects a fractional action. Two independent Shearer
matchings and additional tail attempts round this action, with labels allocated so that each
class keeps exactly its prescribed probability of staying free. The completion again uses the
greedy scan with predicted vacancies.

\subsection{Lower bounds}

\paragraph{Price walks.}
The hard instances of Theorem~\ref{thm:stream-lower} assign each group of vertices a fair
random walk, stopped at its first drawdown of a fixed size. Each new record of the walk is a
\emph{sale} at a geometrically increasing price. Hidden matchings join vertices at their final
sales, and the optimum uses these hidden edges. Every other candidate edge joins two vertices
with a common past and opposite future steps, so its price is bounded by the average of two
vertex charges. The total charge therefore bounds what any matching of wrong guesses can
achieve.

\paragraph{What a small memory can certify.}
The features of the coverage objective form rows that pass through a sequence of trials. Keys
disclosed after each part of the stream hide which candidate edge is the true one, so an
algorithm with semi-streaming memory guesses correctly for only a small fraction of the
vertices. Wrong guesses deliver loads to the rows, and each row misses a fraction of its
features that decreases with its load. The charge budget becomes a linear constraint on the
loads, and a renewal inequality, verified by computer, caps the coverage. Each trial may also
schedule overlapping exposures for the next trial at records of its walk; these average to the
ordinary miss factor at every load but correlate with the previous price. This is what lowers
the bound from $0.259449$ to $0.258449$, that is, raises the factor to $3.869$. With
independent copies of the construction we also obtain a tradeoff between space, stream
length, and success probability.

\paragraph{From monotone to nonnegative objectives.}
Theorem~\ref{thm:nonmono-lower} does not need a new stream. Any monotone lower bound with ratio
$c$ transfers to nonnegative objectives with ratio
\[
  \Lambda(c)=\frac{4c(1-c)}{(2-c)^2}<c,
\]
provided the algorithm makes $2^{o(n)}$ queries. We append isolated edges to a hard monotone
instance and split them into two hidden halves. Taking a whole half earns a bonus almost for
free, while a set that takes similar fractions of both halves discounts the monotone value and
earns little bonus. Unbalanced queries are exponentially rare, so an algorithm with few queries
cannot tell the true objective from one that ignores the split. With $c=1/3.869$ this gives
the factor $3.956$.

\paragraph{Dynamic lower bounds.}
In the dynamic setting the algorithm may know the whole update sequence in advance, so memory
is not the obstacle. The construction of Theorem~\ref{thm:dyn-lower} instead traverses a tree
of hidden scenarios, inserting and deleting edges, and plants a separate sparse matching for
each possible continuation. A smoothed polynomial oracle, colored at random, makes each query
reveal only one linear measurement per coloring, so few queries find few planted edges. The
price walks and the overlapping trials of the one-pass construction then give the same
constants: $3.869$ for monotone objectives and $3.956$ for nonnegative ones.

\subsection{Dynamic algorithms}

\paragraph{A hierarchy of blocks.}
The algorithm of Theorem~\ref{thm:dyn-mono} keeps, for each dyadic scale of values, a hierarchy
of blocks with halving capacities, whose rebuilds are spread over the preceding updates; this
gives a worst-case bound on the number of queries per update. A block tests candidate edges
against a sampled history and admits them as dense entries when their estimated marginal value
exceeds the prices of their endpoints. A weight cutoff, chosen by a doubling test, settles the
light entries by a local search over bounded alternating exchanges, and forwards the few heavy
ones to the next block.

\paragraph{Deletions.}
Additions to the solution are certified against the full history, and removals only against
the part of the history that survives to the output. A candidate deleted during a search is
charged to the removal of its own sampled entries. At output, each sparse edge draws a random
class whose rate both endpoints share, so it survives with probability $\Ex{(1-r)^2}>0.336$, more
than with independent rates. A packing with one resource per class and the greedy scan with
predicted vacancies recover a fraction $0.2514$ of the optimum.

\paragraph{Nonnegative objectives.}
The algorithm of Theorem~\ref{thm:dyn-nonmono} replaces the local search by a capped
population search. It considers $10^4$ matchings jointly and allows each edge in at most $7486$
of them; one uniformly drawn member enters the history. This lowers the probability that a
given edge enters the history below $0.2516$, which protects the optimum from the damage that
random edges cause to a nonmonotone objective, while the exchange inequality survives because
an optimal edge shared by several members pays for the copies it lends. Discrepancies that are
fixed before each draw average out by martingale centering, which handles the adaptivity of
the hierarchy.

\section{A one-pass algorithm for monotone objectives}\label{sec:sm-alg}

This section proves Theorem~\ref{thm:stream-mono}. We first restate it with all
hypotheses. Let $G=(V,E)$ be a simple graph, let $n=\max\{2,|V|\}$, and let
$f:2^E\to\mathbb R_{\ge0}$ be monotone and submodular with $f(\varnothing)=0$. Write
$\OPT=\max\{f(M):M\text{ a matching of }G\}$ and $f(e\mid A)=f(A\cup\{e\})-f(A)$.

\begin{theorem}\label{thm:sma-main}
There is a randomized one-pass algorithm that receives $n$ before the stream,
reads the edges of $G$ once each in an order fixed by the adversary before the
algorithm draws any random bits, and returns a matching $M$ of arrived edges with
\[
 \Ex{f(M)}\ge 0.25538\,\OPT\ge\frac{\OPT}{3.916}.
\]
On every execution it uses $O(n\log^2n)$ words of $O(\log n)$ bits, including
query workspace, postprocessing, and output, it runs in polynomial time, and it
makes polynomially many value queries, all on sets of arrived edges. It needs no
advance knowledge of the range of $f$. For every fixed $c>0$ a variant with
$O_c(n\log^3n)$ words has the same expectation guarantee and also satisfies
$\Prb[f(M)\ge 0.25538\,\OPT]\ge1-n^{-c}$.
\end{theorem}

\paragraph{Model.}
The adversary and the value-oracle model are those of
Section~\ref{sec:introduction}. A query names a set of arrived edges, which need
not be a matching, and returns $f$ of that set. When the oracle returns arbitrary
reals, the algorithm never stores a real number: its only operation on raw
answers compares two freshly queried values multiplied by nonnegative integers of
$O(\log n)$ bits. Every stored number is an integer of $O(\log n)$ bits or a
rational with such numerator and denominator, interpreted relative to a stored
reference edge whose singleton value can be queried again. When answers are
rationals of $O(1)$ words, ordinary word operations suffice. All bounds on
space, time, and queries hold on every execution, including executions on which
some random estimate fails; such failures only affect the value of the output.

\paragraph{Roadmap.}
Section~\ref{sec:sma-overview} explains the algorithm and the structure of the
proof. Section~\ref{sec:sma-params} fixes all constants. The stream phase and its
two guarantees, a bound on the optimum and a linear packing bound, occupy
Sections~\ref{sec:sma-stream} and~\ref{sec:sma-packing}.
Section~\ref{sec:sma-shearer} collects the properties of the Shearer distribution
on matchings that we use, and Section~\ref{sec:sma-priority} builds from it the
residual matching $T$ by priority layers. Section~\ref{sec:sma-population}
chooses the fractional action by a local search over a population of matchings.
Sections~\ref{sec:sma-scan} and~\ref{sec:sma-completion} round the linear part on
the vertices that $T$ leaves free and compare the result with the stream.
Section~\ref{sec:sma-proof} assembles the proof and accounts for finite
precision and resources, and Section~\ref{sec:sma-check} describes the exact
verification of the constants.

\subsection{Overview}\label{sec:sma-overview}

\paragraph{The sampled history.}
Fix a small sampling probability $p$. For a set $A$, let $R_p(A)$ contain each
element of $A$ independently with probability $p$. During the stream the
algorithm keeps a set $S$ of accepted edges. On arrival of $e$ it estimates the
\emph{history marginal} $m_e=\Ex{f(e\mid R_p(S_{<e}))}$, where $S_{<e}$ is the set
of edges accepted before $e$, and records a slightly smaller weight $w_e$. Edges
are never evicted, so telescoping in arrival order gives
$\Ex{f(R_p(S))}=p\sum_{e\in S}m_e\approx G:=p\sum_{e\in S}w_e$. The value that a set
$T$ adds to this random history is measured by the residual function
\[
 g(T)=\Ex{f(T\cup R_p(S))-f(R_p(S))},
\]
which is again normalized, monotone, and submodular. Following Levin and
Wajc~\cite{LW}, an arriving edge is accepted only if its weight exceeds the sum of
two vertex prices $\phi_v$, and acceptance raises both prices. For a matching $O$
of stored optimal edges, the rejected optimal edges are charged to the final
prices of vertices outside $V(O)$, which gives
\begin{equation}\label{eq:sma-opt-sketch}
 \OPT\lesssim G+g(O)+\sum_{v\notin V(O)}\phi_v .
\end{equation}

\paragraph{Two contributions on the same vertices.}
The output is $T\cup A$, where $T$ is a matching of $S$ chosen for the residual
function $g$, and $A$ is a matching on the vertices left free by $T$, chosen for the
recorded weights. A history comparison shows that if every coordinate of the
second rounding step is at most $p$, then the expected value of $T\cup A$ is at
least $\Ex{g(T)}$ plus the expected recorded weight of $A$, up to small losses. A
fractional \emph{action} $u$ describes $T$: $u_e$ is proportional to how often $e$
is drawn, and the load $u(\delta(v))$ of $v$ governs the probability that $v$ is
still available for $A$. A linear packing problem, whose capacities are these
availability probabilities, describes the best expected recorded weight of $A$.
The stream prices are designed so that this packing has value at least
$\alpha G+\beta\Psi(u)$ with $\Psi(u)=\sum_v(1-u(\delta(v)))\phi_v$, for every
action $u$. If the action also has residual value at least $\beta g(O)$ plus
$\beta$ times the loss $\Psi(u)-\Psi(\mathbf 1_O)$, then~\eqref{eq:sma-opt-sketch}
gives the factor $1/\beta$.

\paragraph{Priority layers.}
We draw $T$ in three layers. The first two draw matchings from the Shearer
distribution with marginals proportional to $u$, and the third draws a uniformly
random member of a population of matchings. A drawn edge becomes a \emph{winner}
only if it passes independent tests against every earlier layer. The tests are
chosen so that, conditional on a win, each earlier layer looks as if the edges
touching the winner had been erased. This makes the winners a matching whose
residual value is at least a fixed combination of three ``independent''
quantities. A vertex is covered by a winner with probability $\varrho\,u(\delta(v))$
with $\varrho\approx0.6394$. Some winners are deliberately discarded by
activation bits; their endpoints then become available to $A$ in one of fifty
\emph{active classes}, which act as additional resources in the packing.

\paragraph{The last layer and local search.}
The last layer is never tested by a later one, so it can be an arbitrary
matching. We take it from a population $M_1,\dots,M_K$ of matchings and set
$u=K^{-1}\sum_i\mathbf 1_{M_i}$. The population is a local optimum of a potential
built from time-weighted integrals of the residual value, in the style of
continuous greedy~\cite{CCPV2011,FeldmanDistorted}. Comparing with an arbitrary
matching $O$ through bounded exchanges shows that at a local optimum the
residual value is at least $D_*g(O)$ minus the linear loss, with $D_*>0.25564$.
A uniformly random population member, however, correlates the availability of
distant vertices. Two quadratic covariance penalties in the potential control
these correlations: their drift under the exchanges is at most $-4$ times their
value, so at a local optimum they are small enough to pay for discarding the few
vertices where the correlations are large.

\paragraph{The completion.}
On the available vertices we divide each packing entry by the probability of the
corresponding endpoint types, discard overloaded vertices, and round with a
greedy scan that attempts each edge with a probability corrected by its predicted
vacancies~\cite{smaMMN}. On simple graphs with small coordinates the scan
nearly preserves every marginal, and deleting two vertices barely changes the law
of the rest of its output. This stability is what the history comparison needs.

\subsection{Parameters}\label{sec:sma-params}

All decimals are exact rationals. We use
\[
 \alpha=0.255391,\qquad\beta=0.25539,\qquad\varepsilon=10^{-9},\qquad
 z_0=0.4092,\qquad y_0=\tfrac12(1-\alpha-z_0)=0.1677045 .
\]
The coefficient $\alpha$ is the linear guarantee of the prices and $\beta<\alpha$ is
the target ratio; the gap $\alpha-\beta=10^{-6}$ absorbs all finite errors that are
proportional to $G$.

\paragraph{Layers.}
Put $r_1=0.73$, $r_2=0.83$, $b_j=r_j(1-r_j)$ for $j=1,2$, and $b_3=1$. Put
$\ell_1=1$, $\ell_2=r_1^2$, $\ell_3=r_1^2r_2^2$, $\ell_4=0$, and
$\gamma_j=\ell_j-\ell_{j+1}\ge0$. Layer $j$ draws edge $e$ with probability $b_ju_e$,
and $\ell_j$ is the probability that a draw of layer $j$ survives all tests. Lay
consecutive intervals $I_1,I_2,I_3$ of lengths $|I_j|=\ell_jb_j$ starting at zero;
their union is $[0,\varrho]$ with
\[
 \varrho=\sum_{j=1}^3\ell_jb_j=0.639407,\qquad o=1-\varrho .
\]

\paragraph{Classes and activation rates.}
Split $[y_0,\varrho]$ into $50$ consecutive intervals $Q_1,\dots,Q_{50}$ of length
$q=(\varrho-y_0)/50>0.009$, and put $Q_0=[\varrho,1]$. Define
\[
 V(x)=x\left(2\sum_{k=0}^{49}\frac1{2k+1}\Bigl(\frac{x-y_0}{x+y_0}\Bigr)^{2k+1}-1\right),
 \qquad
 \theta_h=10^{-6}\left(11+\Bigl\lfloor 10^6\frac{\beta}{z_0q}
 \bigl[V(x)\bigr]_{\inf Q_h}^{\sup Q_h}\Bigr\rfloor\right)
\]
for $1\le h\le50$, and $\theta_0=1$. The sum in $V$ is a truncation of the series
$\log(x/y_0)=2\operatorname{artanh}\frac{x-y_0}{x+y_0}$, so $V'(x)\approx\log(x/y_0)$;
the rates are chosen to make the price tables of Section~\ref{sec:sma-packing} fit
their budgets. The point $x\in[0,\varrho]$ carries the rate $\theta(x)=0$ on
$[0,y_0]$ and $\theta(x)=\theta_h$ on $Q_h$. The exact computation of
Section~\ref{sec:sma-check} gives $\theta_1=0.017245$, $\theta_{50}=0.830667$, and
$\theta_{h+1}-\theta_h>0.009$, so
\begin{equation}\label{eq:sma-theta-order}
 0.01<\theta_1<\theta_2<\dots<\theta_{50}<\theta_0=1 .
\end{equation}
Let $\xi_j=|I_j|^{-1}\int_{I_j}(1-\theta(x))^2\,dx$ and
\[
 t_1=b_1\xi_1,\qquad c=t_1+b_2\xi_2,\qquad a=\xi_3,\qquad
 D_*=\gamma_1(1-e^{-t_1})+\gamma_2(1-e^{-c})+\gamma_3\Bigl(1-\frac{e^{-c}}{1+a}\Bigr).
\]
Section~\ref{sec:sma-check} verifies $t_1>0.194132$, $c>0.283340$, $a>0.177792$,
$c<1$, and
\begin{equation}\label{eq:sma-Dstar}
 D_*>0.25564>\beta .
\end{equation}

\paragraph{Scales depending on $n$.}
Put $N=(n+2)^2$. Let $C_*$ be a sufficiently large constant power of two, let
$h_*$ be the least power of two exceeding $\log_2(n+2)+\log_2C_*$, and set
\[
 p=\frac1{C_*h_*},\qquad d_*=C_dC_*h_*^2=\frac{C_d}{C_*p^2},
\]
where $C_d$ is the absolute integer of Lemma~\ref{lem:sma-stream}; $d_*$ bounds
the number of stored edges at a vertex. The constants are chosen in the
following order: first $\eta=10^{-10}\varepsilon$ and $\zeta=\eta^3$ for the
completion, then a large integer $l$ and a large integer $C_K$ for the local
search, with $\rho_0=2/l$ and population size $K=C_Kd_*$, then a small rational
$\kappa>0$ for the covariance penalty, and finally $C_*$. Every requirement
of the form ``$p$ sufficiently small'' below depends only on the constants chosen
before $C_*$ and is met by taking $C_*$ large, since $p\le1/C_*$.

\subsection{The stream phase}\label{sec:sma-stream}

\paragraph{Instances.}
The algorithm cannot know the scale of $f$ in advance, so it runs instances
anchored at geometrically separated singleton values. Put $F=\lceil N/\varepsilon\rceil$.
The algorithm keeps the running maximum singleton value $B_{\rm cur}$ together with
an edge attaining it. It opens an instance with \emph{anchor} $\tau$ when
$B_{\rm cur}$ first becomes positive, with $\tau=B_{\rm cur}$, and later whenever
$B_{\rm cur}$ reaches at least $F$ times the newest anchor, again with
$\tau=B_{\rm cur}$. At an opening it keeps the new instance and its immediate
predecessor, the latter only if the new anchor is at most $F^2$ times the
predecessor's anchor, and discards all other instances. The edge that triggers an
opening is processed by the new instance. At the end, the algorithm uses the
older instance if two remain, and the only one otherwise. If no singleton value
is positive then $\OPT=0$ and it returns the empty matching. Let $B$ be the final
maximum singleton value, so $B\le\OPT$.

\begin{lemma}\label{lem:sma-instances}
Let $\tau$ be the anchor of the instance used at the end. Every edge that arrived
before this instance opened has singleton value at most $B/F$, and every singleton
value seen by the instance is less than $F^3\tau$. Moreover $\tau\le B$.
\end{lemma}

\begin{proof}
If two instances remain, with anchors $\tau<\tau'$, then $F\tau\le\tau'\le F^2\tau$ and
$B<F\tau'\le F^3\tau$, since otherwise a third instance would have opened. Every edge
before the older instance has singleton value below $\tau\le\tau'/F\le B/F$. If one
instance remains, either it is the first one, and earlier edges have value zero,
or it opened with anchor $\tau>F^2\tau''$ over its predecessor's anchor $\tau''$.
Earlier singleton values are then below $F\tau''<\tau/F\le B/F$, and $B<F\tau$.
\end{proof}

\paragraph{Weights.}
Inside an instance with anchor $\tau$ put $\omega=\varepsilon\tau/(100N)$; all weights,
prices, and profile lengths of the instance are integer multiples of $\omega$ or
rationals with bounded denominators times $\omega$. On arrival of $e$ the instance
estimates $m_e=\Ex{f(e\mid R_p(S_{<e}))}$, where $S_{<e}$ is its current set of
accepted edges. For an independent sample $R$, it rounds $f(R\cup\{e\})$ down and
$f(R)$ up to multiples of $\omega$ by binary search (each comparison compares a
queried value with an integer multiple of $\omega$, that is, $100N\cdot10^9f(\cdot)$
with an integer times the anchor's singleton value) and takes the difference
$d_R\in[f(e\mid R)-2\omega,f(e\mid R)]$. The empirical mean of
$\lceil(10F^3\cdot 100N/\varepsilon)^2\log(4N/\varepsilon)\rceil$ independent copies of
$d_R$ is within $\omega$ of $\Ex{d_R}$ except with probability $\varepsilon/(2N)$, by
Hoeffding's inequality~\cite{mgHoeffding} applied conditionally on the past,
since $d_R\in[-2\omega,F^3\tau]$ by Lemma~\ref{lem:sma-instances}. The instance
subtracts $\omega$, rounds down to a multiple of $\omega$, and clips at zero, obtaining
$w_e$. When the estimate is accurate,
\begin{equation}\label{eq:sma-weight}
 m_e-5\omega\le w_e\le m_e .
\end{equation}
At most $N/2$ edges arrive, so all estimates are accurate with probability at least
$1-\varepsilon/4$; call this the \emph{accurate stream} event. On every execution
$0\le w_e\le F^3\tau$.

\paragraph{Price profiles.}
Each vertex $v$ carries a nonincreasing step function $A_v:[0,\infty)\to\{0,\Delta,2\Delta,\dots,L\}$,
its \emph{profile}, where
\[
 L=1+\alpha/z_0<2,\qquad \Delta=10^{-8}L .
\]
Initially $A_v\equiv0$. The price of $v$ is $\phi_v=\int_0^\infty A_v(z)\,dz$. The profile is
stored through the lengths of its $10^8$ superlevel sets
$\{z:A_v(z)\ge k\Delta\}$, which are intervals $[0,\lambda)$. For a level $A$ define the
rate $P(A)=y_0+z_0A$; note $P(0)=y_0$ and $P(L)=1-y_0$.

\paragraph{Acceptance and update.}
An edge $e=vj$ with $w_e>\phi_v+\phi_j$ is accepted: it is added to $S$ with its
weight $w=w_e$, and both profiles are updated as follows. For $0<z<w$ pair the
level $A=A_v(z)$ with the level $A'=A_j(w-z)$, and put $X(z)=P(A)$ and
$X'(z)=P(A')$ if both levels are below $L$, and $X(z)=X'(z)=0$ otherwise. The
interval $(0,w)$ splits into finitely many pieces on which both levels are
constant. On each piece $J$, raise a subset of $J$ of measure
$\frac{p}{\beta\Delta}X|J|$ from level $A$ to $A+\Delta$ in the profile of $v$, and
symmetrically raise a subset of $\{w-z:z\in J\}$ of measure
$\frac p{\beta\Delta}X'|J|$ in the profile of $j$. These fractions are at most one
because $p\le\beta\Delta$ for large $C_*$. Then sort each profile into nonincreasing
order and round the length of each nonempty superlevel set up to a multiple of
$\omega$. In terms of the stored lengths, the update adds to the $k$th superlevel
length of $v$ the measure raised from level $(k-1)\Delta$, which keeps the
superlevel sets nested, and then rounds. The increase of $\phi_v$ before rounding
is
\begin{equation}\label{eq:sma-increment}
 \Delta\phi_v^{\circ}=\frac p\beta\int_0^wX(z)\,dz,
\end{equation}
and rounding adds less than $L\omega<2\omega$. Let $\psi_v$ be the sum of the
unrounded increments $\Delta\phi_v^\circ$ over all updates at $v$. Then
\begin{equation}\label{eq:sma-rounding}
 \psi_v\le\phi_v\le\psi_v+2\omega\deg_S(v).
\end{equation}
All superlevel lengths stay at most the largest weight processed, since only
$(0,w)$ is raised and $w$ is a multiple of $\omega$.

\begin{lemma}\label{lem:sma-stream}
There is an absolute integer $C_d$, independent of $C_*$, such that in every
instance and on every execution each vertex is an endpoint of at most
$d_*=C_dC_*h_*^2$ accepted edges. The stream phase stores $O(n\log^2n)$ words of
$O(\log n)$ bits and makes polynomially many queries in polynomial time.
\end{lemma}

\begin{proof}
Fix an accepted edge $e=vj$ with weight $w$. At points where neither level equals
$L$ we have $X,X'\ge y_0$. We claim that the set $U$ of such points has measure at
least $\alpha w/2$; then $\Delta\phi_v^\circ\ge\rho w$ with $\rho=py_0\alpha/(2\beta)$. Let
$\Lambda_{00}(z)$ be the quantity defined in~\eqref{eq:sma-Lambda} below for two
free flags. Lemma~\ref{lem:sma-tables} gives $\int_0^w\Lambda_{00}\,dz\ge\alpha w$.
Taking both prefixes full in~\eqref{eq:sma-Lambda} shows $\Lambda_{00}(z)\le2-X-X'\le2$
on $U$ and $\Lambda_{00}(z)\le0$ off $U$, which proves the claim.

Since $w>\phi_v$, every acceptance at $v$ after the first multiplies $\phi_v$ by at
least $1+\rho$, and the first one makes $\phi_v\ge\rho\omega$. Profiles take values at
most $L<2$ on lengths at most the largest weight, so $\phi_v\le2F^3\tau$. Hence $v$
has at most $1+\log(2F^3\tau/(\rho\omega))/\log(1+\rho)$ accepted edges. Here
$\log(2F^3\tau/(\rho\omega))=O(\log(N/\varepsilon)+\log(1/p))=O(h_*)$ because
$\log_2C_*<h_*$, and $1/\log(1+\rho)=O(1/p)=O(C_*h_*)$, with absolute implicit
constants. This gives the bound $C_dC_*h_*^2$.

Each instance stores $O(nd_*)=O(n\log^2n)$ edges and weights, $10^8$ superlevel
lengths per vertex with a stored edge, and constant tables. All lengths, weights,
and prices are multiples of $\omega$ (or bounded rational multiples during an
update) of size at most $2F^3\tau$, so their indices have $O(\log n)$ bits. An
estimate needs one sample of $S_{<e}$ at a time and two query sets. At most two
instances are alive.
\end{proof}

\paragraph{The residual function.}
From now on $S$, $w$, $\phi$, $\psi$, $\omega$, and $\tau$ refer to the instance used
at the end, and $G=p\sum_{e\in S}w_e$. For $T\subseteq E$ put
\[
 \bar h(T)=\Ex{f(T\cup R_p(S))},\qquad g(T)=\bar h(T)-\bar h(\varnothing).
\]
The function $g$ is normalized, monotone, and submodular, and $0\le g(T)\le f(T)$
by submodularity. For $e\in S$, the quantity $m_e$ of the previous paragraph equals
the expected marginal of $e$ on the members of $R_p(S)$ that precede it, because
edges are never evicted. Telescoping in arrival order gives
\begin{equation}\label{eq:sma-hbar}
 \bar h(\varnothing)=p\sum_{e\in S}m_e\le G+5N\omega
\end{equation}
on an accurate stream. For a vector $y$ of vertex loads in $[0,1]$, or a fractional
matching $u$ on $S$ with loads $u(\delta(v))$, define
$\Psi(u)=\sum_v(1-u(\delta(v)))\phi_v$. In particular
$\Psi(\mathbf 1_O)=\sum_{v\notin V(O)}\phi_v$ for a matching $O$.

\begin{lemma}[Charging the optimum]\label{lem:sma-opt}
On an accurate stream, let $O^*$ be an optimal matching and $O=O^*\cap S$. Then
\begin{equation}\label{eq:sma-opt}
 \OPT\le G+g(O)+\Psi(\mathbf 1_O)+\varepsilon B .
\end{equation}
\end{lemma}

\begin{proof}
By monotonicity and submodularity,
\[
 f(O^*)\le\bar h(O^*)\le\bar h(\varnothing)+g(O)+\sum_{e\in O^*\setminus S}\Ex{f(e\mid R_p(S))}.
\]
An edge of $O^*$ that arrived before the instance opened contributes at most its
singleton value, at most $B/F$ by Lemma~\ref{lem:sma-instances}. An edge $e=vj$
rejected by the instance has $w_e\le\phi_v+\phi_j$ at its arrival, so by
\eqref{eq:sma-weight} and submodularity its contribution is at most
$m_e\le\phi_v+\phi_j+5\omega$, with prices at the time of arrival, which are at most
the final prices. The rejected optimal edges have pairwise disjoint endpoints,
none in $V(O)$. Summing and using~\eqref{eq:sma-hbar}, the total error is at most
$5N\omega+5n\omega+nB/F\le\varepsilon B$, since $\omega\le\varepsilon B/(100N)$ and $F\ge N/\varepsilon$.
\end{proof}

\subsection{The linear packing and its price certificate}\label{sec:sma-packing}

\paragraph{Resources.}
A fractional matching $u$ on $S$ will be called an \emph{action}; write
$\bar d_v=u(\delta(v))\le1$ for its load at $v$. The completion will see each vertex
in one of $51$ \emph{types}: ordinary (index $0$), or active of class $h$ for
$1\le h\le50$. For a load $y\in[0,1]$ put
\[
 c_0(y)=1-y+oy=1-\varrho y,\qquad c_h(y)=qy\quad(1\le h\le50).
\]
Section~\ref{sec:sma-completion} shows that $v$ is ordinary with probability
$c_0(\bar d_v)$ and active of class $h$ with probability $\theta_hc_h(\bar d_v)$. Since
$o+50q=1-y_0$, we have $\sum_hc_h(y)\le1$. The resources are ordered
$1,2,\dots,50,0$, so by~\eqref{eq:sma-theta-order} their rates $\theta_h$ increase
along the order.

\paragraph{The packing problem.}
Fix an action $u$. For each $e=vj\in S$ and each pair $(h,k)$ of types there is a
variable $x_e^{hk}\ge0$, the mass of $e$ that uses type $h$ at $v$ and type $k$ at
$j$. The constraints are the \emph{cell caps}
\begin{equation}\label{eq:sma-caps}
 x_e^{hk}\le p\,c_h(\bar d_v)c_k(\bar d_j),
\end{equation}
and, for each vertex $v$ and type $h$, the \emph{resource capacity}
$\sum_{e=vj\ni v}\sum_kx_e^{hk}\le\theta_hc_h(\bar d_v)$. Write $x_e=\sum_{h,k}x_e^{hk}$; the
caps give $x_e\le p$. The objective is $w\cdot x=\sum_ew_ex_e$. The cell caps will
keep the rescaled completion coordinates at most $p$; the capacities say that a
vertex of type $h$ is used at most once in expectation.

\paragraph{Tables.}
The analysis uses tables $\Gamma_{yh}(A)\ge0$ for flags $y\in\{0,1\}$, resources $h$,
and grid levels $0\le A<L$, with $\Gamma_{yh}(L)=0$:
\[
 \Gamma_{00}(A)=\frac1{P(A)},\qquad\Gamma_{0h}(A)=0\ (h\ne0),\qquad
 \Gamma_{1h}(A)=\frac{|Q_h\cap[P(A),1]|}{P(A)}\quad(0\le h\le 50).
\]
For a load $y\in[0,1]$ put $\Gamma_{yh}=(1-y)\Gamma_{0h}+y\Gamma_{1h}$. For levels $A,A'$ and
rates $X,X'\ge0$ define, for loads $y,y'$,
\begin{equation}\label{eq:sma-Lambda}
 \Lambda_{yy'}=\min_{\mathcal P,\mathcal P'}\Bigl\{X\sum_{h\in\mathcal P}\Gamma_{yh}(A)
 +X'\sum_{k\in\mathcal P'}\Gamma_{y'k}(A')+\sum_{h\notin\mathcal P,\,k\notin\mathcal P'}c_h(y)c_k(y')\Bigr\}
 -(1-y)X-(1-y')X',
\end{equation}
where $\mathcal P,\mathcal P'$ range over the prefixes of the resource order,
including the empty and the full prefix. In the update of an edge $vj$, at the
point $z$ we use $A=A_v(z)$, $A'=A_j(w-z)$, and the rates $X(z),X'(z)$.

\begin{lemma}\label{lem:sma-tables}
The tables satisfy the budgets
\begin{equation}\label{eq:sma-budget}
 \beta\Delta\sum_{A<L}\Gamma_{yh}(A)\le\theta_hc_h(y)\qquad(y\in[0,1],\ 0\le h\le50),
\end{equation}
the sum running over grid levels. For every accepted edge $vj$ with weight $w$ and
all loads $y,y'\in[0,1]$, $\int_0^w\Lambda_{yy'}(z)\,dz\ge\alpha w$.
\end{lemma}

\begin{proof}
Both sides of~\eqref{eq:sma-budget} are affine in $y$, so it suffices to check
$y\in\{0,1\}$. For $y=0$ and $h\ne0$ both sides vanish. For $(y,h)=(0,0)$ the
summand $1/P(A)$ decreases in $A$, so the left sum is at most the integral plus the
first term:
\[
 \beta\Delta\sum_{A<L}\frac1{P(A)}\le\frac\beta{z_0}\int_{y_0}^{1-y_0}\frac{dx}x+\frac{\beta\Delta}{y_0}
 =\frac\beta{z_0}\log\frac{1-y_0}{y_0}+\frac{\beta\Delta}{y_0}<1,
\]
where we substituted $x=P(A)$; Section~\ref{sec:sma-check} verifies the last
inequality ($\beta\log((1-y_0)/y_0)/z_0<0.99984$). For $(1,0)$ the summand is at most
$|Q_0|/P(A)=o/P(A)$, and the budget is $c_0(1)=o$, so this case follows from the
previous one. For $(1,h)$ with $h\ge1$ the summand again decreases in $A$, and since
$Q_h\subseteq[y_0,1-y_0]$,
\[
 \int_{y_0}^{1-y_0}\frac{|Q_h\cap[x,1]|}{x}\,dx=\int_{Q_h}\int_{y_0}^{x'}\frac{dx}{x}\,dx'
 =\int_{Q_h}\log\frac{x'}{y_0}\,dx' .
\]
This integral differs from $[V]_{Q_h}$ by at most $2\cdot10^{-16}$, the tail of the
logarithm series being geometric with ratio below $0.665^2$. By the definition of
$\theta_h$, $q\theta_h\ge\frac\beta{z_0}[V]_{Q_h}+10^{-5}q$, and the remaining errors
$\beta\Delta q/y_0$ and $2\cdot10^{-16}\beta/z_0$ are below $10^{-5}q$. The exact check is
in Section~\ref{sec:sma-check}.

For the second statement consider first binary loads $y,y'$, and points with
both levels below $L$. A prefix $\mathcal P$ for a loaded vertex ($y=1$) consists of
classes $1,\dots,h$, possibly followed by $0$; let $x$ be the right end of
$Q_1\cup\dots\cup Q_h$ (with $x=y_0$ for the empty prefix and $x=1$ if $0\in\mathcal P$).
Then $X\sum_{h\in\mathcal P}\Gamma_{1h}(A)=|[y_0,x]\cap[P(A),1]|=(x-P(A))_+$, and the
capacities outside the prefix sum to $\sum_{h\notin\mathcal P}|Q_h|=1-x$. For a free
vertex ($y=0$), let $x=1$ if $0\in\mathcal P$ and $x=0$ otherwise; the paid sum minus
$(1-y)X$ equals $x-P(A)$ and the outside capacity is $1-x$. In all four cases,
with $x'$ defined in the same way at the other endpoint,
\[
 \Lambda_{yy'}\ge\min_{x,x'}\bigl\{x-P(A)+x'-P(A')+(1-x)(1-x')\bigr\}\ge1-P(A)-P(A').
\]
If a level equals $L$, then $X=X'=0$ and $\Lambda_{yy'}\ge0\ge1-P(L)-P(A')$, since
$P(L)=1-y_0$ and $P(A')\ge y_0$. Hence, for binary loads,
\[
 \int_0^w\Lambda_{yy'}\,dz\ge\int_0^w\bigl(1-2y_0-z_0(A_v(z)+A_j(w-z))\bigr)dz
 \ge(\alpha+z_0)w-z_0(\phi_v+\phi_j)\ge\alpha w,
\]
because $1-2y_0=\alpha+z_0$, $\int_0^wA_v\le\phi_v$, $\int_0^wA_j(w-z)\,dz\le\phi_j$, and
$\phi_v+\phi_j<w$. For fractional loads, the expression inside the minimum
in~\eqref{eq:sma-Lambda}, for fixed prefixes, is affine in $y$ and in $y'$
separately. It is therefore the expectation of the same expression evaluated at
independent binary flags with means $y$ and $y'$. A minimum of expectations is at
least the expectation of the minima, so $\Lambda_{yy'}(z)$ is at least the average of
the binary values, and the integrated bound follows.
\end{proof}

\begin{lemma}[Packing certificate]\label{lem:sma-lin}
For every action $u$, the packing problem has value at least
$\alpha G+\beta\Psi(u)-\varepsilon B$.
\end{lemma}

\begin{proof}
By linear programming duality, after eliminating the multipliers of the cell caps,
the value equals the minimum over $\lambda\ge0$ (one price $\lambda_{vh}$ per vertex and
resource) of
\begin{equation}\label{eq:sma-dual}
 \sum_{v,h}\theta_hc_h(\bar d_v)\lambda_{vh}+\sum_{e=vj\in S}\sum_{h,k}p\,c_h(\bar d_v)c_k(\bar d_j)\bigl(w_e-\lambda_{vh}-\lambda_{jk}\bigr)_+ .
\end{equation}

\emph{Step 1: an optimal $\lambda$ is nonincreasing along the resource order.} At a
vertex with $\bar d_v=0$, all active resources have zero capacity and all their
cells have zero caps, so we may set $\lambda_{vh}=\lambda_{v0}$ for $h\ne0$ without changing
\eqref{eq:sma-dual}. Let $\bar d_v>0$, so all $c_h(\bar d_v)>0$, and fix optimal primal and
dual solutions. Suppose $a$ precedes $b$ in the order and $\lambda_{va}<\lambda_{vb}$. Then
$\lambda_{vb}>0$, so resource $b$ at $v$ is used to capacity. By complementary
slackness every cell $(b,k)$ of an edge $vj$ with $x_{vj}^{bk}>0$ satisfies
$\lambda_{vb}+\lambda_{jk}\le w_{vj}$; then $\lambda_{va}+\lambda_{jk}<w_{vj}$, so the cell $(a,k)$
has a positive multiplier and is filled to its cap. Thus
$x_{vj}^{ak}/c_a(\bar d_v)\ge x_{vj}^{bk}/c_b(\bar d_v)$ for every cell, and summing gives
$\theta_a\ge(\text{use of }a)/c_a(\bar d_v)\ge(\text{use of }b)/c_b(\bar d_v)=\theta_b$,
contradicting~\eqref{eq:sma-theta-order}.

\emph{Step 2: credits.} Fix such a $\lambda$. For a vertex $v$ with final load
$y=\bar d_v$, a resource $h$, and a profile $A_v$, define the credit
\[
 \mathcal K_{vh}(A_v)=\int_0^{\lambda_{vh}}\beta\Delta\sum_{\text{grid }A'<A_v(z)}\Gamma_{yh}(A')\,dz .
\]
By~\eqref{eq:sma-budget}, the final credit is at most $\theta_hc_h(y)\lambda_{vh}$. Consider an
update at $v$ for an accepted edge $vj$ of weight $w$. We claim that the credit
increases by at least
\[
 p\int_{(0,w)\cap(0,\lambda_{vh})}\Gamma_{yh}(A_v(z))X(z)\,dz,
\]
with the levels before the update. Indeed, if on each piece the raised subset is
chosen proportionally inside and outside $(0,\lambda_{vh})$, the credit grows by exactly
this amount, since raising level $A'$ by one grid step adds $\beta\Delta\Gamma_{yh}(A')$ per
unit length. This profile has the same distribution of levels as the profile the
algorithm actually produces before sorting. For a nondecreasing function of the
level, the integral over $(0,\lambda_{vh})$ is largest for the nonincreasing
rearrangement, and rounding the superlevel lengths up only raises the profile.
The same holds at $j$ with $w-z$ in place of $z$.

\emph{Step 3: one edge pays for itself.} At $z\in(0,w)$ let $\mathcal P$ be the set of
resources $h$ with $z\le\lambda_{vh}$ and $\mathcal P'$ the set of $k$ with
$w-z\le\lambda_{jk}$. By Step~1 these are prefixes, so~\eqref{eq:sma-Lambda} gives an
upper bound on $\Lambda_{\bar d_v\bar d_j}(z)$. Multiply by $p$ and integrate over
$(0,w)$. The first two terms are covered by the credit increases of Step~2. The
third term integrates to $\sum_{h,k}p\,c_hc_k\,|\{z:z>\lambda_{vh},\,w-z>\lambda_{jk}\}|$, which is
exactly the cell term of $vj$ in~\eqref{eq:sma-dual}. The subtracted terms
integrate to $\beta(1-\bar d_v)\Delta\phi_v^\circ+\beta(1-\bar d_j)\Delta\phi_j^\circ$
by~\eqref{eq:sma-increment}. Lemma~\ref{lem:sma-tables} therefore gives
\[
 (\text{credit increases at }v,j)+(\text{cell term of }vj)
 \ge\alpha pw+\beta(1-\bar d_v)\Delta\phi_v^\circ+\beta(1-\bar d_j)\Delta\phi_j^\circ .
\]
Summing over all accepted edges and bounding the total credit increase by the
final credit, \eqref{eq:sma-dual} is at least
$\alpha G+\beta\sum_v(1-\bar d_v)\psi_v$. Finally
$\sum_v(1-\bar d_v)(\phi_v-\psi_v)\le4|S|\omega\le\varepsilon B$ by~\eqref{eq:sma-rounding}.
\end{proof}

\subsection{The Shearer distribution on matchings}\label{sec:sma-shearer}

The first two layers draw matchings from a distribution in which disjoint edges
have product joint inclusion probabilities. Let $H_0$ be a finite simple graph
and let $x\in\mathbb Q_{\ge0}^{E(H_0)}$. Fix a rational $r\in(1/2,1)$, put $b=r(1-r)$, and
assume $\sum_{e\ni v}x_e\le b$ for every vertex $v$. We use the distribution associated
with Shearer's lemma~\cite{Shearer} on the line graph of $H_0$; the
inclusion--exclusion formulas follow the notation of Guo, Jerrum, and
Liu~\cite{GJL2019}. For a subgraph $J$ of $H_0$ define
\[
 Z_J=\sum_{M\text{ a matching of }J}(-1)^{|M|}\prod_{e\in M}x_e,\qquad
 R_J(v)=\frac{Z_J}{Z_{J-v}},\qquad D_J(v)=\frac{Z_{J-v}}{Z_J}=\frac1{R_J(v)} .
\]
All vertex deletions keep the original parameters $x_e$. We extend $D_J(v)=0$ to
vertices $v\notin V(J)$, and $J-v=J$ for such $v$.

\paragraph{Positivity and ratios.}
Induction on $|V(J)|$ proves $Z_J>0$ and $r\le R_J(v)\le1$ for all $J$ and $v\in V(J)$,
because the matching recurrence gives
\begin{equation}\label{eq:sma-RS1}
 R_J(v)=1-\sum_{j:\,vj\in E(J)}\frac{x_{vj}}{R_{J-v}(j)}\ge1-\frac br=r .
\end{equation}
Equivalently $D_J(v)=\bigl(1-\sum_jx_{vj}D_{J-v}(j)\bigr)^{-1}\in[1,1/r]$ for
$v\in V(J)$.

\paragraph{The distribution.}
For every matching $M$ of $H_0$ set $\mu_x(M)=\bigl(\prod_{e\in M}x_e\bigr)Z_{H_0-V(M)}\ge0$.
Expanding $Z_{H_0-V(M)}$ and collecting terms by the union $U$ of $M$ with a matching of
$H_0-V(M)$ shows $\sum_M\mu_x(M)=1$, since a nonempty $U$ contributes
$\prod_{e\in U}x_e\sum_{M\subseteq U}(-1)^{|U\setminus M|}=0$. The same expansion gives the
joint moments
\begin{equation}\label{eq:sma-moments}
 \Prb_{\mu_x}[F\subseteq M]=\prod_{e\in F}x_e\ \text{ if $F$ is a matching},\qquad 0\ \text{otherwise}.
\end{equation}
Joint moments determine a distribution on subsets of a finite set by
inclusion--exclusion. Three consequences follow at once.
\begin{enumerate}[label=(S\arabic*)]
\item\label{it:sma-S1} Restrictions of $M\sim\mu_x$ to sets of edges with
pairwise disjoint vertex sets are independent.
\item\label{it:sma-S2} If each edge of $M$ is retained independently with
probability $\xi$, the result has law $\mu_{\xi x}$.
\item\label{it:sma-S3} For an edge $e$ with $x_e>0$, conditional on $e\in M$, the set
$M\setminus\{e\}$ has the law of $M\setminus N[e]$ under $\mu_x$, where $N[e]$ consists of
$e$ and the edges meeting it. Likewise, conditional on $F\subseteq M$ for a matching
$F$, the set $M\setminus F$ has law $\mu_x$ on $H_0-V(F)$.
\end{enumerate}
Inclusion--exclusion over~\eqref{eq:sma-moments} also shows that for every subgraph
$J$ the probability that $M$ contains no edge of $J$ equals $Z_J$.

\paragraph{Comparison with independent rounding.}
For every submodular $k:2^{E(H_0)}\to\mathbb R$,
\begin{equation}\label{eq:sma-shearer-dom}
 \Ex[M\sim\mu_x]{k(M)}\ge\Ex{k(R_x)},
\end{equation}
where $R_x$ contains each edge independently with probability $x_e$. Order the
edges and replace the independent coordinates by the coordinates of $M$ one at a
time. At coordinate $e$, let $P$ be the replaced prefix and $Q$ the independent
suffix. The change of the expectation is
$x_e\bigl(\Ex{k(e\mid P\cup Q)\mid e\in M}-\Ex{k(e\mid P\cup Q)}\bigr)$. By~\ref{it:sma-S3} the
conditional prefix can be coupled as a subset of the unconditional prefix, with
$Q$ unchanged, so the change is nonnegative by diminishing returns.

\paragraph{Sampling.}
The procedure $\operatorname{Coin}(v,J)$ returns one with probability $r/R_J(v)$.
It stops and returns one with probability $r$. Otherwise it chooses a neighbor $j$
of $v$ in $J$ with probability $x_{vj}/b$, and a null symbol with the remaining
probability. A null symbol returns zero. For a neighbor $j$ it calls
$\operatorname{Coin}(j,J-v)$ with fresh randomness, returns zero if that call
returns zero, and otherwise starts again. On an empty neighborhood the success
probability is $r$, and by induction the success probability is
\[
 \sum_{k\ge0}r\Bigl((1-r)\sum_j\frac{x_{vj}}b\frac r{R_{J-v}(j)}\Bigr)^k
 =\frac r{1-\sum_jx_{vj}/R_{J-v}(j)}=\frac r{R_J(v)} .
\]
To sample $\mu_x$, process the edges of $H_0$ in any fixed order, maintaining the
accepted matching $F$ and the graph $J$ of previously rejected edges with both
endpoints unmatched by $F$. Skip an edge meeting $F$. At an edge $e=vj$ flip three
independent coins with success probabilities
\begin{equation}\label{eq:sma-RS5}
 \frac{x_e}{r^2},\qquad\Prb[\operatorname{Coin}(v,J)=1],\qquad\Prb[\operatorname{Coin}(j,J-v)=1],
\end{equation}
the first being at most $b/r^2<1$. Accept $e$ if all three succeed, and otherwise
add $e$ to $J$. Conditional on the history, \ref{it:sma-S3} and the formula for the
probability of avoiding $J$ give
$\Prb[e\in M\mid\text{history}]=x_eZ_{J-v-j}/Z_J=x_eD_J(v)D_{J-v}(j)$, which is the product
of the three probabilities. Induction over the edge order shows that the output
has law $\mu_x$.

The recursion is dominated by the family tree of a Galton--Watson process with
offspring law $\Prb[K=k]=r(1-r)^k$, whose total progeny $T$ satisfies
$\Prb[T\ge L']\le r(4b)^{L'-1}/(1-4b)$, an exponential tail since $4b<1$.
Stopping each top-level call after $O(\log((|E(H_0)|+1)/\delta))$ requested
children, returning an empty matching on a stop, and drawing every elementary
rational choice by rejection sampling with a bounded number of attempts, changes
the law by at most $\delta$ in total variation. Adjacency scans, flags for excluded
vertices and rejected edges, and a recursion stack of depth at most $|V(H_0)|$
suffice, so the sampler uses polynomial time and $O(|V(H_0)|+|E(H_0)|)$ words.

\paragraph{Two further identities.}
The priority tests of Section~\ref{sec:sma-priority} use the following two facts.

\begin{lemma}[Erasure]\label{lem:sma-erasure}
Let $M\sim\mu_x$ and let $e=vj$ be an edge of $H_0$. Let $\Pi_e(M)=0$ if $M$ contains
an edge meeting $e$, and otherwise $\Pi_e(M)=Z_{J-v-j}/Z_J$ with
$J=H_0-V(M)$. Let $M^{-e}=M\setminus N[e]$. Then $0\le r^2\Pi_e(M)\le1$, and
$\Ex{\Pi_e(M)\Phi(M)}=\Ex{\Phi(M^{-e})}$ for every function $\Phi$.
\end{lemma}

\begin{proof}
$Z_{J-v-j}/Z_J=D_J(v)D_{J-v}(j)\le r^{-2}$. Condition on $M^{-e}=F$ and let $J=H_0-V(F)$.
Conditional on $F\subseteq M$, by~\ref{it:sma-S3} the rest of $M$ has law $\mu_x$ on $J$,
so $\Prb[M=F\mid F\subseteq M]=Z_J$ and $\Prb[M^{-e}=F\mid F\subseteq M]=Z_{J-v-j}$, the
latter being the probability that $M\setminus F$ avoids all edges of $J-v-j$. Since
$\Pi_e(M)=0$ unless $M=F$, and then $\Pi_e(M)=Z_{J-v-j}/Z_J$,
\[
 \Ex{\Pi_e(M)\Phi(M)\mid M^{-e}=F}=\frac{Z_J}{Z_{J-v-j}}\cdot\frac{Z_{J-v-j}}{Z_J}\,\Phi(F)=\Phi(F) .\qedhere
\]
\end{proof}

\begin{lemma}[Perturbation of ratios]\label{lem:sma-ratio}
Let $\mathsf A$ be the symmetric matrix with entries $x_{vj}$ on edges and zero
elsewhere, and $\rho'=b/r^2=(1-r)/r<1$. For an induced subgraph $I$ of an induced
subgraph $J$ of $H_0$, with $U=V(J)\setminus V(I)$,
\[
 0\le D_J(v)-D_I(v)\le\mathcal H_U(v):=\frac1r\sum_{k\ge0}\bigl[(\mathsf A/r^2)^k\mathbf 1_U\bigr]_v
 \quad\text{for all }v,\qquad \sum_v\mathcal H_U(v)\le\frac{|U|}{r(1-\rho')} .
\]
\end{lemma}

\begin{proof}
Induction on $|V(J)|$. If $v\notin V(J)$ both values vanish. If $v\in U$ the
difference is $D_J(v)\le1/r$, the zeroth term. Otherwise
$D_J(v)-D_I(v)=(\sigma_J-\sigma_I)D_J(v)D_I(v)$ with $\sigma_J=\sum_j x_{vj}D_{J-v}(j)$. By
induction applied to $I-v\subseteq J-v$, which differ by the same set $U$, we have
$0\le\sigma_J-\sigma_I\le\sum_jx_{vj}\mathcal H_U(j)$, and $D_JD_I\le r^{-2}$. Hence the
difference is at most $[(\mathsf A/r^2)\mathcal H_U]_v\le\mathcal H_U(v)$. Row and
column sums of $\mathsf A/r^2$ are at most $\rho'$, which gives convergence and
the bound on the sum.
\end{proof}

\subsection{Priority layers and the residual matching}\label{sec:sma-priority}

Fix an action given by a \emph{population} of matchings $M_1,\dots,M_K$ of $S$
(repetitions allowed), $u=K^{-1}\sum_i\mathbf 1_{M_i}$, with loads $\bar d_v=u(\delta(v))$.

\paragraph{Draws, marks, and activation bits.}
Draw independently $L_1\sim\mu_{b_1u}$, $L_2\sim\mu_{b_2u}$ (Shearer distributions on
$S$ with parameters $r_1,r_2$; the degree condition holds because $b_j\bar d_v\le b_j$),
and a uniform index $I\in\{1,\dots,K\}$, and set $L_3=M_I$. A \emph{copy} is a pair
$(j,e)$ with $e\in L_j$. Each copy receives an independent \emph{mark}, a uniform
point of $I_j$; only its class matters: zero if the point lies in $[0,y_0]$, and
$h$ if it lies in $Q_h$. A copy with mark of class $h\ge1$ receives two independent
\emph{activation bits}, one for each endpoint, each equal to one with probability
$\theta_h$. A copy is \emph{real} if neither of its bits is one; this has probability
$\xi_j$ for a copy of layer $j$, independently over copies.

\paragraph{Tests and winners.}
For a Shearer layer $k\in\{1,2\}$ let $\Pi_{k,e}$ be the function of
Lemma~\ref{lem:sma-erasure} for $\mu_{b_ku}$. A copy $(j,e)$ is a \emph{winner} if, for
every $k<j$, an independent coin with success probability $r_k^2\Pi_{k,e}(L_k)\le1$
succeeds. All copies are tested, including copies that are not real, and the
tests use fresh randomness given the draws. Each test is implemented by two
$\operatorname{Coin}$ calls, since $r_k^2\Pi_{k,e}(L_k)=\frac{r_k}{R_J(v)}\frac{r_k}{R_{J-v}(w)}$
for $e=vw$ when $L_k$ avoids $e$, with $J=S-V(L_k)$. The winners form a matching: two
copies of one layer are disjoint, and a winner $(j',e')$ with $j'>j$ passed its test
against $L_j$, which requires $L_j$ to avoid $e'$. The \emph{residual matching} $T$
consists of the real winners. Let $\mathcal D$ denote the draws, the index, the
test outcomes, and the marks; the activation bits are not part of $\mathcal D$.

\paragraph{Win probabilities.}
Fix the index $I=i$, and write $p_{je}=b_ju_e$ for $j\le2$ and $p_{3e}=\mathbf 1_{M_i}(e)$.

\begin{lemma}\label{lem:sma-win}
Conditional on $I=i$, a copy $(j,e)$ is drawn and wins with probability
$w^\circ_{je}=\ell_jp_{je}$. Conditional on this event, the layers remain
independent, $L_k$ has the law of $L_k^{-e}$ for $k<j$, $L_j\setminus\{e\}$ has the law
of $L_j^{-e}$, later layers keep their laws, and all marks, bits, and other test
coins keep their conditional laws given the layers.
\end{lemma}

\begin{proof}
Given the layers, $(j,e)$ wins with probability
$\mathbf 1[e\in L_j]\prod_{k<j}r_k^2\Pi_{k,e}(L_k)$. The joint law of the layers on this
event is the product law tilted by this factor, which is a product of functions
of the individual layers. Lemma~\ref{lem:sma-erasure} identifies the tilted law of
each $L_k$, $k<j$, with total weight $r_k^2$, and~\ref{it:sma-S3} handles $L_j$ when
$j\le2$; for $j=3$ the layer is the fixed matching $M_i$. The probability is
$p_{je}\prod_{k<j}r_k^2=\ell_jp_{je}$.
\end{proof}

Averaging over $I$, a copy $(j,e)$ wins with probability $\ell_jb_ju_e$. Since the
winners form a matching, a vertex $v$ is covered by a winner with probability
$\sum_j\ell_jb_j\bar d_v=\varrho\bar d_v$, and by a winner whose mark has class $h\ge1$
with probability $\sum_j\ell_jb_j\bar d_v|I_j\cap Q_h|/|I_j|=q\bar d_v$.

\paragraph{Three independent benchmarks.}
For $t\ge0$ let $R_t$ contain each $e\in S$ independently with probability
$1-e^{-tu_e}$, and let $A_i$ retain each edge of $M_i$ independently with
probability $a$, independently of $R_t$. Define
\[
 H(t)=\Ex{g(R_t)},\qquad J(t)=\frac1K\sum_{i=1}^K\Ex{g(R_t\cup A_i)},\qquad
 R_*=\gamma_1H(t_1)+\gamma_2H(c)+\gamma_3J(c).
\]

\begin{lemma}[Residual value]\label{lem:sma-prio}
$\Ex{g(T)}\ge R_*$.
\end{lemma}

\begin{proof}
Order all copies by layer and, within a layer, by a fixed order of edges. Give a
real copy $(j,e)$ the \emph{score} $g(e\mid C_{je})$, where $C_{je}$ is the set of real
copies preceding it whose edges are vertex-disjoint from $e$; other copies score
zero. Let $\Sigma_j$ be the total score of copies in layers $1,\dots,j$, and $U_j$ the
set of edges of real copies in these layers. Telescoping $g(U_j)$ in the copy order,
each increment is $g(e\mid\text{earlier real edges})\le g(e\mid C_{je})$ by
submodularity, and is zero for a repeated edge. Hence $\Sigma_j\ge g(U_j)$.

\emph{Lower bounds on $\Ex{\Sigma_j}$.} By~\ref{it:sma-S2} the real copies of layer
$j\le2$ have law $\mu_{\xi_jb_ju}$, the real copies of layer $3$ form an
$a$-thinning of $M_I$, and the three layers are independent. Applying
\eqref{eq:sma-shearer-dom} to one Shearer layer at a time, with the other layers
fixed and the submodular function $X\mapsto g(X\cup Y)$, we may replace the real
copies of layers $1$ and $2$ by independent samples with probabilities
$\xi_1b_1u_e$ and $\xi_2b_2u_e$. Their union contains each edge independently with
probability $1-(1-t_1u_e)(1-b_2\xi_2u_e)\ge1-e^{-cu_e}$ (or $t_1u_e\ge1-e^{-t_1u_e}$
for layer $1$ alone). Monotonicity of the multilinear extension of the monotone
function $g$ gives $\Ex{\Sigma_1}\ge H(t_1)$, $\Ex{\Sigma_2}\ge H(c)$, and
$\Ex{\Sigma_3}\ge J(c)$.

\emph{Winning scores.} Since winners form a matching, the earlier real winners
of a real winner $(j,e)$ belong to $C_{je}$, and telescoping $g(T)$ over winners in
copy order gives $g(T)\ge\sum_{\text{real winners}}g(e\mid C_{je})$. Fix $I=i$ and a copy
$(j,e)$. Its score times the indicator that it is drawn and real depends on the
layers $k<j$ only through $L_k^{-e}$, together with $L_j$, marks, and bits. Since the
win coin has conditional probability $\prod_{k<j}r_k^2\Pi_{k,e}(L_k)$ and the layers
are independent, Lemma~\ref{lem:sma-erasure} gives
$\Ex{\text{score}\cdot\mathbf 1[\text{wins}]}=\ell_j\Ex{\text{score}}$. Summing over the
copies of layer $j$ and averaging over $i$,
\[
 \Ex{g(T)}\ge\sum_{j=1}^3\ell_j\Ex{\Sigma_j-\Sigma_{j-1}}=\sum_{j=1}^3\gamma_j\Ex{\Sigma_j}\ge R_*,
\]
with $\Sigma_0=0$, by summation by parts, $\ell_4=0$, and $\gamma_j\ge0$.
\end{proof}

\paragraph{Stability of the win indicators.}
Let $Y_\varsigma$ be the indicator that the copy $\varsigma=(j,e)$ is drawn and wins.

\begin{lemma}\label{lem:sma-cov}
There is an absolute constant $C_1$ such that, conditional on any fixed index
$I=i$, $\sum_{\varsigma'}|\operatorname{Cov}(Y_\varsigma,Y_{\varsigma'})|\le C_1w^\circ_\varsigma$ for every
copy $\varsigma$, the sum running over all copies of all layers.
\end{lemma}

\begin{proof}
Since $\operatorname{Cov}(Y_\varsigma,Y_{\varsigma'})=w^\circ_\varsigma\bigl(\Prb[Y_{\varsigma'}=1\mid Y_\varsigma=1]-\Prb[Y_{\varsigma'}=1]\bigr)$,
it suffices to bound the total change of win probabilities caused by
conditioning on $Y_\varsigma=1$, where $\varsigma=(j,e)$, $e=vw$. Copies whose edge meets
$e$ cannot win together with $\varsigma$, so they contribute at most the total win
probability at $v$ and at $w$, at most $2$, plus $1$ for $\varsigma$ itself.

For a copy $\varsigma'=(l,f)$ with $f$ disjoint from $e$, couple the two laws of the
layers by Lemma~\ref{lem:sma-win}: replace $L_k$ by $L_k^{-e}$ for $k<j$ and $L_j$ by
$L_j^{-e}\cup\{e\}$. This does not change whether $f$ is drawn. In each tested layer
$k\in\{1,2\}$ the coupling removes at most two edges and inserts at most one, so the
free graphs $S-V(L_k)$ before and after differ on a set $U_k$ of at most six vertices.
For $f=xy$ and a free graph $J'$ we have $\Pi_{k,f}=D_{J'}(x)D_{J'-x}(y)$, including the
case of absent endpoints. Comparing both free graphs with their intersection by
Lemma~\ref{lem:sma-ratio}, and using $D\le1/r_k$, the change of $\Pi_{k,f}$ is at
most $\frac2{r_k}\bigl(\mathcal H_{U_k}(x)+\mathcal H_{U_k}(y)\bigr)$. The win
probability of $\varsigma'$ given the layers is the indicator that $f\in L_l$ times a
product of test probabilities in $[0,1]$, so its change is at most the indicator
times $\sum_{k<l}r_k^2|\Delta\Pi_{k,f}|$. The indicator has mean $p_{lf}$ and is
independent of layer $k\ne l$. For each layer $l$ the means $p_{lf}$ of edges at a vertex
sum to at most one, so
\[
 \sum_{l}\sum_{f}p_{lf}\bigl(\mathcal H_{U_k}(x)+\mathcal H_{U_k}(y)\bigr)\le
 3\sum_x\mathcal H_{U_k}(x)\le\frac{18}{r_k(1-\rho'_k)} ,
\]
which is an absolute constant. Summing over $k\in\{1,2\}$ proves the lemma.
\end{proof}

\subsection{Choosing the population by local search}\label{sec:sma-population}

We now choose the population. We want $R_*$ to be large compared with $g(O)$ for
the unknown matching $O$ of Lemma~\ref{lem:sma-opt}, while keeping the linear
loss $\Psi(\mathbf 1_O)-\Psi(u)$ and the correlations created by the last layer
under control. All three goals are expressed by one potential whose local optima
we compare with $O$ through bounded exchanges.

\paragraph{Properties of the benchmarks.}
For $0\le t\le c$, define $m^H_e(t)=\Ex{g(e\mid R_t)}$ and
$m^{J}_e(t)=K^{-1}\sum_i\Ex{g(e\mid R_t\cup A_i)}$. Differentiating
$\Prb[e\in R_t]=1-e^{-tu_e}$ and using $g(e\mid X)=0$ for $e\in X$ gives
\begin{equation}\label{eq:sma-deriv}
 H'(t)=\sum_eu_em^H_e(t),\qquad J'(t)=\sum_eu_em^J_e(t).
\end{equation}
Since $R_t$ grows with $t$ under the natural coupling, these marginals are
nonnegative and nonincreasing in $t$, so $tH'(t)\le H(t)$ and $tJ'(t)\le J(t)$.
Moreover
\begin{equation}\label{eq:sma-HJ-bound}
 H(t)\le e^2\OPT,\qquad J(t)\le H(t)+\OPT .
\end{equation}
For the first bound, keep an edge of $R_t$ only if no earlier edge of $R_t$ in a
fixed order meets it. The kept set is a matching, so its $g$-value is at most
$\OPT$. Telescoping in the fixed order, an edge $e=vj$ of $R_t$ is kept with
conditional probability $\prod e^{-tu_{e'}}\ge e^{-t(\bar d_v+\bar d_j)}\ge e^{-2}$
over the earlier edges $e'$ meeting it, and conditioning on this event only removes
earlier edges, which does not decrease the expected marginal of $e$. The second
bound is subadditivity of $g$ and $g(A_i)\le\OPT$.

\paragraph{The potential.}
Following the time weighting of continuous greedy~\cite{CCPV2011,FeldmanDistorted}, put
\[
 U(s)=\int_0^se^{t-s}\frac{H(t)}t\,dt,\qquad
 \varpi(t)=\frac{e^{t-c}}c\Bigl(\frac tc\Bigr)^a,\qquad
 V_*=\int_0^c\varpi(t)\bigl(J(t)+U(t)\bigr)dt,
\]
and $P_*=\gamma_1U(t_1)+\gamma_2U(c)+\gamma_3V_*$. The quotient $H(t)/t$ extends continuously
to $t=0$. For the population let $d_{iv}=\mathbf 1[v\in V(M_i)]$, so that $\bar d_v=K^{-1}\sum_id_{iv}$,
and let
\[
 C_{xy}=\frac1K\sum_id_{ix}d_{iy}-\bar d_x\bar d_y
\]
be the covariance of $d_{Ix}$ and $d_{Iy}$ under a uniform index. Let $N_v$ be the set of
neighbors of $v$ in $S$ (so $|N_v|\le d_*$), $G_v=p\sum_{e\in S,\,e\ni v}w_e$ (so
$\sum_vG_v=2G$), and
\[
 \chi_v=\sum_{y\in N_v}C_{vy}^2,\qquad\chi'_v=\sum_{x,y\in N_v}C_{xy}^2,\qquad
 Q=\kappa\sum_vG_v\Bigl(\chi_v+\frac{\chi'_v}{d_*}\Bigr).
\]
The local search maximizes $\Phi=P_*+\beta\Psi(u)-Q$.

\paragraph{Moves and the comparison family.}
A \emph{move} replaces one matching $M_i$ by a matching obtained by deleting at most
$l+1$ of its edges and inserting at most $l+1$ edges of $S$. For a statistic $X$ of
the population and a finite family $\mathcal M$ of moves with nonnegative weights,
all applied to the same current population, write
$\mathcal LX=\sum_{\mu\in\mathcal M}\mathrm{wt}(\mu)\,(X(\mu)-X)$, where $X(\mu)$ is the value
after the move $\mu$. This is linear in $X$.

Fix a matching $O\subseteq S$. For each index $i$ we specify moves of index $i$. The
components of $O\triangle M_i$ are alternating paths and cycles. In each component
group the edges of $O\setminus M_i$ into blocks of consecutive edges, and let each
block give the move that inserts the block and deletes all edges of $M_i$ meeting
it. On a path, cut the sequence of $O$-edges at the positions congruent to a
uniformly random offset modulo $l$. On a cycle with $k\le l$ edges of $O$ use one
block; on a cycle with $k>l$ edges of $O$ use $\lceil k/l\rceil$ blocks of length at most
$l$, starting at a uniformly random position. Components consisting of a single
edge of $M_i\setminus O$ give single deletions. The weight of a move is the
probability that it arises. Every edge of $O\setminus M_i$ is inserted with total
weight one. An edge of $M_i\setminus O$ is deleted with total weight between $1$ and
$1+\rho_0$, since it is deleted twice only if a cut falls in its gap, which happens
with probability at most $\max\{1/l,\lceil k/l\rceil/k\}\le\rho_0$. Add single deletions
to bring the total deletion weight of each edge of $M_i\setminus O$ to exactly
$1+\rho_0$, and delete each edge of $M_i\cap O$ singly with weight $\rho_0$. Let
$\mathcal M_O$ be the union over $i$ of these weighted moves. Its total weight is at
most $3Kn\le KN$, and at index $i$ the total signed weight of each edge $e$ is
\begin{equation}\label{eq:sma-signed}
 \mathbf 1_O(e)-(1+\rho_0)\mathbf 1_{M_i}(e).
\end{equation}
Below, $\mathcal L$ refers to $\mathcal M_O$. By~\eqref{eq:sma-signed},
$\mathcal Lu=\mathbf 1_O-(1+\rho_0)u$, so
\begin{equation}\label{eq:sma-LPsi}
 \mathcal L\Psi=\sum_v\phi_v\bigl((1+\rho_0)\bar d_v-\mathbf 1[v\in V(O)]\bigr)\ge\Psi(\mathbf 1_O)-\Psi(u).
\end{equation}

\begin{lemma}[Value drift]\label{lem:sma-drift}
For $0\le t\le c$, with absolute implicit constants,
\begin{align}
 \mathcal LH(t)&\ge t\bigl(g(O)-H(t)\bigr)-tH'(t)-O\bigl(\tfrac lK+\rho_0\bigr)t\bigl(\OPT+H'(t)\bigr),\label{eq:sma-hd}\\
 \mathcal LJ(t)&\ge(t+a)\bigl(g(O)-J(t)\bigr)-tJ'(t)-\bigl(J(t)-H(t)\bigr)-O\bigl(\tfrac lK+\rho_0\bigr)\OPT.\label{eq:sma-jd}
\end{align}
\end{lemma}

\begin{proof}
\emph{Changing intensities.} Let $\lambda_e=tu_e$ and represent $R_t$ as the set of
$e$ with a positive Poisson count of mean $\lambda_e$. Let $k$ be a monotone
submodular function (we use $X\mapsto g(X)$ and $X\mapsto\Ex{g(X\cup Y)}$ for an
independent random set $Y$) and $m_e(\lambda)=\Ex{k(e\mid R(\lambda))}=\partial_{\lambda_e}\Ex{k(R(\lambda))}$.
A move of index $i$ changes at most $2l+2$ intensities, each by $t/K$. If $\lambda'\le\lambda$
differ in at most $l+1$ coordinates by at most $t/K$, then adding independent
Poisson differences to $R(\lambda')$ produces $R(\lambda)$, and all differences vanish with
probability at least $e^{-(l+1)t/K}$, so $m_e(\lambda')\le e^{(l+1)t/K}m_e(\lambda)$. Integrating
the derivative, decreasing the intensities of the deleted edges loses at most
$e^{(l+1)t/K}\frac tK\sum_{\rm deleted}m_e$, with $m_e$ at the old intensities.
Increasing afterwards the intensities of the inserted edges gains at least
$e^{-(l+1)t/K}\frac tK\sum_{\rm inserted}m_e$: with probability at least
$\frac tKe^{-(l+1)t/K}$ exactly one inserted edge receives a new point, and its gain
is at least its marginal on the old set by diminishing returns.

\emph{Proof of~\eqref{eq:sma-hd}.} We apply this with $k=g$ and
sum over $\mathcal M_O$ using~\eqref{eq:sma-signed}. Let
\[
 \sigma=\frac1K\sum_i\sum_{e\in M_i\cap O}m_e^H\ge0 .
\]
The inserted sum divided by $K$ is
$\sum_{e\in O}m^H_e-\sigma\ge g(O)-H-\sigma$, because adding $O$ to $R_t$ gains at least
$g(O)-g(R_t)$ by monotonicity and at most $\sum_{e\in O}g(e\mid R_t)$ by
submodularity. The deleted sum divided by $K$ is $(1+\rho_0)H'-\sigma$
by~\eqref{eq:sma-deriv}. With $\epsilon_K=(l+1)t/K$,
\begin{align*}
 \mathcal LH&\ge e^{-\epsilon_K}t(g(O)-H-\sigma)-e^{\epsilon_K}t\bigl((1+\rho_0)H'-\sigma\bigr)\\
 &\ge t(g(O)-H)-tH'-O(\epsilon_K+\rho_0)(t\OPT+tH'),
\end{align*}
since the coefficient of $\sigma$ is $t(e^{\epsilon_K}-e^{-\epsilon_K})\ge0$ and $g(O)\le\OPT$.

\emph{Proof of~\eqref{eq:sma-jd}.} Write $J=K^{-1}\sum_{i'}J_{i'}$ with
$J_{i'}=\Ex{g(R_t\cup A_{i'})}$. A move of index $i$ changes the tail $M_i$ and the
intensities. We first change the tail at the old intensities, then the
intensities with the new tail.

Tail. Order $A_i$ after $R_t$ in a fixed order, and charge each $e\in M_i$ its
expected contribution $\kappa_e=a\Ex{g(e\mid R_t\cup A_{i,<e})}$ in this telescoping, so
$\sum_{e\in M_i}\kappa_e=J_i-H$. Deleting a set $F\subseteq M_i$ from the tail costs at most
$\sum_{e\in F}\kappa_e$, since telescoping the deleted elements after the survivors gives
marginals on supersets of $R_t\cup A_{i,<e}$. Inserting a block $\mathcal B$ (retained
independently with probability $a$) after the deletion gains at least
$a\Ex{g(R_t\cup A_i\cup\mathcal B)-g(R_t\cup A_i)}$, by telescoping the block and
diminishing returns. Over the blocks of index $i$, these full gains add up to at
least $a\Ex{g(R_t\cup A_i\cup(O\setminus M_i))-g(R_t\cup A_i)}$ by submodularity. Deletions
cost $(1+\rho_0)(J_i-H)-\sum_{e\in M_i\cap O}\kappa_e$, and for $e\in M_i\cap O$ we have
$\kappa_e\ge a\Ex{g(e\mid R_t\cup A_i\cup(O\setminus M_i))}$, so the saved charges complete the
gain to $a\Ex{g(R_t\cup A_i\cup O)-g(R_t\cup A_i)}\ge a(g(O)-J_i)$. Averaging over $i$, the
tail changes contribute at least $a(g(O)-J)-(1+\rho_0)(J-H)$ to $\mathcal LJ$.

Intensities. For $i'\ne i$ apply the first step to $k(X)=\Ex{g(X\cup A_{i'})}$. The
inserted sums over pairs $i\ne i'$, divided by $K^2$, are at least
$t(1-\frac1K)(g(O)-J)$ minus the shared terms
$\sigma'=K^{-2}\sum_{i\ne i'}\sum_{e\in M_i\cap O}m_e^{(i')}$, where $m^{(i')}_e=\Ex{g(e\mid R_t\cup A_{i'})}$.
The deleted sums are at most $(1+\rho_0)tJ'-t\sigma'$, by~\eqref{eq:sma-deriv} after
adding the nonnegative diagonal terms. For $i'=i$ ignore the gains, and bound the
losses using $m_e^{(i)}\le m_e^H$; they total at most
$e^{\epsilon_K}(1+\rho_0)tH'/K=O(\OPT/K)$. As before the shared terms have a
nonnegative net coefficient, and
$t|g(O)-J|/K=O(\OPT/K)$, $tJ'\le J\le(1+e^2)\OPT$.

Adding the two parts and using $(1+\rho_0)(J-H)\le(J-H)+\rho_0(1+e^2)\OPT$ proves
\eqref{eq:sma-jd}.
\end{proof}

\begin{lemma}[Integrated drift]\label{lem:sma-intdrift}
$\mathcal LP_*\ge D_*\,g(O)-R_*-O(\frac lK+\rho_0)\OPT$.
\end{lemma}

\begin{proof}
The operator $\mathcal L$ commutes with the integrals. Dividing~\eqref{eq:sma-hd} by
$t$ and integrating against $e^{t-s}$ over $[0,s]$, using
$\int_0^se^{t-s}(H+H')\,dt=H(s)$ and bounding the error by
$\int_0^se^{t-s}(\OPT+H')\,dt\le\OPT+H(s)\le(1+e^2)\OPT$, gives
\begin{equation}\label{eq:sma-LU}
 \mathcal LU(s)\ge(1-e^{-s})g(O)-H(s)-O\bigl(\tfrac lK+\rho_0\bigr)\OPT .
\end{equation}
Adding~\eqref{eq:sma-LU} at $s=t$ to~\eqref{eq:sma-jd} cancels $H(t)$:
\[
 \mathcal L\bigl(J(t)+U(t)\bigr)\ge(t+a+1-e^{-t})g(O)-(t+a+1)J(t)-tJ'(t)-O\bigl(\tfrac lK+\rho_0\bigr)\OPT .
\]
The weight satisfies $(t\varpi)'=(t+a+1)\varpi$, so
$\int_0^c\varpi\bigl((t+a+1)J+tJ'\bigr)dt=[t\varpi J]_0^c=J(c)$ and
$\int_0^c\varpi(t+a+1)\,dt=1$, while $\int_0^c\varpi e^{-t}\,dt=e^{-c}/(1+a)$ and
$\int_0^c\varpi\,dt\le1$. Hence
$\mathcal LV_*\ge(1-\frac{e^{-c}}{1+a})g(O)-J(c)-O(\frac lK+\rho_0)\OPT$. Combining with
\eqref{eq:sma-LU} at $s=t_1$ and $s=c$ and the definitions of $P_*$, $R_*$, and $D_*$
proves the lemma.
\end{proof}

\begin{lemma}[Covariance drift]\label{lem:sma-covdrift}
$\mathcal LQ\le-4Q+\kappa\bigl(24(l+1)+192/C_K\bigr)G$.
\end{lemma}

\begin{proof}
A move of index $i$ changes $d_{iz}$ by $\delta_z\in\{-1,0,1\}$, the number of inserted
minus deleted edges at $z$. A direct computation gives the change
\[
 \Delta C_{xy}=\frac1K\Bigl((d_{ix}-\bar d_x)\delta_y+(d_{iy}-\bar d_y)\delta_x+\bigl(1-\tfrac1K\bigr)\delta_x\delta_y\Bigr),
\]
so $|\Delta C_{xy}|\le\frac2K(|\delta_x|+|\delta_y|)$. By~\eqref{eq:sma-signed} the weighted sum of
$\delta_y$ over the moves of index $i$ is $\mathbf 1[y\in V(O)]-(1+\rho_0)d_{iy}$, and the
weighted sum of $|\delta_y|$ is at most $3$; a single move changes at most
$4(l+1)$ statuses. Since $K^{-1}\sum_i(d_{ix}-\bar d_x)=0$ and
$K^{-1}\sum_i(d_{ix}-\bar d_x)d_{iy}=C_{xy}$, the first two terms of $\Delta C_{xy}$ contribute
$-2(1+\rho_0)C_{xy}$ to $\mathcal LC_{xy}$. Therefore
\[
 \mathcal L(C_{xy}^2)=2C_{xy}\mathcal LC_{xy}+\sum_\mu\mathrm{wt}(\mu)(\Delta C_{xy})^2
 \le-4C_{xy}^2+\frac{2|C_{xy}|}K\sum_\mu\mathrm{wt}(\mu)|\delta_x\delta_y|+\frac8{K^2}\sum_\mu\mathrm{wt}(\mu)(|\delta_x|+|\delta_y|).
\]
Sum over $y\in N_v$ with $x=v$, using $|C|\le\frac14$: the middle terms give at most
$\frac1{2K}\sum_i\sum_\mu\mathrm{wt}(\mu)|\delta_v|\cdot4(l+1)\le6(l+1)$, and the last terms at most
$\frac8{K^2}\sum_i(3|N_v|+3|N_v|)\le48d_*/K$. Sum over $x,y\in N_v$ and divide by $d_*$:
the middle terms give at most $\frac1{2Kd_*}\sum_i3|N_v|\cdot4(l+1)\le6(l+1)$, and the last
terms at most $\frac8{K^2d_*}\sum_i2|N_v|\cdot3|N_v|\le48d_*/K$. Thus
$\mathcal L(\chi_v+\chi'_v/d_*)\le-4(\chi_v+\chi'_v/d_*)+12(l+1)+96/C_K$, and summing with
weights $\kappa G_v$ proves the lemma.
\end{proof}

\paragraph{Bad vertices.}
Call $v$ \emph{bad} if $\chi_v>p^{-1/2}$ or $\chi'_v>C_*^{-1/2}p^{-2}$, and let
$\mathcal B=\sum_{v\text{ bad}}G_v$. Since $d_*=C_d/(C_*p^2)$, a bad vertex has
$\chi_v+\chi'_v/d_*>\min\{p^{-1/2},C_*^{1/2}/C_d\}\ge1/\kappa$ once $C_*$ is large, so
\begin{equation}\label{eq:sma-bad}
 \mathcal B\le Q .
\end{equation}

\paragraph{Local optimality.}
Call the population \emph{locally optimal} if no move increases $\Phi$ by more than
$\varepsilon B/(KN)$. Choose $l$, then $C_K$, then $\kappa$ so that the error in
Lemma~\ref{lem:sma-intdrift} is at most $\varepsilon\OPT$ and
$\kappa(24(l+1)+192/C_K)\le\varepsilon$.

\begin{lemma}\label{lem:sma-localopt}
On an accurate stream, let the population be locally optimal and let $x$ be a
feasible packing for its action with $w\cdot x$ within $\varepsilon B$ of the optimum of the
packing problem. Then
\begin{equation}\label{eq:sma-target}
 w\cdot x+R_*-\mathcal B\ge(\alpha-\varepsilon)G+\beta\bigl(\Psi(\mathbf 1_O)+g(O)\bigr)-4\varepsilon\OPT .
\end{equation}
\end{lemma}

\begin{proof}
The total weight of $\mathcal M_O$ is at most $KN$, so local optimality gives
$\mathcal L\Phi\le\varepsilon B$. By Lemmas~\ref{lem:sma-intdrift} and~\ref{lem:sma-covdrift}
and~\eqref{eq:sma-LPsi},
\[
 D_*g(O)-R_*-\varepsilon\OPT+\beta\bigl(\Psi(\mathbf 1_O)-\Psi(u)\bigr)+4Q-\varepsilon G\le\varepsilon B .
\]
Lemma~\ref{lem:sma-lin} gives $w\cdot x\ge\alpha G+\beta\Psi(u)-2\varepsilon B$. Adding, and using
\eqref{eq:sma-bad}, $D_*\ge\beta$ from~\eqref{eq:sma-Dstar}, $g(O)\ge0$, and $B\le\OPT$,
proves~\eqref{eq:sma-target}.
\end{proof}

\subsection{Greedy rounding with predicted vacancies}\label{sec:sma-scan}

This subsection proves a rounding tool used by the completion. It is stated for
an arbitrary simple graph and does not refer to the stream. Fix $\eta\in(0,1/100)$,
and put $\tau=1-\eta$ and $R=\eta^{-2}$. In this subsection constants in $O(\cdot)$ may
depend on $\eta$, and ``$p$ sufficiently small'' means smaller than a constant
depending on $\eta$.

\paragraph{Setting.}
Let $H_0$ be a simple graph with \emph{potential weights} $s_e\ge0$ satisfying
$s_e\le10^4p$ and $\sum_{e\ni v}s_e\le101$. Fix an order of the edges by groups, each
group having potential weight at most $1/(8R)$ at every vertex. Such an order
with at most $\lceil4000R\rceil$ groups exists: assigning edges greedily, some group
has combined potential weight at most $202/\lceil4000R\rceil<1/(16R)$ at the two
endpoints of the current edge, and adding $s_e\le10^4p$ keeps it below $1/(8R)$.
The order depends only on $s$. Let $0\le z\le s$ with $\sum_{e\ni v}z_e\le1$ at every
vertex.

\paragraph{The scan.}
For an edge $i=vw$ in the order put $t_i=\tau z_i$,
\[
 \vartheta_v(i)=1-\sum_{l<i,\,l\ni v}t_l\ge\eta,\qquad
 h_i=\frac{t_i}{\vartheta_v(i)\vartheta_w(i)}\le Rz_i .
\]
Each edge is \emph{attempted} independently with probability $h_i$, and is taken if
attempted and both endpoints are still free. Let $N'$ be the output. The factor
$\vartheta_v(i)$ predicts the probability that $v$ is free when $i$ is scanned, as in
the edge-arrival rounding of Ma, MacRury, and Nuti~\cite{smaMMN}. The incident sums
of $h$ are at most $R$, and at most $1/8$ within one group. When we restrict the
scan to a subgraph we keep the same $h_i$ and order unless we say that we
\emph{recalibrate}, that is, recompute $\vartheta$ and $h$ from the restricted vector $z$.

\begin{lemma}\label{lem:sma-scan}
For $p$ sufficiently small the following hold.
\begin{enumerate}[label=(\alph*)]
\item\label{it:sma-cal} $\Prb[i\in N']=(1+O(\sqrt p))\tau z_i$ for every edge $i$. In particular
$(1-2\eta)z_i\le\Prb[i\in N']\le z_i$.
\item\label{it:sma-proj} For every edge $i=vw$, let $N'_{-vw}$ be $N'$ without the
edges meeting $v$ or $w$, and let $N''$ be the output of the recalibrated scan on
$H_0-v-w$ with the restriction of $z$. Then $N'_{-vw}$ and $N''$ are within total
variation $O(\sqrt p)$, and the same holds for $N'_{-vw}$ conditional on $i\in N'$ when
$z_i>0$.
\end{enumerate}
\end{lemma}

The law of $N''$ depends only on the coordinates of $z$ off $v$ and $w$ and on the
order; this is what allows the history comparison to use one reference scan for
several values of the coordinates at $v$ and $w$.

\paragraph{Variance of functions of the match times.}
Let $T_v$ be the index of the edge matching $v$, or $\infty$. We claim that if a
function $\Lambda$ of the vector $(T_v)_v$ changes by at most $c_v\ge0$ when only the
coordinate $v$ changes, then
\begin{equation}\label{eq:sma-martvar}
 \operatorname{Var}\Lambda=O\Bigl(\sum_vc_v^2\Bigr),
\end{equation}
also for scans restricted to subgraphs. Reveal the attempt indicators in order
and consider the Doob martingale. Compare the two values of the attempt at $i$
with identical later attempts. A changed match time lies on an edge whose
selection changed, and every such edge is the last edge of a sequence
$i=i_0<i_1<\dots<i_k$ of edges, consecutive ones sharing an endpoint, with
$i_1,\dots,i_k$ attempted; indeed a later decision changes only if the edge is
attempted and the status of an endpoint changed earlier. Let $a_P=\prod_{j\ge1}h_{i_j}$
for such a sequence $P$ and $c(P)$ the sum of $c$ over the two endpoints of its last
edge. The two conditional means differ by at most $\sum_Pa_Pc(P)$ over sequences
from $i$. Within a group, the possible next steps from an edge have total
$h$-weight at most $2\cdot\frac18$, so sequences inside one group contribute at most
$\sum_k4^{-k}=\frac43$; entering a later group costs a factor at most $2R$. Hence
$\sum_Pa_P\le C_\tau:=(1+\frac83R)^{\lceil4000R\rceil}$, and the same bound holds for
decreasing sequences ending at a given edge with its own weight omitted. By
Cauchy--Schwarz the martingale increment at $i$ has variance at most
$h_iC_\tau\sum_Pa_Pc(P)^2$. Summing over $i$ and grouping sequences by their last edge
$j=xy$,
\[
 \operatorname{Var}\Lambda\le C_\tau^2\sum_jh_j(c_x+c_y)^2\le2RC_\tau^2\sum_vc_v^2 .
\]

\paragraph{Deleting one vertex.}
Fix $v$. Compare the law of $N'$ with its edge at $v$ removed with the law of the
scan run on $H_0-v$ with the same $h$; let $\mathsf N$ be the output of the latter,
with match times $T_u$. The probability of an exact output of a scan is the product
of $h$ over its edges and of $1-h$ over the other edges whose two endpoints are
free at their turn. Hence the projected law has density
\begin{equation}\label{eq:sma-projlaw}
 \Lambda(\mathsf N)=W_{<\infty}+\sum_{i=vw}h_iW_{<i}\,\mathbf 1[T_w=\infty]
 \prod_{\substack{l=wu,\ l>i\\ u\ne v}}(1-h_l)^{-\mathbf 1[T_u>l]},
\end{equation}
where $W_{<i}=\prod_{l=vu,\ l<i}(1-h_l)^{\mathbf 1[T_u>l]}$,
relative to the law of $\mathsf N$: the first term accounts for outputs with $v$
free, and the term for $i=vw$ for outputs that contain $i$, which require $w$ to
be free in $\mathsf N$ and remove the failure factors of later edges at $w$. All
products lie in $[e^{-2R},e^{2R}]$ because $h\le\frac12$ and incident sums of $h$ are at
most $R$. Changing $T_u$ alone changes $\Lambda$ and $W=W_{<\infty}$ by at most
$c_u=O(h_{vu}+\sum_wh_{vw}h_{wu})$, where $h$ vanishes on non-edges. Thus
$\max_uc_u=O(p)$ and $\sum_uc_u=O(1)$, so $\operatorname{Var}\Lambda,\operatorname{Var}W=O(p)$
by~\eqref{eq:sma-martvar}. Since $\Ex\Lambda=1$, the total variation distance is
$\frac12\Ex{|\Lambda-1|}=O(\sqrt p)$. Conditional on $v$ free, the density is
$W/\Ex W$ with $\Ex W\ge e^{-2R}$, which gives the same bound.

For two distinct vertices $v,w$, the projection of $N'$ off $\{v,w\}$ is within
$O(\sqrt p)$ of the scan on $H_0-v-w$ with the same $h$: apply the one-vertex bound
twice, since projection does not increase total variation. Conditional on both
$v,w$ free the same holds: condition on $v$ free and drop $v$; whether $w$ is free is
a function of the result, and has probability at least $e^{-2R}$ in both laws, so
conditioning on it multiplies the distance by at most $2e^{2R}$; then apply the
conditional one-vertex bound at $w$. Two consequences hold for every prefix of the
order: (i) for distinct $v,w$, $\Prb[v,w\text{ free}]$ differs from
$\Prb[v\text{ free}]\Prb[w\text{ free}]$ by $O(\sqrt p)$, since the free status of $w$ in
the projection off $v$ differs from its true status only if $vw$ is taken, with
probability $O(p)$; (ii) conditional on taking $i=vw$, the part of the output
preceding $i$ is within $O(\sqrt p)$ of the unconditional preceding output
projected off $\{v,w\}$, by the conditional pair bound and the independence of the
attempt at $i$.

\paragraph{Proof of~\ref{it:sma-cal}.}
Let $m_i=\Prb[i\in N']$, which equals $h_i\Prb[v,w\text{ free before }i]$, so the true vacancy is
$\Prb[v\text{ free before }i]=1-\sum_{l<i,\,l\ni v}m_l$. Put $e_i=|m_i-t_i|/h_i$. Since
$t_i/h_i=\vartheta_v(i)\vartheta_w(i)$, consequence (i) and the bound $|xy-x'y'|\le|x-x'|+|y-y'|$
on $[0,1]$ give $e_i\le O(\sqrt p)+\sum_{l<i,\,l\cap i\ne\varnothing}h_le_l$; distinct edges share at
most one endpoint by simplicity. Iterating, $e_i\le O(\sqrt p)C_\tau$ by the bound on
decreasing sequences. Hence $|m_i-t_i|=O(\sqrt p)h_i=O(\sqrt p)z_i$.

\paragraph{Proof of~\ref{it:sma-proj}.}
First let the reference scan on $H_0-v-w$ keep the old $h$. The unconditional
statement is the two-vertex bound. Conditional on taking $i$, the output before $i$
is conditioned on $v,w$ free, the attempt at $i$ is independent, and afterwards $v$
and $w$ are matched, so the rest of the scan is the same randomized map applied to
the remaining graph; applying a common map does not increase total variation.

It remains to recalibrate. Let $b_x=z_{xv}+z_{xw}$ for $x\ne v,w$; then $\sum_xb_x\le2$ and
$b_x\le2\cdot10^4p$. Removing $v,w$ raises each $\vartheta_x(j)$ by at most $b_x$, and all
$\vartheta\ge\eta$, so the new attempt probability $h'_j$ of $j=xy$ satisfies
$|h_j-h'_j|=O(h_j(b_x+b_y))$. For Bernoulli laws with parameters $h,h'\le\frac12$ the
squared Hellinger distance $(\sqrt h-\sqrt{h'})^2+(\sqrt{1-h}-\sqrt{1-h'})^2$ is
$O((h-h')^2/h)=O(h(b_x+b_y)^2)$. For product laws the squared Hellinger
distance is at most the sum over coordinates, here
$O(\sum_jh_j(b_x+b_y)^2)=O(R\sum_xb_x^2)=O(p)$, and total variation is at most the
Hellinger distance. The scan output is a fixed function of the attempts, which
proves~\ref{it:sma-proj}.\qed

\subsection{The completion}\label{sec:sma-completion}

Fix an accurate stream, a population with action $u$, and a feasible packing $x$.
This subsection constructs the second matching $A$ on vertices left free by $T$ and
proves that $\Ex{f(T\cup A)}$ is at least $\Ex{g(T)}+w\cdot x$ up to small losses. We first
describe the analysis with exact sampling and exact probabilities;
Section~\ref{sec:sma-proof} accounts for finite precision.

\paragraph{Types.}
A vertex is \emph{ordinary} if no winner covers it. It is \emph{active of class $h$}
($1\le h\le50$) if a winner with mark of class $h$ covers it and its own activation
bit for that winner is one. Let $X_v=Y_{v0}$ and $Y_{vh}$ be the indicators of these
$51$ types. A vertex covered by a real winner has none of these types, so vertices
with a type are free in $T$. By the remarks after Lemma~\ref{lem:sma-win},
\[
 P_{v0}:=\Prb[X_v=1]=1-\varrho\bar d_v=c_0(\bar d_v),\qquad
 P_{vh}:=\Prb[Y_{vh}=1]=\theta_hq\bar d_v=\theta_hc_h(\bar d_v),
\]
so the capacity of resource $h$ at $v$ in the packing equals $P_{vh}$. Given $\mathcal D$,
the bits of distinct endpoints of winners are independent, a vertex covered by a
winner with mark of class $h$ is active with probability $\theta_h$, and a winner with
a positive mark lies in $T$ exactly when neither endpoint is active. In particular,
setting bits to one can only shrink $T$.

\begin{lemma}\label{lem:sma-typecov}
There is an absolute constant $C_0$ with the following properties. Conditional on
$I=i$, for every type indicator $Z$ at a vertex and every type $k$,
$\sum_w|\operatorname{Cov}(Z,Y_{wk}\mid I=i)|\le C_0$. Unconditionally, for type indicators
$Z$ at $x$ and $Z'$ at $y$, $\operatorname{Cov}(Z,Z')$ equals the average over $i$ of
$\operatorname{Cov}(Z,Z'\mid I=i)$ plus a term of absolute value at most $|C_{xy}|$.
\end{lemma}

\begin{proof}
Write $1-X_v=\sum_{\varsigma\ni v}Y_\varsigma$ and $Y_{vh}=\sum_{\varsigma\ni v}Y_\varsigma\beta_{\varsigma,v,h}$, where the sums
run over copies whose edge contains $v$ and $\beta_{\varsigma,v,h}$ indicates that $\varsigma$ has
mark of class $h$ and the bit of $v$ for $\varsigma$ is one. These factors are independent
of the win indicators and of each other for distinct copies, so they multiply
covariances of distinct copies by numbers in $[0,1]$; a pair of terms from the
same copy has covariance at most $w^\circ_\varsigma$. Each copy has two endpoints, so by
Lemma~\ref{lem:sma-cov} the sum is at most $\sum_{\varsigma\ni v}(2C_1+2)w^\circ_\varsigma\le2C_1+2$, the
win probabilities at $v$ summing to at most one. For the second statement, the
law of total covariance leaves the covariance of the conditional means. Given $I=i$,
the mean of each type indicator at $x$ is an affine function of $d_{ix}$ with slope in
$[-1,1]$ (only the copy of layer $3$ depends on $i$, and it wins with probability
$\ell_3d_{ix}$ at $x$), so this covariance is a product of two slopes and $C_{xy}$.
\end{proof}

\paragraph{Removing bad vertices.}
Let $\tilde x$ be the packing $x$ with all entries on edges meeting bad vertices set to
zero. By the cell caps $x_e\le p$, so
\begin{equation}\label{eq:sma-xtilde}
 w\cdot\tilde x\ge w\cdot x-\mathcal B .
\end{equation}

\paragraph{Exceptions.}
Fix $\zeta=\eta^3$. Call an edge $e=vw$ with $\tilde x_e>0$ \emph{exceptional} if for some pair
of types the covariance of the corresponding indicators at $v$ and $w$ exceeds $\zeta$
in absolute value; edges with value between $\zeta/2$ and $\zeta$ may be classified either
way. The algorithm decides this by preliminary independent simulations of the
draws, tests, marks, and bits, estimating the joint probabilities (the marginals
$P_{vh}$ are known exactly) and comparing with $3\zeta/4$. With
$O(\zeta^{-2}\log(N/\varepsilon))$ simulations all estimates are within $\zeta/4$ except with
probability $\varepsilon$, by Hoeffding's inequality; call this the event of \emph{good
decisions}. Fresh randomness is used afterwards. On good decisions, an
exceptional edge $vw$ at a vertex $v$ that is not bad has, for some type pair,
either an averaged conditional covariance above $\zeta/4$ in absolute value or
$|C_{vw}|>\zeta/4$ (Lemma~\ref{lem:sma-typecov}). The first happens for at most
$51^2\cdot4C_0/\zeta$ neighbors $w$, and the second for at most
$16\chi_v/\zeta^2\le16p^{-1/2}/\zeta^2$. For $p$ small, every vertex therefore meets at most
$p^{-3/4}$ exceptional edges; the algorithm returns the empty matching if this
bound fails.

\paragraph{Provisional coefficients.}
For a nonexceptional edge $e=vw$ with $\tilde x_e>0$, drop every entry $\tilde x_e^{hk}$ whose
active type has probability $P_{vh}<\eta$ or $P_{wk}<\eta$, and set
\[
 \sigma_e^{hk}=\frac{\tilde x_e^{hk}}{P_{vh}P_{wk}}\le\frac p{\theta_h\theta_k}\le10^4p
\]
for the other entries, by~\eqref{eq:sma-caps} and~\eqref{eq:sma-theta-order} (note
$P_{v0}\ge o>\eta$). A dropped active type at $v$ has $\tilde x_e^{hk}\le p\,c_h(\bar d_v)c_k(\bar d_w)\le
p(\eta/\theta_h)c_k(\bar d_w)$, so dropping costs at most $100\cdot10^2\eta p$ on $e$. The
\emph{provisional coordinate} is $\sigma_e^{hk}$ on the event that $v$ has type $h$ and $w$
has type $k$ (at most one such event occurs). Since the edge is not exceptional
and $P_{vh}P_{wk}\ge\eta^2$, the joint probability of the two types is at least
$(1-\eta)P_{vh}P_{wk}$, so the provisional coordinate has mean at least
$\tilde x_e-11000\eta p$.

For a vertex $v$ that is not bad and an undropped type $h$ at $v$, the
\emph{as-if load} $\Lambda_v^h=\sum_w\sum_k\sigma_{vw}^{hk}Y_{wk}$ is the load that $v$ would
receive if it had type $h$. Its mean is at most
$\sum_{w,k}\tilde x_{vw}^{hk}/P_{vh}\le1$ by the capacity of resource $h$, and the sum of its
coefficients is at most $1/\eta$.

\begin{lemma}\label{lem:sma-asif}
$\operatorname{Var}\Lambda_v^h=O(p+C_*^{-1/4})$ for every vertex $v$ that is not bad and every
undropped type $h$ at $v$.
\end{lemma}

\begin{proof}
By simplicity each neighbor $w$ occurs once, with coefficients $\sigma_{vw}^{hk}$ over $k$.
Split each covariance as in Lemma~\ref{lem:sma-typecov}. The averaged conditional
covariances contribute at most $10^4p\sum_{w,k}\sigma^{hk}_{vw}\cdot51C_0\le51\cdot10^4C_0p/\eta$.
With $b_w=\sum_k\sigma_{vw}^{hk}\le51\cdot10^4p$, the remaining terms contribute at most
\[
 \sum_{w,w'\in N_v}b_wb_{w'}|C_{ww'}|\le\sqrt{\chi'_v}\sum_wb_w^2\le C_*^{-1/4}p^{-1}\cdot51\cdot10^4p/\eta
\]
by Cauchy--Schwarz, since $\chi'_v\le C_*^{-1/2}p^{-2}$ for a vertex that is not bad.
\end{proof}

\paragraph{The rounding procedure.}
\begin{enumerate}[label=(R\arabic*)]
\item Draw $\mathcal D$. Every ordinary vertex has \emph{potential type} $0$; every
endpoint of a winner with mark of class $h\ge1$ has potential type $h$ unless $h$ is
dropped there; other vertices have no potential type. Potential types are
determined by $\mathcal D$, and a vertex with potential type $h\ge1$ has type $h$ exactly
when its bit is one.
\item At each vertex $v$ with potential type $h$ that is not bad, compute the
conditional mean $\Ex{\Lambda_v^h\mid\mathcal D}$, which only needs the potential types and the
rates $\theta_k$. If it exceeds $1+\eta$, \emph{discard} $v$. For a nonexceptional edge
$e=vw$ let $s_e=\sigma_e^{hk}$ if $v,w$ have potential types $h,k$, the entry is undropped,
and neither endpoint is discarded or bad, and $s_e=0$ otherwise. Fix the scan order of
Section~\ref{sec:sma-scan} for these weights.
\item Let $I_w$ be one if $w$ is ordinary and the bit of $w$ if $w$ has an active
potential type. At each vertex $v$ compute $\Lambda_v=\sum_ws_{vw}I_w$, draw an independent
threshold uniform on $[1+2\eta,1+3\eta]$, and \emph{suppress} $v$ if $\Lambda_v$ exceeds it.
For a nonexceptional edge put $z_e=(1-3\eta)s_eI_vI_w$ if neither endpoint is
suppressed, and $z_e=0$ otherwise.
\item Place the exceptional edges on a disjoint copy of the vertex set, with
$s_e=z_e=\tilde x_e$; their incident sums are at most $p^{1/4}\le1$. Order them after the
main edges in one group.
\item Run the scan of Section~\ref{sec:sma-scan} on the union of the two graphs, with
$z$ and the order above. Let $A$ be its output, with original labels; let $A_{\rm m}$
and $A_{\rm x}$ be its main and exceptional parts.
\item Return $(T\cup A_{\rm m}\cup A_{\rm x})$ minus the edges of $T\cup A_{\rm m}$ that meet
an edge of $A_{\rm x}$.
\end{enumerate}
The main vector has incident sums at most $(1-3\eta)(1+3\eta)<1$. Since
$\Prb[I_w=1\mid\mathcal D]\ge\theta_1>0.01$ for every $w$ with a potential type, a vertex that
is not discarded has $\sum_ws_{vw}\le(1+\eta)/0.01<101$. Thus the scan applies, and
$A_{\rm m}$ uses only vertices with a type, which are free in $T$; so $T\cup A_{\rm m}$
and the returned set are matchings.

\begin{lemma}[Survival]\label{lem:sma-survival}
For $p$ sufficiently small, every edge $e$ with $\tilde x_e>0$ satisfies
$\Ex{z_e}\ge\tilde x_e-2\cdot10^6\eta p$.
\end{lemma}

\begin{proof}
For exceptions $z_e=\tilde x_e$. Otherwise, the mean of the provisional coordinate is at
least $\tilde x_e-11000\eta p$. The conditional means $\Ex{\Lambda_v^h\mid\mathcal D}$ have mean at
most one and variance at most $\operatorname{Var}\Lambda_v^h$, so by Chebyshev's inequality and
Lemma~\ref{lem:sma-asif} each undropped type at $v$ is discarded with probability
at most $\eta$ for $C_*$ large. A coordinate is lost to discarding only if one of the
$102$ types at its endpoints is discarded, at a cost of at most $102\eta\cdot10^4p$.
Given $\mathcal D$ and any values of two bits, $\Lambda_v$ has mean at most
$1+\eta+2\cdot10^4p$ and variance at most $10^4p(1+\eta)$, its random terms being
independent bits; so $\Prb[\Lambda_v>1+2\eta]\le\eta^2/1000$ for $p$ small. Suppression of an
endpoint thus costs at most $2\eta^2\cdot10^4p$, and the factor $1-3\eta$ costs at most
$3\cdot10^4\eta p$.
\end{proof}

\begin{lemma}[Stability]\label{lem:sma-stability}
Fix $\mathcal D$ and a main edge $e=vw$. Over the bits of vertices other than $v,w$ and
the thresholds, with probability at least $1-\eta$ the coordinates $z_f$ of all edges $f$
not meeting $v$ or $w$ take the same values for all assignments of the bits of
$v$ and $w$.
\end{lemma}

\begin{proof}
Such a coordinate depends on the bits of $v,w$ only through the suppression
decisions at neighbors $j$ of $v$ or $w$. Changing these bits moves $\Lambda_j$ within an
interval of length $s_{jv}+s_{jw}$. A decision changes only if $\Lambda_j$ with both bits set
exceeds $1+2\eta$, which has probability at most $\eta^2/1000$, and the independent
threshold falls in the interval, which has probability at most $(s_{jv}+s_{jw})/\eta$.
Summing over $j$ with $\sum_j(s_{jv}+s_{jw})\le202$ gives at most $\eta$.
\end{proof}

\paragraph{The history comparison.}
Let $R_p(S)$ be an independent sample, used only in the analysis.

\begin{lemma}\label{lem:sma-hybrid}
For $p$ sufficiently small,
$\Ex{f(T\cup A)}\ge\Ex{g(T)}+w\cdot\tilde x-\varepsilon G-\varepsilon B$.
\end{lemma}

\begin{proof}
Start from $T\cup R_p(S)$, whose expected value is $\Ex{g(T)}+\bar h(\varnothing)$, and
replace the history indicators of the edges of $S$ one at a time, in reverse
arrival order, by their indicators in $A$, using one draw of $A$ throughout. When
$e$ is replaced, let $\Lambda_e$ be its marginal on $T$, the earlier history $R_p(S_{<e})$,
and the later edges of $A$. Then $0\le\Lambda_e\le f(e\mid R_p(S_{<e}))$, whose mean is $m_e$,
and the expected loss of the replacement is $\Ex{(p-\mathbf 1[e\in A])\Lambda_e}$. We show
\begin{equation}\label{eq:sma-loss}
 \Ex{(p-\mathbf 1[e\in A])\Lambda_e}\le\bigl(p-\Ex{z_e}+5\eta p\bigr)m_e .
\end{equation}
Summing,~\eqref{eq:sma-hbar}, $m_e\ge w_e$, and Lemma~\ref{lem:sma-survival} give
$\Ex{f(T\cup A)}\ge\Ex{g(T)}+\sum_e(\tilde x_e-2.1\cdot10^6\eta p)m_e\ge\Ex{g(T)}+w\cdot\tilde x-\varepsilon G-\varepsilon B$,
since $2.1\cdot10^6\eta\le\varepsilon$.

To prove~\eqref{eq:sma-loss}, condition on $\mathcal D$, on all thresholds, and on all bits
except those of the endpoints of $e$; for an exceptional edge condition on all
bits. Bounds conditional on the earlier history, with its marginal
$f(e\mid R_p(S_{<e}))$ as the range of $\Lambda_e$, average to the stated bounds. If $s_e=0$
then $z_e=0$ and~\eqref{eq:sma-loss} is clear. Otherwise call the assignment with
all required bits of $v,w$ equal to one the \emph{full setting}; let $\pi^+$ be its
conditional probability (a product of rates, or one) and $z^+$ the coordinate of $e$
in it. The edge can be taken only in the full setting, $\Ex{z_e}=\pi^+z^+$ under the
conditioning, and by the cell caps
\[
 \pi^+z^+\le\theta_h\theta_k\frac{\tilde x_e^{hk}}{P_{vh}P_{wk}}\le p .
\]
Let $\Lambda^*$ be the mean marginal of $e$ on $T$ in the full setting, the earlier
history, and the output of the recalibrated reference scan on the graph without
$v,w$ (Lemma~\ref{lem:sma-scan}\ref{it:sma-proj}); then $0\le\Lambda^*\le m_e$. Assume
first that the coordinates off $v,w$ agree in all settings, which holds
automatically for exceptions. Then the reference scan is the same in every
setting. In every setting, dropping the edges of $A$ at $v,w$ and shrinking $T$ to
its full-setting value only increase the marginal, and the projected output is
within $\eta$ of the reference in total variation for $p$ small; so the conditional
mean of $\Lambda_e$ is at most $\Lambda^*+\eta m_e$. In the full setting and conditional on
$e\in A$, the output has no other edge at $v,w$ and is again within $\eta$ of the
reference, so the conditional mean of $\Lambda_e$ is at least $\Lambda^*-\eta m_e$. Let $m^+$ be
the probability of taking $e$ in the full setting; by
Lemma~\ref{lem:sma-scan}\ref{it:sma-cal}, $(1-2\eta)z^+\le m^+\le z^+$. Hence the
conditional loss is at most
\[
 p(\Lambda^*+\eta m_e)-\pi^+m^+(\Lambda^*-\eta m_e)\le(p-\pi^+m^+)\Lambda^*+2\eta pm_e
 \le\bigl(p-\pi^+z^++4\eta p\bigr)m_e ,
\]
using $\pi^+m^+\le p$ and $\Lambda^*\le m_e$. By Lemma~\ref{lem:sma-stability} the agreement
fails with probability at most $\eta$, where the loss is at most $pm_e$, which exceeds
the bound above by at most $\pi^+z^+m_e\le pm_e$. Averaging proves~\eqref{eq:sma-loss}.
\end{proof}

\begin{lemma}[Repair]\label{lem:sma-repair}
The returned matching $M$ satisfies $\Ex{f(M)}\ge\Ex{f(T\cup A)}-\varepsilon\OPT$.
\end{lemma}

\begin{proof}
Given $\mathcal D$, the bits, and the thresholds, the exceptional part of the scan is
independent of the main part, since the two parts are disjoint components and the
exceptional coordinates do not depend on the random draws. By
Lemma~\ref{lem:sma-scan}\ref{it:sma-cal} an exceptional edge is taken with
probability at most $\tilde x_e\le p$, and at most $p^{-3/4}$ of them meet each vertex. So an
edge of the matching $T\cup A_{\rm m}$ is deleted with conditional probability at most
$2p^{1/4}\le\varepsilon$. Order $T\cup A_{\rm m}$ first and $A_{\rm x}$ last. By submodularity the
deletions lose at most the sum of the deleted edges' marginals in this order, and
these marginals are nonnegative and sum to $f(T\cup A_{\rm m})\le\OPT$.
\end{proof}

Without the deletions in (R6), an exceptional edge could meet an edge of $T$, and the
output would not be a matching. The deletion of edges of $T$ in this step is needed
and costs only $\varepsilon\OPT$ because exceptional edges are sparse and
individually unlikely.

\subsection{Proof of Theorem~\ref{thm:sma-main}}\label{sec:sma-proof}

Algorithm~\ref{alg:sma} summarizes the procedure. We first prove the guarantee
for exact computations and then describe the finite implementation.

\begin{algorithm}[!htbp]
\caption{One-pass algorithm for monotone objectives}\label{alg:sma}
\centering
\begin{minipage}{0.97\linewidth}
\begin{pseudolines}
\codephase{During the stream}
\codeline{0}{Maintain the instances of Section~\ref{sec:sma-stream}. In each instance, estimate the weight $w_e$ of each arriving edge, accept it if $w_e>\phi_v+\phi_j$, and then update the two price profiles.}
\codephase{After the stream (instance used at the end)}
\codeline{0}{Starting from $K$ empty matchings, apply improving moves of $\Phi=P_*+\beta\Psi-Q$ until no move gains more than $\varepsilon B/(KN)$ (with estimated values).}
\codeline{0}{Solve the packing problem for the action $u$ to additive error $\varepsilon B$, and zero the entries at bad vertices.}
\codeline{0}{Classify exceptional edges by preliminary simulations.}
\codeline{0}{Draw the layers, tests, marks, and bits; form $T$; run (R1)--(R6) and \textbf{return} the result.}
\end{pseudolines}
\end{minipage}
\end{algorithm}

\paragraph{The guarantee for exact computations.}
Suppose the stream is accurate, the local search returns a locally optimal
population, the packing is within $\varepsilon B$ of optimal, the preliminary decisions are
good, and all later sampling is exact. By Lemmas~\ref{lem:sma-repair},
\ref{lem:sma-hybrid}, and~\ref{lem:sma-prio} and~\eqref{eq:sma-xtilde},
\[
 \Ex{f(M)}\ge R_*+w\cdot x-\mathcal B-\varepsilon G-\varepsilon B-\varepsilon\OPT .
\]
By Lemma~\ref{lem:sma-localopt}, Lemma~\ref{lem:sma-opt}, and $\alpha-2\varepsilon\ge\beta$,
\[
 \Ex{f(M)}\ge(\alpha-2\varepsilon)G+\beta\bigl(\Psi(\mathbf 1_O)+g(O)\bigr)-6\varepsilon\OPT
 \ge\beta\bigl(\OPT-\varepsilon B\bigr)-6\varepsilon\OPT\ge(\beta-7\varepsilon)\OPT .
\]
Each of the four events fails with probability at most $\varepsilon$, and the finite
implementation below changes the law of the rounding stage by at most $\varepsilon$ in total
variation. Each of these effects costs at most $\varepsilon\OPT$, because $f(M)\le\OPT$ for every
matching and the conditional bound above never exceeds $\OPT$. Hence
$\Ex{f(M)}\ge(\beta-12\varepsilon)\OPT>0.255389\,\OPT$.

\paragraph{High probability.}
Since $0\le f(M)\le\OPT$ and $\Ex{f(M)}\ge0.255389\,\OPT$, one run returns a matching of value at
least $0.25538\,\OPT$ with probability at least $9\cdot10^{-7}$. For an integer $a\ge c$,
run $10^7a\lceil\log_2(n+2)\rceil$ independent copies of the stream phase in parallel,
postprocess them one after another, and keep the best output so far by comparing
values with two queries. All runs fail with probability at most
$e^{-9a\log_2(n+2)}\le n^{-c}$, and the expectation guarantee is preserved. The space
is $O_c(\log n)$ times that of one run.

\paragraph{Value-oracle arithmetic in postprocessing.}
All postprocessing works with values normalized by $B$, the singleton value of the
stored maximizing edge. A stored weight or price is an integer multiple of $\omega$,
and its ratio to $B$ is found to any inverse-polynomial accuracy by binary search,
comparing integer multiples of the anchor's and the maximizer's singleton values.
A normalized query value $f(X)/B$ is found in the same way. On every execution
weights are at most $B$ and prices at most $2B$ after normalization, $g\le NB$, and
$|\Phi|\le100(N+1)^4B$ (using $\kappa\le1$ and $Q\le4\kappa d_*G$).

\paragraph{The local search.}
A move is specified by an index and at most $2l+2$ edges, so there are polynomially
many moves. Put $\delta=\varepsilon/(100KN)$. In each round the algorithm estimates the gain
of every move to absolute error $\delta B$, applies a move whose estimated gain exceeds
$4\delta B$, and stops when there is none. With accurate estimates each step gains at
least $2\delta B$, so at most $\lceil200(N+1)^4/\delta\rceil$ steps occur, and at the end no
move gains more than $5\delta B\le\varepsilon B/(KN)$. The algorithm aborts with the empty
matching after this many steps. The terms $\Psi$ and $Q$ are computed exactly from
the stored prices and weights, scanning the population to compute each needed
covariance. The term $P_*$ is computed by quadrature: substitute $t=sx'$ in $U(s)$,
omitting $x'<\nu=\delta/(1000(N+1))$ at a cost of at most $\nu NB$, and $t=cy^{d}$ in $V_*$,
where $d$ is the denominator of the rational $a$, so that the weight becomes
$de^{cy^d-c}y^{d(1+a)-1}\,dy$ with an integer exponent. The integrands are then
Lipschitz with polynomially bounded constants, because $H/B$ and $J/B$ have
derivatives at most $N$, so midpoint sums on a grid of polynomial size suffice.
Each value $H(t)$ or $J(t)$ is the mean of $f(X\cup Y)-f(Y)$ for independent samples
$X$ of $R_t$ (or $R_t\cup A_i$) and $Y$ of $R_p(S)$; the summands lie in $[0,NB]$, so by
Hoeffding's inequality polynomially many samples give error below a prescribed
inverse polynomial times $B$ with failure probability small enough that all
estimates in the search are accurate with probability at least $1-\varepsilon$. Exponentials
on $[-1,0]$ are computed by $O(\log n)$ Taylor terms, and all rounding uses dyadic
grids of polynomial size, so every scalar has $O(\log n)$ bits. Samples are generated
one at a time, so the workspace is $O(n+|S|)$ words beyond the population.

\paragraph{The packing problem.}
The packing problem maximizes $w\cdot x$ over the box given by the cell
caps, subject to the resource rows, which have $0/1$ coefficients; each of the
$m=2601|S|$ variables meets two rows. The algorithm maximizes the concave function
$w\cdot x-2B\sum_r[(\text{row }r)-\text{capacity}_r]_+$ over the box by the projected
supergradient method from zero, with $(K')^2$ steps of size $1/(\mathfrak HK')$, where
$\mathfrak H$ is a polynomial bound on the supergradient norm and $K'$ a sufficiently
large polynomial. A violated row is repaired by decreasing its entries until it is
tight, which loses at most the penalty because $w_e\le B$. The standard analysis of
the supergradient method bounds the best penalized gap by $\varepsilon B$, and the best
repaired iterate is feasible. All coefficients and caps lie on a common dyadic grid, so all iterates have polynomially bounded
denominators, and the method stores $O(m)$ numbers of $O(\log n)$ bits.

\paragraph{The rounding stage.}
The probabilities $P_{vh}$ are exact rationals. The coefficients $\sigma_e^{hk}$ and $s_e$
are rounded down to a common dyadic grid of mesh at most $\eta p$, which costs at most
$\eta p$ per edge and is absorbed in Lemma~\ref{lem:sma-survival}. The conditional
means in (R2) are computed with summands rounded up to mesh $\eta/(20N)$, so a
discard implies a true mean above $1+0.9\eta$, and the Chebyshev bound still applies.
The Shearer layers are sampled by Section~\ref{sec:sma-shearer} with truncation, the
tests by the same coins, and all elementary Bernoulli and categorical choices by
rejection sampling of dyadic approximations, with cumulative boundaries kept in
order so that exclusive choices remain exclusive. Polynomially many choices are
made, so the whole stage is within total variation $\varepsilon$ of the exact procedure,
and on any failed simulation the algorithm returns the empty matching. The stage
stores arrays of length $O(2601(n+|S|))$.

\paragraph{Resources.}
Each instance stores $O(nd_*)=O(n\log^2n)$ edges (Lemma~\ref{lem:sma-stream}). The
population has $K=C_Kd_*=O(\log^2n)$ matchings of at most $n/2$ edges each. The
packing, the rounding stage, the local search, and the estimation workspace use
$O(n+|S|)$ further words. All numbers have $O(\log n)$ bits. The number of steps,
samples, and queries is polynomial in every phase. This completes the proof of
Theorem~\ref{thm:sma-main}, and hence of Theorem~\ref{thm:stream-mono}.\qed

\subsection{Verification of the constants}\label{sec:sma-check}

The script \texttt{anc/sma\_verify.py} (6\,kB, Python standard library only)
recomputes all numerical constants of this section in exact rational arithmetic and
checks every numerical claim. It computes $y_0$, $\varrho$, $o$, and $q$; the rates
$\theta_h$ from the truncated series $V$; the gaps and bounds~\eqref{eq:sma-theta-order};
the table budgets of Lemma~\ref{lem:sma-tables}, using the integral comparison of the
proof together with the rational bound $2\cdot0.665^{101}/(101(1-0.665^2))<10^{-16}$ on the
series tail; the averages $\xi_j$ and the numbers $t_1$, $c$, and $a$; and the lower
bound $D_*>0.25564$ obtained by replacing $e^{-x}$ by its upper bound
$1-x+x^2/2-x^3/6+x^4/24$. It also checks $\beta-15\varepsilon>0.255389$, $1/3.916\le0.25538$, and the
success probability $9\cdot10^{-7}$ used for amplification. Running
\texttt{python3 -I sma\_verify.py} prints each check and ends with
\texttt{ALL CHECKS PASSED}; the computed values are $t_1=0.1941322\ldots$,
$c=0.2833402\ldots$, $a=0.1777925\ldots$, and $D_*\ge0.2556421\ldots$.

\section{A one-pass algorithm for nonnegative objectives}\label{sec:sn-alg}

This section proves Theorem~\ref{thm:stream-nonmono}. Throughout, $G=(V,E)$ is a
finite simple graph with $n\ge2$ vertices, and $f:2^E\to\mathbb R_{\ge0}$ is submodular.
We do not assume that $f$ is monotone or that $f(\varnothing)=0$. A matching may be
empty, and $\OPT=\max\{f(M):M\text{ is a matching of }G\}$. The adversary and the
value-oracle access are as in the introduction: the graph, the objective, and the edge
order are fixed before the algorithm draws random bits, every edge arrives once by its
two endpoints, and a query names a set of arrived edges, not necessarily a matching.
Real oracle replies are handled by comparisons only: the algorithm may compare
$a\,f(A)$ with $b\,f(B)$ for two freshly queried sets $A,B$ and nonnegative integers
$a,b$ of $O(\log n)$ bits, and it stores no real number between operations. When the
replies are rationals of $O(\log n)$ bits, ordinary word operations suffice.

\begin{theorem}\label{thm:sna-main}
There is a randomized one-pass algorithm that knows $n$ and, on every input as above,
returns a matching $M$ of arrived edges with
\[
 \Ex{f(M)}\ge 0.243239\,\OPT\ \ge\ \frac{\OPT}{4.112}.
\]
On every execution it uses $O(n\log n)$ words of $O(\log n)$ bits, counting query sets,
working storage, and the output, and it runs in polynomial time with polynomially many
value queries. For every fixed $c>0$, running $O_c(\log n)$ independent copies and
returning the best candidate gives an algorithm with the same time and query bounds,
$O_c(n\log^2 n)$ words, the same guarantee in expectation, and
$\Prb[f(M)\ge\OPT/4.112]\ge1-n^{-c}$.
\end{theorem}

The algorithm follows the primal--dual streaming framework: a stream of accepted edges with vertex prices in the style of
Levin and Wajc~\cite{LW}, a random sample of the accepted edges (the \emph{history})
that records how much value each accepted edge adds, and a postprocessing step that
builds one matching from two parts. The first part $T$ is chosen for the value it adds
to a history sample; the second part $A$ completes $T$ on free vertices using the
recorded weights. Three ingredients are new. First, the vertices left free by $T$ are
not all alike: a vertex can be blocked permanently, it can be \emph{ordinary}, or it
can carry one of fifteen \emph{classes}, and a class vertex is released for the
completion with a fixed probability. The packing that guides the completion has one
resource for each of these sixteen types, and the vertex prices are designed so that
a single price update pays for every pattern of free and loaded endpoints
(Section~\ref{sec:sna-packing}). Second, the first matching $T$ is compared with the
optimum through a \emph{field}, a linear functional that certifies a two-chain
inequality for the multilinear extension with observation vectors of two types
(Section~\ref{sec:sna-field}). Third, $T$ is rounded from two independent
Shearer-type matchings with priorities, and the labels that decide which vertices
remain available are allocated according to the conditional probability that a copy
is unblocked (Section~\ref{sec:sna-first}). The completion uses a greedy scan with
predicted vacancies, in the spirit of Ma, MacRury, and Nuti~\cite{smaMMN} and Blikstad,
Svensson, Vintan, and Wajc~\cite{dmaBSVW}, and its value is compared with the
history in arrival order (Sections~\ref{sec:sna-greedy}--\ref{sec:sna-hybrid}).

\paragraph{Roadmap.}
Section~\ref{sec:sna-prelim} fixes notation, records elementary facts about
nonnegative submodular functions, and states the properties of the Shearer law.
Section~\ref{sec:sna-stream} gives the streaming phase. Section~\ref{sec:sna-packing}
defines the typed packing and proves the price guarantee~\eqref{eq:sna-lin}, the only
place where the price tables enter. Section~\ref{sec:sna-history} relates the optimum
to the history and the prices. Section~\ref{sec:sna-field} proves the field lemma, and
Section~\ref{sec:sna-opt} uses it to choose the fractional action $u$ and the packing.
Sections~\ref{sec:sna-first}--\ref{sec:sna-hybrid} round the action: the first
matching and its labels, the greedy completion, the activation of class vertices, and
the comparison of the completed matching with the history.
Section~\ref{sec:sna-finish} collects the finite-precision arguments and proves
Theorem~\ref{thm:sna-main}. Section~\ref{sec:sna-check} describes the
numerical certificates.

\begin{algorithm}[!htbp]
\caption{One-pass algorithm for nonnegative submodular matching: main steps}
\label{alg:sna-overview}
\centering
\begin{minipage}{0.97\linewidth}
\textit{Input:} the edge stream, a value oracle for $f$, and $n$. All constants are
fixed in Section~\ref{sec:sna-prelim}.
\begin{pseudolines}
\codephase{During the stream (Section~\ref{sec:sna-stream})}
\codeline{0}{Maintain the empty set and the best singleton, and at most two instances,
each with an anchor value $\tau$ and weight unit $\omega$.}
\codeline{0}{In each instance, estimate the expected positive marginal $w$ of an
arriving edge on a $p$-sample of its accepted edges. Accept it if $w$ exceeds the sum
of its endpoint prices, and then raise the two price profiles by the rates of
Lemma~\ref{lem:sna-local}.}
\codephase{After the pass (Sections~\ref{sec:sna-opt}--\ref{sec:sna-hybrid})}
\codeline{0}{Run projected supergradient ascent over fractional matchings $u$ of the
accepted edges $S$. At each iterate solve the typed packing~\eqref{eq:sna-caps} and
estimate the payoff vector $\beta(g_*-P)$ of the field lemma. Keep one iterate chosen
uniformly at random.}
\codeline{0}{\label{line:sna-first}Draw two raw Shearer matchings from $u$, assign
priorities, labels (permanent or one of fifteen classes), and activation bits, and
keep the real winners whose estimated marginal is positive. This is the first
matching $T$.}
\codeline{0}{\label{line:sna-second}Give every vertex not blocked by $T$ a type
(ordinary or active class), turn the packing into potential coordinates on the
available vertices, discard overloaded vertices, and run the greedy scan with
predicted vacancies. Add its output $A$ to $T$ after repair.}
\codeline{0}{\textbf{return} $T\cup A$. For the high-probability variant repeat
lines~\ref{line:sna-first}--\ref{line:sna-second} in independent copies of the whole
algorithm and return the best candidate.}
\end{pseudolines}
\end{minipage}
\end{algorithm}

\subsection{Notation, constants, and tools}\label{sec:sna-prelim}

For a set function $k$ on a finite ground set, a set $A$, and an element $e$, write
$k(e\mid A)=k(A\cup\{e\})-k(A)$. Submodularity is equivalent to
$k(e\mid A)\ge k(e\mid B)$ whenever $A\subseteq B$ and $e\notin B$. The positive part
$[k(e\mid A)]_+$ is nonincreasing in $A$ even when $B$ may contain $e$, because then
$k(e\mid B)=0$. We write $[x]_+=\max(x,0)$ and $[x]_-=\max(-x,0)$, so
$x=[x]_+-[x]_-$. For a vector $x\in[0,1]^S$ let $R_x$ denote a random subset of $S$
containing each $e$ independently with probability $x_e$, and let
$F_k(x)=\Ex{k(R_x)}$ be the multilinear extension of $k$. For every set $T$, the
functions $A\mapsto k(A\cup T)$ and $A\mapsto\Ex{k(A\cup R_x)}$ are again submodular,
and they are nonnegative if $k$ is. The extension $F_k$ is multilinear, its partial
derivative $\partial_eF_k$ does not depend on $x_e$, and $\partial_eF_k$ is
nonincreasing in every other coordinate. Consequently $F_k$ is concave along every
nonnegative direction, and for $x\le y$ coordinatewise,
\begin{equation}\label{eq:sna-concave-dir}
 F_k(y)-F_k(x)\le\sum_e (y_e-x_e)\,\partial_eF_k(x).
\end{equation}

\paragraph{Constants.}
The following decimals are exact. The main parameters are
\[
 \alpha=.243245,\quad\beta=.243242,\quad \delta=.020749543,\quad
 \varepsilon=10^{-9},\quad o=.467,\quad q=.021,
\]
and the fifteen \emph{class capacities} are
\begin{align*}
 10^6(\theta_1,\ldots,\theta_{15})=(&51690,126880,195930,257748,314445,367541,416538,461866,\\
 &504744,544899,583578,620294,655203,689565,722800).
\end{align*}
Put $\theta_0=1$. The number $.218=1-o-15q$ is the \emph{permanent mass}. We also fix
a sufficiently small dyadic constant $p\in(0,\varepsilon]$; every condition imposed
on $p$ below is an upper bound by a positive absolute constant, independent of the
input. Write $N=(n+2)^2$ and $\Lambda=\lceil N/\varepsilon\rceil$. The
\emph{retention profile} is the nondecreasing piecewise-linear function
\begin{equation}\label{eq:sna-retention}
 \Upsilon(x)=\min(x,.218)+\sum_{h=1}^{15}(1-\theta_h)^2\,
 \bigl[\min\bigl(x-.218-(h-1)q,\,q\bigr)\bigr]_+\qquad(x\ge0).
\end{equation}
Its slope is one on the \emph{permanent interval} $[0,.218]$ and $(1-\theta_h)^2$ on
the $h$th \emph{class interval} $[.218+(h-1)q,.218+hq]$; the last class interval ends
at $.533$. The meaning of these intervals is explained in Section~\ref{sec:sna-first}:
a copy labeled with a class $h$ survives only if two independent coins of bias
$\theta_h$ both fail, which happens with probability $(1-\theta_h)^2$.

\paragraph{Two sign bounds.}
The following elementary facts control negative marginals.

\begin{lemma}\label{lem:sna-signs}
Let $k$ be nonnegative and submodular. For every set $A$,
\begin{equation}\label{eq:sna-signsum}
 \sum_{e\notin A}[k(e\mid A)]_-\le k(A),\qquad
 \sum_{e\in A}[k(e\mid A\setminus\{e\})]_+\le k(A).
\end{equation}
Moreover, let $e_1,e_2,\ldots$ be an ordering of a finite set $S$, write $S_{<e}$ for
the elements before $e$, and let $\pi\in[0,\bar q]^S$ with $\bar q<1$. Then
\begin{equation}\label{eq:sna-neg}
 \sum_{e}\pi_e\,\Ex{[k(e\mid R_\pi\cap S_{<e})]_-}\le\frac{\bar q}{1-\bar q}\,\Ex{k(R_\pi)},
 \qquad
 \sum_{e}\pi_e\,\Ex{[k(e\mid R_\pi\cap S_{<e})]_+}\le\frac{1}{1-\bar q}\,\Ex{k(R_\pi)}.
\end{equation}
\end{lemma}

\begin{proof}
For the first bound in~\eqref{eq:sna-signsum}, let $D$ be the set of $e\notin A$ with
$k(e\mid A)<0$. Adding the elements of $D$ one at a time and using submodularity gives
$0\le k(A\cup D)\le k(A)-\sum_{e\in D}[k(e\mid A)]_-$. For the second, let $D'$ be the
set of $e\in A$ with $k(e\mid A\setminus\{e\})>0$, remove its elements one at a time,
and use submodularity in the same way: $0\le k(A\setminus D')\le
k(A)-\sum_{e\in D'}k(e\mid A\setminus\{e\})$.

For~\eqref{eq:sna-neg}, the event $e\in R_\pi$ is independent of $R_\pi\cap S_{<e}$,
so each term of the first sum equals
$\frac{\pi_e}{1-\pi_e}\Ex{\1[e\notin R_\pi]\,[k(e\mid R_\pi\cap S_{<e})]_-}$. On the
event $e\notin R_\pi$, submodularity gives
$k(e\mid R_\pi\cap S_{<e})\ge k(e\mid R_\pi)$, so the negative part can only grow when
the prefix is replaced by $R_\pi$. The first bound in~\eqref{eq:sna-signsum} with
$A=R_\pi$ proves the first inequality. For the second, telescoping $k$ along the order
gives $\Ex{k(R_\pi)}=k(\varnothing)+\sum_e\pi_e\Ex{k(e\mid R_\pi\cap S_{<e})}$, and
$k(\varnothing)\ge0$.
\end{proof}

\begin{lemma}\label{lem:sna-ray}
Let $k$ be nonnegative and submodular, let $A$ be a fixed set, and let $R$ be a random
set whose elements are included independently with probabilities at most $\bar q$.
Then $\Ex{k(A\cup R)}\ge(1-\bar q)\,k(A)$.
\end{lemma}

\begin{proof}
Let $x$ be the vector of inclusion probabilities and $k'(D)=k(A\cup D)$, a
nonnegative submodular function. Since $x/\bar q\in[0,1]^S$, the function
$\phi(t)=F_{k'}(tx/\bar q)$ is defined on $[0,1]$, and its second derivative is a sum
of mixed second partial derivatives of a submodular multilinear extension (pure second
derivatives vanish), hence nonpositive. By concavity,
$\Ex{k(A\cup R)}=\phi(\bar q)\ge(1-\bar q)\phi(0)+\bar q\phi(1)\ge(1-\bar q)k(A)$.
\end{proof}

\paragraph{The Shearer law.}
The first matching is drawn from the matching distribution associated with Shearer's
lemma on the line graph~\cite{Shearer}, with the inclusion--exclusion formula of Guo,
Jerrum, and Liu~\cite{GJL2019}. We state the version with vertex-dependent bounds that
we need. Let $J$ be a finite simple graph and $\pi\in[0,1)^{E(J)}$. For a subgraph
$K$ of $J$ (always with the original values $\pi_e$) put
\[
 Z_K=\sum_{A\text{ a matching of }K}(-1)^{|A|}\prod_{e\in A}\pi_e,
 \qquad R_K(v)=\frac{Z_K}{Z_{K-v}} .
\]
Deleting $v$ and expanding over the edge of $A$ at $v$ gives the recurrence
\begin{equation}\label{eq:sna-ratio}
 R_K(v)=1-\sum_{j:\,vj\in E(K)}\frac{\pi_{vj}}{R_{K-v}(j)} .
\end{equation}

\begin{lemma}\label{lem:sna-shearer}
Suppose there are numbers $B_v\in(0,1]$ for the vertices and $t_e\ge0$ for the edges,
and nonnegative \emph{oriented charges} $b_{vj}$ for every edge $vj$ and each of its
endpoints, such that
\begin{equation}\label{eq:sna-charges}
 \frac{\pi_{vj}}{B_j+t_{vj}}\le b_{vj},\qquad t_{vj}\le b_{vj},\qquad
 \sum_{j:\,vj\in E(J)}b_{vj}\le1-B_v .
\end{equation}
Then $Z_K>0$ for every subgraph $K$, and
\[
 R_K(v)\ \ge\ 1-\sum_{j:\,vj\in E(K)}b_{vj}\ \ge\ B_v ;
\]
in particular $R_K(v)\ge B_v+t_e$ when an edge $e$ of $J$ at $v$ is missing from $K$.
The numbers $\mu(A)=Z_{J-V(A)}\prod_{e\in A}\pi_e$, over matchings $A$ of $J$, form a
probability distribution, the \emph{Shearer law} $\mathcal S(J,\pi)$, with the
following properties.
\begin{enumerate}[label=\textup{(S\arabic*)},leftmargin=3em]
\item\label{it:sna-S-moments} For every set $D$ of edges,
$\Prb[D\subseteq A]=\prod_{e\in D}\pi_e$ if $D$ is a matching and $0$ otherwise.
\item\label{it:sna-S-cond} Restrictions to vertex-disjoint edge sets are independent.
Conditioning on $D\subseteq A$ for a matching $D$ gives the law
$\mathcal S(J-V(D),\pi)$ on the remaining edges. Independently thinning each edge $e$
of $A$ with retention probability $d_e$ gives $\mathcal S(J,\pi d)$.
\item\label{it:sna-S-vac} Let $D$ be a matching of $J$ and $K$ a subgraph of
$J-V(D)$. Conditional on $D\subseteq A$ and $A\cap E(K)=\varnothing$, an edge $vj$ of
$J-V(D)$ outside $K$ belongs to $A$ with probability $\pi_{vj}Z_{K-v-j}/Z_K$.
Conditional on the restriction $D'$ of $A$ to the edges that meet neither $i$ nor $j$,
the probability that $A$ has no edge at $i$ or $j$ equals $Z_K/Z_{K-i-j}$ for
$K=J-V(D')$.
\item\label{it:sna-S-sub} For every submodular $k$ on $E(J)$,
$\Ex{k(A)}\ge F_k(\pi)$.
\end{enumerate}
\end{lemma}

\begin{proof}
The lower bound on $R_K(v)$ follows from~\eqref{eq:sna-ratio} by induction on the
number of vertices of $K$. If $vj\in E(K)$, the edge $vj$ is missing from $K-v$, so the
inductive bound at $j$ gives
$R_{K-v}(j)\ge1-\sum_{l\ne v}b_{jl}\ge B_j+b_{jv}\ge B_j+t_{vj}$, whence
$\pi_{vj}/R_{K-v}(j)\le b_{vj}$ by~\eqref{eq:sna-charges}. Summing gives the claim,
and $Z_K=R_K(v)Z_{K-v}>0$ follows by induction. The bound with a missing edge is the
same computation with $b_e\ge t_e$ removed from the sum.

The weights $\mu(A)$ are nonnegative. Expanding $Z_{J-V(A)}$ and collecting terms by
the union $U=A\cup A'$ of two vertex-disjoint matchings, a nonempty matching $U$
contributes $\prod_{e\in U}\pi_e\sum_{A\subseteq U}(-1)^{|U\setminus A|}=0$; hence
$\sum_A\mu(A)=Z_\varnothing=1$. The same expansion restricted to $A\supseteq D$ gives
\ref{it:sna-S-moments}. Joint inclusion probabilities determine a distribution on
subsets of a finite set by inclusion--exclusion. The joint moments of the restrictions
to vertex-disjoint sets factor, which gives independence; the joint moments
conditional on $D\subseteq A$ are those of $\mathcal S(J-V(D),\pi)$; and independent
thinning multiplies every joint moment by the product of the retention probabilities.
This proves~\ref{it:sna-S-cond}. For~\ref{it:sna-S-vac}, condition first on $D\subseteq A$, which leaves
$\mathcal S(J-V(D),\pi)$. In this law $\Prb[A\cap E(K)=\varnothing]=Z_K$ for every
subgraph $K$, because the alternating sum over subsets of $E(K)$ of their joint
moments is exactly $Z_K$. Conditional on $vj\in A$ the law is
$\mathcal S(J-V(D)-v-j,\pi)$, so the probability that $vj$ is present and the edges of
$K$ are absent is $\pi_{vj}Z_{K-v-j}$; dividing by $Z_K$ gives the first claim. For
the second, the restriction equals $D'$ exactly when $D'\subseteq A$ and the edges of
$K-i-j$ are absent; given $D'\subseteq A$ this has probability $Z_{K-i-j}$, while
adding the absence of all edges at $i$ and $j$ gives probability $Z_K$.

For~\ref{it:sna-S-sub}, order the edges and replace the independent coordinates of
$R_\pi$ one at a time by the coordinates of $A$. At edge $e$, with the already
replaced prefix $P$ drawn from $A$ and the independent suffix $Q$ drawn from $R_\pi$,
the expected change is
$\pi_e\bigl(\Ex{k(e\mid P\cup Q)\mid e\in A}-\Ex{k(e\mid P\cup Q)}\bigr)$. Conditional
on $e\in A$, the prefix has the law of the unconditional prefix with the edges meeting
$e$ deleted, by~\ref{it:sna-S-cond}; couple the two prefixes so that the conditional
one is a subset of the unconditional one and keep $Q$. Diminishing returns makes the
change nonnegative. Telescoping proves the claim. No monotonicity or normalization of
$k$ is used.
\end{proof}

\begin{remark}\label{rem:sna-shearer-sampler}
Under the hypotheses of Lemma~\ref{lem:sna-shearer} with $\pi_e\le(B_{\min}+t_e)^2$
for every edge, where $B_{\min}\le\min_vB_v$ and $B_{\min}\ge.6$, the law $\mathcal S(J,\pi)$ can be
sampled exactly as follows. Scan the edges in a fixed order. Keep the accepted matching
$D$ and the graph $K$ of rejected edges whose endpoints are both uncovered by $D$. At
an edge $vj$ with both endpoints uncovered, put $c_{vj}=B_{\min}+t_{vj}$ and accept
it if three independent coins with biases
\[
 \frac{\pi_{vj}}{c_{vj}^2},\qquad \frac{c_{vj}}{R_K(v)},\qquad \frac{c_{vj}}{R_{K-v}(j)}
\]
all succeed; otherwise add $vj$ to $K$. By~\ref{it:sna-S-vac} and the identity
$Z_{K-v-j}/Z_K=1/(R_K(v)R_{K-v}(j))$, the acceptance probability equals the conditional
probability of $vj\in A$ given the history, so the output has law $\mathcal S(J,\pi)$.
The coins are valid because $vj$ is not in $K$, so $R_K(v)\ge B_v+t_{vj}\ge c_{vj}$
and likewise at $j$. A coin of bias $c'/R_K(v)$, with $c'\le B_v+t$ when an edge with
parameter $t$ at $v$ is absent from $K$, is generated recursively without computing
$Z$: with probability $c'$ return one; otherwise, for each edge $vl\in K$, with
probability $\pi_{vl}/(B_l+t_{vl})$ call the coin of bias $(B_l+t_{vl})/R_{K-v}(l)$,
return zero if it fails and restart independently if it succeeds; with the leftover
probability return zero. These probabilities sum to at most one by~\eqref{eq:sna-charges},
because the edge with parameter $t$ is absent and therefore
$\sum_{vl\in K}b_{vl}\le1-B_v-t$; by~\eqref{eq:sna-ratio} the success probability $\varsigma$ satisfies
$\varsigma=c'+\varsigma\sum_l\pi_{vl}/R_{K-v}(l)=c'+\varsigma(1-R_K(v))$, that is,
$\varsigma=c'/R_K(v)$. The work of one top-level coin is dominated by a stack process
that pops a task with probability at least $.6$ and pushes one with the remaining
probability; surviving $2k$ trials requires at most $k$ pops, which has probability
exponentially small in $k$ by Hoeffding's inequality. Truncating every top-level call
after $C\log(n+2)$ trials, for a sufficiently large constant $C$, and returning the empty
matching on truncation changes the output law by an inverse polynomial in total
variation. Elementary rational coins are generated to inverse-polynomial accuracy by
rounding interval endpoints on a dyadic grid; in a choice among neighbors, each mass is
rounded down individually and the remainder is assigned to failure. The recursion depth
never exceeds the number of vertices, and flags for deleted vertices and rejected
edges suffice, so the sampler uses linear space and polynomial time.
\end{remark}

\subsection{The streaming phase}\label{sec:sna-stream}

\paragraph{Vertex types and the cut functional.}
The prices are designed for a packing in which every vertex offers sixteen resources:
resource $0$ is \emph{ordinary} and resources $1,\ldots,15$ are the \emph{classes}.
For a load $i\in[0,1]$ (the fractional degree that the first matching will use at the
vertex) put
\[
 c_0(i)=1-i+oi,\qquad c_h(i)=qi\quad(1\le h\le15),\qquad K_{hk}(i,l)=c_h(i)c_k(l).
\]
Thus $c_0(i)+\sum_{h\ge1}c_h(i)=1-.218\,i$. The interpretation, made precise in
Section~\ref{sec:sna-activation}, is that a vertex of load $i$ is ordinary with
probability $c_0(i)$, carries class $h$ with probability $c_h(i)$, and a class-$h$
vertex is released for the completion with probability $\theta_h$. Put
\[
 r=1-\delta,\qquad c=\delta(1-o)=.011059506419,\qquad d=.010948912 .
\]

A \emph{level} is a multiple of $\Delta=1/12500$ in $[0,2]$. A \emph{table} assigns
to each load $i\in\{0,1\}$, resource $h\in\{0,\ldots,15\}$, and level $A$ a number
$H_{ih}(A)\ge0$, with $H_{ih}(2)=0$. For fractional loads put
$H_{ih}=(1-i)H_{0h}+iH_{1h}$. Given loads $i,l\in[0,1]$ of two endpoints $v,j$ of an
edge, levels $A,A'$ at $v$ and $j$, and nonnegative \emph{rates} $X,Y$, consider the
$16\times16$ array whose rows are the resources of $v$ and whose columns are the
resources of $j$, both listed in the order $1,2,\ldots,15,0$. A \emph{cut} pays for a
prefix of the rows and a prefix of the columns (each possibly empty or complete). Its
cost is
\[
 \begin{aligned}
 &\sum_{\text{paid }h}H_{ih}(A)X+\sum_{\text{paid }k}H_{lk}(A')Y
 +\sum_{\substack{\text{unpaid}\\ h,k}}\bigl(K_{hk}(i,l)-\delta\1[h=k=0]\bigr)\\
 &\quad-c(1-i)l\,\1[\text{row }0\text{ paid}]-ci(1-l)\,\1[\text{column }0\text{ paid}]
 -d\,il\,\1[\text{row or column }0\text{ paid}],
 \end{aligned}
\]
where a cell $(h,k)$ is unpaid if neither its row nor its column is paid. The last
three terms are \emph{debits}; they are nonzero only when one of the ordinary resources
is paid and at least one endpoint is loaded. Let
\[
 L_{il}(A,A';X,Y)=\min_{\text{cuts}}\ \text{cost}\ -\ \bigl((1-i)X+(1-l)Y\bigr).
\]
As a minimum of affine functions, $L_{il}$ is concave in $(X,Y)$. For a fixed cut the
cost is bilinear in $(i,l)$, because $H_{ih}$, $c_h(i)$, and the debits are; hence
\begin{equation}\label{eq:sna-bilinear}
 L_{il}\ \ge\ (1-i)(1-l)L_{00}+(1-i)l\,L_{01}+i(1-l)L_{10}+il\,L_{11}
\end{equation}
for all $i,l\in[0,1]$, with the same levels and rates on both sides.

The functional has the following meaning, proved in Section~\ref{sec:sna-packing}.
The row and column prices are the rates at which the stream raises the dual credit of
the sixteen resources; an unpaid cell is a part of the edge weight that the dual
solution leaves uncovered at both ends; and the subtracted terms $(1-i)X+(1-l)Y$ are
the price increases that must be reserved for the free fractions $1-i$ and $1-l$ of
the two endpoints, because the prices of free vertices pay for rejected optimum edges.

\paragraph{The price tables.}
For $s\ge0$ write $J_s(A,A')=\alpha+s(1-A-A')$ and put $D_*=1+\alpha/.332550728$.

\begin{lemma}\label{lem:sna-tables}
There are rational tables $H$ with $0\le H_{ih}\le20$, $H_{0h}=0$ for $h\ge1$, and
\begin{equation}\label{eq:sna-budgets}
 \beta\Delta\sum_{A}H_{00}(A)\le r,\qquad
 \beta\Delta\sum_{A}H_{10}(A)\le.4395,\qquad
 \beta\Delta\sum_{A}H_{1h}(A)\le\theta_hq\quad(1\le h\le15),
\end{equation}
and two \emph{rate rules}, \emph{low} and \emph{high}, each assigning to every
unordered pair of levels $\{A,A'\}$ rational rates $X$ at the vertex of level $A$ and
$Y$ at the vertex of level $A'$, with $0\le X,Y<.88$, rates zero whenever
$A+A'>D_*$, such that with $t=17/40$ the following hold at every pair of levels:
\begin{enumerate}[label=\textup{(\roman*)},leftmargin=2.5em]
\item both rules satisfy $L_{11}\ge J_{.347523}$, $tL_{00}+(1-t)L_{01}\ge J_{.341699}$,
and $tL_{00}+(1-t)L_{10}\ge J_{.341699}$;
\item the low rule satisfies $L_{01}\ge J_{.347809}$ and $L_{10}\ge J_{.347809}$;
\item the high rule satisfies $L_{00}\ge J_{.374}$.
\end{enumerate}
\end{lemma}

\begin{proof}
The tables are built from four functions of the level: a positive rate profile $P(A)$,
an extra payment $G(A)\ge0$, and cumulative payments $0=E_0\le E_1\le\cdots\le E_{15}$.
All are piecewise-linear interpolations of the rational knots in the file
\texttt{sna\_prices\_data.h}, with the small adjustments written in
\texttt{sna\_prices.cpp}; they are used for $A\le D_*$, and all tables vanish above
$D_*$. Put $E_{16}=r+G-P$ and
\[
 H_{00}=\frac rP,\qquad H_{1h}=\frac{E_h-E_{h-1}}P\ (1\le h\le15),\qquad
 H_{10}=\frac{E_{16}-E_{15}}P .
\]
Thus a free endpoint pays $r$ per unit of $X/P$ for its only resource, and a loaded
endpoint that pays the prefix of its first $h$ resources pays $E_h$ per unit of $X/P$.
The program checks $.1<P<.876$ and $0\le E_h-E_{h-1}<2$, so $0\le H<20$, and it checks
the budgets~\eqref{eq:sna-budgets} by rounding every quotient up. Note that
$.4395<o-(\delta-d)/o-.0065$.

Each rule uses rates $X=P(A)/V$ and $Y=P(A')/V$ with a common rational $V\in[1,2000]$
chosen for the pair and the rule. Multiplying by $V$, every inequality becomes linear
in $V$. Write $K[h]=o+(15-h)q$ for $0\le h\le15$ and $K[16]=0$; this is the class and
ordinary mass of a loaded vertex that remains unpaid after the prefix of length $h$
has been paid. The cut minima are explicit:
\begin{itemize}
\item With two free endpoints, a cut either leaves the ordinary cell unpaid at cost
$r$, or pays at least one side at cost at least $r/V\le r$. Thus $VL_{00}=r-P(A)-P(A')$.
\item With $v$ loaded and $j$ free, either $j$ pays its ordinary resource, giving
$VL_{10}\ge r-cV-P(A')$, or $j$ pays nothing and $v$ pays a prefix of length
$h\in\{0,\ldots,16\}$, giving $E_h(A)+V(K[h]-\delta\1[h<16])-P(A')$. The minimum over
these $18$ expressions is $VL_{10}$; the case of $L_{01}$ is symmetric.
\item With two loaded endpoints and prefixes of lengths $h,k$, the value is
$E_h(A)+E_k(A')+V\bigl(K[h]K[k]-\delta\1[h,k<16]-d\,\1[\max(h,k)=16]\bigr)$, and
$VL_{11}$ is the minimum over $h,k\in\{0,\ldots,16\}$.
\end{itemize}
For every pair of levels with $A+A'\le D_*$ and each rule, the program intersects the
intervals of $V\in[1,2000]$ allowed by all inequalities of the rule, using exact
integer arithmetic with products of unpaid coefficients rounded down and the debit $c$
rounded up, and it verifies that the intersection is nonempty; the rule takes its left
endpoint. For a split inequality $tL_{00}+(1-t)M\ge J_{.341699}$, each of the
expressions $M\ge x+y/V$ above gives the linear condition
$(40J_{.341699}-23x)V\le23y+17\bigl(r-P(A)-P(A')\bigr)$, since $t=17/40$.

If $A+A'>D_*$, both rules use zero rates. Then $L_{00}\ge0$, $L_{01},L_{10}\ge-c$, and
$L_{11}\ge-d$, because a cut paying every row and column has cost at least the debit.
On the other hand $J_{.374}<0$, $J_{.347809}\le-c$, $J_{.347523}\le-d$, and
$J_{.341699}\le-\tfrac{23}{40}c$ there, by monotonicity in $A+A'$ and substitution at
$A+A'=D_*$. This proves the lemma; the verification is described in
Section~\ref{sec:sna-check}.
\end{proof}

The two rules play different roles. The high rule raises prices fast enough to pay
for two free endpoints at slope $.374$, while the low rule protects the tests with one
loaded endpoint. Neither rule alone satisfies all four tests at slope zero, but a
mixture does, because each rule fails only on distributions of tests that the other
rule handles.

\begin{lemma}\label{lem:sna-local}
Let $\phi_v,\phi_j$ be the integrals of two nonincreasing level profiles
$A_v,A_j:[0,\infty)\to\{0,\Delta,\ldots,2\}$, and let $w>\phi_v+\phi_j$. For
$z\in[0,w)$ let $(X^{\rm lo}(z),Y^{\rm lo}(z))$ and $(X^{\rm hi}(z),Y^{\rm hi}(z))$ be
the rates of the two rules at the levels $A_v(z)$ and $A_j(w-z)$. There is a rational
$\lambda\in[0,1]$ such that the rates $X=\lambda X^{\rm lo}+(1-\lambda)X^{\rm hi}$
and $Y=\lambda Y^{\rm lo}+(1-\lambda)Y^{\rm hi}$ satisfy
\begin{equation}\label{eq:sna-local}
 \int_0^wL_{il}\bigl(A_v(z),A_j(w-z);X(z),Y(z)\bigr)\,dz\ \ge\ \alpha w
 \qquad\text{for all }i,l\in[0,1].
\end{equation}
\end{lemma}

\begin{proof}
For a slope $s\ge0$,
$\int_0^wJ_s(A_v(z),A_j(w-z))\,dz=\alpha w+s\bigl(w-\int_0^wA_v-\int_0^wA_j\bigr)
\ge\alpha w+s(w-\phi_v-\phi_j)\ge\alpha w$. Write $I^{\rm lo}_{il}$ and
$I^{\rm hi}_{il}$ for the integrals in~\eqref{eq:sna-local} under the pure rules, for
the four binary pairs. Consider the zero-sum game in which we choose a rule and an
adversary chooses one of the four binary tests. Against any mixed strategy $\pi$ of the
adversary some rule earns at least $\alpha w$. Indeed, by Lemma~\ref{lem:sna-tables}
both rules earn at least $\alpha w$ on the test $11$, so assume $\pi_{11}<1$ and
normalize the rest. If the normalized weight of $00$ is at most $t$, write $\pi$ as a
mixture of the pure tests $01$, $10$ and of the splits that put weight $t$ on $00$
and $1-t$ on $01$ or $10$; the low rule earns at least $\alpha w$ on each. Otherwise
write it as a mixture of the pure test $00$ and of splits, and use the high rule. By
the minimax theorem for this finite game there is a mixture $\lambda$ of the two rules
with $\lambda I^{\rm lo}_{il}+(1-\lambda)I^{\rm hi}_{il}\ge\alpha w$ for all four
binary pairs; it can be found by intersecting four linear inequalities in $\lambda$,
whose coefficients are rationals of polynomial size because the profiles take
constantly many values on $[0,w)$. Mixing rates instead of payoffs can only help,
since $L_{il}$ is concave in the rates. Finally~\eqref{eq:sna-bilinear} extends the
inequality from the four binary pairs to all $i,l\in[0,1]$.
\end{proof}

\paragraph{Profiles and updates.}
Every vertex $v$ carries a \emph{profile}, a nonincreasing function
$A_v:[0,\infty)\to\{0,\Delta,2\Delta,\ldots,2\}$ that is initially zero; its
\emph{price} is $\phi_v=\int_0^\infty A_v$. Within an instance with weight unit
$\omega$ (defined below), every superlevel set $\{z:A_v(z)\ge k\Delta\}$ is an interval
$[0,\ell_k)$ with $\ell_k$ a multiple of $\omega$, so a profile is stored as $2/\Delta$
integers. An arriving edge $vj$ with grid weight $w>0$ is \emph{accepted} exactly when
$w>\phi_v+\phi_j$. Upon acceptance, split $[0,w)$ into the maximal intervals on which
$A_v(z)$ and $A_j(w-z)$ are both constant, and compute $\lambda$ and the rates of
Lemma~\ref{lem:sna-local}. On each such interval $I$, raise the profile of $v$ by one
level on a subinterval of $I$ of length $(pX/(\beta\Delta))|I|$, and raise the profile
of $j$ by one level on a subinterval of the reflected interval $w-I$ of length
$(pY/(\beta\Delta))|I|$; this is possible because $X,Y<1$ and $p<\beta\Delta$. Then sort
each profile into nonincreasing order and round every superlevel length up to a
multiple of $\omega$.

The \emph{unrounded increment} of $\phi_v$ caused by this acceptance is
$\psi_v=(p/\beta)\int_0^wX(z)\,dz$, and that of $\phi_j$ is
$\psi_j=(p/\beta)\int_0^wY(z)\,dz$. Sorting does not change the integral, and rounding
increases it by at most $\Delta\omega$ per level, hence by at most $2\omega$ in total.
Rounding preserves the nesting of superlevel sets, and all superlevel lengths stay at
most the largest weight processed so far, which is a multiple of $\omega$. Since
$H_{00}\le20$, the cut that pays the ordinary resource of $v$ alone shows
$L_{00}\le20X$ pointwise, so~\eqref{eq:sna-local} with $i=l=0$ gives
$\int_0^wX\ge\alpha w/20$, and likewise for $Y$. Therefore
\begin{equation}\label{eq:sna-growth}
 \psi_v,\ \psi_j\ \ge\ \varrho\,w,\qquad \varrho=\frac{p\alpha}{20\beta},
\end{equation}
and since $w>\phi_v$, each positive price grows by a factor at least $1+\varrho$ at every
acceptance of an edge at that vertex.

\paragraph{Instances and anchors.}
Let $f_0=f(\varnothing)$. The algorithm keeps the running maximum $\bar f$ of $f_0$ and
of the singleton values $f(\{e\})$ of the edges seen so far, together with the edge (or
the empty set) attaining it, which can be queried again when needed. By submodularity,
every set $A$ of arrived edges has
$f(A)\le f_0+\sum_{e\in A}f(e\mid\varnothing)\le(N+1)\bar f$. If $\bar f=0$ at the end
of the stream, every matching has value zero and the algorithm returns the empty
matching.

An \emph{instance} is a run of the streaming rule with an \emph{anchor} $\tau>0$ and
weight unit $\omega=\varepsilon\tau/(100N)$. The first instance is opened at the first
moment at which $\bar f>0$ (possibly before the first arrival, if $f_0>0$), with anchor
equal to the current $\bar f$. Whenever $\bar f$ reaches at least $\Lambda$ times the
newest anchor, a new instance is opened with anchor equal to the current $\bar f$. At
each opening all older instances are discarded except the immediately preceding one,
which is kept only if the ratio of the new anchor to its anchor is at most
$\Lambda^2$. These operations precede the processing of the edge that triggers them.
Every arrival is processed in every instance currently kept. At the end of the stream
the algorithm uses the older of the two kept instances if there are two, and otherwise
the unique one.

While an instance is kept, $\bar f$ lies between its anchor and $\Lambda^3$ times its
anchor. In the instance used at the end, every edge that arrived before its opening has
singleton value at most $\bar f/\Lambda$, where $\bar f$ now denotes the final maximum.
Indeed, if two instances are kept, the older anchor is at most $\bar f/\Lambda$; if one
is kept, it is either the first instance (and all earlier singletons have value zero)
or its predecessor was discarded because the anchors differ by a factor larger than
$\Lambda^2$, and just before the opening the maximum was below $\Lambda$ times the
predecessor's anchor, hence below $\bar f/\Lambda$.

\paragraph{Weights.}
In an instance, let $S$ be the accepted edges in arrival order and, for an arriving edge
$e$, let $S_{<e}$ be those accepted before it. The \emph{arrival mean} of $e$ is
\[
 m^{\rm arr}_e=\Ex{[f(e\mid R_p(S_{<e}))]_+},
\]
where $R_p(S_{<e})$ contains each edge of $S_{<e}$ independently with probability $p$.
The algorithm computes a grid weight $w_e\in\omega\mathbb Z_{\ge0}$ with
$m^{\rm arr}_e-5\omega\le w_e\le m^{\rm arr}_e$, simultaneously for all arrivals with
probability at least $1-\varepsilon$; we call this the \emph{accurate} event. To this
end it averages the positive parts of polynomially many independent samples
$f(Q\cup\{e\})-f(Q)$ with $Q\sim R_p(S_{<e})$. Each queried value is located on the
grid $\omega\mathbb Z$ by binary search (rounded down for $f(Q)$ and up for
$f(Q\cup\{e\})$); this needs only comparisons of a fresh reply with a short rational
multiple of the anchor's reply, since $\omega$ is such a multiple. All values are at
most $(N+1)\Lambda^3\tau$, and every positive part lies in $[0,\Lambda^3\tau]$, so by
Hoeffding's inequality polynomially many samples give an empirical mean within $\omega$
of the truth with failure probability at most $\varepsilon/(2N)$ per estimate. The
algorithm subtracts $\omega$ from the empirical mean, rounds down to the grid, and clips
at zero. Even on failure, $0\le w_e\le\Lambda^3\tau$. The positive-part form of the
estimate follows the weighted streaming approach of Paz and
Schwartzman~\cite{pazschwartzman} and Ghaffari and Wajc~\cite{GW}.

\paragraph{Space.}
Within an instance no edge is ever evicted. By~\eqref{eq:sna-growth}, the first
acceptance at a vertex creates a price at least $\varrho\omega$, and each later one
multiplies it by at least $1+\varrho$. Prices never exceed $2\Lambda^3\tau$, since all
levels are at most $2$ and all superlevel lengths are at most the largest weight.
Hence every vertex is an endpoint of at most
$1+\log_{1+\varrho}(2\Lambda^3\tau/(\varrho\omega))=O(\log n)$ accepted edges, and
$|S|=O(n\log n)$. Weights, profile lengths, and prices are integers of polynomial size
in units of $\omega$, and the tables and rules are constants. Together with the
sampling counters and one query set this is $O(n\log n)$ words per instance, and at
most two instances are kept. Processing one arrival takes polynomial time and
polynomially many queries.

\subsection{The typed packing and the price guarantee}\label{sec:sna-packing}

Fix the instance used at the end, its accepted edges $S$, their weights $w_e$, and the
final prices $\phi_v$. Put $\mathcal W=p\sum_{e\in S}w_e$. An \emph{action} is a
vector $u\in\mathbb R_{\ge0}^S$ whose \emph{loads} $i_v=\sum_{e\ni v}u_e$ are at most
one; it describes the fractional degree that the first matching will use. Put
\[
 \Psi(u)=\sum_v(1-i_v)\,\phi_v .
\]
Orient every edge $e=vj$ arbitrarily. A \emph{typed packing} for $u$ consists of a
\emph{history rate} $\sigma_e\in[0,p]$ and $256$ masses $x_e^{hk}\ge0$, $h,k\in\{0,\ldots,15\}$,
for every $e\in S$, where $h$ is a resource of $v$ and $k$ a resource of $j$, such that
\begin{equation}\label{eq:sna-caps}
 x_e^{hk}\le\sigma_eK_{hk}(i_v,i_j),\qquad
 \sum_{e\ni v}\ \sum_{k}x_e^{hk}\le b_{vh}=\theta_hc_h(i_v)\quad\text{for every vertex }v
 \text{ and resource }h,
\end{equation}
where in the second sum $h$ always refers to the resource of $v$. Write
$x_e=\sum_{h,k}x_e^{hk}$. Since $\sum_hc_h(i)=1-.218\,i\le1$, we have
$x_e\le\sigma_e\le p$. The capacity $b_{vh}$ will be the probability that $v$ is
available for the completion with type $h$, and $x_e^{hk}/\sigma_e$ is bounded by the
probability that the endpoints carry the types $h$ and $k$ before activation.

\begin{lemma}\label{lem:sna-lin}
On every execution and for every action $u$,
\begin{equation}\label{eq:sna-lin}
 \max_{\text{typed packings}}\ \sum_{e\in S}w_e(x_e-\delta\sigma_e)
 \ \ge\ \alpha\mathcal W+\beta\Psi(u)-\varepsilon\bar f .
\end{equation}
\end{lemma}

\begin{proof}
\emph{Duality.} Attach multipliers $\mu_{vh}\ge0$ to the resource constraints. For
fixed $\mu$ the edges decouple: an edge fills each cell $(h,k)$ with positive surplus
$w_e-\mu_{vh}-\mu_{jk}$ up to its cap and then chooses $\sigma_e\in\{0,p\}$. By linear
programming duality (the program is feasible and bounded), the left side
of~\eqref{eq:sna-lin} equals the minimum over $\mu\ge0$ of
\begin{equation}\label{eq:sna-dual}
 \sum_{v,h}b_{vh}\mu_{vh}+p\sum_{e=vj}\Bigl[\sum_{h,k}K_{hk}(i_v,i_j)
 [w_e-\mu_{vh}-\mu_{jk}]_+-\delta w_e\Bigr]_+ .
\end{equation}
Fix a minimizer $\mu$ and a primal optimum.

\emph{Ordering of the multipliers.} We claim that
$\mu_{v1}\ge\mu_{v2}\ge\cdots\ge\mu_{v,15}\ge\mu_{v0}$ at every vertex. If $i_v=0$,
then $b_{vh}=0$ and $K_{hk}=0$ for $h\ge1$, so these multipliers do not affect the
objective and we set them equal to $\mu_{v0}$. Otherwise suppose $\theta_a<\theta_b$
but $\mu_{va}<\mu_{vb}$. Then resource $b$ is tight. Complementary slackness shows that
every cell $(b,k)$ of an edge with $x_e^{bk}>0$ has nonnegative surplus, so the cell
$(a,k)$ of the same edge has strictly positive surplus and is filled to its cap
$\sigma_eK_{ak}$. Thus $x_e^{ak}/c_a(i_v)\ge x_e^{bk}/c_b(i_v)$ for every such cell.
Summing over the edges at $v$, the normalized usage of $a$ is at least that of $b$,
namely $\theta_b$, which exceeds the normalized capacity $\theta_a$ of $a$. This
contradiction proves the claim, since $\theta_1<\cdots<\theta_{15}<\theta_0$.

\emph{A single discount.} Put $a_i=c_0(i)$ and define $s_i$ by
\[
 a_is_i=a_i-\delta(1-i)-(\delta-d)\,i/o .
\]
Then $s_0=r$, $s_1=1-(\delta-d)/o^2>.955$, and $s_i\ge s_1$ for $i\in[0,1]$ because
$1-s_i$ is a ratio of two affine functions of $i$. Set $\lambda_{v0}=\mu_{v0}/s_{i_v}$
and $\lambda_{vh}=\max(\mu_{vh},\lambda_{v0})$ for $h\ge1$. Then $\lambda\ge\mu$, the
order $\lambda_{v1}\ge\cdots\ge\lambda_{v,15}\ge\lambda_{v0}$ persists, and
$\lambda_{vh}-\mu_{vh}\le(1-s_{i_v})\lambda_{v0}$ for $h\ge1$. Fix an edge $e=vj$
with weight $w$ and loads $i=i_v$, $l=i_j$, and write $x=\lambda_{v0}$, $y=\lambda_{j0}$.
We claim that the bracket in~\eqref{eq:sna-dual} is at least
\begin{equation}\label{eq:sna-edge-term}
 \sum_{h,k}\bigl(K_{hk}-\delta\1[h=k=0]\bigr)[w-\lambda_{vh}-\lambda_{jk}]_+
 -c(1-i)l\min(w,x)-ci(1-l)\min(w,y)-d\,il\min(w,x+y).
\end{equation}
If $x+y\ge w$, every positive part in~\eqref{eq:sna-edge-term} vanishes by the
ordering, and the expression is nonpositive. Otherwise replace $\mu$ by $\lambda$ in
all cells except $(0,0)$, which can only decrease them, and write the cell $(0,0)$ term
minus $\delta w$ as
\[
 K_{00}(w-s_ix-s_ly)-\delta w=(K_{00}-\delta)(w-x-y)
 -x\bigl(K_{00}s_i-K_{00}+\delta\bigr)-y\bigl(K_{00}s_l-K_{00}+\delta\bigr).
\]
With $K_{00}=a_ia_l$, the coefficient of $-x$ equals
$\delta-a_l\bigl(\delta(1-i)+(\delta-d)i/o\bigr)$. It is bilinear in $(i,l)$ and takes
the values $0$, $c$, $\delta-(\delta-d)/o<0$, and $d$ at $(i,l)=(0,0),(0,1),(1,0),(1,1)$,
so it is at most $c(1-i)l+d\,il$ on the unit square. The coefficient of $-y$ is bounded
symmetrically by $ci(1-l)+d\,il$, and~\eqref{eq:sna-edge-term} follows.

\emph{Credits.} For a vertex $v$ of load $i$ and a resource $h$ define the
\emph{credit}
\[
 \mathcal C_{vh}=\int_0^{\lambda_{vh}}\Phi_{ih}(A_v(z))\,dz,\qquad
 \Phi_{ih}(A)=\beta\Delta\sum_{\text{levels }A'<A}H_{ih}(A'),
\]
where $A_v$ is the final profile. By~\eqref{eq:sna-budgets} and linearity in $i$,
$\Phi_{i0}\le(1-i)r+.4395\,i\le a_is_i-.0065\,i$ and $\Phi_{ih}\le\theta_hqi=b_{vh}$
for $h\ge1$. Therefore
\[
 \sum_h\mathcal C_{vh}\le\mu_{v0}a_i-.0065\,i\lambda_{v0}
 +\sum_{h\ge1}\bigl(b_{vh}\mu_{vh}+\theta_hqi(1-s_i)\lambda_{v0}\bigr)
 \le\sum_hb_{vh}\mu_{vh},
\]
because $(1-.955)q\sum_{h\ge1}\theta_h<.0065$. The credits start at zero.

\emph{Credit increase at an update.} Consider the acceptance of $e=vj$ with weight
$w$, and the rates $X,Y$ of Lemma~\ref{lem:sna-local}. We claim that the credit of
resource $h$ at $v$ grows by at least $p\int_0^w\1[z<\lambda_{vh}]H_{ih}(A_v(z))X(z)\,dz$,
where $A_v$ is the profile before the update. The sorted profile after the update
depends only on the multiset of levels, so for the purpose of resource $h$ we may raise
the prescribed fraction $pX/(\beta\Delta)$ of each constant interval separately inside
and outside $[0,\lambda_{vh})$. Before sorting, this increases the credit by exactly
the displayed amount. Sorting into nonincreasing order can only increase
$\int_0^{\lambda_{vh}}\Phi_{ih}(A_v)$, since $\Phi_{ih}$ is nondecreasing, and rounding
lengths up can only increase it further. The same holds at $j$ with the reflected
prefix $\{z:w-z<\lambda_{jk}\}$.

\emph{Paying the cut.} At each $z\in[0,w)$ consider the cut that pays the rows $h$
with $z<\lambda_{vh}$ and the columns $k$ with $w-z<\lambda_{jk}$; by the ordering these
are prefixes in the order $1,\ldots,15,0$. The set of $z$ at which a cell $(h,k)$ is
unpaid at both ends has length $[w-\lambda_{vh}-\lambda_{jk}]_+$, the ordinary row is
paid on a set of length $\min(w,x)$, the ordinary column on a set of length
$\min(w,y)$, and at least one of them on a set of length $\min(w,x+y)$. Hence the
credit increases at $v$ and $j$ plus $p$ times~\eqref{eq:sna-edge-term} are at least
$p$ times the integral of the cut cost, which by the definition of $L_{il}$ and
Lemma~\ref{lem:sna-local} is at least
\[
 p\int_0^w\bigl(L_{il}+(1-i)X+(1-l)Y\bigr)\ge p\alpha w+\beta\bigl((1-i)\psi_v+(1-l)\psi_j\bigr).
\]

\emph{Summation.} Sum over all accepted edges. The credit increases telescope to at
most $\sum_vb_{vh}\mu_{vh}$ summed over $h$, the edge terms are at most the second sum
in~\eqref{eq:sna-dual}, and the unrounded increments at $v$ sum to at least
$\phi_v-2\omega\deg_S(v)$. Hence~\eqref{eq:sna-dual} is at least
$\alpha\mathcal W+\beta\Psi(u)-4\beta\omega|S|$, and
$4\beta\omega|S|\le4N\varepsilon\tau/(100N)<\varepsilon\bar f$.
\end{proof}

The proof shows why the debits of the cut functional have the form they do. Raising the
ordinary multiplier by the factor $1/s_i$ absorbs the discount $\delta w$ of the
history in a single cell, and the excess this creates at a loaded endpoint is charged
as a debit only where an ordinary resource is paid. The reserve $.0065\,i$ in the
ordinary budget pays for the corresponding excess on the class resources.

\subsection{Histories and the charge to the optimum}\label{sec:sna-history}

From now on we condition on the accurate event of Section~\ref{sec:sna-stream}; its
failure costs at most $\varepsilon\OPT$ in expectation, since the output never has
negative value. We also assume $\bar f>0$. Then $\bar f\le\OPT$, because the empty set
and every singleton are matchings.

\paragraph{The history.}
For a vector $\sigma\in[0,p]^S$ of history rates, the \emph{history} is the random set
$R_\sigma\subseteq S$. Define
\[
 h_\sigma(T)=\Ex{f(T\cup R_\sigma)},\quad h_\sigma^0=h_\sigma(\varnothing),\quad
 g_\sigma=h_\sigma-h^0_\sigma,\quad
 m^\sigma_e=\Ex{[f(e\mid R_\sigma\cap S_{<e})]_+}\quad(e\in S),
\]
for sets $T$ of edges of $S$. Both $h_\sigma$ and $g_\sigma$ are submodular, $h_\sigma$
is nonnegative, and $g_\sigma(\varnothing)=0$. When $\sigma$ is the constant vector $p$
we write $h^p,g^p,m^p$. By construction $m^p_e$ is the arrival mean of $e$, so
\begin{equation}\label{eq:sna-weights}
 w_e\le m^p_e\le w_e+5\omega\qquad(e\in S).
\end{equation}
Telescoping $f(R_p)$ in arrival order, using~\eqref{eq:sna-weights} and the second
bound of~\eqref{eq:sna-neg}, gives
\begin{equation}\label{eq:sna-h0}
 h^p(\varnothing)\le f_0+\mathcal W+5N\omega .
\end{equation}

\begin{lemma}\label{lem:sna-charge}
Let $M^*$ be an optimal matching and $O=M^*\cap S$. Then
\begin{equation}\label{eq:sna-opt}
 (1-p)\OPT\le f_0+\mathcal W+g^p(O)+\Psi(\1_O)+3\varepsilon\bar f .
\end{equation}
\end{lemma}

\begin{proof}
By Lemma~\ref{lem:sna-ray}, $(1-p)\OPT\le\Ex{f(M^*\cup R_p)}$. Adjoin the edges of
$M^*\setminus S$ to $O\cup R_p$ one at a time. By submodularity, an edge $e$ adds at
most $[f(e\mid R_p\cap S_{<e})]_+$, where $S_{<e}$ is the set of edges accepted before
$e$ arrived, because $R_p\cap S_{<e}\subseteq O\cup R_p\cup(\text{earlier added edges})$
and $e$ is not in this set. If $e$ arrived before the instance was opened, this is at
most $f(\{e\})\le\bar f/\Lambda$. If $e$ was rejected, its expectation is the arrival
mean, which is at most $w_e+5\omega$, and rejection means $w_e$ was at most the sum
of the endpoint prices at that time, hence at most the sum of the final prices
$\phi_v+\phi_j$, since prices never decrease. The endpoints of the edges of
$M^*\setminus S$ are distinct and lie outside $V(O)$, where the load of $\1_O$ is zero.
Summing,
\[
 (1-p)\OPT\le h^p(O)+\Psi(\1_O)+N(5\omega+\bar f/\Lambda),
\]
and $h^p(O)=h^p(\varnothing)+g^p(O)$. With~\eqref{eq:sna-h0}, $10N\omega\le\varepsilon\bar f$,
and $N\bar f/\Lambda\le\varepsilon\bar f$, the claim follows.
\end{proof}

\paragraph{Shrinking the comparator.}
Repeatedly remove from $O$ an edge $e$ with $g^p(O)-g^p(O\setminus\{e\})<0$. This
increases $g^p(O)$ and does not decrease $\Psi(\1_O)$, so~\eqref{eq:sna-opt}
persists. Afterwards every $e\in O$ satisfies
$g^p(\{e\})\ge g^p(O)-g^p(O\setminus\{e\})\ge0$ by diminishing returns. The algorithm
never uses $O$; it serves only as a comparator.

\begin{lemma}\label{lem:sna-change}
For every $\sigma\in[0,p]^S$ and with $h=h_\sigma$, $g=g_\sigma$, $h_0=h^0_\sigma$,
$m=m^\sigma$,
\[
 g(O)\ge g^p(O),\qquad m_e\ge w_e,\qquad h_0\le f_0+\sigma\cdot m,\qquad
 \sigma\cdot m\le\frac{h_0}{1-p},\qquad (1-p)h_0\le h^p(\varnothing).
\]
In particular $h_0\le2(\mathcal W+\OPT)$ when $p$ is small.
\end{lemma}

\begin{proof}
For the first claim raise the rates from $\sigma$ to $p$ one coordinate at a time.
For $e\notin O$, the derivative of $g(O)=\Ex{f(O\cup R)}-\Ex{f(R)}$ in the rate of $e$
is $\Ex{f(e\mid O\cup R_{-e})}-\Ex{f(e\mid R_{-e})}\le0$ by submodularity, where $R_{-e}$
is the current history without $e$. For $e\in O$ the first expectation does not depend
on the rate of $e$, and the derivative of the second is $\Ex{f(e\mid R_{-e})}$. Coupling
$R_{-e}$ inside an independent sample $R'_{-e}$ of rate $p$ on all other coordinates,
this is at least $\Ex{f(e\mid R'_{-e})}=g^p(\{e\})/(1-p)\ge0$, so $g(O)$ again does not
increase. For the second claim couple $R_\sigma\cap S_{<e}$ inside $R_p\cap S_{<e}$; the
positive part of a marginal is nonincreasing, and $m^p_e\ge w_e$
by~\eqref{eq:sna-weights}. The third and fourth claims follow by telescoping $f(R_\sigma)$
in arrival order and Lemma~\ref{lem:sna-signs}, using $f_0\ge0$. For the last claim, $R_p$
has the law of $R_\sigma\cup R'$ for an independent $R'$ with rates
$(p-\sigma_e)/(1-\sigma_e)\le p$, so Lemma~\ref{lem:sna-ray}, applied conditionally on
$R_\sigma$, gives $h^p(\varnothing)\ge(1-p)h_0$. With~\eqref{eq:sna-h0} and
$f_0\le\OPT$ this gives the final bound.
\end{proof}

\subsection{The comparison field}\label{sec:sna-field}

The first matching is compared with the optimum through a two-chain inequality for the
multilinear extension, in the spirit of Aggarwal and Lu~\cite{AggarwalLu26} and of the
path method of Aggarwal and Du~\cite{snaAggarwalDu}. Its right side is a positive
combination of the extension at finitely many \emph{observation vectors} of the action,
plus a linear term $g_*\cdot(o-u)$, the \emph{field}, that does not depend on the
comparator $o$. The observation vectors are the ones that the rounding of
Section~\ref{sec:sna-first} reproduces.

\paragraph{Sizes and constants.}
Put $\Gamma=1/\beta$, $U_0=.0853$, $B_0=\Gamma-1-U_0$, and $l=.264$. A coordinate of
an action (an edge size) is \emph{small} if it lies in $[0,l]$ and \emph{large}
otherwise; a large coordinate is \emph{medium} if it lies in $(l,.57]$ and \emph{huge}
otherwise. Put $r_1=.646$, $r_2=.683$, $p_1=.205$, $p_2=.175$, and
\begin{align*}
 T_1(v)&=\tfrac{1-r_1}3+\tfrac{p_1}{r_1}\bigl(v-\tfrac13\bigr), &
 a_1(v)&=\max\bigl(.26967,\ .26981-.02(v-l)\bigr),\\
 T_2(v)&=\tfrac{1-r_2}3+\tfrac{p_2}{r_2}\bigl(v-\tfrac13\bigr), &
 a_2(v)&=T_2(v)\bigl(r_2+T_2(v)\bigr)/v,
\end{align*}
$d_*=r_1(r_1+T_1(l))$, and $a_0=.3055$. These functions describe the raw sampling
rates of Section~\ref{sec:sna-first}; here they enter only through $d_*$.

\paragraph{Groups.}
The observation vectors are indexed by \emph{groups}, listed in decreasing order of
their \emph{priorities}. Group one has priority $\lambda=1$ and \emph{mass} $p_1$. It is
followed by an \emph{inserted} group of priority $d_*$ and no mass, and then by group
two, of priority $r_1^2$ and mass $\Upsilon(x_2)-p_1$, where $x_2=p_1+r_1^2p_2$. The
remaining \emph{tail} groups are obtained by letting $w$ decrease from $1$ to
$2^{-13}$, splitting each dyadic interval $[2^{-k-1},2^{-k}]$ into $800$ equal pieces;
the piece ending at $w$ has priority $r_1^2r_2^2w$ and mass equal to the increase of
\[
 \bigl(\Upsilon(.533)-\Upsilon(x_2)\bigr)\bigl(1-w(.3+.9w-.2w^2)\bigr)
\]
over the piece. Let $\lambda_1>\lambda_2>\cdots$ be the priorities, append
$\lambda=0$ at the end, and put $\gamma_i=\lambda_i-\lambda_{i+1}$; thus
$\sum_i\gamma_i=1$. Group one has \emph{type} $1$, and all other groups have type $2$.
Each group has a \emph{time} $\tau_i$: starting from $0$, advance the time by the mass
of each group with positive mass divided by its priority, multiplying the advance by
$\kappa=.99993$ for all groups after the first and rounding each advance down to a
multiple of $10^{-17}$. Thus group one and the inserted group have time $t_1=p_1$, and
the last time is $D<3$.

\paragraph{Types and observations.}
For the two types put
\begin{align*}
 B_1&=3.594, & c_1&=l(1-l)/B_1, & U_1&=1/(4B_1), & \Gamma_1&=1+B_1+U_1,\\
 f_1&=\Gamma(1-d_*)/\Gamma_1, & f_2&=1-f_1, & \Gamma_2&=\Gamma d_*/f_2, &
 U_2&=(U_0-f_1U_1)/f_2,\\
 c_2&=.09296, & B_2&=\Gamma_2-1-U_2, & c_0&=f_1c_1+f_2c_2 .
\end{align*}
Then $f_1B_1+f_2B_2=B_0$ and $f_1U_1+f_2U_2=U_0$, and
$\Gamma_kf_k=\Gamma\sum_{i\text{ of type }k}\gamma_i$ for $k=1,2$. For a medium size $v$
and $k\in\{1,2\}$ put
\[
 C_k(v)=\max\bigl(c_k,\ v(1-v)/B_k\bigr),\qquad
 P_k(v)=\frac{v+C_k(v)}{1+B_k+C_k(v)},
\]
and for a huge size put $P_0(v)=P_1(v)=P_2(v)=(v+U_0)/\Gamma$. The \emph{observation}
of group $i$ is the vector $a_i(u)$ with coordinates
\[
 a_i(u)_e=1-e^{-\tau_iu_e}\ \ \text{if }u_e\le l,\qquad
 a_i(u)_e=P_k(u_e)\ \ \text{if }u_e>l,\ k\text{ the type of }i .
\]
Put $q_m=(.57+U_2)/(1+B_2-.57)$ and $q_0=(1+U_0)/B_0$. The verification program checks
\begin{gather*}
 0<f_k<1,\quad 0<c_k\le U_k,\quad 4B_jU_j\ge1\ (j=0,1,2),\quad q_m<q_0,\\
 B_1>B_0>B_2,\quad U_1<U_0<U_2,\quad c_1<c_2,
\end{gather*}
as well as $.218<a_0<.533$ and $P_0(v)\le v\,\Upsilon(a_0)$ for huge $v$ (it suffices to
test $v=.57$). For a medium $v$, $P_k(v)$ is the larger of $v/(B_k+v)$ and
$(v+c_k)/(1+B_k+c_k)$, because $(v+C)/(1+B_k+C)$ increases with $C$ and equals
$v/(B_k+v)$ at $C=v(1-v)/B_k$. Hence $P_1\le P_2$, and $P_1(v)=v/(B_1+v)$ since
$v(1-v)\ge l(1-l)$ on $(l,.57]$.

\begin{lemma}\label{lem:sna-field}
Let $H$ be the multilinear extension of a nonnegative submodular function on $S$ and
let $u\in[0,1]^S$. There is a vector $g_*\in\mathbb R^S$, determined by $H$ and $u$ as
described in the proof, such that for every $o\in[0,1]^S$,
\begin{equation}\label{eq:sna-twochains}
 H(o)+B_0H(\mathbf 0)\le\Gamma\sum_i\gamma_iH(a_i(u))+g_*\cdot(o-u).
\end{equation}
\end{lemma}

To see what the lemma says, take a single type, no small coordinates, and a comparator
$o\in\{0,1\}^S$. Then~\eqref{eq:sna-twochains} reduces to the linear comparison
$H(o)+BH(\mathbf0)\le(1+B+U)H(a)+g_*\cdot(o-u)$ with $a=(u+C)/(1+B+C)$, which is the
two-chain inequality of Aggarwal and Lu. The small coordinates are instead observed
along the exponential path $1-e^{-tu}$ at the group times, and the large coordinates
are observed at two different vectors $P_1\le P_2$. The proof follows the comparator
along the exponential path for the small coordinates, replaces the large coordinates
by three chains, and then pays for the result with a judicious mixture of three bounds.

\begin{proof}
Split $u=(w,v)$ into its small and large coordinates and $o=(z,y)$ accordingly. Order
the small coordinates by decreasing $w_e$, and the large ones with the medium
coordinates first, by increasing $v_e(1-v_e)$, and the huge ones last; break ties by
label. A large vector is written as a subscript; $+$ and $-$ denote the all-one and the
all-zero large vectors.

\emph{Normalization.} Let $d$ be the vector of successive increments of $H$ when the
small coordinates are raised from $0$ to $1$ one at a time in their order, with all
large coordinates equal to one. Put $\widehat H(x,Y)=H(x,Y)-d\cdot x$ and
$I_Y=\widehat H(0,Y)=H(0,Y)\ge0$. Then $\widehat H(x,Y)\ge I_Y$ for all $x,Y$: on an
integral $x=\1_A$, the increments of $H$ at $Y$ when the elements of $A$ are added in
order dominate the increments $d_e$ on the full chain at the all-one large vector, by
diminishing returns, and multilinearity extends this to fractional $x$. Every prefix
sum of $d$ is at least $-I_+$, since $H\ge0$. The small part of $g_*$ will contain
$d$. Substituting $H=\widehat H+d\cdot x$ into~\eqref{eq:sna-twochains}, the
inequality for $H$ follows from the same inequality for $\widehat H$ with the
additional term $d\cdot\bigl(\Gamma\sum_i\gamma_ia_i(w)-w\bigr)$ on the right. The
multipliers $\Gamma\sum_i\gamma_i(1-e^{-\tau_iw_e})-w_e$ are nonincreasing along the
small order and lie in $[0,c_0]$: the function
$x\mapsto\Gamma\sum_i\gamma_i(1-e^{-\tau_ix})-x$ vanishes at $0$, is concave, has
positive derivative at $l$, and is below $c_0$ at $l$ (all checked by the program).
Summation by parts against the prefix sums of $d$ bounds the additional term below by
$-c_0I_+$. It therefore suffices to prove
\begin{equation}\label{eq:sna-field-hat}
 \widehat H(o)+B_0I_-+c_0I_+\le\Gamma\sum_i\gamma_i\widehat H(a_i(u))+g'\cdot(o-u)
\end{equation}
for a vector $g'$ independent of $o$, and to set $g_*=g'+(d,0)$.

\emph{Two backgrounds.} For $0\le t\le D$ let $a=a(t)=1-e^{-tw}$ coordinatewise on the
small coordinates and $\bar a=a+(1-a)z$. For a large vector $Y$ define
\[
 M_Y=\widehat H(a,Y)=I_Y+G_Y,\qquad N_Y=\widehat H(\bar a,Y)=I_Y+\widetilde G_Y,\qquad
 C_Y=N_Y-M_Y .
\]
The gains $G_Y,\widetilde G_Y$ are nonnegative by normalization. By diminishing returns
$G_Y$ and $C_Y$ are nonincreasing in $Y$, and the time derivatives (denoted by a prime)
satisfy $G'_Y\ge G'_+$ and $\widetilde G'_Y\ge\widetilde G'_+$, since every small
coordinate moves at a nonnegative speed and partial derivatives decrease in $Y$.
Moreover
\begin{equation}\label{eq:sna-gain-decay}
 G'_+\ge-lG_+,\qquad \widetilde G'_+\ge-l\widetilde G_+,\qquad
 t\mapsto G_+(t)/t\ \text{is nonincreasing}.
\end{equation}
For the first claim, the speed of coordinate $e$ is $w_e(1-a_e)\le l(1-a_e)$. Raising
to one the coordinates with negative partial derivative changes $\widehat H$ by at most
the sum of these derivatives times $1-a_e$, by~\eqref{eq:sna-concave-dir}, and leaves a
value at least $I_+$; hence that sum, and with it $G'_+/l$, is at least $-G_+$. The
second claim is identical. For the third, fix $t$, freeze the coordinates whose partial
derivative at time $t$ is nonpositive at their time-$t$ values, and run the others from
time zero to $t$. The starting value is at least $I_+$, and along the way each moving
coordinate is faster and has a larger partial derivative than at time $t$; hence
$G_+(t)\ge tG'_+(t)$.

Put $\Sigma_Y=(1-a)\nabla_x\widehat H(a,Y)$ (coordinatewise on the small coordinates)
and $X_Y=\Sigma_Y\cdot z$. By~\eqref{eq:sna-concave-dir}, $X_Y\ge C_Y$, and
$\Sigma_Y\cdot w=G'_Y$. Let $\nu$ be the vector of successive increments of
$x\mapsto\widehat H(a+(1-a)x,+)$ when the small coordinates are raised to one in order.
The argument used for $d$ gives $\nu\cdot z\le C_+$, and since every prefix sum of $\nu$
is at least $-G_+$ and $w$ is nonincreasing with $w_e\le l$, summation by parts gives
$\nu\cdot w\ge-lG_+$. Hence
\begin{equation}\label{eq:sna-nu}
 C_+\ge\nu\cdot(z-w)-lG_+ .
\end{equation}

\emph{Large replacements.} Fix a type $k$ and let $P=P_k(v)$ coordinatewise on the
large coordinates. Let $D_k$ and $E_k$ be $P$ with its huge block replaced by zero and
by one, respectively. Consider three paths of large vectors that move from $y$, from
$-$, and from $+$ to $P$, changing one coordinate at a time in the large order. At the
step of coordinate $e$ write $\Delta^-M$ and $\Delta^+M$ for the changes (new minus
old) of $M$ along the second and third paths, and similarly for $N$ and $C$. Write
$\pi=P_e$, $A=\pi/(1-\pi)$, $A'=(1-\pi)/\pi$, and let $(B,c')=(B_k,C_k(v_e))$ on medium
steps and $(B,c')=(B_0,U_0)$ on huge steps. Since the partial derivative in coordinate
$e$ at the first path lies between those at the second and the third path, the loss of
$M$ on the first path at this step is at most
\[
 A'y_e\,\Delta^-M+A(1-y_e)\,\Delta^+M .
\]
For $N$ the same bound holds with the changes of $N$, which we may replace by those of
$M$ at an additional cost of at most $A\,\Delta^+C$, because $\Delta^-C\le0\le\Delta^+C$.
A direct computation from $\pi=(v_e+c')/(1+B+c')$ gives
\[
 (B-v_eA')\pi=(c'-(1-v_e)A)(1-\pi)=\frac{Bc'-v_e(1-v_e)}{1+B+c'}\ \ge0,
\]
because $Bc'\ge v_e(1-v_e)$ by the definition of $C_k$ and by $4B_0U_0\ge1$. Since
$\Delta^-M=\pi\,\partial^-$ and $\Delta^+M=-(1-\pi)\partial^+$ with partial derivatives
$\partial^-\ge\partial^+$, the loss is therefore at most
\[
 B\,\Delta^-M+c'\,\Delta^+M+g_e(t)(y_e-v_e),\qquad g_e(t)=A'\Delta^-M-A\,\Delta^+M .
\]
Let $g_k(t)$ be the vector of the $g_e(t)$. Charge $U_k$ instead of $U_0$ on the huge
steps of the third path for the moment. The resulting coefficients are nondecreasing
along the large order, at least $c_k$ and at most $U_k$. The prefix sums of the
$\Delta^+M$ are $M_{Y}-M_+$ for intermediate $Y$, and $M_Y\ge G_Y\ge G_+$ while
$M_+=I_++G_+$; summation by parts bounds the modified sum by
$U_kM_P-c_kI_+-U_kG_+$. Restoring the coefficients $B_0$ and $U_0$ on the huge block,
we obtain $M_y\le\mathcal E_k$ with
\begin{align*}
 \mathcal E_k={}&\Gamma_kM_P-B_kM_--c_kI_+-U_kG_++g_k\cdot(y-v)\\
 &+(B_0-B_k)(M_P-M_{D_k})+(U_0-U_k)(M_P-M_{E_k}).
\end{align*}
The quantity $N_y$ is bounded by $\mathcal E_k$ plus any of the following three terms:
\[
 \text{(a) }X_-,\qquad
 \text{(b) }C_P+q_m(C_{E_k}-C_+)+q_0(C_P-C_{E_k}),\qquad
 \text{(c) }C_{D_k}+q_m(C_{E_k}-C_+).
\]
Term (a) uses $C_y\le C_-\le X_-$. Term (b) adds the extra costs $A\,\Delta^+C$ along
both blocks, using $A\le q_m$ on medium steps (because $C_k\le U_2$ and $B_k\ge B_2$)
and $A\le q_0$ on huge steps. For (c), move only the medium block on the first path for
$N$, paying the medium extra costs; at that point the difference to $M$ is at most
$C_{D_k}$, because the huge coordinates are still at $y\ge0$ and $C$ is nonincreasing;
then finish the first path with $M$.

\emph{Transferring the huge block.} Let $\rho_1,\rho_2\ge0$ be densities on $[0,D]$ of
masses $f_1,f_2$ with $\rho_1=0$ after $t_1$, let $W_k(t)=\int_t^D\rho_k$ be their
tails, and put $\rho=\rho_1+\rho_2$, $W=W_1+W_2$, $\mathcal J=B_1W_1+B_2W_2$, and
$b=B_0W-\mathcal J$; we require $b\ge0$. Let $k(t)=1$ for $t\le t_1$ and $k(t)=2$
afterwards. Integrate the second line of $\mathcal E_k$ against $\rho_k\,dt$ and sum
over $k$. Before $t_1$ we may replace the type-$2$ differences by type-$1$
differences: the huge observation is common to both types, and since $P_1\le P_2$ on
the medium block, the gain of the huge block is larger for type one, which increases
the $B$ term (as $B_0>B_2$) and the $U$ term (as $U_0<U_2$ and the difference
$M_P-M_{E_k}$ decreases). The coefficient of the $U$ difference has total integral
$U_0-\sum_kf_kU_k=0$ and tail $\sum_k(U_0-U_k)W_k\le0$, while the difference itself is
nondecreasing in time, including at the switch at $t_1$, by diminishing returns; so its
integral is nonpositive by parts. The coefficient of the $B$ difference has tail $b$
with $b(0)=b(D)=0$, the difference decreases with time, and its jump at the switch is
downward. Integration by parts therefore bounds the combined second line by
\[
 \int b\,\bigl(G'_{P_{k(t)}}-G'_{D_{k(t)}}\bigr)\le\int\sum_kA_k\bigl(G'_{P_k}-G'_{D_k}\bigr)
\]
for any $0\le A_{k(t)}\le b$ with the other $A_k$ zero, since the derivative difference
is nonpositive. Integrals without limits are over $[0,D]$.

Choose $L_k\ge0$ with
\[
 L_k+A_k\le\rho_k,\qquad \sum_k(L_k+A_k)=\rho-\mathcal J,\qquad q_0L_k\ge q_m(L_k+A_k),
\]
and use the bounds (a), (b), (c) for $N_y$ with weights $\rho_k-L_k-A_k$, $L_k$, and
$A_k$, respectively. Using $C_{E_k}\ge C_+$, $q_m<q_0$, $C\le X$, and the last
condition, the extra terms sum over $k$ to at most
\[
 \mathcal JX_-+\sum_k\bigl((1+q_0)L_kX_{P_k}+A_kX_{D_k}\bigr)-QC_+,\qquad Q=q_0\sum_kL_k .
\]
Put $\mathcal V=\sum_kU_k\rho_k$ and
\[
 R_k(t)=\Gamma\sum_{i\text{ of type }k,\ \tau_i\ge t}\gamma_i-\Gamma_kW_k-(1+q_0)L_k-A_k .
\]
We require $R_1\ge0$ and $R=R_1+R_2\ge0$ almost everywhere, and a function
$0\le\varpi\le Q$ with
\begin{equation}\label{eq:sna-moments}
 \int(\rho+\varpi)e^{-lt}\,dt\ge1,\qquad
 \int_0^xtZ(t)\,dt\le0\ \ (0\le x\le D),\qquad Z=(1-l)\varpi+l(Q+R)-\mathcal V .
\end{equation}
The large part of $g'$ is $\int\sum_k\rho_kg_k(t)\,dt$, and its small part is
\[
 \int\Bigl[\mathcal J\Sigma_-+\sum_k\bigl((1+q_0)L_k\Sigma_{P_k}+A_k\Sigma_{D_k}\bigr)
 -(Q-\varpi)\nu\Bigr]dt .
\]

\emph{Assembling.} Since $\widehat H(o)=\widehat H(z,y)=N_y(0)$, and the gain of
$\widehat H(\bar a(\cdot),y)$ over $[0,t]$ is at least that at $Y=+$ by diminishing
returns, we have $\widehat H(o)\le N_y(t)+\widetilde G_+(0)-\widetilde G_+(t)$ for
every $t$. Average this over $t$ with density $\rho$, use the bounds above, add
$B_0I_-+c_0I_+$, and subtract the large part of $g'\cdot(o-u)$. Since
$\int\rho_k=f_k$, $\sum_kf_kB_k=B_0$, and $\sum_kf_kc_k=c_0$, the constant terms in
$I_-$ and $I_+$ cancel, and we obtain at most
\begin{align*}
 &\sum_k\Gamma_kf_kI_{P_k}+\int\Bigl[\sum_k\rho_k(\Gamma_kG_{P_k}-B_kG_-)-\mathcal VG_+
 +\rho\bigl(\widetilde G_+(0)-\widetilde G_+\bigr)\Bigr]\\
 &+\int\Bigl[\mathcal JX_-+\sum_k\bigl((1+q_0)L_kX_{P_k}+A_k(X_{D_k}+G'_{P_k}-G'_{D_k})\bigr)
 -QC_+\Bigr].
\end{align*}
By~\eqref{eq:sna-gain-decay}, $\widetilde G_+(t)\ge\widetilde G_+(0)e^{-lt}$, and
$\widetilde G_+(0)\ge0$; with the first condition in~\eqref{eq:sna-moments} and
$C_+=\widetilde G_+-G_+$, the terms $\rho(\widetilde G_+(0)-\widetilde G_+)-\varpi C_+$
integrate to at most $\int\varpi G_+$. Bound the remaining $-(Q-\varpi)C_+$
by~\eqref{eq:sna-nu}, and write $X_Y=\Sigma_Y\cdot(z-w)+G'_Y$; the terms
$\Sigma_Y\cdot(z-w)$ and $\nu\cdot(z-w)$ form the small part of $g'\cdot(o-u)$ and are
subtracted. Integration by parts gives $\int\mathcal JG'_-=\int\sum_kB_k\rho_kG_-$,
which cancels the terms in $G_-$ (here $\mathcal J(D)=0$ and $G_-(0)=0$); the terms
$A_kG'_{D_k}$ cancel; and $\int\rho_kG_{P_k}=\int W_kG'_{P_k}$. Finally subtract
$\Gamma\sum_i\gamma_i\widehat H(a_i(u))$: each observation is
$\widehat H(a_i(u))=I_{P_k}+G_{P_k}(\tau_i)=I_{P_k}+\int_0^{\tau_i}G'_{P_k}$ for the type
$k$ of $i$, so the constants cancel by $\Gamma_kf_k=\Gamma\sum_{i\text{ of type }k}\gamma_i$,
and the remainder is
\[
 \int\Bigl[-\sum_kR_kG'_{P_k}+\bigl(\varpi+l(Q-\varpi)-\mathcal V\bigr)G_+\Bigr]
 \le\int ZG_+\le0 .
\]
The first inequality uses $G'_{P_1}\ge G'_{P_2}\ge G'_+\ge-lG_+$ together with
$R_1\ge0$ and $R\ge0$. The second integrates the moment condition
in~\eqref{eq:sna-moments} by parts against the nonincreasing nonnegative function
$G_+(t)/t$, which is bounded near zero. This proves~\eqref{eq:sna-field-hat}, subject
to the existence of densities with the stated properties.

\emph{Realization.} Through $t_1$ take $\rho_1=f_1/t_1$,
$\rho=B_0-.0047\,t/t_1$, $\rho_2=\rho-\rho_1$, $A_1=b$, $L_1=.74(\rho-B_0W)$, and
$L_2=.26(\rho-B_0W)$; then $\sum_k(L_k+A_k)=\rho-\mathcal J$. All conditions on
$[0,t_1]$ are quadratic in $t$ and are checked from the endpoint values and the middle
Bernstein coefficient. The tail condition on the $U$ coefficient also follows from
$b\ge0$, because the zero-mean vectors $(U_0-U_k)_k$ and $(B_0-B_k)_k$ with weights
$f_k$ are negative multiples of each other. After $t_1$ only type two is used. Split
the first and second time intervals into $800$ and $5000$ equal pieces and every later
one into two. The program constructs, backwards in time, two piecewise-constant
candidate densities and interpolates them with a common fraction so that the total
mass after $t_1$ equals $1-t_1(B_0-.00235)$. At both ends of each piece it uses
\[
 A_2=\min\bigl((B_0-B_2)W,(1-q_m/q_0)(\rho-B_2W)\bigr),\qquad L_2=\rho-B_2W-A_2,
\]
interpolated affinely within the piece; all conditions other than the moments are then
affine on each piece and are checked at its ends. On each piece $\varpi$ is a fixed
fraction of $Q$. The program bounds the integrals of $t(\mathcal V-l(Q+R))$ and
$(1-l)tQ$ over each piece from the appropriate sides, accumulates the first as a
budget, and spends as much of the second as fits under the running minimum of future
budgets; this certifies the moment condition. It bounds the mass integrals in the first
condition of~\eqref{eq:sna-moments} from below with the degree-eleven Taylor lower
bound for the exponential at the right endpoint of each piece, and obtains
$\int(\rho+\varpi)e^{-lt}\ge1.0007$. The same polynomial bounds the normalization
quantities at $l$. All arithmetic is exact.
\end{proof}

\subsection{Choosing the action and the packing}\label{sec:sna-opt}

For an action $u$, the algorithm uses a typed packing for $u$ that attains the
maximum in~\eqref{eq:sna-lin} up to $\varepsilon\bar f$, with the variables of every
edge with $x_e<\delta\sigma_e$ set to zero; this keeps the packing feasible and does
not decrease $\sum_ew_e(x_e-\delta\sigma_e)$. Its history rates $\sigma=\sigma(u)$
define $h=h_\sigma$, $g=g_\sigma$, $h_0=h^0_\sigma$, and $m=m^\sigma$. Apply
Lemma~\ref{lem:sna-field} to $H=F_h$, which is the multilinear extension of the
nonnegative submodular function $h$, with comparator $\1_O$. Since $H(\mathbf0)=h_0$,
$H(\1_O)=h_0+g(O)$, $H(a_i(u))=h_0+F_g(a_i(u))$, $\sum_i\gamma_i=1$, and
$\beta(1+B_0+U_0)=\beta\Gamma=1$, multiplying by $\beta$ gives
\[
 \beta g(O)\le\sum_i\gamma_iF_g(a_i(u))+\beta U_0h_0+\beta g_*\cdot(\1_O-u).
\]
We have $\beta U_0\le\delta$ and $h_0\ge0$, and $g(O)\ge g^p(O)$ by
Lemma~\ref{lem:sna-change}. Write $P_e=\phi_v+\phi_j$ for $e=vj\in S$. Since
$i_v(\1_O)-i_v(u)=\sum_{e\ni v}(\1_O-u)_e$, we have $\Psi(u)=\Psi(\1_O)+P\cdot(\1_O-u)$.
Moreover, by Lemma~\ref{lem:sna-change} and the sign condition $x_e\ge\delta\sigma_e$,
\[
 m\cdot x-\delta h_0\ge m\cdot x-\delta(f_0+\sigma\cdot m)\ge w\cdot(x-\delta\sigma)-\delta f_0 .
\]
Adding these inequalities to~\eqref{eq:sna-lin} yields, for every action $u$,
\begin{equation}\label{eq:sna-pre-target}
 m\cdot x+\sum_i\gamma_iF_g(a_i(u))\ge\alpha\mathcal W+\beta\bigl(\Psi(\1_O)+g^p(O)\bigr)
 -\delta f_0-2\varepsilon\bar f-\beta\bigl(g_*(u)-P\bigr)\cdot(\1_O-u).
\end{equation}
The last term is linear in the unknown comparator. The algorithm runs projected
supergradient ascent with the payoff vectors $\beta(g_*(u)-P)$ and keeps an iterate
chosen uniformly at random. The regret bound below shows that this random action
satisfies $\Ex{\beta(g_*(u)-P)\cdot(\1_O-u)}\le\varepsilon\bar f$, where the expectation
is over the choice of the iterate and over all estimates. Consequently
\begin{equation}\label{eq:sna-target}
 \Ex{m\cdot x+\sum_i\gamma_iF_g(a_i(u))}\ge
 \alpha\mathcal W+\beta\bigl(\Psi(\1_O)+g^p(O)\bigr)-\delta f_0-3\varepsilon\bar f,
\end{equation}
where $u$, its packing, its history, and therefore $m$ and $g$ are those of the chosen
iterate.

\paragraph{Estimating the payoff.}
All values are normalized by $\bar f$; normalized set values lie in $[0,N+1]$, and
normalized prices and weights are integers times $\omega/\bar f$, a short rational
multiple of the ratio of the anchor's value to $\bar f$. Comparing a normalized value
with a grid threshold therefore requires only a comparison of two scaled fresh replies.
Every coordinate of $g_*$ is an integral over $t\in[0,D]$ of explicit piecewise
polynomial weights (the densities $\rho_k,L_k,A_k,\varpi$ of the certificate) times
partial derivatives or ordered increments of $H$ or $\widehat H$ at explicit points;
the increments $d$ are also of this form. A partial derivative of $H$ is the
expectation of $f(Q\cup\{e\}\cup R_\sigma)-f(Q\cup R_\sigma)$ for independent samples
$Q$ and a fresh history $R_\sigma$; for $\widehat H$ subtract $d_e$, which is estimated
in the same way. An integral is estimated by drawing one time on a fine uniform grid in
$[0,D]$ per sample and multiplying by $D$; an ordered increment such as $\nu_e$ uses
the difference of two evaluations whose small prefix is set to one, at the same time.
The weights are piecewise quadratic with a fixed rational partition, the coordinates of
the sampling points move at speed at most one, and the second partial derivatives of
$H/\bar f$ are at most $4(N+1)$ in absolute value; hence a grid of inverse-polynomial
mesh gives bias below $\varepsilon/(100N)$, using the range bound at the finitely many
breakpoints. Probabilities are rounded to inverse-polynomial mesh, exponentials on
$[-2,0]$ are evaluated with logarithmically many Taylor terms, and coupling a product
sample with rounded probabilities to the exact one fails with probability at most the
sum of the coordinate errors. Averaging polynomially many samples, each a combination
of fewer than $100$ evaluations with multipliers of magnitude below $100$, estimates
every entry of $\beta(g_*-P)/\bar f$ with expected absolute error at most
$\varepsilon/(10N)$, and all entries have magnitude at most $M_0=10^6(N+1)^2$. The
sorted orders and the classification of coordinates are exact rational tests.

\paragraph{The ascent.}
The iterates are vectors $v\in[0,1]^S$, starting at zero. An iterate is
\emph{repaired} to an action $u\le v$ by scanning the vertices in label order and
reducing the entries of every overfull vertex, in label order, until its load is one.
The total reduction is at most the total excess $\sum_j[\sum_{e\ni j}v_e-1]_+$. For the
estimated payoff $b$ at $u$, let $s$ be the supergradient at $v$ of the concave function
$b\cdot v-M_0\sum_j[\sum_{e\ni j}v_e-1]_+$ that uses the strictly violated rows. Since
$|b_e|\le M_0$, we have $b\cdot u\ge b\cdot v-M_0\sum_j[\cdots]_+$, and since $\1_O$ is a
matching, concavity gives
\[
 b\cdot(\1_O-u)\le s\cdot(\1_O-v).
\]
The next iterate is $v+s/(3M_0K')$ clipped to the box, where $K'$ is the least power of
two at least $100NM_0/\varepsilon$, and the ascent runs for $(K')^2$ steps. Because
$\|s\|_\infty\le3M_0$, the usual expansion of the squared distance to $\1_O$ bounds the
average of $s\cdot(\1_O-v)$ over the steps by $3NM_0/K'\le3\varepsilon/100$. The
estimation errors add at most $\varepsilon/10$ in expectation per step. The index of
the saved iterate is drawn uniformly before the ascent starts, and only that iterate,
its repaired action, and its packing are stored; the ascent continues independently of
the index. All iterates share a polynomial denominator, because the step is fixed and
the estimates lie on a common grid.

\paragraph{Solving the packing.}
The packing is solved by the same method. Its variables (cell masses and history rates)
lie in a box, with each rate bounded by $p$ and each cell mass by one. There are at
most $400N$ rows involving at most $300N$ variables, each variable occurs in at most
$256$ rows, and all coefficients lie in $[-1,1]$. Objective coefficients are normalized
and rounded to a common grid with error at most $\varepsilon/(3000N)$; their magnitudes
are below $C_0=100(N+1)^2$. Subtract $C_0$ times the sum of positive violations from
the rounded objective. Any point of the box can be repaired by decreasing cell masses,
first to their caps and then to meet the resource bounds in row order; the total
decrease is at most the initial sum of violations, because the rates are unchanged.
Thus the objective of the repaired point dominates the penalized one. Running the
clipped supergradient iteration with gradient bound $300C_0$ (by column sparsity),
step $1/(300C_0K'')$, and $(K'')^2$ steps with $K''=\lceil3000N\cdot300C_0/\varepsilon\rceil$,
and keeping the best repaired point, gives a packing within $\varepsilon\bar f$ of the
optimum. The repair multiplies only rates by fixed cell coefficients before decreasing
rows, so all points keep a common polynomial denominator. Sparse arrays, counters, and
iterates use $O(n+|S|)$ words.

\subsection{The first matching}\label{sec:sna-first}

Fix the chosen action $u$, its typed packing, and its history rates $\sigma$, and write
$h,g,m$ for the corresponding history functions. We may assume that every coordinate
of $u$ is positive, by deleting the others. This subsection constructs a random
matching $T\subseteq S$, the \emph{first matching}, together with \emph{labels} on its
candidate edges. The construction has three goals. First, $\Ex{g(T)}$ must be at least
$\sum_i\gamma_iF_g(a_i(u))$ up to a small error (Lemma~\ref{lem:sna-prio}). Second, at
every vertex $v$ the probability of a permanent label must be at most $.218\,i_v$ and
the probability of each class label at most $q\,i_v$, so that the vertices left for the
completion have the probabilities assumed by the packing. Third, the covariance between
the labels at different vertices must be small in an averaged sense, so that the loads
of the completion concentrate.

The construction draws two independent \emph{raw} matchings from Shearer laws, one for
each \emph{layer}. A copy of an edge in a raw matching becomes \emph{eligible} if it is
not blocked by the other layer (and, for later copies, by earlier copies), receives a
priority, and is either discarded or labeled. Labels are allocated in proportion to the
conditional probability that a copy is eligible given the raw data far from it; this is
what makes the permanent and class intervals of~\eqref{eq:sna-retention} usable even
though eligibility is random.

\paragraph{Padding and the two layers.}
Recall the size classes of Section~\ref{sec:sna-field}: an edge of size $u_e\le l$ is
small, of size in $(l,.57]$ medium, and larger sizes are huge. For the raw matchings
only, pad every vertex to load one by \emph{auxiliary} edges to distinct private leaves,
splitting the missing load into pieces of size at most $l$. In the second layer replace
every huge edge $e=vj$ by two auxiliary edges of size $u_e$, one from $v$ and one from
$j$, each to a new private leaf. Auxiliary edges serve only as blockers: they can occupy
vertices in the raw matchings but are never output. Let $\ell_v$ denote the total load of
the medium and huge edges at $v$.

\paragraph{Vertex bounds.}
Put $\underline X=.63637$, $\overline X=.71213$, $\overline S=.77385$, and
$\kappa_S=(\overline S-.667)/(\overline X-\underline X)$. Starting from $X_v=\overline X$
for all $v$, iterate simultaneously
\[
 X_v\gets\min\Bigl\{\overline X,\ \Bigl\lfloor1-(1-\underline X)\ell_v
 -p_1\sum_{vj\text{ small}}\frac{u_{vj}}{X_j}\Bigr\rfloor_{10^{-6}}\Bigr\},
\]
where $\lfloor\cdot\rfloor_{10^{-6}}$ rounds down to a multiple of $10^{-6}$, the sum
runs over the padded list of small edges, and leaves keep $X_j=\overline X$. The map is
monotone and maps $[\underline X,\overline X]^V$ into itself, because
$p_1/\underline X<1-\underline X$ and the small loads sum to $1-\ell_v$. Starting from
the top, the iterates decrease and stabilize after $O(n)$ rounds on the finite grid.
At the fixed point,
\begin{equation}\label{eq:sna-Xrec}
 X_v\le1-(1-\underline X)\ell_v-p_1\sum_{vj\text{ small}}\frac{u_{vj}}{X_j}\le X_v+2\cdot10^{-6},
\end{equation}
where the second inequality is clear if $X_v$ is not clipped, and otherwise follows from
$X_j\le\overline X$ and $1-p_1/\overline X-\overline X<2\cdot10^{-6}$. Put
$S_v=\overline S-\kappa_S(\overline X-X_v)$. We claim
\begin{equation}\label{eq:sna-Srec}
 S_v\le1-.333\,\ell_v-p_2\sum_{vj\text{ small}}\frac{u_{vj}}{S_j}.
\end{equation}
Indeed, the first inequality in~\eqref{eq:sna-Xrec} rearranges to
$\overline X-X_v\ge(\overline X-\underline X)\ell_v+p_1\sum u_{vj}(1/X_j-1/\overline X)
-2\cdot10^{-6}(1-\ell_v)$. As a function of $1/X_j$, the quantity $p_2/S_j$ has
derivative $p_2\kappa_S(X_j/S_j)^2\le\kappa_Sp_1$, so it suffices to check the bound at
$X_j=\overline X$, where it reduces to $1-p_2/\overline S-\overline S>7\cdot10^{-6}$; this
slack, multiplied by $1-\ell_v$, covers the error term times $\kappa_S$, and the large
load is handled by $\kappa_S(\overline X-\underline X)=\overline S-.667$.

The layer bounds are $B_{1v}=\max(r_1,X_v)$ and $B_{2v}=\max(r_2,S_v)$ at real vertices.
Padding leaves use the same formulas with $X=\overline X$; the leaves created for huge
edges in layer two use $B_{2v}=.70$.

\paragraph{Raw rates.}
In layer $b\in\{1,2\}$, every small or auxiliary edge of size $v$ has raw inclusion
probability $\pi=p_bv$; a medium edge has $\pi=v\,a_b(v)$; a huge edge has $\pi=va_0$ in
layer one and does not occur in layer two. Put $t_e=T_b(v)$ for medium edges,
\[
 t_e=1-r_1-\frac{p_1}{r_1}(1-v)-\frac13\Bigl(1-r_1-\frac{p_1}{r_1}\Bigr)
\]
for huge edges in layer one, and $t_e=0$ for small and auxiliary edges. Define the
oriented charge $b_{ij}$ of $e=ij$ at $i$ as $t_e$ if $t_e>0$ and as $\pi_{ij}/B_{bj}$
otherwise.

\begin{lemma}\label{lem:sna-layers}
In each layer the raw rates, the bounds $B_{bv}$, the parameters $t_e$, and the charges
satisfy~\eqref{eq:sna-charges}. Moreover $\pi_e\le(r_b+t_e)^2$ for every edge.
Consequently Lemma~\ref{lem:sna-shearer} and Remark~\ref{rem:sna-shearer-sampler} apply
to both layers with $B_{\min}=r_b$.
\end{lemma}

\begin{proof}
The first condition in~\eqref{eq:sna-charges} is an identity for small and auxiliary
edges. For a medium edge in layer one it reads $va_1(v)\le T_1(v)(B_{1j}+T_1(v))$, which
follows from $va_1(v)\le T_1(v)(r_1+T_1(v))$, verified by quadratic Bernstein
coefficients on intervals of length $10^{-4}$ split at the bend of $a_1$. In layer two it
holds with equality at $B=r_2$ by the definition of $a_2$. For a huge edge,
$t_e(r_1+t_e)-va_0$ is increasing in $v$ because $(p_1/r_1)(r_1+2t_e)>a_0$, and it is
positive at $v=.57$.

For the second condition, first suppose $B_{1i}=X_i$. Every medium or huge charge is at
most $(1-\underline X)$ times the size, because $t_e/v$ is decreasing (positive
intercept) and its value at the left endpoint is below $.36363=1-\underline X$; every
small charge is at most $p_1v/X_j$. Hence the sum of the charges at $i$ is at most
$(1-\underline X)\ell_i+p_1\sum u_{ij}/X_j\le1-X_i$ by~\eqref{eq:sna-Xrec}. If instead
$B_{1i}=r_1>X_i$, use $B_{1j}\ge r_1$: small charges are at most $p_1v/r_1$, and the
medium charges $T_1(v)$ have slope $p_1/r_1$ and the positive intercept
$\iota_1=\frac13(1-r_1-p_1/r_1)$. At most three medium edges meet a vertex, and next to
a huge edge at most one, whose own charge has slope $p_1/r_1$ and intercept $2\iota_1$.
Since the sizes sum to at most one, the charges sum to at most
$p_1/r_1+3\iota_1=1-r_1$. Layer two is identical, with~\eqref{eq:sna-Srec}, the bound
$T_2(v)/v\le.333$ at the left endpoint, and the charge $p_2v/.70<p_2v/r_2$ of a
replacement edge at its real endpoint. Padding leaves satisfy the condition because
$lp_1/r_1<1-\overline X$ and $lp_2/r_2<1-\overline S$; the replacement leaves because
$p_2/r_2<.30$. Finally $\pi_e\le(r_b+t_e)^2$ holds for small and auxiliary edges since
$p_b\le r_b^2$, and for medium and huge edges by the first condition.
\end{proof}

\paragraph{Tail rates.}
Small edges receive a third kind of copy, the \emph{tail attempts}, whose intensity is
governed by a two-variable rate table. Interpolate the two columns $\chi(\cdot)$ and
$\varsigma(\cdot)$ listed in \texttt{sna\_hazard.py} (divided by $10^7$) linearly on
$110$ equal intervals of $[\underline X,\overline X]$. For a small edge $ij$ with
$x=X_i$, $y=X_j$ put
\begin{align*}
 X&=B_{1i}B_{1j}, & \vartheta&=\frac{\overline X^2-X}{\overline X^2-r_1^2}, &
 Y_*&=\max\bigl(r_2^2,\overline S^2-.138\,\vartheta\bigr), & V&=XY_*,\\
 C_*&=r_1^2r_2^2, & e_*&=\frac{V-C_*}{.110}, & x_*&=p_1+p_2X, &
 L&=.44125+.024\vartheta^2-x_*,
\end{align*}
and $T_0=L/V$, and define the \emph{hazard} $h_{ij}=(\chi(x)+\chi(y))T_0$. Then
$Y_*\le B_{2i}B_{2j}$, because the slope of $B_{2i}B_{2j}$ with respect to $X$ is at most
$\kappa_S\overline S/\overline X<.138/(\overline X^2-r_1^2)$ when the coordinates
decrease one at a time from $\overline X$. By convexity of $V$ in $X$ and checks at the
endpoints, $0\le e_*\le1$ and $X\ge r_1^2+.089\,e_*$, and by monotonicity
$.485<T_0<1$. The program \texttt{sna\_hazard.py} verifies, at all grid points and at a
refinement where $Y_*$ switches branches,
\begin{equation}\label{eq:sna-hazard}
 \begin{gathered}
 h(x,y)\le \chi(x)+\varsigma(x)\Bigl(\frac1y-\frac{1-x}{p_1}\Bigr)-.00132,\\
 \chi(x)-\varsigma(x)\frac{\underline X-x}{p_1}\ge.00132,\qquad
 h(x,y)\le9.5\min_{y'}h(x,y').
 \end{gathered}
\end{equation}
The interpolation error is below $.0005$, by the bounds $|T_0'|\le7$, $|T_0''|\le150$ in
either variable, $|\chi'|\le33$, $|\varsigma'|\le251$, $|\varsigma|\le6$, and the derivative
jump of $T_0$ at its kinks (below $5$), so the first two inequalities hold with slack
$.0001$ for all $x,y$, and the ratio bound holds with $10$ in place of $9.5$.
The padded sum $\sum_ju_{ij}(1/X_j-(1-X_i)/p_1)$ over small edges equals
$\ell_i(\underline X-X_i)/p_1$ up to $2\cdot10^{-6}/p_1$, by~\eqref{eq:sna-Xrec}.
Multiplying the first inequality of~\eqref{eq:sna-hazard} by $u_{ij}$, summing over the
padded small edges at $i$ (for auxiliary edges the right side is nonnegative), and
adding $\ell_i$ times the second inequality gives
\begin{equation}\label{eq:sna-hazard-sum}
 \sum_{j:\,ij\text{ real small}}u_{ij}h_{ij}\le \chi_i,\qquad \chi_i=\chi(X_i).
\end{equation}

\paragraph{Raw matchings and disjoint data.}
Draw the two raw matchings independently, layer $b$ from the Shearer law of the padded
layer-$b$ graph with the raw rates; by Lemma~\ref{lem:sna-layers} and
Remark~\ref{rem:sna-shearer-sampler} this can be done in polynomial time and linear
space. For a real edge $ij$ let $\mathcal D_{ij}$ be the \emph{disjoint data}: the raw
indicators, in both layers, of all edges that meet neither $i$ nor $j$ (together with
the tail data of such edges introduced below). Given $\mathcal D_{ij}$, the probability
that layer $b$ has no edge at $i$ or $j$ is, by~\ref{it:sna-S-vac},
\[
 V_b=\frac{Z_K}{Z_{K-i-j}}=R_K(i)\,R_{K-i}(j),
\]
where $K$ is the layer-$b$ graph with the vertices covered by the recorded matching
deleted. Hence $V_b\ge B_{bi}B_{bj}$ by Lemma~\ref{lem:sna-shearer}, and for a medium
edge in layer one $V_1\ge r_1(r_1+T_1(u_{ij}))\ge d_*$, because the edge $ij$ is missing
from $K-i$. The raw indicator of $ij$ in either layer is independent of $\mathcal D_{ij}$:
by~\ref{it:sna-S-cond}, conditioning on $ij$ leaves the Shearer law on the edges that
avoid $i$ and $j$, which is also the unconditional law of those edges.

\paragraph{Copies, priorities, and shadows.}
Every real edge has up to three kinds of \emph{copies}; each copy carries a
\emph{priority} $\lambda\in(0,1]$ and a \emph{shadow rate} $d\in(0,1]$.
\begin{itemize}
\item A \emph{first draw} is a raw copy in layer one. It is always eligible and has
priority $1$.
\item A \emph{second draw} is a raw copy of a small or medium edge in layer two. It is
eligible if layer one has no edge at its endpoints. Its priority is $X=B_{1i}B_{1j}$ for
a small edge and $d_*$ for a medium edge.
\item A \emph{tail attempt} is a copy of a small edge generated by an independent clock,
described below. Its priority is $Vw$, where $w\in(0,1]$ is its normalized time.
\end{itemize}
The shadow rates are chosen so that the products $\pi d$ (raw rate times shadow rate)
reproduce the observations of Section~\ref{sec:sna-field}. For a small edge, the first
draw has $d=1$ (the average retention on $[0,p_1]$), and the second draw has $d$ equal to
the average retention $(\Upsilon(x_*)-\Upsilon(p_1))/(x_*-p_1)$ on $[p_1,x_*]$. For a
medium edge $\pi d=P_1(v)$ for the first draw and $\pi d=P_2(v)-P_1(v)$ for the second;
for a huge edge $\pi d=P_0(v)$ for the first draw. The \emph{shadow} of a copy is an
independent thinning of its raw occurrence with probability $d$. Shadows are used only in
the analysis and to define the marginal scores of Lemma~\ref{lem:sna-prio}.

Every eligible copy is either discarded or \emph{marked} with a \emph{label}, which is
either \emph{permanent} or one of the classes $1,\ldots,15$; a label is drawn as a
\emph{location} $x\in[0,.533]$, permanent on the permanent interval and of class $h$ on
the $h$th class interval. A marked copy is a \emph{winner}. Every vertex carries, for
each class, an independent \emph{activation bit} that equals one with probability
$\theta_h$. A winner is \emph{real} if it is permanent, or if it has class $h$ and both
activation bits of class $h$ are zero; in either case an additional independent thinning
may be applied. Labels and thinnings of different copies are independent given the raw
data. We require two conditions.
\begin{enumerate}[label=\textup{(C\arabic*)},leftmargin=3em]
\item\label{it:sna-C1} Given all raw data, every copy is real with probability at most
its shadow rate $d$. Given only its raw occurrence and the disjoint data, it is real
with probability at least $\lambda d$.
\item\label{it:sna-C2} For an edge of size $v$, the total unconditional probability, over
all its copies, of carrying a given label is at most $v$ times the length of that label's
interval.
\end{enumerate}
Condition~\ref{it:sna-C2} implies that at every vertex $v$ the probability of being an
endpoint of a permanent winner is at most $.218\,i_v$, and of a class-$h$ winner at most
$q\,i_v$, since winners form a matching (shown below) and loads add up.

The three kinds of copies use disjoint parts of the label intervals. A first draw takes
a uniform location in $[0,p_1]$, $[0,a_1(v)]$, or $[0,a_0]$ for small, medium, and huge
edges, and is then thinned so that its real probability equals $d$; this is possible
because the average retention on the location interval is at least $d$: for small edges
the interval is permanent, for medium edges $\Upsilon(a_1(v))\ge1/(B_1+v)=P_1(v)/v$
(checked by \texttt{sna\_medium.py}), and for huge edges $P_0(v)\le v\Upsilon(a_0)$.
Condition~\ref{it:sna-C2} holds because the raw rate is $v$ times the length of the
location interval. A small second draw is marked with probability $X/V_1\le1$ at a
uniform location in $[p_1,x_*]$; then given all raw data its real probability is at
most $d$, given its occurrence and the disjoint data it is $V_1\cdot(X/V_1)d=Xd=\lambda d$,
and its label probabilities are $p_2v\cdot X\cdot|I|/(x_*-p_1)=v|I|$ for a label
interval part $I$, since $x_*-p_1=p_2X$. Medium second draws use the reserved region
$[.26981,.533]$ and tail attempts of small edges use $[x_*,.533]$; their labels are
allocated below.

\paragraph{Tail attempts.}
For a small edge $e=ij$ of size $v$ put
\[
 k_e=\frac{h_{ij}}{1+1.36v},\qquad b_e=\chi_i+\chi_j-.48\,h_{ij}v .
\]
Each small edge has an independent Poisson clock of attempts with rate $k_ev$ in
\emph{elapsed time} $s$; its \emph{normalized time} is $t=b_es$ and $w=e^{-t}$. Attempts
are considered up to normalized time $11$; clocks keep running beyond that, until the
largest stopping time over all small edges, but later attempts only block. An attempt
is \emph{eligible} if both its endpoints are uncovered by both raw matchings and no
earlier attempt (in elapsed time) touching one of its endpoints had both of its own
endpoints uncovered by both raw matchings; even attempts that are discarded after
becoming eligible block later ones. Thus the eligible attempts form a matching, disjoint
from the raw matchings and hence from all other winners. The priority is $\lambda=Vw$ and
the shadow rate is
\[
 d(w)=\frac{\Upsilon(.533)-\Upsilon(x_*)}L\bigl[1+\breve a(2w-1)+\breve b(6w(1-w)-1)\bigr],\qquad
 \breve a=.60-.56e_*,\quad\breve b=.1+.215e_* .
\]
Since $x_*\ge x_2$, the tail mass $\Upsilon(.533)-\Upsilon(x_*)$ is below $.068$; the
bracket is positive and at most $1.76$ (check $e_*=0,1$), and $.068\cdot1.76<L$, so
$d(w)\in(0,1)$. Along decreasing $w$, priority times attempt intensity per unit size is
\begin{equation}\label{eq:sna-tail-intensity}
 \frac{\lambda k_ev\,ds}{v}=\frac{L\,|dw|}{(1+1.36v)(1-.48\,T_0v)} .
\end{equation}

Given an attempt at normalized time $t$ and the disjoint data, it is eligible with
probability $V_1V_2\exp(-s(k_ev+\Sigma'))$, where $\Sigma'=\sum'k_fu_f$ sums over the other
real small edges $f$ at $i$ or $j$ whose outside endpoint is uncovered by the recorded
matchings: earlier attempts on $e$ itself and on such edges $f$ are independent Poisson
events, and an outside endpoint covered by a disjoint edge cannot be free. Relative to
the priority, the eligibility probability is therefore $\lambda Z$ with
\[
 Z=\frac{V_1}X\,\frac{V_2}{Y_*}\,e^{tB},\qquad B=1-\frac{k_ev+\Sigma'}{b_e}.
\]
By~\eqref{eq:sna-hazard-sum} and $k_f\le h_f$, we have $k_ev+\Sigma'\le \chi_i+\chi_j-h_{ij}v\le b_e$,
so $0\le B\le1$ and $Z\ge1$.

\begin{lemma}\label{lem:sna-EB}
$\Ex{B}\ge.317$, where the expectation is over the disjoint data.
\end{lemma}

\begin{proof}
Let $\varsigma_i=\varsigma(X_i)$ and
$\hat g_{ik}=\chi_i+\varsigma_i(1/X_k-(1-X_i)/p_1)-.00006$. The rounding in~\eqref{eq:sna-Xrec}
costs at most $6\cdot2\cdot10^{-6}/p_1<.000059$ in the summation leading
to~\eqref{eq:sna-hazard-sum}, so $\sum_ku_{ik}\hat g_{ik}\le \chi_i$, and $\hat g_{ik}\ge h_{ik}$
by~\eqref{eq:sna-hazard}. Consider an outside neighbor $k$ of $i$ or $j$. In layer $b$,
every edge of $k$ other than those to $i,j$ is present with probability at least $p_b$
times its size (medium rates satisfy $a_1\ge p_1$ and $a_2\ge p_2$, and huge edges are
replaced by auxiliary edges of rate $p_2$ in layer two), and the padded sizes at $k$ sum
to one. Hence if $k$ has small edges of sizes $x$ to $i$ and $y$ to $j$ (zero if absent),
it is uncovered by the recorded matchings with probability at most
\[
 U(x,y)=\bigl(1-p_1(1-x-y)\bigr)\bigl(1-p_2(1-x-y)\bigr).
\]
The program \texttt{sna\_poly.py} certifies
$U(x,y)\bigl(\tfrac{10x}{1+1.36x}+\tfrac{y}{1+1.36y}\bigr)\le.66(10x+y)$ on $[0,l]^2$.
Since $h_{ik}/h_{jk}\in[1/10,10]$ by the ratio bound in~\eqref{eq:sna-hazard} (both share
the vertex $k$), the expected contribution of $k$ to $\Sigma'$ is at most
$.66(x\hat g_{ik}+y\hat g_{jk})$, by linearity in that ratio. If instead $ik$ is small of
size $x$ and $jk$ is large of size $y$, the probability is at most $U(x,\min(y,.57))$ (for
huge $y$ the layer-two replacement at $k$ is disjoint from $ij$), and
\texttt{sna\_mixed.py} certifies
\[
 x\Bigl(\frac{U(x,Y)\,h_{ik}}{1+1.36x}-.66\,\hat g_{ik}\Bigr)\le.022\,\chi_iY,\qquad Y=\min(y,.57),
\]
using $Y\le(\overline X+2\cdot10^{-6}-X_k)/(\overline X-\underline X)$ from~\eqref{eq:sna-Xrec},
convexity in $Y$, cubic Bernstein coefficients in $x$, and the interpolation bounds of
the rate table. Summing over $k$, and using that the large load at each endpoint is at
most one,
\[
 \Ex{k_ev+\Sigma'}\le.66\,(\chi_i+\chi_j-2h_{ij}v)+.022\,(\chi_i+\chi_j)+\frac{h_{ij}v}{1+1.36v}\le.683\,b_e,
\]
where the last step uses $h_{ij}\le \chi_i+\chi_j$ and $v\bigl(1/(1+1.36v)-.99216\bigr)\le.001$
on $[0,l]$.
\end{proof}

\paragraph{Allocating labels under random vacancy.}
Medium second draws and tail attempts receive labels in the reserved regions according
to their conditional eligibility. For a medium second draw put $Z=V_1/d_*\ge1$; for a
tail attempt use the $Z$ above. In both cases the copy is eligible, given its occurrence
and the disjoint data, with probability $\lambda Z$. Measure the copies of an edge by
$dM=\lambda\,d\Prb[\text{raw}]/v$, the expected raw count per unit size weighted by
priority; thus $M=d_*a_2(v)$ for a medium second draw, and $dM$ is given
by~\eqref{eq:sna-tail-intensity} for tail attempts. For a class $h$ let $m_h$ be the
length of the reserved part of its interval and $\varrho_h=(1-\theta_h)^2$ its retention.

\begin{lemma}\label{lem:sna-allocation}
Suppose that, for $y=0$ and for every $y\in\{\varrho_1,\ldots,\varrho_{15}\}$,
\begin{equation}\label{eq:sna-allocation}
 \int\Ex{[d-yZ]_+}\,dM\le\sum_hm_h[\varrho_h-y]_+ ,
\end{equation}
where the expectation is over the disjoint data. Then, if $Z$ takes finitely many
values, there are label probabilities depending on the copy and its value of $Z$ under
which every eligible copy is real with probability exactly $d/Z$ given all raw data, and
the reserved label probabilities satisfy~\ref{it:sna-C2}. Consequently the copies
satisfy~\ref{it:sna-C1}.
\end{lemma}

\begin{proof}
Inequality~\eqref{eq:sna-allocation} holds for every $y\ge0$: the left side is convex
in $y$, the right side is affine between consecutive knots among $0$ and the
$\varrho_h$, and beyond the largest knot the right side vanishes while the left side is
nonincreasing. At each state, an eligible copy must buy a mixture of labels,
including a free discard of retention zero, with average retention $d/Z$; the usage of
a label is charged against the measure $Z\,dM$ times the probability of the state. In
particular, taking $y=\max_h\varrho_h$ shows that $d/Z\le\max_h\varrho_h$ almost surely.
For nonnegative prices on the labels, the cheapest mixture with average retention $x$
costs $\varphi(x)$, the lower convex envelope of the origin and the priced points
$(\varrho_h,\text{price}_h)$. This function is a nonnegative combination of the hinges
$[x-y]_+$ with $y$ among the knots, so by~\eqref{eq:sna-allocation} its integral against
$Z\,dM$ is at most $\sum_hm_h\varphi(\varrho_h)\le\sum_hm_h\,\text{price}_h$. By
separation of the compact convex set of achievable usage vectors from the box of
budgets, some allocation respects all budgets. Given its occurrence and the disjoint
data, a copy is then real with probability $\lambda Z\cdot d/Z=\lambda d$, and given all
raw data with probability at most $d/Z\le d$.
\end{proof}

\paragraph{Medium second draws.}
In either layer, the mean of the conditional vacancy over the disjoint data is, by
inclusion--exclusion and~\ref{it:sna-S-moments},
\begin{equation}\label{eq:sna-vacancy-mean}
 \Ex{V_b}=(1-A)(1-B)-\pi_{ij}-\sum_k\pi_{ik}\pi_{jk},
\end{equation}
where $A$ and $B$ are the sums of the raw rates of the other edges at $i$ and $j$. For a
medium edge of size $v\in(l,.29]$ we have $d_*\le V_1\le1-va_1(v)\le.929$ by the ratio
recursion, and $\Ex{V_1}\ge.527$. To verify the latter put $n'=1-v$. In layer one, rates
per unit size are at most $.27$ for small and medium edges and $a_0<.306$ for huge edges.
If neither endpoint has a huge edge, then $A,B\le.27n'$, and the common sum is at most
$.27^2n'/2$ because $xy\le(x+y)/4$ for sizes $x,y$ meeting at one vertex. If both
endpoints have huge edges, of sizes $x$ and $y$, these go to distinct outside neighbors,
$A\le.205n'+.101x$ (the remaining load $n'-x<l$ is small), similarly for $B$, and the
common sum is at most $.306\cdot.205\cdot.736(2n'-x-y)$, charging each pair to its
nonhuge member. With one huge edge of size $x$, use the same bound for $A$, $B\le.27n'$,
and a common sum at most $.306\cdot.27/4+.205\cdot.27\cdot.57(n'-x)$. In all cases
$\pi_{ij}\le.27v$, the resulting lower bounds decrease in the huge sizes, so we may
substitute $n'$ for them, and the bounds then increase with $v$ and exceed $.527$ at
$v=l$.

We now verify~\eqref{eq:sna-allocation} for medium second draws, for which $M=d_*a_2(v)$
and $Md=d_*(P_2(v)-P_1(v))/v$. If $Md\le\Upsilon(.26981+M)-\Upsilon(.26981)$, then
$Z\ge1$ and Jensen's inequality on the first reserved interval of length $M$ give the
claim. Otherwise the program checks $v\le.29$ and bounds the left side
of~\eqref{eq:sna-allocation} by the chord of the convex decreasing hinge between the
vacancy endpoints $d_*$ and $.929$ with mean $.527$. The zero knot holds by
$Md\le\Upsilon(.533)-\Upsilon(.26981)$. The program \texttt{sna\_medium.py} performs
these checks on intervals of length $10^{-4}$ of $v$, using a lower bound for $M$ and an
upper bound for $Md$ on each interval.

\paragraph{Means of vacancies at small edges.}
For a small edge $ij$, let $\mathfrak a_i$ be the large load at $i$ and let $\mathfrak H$
be the sum of the huge loads at $i$ and $j$. In the order small, medium, huge, the rates
per unit size are at most $(.205,.270,.3055)$ in layer one and $(.175,.257,.175)$ in
layer two, the last entry referring to the replacement edges; for $a_2$ this follows by
convexity of $T_2(r_2+T_2)/v$ and a test at the endpoints. The common sums in
\eqref{eq:sna-vacancy-mean} are bounded by charging every incident edge its size times
the coefficients $(.00555,.01823,.0225)$ in layer one and $(.00405,.01652,0)$ in layer
two: for two sizes $x,y$ meeting at an outside vertex with coefficients $c,c'$ it
suffices that $c/y+c'/x$ dominates the product of the rates, which is checked at the size
maxima ($.264$, $.57$, $1$), with $4c$ for two medium edges and the minimum at $x=.43$,
$y=.57$ for a medium and a huge edge in layer one. Expanding the products with the full
incident lists, and noting that removing the tested edge raises both vacancy factors by
$\pi_{ij}$, which covers the subtraction of $\pi_{ij}$ since the factors sum to more than
one, we obtain
\begin{align*}
 \Ex{V_1}&\ge(.795-.065\mathfrak a_i)(.795-.065\mathfrak a_j)-.00555(2-\mathfrak a_i-\mathfrak a_j)\\
 &\quad-.01823(\mathfrak a_i+\mathfrak a_j)-(.0355\cdot.795+.00427)\mathfrak H,\\
 \Ex{V_2}&\ge(.825-.082\mathfrak a_i)(.825-.082\mathfrak a_j)-.00405(2-\mathfrak a_i-\mathfrak a_j)\\
 &\quad-.01652(\mathfrak a_i+\mathfrak a_j)+(.082\cdot.743+.01652)\mathfrak H .
\end{align*}
Consequently
\begin{equation}\label{eq:sna-normalized-means}
 \Ex{V_1/X}\ge A_0-.080\,\mathfrak H,\qquad \Ex{V_2/Y_*}\ge D_0+.126\,\mathfrak H,
\end{equation}
with $(A_0,D_0)=(1.223,1.122)$ if neither $X_i$ nor $X_j$ is at most $r_1$,
$(1.207,1.122)$ if one is, and $(1.188,1.111)$ if both are. To see this, the coefficients
of $\mathfrak H$ follow from $X\ge r_1^2$ and $Y_*\le\overline S^2$. For the rest, replace
$\mathfrak a_i$ by $\min\bigl(1,(\overline X-X_i)/(\overline X-\underline X)\bigr)$, at a cost
below $.000006$ by~\eqref{eq:sna-Xrec}; raise the loads at floored endpoints to one; at
unfloored endpoints write $X_i=\overline X-(\overline X-\underline X)\mathfrak a_i$ with
$0\le\mathfrak a_i\le(\overline X-r_1)/(\overline X-\underline X)$; and subtract the claimed
multiple of $X$, or of each branch of $Y_*$, from the corresponding numerator. The
differences are bilinear, and substitution at the corners leaves more than $.0001$ in all
cases.

\paragraph{Upper tails of vacancy.}
In layer one put $\mathsf P=.205$, $\mathsf D=.306$, $\mathsf K=.77$, and
$\mathsf U=.0265$; in layer two put $\mathsf P=.175$, $\mathsf D=.257$, $\mathsf K=.84$, and
$\mathsf U=.0131$. We claim $\Ex{[V_b-\mathsf K]_+}\le\mathsf U$. Group the
other sizes at the two endpoints by outside neighbor, with totals $s_k\le1$ and sum
$N'=2-2v$, and let $\mathsf W$ be their total weight on vertices covered by the recorded
matching. Expanding $V_b=R_K(i)R_{K-i}(j)$ at both endpoints, bounding the child ratios by
one, and using the arithmetic mean gives
\[
 V_b\le\bigl(D'+\mathsf P\mathsf W/2\bigr)^2-\mathsf Pv\le D'^2+q'\mathsf P\mathsf W-\mathsf Pv,
 \qquad D'=1-\mathsf PN'/2,\quad q'=(1+D')/2 .
\]
With $j_*=\sum_ks_k^2/N'$, we have $\Ex{\mathsf W}\le\mathsf DN'(1-j_*)$ and
$\operatorname{Var}\mathsf W\le2\mathsf DN'j_*(1-j_*)$: a neighbor $k$ is covered with
probability at most $\mathsf D(1-s_k)$, and for distinct neighbors the covariance of the
coverage events is at most the probability of their common edge, by independence on
disjoint edge sets. For an affine upper bound $\mathsf Y$ of $V_b$ with mean at most
$\mathsf M$ and variance at most $\mathsf V$,
$\Ex{[\mathsf Y-\mathsf K]_+}\le\mathsf U$ follows from $4\mathsf U(\mathsf U-\mathsf M+\mathsf K)\ge\mathsf V$,
by writing the positive part as half the sum of the argument and its absolute value and
applying the Cauchy--Schwarz inequality; \texttt{sna\_poly.py} checks this inequality.

\paragraph{The allocation check for tail attempts.}
Replace $dM$ by $L\,|dw|$ on all of $[0,1]$; this increases the left side
of~\eqref{eq:sna-allocation}, because $(1+1.36v)(1-.48T_0v)\ge1$. The zero knot holds with
equality, since the bracket in $d(w)$ integrates to one and the reserved region
$[x_*,.533]$ carries retention mass $\Upsilon(.533)-\Upsilon(x_*)$. For a positive knot $y$
divide by $y$. Split $\vartheta\in[0,1]$ into $1000$ equal intervals and use on each the
endpoint values that make the check harder (the smaller $X$ and $Y_*$ as denominators,
the smaller $L$, the larger tail mass, and the shorter reserved lengths). For each
normalized vacancy $V_1/X$ and $V_2/Y_*$, use a three-point substitute law on
$\{1,\mathsf K/\mathsf M_0,1/\mathsf M_0\}$, where $\mathsf M_0$ is the denominator, with mean the lower
bound~\eqref{eq:sna-normalized-means} (with $\mathfrak H=0$, which is allowed) and as much
mass at the top point as permitted by the mean and by $\mathsf U/(1-\mathsf K)$. Contracting toward
one, interpolating onto the knots, and moving mass outward with the mean preserved shows
that this substitute decreases the expectation of every nondecreasing concave function;
because the two vacancies are independent, the substitutions can be made successively
for nondecreasing concave functions of their product. Write $\mathsf x$ for the normalized
product and $d'=Ld(w)/y$. In the hinge $[d'-L\mathsf xe^{tB}]_+$ first lower $t$ to the grid
value. For any $j\ge0$, adding $LjtB$ gives the upper bound
\[
 [d'-L\mathsf xe^{tB}]_++LjtB\le\max\{d'-Lf_j(\mathsf x),\ Ljt\},\qquad f_j(\mathsf x)=\mathsf x-\frac{(j-\mathsf x)_+^2}{2\mathsf x},
\]
by $e^{\varkappa}\ge1+\varkappa+\varkappa^2/2$ and minimizing the quadratic over $\varkappa\ge0$; the right side is
nonincreasing and convex in $\mathsf x$. Taking expectations and subtracting
$.317Ljt$ (Lemma~\ref{lem:sna-EB}) bounds the hinge; the program uses the least of these
bounds over $j\in\{0,.1,\ldots,2.2\}$ and the trivial bound $[d'-L]_+$. It splits $w$ into
$2000$ intervals, bounds $t=-\log w$ from below by right sums for $1/w$, and bounds the
concave quadratic bracket by its endpoint maxima plus $4/(8\cdot2000^2)$. The programs
\texttt{sna\_law.py} and \texttt{sna\_cap.cpp} carry out the check in exact integer
arithmetic at scale $10^8$, with all roundings in the safe direction; the least surplus is
$2066$ units.

\paragraph{Comparing additive shadow masses.}
For a threshold $z\in[0,1]$ and a real edge $e$, let $A_e(z)$ be the sum of $\pi d$ over
the copies of $e$ of priority at least $z$ (for tail attempts, the integral of the
corresponding density), and let $A_e^*(z)=a_i(u)_e$ for the last group $i$ of
Section~\ref{sec:sna-field} with $\lambda_i\ge z$. For large edges the two agree by
construction: the first draw has priority $1$ and the medium second draw priority
$d_*$, which is the priority of the inserted group, where the type changes from $1$
to $2$. Now let $e$ be small of size $v$. Then $A_e(0)<1$: the first two draws
contribute at most $.38v$, and the tail contributes at most
$v\cdot\frac{.070}{C_*}\bigl(11(1-\breve a-\breve b)+2\breve a+3\breve b\bigr)$, by integrating the
bracket of $d(w)$ against $dw/w$ over $[e^{-11},1]$; checking $e_*\in\{0,1\}$ and
$v\le l$ gives $A_e(0)<.88$. We show
\begin{equation}\label{eq:sna-upper-integral}
 \int_{z_0}^1A_e(z)\,dz\ \ge\ \int_{z_0}^1A_e^*(z)\,dz\qquad\text{for every }z_0\in[0,1].
\end{equation}
Both sides are sums over copies, or groups, of the increment of the coordinate times
$[\lambda-z_0]_+$; dividing by $v$, we compare \emph{weighted masses}
$(\text{increment}\times\lambda)/v$ placed at priority $\lambda$, each counting with
factor $[1-z_0/\lambda]_+$. On the physical side, the first two draws have weighted
masses $p_1$ and $\Upsilon(x_*)-p_1$ at priorities $1$ and $X$, and the tail has weighted
density $\frac{\Upsilon(.533)-\Upsilon(x_*)}{(1+1.36v)(1-.48T_0v)}\,\mathrm{br}(w)\,dw$ at
priority $Vw$, by~\eqref{eq:sna-tail-intensity}, where $\mathrm{br}$ is the bracket in $d(w)$.
On the reference side, a time increment $d\tau$ of a group contributes weighted mass
at most $e^{-v\tau}d\tau$ times its priority, that is, $\kappa e^{-v\tau}$ times its
mass. Since the tail priorities of the reference are at most $C_*$, the first two
physical masses suffice if $z_0>C_*$, because $x_*\ge x_2$ and $X\ge r_1^2$.

So let $z_0=C_*w$ with $w\le1$, and write $T=\Upsilon(.533)-\Upsilon(x_2)$ and
$J=\Upsilon(x_2)-p_1=.05955\ldots$. First take the limit $v=0$, and ignore the factor
$\kappa$, the rounding of times, and the truncation of the attempts at normalized time
$11$. The reference then consists of $p_1$ at priority $1$, $J$ at $r_1^2$, and the
density $T(.3+1.8u-.6u^2)\,du$ at priorities $C_*u$, $0<u<1$; this is the bracket with
$(\breve a,\breve b)=(.6,.1)$. The physical side moves the mass $\Upsilon(x_*)-\Upsilon(x_2)$
from the tail to the second draw. This mass is at least $\mathsf d=.46\,p_2\cdot.089\,e_*$,
because the slope of $\Upsilon$ is at least $.46$ below $.30$ and
$x_*-x_2=p_2(X-r_1^2)\ge.089\,p_2e_*$. For a lower bound we move only $\mathsf d$ and
place it at priority $X'=r_1^2+.089e_*\le X$; note $X'>V$. For a unit mass with
bracket density at priorities $\Lambda u$, $0<u<1$, the weighted loss at threshold
$z_0=y\Lambda$ is
\[
 \int_0^1\mathrm{br}(u)\min(1,y/u)\,du=y\bigl(1+\breve a+2\breve b-(1-\breve a-\breve b)\log y-(\breve a+3\breve b)y+\breve by^2\bigr).
\]
Subtracting the physical losses from the reference losses, with $y=w$ on the reference
side and $y=C_*w/V$ on the physical side, and using for $\log(V/C_*)$ the upper bound
by its Taylor polynomial of degree five about one, gives a lower bound
$w(\mathsf A+\mathsf B\log w+\mathsf Mw+\mathsf Nw^2)$ whose coefficients are explicit
rational functions of $e_*$. The program \texttt{sna\_poly.py} certifies
$0\le\mathsf B\le.01$, $\mathsf A\ge8\mathsf B$, and $\mathsf M+\min(0,\mathsf N)\ge-.9\mathsf A$
for $e_*\in[0,1]$. Hence for $w\in[.001,1]$ the expression is at least
$\mathsf Bw\bigl(8(1-.9w)+\log w\bigr)\ge0$, by concavity and the two endpoints; for
$w<.001$ it is at least $\mathsf Bw(7.9928+\log w)\ge-.01e^{-8.9928}>-.0000013$. The
truncation at normalized time $11$ removes at most $.068\cdot.647\cdot e^{-11}<.0000008$,
since the bracket is at most $.647$ near $w=0$.

Now let $v>0$. Multiplying the physical tail by $(1+1.36v)(1-.48T_0v)\le1+1.128v$
restores the limiting physical tail exactly; on the first two groups the same
multiplier applies to both sides, so their limiting advantage persists. The second
reference group falls short of its undiscounted weighted mass by
$(1-\kappa)J(1-r_2^2)>.0000022$ at every threshold $z_0\le C_*$, which covers the two
small errors above. The exponential factors $e^{-v\tau}$ of the first two reference
groups, together with the multiplier, save at least
\[
 v(1-w)\Bigl(\frac{p_1^2}2+.9999J\Bigl(p_1+\frac{.9999J}{2r_1^2}\Bigr)\Bigr)>.037\,v(1-w)
\]
when $w<1$: the multiplier is at least $1+.7v$, the times are below $.36$, and
$e^{v\tau}\ge1+v\tau$, so the multiplier times $1-e^{-v\tau}$ is at least $v\tau$ on
these groups, while the weighted duration of the second group is at least $.9999J$.
For the reference tail, the possible increase over the limiting calculation is at most
$.037v(1-w)$: we have $(1+1.128v)e^{-v\tau}\le1+(1.128-\min(\tau,1))v$, the factor
$[1-z_0/\lambda]_+$ is at most $1-w$, and \texttt{sna\_poly.py} bounds the integral of
$1.128-\min(\tau,1)$ against the reference tail mass by $.03576$. For this bound the
reference times are computed from below: parametrizing every tail group by its
cumulative undiscounted mass, the time per unit mass is at least $.99992/(C_*u)$, since
priorities use lower endpoints, $\kappa=.99993$, and rounding down loses less than a
relative $10^{-5}$ (every unrounded advance exceeds $10^{-6}$). This
proves~\eqref{eq:sna-upper-integral}, with slack above $10^{-8}v$ for $z_0\le C_*$.

\paragraph{Finite trials and the cap.}
The clocks are implemented by finite trials. Fix a sufficiently fine rational mesh
$\Delta$ of elapsed time. In every step, each small edge has an independent trial with
probability $k_ev\Delta/(1+k_ev\Delta)$, through normalized time $11$ and then as
blocking trials through the largest stopping time; within a step the trials are
ordered by edge name. A trial is eligible if both endpoints are uncovered by both raw
matchings and no earlier trial at an endpoint had both of its endpoints uncovered. The
priority and shadow rate use $Vw$ and $d(w)$ at the right endpoint of the step, with $w$
approximated from below by fixed positive rationals. Given its occurrence and the
disjoint data, a trial is then eligible with probability $V_1V_2$ times the product of
the failure probabilities of the earlier trials at its endpoints whose outside
endpoints are uncovered. Since $b_e$ and the priorities are bounded below by positive
constants and the integrands are Lipschitz, the divided integrals converge uniformly
as $\Delta\to0$, so~\eqref{eq:sna-upper-integral} and $A_e(0)<1$ survive for a fixed
sufficiently small $\Delta$ depending only on absolute constants; for $z_0>C_*$ the tail
is not needed. Only constant precision is needed, since $v\le l$ and the grid parameters
take finitely many values.

Finally, \emph{cap} each profile $A_e$: retain the priority-weighted increments in
decreasing order of priority until the total $\int_0^1A_e^*$ is reached, retaining the
last one partially, and reduce the shadow rates of the cut copies accordingly by
thinning their reality, leaving labels unchanged. In the capped range the difference of
the two sides of~\eqref{eq:sna-upper-integral} is concave in $z_0$ with nonnegative
endpoint values, so the inequality persists, now with equality at $z_0=0$. Replacing
coordinates one at a time then gives
\begin{equation}\label{eq:sna-profile}
 \int_0^1F_g(A(z))\,dz\ \ge\ \sum_i\gamma_iF_g(a_i(u)).
\end{equation}
Indeed, when one coordinate is replaced, the partial derivative of $F_g$ in that
coordinate, evaluated along $z$, is a nondecreasing step function of $z$, because the
other coordinates decrease with $z$ and $F_g$ has diminishing returns. Its constant
part integrates against a difference of total zero, and each upward jump at $z_0$
multiplies the nonnegative difference $\int_{z_0}^1(A_e-A_e^*)$.

\paragraph{Finite label rules.}
The label rules must be computable. Fix $\xi=\varepsilon/1000$. We allow the lower
bound in~\ref{it:sna-C1} to be multiplied by $1-10\xi$, while its upper bound
and~\ref{it:sna-C2} remain exact. All choices of this paragraph precede the cap and are
uniform over actions.

For every medium second draw or tail trial, the rule uses a finite \emph{state}
determined by the disjoint data and a private coin. Its value $Z'$ is a rational upper
bound on both the ideal ratio $Z$ (throughout the step) and the exact finite
eligibility ratio, and both ratios lie within a factor $1+\xi$ of $Z'$. Such states
exist uniformly: $b_e$ is bounded away from zero and the incident rate sums are bounded,
so $\log(1+x)=x+O(x^2)$ gives a uniform $O(\Delta)$ error in the exponent, including for
the partially ordered step; and all ratios are bounded above and away from zero. The two
layer ratios are approximated by truncating the recursion~\eqref{eq:sna-ratio} at a
constant depth and returning one at the cutoff; the truncated ratios remain between
the same lower bounds and one by induction, and the error contracts by a factor below
$.306/.646^2<.74$ per level. The exponent is a weighted sum over uncovered outside
vertices of products of two indicators; deterministic constants such as logarithms of
failure probabilities are approximated with error proportional to the edge size, and
scalar operations on their compact ranges by continuous piecewise-linear functions
with rational breakpoints. After an upper safety margin, the value is randomly
interpolated onto the two adjacent points of a fixed fine grid. Thus the state
probabilities are continuous functions, with a uniform modulus of continuity, of the
computed quantities, and all numbers are rationals with polynomially bounded
denominators.

For each edge, solve the finite label problem with demand $(1-3\xi)d/Z'$ in each state
and usage weights $\pi\lambda Z'/v$ times the state probabilities. It is feasible with
budgets reduced by the factor $1-\xi$: with demand $(1-\xi)d/Z'$ at full budgets, the
hinge test~\eqref{eq:sna-allocation} holds because for medium draws it is dominated by
the ideal test, and for tail trials $\pi\lambda/v$ is at most the integrated mass of the
step and $(1-\xi)d$ at the right endpoint is at most the continuous $d$ throughout a
sufficiently fine step; then scale down. The state probabilities are estimated by
independent preliminary simulations with upper confidence bounds of sufficiently small
constant additive error; this costs at most $\xi$ times each positive budget, because
the numbers of states and trials per edge and $\sum\pi\lambda Z'/v$ are bounded by
constants and the positive reserved lengths are bounded below. By Hoeffding's
inequality and a union bound, all estimates succeed except with probability
$\varepsilon$ after polynomially many simulations; we condition on success and use fresh
randomness afterwards. The constant-dimensional linear program is solved by vertex
enumeration over short rationals; a state whose demand exceeds the largest available
retention has probability zero by the hinge test and is assigned a discard. The
resulting rules satisfy~\ref{it:sna-C2} and both bounds of~\ref{it:sna-C1} with the
allowed loss, because the true eligibility ratio lies between $Z'/(1+\xi)$ and $Z'$.

\paragraph{Stability.}
For a vertex $v$, consider the indicator that $v$ is an endpoint of a winner with a
given label, or the indicator that $v$ is an endpoint of no winner.

\begin{lemma}\label{lem:sna-stability}
For every fixed $\nu>0$ there are numbers $C_{ij}\ge0$ with
$\sup_i\sum_jC_{ij}=O_\nu(1)$, uniformly over inputs, actions, and fitted label rules,
such that the absolute covariance between any two of the above indicators at vertices
$i$ and $j$ is at most $\nu+C_{ij}$.
\end{lemma}

\begin{proof}
Condition on all raw indicators and average over the private coins. The conditional
mean at a vertex is a sum, over the copies at the vertex, of their eligibility
indicators times their label probabilities (or one minus such a sum). Given the raw
data, the private coins of different copies are independent, so conditional
covariances vanish except on the diagonal and at the two ends of one eligible copy;
since eligible copies form a matching, this contributes at most $2$ to every row sum.
It remains to bound the covariances of the conditional means.

Every summand carries the raw occurrence of its copy. Its vacancy tests in the two
layers are products of factors of the form one minus the sum of the raw indicators at a
vertex. A tail test further excludes every earlier trial at an endpoint with free
outside endpoint, and its indicator is a product of one minus such events. Truncate the
inclusion--exclusion expansion of this product after degree $k$. Multiplied by the raw
occurrence, the expected absolute error is at most the occurrence probability times
$\sum_{j>k}D^j/j!$, where $D$ bounds the total mean of the other trials at the
endpoints, because those trials are independent of the copy and all vacancy factors lie
in $[0,1]$. The truncation also has small root mean square error for the whole sum at
a vertex: if $N'$ trials occur at the vertex and $N''$ other trials touch a given one,
the squared error is at most $N'$ times the sum over occurring trials of
$4^{N''}\1[N''>k]$; conditional on the trial, $N'\le1+N''$, and $N''$ is a sum of
independent indicators with bounded mean, so the expectation tends to zero uniformly in
$k$.

Next approximate each label probability, uniformly, by a polynomial in the quantities
computed locally: continuous functions on compact intervals have uniform polynomial
approximations (for instance Bernstein polynomials), weighted sums in the truncated
recursion have bounded absolute weight sums, so errors stay small at fixed depth, and
presence in a deleted graph is tested by one minus a sum of incident raw indicators.
The interpolation probabilities of the states are continuous with coefficients bounded
by one, so no discontinuous test on a computed vacancy occurs. By the moment bound,
the approximation has arbitrarily small root mean square error after summation at a
vertex. By the Cauchy--Schwarz inequality, replacing every conditional mean by its
approximation changes each covariance by at most $\nu$.

Expand the resulting polynomials. Every term is indexed by a connected pattern rooted
at the vertex, of bounded size and of finitely many shapes; each step to a summed
neighbor contributes either a deterministic weight bounded by a constant times the
size of the edge or a raw indicator on that edge, and coefficients are bounded.
Repeated raw factors are counted once. By~\ref{it:sna-S-moments} and the independence
of the two layers, the expected absolute value of a term is at most a constant times
the product of its deterministic weights and of the raw probabilities of its distinct
raw edges. Summing over the patterns at a fixed root along a spanning tree, removing
leaves one at a time and using that the sizes at every vertex sum to at most one
(including auxiliary edges and the constant number of copies), gives a bound $O(1)$.
Terms on disjoint vertex sets are independent by~\ref{it:sna-S-cond}. For two terms
sharing a vertex, the absolute covariance is at most twice the same product bound for
their union, which is connected; for a fixed first root the same tree summation, with
the second root as a free index, bounds the row sum. This defines $C_{ij}$ and proves
the lemma.
\end{proof}

\paragraph{Pruning.}
The first matching keeps the real winners whose estimated marginal value is positive.

\begin{lemma}\label{lem:sna-prio}
There is a random set $T$ of real winners, computable in polynomial time and linear
space, with
\[
 \Ex{g(T)}\ \ge\ \sum_i\gamma_iF_g(a_i(u))-\varepsilon\OPT .
\]
Moreover, forcing any activation bits to one, with all other randomness fixed, can only
shrink $T$.
\end{lemma}

\begin{proof}
Use the capped shadow rates and order all copies by decreasing priority, with ties
broken deterministically. For a copy $c$ of an edge $e$, let $\mu_c$ be the expected
marginal $g(e\mid\cdot)$ with respect to the union of the shadows of the earlier copies
of edges disjoint from $e$, given all raw indicators; it depends only on the disjoint
data. The set $T$ consists of the real winners $c$ with $\mu_c>0$ (in the algorithm,
with positive estimate of $\mu_c$). Given the raw data, realities are independent over
copies with probabilities at most the shadow rates, by~\ref{it:sna-C1}, so we may couple
them below independent shadows. The earlier winners kept in $T$ are disjoint from a kept
edge and hence contained in its disjoint shadow context, and the reality of the copy is
independent of that context given the raw data. By diminishing returns and the lower
bound in~\ref{it:sna-C1},
\[
 \Ex{g(T)}\ \ge\ (1-10\xi)\sum_c\lambda_c\pi_cd_c\,\Ex{[\mu_c]_+},
\]
where the raw occurrence of $c$ is independent of the disjoint data.

For every threshold $z$, the sum of $\pi_cd_c\Ex{[\mu_c]_+}$ over the copies of priority
at least $z$ is at least $F_g(A(z))$. To see this, insert after each shadow an
independent \emph{virtual} copy of the same edge: if the earlier copies of the edge have
union probability $P$, the virtual copy has probability $P\pi d/((1-P)(1-\pi d))$,
which is valid since $P+\pi d\le A_e(0)<1$, and the new union probability is
$P+\pi d$. Telescope $g$ over the augmented sequence. A first inclusion of an edge at
this step, by the real shadow or the virtual copy, has probability $\pi d$ and is
independent of the earlier disjoint shadows by~\ref{it:sna-S-cond}, and its marginal is
at most the marginal with respect to the earlier disjoint shadows, ignoring all virtual
copies; so the telescoping sum is at most the score sum. Replacing each Shearer layer
by independent draws with the same marginals can only decrease the expected value of the
augmented union, by~\ref{it:sna-S-sub} applied with the other layer fixed, and after the
replacement the union is an independent set with marginals $A(z)$, of expected value
$F_g(A(z))$. Since $\lambda_c=\int_0^1\1[\lambda_c\ge z]\,dz$, integrating over $z$
and using~\eqref{eq:sna-profile} gives
$\sum_c\lambda_c\pi_cd_c\Ex{[\mu_c]_+}\ge\sum_i\gamma_iF_g(a_i(u))$.

The algorithm estimates $\mu_c$ before activation, by independent simulations of the
shadows and the history that use only the disjoint data and fresh randomness, with
expected absolute error at most $\varepsilon\bar f/(4K_cN)$, where $K_c$ is a constant
bounding the number of copies per edge; the range and rounding arguments are those of
Section~\ref{sec:sna-opt}. A wrong sign costs at most the absolute error, even for a
negative mean, by the conditional marginal comparison above. The score sum times
$1-10\xi$ is at most $\Ex{g(T)}\le\OPT$, because
$g(T)\le f(T)-f(T\cap R_\sigma)\le f(T)\le\OPT$ by submodularity and nonnegativity.
Hence the multiplicative loss $10\xi$ and the estimation errors cost at most
$\varepsilon\OPT$ in total. The signs use no activation bits, so forcing bits to one only
removes real winners from $T$.
\end{proof}

\subsection{Greedy scans with predicted vacancies}\label{sec:sna-greedy}

The completion is rounded by a greedy scan whose attempt probabilities divide the
target rates by the predicted probabilities that the endpoints are still free. This
subsection proves the properties of such scans that the comparison with the history
needs. The idea of predicted vacancies is due to Ma, MacRury, and Nuti~\cite{smaMMN} and
Blikstad, Svensson, Vintan, and Wajc~\cite{dmaBSVW}; here the weights are tiny, of order
$p$, and we need in addition that the scan is insensitive, in total variation, to the
deletion of one or two vertices.

\paragraph{The scan.}
Fix a constant $\eta\in(0,1/100)$, put $\tau=1-\eta$ and $R=\eta^{-2}$, and let $p$ be
sufficiently small in terms of $\eta$; constants in $O(\cdot)$ may depend on $\eta$. Let
$H$ be a simple graph with \emph{potential weights} $s_i\in[0,600p]$ on its edges whose
sums at every vertex are at most $25$. Order the edges in $\lceil800R\rceil$
consecutive \emph{groups} such that every group has potential weight at most $1/(8R)$ at
every vertex. Such an order exists and can be found greedily: assigning edges one by
one to a group in which both endpoints currently have weight at most $1/(16R)$ works:
each endpoint has weight above $1/(16R)$ in fewer than $25\cdot16R=400R$ groups, so a
suitable group among the $\lceil800R\rceil$ exists, and the weight of one edge is at most
$600p\le1/(16R)$. The order is fixed before the rates below are chosen. For rates
$0\le z_i\le s_i$ with sums at most one at every vertex, the \emph{scan} omits the edges
with $z_i=0$ and, in the fixed order, puts $t_i=\tau z_i$ and
\[
 q_v(i)=1-\sum_{l<i,\ l\ni v}t_l,\qquad h_i=\frac{t_i}{q_v(i)\,q_w(i)}\qquad(i=vw).
\]
Each edge is attempted independently with probability $h_i$ and taken if it is attempted
and both endpoints are still free. Since $q\ge1-\tau=\eta$, we have $h_i\le Rz_i$; hence
the sums of the $h_i$ at a vertex are at most $R$, and at most $1/8$ within a group. When
we restrict a scan to a subgraph or a prefix, we keep the same $h_i$ and order unless we
say that we \emph{recalibrate}.

\paragraph{Variance of functions of the match times.}
Let $T_v$ be the index at which $v$ is matched, or $\infty$.

\begin{lemma}\label{lem:sna-martvar}
If a function $\mathcal L$ of the vector $(T_v)_v$ changes by at most $c_v\ge0$ when the
coordinate $T_v$ alone changes, then $\operatorname{Var}\mathcal L\le O(1)\sum_vc_v^2$.
The same holds for every restriction of the scan.
\end{lemma}

\begin{proof}
Reveal the attempt indicators in scan order and consider the Doob martingale of
$\mathcal L$. At step $i$, compare the two values of the attempt at $i$ with the same
future indicators. A match time can change only at an endpoint of an edge whose
selection changed, and every such edge is the last edge of a sequence
$P=(i=i_0,i_1,\ldots,i_k)$ of strictly increasing indices in which consecutive edges
share a vertex and all edges after $i$ are attempted: a changed decision after $i$
requires an attempted edge and a change of the status of one of its endpoints. Put
$a_P=\prod_{j=1}^kh_{i_j}$ and let $c(P)$ be the sum of the two $c_v$ at the last edge of
$P$, including $k=0$. By independence of the future attempts, the difference of the
two conditional means is at most $\sum_Pa_Pc(P)$ over sequences starting at $i$.

The sum of $a_P$ over these sequences is at most a constant $C_\tau$. Within a group the
total weight of the possible next steps is at most $2\cdot1/8=1/4$, so the steps within
one group contribute a factor at most $4/3$; at the entry into a group the first steps
have total weight at most $2R$; and there are $\lceil800R\rceil$ groups. The same bound
holds for decreasing sequences ending at a given edge, with the first edge unweighted.
Summing the conditional variances, each at most $h_i$ times the square of the
difference, and using the Cauchy--Schwarz inequality,
\[
 \operatorname{Var}\mathcal L\le C_\tau\sum_ih_i\sum_{P\text{ from }i}a_Pc(P)^2
 \le C_\tau^2\sum_{j=vw}h_j(c_v+c_w)^2\le2RC_\tau^2\sum_vc_v^2,
\]
where the second inequality groups the sequences by their last edge $j$ and reads them
backwards.
\end{proof}

\paragraph{Deleting a vertex.}
Fix a vertex $v$. Compare the output of the scan, with the edge at $v$ dropped if
present (the \emph{projection} off $v$), with the output of the scan run on $H-v$ with
the same $h$.

\begin{lemma}\label{lem:sna-delete}
The projection off $v$ and the scan on $H-v$ have total variation distance
$O(\sqrt p)$, also when the projection is conditioned on $v$ being free. For two
distinct vertices $v,w$ the same holds for the projection off both, unconditionally
and conditioned on both being free. Consequently, in every prefix of the scan:
\begin{enumerate}[label=\textup{(\roman*)},leftmargin=2.5em]
\item for distinct $v,w$, the probability that both are free differs from the product of
their probabilities of being free by $O(\sqrt p)$;
\item conditional on taking $i=vw$, the preceding matching off $v,w$ differs in total
variation by $O(\sqrt p)$ from the unconditional preceding matching projected off $v,w$.
\end{enumerate}
\end{lemma}

\begin{proof}
Let $A$ be the matching of the scan on $H-v$, with match times $T_u$, $u\ne v$, and for
an index $i$ put
\[
 W_{<i}(A)=\prod_{l=vu,\ l<i}(1-h_l)^{\1[T_u>l]},\qquad W(A)=W_{<\infty}(A).
\]
The probability of an exact output is the product of the success probabilities of its
edges and the failure probabilities of the other edges whose endpoints are both free at
their turn; blocked attempts impose no factor. Hence, relative to the law of $A$, the
projection off $v$ of the scan on $H$ has density
\begin{equation}\label{eq:sna-projlaw}
 \mathcal L(A)=W(A)+\sum_{i=vw}h_iW_{<i}(A)\,\1[T_w=\infty]
 \prod_{l=wu,\ l>i,\ u\ne v}(1-h_l)^{-\1[T_u>l]} :
\end{equation}
the outcome $A$ with $v$ free has ratio $W(A)$, and the outcome $A+i$ requires $w$ to be
free in $A$, the earlier failures at $v$, and the success at $i$, while the failures
formerly required on later edges at $w$ disappear. Every product in~\eqref{eq:sna-projlaw}
is at most $e^{2R}$, because $-\log(1-h)\le2h$ on $[0,1/2]$. Writing $h_{vu}$ for the
attempt probability on $vu$ (zero if absent; at most $600Rp$), both $W$ and $\mathcal L$
change by at most
\[
 c_u=O(1)\Bigl(h_{vu}+\sum_{w\ne v}h_{vw}h_{wu}\Bigr)
\]
when $T_u$ alone changes, for all time vectors: a change at $u$ affects each prefix
product by at most $h_{vu}$, the indicator for $w=u$ in a term of weight $h_{vu}$, and an
inverse product for $w\ne u$ by at most $e^{2R}h_{wu}$. We have $\max_uc_u=O(p)$ and
$\sum_uc_u=O(1)$, so both variances are $O(p)$ by Lemma~\ref{lem:sna-martvar}. Since
$\Ex{\mathcal L}=1$ and $\Ex W\ge e^{-2R}$, the Cauchy--Schwarz inequality applied to the
densities $\mathcal L$ and $W/\Ex W$ proves both one-vertex claims.

For two vertices, the unconditional claim follows by applying the one-vertex claim twice,
since projection does not increase total variation. For the conditional claim,
condition on $v$ free and drop $v$; whether $w$ is free is a function of this projection.
Conditioning both laws on this event multiplies the distance by at most twice the
reciprocal of its smaller probability, which is at least $e^{-4R}$ because all attempts
at $v$ and $w$ fail with at least that probability. The triangle inequality and the
second one-vertex comparison finish the proof. For~(i), the free status of $w$ in the
projection off $v$ differs from the status in the scan on $H-v$ only if $vw$ is taken,
which has probability at most $600Rp$; compare the projection with its version
conditioned on $v$ free. For~(ii), use the conditional pair comparison and the
independence of the attempt at $i$.
\end{proof}

\paragraph{Calibration.}
Let $m_i$ be the probability that the scan takes $i$. Before $i$, the probability that
$v$ is free is exactly $1-\sum_{l<i,\ l\ni v}m_l$. Put $e_i=|m_i-t_i|/h_i$. By
Lemma~\ref{lem:sna-delete}(i), and since the error of a product of two numbers in
$[0,1]$ is at most the sum of the errors of the factors,
\[
 e_i\le O(\sqrt p)+\sum_{l<i}|l\cap i|\,h_le_l ,
\]
where $|l\cap i|$ is the number of common endpoints. The weight of a step within a group
is at most $1/4$ here as well, so iterating and using the bound on decreasing sequences
from the proof of Lemma~\ref{lem:sna-martvar} gives $e_i=O(\sqrt p)$. Since
$h_i\le Rt_i$,
\begin{equation}\label{eq:sna-cal}
 m_i=\bigl(1+O(\sqrt p)\bigr)\,\tau z_i .
\end{equation}

\paragraph{The output after projection.}
For an edge $i=vw$, the \emph{reference scan} of $i$ is the scan with $v$ and $w$
deleted from the start.

\begin{lemma}\label{lem:sna-reference}
The output of the scan projected off $v,w$ is within $O(\sqrt p)$ in total variation of
the reference scan of $i=vw$, unconditionally and, when $z_i>0$, conditionally on taking
$i$. The same holds if the reference scan is \emph{recalibrated}, that is, if its $q$
and $h$ are computed afresh from the rates $z$ restricted to the edges that avoid $v$
and $w$, in the same order.
\end{lemma}

\begin{proof}
The unconditional claim is the pair comparison of Lemma~\ref{lem:sna-delete}. Conditional
on taking $i$, the prefix before $i$ is conditioned on $v,w$ being free, the attempt at
$i$ is independent, and after $i$ both vertices are unavailable, so continuing with the
same later attempts on the remaining graph cannot increase the distance.

For recalibration, let $b_x$ be the total rate from a remaining vertex $x$ to $v$ and $w$.
Then $\sum_xb_x\le2$ and $\max_xb_x\le1200p$. For a retained edge $j=xy$, the ratio of
the new to the old attempt probability differs from one by $O(b_x+b_y)$, because all
vacancy factors are at least $\eta$. For two Bernoulli laws with parameters $h,h'\le1/2$
in this relation, the squared Hellinger distance (the sum of the squared differences of
the square roots of the probabilities of success and failure) is
$O(h(b_x+b_y)^2)$, by rationalizing the differences. Summed over the edges this is
$O(p)$, by the vertex sums of $h$ and $\sum_xb_x^2=O(p)$. The squared Hellinger distance
of the product laws is at most this sum, because one minus half of it is the inner
product of the square roots, which is multiplicative; and the total variation distance
is at most the Hellinger distance, by the Cauchy--Schwarz inequality. The scan output
is a fixed function of the attempts, which proves the claim.
\end{proof}

The recalibrated reference scan depends only on the rates of the remaining edges and
their order. This allows the two deleted vertices to carry different incident rates in
the two settings compared in Section~\ref{sec:sna-hybrid}.

\subsection{Types, activation, and the completion rates}\label{sec:sna-activation}

Fix the chosen action $u$, its typed packing, and the first matching of
Section~\ref{sec:sna-first}, and put $\eta=\varepsilon/10^6$, with $R=\eta^{-2}$ as in
Section~\ref{sec:sna-greedy}. We take $p$ so small that the total variation errors of
Lemmas~\ref{lem:sna-delete} and~\ref{lem:sna-reference} are at most $\eta$ and every
probability in~\eqref{eq:sna-cal} lies between $(1-2\eta)z_i$ and $z_i$. This
subsection turns the packing into rates $z$ for a greedy scan on the vertices left by
the first matching.

\paragraph{Types.}
A permanent winner blocks both its endpoints, and a class-$h$ winner gives both its
endpoints class $h$; this holds whether or not the winner is real or kept in $T$. By
Condition~\ref{it:sna-C2}, a vertex $v$ is blocked with probability at most $.218\,i_v$ and
has class $h$ with probability at most $q\,i_v$. A vertex that is an endpoint of no
winner (probability at least $1-.533\,i_v\ge.467$) is given, by an independent private
choice, permanent status or class $h$ with probability equal to the respective deficit
divided by the probability of no winner, and is \emph{ordinary} otherwise. Then $v$ is
ordinary with probability exactly $c_0(i_v)$ and has class $h$ with probability exactly
$q\,i_v=c_h(i_v)$. A vertex of class $h$ uses its activation bit of class $h$ (which
equals one with probability $\theta_h$) and is \emph{active} if the bit is one. Thus the
probability that $v$ is available with type $h$ (ordinary for $h=0$, active of class
$h$ otherwise) is exactly $b_{vh}=\theta_hc_h(i_v)$, the capacity
in~\eqref{eq:sna-caps}. The deficits are estimated by independent pilot simulations to
inverse-polynomial additive error; taking positive parts and normalizing changes the
choice probabilities by at most a constant times this error, since the denominator is
at least $.4$ (we abort if an estimate is below this), so over all later simulations we
can couple with exact filling except with probability $\varepsilon$.

Let $\mathcal D$ consist of all raw draws, priorities, labels, pruning estimates,
thinning coins, and eligibility decisions of the first matching, and of the filling
choices. Given $\mathcal D$, all activation bits are independent, even at the two ends of
a winner. A winner of class $h$ is real only if both activation bits of class $h$ are
zero, so every ordinary or active vertex is outside $T$; and forcing bits to one can only
shrink $T$, by Lemma~\ref{lem:sna-prio}. Since filling and bits are independent by
vertex given the labels, and the conditional means of the type indicators are bounded
linear combinations of a constant number of label indicators and a constant,
Lemma~\ref{lem:sna-stability} applies to the type indicators; we use it with
$\nu=\eta^{10}$ and let $C_0$ bound the resulting row sums for all pairs of types.

\paragraph{Exceptions.}
Put $\zeta=\eta^3$. An edge $e=vw\in S$ is \emph{exceptional} if, for one of the $256$
pairs of types, the absolute covariance of the type indicators at $v$ and $w$ exceeds
$\zeta$; either decision is allowed between $\zeta/2$ and $\zeta$. The decision is made
by independent preliminary simulations with threshold $3\zeta/4$; by Hoeffding's
inequality and a union bound, $O(\zeta^{-2}\log((N+1)/\varepsilon))$ trials per edge
suffice for all decisions to be correct except with probability $\varepsilon$. Since
$\nu<\zeta/4$, an exceptional edge has $C_{vw}>\zeta/4$ for one of the $256$ pairs, so
the exceptional degree of every vertex is at most $1024C_0/\zeta$; we abort to the empty
matching if it exceeds this bound. From now on we condition on correct decisions and use
fresh randomness. The exceptional edges are placed on a disjoint copy of the vertex set
and receive the rates $z_e=x_e$, whatever the types; their sums at every vertex are at
most $1024C_0p/\zeta\le1$ for small $p$, since $x_e\le p$. Exceptional edges may meet
$T$ or the other completion edges; this is resolved by the repair step of
Section~\ref{sec:sna-hybrid}.

\paragraph{Potential coordinates.}
For a nonexceptional edge $e=vw$ and a pair $(h,k)$ of types, the \emph{coefficient} is
$x_e^{hk}/(b_{vh}b_{wk})$, where entries with $b_{vh}<\eta$ or $b_{wk}<\eta$ are
omitted. For each vertex and type, the omitted mass at $e$ is at most
$\sigma_eq\,i_v\sum_kc_k(i_w)\le\eta\sigma_e/\theta_h<\eta\sigma_e/.043$ by~\eqref{eq:sna-caps},
and at most thirty types can be omitted at the two endpoints (the ordinary type never is,
since $b_{v0}\ge.467$). Since $x^{hk}_e\le\sigma_ec_h(i_v)c_k(i_w)$, every coefficient is
at most $\sigma_e/(\theta_h\theta_k)\le\sigma_e/\theta_1^2<600\sigma_e\le600p$. The
\emph{provisional coordinate} of $e$ is the coefficient of the pair of types that $v$
and $w$ actually have (at most one pair applies), and zero if they have no type. For a
nonexceptional edge the joint probability of a pair of types with $b_{vh},b_{wk}\ge\eta$
is at least $b_{vh}b_{wk}-\zeta\ge(1-\eta)b_{vh}b_{wk}$, so the provisional coordinate has
mean at least $(1-\eta)\sum_{h,k\text{ kept}}x_e^{hk}\ge x_e-\eta\sigma_e-700\eta\sigma_e$.

For a vertex $v$ and a type $h$ that is not omitted, the \emph{as-if load} of $v$ with
type $h$ is the sum over the neighbors $w$ of the coefficient of $(h,k)$ for the type $k$
of $w$, computed as if $v$ had type $h$, whatever its actual status. Its mean is at most
$\sum_w\sum_kx^{hk}_{vw}/b_{vh}\le1$ by the resource constraint in~\eqref{eq:sna-caps}, and
the sum of its coefficients is at most $1/\eta$, since every neighbor probability used is
at least $\eta$. Its variance is at most $\eta^8+O_\eta(p)$: each neighbor appears once,
because the graph is simple; the covariance of two neighbors is at most $\nu+C_{ww'}$;
the contribution of $\nu$ is at most $\nu/\eta^2$; and the rest is at most the largest
coefficient, $600p$, times $16\,C_0/\eta$.

\paragraph{The first load test.}
Expose $\mathcal D$. An ordinary vertex has \emph{potential type} $0$; a vertex of class
$h$ that is not omitted has potential type $h$ (whatever its bit); other vertices have no
potential type. At every vertex with a potential type, we discard all its uses if the
conditional mean given $\mathcal D$ of the as-if load for its potential type exceeds
$1+\eta$; conditional means have no larger variance, so by Chebyshev's inequality this
happens, for a given vertex and type, with probability at most $(\eta^8+O_\eta(p))/\eta^2
\le2\eta^6$ for small $p$. On each remaining nonexceptional edge let $s_e$ be the
coefficient of the potential types of its endpoints (zero if one has none or a use is
discarded). Given $\mathcal D$, every neighbor with a potential type is available with
probability at least $\theta_1>.043$, so the sum of the $s_e$ at every vertex is at most
$(1+\eta)/.043<25$. The order of the scan is fixed now, by the grouping of
Section~\ref{sec:sna-greedy}, for the weights $s_e$ together with the exceptional edges
with $s_e=x_e$, the latter on their disjoint vertex copy.

\paragraph{The last load test and the rates.}
For every vertex $v$ with a potential type compute $Z_v=\sum_ws_{vw}I_w$, where $I_w=1$
for an ordinary neighbor and $I_w$ is the activation bit for a neighbor with an active
potential type. All uses at $v$ are suppressed if $Z_v$ exceeds an independent threshold
uniform on $[1+2\eta,1+3\eta]$; the tests are simultaneous. Given $\mathcal D$, and even if
any two bits are forced to one, $Z_v$ has mean at most $1+\eta+1200p$ and variance at most
$600p(1+\eta)$, by the independence of the bits, so it exceeds $1+2\eta$ with probability
at most $\eta^2/50$ for small $p$. For a nonexceptional edge put
\[
 z_e=(1-3\eta)\,s_eI_vI_w
\]
if both endpoints pass the test, and $z_e=0$ otherwise; for an exceptional edge
$z_e=s_e=x_e$. The sums of $z$ at every vertex are at most $(1-3\eta)(1+3\eta)<1$, and
$z_e\le s_e$. Moreover,
\begin{equation}\label{eq:sna-survival}
 \Ex{z_e}\ \ge\ x_e-1000\,\eta\,\sigma_e .
\end{equation}
Indeed, write $\pi_{hk}$ for the probability that the endpoints have the types $(h,k)$,
so that the provisional mean is $\sum\text{coef}_{hk}\pi_{hk}$ with
$\text{coef}_{hk}\pi_{hk}\le(1+\eta)x^{hk}_e$. The first test discards the pair $(h,k)$ only
on an event of probability at most $4\eta^6\le8\eta^4\pi_{hk}$, since
$\pi_{hk}\ge(1-\eta)\eta^2$; given $\mathcal D$ and the types, each last test fails with
probability at most $\eta^2/50$; and the factor $1-3\eta$ costs at most
$3\eta(1+\eta)x_e$. Together these losses are at most $5\eta\sigma_e$, which with the
provisional loss $701\eta\sigma_e$ proves~\eqref{eq:sna-survival}.

\paragraph{Locality of the bits.}
For a nonexceptional edge $e=vw$, compare all assignments of the (at most two)
activation bits of its endpoints for their potential types, with all other bits and the
thresholds common. Given $\mathcal D$, except with probability at most $\eta$ over the
common randomness, the coordinates $z$ of all edges that avoid $v$ and $w$ agree in all
assignments. Indeed, a change of the last test at a vertex $j$ requires that $Z_j$ exceed
$1+2\eta$ with both bits forced to one, and given the bits, the threshold falls between
the two values of $Z_j$ with probability at most $(s_{jv}+s_{jw})/\eta$; summing over
$j$ and using the vertex sums below $25$ and the bound $\eta^2/50$ gives at most $\eta$.
The order of the scan is the same in all assignments.

\subsection{Comparing the completion with the history}\label{sec:sna-hybrid}

Run the scan of Section~\ref{sec:sna-greedy} with the rates $z$ of
Section~\ref{sec:sna-activation}, separately on the main graph and on the disjoint copy
that carries the exceptional edges, with independent attempts. Let $A_{\rm m}$ and
$A_{\rm x}$ be the two outputs and $A=A_{\rm m}\cup A_{\rm x}$, viewed as a set of edges
of $S$. The main output uses only ordinary or active vertices, so $T\cup A_{\rm m}$ is a
matching; $A_{\rm x}$ is a matching of $G$ but may meet it. Let $\mathcal W$ be as in
Section~\ref{sec:sna-packing} and $f_0=f(\varnothing)$.

\begin{lemma}\label{lem:sna-hybrid}
$\displaystyle\Ex{f(T\cup A)}\ \ge\ f_0+\Ex{g(T)}+\Ex{m\cdot x}-6\varepsilon(\mathcal W+\OPT)$.
\end{lemma}

\begin{proof}
Let $Y$ be a history with rates $\sigma$ independent of everything else. Since $T$ is
independent of $Y$, we have $\Ex{f(T\cup Y)}=h_0+\Ex{g(T)}$. In reverse arrival order,
replace the indicator of $e\in Y$ by the indicator of $e\in A$, using one draw of $A$
throughout. Let $L_e$ be the marginal of $e$ with respect to $T$, the edges of $Y$
that arrived before $e$, and the edges of $A$ that arrived after $e$. The step at $e$
changes the expected value by $\Ex{(\1[e\in A]-\sigma_e)L_e}$, because $\1[e\in Y]$ is
independent of $L_e$. Writing $L_e=[L_e]_+-[L_e]_-$ and dropping the favorable term
$\sigma_e\Ex{[L_e]_-}$,
\begin{equation}\label{eq:sna-hybrid-split}
 \Ex{f(T\cup A)}\ge h_0+\Ex{g(T)}-\sum_e\Ex{(\sigma_e-\1[e\in A])[L_e]_+}
 -\sum_e\Ex{\1[e\in A][L_e]_-}.
\end{equation}
Since $[L_e]_+$ is at most the positive part of the marginal with respect to the earlier
edges of $Y$ alone, its conditional mean given everything except $Y$ is at most $m_e$.

\emph{Positive parts.} We show that, for every edge $e=vw$,
\begin{equation}\label{eq:sna-loss}
 \Ex{(\sigma_e-\1[e\in A])[L_e]_+}\le\bigl(\sigma_e-\Ex{z_e}+6\eta\sigma_e\bigr)m_e .
\end{equation}
Let $e$ be a main edge. Fix $\mathcal D$, all activation bits except the bits of $v$ and $w$
for their potential types, the thresholds of the last load test, and the exceptional
output; condition on $Y$ when estimating errors. If $s_e=0$ then $z_e=0$ and the bound
is immediate. Otherwise call the assignment with the (at most two) relevant bits equal
to one the \emph{full setting}; only in it can $e$ be selected. Let $D_e$ be its
probability, the product of the corresponding $\theta$'s, and let $z^+$ be the value of
$z_e$ in it, so that $\Ex{z_e}=D_ez^+$ given the fixed data. Crucially,
\[
 D_ez^+\le s_e\,\theta_h\theta_k\le\sigma_e,
\]
because the coefficient of $(h,k)$ is at most $\sigma_e/(\theta_h\theta_k)$. Let $T^+$ be
the first matching in the full setting, and let $L^*$ be the mean positive marginal of
$e$ with respect to $T^+$, the earlier edges of $Y$, the later edges of $A_{\rm x}$, and
the later edges of the recalibrated reference scan of $e$ (Lemma~\ref{lem:sna-reference})
in the full setting. Then $0\le L^*\le m_e$.

Suppose first that the coordinates of $z$ off $v,w$ agree in all assignments of the two
bits, which by the locality of the bits fails with probability at most $\eta$. In every
assignment, the mean of $[L_e]_+$ is at most $L^*+\eta m_e$: removing the main edges at
$v$ and $w$ from $A$ and shrinking $T$ to $T^+$ (forcing bits to one only shrinks $T$)
can only increase the positive part of the marginal, and the main output projected off
$v,w$ is within $\eta$ in total variation of the reference scan by
Lemma~\ref{lem:sna-reference}; the error is at most $\eta$ times the range, which is at
most the positive marginal with respect to the earlier edges of $Y$. Conversely, in the
full setting and conditional on selecting $e$, the mean of $[L_e]_+$ is at least
$L^*-\eta m_e$, because $A_{\rm m}$ then has no other edge at $v,w$, $T=T^+$, and the
conditional part of Lemma~\ref{lem:sna-reference} applies. Let $m^+$ be the probability of
selecting $e$ in the full setting; by the choice of $p$, $(1-2\eta)z^+\le m^+\le z^+$. The
conditional expected loss is therefore at most
\[
 \sigma_e(L^*+\eta m_e)-D_em^+(L^*-\eta m_e)\le(\sigma_e-D_em^+)L^*+2\eta\sigma_em_e
 \le(\sigma_e-D_ez^++4\eta\sigma_e)m_e ,
\]
using $D_em^+\le\sigma_e$ and $L^*\le m_e$ in the second step and $D_e(z^+-m^+)\le2\eta\sigma_e$
in the third. If the coordinates do not agree, we use the trivial bound $\sigma_em_e$,
which exceeds the right side by at most $D_ez^+m_e\le\sigma_em_e$; averaging over the
common randomness, this costs at most $\eta\sigma_em_e$, which proves~\eqref{eq:sna-loss}
for main edges after averaging over the fixed data.

For an exceptional edge $e$, fix all activation bits, all data of the main part, and the
main output. Then $D_e=1$, $z^+=x_e\le\sigma_e$, and the coordinates of $z$ do not depend
on the bits. Define $L^*$ with respect to $T$, the earlier edges of $Y$, the later edges
of $A_{\rm m}$, and the later edges of the recalibrated reference scan of $e$ in the
exceptional graph. The same two comparisons, now on the exceptional graph, prove the
bound with $4\eta$.

\emph{Negative parts.} Condition on all data that fix $T$, $z$, and the scan order, and fix
$e$. Deleting $e$ from an output of the scan that contains it is injective and does not
change $L_e$, and the probability of the output with $e$ is at most
\[
 \frac{h_e}{1-h_e}\prod_{j\text{ after }e,\ j\cap e\ne\varnothing}(1-h_j)^{-1}\le1200Rp\,e^{4R}
\]
times that of the image, since only the failures of later edges at the endpoints of $e$
become newly necessary. Requiring also $e\notin Y$ costs a factor $1/(1-p)$. If
$e\notin A\cup Y$, the negative part of $L_e$ is at most the negative part of the marginal
with respect to $T\cup A\cup Y$, by submodularity; if $e\in T$ both vanish. By the first
inequality of~\eqref{eq:sna-signsum},
\[
 \sum_e\Ex{\1[e\in A][L_e]_-}\le\frac{1200Rp\,e^{4R}}{1-p}\,\Ex{f(T\cup A\cup Y)}
 \le\varepsilon(3\OPT+h_0)
\]
for small $p$, since $f(T\cup A_{\rm m}\cup A_{\rm x}\cup Y)\le f(T)+f(A_{\rm m})+f(A_{\rm x})+f(Y)$
by submodularity and nonnegativity, and $T$, $A_{\rm m}$, and $A_{\rm x}$ are matchings.

\emph{Summation.} Telescoping $f(Y)$ in arrival order and the first inequality
of~\eqref{eq:sna-neg} give $h_0-\sigma\cdot m\ge f_0-\frac p{1-p}h_0$. Summing~\eqref{eq:sna-loss}
and using~\eqref{eq:sna-survival}, the positive parts cost at most
$\sigma\cdot m-\Ex{m\cdot x}+1006\eta\,\sigma\cdot m$. With
$\sigma\cdot m\le h_0/(1-p)$ and $h_0\le2(\mathcal W+\OPT)$ (Lemma~\ref{lem:sna-change}),
$\eta=\varepsilon/10^6$, and $p\le\varepsilon/10$, inequality~\eqref{eq:sna-hybrid-split}
gives the claim.
\end{proof}

\paragraph{Repair.}
The algorithm outputs $M=T\cup A_{\rm m}\cup A_{\rm x}$ after deleting every edge of
$T\cup A_{\rm m}$ that meets an edge of $A_{\rm x}$. This is a matching.

\begin{lemma}\label{lem:sna-repair}
$\Ex{f(M)}\ge\Ex{f(T\cup A)}-\varepsilon\OPT$.
\end{lemma}

\begin{proof}
Order $T\cup A_{\rm m}\cup A_{\rm x}$ with the edges of $T$ first, then those of
$A_{\rm m}$, then those of $A_{\rm x}$, each part in a fixed order, and write $U_{<d}$ for
the edges before $d$. Removing the deleted edges one at a time, in this order, from the
end, each removal costs at most $[f(d\mid U_{<d})]_+$ by submodularity. Given everything
except the attempts of the exceptional scan, the deletion of a given edge $d$ has
probability at most twice the largest exceptional rate sum at a vertex, which is at most
$2048C_0p/\zeta\le\varepsilon$, while $[f(d\mid U_{<d})]_+$ does not depend on these
attempts. Finally, if $P$ is the set of edges $d$ of $T\cup A_{\rm m}$ with
$f(d\mid U_{<d})>0$, then $\sum_{d\in P}f(d\mid U_{<d})\le\sum_{d\in P}f(d\mid P_{<d})
\le f(P)\le\OPT$, because $P$ is a matching.
\end{proof}

\subsection{Precision and the proof of Theorem~\ref{thm:sna-main}}\label{sec:sna-finish}

\paragraph{Precision.}
The arguments above used exact probabilities. The reference exponentials in the cap of
Section~\ref{sec:sna-first} are computed to inverse-polynomial precision as in
Section~\ref{sec:sna-opt}. Each retained weighted increment of the cap is the minimum of
its original value and the positive part of the target total minus the preceding full
weighted sum; positive increments before capping are at least inverse polynomial,
because they are products of a constant number of short rationals, and the thinning
ratios are clipped to $[0,1]$. Hence every actual or simulated coin of the
postprocessing can be approximated within any inverse-polynomial error with words of
$O(\log n)$ bits. To avoid growing denominators, every possible provisional coefficient
(including those of exceptional edges) is rounded down to a common binary grid of mesh at
most $\eta$ times the least positive $\sigma_e$, before the load tests; this loses at most
$\eta\sigma_e$ per edge, within the slack of~\eqref{eq:sna-survival}. In the first load
test each summand of the conditional mean is rounded up to a mesh below $\eta/(100N)$, so a
failure implies a conditional mean above $1+.9\eta$, and the Chebyshev bound holds for
smaller $p$. The threshold test is a single rational coin given the load. Draws with
several outcomes use cumulative interval boundaries on a common dyadic grid, keeping
the endpoints $0$ and $1$, so that exclusivity is always respected. The Shearer samplers
are truncated as in Remark~\ref{rem:sna-shearer-sampler}. There are polynomially many
operations, so a union bound over the coupled draws shows that the whole postprocessing
is simulated within total variation $\varepsilon$; a failed or truncated simulation
returns the empty matching. When estimating the signs in Lemma~\ref{lem:sna-prio}, the
sample counts and precision constants are increased by factors depending on $K_c$. The
algorithm stores arrays of length $O(n+|S|)$ and uses fresh workspace for every
simulation, and the time is polynomial. Every requirement imposed on $p$ is an upper bound
by a positive absolute constant, so one fixed dyadic $p\le\varepsilon/10$ satisfies all of
them.

\paragraph{The expectation bound.}
Suppose that all preliminary decisions (estimates of label probabilities, exceptions, and
deficits) are correct. By Lemmas~\ref{lem:sna-repair}, \ref{lem:sna-hybrid},
and~\ref{lem:sna-prio},
\[
 \Ex{f(M)}\ge f_0+\Ex{m\cdot x+\textstyle\sum_i\gamma_iF_g(a_i(u))}-8\varepsilon\OPT-6\varepsilon\mathcal W .
\]
By~\eqref{eq:sna-target}, $\alpha-6\varepsilon>\beta$, $1-\delta>\beta$, and $\bar f\le\OPT$, the
right side is at least
$\beta\bigl(f_0+\mathcal W+\Psi(\1_O)+g^p(O)\bigr)-11\varepsilon\OPT$, and
by~\eqref{eq:sna-opt} this is at least $\beta(1-p)\OPT-12\varepsilon\OPT$. This lower bound
does not exceed $\OPT$, so the failure of preliminary decisions, of the filling
estimates, and of the simulations, each of probability $O(\varepsilon)$, costs at most
$4\varepsilon\OPT$ in total, and the inaccurate streams cost at most $\varepsilon\OPT$ by
Section~\ref{sec:sna-history}. With $p\le\varepsilon=10^{-9}$,
\[
 \Ex{f(M)}\ge\beta(1-p)\OPT-17\varepsilon\OPT>0.243241\,\OPT\ \ge\ 0.243239\,\OPT
\]
whenever $\OPT>0$; for $\OPT=0$ the bound is trivial. Together with the space and time
bounds of Sections~\ref{sec:sna-stream} and~\ref{sec:sna-opt} and the linear space of the
postprocessing, this proves the first part of Theorem~\ref{thm:sna-main}.

\paragraph{High probability.}
Recall that $1/4.112<0.243191$. Since $f(M)\le\OPT$, the expectation bound shows that a
single run satisfies $f(M)\ge\OPT/4.112$ with probability at least
\[
 \frac{0.243241-0.243191}{1-0.243191}>6\cdot10^{-5}.
\]
For a fixed $c>0$, run
$2\cdot10^4\lceil c\rceil\lceil\log_2(n+2)\rceil$ independent copies of the whole algorithm in
parallel and return the candidate of largest value, found by comparisons of value
queries. All copies fail with probability at most
$(1-6\cdot10^{-5})^{2\cdot10^4c\log_2n}\le e^{-1.2c\log_2n}\le n^{-c}$; the expectation
guarantee is preserved because the returned value is at least that of the first copy, and
the space becomes $O_c(n\log^2n)$ words. This completes the proof of
Theorem~\ref{thm:sna-main}, and hence of Theorem~\ref{thm:stream-nonmono}. \qed

\subsection{Numerical certificates}\label{sec:sna-check}

The finite numerical inequalities used in this section are verified by the ancillary
programs \texttt{anc/sna\_*}, about $23$ kilobytes in total. All Python programs use exact
rational arithmetic (\texttt{fractions}) and assertions; the C++ programs use 64-bit
integers at fixed scales with every rounding in the safe direction. Floating point is used
only for diagnostic printing. The script \texttt{sna\_check\_all.sh} runs every check
with \texttt{python3 -I} and a C++17 compiler and stops at the first failed assertion; on
a laptop it takes about eighty seconds, most of it for \texttt{sna\_prices.cpp}.
\begin{itemize}
\item \texttt{sna\_prices.cpp} with the table data \texttt{sna\_prices\_data.h}: the
budget inequalities~\eqref{eq:sna-budgets} of Lemma~\ref{lem:sna-tables}, in integer
units of $10^{-9}$ (products in 128-bit integers), including the ordinary budget at load zero against $r=1-\delta$ and
the cut tests of both rate rules. The least slack at load zero is
$r-.97923707>10^{-5}$.
\item \texttt{sna\_path.py}: the constants of Section~\ref{sec:sna-field} (the groups,
their times, the bound $D<3$, the types, and $c_0$), the inequalities of the field lemma
along the exponential path by quadratic Bernstein coefficients, and the moment
conditions~\eqref{eq:sna-moments}.
\item \texttt{sna\_medium.py}: for medium sizes, $va_1(v)\le T_1(v)(r_1+T_1(v))$ and
$\Upsilon(a_1(v))\ge1/(B_1+v)$, and the allocation test~\eqref{eq:sna-allocation} for
medium second draws on intervals of length $10^{-4}$.
\item \texttt{sna\_hazard.py}: the rate table and the three inequalities
of~\eqref{eq:sna-hazard} at the grid points, together with the derivative bounds used for
interpolation.
\item \texttt{sna\_mixed.py}: the mixed blocking inequality in the proof of
Lemma~\ref{lem:sna-EB}, by cubic Bernstein coefficients.
\item \texttt{sna\_poly.py}: the small-edge blocking inequality of Lemma~\ref{lem:sna-EB},
the upper-tail inequalities $4\mathsf U(\mathsf U-\mathsf M+\mathsf K)\ge\mathsf V$ for both
layers, the coefficient conditions on $\mathsf A,\mathsf B,\mathsf M,\mathsf N$
in~\eqref{eq:sna-upper-integral}, and the reference tail charge $.03576<.037$.
\item \texttt{sna\_law.py} and \texttt{sna\_cap.cpp}: the allocation
test~\eqref{eq:sna-allocation} for tail attempts. The Python program produces the
substitute laws and the integrated hinge bounds on the grid of $1000$ values of
$\vartheta$ and $2000$ values of $w$; the C++ program reads them and checks the fifteen
knots at scale $10^8$. The least surplus is $2066$ units.
\end{itemize}
All checks pass.

\section{A one-pass lower bound}\label{sec:s-lower}

This section proves Theorem~\ref{thm:stream-lower}. It also proves a tradeoff between space,
stream length, and success probability at the slightly weaker factor $3.854$. Both results use
one construction, which we describe for a general schedule of ``trials''; the two results differ
in the schedule and in the numerical inequality that this schedule has to satisfy.

\subsection{Model and statement}\label{slb-sec:statement}

We use the model of Section~\ref{sec:introduction}. Before the algorithm draws any random bits,
the adversary fixes the graph, the objective, and the order of the edges. The algorithm sees
each edge exactly once in that order. It learns about $f$ only by specifying a set of edges that
have already arrived and receiving the exact value of $f$ on it; the set may contain edges that
share an endpoint. Its output must always be a matching of arrived edges. All working storage
counts toward the space bound, including query workspace, encoded summaries, and candidate
outputs, and the state may be an arbitrary encoding of what the algorithm has seen. There is no
external edge-membership oracle. Words have $O(\log n)$ bits. Computation and the number of
queries are unrestricted.

The objectives are unweighted coverage functions given by a \emph{public table}. The table
assigns to every pair $e$ of vertices, whether or not $e$ is an edge, a finite set $A_e$ of
\emph{features}, and
\[
 f(S)=\Bigl|\bigcup_{e\in S}A_e\Bigr| .
\]
Such an $f$ is normalized, monotone, and submodular. We may give the entire table to the
algorithm before the stream begins. The table then reveals everything about the objective, but
nothing about which pairs are edges: the information that the algorithm lacks is which edges
occurred.

\begin{theorem}\label{slb-thm:main}
\textup{(a)} Fix $a\ge0$ and a randomized one-pass algorithm that uses $O(n\log^a n)$ words of
$O(\log n)$ bits and always returns a matching of arrived edges. For every sufficiently large
$n$ there is an input on $n$ vertices, consisting of a simple bipartite graph, an order of its
edges, and a table with $A_e\subseteq[n^3]$ for every pair $e$, on which the output $M$
satisfies
\[
 \Ex{f(M)}<0.258449\,\OPT .
\]
The expectation is over the algorithm's random bits. The vertex count and the stream length of
the input are fixed in advance.

\textup{(b)} Put $\rho=0.259449$ and $\epsilon=10^{-8}$. There are constants $\theta>0$ and
$d_0,C_\star>1$ with the following property. Let $n$ be sufficiently large, and let $m,T$ be
integers with
\begin{equation}\label{slb-eq:tradeoff-range}
 d=m/n\ge d_0,\qquad T\ge16,\qquad Td^{C_\star}\le n .
\end{equation}
There are a public table with $A_e\subseteq[n^3]$ on the pairs of a set of $n$ vertices and a
distribution of adversarial-order streams of exactly $m$ distinct edges of simple bipartite
graphs on these vertices such that every randomized one-pass algorithm that uses at most
$\theta m\log_2T$ bits satisfies
\begin{equation}\label{slb-eq:tradeoff}
 \Prb\bigl[M\text{ is a matching of arrived edges and }f(M)\ge(\rho-\epsilon)\OPT\bigr]
 \le\epsilon\exp\Bigl(-\frac{n}{Td^{C_\star}}\Bigr),
\end{equation}
where $M$ is its output. The probability is over the stream and the algorithm's random bits.
The algorithm may know $n$, $m$, $T$, and the distribution.
\end{theorem}

In part~(b) the stream is drawn before the random bits, so for every algorithm some fixed
input has success probability at most the right side of \eqref{slb-eq:tradeoff} over the
algorithm's random bits alone. We record the consequences in the form used in
Section~\ref{sec:introduction}. A lower bound $R$ means that no algorithm guarantees
$\Ex{f(M)}\ge\OPT/R$; it follows from a ceiling $\rho_0$ on the expected ratio whenever
$1/R\ge\rho_0$. We have $1/3.869=0.2584647\ldots\ge0.258449$ and
$1/3.854=0.2594707\ldots\ge0.259449$, so the factors $3.869$ and $3.854$ are the ceilings
$0.258449$ and $0.259449$ rounded down to three decimals.

\begin{corollary}\label{slb-cor:consequences}
\textup{(i)} For every fixed $a\ge0$, no randomized one-pass algorithm using $O(n\log^an)$ words
guarantees $\Ex{f(M)}\ge\OPT/3.869$ on every simple bipartite graph with a public unweighted
coverage table. This is Theorem~\ref{thm:stream-lower}.

\textup{(ii)} In part~\textup{(b)}, the event $f(M)\ge\OPT/3.854$ is contained in the event of
\eqref{slb-eq:tradeoff}. An algorithm that always returns a matching of arrived edges has, on
some fixed input, $\Ex{f(M)}\le(\rho-\epsilon+\epsilon/e)\OPT<\OPT/3.854$.

\textup{(iii)} Fix $0<\eta<1$. For all sufficiently large $n$ and every integer $m$ with
$d_0n\le m\le n^{1+\eta/(2C_\star)}$, an algorithm that on every input with $m$ edges returns,
with probability greater than $\exp(-n^{1-\eta})$, a matching $M$ of arrived edges with
$f(M)\ge\OPT/3.854$ uses more than $(\theta\eta/3)m\log_2n$ bits, that is, $\Omega(\eta m)$
words of $O(\log n)$ bits. At $m=\lfloor n^{1+\eta/(2C_\star)}\rfloor$ this exceeds
$O(n\log^an)$ words for every fixed $a$. With $T=16$ in part~\textup{(b)}, already
$4\theta m$ bits allow success probability at most $\epsilon\exp(-n/(16d^{C_\star}))$.
\end{corollary}

\begin{proof}
Part~(i) is part~(a) of Theorem~\ref{slb-thm:main} with $1/3.869>0.258449$. For~(ii), $1/3.854>
\rho-\epsilon$; an algorithm that always returns a matching of arrived edges has expected ratio
at most $(\rho-\epsilon)+\epsilon e^{-1}$ on the input supplied by part~(b), because the ratio
never exceeds one and $n/(Td^{C_\star})\ge1$. For~(iii) take $T=\lfloor n^{\eta/2}\rfloor$. Then
$d\le n^{\eta/(2C_\star)}$ gives $Td^{C_\star}\le n^\eta\le n$, so part~(b) applies with
probability bound $\exp(-n^{1-\eta})$ and bit bound
$\theta m\log_2T\ge\theta m(\tfrac\eta2\log_2n-1)\ge(\theta\eta/3)m\log_2n$ for large $n$.
\end{proof}

With unrestricted time, storing the whole stream and enumerating matchings after the pass uses
$O(m)$ words. Part~(iii) shows that, for these stream lengths, this is optimal up to a constant
factor depending on $\eta$ for any algorithm whose ratio reaches $1/3.854$ with non-negligible
probability.

\subsection{Overview of the construction}\label{slb-sec:overview}

We first describe the instance informally and then outline the proof.

\paragraph{Prices.}
Vertices come in groups called \emph{centers}, and each center follows a fair $\pm1$ random walk
that stops at its first drawdown of $D$, that is, when it falls $D$ below its running maximum.
Each new maximum $j$ is a \emph{sale} at price $w_j=(1+1/D)^j$. A center is charged a quantity
$B$ that grows with the price of its last record, and the total charge of all vertices is
proportional to the number of vertices. The optimum matches each center to a ``twin'' at its
last record. At every record the stream also offers the center many edges that encode guesses of
the future. For a wrong guess we arrange that the two endpoints take opposite steps from the sale
onward. One endpoint soon has its drawdown while the other sets new records. Every such edge
therefore spends two vertices whose combined charge is large, and the total charge bounds how
much any matching can do with wrong guesses, even a matching chosen with hindsight.

\paragraph{Rows and trials.}
Features are grouped into \emph{rows}. A row goes through a sequence of \emph{trials}. A trial
reads a block of future signs, runs the same paired experiment as an edge, and either
\emph{retires} the row, in which case the optimum covers the row completely, or passes the row to
the next trial. Wrong guesses whose future signs match a trial deliver a \emph{load} $x$ to the
row. A random choice of marks among the slices of a date makes the fraction of the row missed by
a load $x$ at least approximately $1/(1+x)$. The charge budget becomes a linear constraint on
the loads, and a numerical inequality shows that under this constraint the product of the missed
fractions through retirement is at least $1-r$. In this case no matching of wrong guesses covers
more than a fraction $r$ of the features.

\paragraph{Two schedules.}
In the \emph{renewal schedule} each trial exposes the row once and the trials are independent.
The inequality is then an explicit integral, which we verify for $r=0.259449$. In the
\emph{overlapping schedule} a trial may expose the row several times in the next trial,
at records of its own walk, and the number of these chances depends on the current trial's
price. Slower clocks for later trials let all these chances share one new price. The
correlation between the old price and the number of chances changes the minimum missed fraction,
and a computer-assisted certificate verifies the inequality for $r=0.258449$.

\paragraph{Hidden information.}
Each slice of the stream has a fresh key, disclosed after the slice. A candidate edge guesses
this key. A correct guess preserves the walk of its center, and a wrong guess reverses it. We
cannot make a single bit flip exactly at the guessed key and stay fixed at all other keys with
polynomially many keys, so we use a weaker transport property: each feature carries two nearby
points of a Boolean cube, whose signs usually reproduce the signs of the two endpoints at a
wrong key. Even for a correct key, the stream joins the two sides through a random permutation
of twins. The public table includes every possible partner, so it cannot tell the algorithm
which pairs occurred, and a counting argument bounds the number of correct guesses that a
small memory can certify.

\paragraph{Roadmap.}
Section~\ref{slb-sec:walks} develops the walks and the vertex charges.
Section~\ref{slb-sec:trials} states the inequality on trial chains that the construction needs,
and proves it for both schedules up to the numerical certificates. Section~\ref{slb-sec:schemes}
turns the paired walks into trials. Section~\ref{slb-sec:transport} proves the transport lemma.
Sections~\ref{slb-sec:calendar} and~\ref{slb-sec:catalogue} build the weighted instance, and
Section~\ref{slb-sec:wrong} bounds what any matching of wrong guesses can cover.
Sections~\ref{slb-sec:proof-a} and~\ref{slb-sec:proof-b} bound the correct guesses and prove the
two parts of Theorem~\ref{slb-thm:main}. Section~\ref{slb-sec:verify} describes the verification
of the certificates.

The construction builds on several earlier ideas: the hidden matchings built from complementary
walks in the matching lower bounds of Assadi, Jiang, and Xiang~\cite{ajx1,ajx2}, the hidden
choices in the lower bound of Feldman et al.~\cite{fnsz}, and the record prices, public feature
sets, and staggered slices used for matroid constraints by Hajiaghayi, Mittal, and
Monemizadeh~\cite{HMMmatroid}. We give all arguments in full.

\subsection{Records, drawdowns, and vertex charges}\label{slb-sec:walks}

Fix an integer $D\ge1$ and put $q=1+1/D$ and $\sigma=1/(D+1)$. A \emph{run} starts at zero,
takes independent fair unit steps, and stops at its first \emph{drawdown}, the first time its
position is $D$ below its running maximum. A run is finite almost surely, since $D$ consecutive
negative steps end it. Write $M$ for its maximum. From a new record, the probability of reaching
the next level before the drawdown is $D/(D+1)$, by the exit probabilities of a fair walk
between $-D$ and $1$ (stop the bounded position martingale at the boundary). The steps after
each first visit to a level are fresh, so
\begin{equation}\label{slb-eq:max}
 \Prb(M\ge j)=q^{-j},\qquad \Prb(M=j)=\sigma q^{-j},\qquad
 \Ex{q^{\min(M,h)}}=1+h\sigma\qquad(j,h\in\mathbb Z_{\ge0}).
\end{equation}
The last formula follows by summing the point masses below $h$ and the tail at $h$. We call the
first visit to a level $j\ge0$ a \emph{sale} at \emph{price} $w_j=q^j$, including the initial
sale at $j=0$, and the first visit to $M$ the \emph{terminal} sale. The segment of the run from
the first visit to level $i$ to the first visit to level $i+1$ is its $(i+1)$st \emph{record
increment}. Conditional on $M$, the record increments are independent, each distributed as a
fair walk from $0$ conditioned to reach $1$ before $-D$.

\subsubsection{Multipliers from the unused signs}

A vertex charge will be the price of the last record times a bounded multiplier. The multiplier
is read from signs that the walk does not use, and it is chosen so that the endpoint which stops
early can pay less when its partner will pay much.

\begin{definition}\label{slb-def:automaton}
A \emph{multiplier automaton} consists of a finite set $\mathcal C$ of \emph{states}, a map
$\Gamma:(0,1]\times\mathcal C\to\mathcal C$, thresholds $0<\theta_0<\theta_1<\theta_2<\theta_3=1$,
and positive values $\Gamma_0(h,c)$ for $h\in\{0,1,2,3\}$ and $c\in\mathcal C$. For each $c$, the
map $u\mapsto\Gamma(u,c)$ must be constant on each of finitely many intervals, and there must be
$u_{\rm r}>0$ such that $\Gamma(u,c)$ does not depend on $c$ when $u<u_{\rm r}$.
\end{definition}

After the first run of a walk stops, start a second run at zero that reads the remaining signs
with reversed polarity, then a third that reads them with the original polarity, and so on,
reversing after every run. Let $M_1,M_2,\ldots$ be the maxima of these subsequent runs and put
$U_i=q^{-M_i}$. The runs use disjoint fresh signs, so $M,M_1,M_2,\ldots$ are independent with
the law~\eqref{slb-eq:max}. Define multipliers by the backward recursion
\begin{equation}\label{slb-eq:rec}
 C_{i-1}=\Gamma(U_i,C_i),\qquad i\ge1 .
\end{equation}
An index $i$ with $U_i<u_{\rm r}$ is a \emph{reset}: it determines $C_{i-1}$ whatever $C_i$ is.
Resets occur at infinitely many indices almost surely. Looking forward from any index to the
next reset and applying \eqref{slb-eq:rec} backward therefore determines every $C_i$ almost surely.
Each $C_i$ is the same function of $(U_{i+1},U_{i+2},\ldots)$, so all $C_i$ have a common law,
and $C_i$ is independent of $U_1,\ldots,U_i$ and of the first run.

The value $\Gamma_0(H,C_0)$ also depends on a \emph{flag} $H\in\{0,1,2,3\}$ of the first run.
If $M\ge D$, let $H$ be the least $l\in\{0,1,2\}$ such that, between its first visit to
$M-\lfloor\theta_lD\rfloor$ and its first visit to $M$, the first run visits $M-D$; let $H=3$ if
there is no such $l$. If $M<D$, let $H$ be an independent random variable with the law given in
the next lemma. The events $\{H\le l\}$ increase with $l$, since the windows grow.

\begin{lemma}\label{slb-lem:flag}
Let $0\le l\le3$ and $b=\lfloor\theta_lD\rfloor$. Conditional on $M=j\ge D$,
\[
 \Prb(H>l\mid M=j)=\Bigl(1-\frac bD\Bigr)q^b .
\]
In particular $H$ is independent of $M$.
\end{lemma}

\begin{proof}
Given $M=j$, the last $b$ record increments before level $j$ are independent fair walks
conditioned to rise by one before falling by $D$. A walk started at $j-b$ reaches $j$ before
$j-D$ with probability $(D-b)/D$, and it reaches $j$ through $b$ successful record increments
with probability $q^{-b}$. Avoiding the level $j-D$ implies that no record increment from a
level $i\ge j-b$ falls to $i-D$, so the conditional probability of avoiding $j-D$ is the
quotient $(1-b/D)q^b$. For $l=3$ both sides vanish.
\end{proof}

Put $\mu_D=\Ex{\Gamma_0(H,C_0)}$, which is positive. Fix integers $J,K\ge1$. The \emph{charge}
of a walk is
\begin{equation}\label{slb-eq:vertex}
 B=\frac{q^{\min(M,J+K)}\,\Gamma_0(H,C_0)}{\mu_D},\qquad
 \Ex{B}=1+(J+K)\sigma .
\end{equation}
The mean follows from \eqref{slb-eq:max}, because $M$ is independent of $(H,C_0)$ by
Lemma~\ref{slb-lem:flag} and the independence of $C_0$ from the first run. Only the first run
determines the sales of the walk; the subsequent runs enter the charge alone.

\subsubsection{What a pair pays at a sale}

Consider two walks that first reach the same level $j'\ge D$ at the same step, and that take
opposite steps from then on. In coordinates relative to this record their positions are $S$ and
$-S$. The first drawdown on either side occurs exactly when the range $\max S-\min S$ of the
path since the record first reaches $D$. Call the side having this drawdown the \emph{loser}
and the other side the \emph{winner}, and let $m$ be the maximum of the loser's relative
position. At the loser's drawdown the winner sets the record $D-m$. For fresh fair signs,
\begin{equation}\label{slb-eq:m}
 \Prb(m=i)=\frac{2(D-i)}{D(D+1)},\qquad 0\le i<D .
\end{equation}
Indeed, for a specified losing side, its relative position must visit $i$ before $i-D$ and then
$i-D$ before $i+1$. By the range rule these conditions are necessary and sufficient, and their
probability is $\frac{D-i}{D}\cdot\frac1{D+1}$. Either side can lose. Before the loser first
visits $m$ the range is less than $D$, so the loser does not visit $m-D$ before that time.

At the loser's drawdown, the winner continues its first run from a record, and the loser starts
its second run, reading its signs with reversed polarity. From now on the two walks take the
\emph{same} steps. The further increase of the winner's maximum is therefore exactly the maximum
$M_1$ of the loser's second run; at the winner's drawdown both reverse polarity again. Thus the
subsequent maxima of the winner are $M_2,M_3,\ldots$ of the loser, the winner's multiplier is
$C_1$ in the loser's recursion, and the loser's multiplier is $C_0=\Gamma(U_1,C_1)$. The two
maxima are $j'+m$ and $j'+D-m+M_1$. This is the reason for reading the signs after a run stops.

The flags of the pair depend on a little more of the past. For a walk at a record $j'\ge D$,
its \emph{past type} $\mathfrak t$ is the vector of the minima, relative to their starting
levels, of its last $D$ record increments. Since the record increments are independent and
conditioned to succeed, the law $\pi$ of $\mathfrak t$ is a finite law that does not depend on
$j'$ or on the future of the walk. In the construction the two walks of a pair have the same
past, hence the same past type.

\begin{lemma}\label{slb-lem:pairflags}
Consider a pair as above with common past type $\mathfrak t$, and let $h$ and $k$ be the flags
of the loser and the winner. Fix $0\le l\le2$ and put $b=\lfloor\theta_lD\rfloor$.
\begin{enumerate}
\item The event $\{h>l\}$ is a function of $(\mathfrak t,m)$. It holds if $m\ge b$. If $\mathfrak t$
has law $\pi$ independently of the future, then for $m<b$,
\[
 \Prb(h>l\mid m)=\frac{D-b}{D-m}\,q^{b-m}.
\]
\item Conditional on $m$ and $M_1$, the event $\{k>l\}$ is independent of $\mathfrak t$ and of
$M_2,M_3,\ldots$. Its probability is $(1-b/D)q^b$ if $M_1\ge b$. If $M_1<b$, put
$e'=D-m+M_1-b$; the probability is zero if $e'\le0$, and otherwise
\[
 \Prb(k>l\mid m,M_1)=\frac{e'D}{(m+e')(D-m)}\cdot
 \frac{(D-b)(D+1)}{(D-M_1)(D+M_1-b+1)}\cdot\frac{(D-M_1)q^{M_1}}D .
\]
\end{enumerate}
\end{lemma}

\begin{proof}
(i) The loser's maximum is $j'+m$, and its flag examines the visits to $j'+m-D$ between the
first visits to $j'+m-b$ and $j'+m$. After the record at $j'$ the loser does not visit
$j'+m-D$ before $j'+m$, as shown above. If $m\ge b$ the window begins at or after the record,
so $h>l$. If $m<b$, the window begins before the record, and $h>l$ holds if and only if the walk
does not visit $j'+m-D$ during the record increments from the levels $j'+m-b,\ldots,j'-1$.
Since $j'+m-D\ge j'-D$, this is decided by the minima recorded in $\mathfrak t$. Under $\pi$, a
fair walk from $j'+m-b$ reaches $j'$ before $j'+m-D$ with probability $(D-b)/(D-m)$, and the
record increments succeed with probability $q^{-(b-m)}$; the quotient is the stated value, as in
Lemma~\ref{slb-lem:flag}.

(ii) The winner's maximum is $j'+D-m+M_1$. In winner coordinates relative to the record, its
flag examines visits to $f'=M_1-m$ after the first visit to $D-m+M_1-b$. If $M_1\ge b$ the window
lies in the extension after the loser's drawdown, and Lemma~\ref{slb-lem:flag}, applied to the
last $b$ record increments of the extension, gives $(1-b/D)q^b$. Let $M_1<b$, so $e'<D-m$. If
$e'\le0$, the first visit to $e'$ precedes the time at which the winner is at $-m$, which comes
before its drawdown, and $-m\le f'\le e'$; so the winner visits $f'$ in the window and $k\le l$.
Let $e'>0$. Avoidance requires three events, which concern disjoint stretches of fresh signs.
\begin{enumerate}
\item Until the loser first visits $m$, the winner stays below $e'$; otherwise it would later
fall to $-m\le f'$. In terms of $S$, the walk must visit $m$ before $-e'$ rather than merely
before $m-D$. Relative to the first exit in \eqref{slb-eq:m}, this has probability
$\frac{e'}{m+e'}\big/\frac{D-m}{D}$.
\item Measure the depth of the loser below $m$ from the time it first visits $m$; the winner is
at depth minus $m$. The depth is conditioned to reach $D$ before $-1$. After first reaching the
depth $e'+m=D+M_1-b$, it must reach $D$ before $M_1$. A fair walk conditioned to reach $D$
before $-1$ is the Doob transform with harmonic function $(x+1)/(D+1)$, so the probability is
$\frac{D-b}{D-M_1}\cdot\frac{D+1}{D+M_1-b+1}$.
\item During the extension, from the winner's record $D-m$ to its maximum $D-m+M_1$, the winner
avoids the fixed barrier $f'$, which lies $D-M_1$ below the start of the extension. Conditional
on the extension succeeding, this has probability $\frac{D-M_1}D\,q^{M_1}$.
\end{enumerate}
Multiplying gives the formula. The stretches concerned are fresh given $m$ and $M_1$, and they
do not involve the past or the runs after the loser's second run.
\end{proof}

As $D\to\infty$ with $m/D\to y$, $M_1/D\to a$ and $\theta_l D$ integral, the probabilities of
Lemma~\ref{slb-lem:pairflags} converge to
\begin{equation}\label{slb-eq:flaglimits}
 \frac{(1-\theta)e^{\theta-y}}{1-y}\ (y<\theta),\qquad
 \begin{cases}(1-\theta)e^\theta,&a\ge\theta,\\[2pt]
 \dfrac{(1-y+a-\theta)_+(1-\theta)e^{a}}{(1-y)(1+a-\theta)^2},&a<\theta,\end{cases}
\end{equation}
with $\theta=\theta_l$, where $(z)_+=\max(z,0)$, since $e'/D\to1-y+a-\theta$,
$(m+e')/D\to1+a-\theta$, and $q^{M_1}\to e^a$.

\subsection{Trial chains and the coverage inequality}\label{slb-sec:trials}

This subsection isolates the inequality that the construction needs. Fix the target ratio
$0<r<1$ and write $\tau=1-r$. A row of the construction will go through a sequence of
independent \emph{trials}. Wrong guesses deliver loads to the trials, and the fraction of the row
that they miss is at least a product of factors $1/(1+\lambda x)$, one for each opportunity, or
\emph{exposure}, that a trial offers. We now describe these products abstractly.

\begin{definition}\label{slb-def:chain}
A \emph{trial chain} consists of a law of \emph{signals} $s$ on a finite set $\mathcal S$, a
\emph{cost} $z_s\ge0$ for every signal, and, for every signal, a law of \emph{outcomes}. An outcome
either \emph{retires} or \emph{continues}; a continuing outcome specifies a finite list of
\emph{exposures} for the next trial, each with a parameter $\lambda\in(0,1]$. An exposure with
$\lambda=1$ is \emph{ordinary}. The trials have independent signals with the given law, and
conditional on the signals their outcomes are independent. The first trial receives one ordinary
exposure, and each later trial receives the exposures specified by the outcome of its
predecessor. Let $d_s$ be the probability that the outcome of $s$ retires, $p=\Ex{d_s}$, and let
$N_*$ be the index of the first retiring trial. Given \emph{loads} $x:\mathcal S\to[0,\infty)$,
an exposure with parameter $\lambda$ received by a trial with signal $s'$ contributes the factor
$(1+\lambda x_{s'})^{-1}$. Let $\Pi_{x,A}$ be the product of the factors of all exposures
received by the trials $1,\ldots,\min(N_*,A)$, and $\Pi_x=\Pi_{x,\infty}$.
\end{definition}

The chain will be applied with loads satisfying a budget $\Ex{z_sx_s}\le p+\epsilon$, and we need
the conclusion that $\Ex{\Pi_{x,A}}\ge\tau+\delta$. Truncation can only increase the product, so
$\Ex{\Pi_{x,A}}\ge\Ex{\Pi_x}$.

\subsubsection{The renewal schedule}

In a \emph{renewal chain} every continuing outcome specifies exactly one ordinary exposure. The
trials are then independent attempts to retire. For a multiplier $0<c_\star<r$ and $z\ge0$ put
\begin{align}
 \Psi(z,d)&=(r-c_\star)d-\bigl(\sqrt{\tau+rd}-\sqrt{c_\star z}\bigr)_+^2,\qquad0\le d\le1,
 \label{slb-eq:psi}\\
 \Phi_\star(z)&=\max_{0\le d\le1}\Psi(z,d).\label{slb-eq:phistar}
\end{align}
The variable $d$ is a retirement probability. Optimizing it allows a row to be offered again
when the charge $z$ is small, because then the buyer of the row can afford a large load.

\begin{lemma}\label{slb-lem:renewal}
Consider a renewal chain whose signals satisfy $\Ex{\Psi(z_s,d_s)}>\delta_0>0$. If
$x\ge0$ and $\Ex{z_sx_s}\le p+\delta_0/(2c_\star)$, then $\Ex{\Pi_{x,A}}\ge\tau+\delta_0/2$ for
every $A\ge1$.
\end{lemma}

\begin{proof}
We have $p>0$ by \eqref{slb-eq:psi}. Put $b_s=1/(1+x_s)$. Conditioning on the first trial gives
$\Ex{\Pi_x}=\Ex{b_sd_s}+\Ex{b_s(1-d_s)}\,\Ex{\Pi_x}$, so
\[
 \Ex{\Pi_x}=\frac{\Ex{b_sd_s}}{1-\Ex{b_s(1-d_s)}},
\]
whose denominator lies in $[p,1]$. For $a,c\ge0$, minimizing $a/(1+x)+cx$ over $x\ge0$ gives
$a-(\sqrt a-\sqrt c)_+^2$. With $a=\tau+rd_s$, $c=c_\star z_s$, and $x=x_s$, this yields
\[
 \Ex{b_s(\tau+rd_s)}\ge\tau+c_\star p+\Ex{\Psi(z_s,d_s)}-c_\star\Ex{z_sx_s}>\tau+\delta_0/2 .
\]
The left side minus $\tau$ equals the numerator minus $\tau$ times the denominator. Hence the
fraction exceeds $\tau+\delta_0/2$, and truncation only increases the product.
\end{proof}

\subsubsection{The overlapping schedule}

In the overlapping schedule a trial that does not retire may expose the row several times to the
next trial, at records of a walk, and the next trial is anchored at one of them. The exposures
are indexed by $l\in\{0,\ldots,23\}$; index $l$ is reached when a uniform variable $v$ drops
below $(l+1)/24$.

\begin{definition}\label{slb-def:overlap}
An \emph{overlap chain} uses a finite set $\mathcal C$ of states and a law $q$ on
$\{0,\ldots,23\}\times\mathcal C$ with $\sum_jq_{lj}=1/24$ for every $l$. A signal is either
\emph{terminal}, or a triple $s=(\nu,v_0,j)$ in which $\nu$ lies in a finite set $\mathcal N$ and
$(v_0,j)$ has law $q$ independently of $\nu$. A terminal signal always retires. For each
$\nu\in\mathcal N$ there is a lottery over \emph{policies}, independent of $(v_0,j)$. A policy
consists of a \emph{start} $\ell^\star\in\{0,\ldots,24\}$ and sets $\mathcal J_l\subseteq\mathcal
C$ for $l<\ell^\star$, and it defines
\[
 \lambda_l=\frac{24}{l+1}\sum_{j\in\mathcal J_l}q_{lj}
 =\Prb\bigl(v_0=l,\ j\in\mathcal J_l\bigm|v_0\le l\bigr).
\]
The trial \emph{triggers} if $v_0<\ell^\star$. Then it continues, and the next trial receives
\emph{indexed} exposures with parameters $\lambda_l$ for $l=\ell^\star-1,\ell^\star-2,\ldots,v_0$,
together with one ordinary exposure if $j\notin\mathcal J_{v_0}$. Let $t_s$ be the probability
of a trigger given $s$. Without a trigger the trial retires with probability $d_s/(1-t_s)$, where
$0\le d_s\le1-t_s$, and otherwise continues with one ordinary exposure.
\end{definition}

The construction realizes this as follows. The indexed exposures are records of a walk, reached
in the order $\ell^\star-1,\ldots,v_0$. The exposure at index $l$ becomes the \emph{anchor} of the
next trial if $v_0=l$ and $j\in\mathcal J_l$, an event of conditional probability $\lambda_l$
given that index $l$ is reached; if no indexed exposure becomes the anchor, an ordinary exposure
is added as anchor. A row that is hit at an indexed exposure is charged only with the probability
$\lambda_l$ that this exposure is the anchor, and this is why the factor is $1/(1+\lambda_lx)$.

Let $b(x)=1/(1+x)$. For a signal $s$ and $x\ge0$, let $F_s(x)$ be the expectation, over the
policy lottery, of the indicator of a trigger times the product of the factors $(1+\lambda
x)^{-1}$ of all exposures sent to the next trial, and put
\begin{equation}\label{slb-eq:K}
 \mathcal K_s(x)=F_s(x)-t_sb(x).
\end{equation}
For terminal signals $F_s=t_s=\mathcal K_s=0$.

\begin{lemma}\label{slb-lem:centering}
For every $\nu\in\mathcal N$ and $x\ge0$, the average of $\mathcal K_{(\nu,v_0,j)}(x)$ over
$(v_0,j)$ with law $q$ vanishes. Moreover $0\le F_s(x)\le t_s$, $F_s$ is nonincreasing, and
$\lambda_l\le1/(l+1)$.
\end{lemma}

\begin{proof}
Fix a policy. We show by induction on $l<\ell^\star$ that, conditional on $v_0\le l$, the
expected product of the factors at the indices $l,l-1,\ldots,v_0$ and of the possible ordinary
factor equals $b(x)$. Index $l$ contributes $(1+\lambda_lx)^{-1}$. With conditional probability
$\lambda_l$ we have $v_0=l$ and $j\in\mathcal J_l$, and nothing follows. Otherwise either $v_0=l$
and $j\notin\mathcal J_l$, and the ordinary factor $b(x)$ follows, or $v_0<l$, and the induction
hypothesis applies; in both cases the expected remaining product is $b(x)$, because $(v_0,j)$
conditional on $v_0\le l-1$ is distributed as required. Since
$(\lambda_l+(1-\lambda_l)b(x))/(1+\lambda_lx)=b(x)$, the claim follows, including the base case
$l=0$. A trigger is the event $v_0\le\ell^\star-1$, so the trigger-weighted product averages to
$\Prb(v_0<\ell^\star)\,b(x)$, which is the average of $t_sb(x)$. The remaining assertions are
immediate, using $\lambda_l\le\frac{24}{l+1}\Prb(v_0=l)=\frac1{l+1}$.
\end{proof}

We use the variable $\zeta=\zeta(x)=x/(2+x)\in[0,1)$. In it
\begin{equation}\label{slb-eq:zeta}
 b(x)=\frac{1-\zeta}{1+\zeta},\qquad \frac1{1+\lambda x}=\frac{1-\zeta}{1-(1-2\lambda)\zeta},
\end{equation}
so $\mathcal K_s$ is a rational function of $\zeta$ that is analytic on $|\zeta|<1$ and vanishes
at $\zeta=0$. Write $\mathcal K_s=\sum_{l\ge1}\mathcal K_{s,l}\zeta^l$. By
Lemma~\ref{slb-lem:centering}, $\Ex{\mathcal K_{s,l}\mid\nu}=0$ for every $l$.

The following proposition is the overlapping analogue of Lemma~\ref{slb-lem:renewal}. Its
hypotheses consist of exact structural properties and finitely many numerical inequalities, which
Section~\ref{slb-sec:overlap-cert} verifies with a computer. Put
\[
 r=0.258449,\qquad c_\star=0.20097,\qquad \epsilon_0=10^{-6}.
\]
The certificate supplies, for every signal, a \emph{reference load} $X_s$, with $X_s=0$ for
terminal signals, and two vectors $(\hat g_l)_{l=1}^{18}$ and $(\hat B_l)_{l=1}^{18}$ with
$|\hat B_l|<0.0113$; we put $\hat g_l=\hat B_l=0$ for $l>18$. Define
\begin{gather*}
 \bar g_s=\tau+rd_s+\sum_{l\ge1}\mathcal K_{s,l}\hat g_l,\qquad
 B_0(x)=b(x)+\sum_{l\ge1}\hat B_l\zeta(x)^l,\\
 \Phi_s=(r-c_\star)d_s+X_s\bigl(c_\star z_s-b(X_s)\bar g_s\bigr),\qquad
 \Xi_s=z_sX_s-d_s,\\
 R_l=\Ex{\zeta(X_s)^l\bar g_s}-\hat g_l,\qquad
 R'_l=\Ex{(B_0(X_s)-1)\mathcal K_{s,l}}-\hat B_l .
\end{gather*}
Thus $\bar g_s=1$ for terminal signals. Here $\bar g_s$ approximates the value of the chain seen
from a trial with signal $s$, the coefficients $\hat g_l$ approximate the moments
$\Ex{\zeta(X_s)^lg_s}$, and $B_0$ approximates an adjoint function defined in the proof.

\begin{proposition}\label{slb-prop:overlap}
Consider an overlap chain with costs $z_s$ and reference loads $X_s$ that satisfies the
following conditions, in which $1\le l\le18$ unless indicated otherwise.
\begin{enumerate}
\item[\textup{(O1)}] $p>0.49$, $\Ex{t_s}<0.48$, $9\epsilon_0<\Ex{\Phi_s}<28\epsilon_0$, and
$|\Ex{\Xi_s}|<280\epsilon_0$.
\item[\textup{(O2)}] For every signal, $0.299<\bar g_s<1.301$, $0\le X_s\le0.46$, and
$c_\star z_s+\bar g_sB_0'(X_s)\ge-\epsilon_0$, with $|c_\star z_s+\bar g_sB_0'(X_s)|\le\epsilon_0$
if $X_s>0$.
\item[\textup{(O3)}] $|R'_l|\le23\epsilon_0$, $|R_1|\le11\epsilon_0$, $|R_2|\le2.3\epsilon_0$, and
$\sum_{l=3}^{18}|R_l|\le0.55\epsilon_0$.
\item[\textup{(O4)}] For every signal, $|\mathcal K_{s,1}|\le8.1$, $|\mathcal K_{s,2}|\le30.1$, and
$|\mathcal K_{s,l}|\le121$ for $3\le l\le18$. Moreover $\Ex{|\mathcal K_{s,1}|}\le0.56$ and
$\Ex{|\mathcal K_{s,l}|}\le1.14$ for $2\le l\le18$.
\end{enumerate}
Then every load $x\ge0$ with $\Ex{z_sx_s}\le p+10^{-7}$ satisfies
$\Ex{\Pi_x}\ge\tau+5\epsilon_0$.
\end{proposition}

The idea of the proof is a first-order expansion around the reference loads $X$, which are close
to optimal for the chain. We cut the chain at its first trial without a trigger and solve the
resulting linear equations approximately with power series in $\zeta$. An adjoint function gives
the gradient of the chain value in the loads, and condition~(O2) says that this gradient is
nearly proportional to the costs where $X_s>0$, which is the optimality condition for minimizing
the product under the budget. Convexity then controls arbitrary loads.

\begin{proof}
\emph{Step 1: a renewal at the first trial without a trigger.} Stop the chain at its first trial
without a trigger, and pay one if this trial retires and $\tau$ otherwise, multiplied by all
factors received so far. Let $Q(x)$ be the expectation, and write $Q=A_1+\tau B_1$ according to
the two payments. If the stopping trial does not retire, the next trial receives one ordinary
exposure, exactly as the first trial does. Hence $\Ex{\Pi_x}=A_1+B_1\Ex{\Pi_x}$ with
$0\le B_1<1$, so $\Ex{\Pi_x}=A_1/(1-B_1)$, and $Q(x)\ge\tau+\eta_0$ implies
$\Ex{\Pi_x}\ge\tau+\eta_0/(1-B_1)\ge\tau+\eta_0$ for $\eta_0\ge0$. It suffices to show
$Q(x)>\tau+5\epsilon_0$.

\emph{Step 2: equations.} Let $g_s$ be the expected payment of the stopped chain seen from a trial
with signal $s$, excluding the factors of the exposures that this trial receives. Conditioning on
the outcome and the next signal $s'$,
\begin{equation}\label{slb-eq:g}
 g_s=\tau(1-t_s)+rd_s+\mathbb E_{s'}\bigl[F_s(x_{s'})g_{s'}\bigr],\qquad
 Q=\mathbb E_s\bigl[b(x_s)g_s\bigr],
\end{equation}
since a trial without a trigger pays one with probability $d_s$ and $\tau$ with probability
$1-t_s-d_s$. The operator $h\mapsto\mathbb E_{s'}[F_s(x_{s'})h_{s'}]$ has norm at most
$\Ex{t_s}<0.48$ on $L^1$ and on $L^\infty$ of the signal law, by Lemma~\ref{slb-lem:centering}, so
\eqref{slb-eq:g} determines $g$.

From now on until Step 7 the loads are the reference loads $X$. Let
$(\mathfrak Kh)_s=\mathbb E_{s'}[\mathcal K_s(X_{s'})h_{s'}]$. Since $0\le F_s\le t_s$ we have
$\mathcal K_s(x)\le t_s(1-b(x))$ and $|\mathcal K_s(x)|\le t_s\le1$, and by centering
$\mathbb E_s|\mathcal K_s(x)|=2\,\mathbb E_s\mathcal K_s(x)^+\le2(0.48)(1-b(0.46))<0.31$ for
$x\le0.46$. Thus $\mathfrak K$ has norm less than $0.31$ on $L^1$. Define $B$ on $[0,0.46]$ and
$\varsigma$ by
\[
 B(x)=b(x)+\mathbb E_s\bigl[B(X_s)\mathcal K_s(x)\bigr],\qquad
 \varsigma=\frac1{1-\mathbb E_s[B(X_s)t_s]} .
\]
The first equation is a contraction with factor $0.31$ in the uniform norm.

\emph{Step 3: tails of the power series.} On the circle $|\zeta|=0.9$, the factor
$(1-\zeta)/(1-(1-2\lambda)\zeta)$ has modulus at most $1/(1-\frac{18}{19}\lambda)$: writing
$c=1-2\lambda\in[-1,1]$ and $\zeta=0.9e^{i\phi}$, its squared modulus is a ratio of two affine
functions of $\cos\phi$ whose derivative has the sign of $(c-1)(1-0.81c)\le0$, so the maximum is
at $\zeta=-0.9$. Since $\lambda_l\le1/(l+1)$, the indexed factors with $l\ge1$ multiply to at most
$\prod_{l=1}^{23}(l+1)/l=24$, and the factor at index $0$ and an ordinary factor are at most $19$
each. With $|b|\le19$ on the circle, $|\mathcal K_s|\le24\cdot19^2+19<9000$ there. Cauchy's
estimate gives $|\mathcal K_{s,l}|\le9000/0.9^l$. Since $\zeta(0.46)<0.187$ and $\zeta'\le1/2$, on
$[0,0.46]$ the tail $\sum_{l\ge19}\mathcal K_{s,l}\zeta^l$ is below $2\cdot10^{-9}$ in absolute
value and its derivative in $x$ is below $2\cdot10^{-7}$.

\emph{Step 4: the adjoint function.} Using $\Ex{\mathcal K_{s,l}}=0$, the function $B_0$
satisfies
\[
 B_0(x)-b(x)-\mathbb E_s\bigl[B_0(X_s)\mathcal K_s(x)\bigr]
 =-\sum_{l\le18}R'_l\zeta^l-\sum_{l\ge19}\zeta^l\,\Ex{B_0(X_s)\mathcal K_{s,l}} .
\]
On $[0,0.46]$ this residual is below $23\epsilon_0\sum_{l\ge1}0.187^l+10^{-8}<5.4\epsilon_0$ in
absolute value, and its derivative is below $11.5\epsilon_0/(1-0.187)^2+0.3\epsilon_0<18\epsilon_0$.
By the contraction, $\|B-B_0\|_\infty<5.4\epsilon_0/0.69<8\epsilon_0$. Differentiating the
equations for $B$ and $B_0$ and using $\mathbb E_s|\mathcal K'_s(x)|=2\,\mathbb E_s(\mathcal
K'_s(x))^+\le2\,\mathbb E_s[t_s|b'(x)|]\le1$, which holds by centering and because $F_s$ is
nonincreasing, gives $\|B'-B_0'\|_\infty<8\epsilon_0+18\epsilon_0<27\epsilon_0$. Since
$|\hat B_l|<0.0113$, it follows that $0<B\le1.01$ and $|B'|\le1.01$, and hence $1\le\varsigma<2$.

\emph{Step 5: the value of the reference loads.} Put $R^*_s=\sum_{l\ge1}\mathcal K_{s,l}R_l$,
where $R_l=\Ex{\zeta(X_s)^l\bar g_s}$ for $l>18$. By (O3), (O4), and Step 3,
$\|R^*\|_\infty<(8.1\cdot11+30.1\cdot2.3+121\cdot0.55+0.01)\epsilon_0<230\epsilon_0$ and
$\|R^*\|_1<(0.56\cdot11+1.14\cdot2.85+0.01)\epsilon_0<10\epsilon_0$. Since
$\mathbb E_{s'}[t_sb(X_{s'})g_{s'}]=t_sQ$, equation~\eqref{slb-eq:g} reads
$g=\tau(1-t)+rd+tQ+\mathfrak Kg$, while $\mathfrak K\bar g=\sum_l\mathcal K_{\cdot,l}(\hat
g_l+R_l)$. Subtracting,
\begin{equation}\label{slb-eq:gdiff}
 g-\bar g=\mathfrak K(g-\bar g)+R^*+(Q-\tau)t .
\end{equation}
Multiply by $B(X_s)$ and take expectations. By the definition of $B$,
$\mathbb E_s[B(X_s)(\mathfrak Kh)_s]=\mathbb E_{s'}[(B(X_{s'})-b(X_{s'}))h_{s'}]$, so
$\mathbb E_s[b(X_s)(g_s-\bar g_s)]=\Ex{B(X_s)R^*_s}+(Q-\tau)\Ex{B(X_s)t_s}$, that is,
\[
 \frac{Q-\tau}{\varsigma}=\Ex{b(X_s)\bar g_s}-\tau+\Ex{B(X_s)R^*_s}
 =\Ex{\Phi_s}-c_\star\Ex{\Xi_s}+\Ex{B(X_s)R^*_s}.
\]
For the second equality we used $\Ex{\bar g_s}=\tau+rp$, by centering, and $b(X)-1=-Xb(X)$.
For every $l$, $|\Ex{B(X_s)\mathcal K_{s,l}}|=|\Ex{(B(X_s)-1)\mathcal K_{s,l}}|\le|\hat
B_l|+|R'_l|+8\epsilon_0\cdot1.14<0.012$, so $|\Ex{B(X_s)R^*_s}|<0.2\epsilon_0$. With (O1) this
gives $|Q-\tau|<170\epsilon_0$. Then \eqref{slb-eq:gdiff} gives
$\|g-\bar g\|_1<(10+170\cdot0.48)\epsilon_0/0.69<134\epsilon_0$ and, using $|\mathcal K_s|\le1$,
$\|g-\bar g\|_\infty<(230+170+134)\epsilon_0<535\epsilon_0$.

\emph{Step 6: the gradient.} Consider loads $X+\Delta$. Differentiating \eqref{slb-eq:g} gives
$(I-\mathfrak F)\,dg=(d\mathfrak F)g$ with $(\mathfrak Fh)_s=\mathbb E_{s'}[F_s(X_{s'})h_{s'}]$,
and the derivative of $Q$ in the direction $\Delta$ is
\[
 \mathbb E_{s'}\Bigl[g_{s'}\Delta_{s'}\bigl(b'(X_{s'})
 +\varsigma\,\mathbb E_s[B(X_s)F_s'(X_{s'})]\bigr)\Bigr]
 =\varsigma\,\mathbb E_{s'}\bigl[g_{s'}B'(X_{s'})\Delta_{s'}\bigr].
\]
Here $\varsigma B(X_\cdot)$ is the solution of the adjoint equation
$\beta_{s'}=b(X_{s'})+\mathbb E_s[\beta_sF_s(X_{s'})]$, as one checks by substituting
$F_s=t_sb+\mathcal K_s$ and using $\varsigma(1-\Ex{B(X_s)t_s})=1$; the same substitution gives
the equality. The differentiation is justified path by path, since the signal set is finite, a
trial sends at most $25$ exposures, and the number of triggers before stopping has a geometric
tail.

\emph{Step 7: arbitrary loads.} Each path of the stopped chain contributes its payment times
$\exp(\varphi(x))$, where $\varphi(x)=-\sum\log(1+\lambda x_{s'})$ over the exposures on the path
is convex in the loads. By $e^v\ge e^w(1+v-w)$ and convexity, $\exp(\varphi(X+\Delta))$ is at
least $\exp(\varphi(X))$ times one plus the first-order change of $\varphi$, plus the excess of
the first factor $-\log(1+x_{s_1})$ over its tangent, where $s_1$ is the first signal. With
$u=\Delta_{s_1}/(1+X_{s_1})>-1$ this excess is $u-\log(1+u)\ge u^2/(2(1+|u|))$. Conditional on
$s_1=s$ the payment times $\exp(\varphi(X))$ has expectation $b(X_s)g_s$, and
$b(X_s)g_s/(2\varsigma(1+X_s)^2)>(0.684)(0.298)/(4\cdot2.132)>0.022$ by (O2) and Step 5.
Together with Step 6,
\[
 \frac{Q(X+\Delta)-\tau}{\varsigma}\ge\frac{Q(X)-\tau}{\varsigma}
 +\Ex{g_sB'(X_s)\Delta_s}+0.022\,\Ex{\frac{\Delta_s^2}{1+|\Delta_s|}} .
\]
Write $g_sB'=-c_\star z_s+(c_\star z_s+\bar g_sB_0')+(g_s-\bar g_s)B'+\bar g_s(B'-B_0')$, all at
$X_s$. By (O2) the second term times $\Delta_s$ is at least $-\epsilon_0|\Delta_s|$: if $X_s=0$
then $\Delta_s\ge0$. The other two are at least $-1.01|g_s-\bar g_s||\Delta_s|$ and
$-1.301\cdot27\epsilon_0|\Delta_s|$. Hence $g_sB'(X_s)\Delta_s\ge-c_\star z_s\Delta_s-a_s|\Delta_s|$
with $a_s=37\epsilon_0+1.01|g_s-\bar g_s|$, so that $\max_sa_s<0.00058$ and $\Ex{a_s}<0.000173$.
For $|\Delta_s|\le1$ we have $0.022\Delta_s^2/(1+|\Delta_s|)-a_s|\Delta_s|\ge-a_s^2/0.044$, and for
$|\Delta_s|>1$ this difference is nonnegative. Its expectation is therefore more than
$-0.00058\cdot0.000173/0.044>-2.3\epsilon_0$. Finally, the budget gives
$\Ex{z_s\Delta_s}\le p+10^{-7}-\Ex{z_sX_s}=10^{-7}-\Ex{\Xi_s}$. Combining with Step 5 and (O1),
\[
 \frac{Q(X+\Delta)-\tau}{\varsigma}\ge\Ex{\Phi_s}-0.2\epsilon_0-0.1c_\star\epsilon_0-2.3\epsilon_0
 >6\epsilon_0,
\]
and $\varsigma\ge1$ completes the proof by Step 1.
\end{proof}

\subsection{Paired walks as trials}\label{slb-sec:schemes}

A trial of a row reads a \emph{block} of $K$ fair signs $\varepsilon=(\varepsilon_1,\ldots,
\varepsilon_K)$, some auxiliary bits, and a past type $\mathfrak t$, and runs the paired
experiment of Section~\ref{slb-sec:walks}: the first walk takes the steps $\varepsilon_i$ and the
second the steps $-\varepsilon_i$, starting from a common record with past type $\mathfrak t$.
The same experiment describes an edge whose two endpoints take opposite steps after a common
sale. We now specify, for each schedule, the signal, cost, and outcome of a trial, and the
properties that the construction will use.

\begin{definition}\label{slb-def:scheme}
A \emph{trial scheme} with parameters $D,K$ assigns to every past type $\mathfrak t$, block
$\varepsilon$, and string of auxiliary bits a signal $s$ in a finite set, a cost $z_s\ge0$, and
an outcome: \emph{retire}, \emph{continue without trigger}, or \emph{trigger}. A triggered trial
also lists \emph{records} at distinct displacements $1\le\delta_1<\cdots<\delta_\iota<K$, each
with an index $l$ and the parameter $\lambda_l$, and designates at most one of them as the
\emph{anchor}. Let $\bar z(\mathfrak t,\varepsilon)$ be the mean cost over the auxiliary bits,
$d(\mathfrak t)>0$ the probability of retirement given $\mathfrak t$, and
\[
 p=\Bigl(\mathbb E_{\mathfrak t\sim\pi}\frac1{d(\mathfrak t)}\Bigr)^{-1},\qquad
 \alpha(\mathfrak t)=\frac{p\,\pi(\mathfrak t)}{d(\mathfrak t)} .
\]
We require the following, for constants $0<\eta<1$ and $\epsilon_{\rm T},\delta_{\rm T}>0$.
\begin{enumerate}
\item[\textup{(R1)}] \emph{(Payment.)} For $D\le j'<J$, any two walks at a common record $j'$ with
common past type $\mathfrak t$ whose next $K$ steps are $\varepsilon$ and $-\varepsilon$ satisfy
$(1-\eta)w_{j'}\bar z(\mathfrak t,\varepsilon)\le(B_{\rm left}+B_{\rm right})/2$, whatever their
other steps.
\item[\textup{(R2)}] \emph{(Timing.)} Retirement and the trigger are decided by $\mathfrak t$, the
auxiliary bits, and the signs before the first listed record, and a triggered trial does not
retire. The list of records up to any displacement is decided by $\mathfrak t$, the auxiliary
bits, and the signs up to that displacement.
\item[\textup{(R3)}] \emph{(Hazards.)} Conditional on $\mathfrak t$, the auxiliary bits, and the
signs up to a listed record of index $l$, the probability that this record is the anchor is at
most $\lambda_l$.
\item[\textup{(R4)}] \emph{(Coverage.)} Draw the past types of independent trials from $\alpha$,
with uniform blocks and auxiliary bits, and let a trial send to the next one the exposures given
by its listed records with parameters $\lambda_l$, together with an ordinary exposure unless a
record is the anchor; without a trigger it sends one ordinary exposure. For every $A\ge1$ and
every function $x(\mathfrak t,\varepsilon)\ge0$ with $\Ex{\bar zx}\le p+\epsilon_{\rm T}$, the
product of Definition~\ref{slb-def:chain} satisfies $\Ex{\Pi_{x,A}}\ge\tau+\delta_{\rm T}$.
\end{enumerate}
\end{definition}

In (R4) the expectation $\Ex{\bar zx}$ is over $\mathfrak t\sim\alpha$ and a uniform block, and
$p$ is the retirement probability of a trial under this law. A load that depends on $(\mathfrak
t,\varepsilon)$ may be replaced by its conditional mean given the signal: the product is the
exponential of a convex function of the loads, the trials are independent, and outcomes depend
on the signal only, so Jensen's inequality can only decrease $\Ex{\Pi_{x,A}}$, while
$\Ex{\bar zx}=\Ex{z_sx}$ is unchanged. Thus (R4) follows from the corresponding statement for
loads that are functions of the signal.

\subsubsection{The renewal scheme}\label{slb-sec:renewal-scheme}

Put $r=0.259449$ and $c_\star=0.19645$. The automaton has the states $c_i=i/100$ for
$65\le i\le150$, a nondecreasing step function $g$ on $[0,\infty)$ with value $c_{65}$ on
$[0,\kappa_1)$, value $c_{65+i}$ on $[\kappa_i,\kappa_{i+1})$, and value $c_{150}$ on
$[\kappa_{85},\infty)$, where $\kappa_1<\cdots<\kappa_{85}$ are the breakpoints listed in the
ancillary program \texttt{slb\_renewal\_check.py} (divided by $10^5$; $\kappa_1=0.15134$), the
transition $\Gamma(u,c)=g(u/c)$, and the values $\Gamma_0(h,c)=c$, which do not depend on the
flag. The reset condition holds with $u_{\rm r}=0.65\kappa_1$. The flags play no role here.

For uncapped maxima, Section~\ref{slb-sec:walks} shows that half the sum of the charges of a pair
at a sale at price $w_{j'}$, divided by $w_{j'}$, equals
\begin{equation}\label{slb-eq:zD}
 Z_D=\frac{q^mg(X)+q^{D-m}/X}{2\mu_D},\qquad X=U_1/C_1 ,
\end{equation}
where $m$ has the law \eqref{slb-eq:m} and is independent of $(U_1,C_1)$. A trial computes
$Z_{D,K}$ from its block: it simulates the pair, and if the $K$ signs suffice to see the first
drawdown, the loser's second run (giving $U_1$), and a reset at some index $i\ge2$ of the loser's
recursion (determining $C_1$), it returns \eqref{slb-eq:zD}; otherwise it returns
$c_{65}/\mu_D$. The signal is $s=Z_{D,K}$ and the cost is $z_s=s$. The trial retires with
probability $d(s)$, a dyadic rational chosen below, decided by its auxiliary bits, and otherwise
continues without trigger. It never triggers.

\begin{lemma}\label{slb-lem:renewal-scheme}
For every $A\ge1$ and $J>D$ there are $D$, $K$, and dyadic $d(\cdot)$ such that the renewal scheme
satisfies \textup{(R1)}--\textup{(R4)} with $\eta=0$, $\delta_{\rm T}=4\cdot10^{-8}$, and
$\epsilon_{\rm T}=10^{-7}$; in fact $D$, $K$, and $d$ can be chosen independently of $A$ and $J$.
\end{lemma}

\begin{proof}
Let $Y$ have density $2(1-y)$ on $(0,1)$, let $U_1,U_2,\ldots$ be independent uniform on $(0,1)$,
let $C_i$ be defined by \eqref{slb-eq:rec} from these $U_i$, put $\mu=\Ex{C_0}$, and let
\[
 Z_\infty=\frac{e^Yg(X)+e^{1-Y}/X}{2\mu},\qquad X=U_1/C_1 .
\]
Section~\ref{slb-sec:verify-renewal} verifies $\Ex{\Phi_\star(Z_\infty)}>10^{-7}$. We have
$\Ex{\Phi_\star(Z_D)}\to\Ex{\Phi_\star(Z_\infty)}$ as $D\to\infty$. Indeed, couple the maxima by
$M_i=\lfloor-\log_qu_i\rfloor$ for independent uniforms $u_i$; these have the law
\eqref{slb-eq:max} and $q^{-M_i}\to u_i$. A reset with $u_i<u_{\rm r}/2$ is a reset for all large
$D$, and almost surely no $u_i/c$, for the finitely many states $c$, is a breakpoint of $g$ on any
finite stretch, so the recursion stabilizes almost surely and $\mu_D\to\mu$. Also $m/D\to Y$ in law
by \eqref{slb-eq:m}, and $D\log q\to1$. Since $\Phi_\star$ is bounded and continuous, the claim
follows. Choose $D$ with $\Ex{\Phi_\star(Z_D)}>9\cdot10^{-8}$; then $Z_{D,K}\to Z_D$ almost surely
as $K\to\infty$, so we may choose $K$ with $\Ex{\Phi_\star(Z_{D,K})}>8.5\cdot10^{-8}$. The law of
$Z_{D,K}$ is finite; for each value $z$ choose a dyadic $d(z)\in(0,1)$ so close to a maximizer in
\eqref{slb-eq:phistar} that $\Ex{\Psi(Z_{D,K},d(Z_{D,K}))}>\delta_0=8\cdot10^{-8}$.

(R1) holds with $\eta=0$. If the trial is resolved, the two maxima are $j'+m$ and
$j'+D-m+M_1\le j'+K$, both below $J+K$, and the multipliers are $g(U_1/C_1)$ and $C_1$, decided
before the two paths can stop taking opposite steps; so $w_{j'}Z_{D,K}=(B_{\rm left}+B_{\rm
right})/2$. Otherwise both maxima are at least $j'$ and both multipliers at least $c_{65}$.
(R2) and (R3) are vacuous. The retirement probability $d(\mathfrak t)$ does not depend on
$\mathfrak t$, so $\alpha=\pi$, and the chain of (R4) is a renewal chain with signal law that of
$Z_{D,K}$. By the remark after Definition~\ref{slb-def:scheme} and Lemma~\ref{slb-lem:renewal}
with $\delta_0$, (R4) holds with $\epsilon_{\rm T}=\delta_0/(2c_\star)>10^{-7}$ and
$\delta_{\rm T}=\delta_0/2$.
\end{proof}

\subsubsection{The overlapping scheme}\label{slb-sec:overlap-cert}

Put $r=0.258449$. The automaton uses the ancillary table \texttt{slb\_overlap\_table.txt}: its
first $120$ rows form an integer array $G[i,c]$ with $0\le i<120$ and $c\in\mathcal C=
\{0,\ldots,30\}$, and its last four rows form an array $G_0[h,c]$ with entries in
$[0.526,1.507]$. Put
\[
 \Gamma(u,c)=G\bigl[\min(\lfloor120u\rfloor,119),c\bigr],\qquad \Gamma_0(h,c)=G_0[h,c],\qquad
 (\theta_0,\theta_1,\theta_2,\theta_3)=(0.4,0.62,0.8,1).
\]
The row $G[0,\cdot]$ is constant, so the reset condition holds with $u_{\rm r}=1/120$.

\paragraph{The limiting signal.}
We first describe the law that the certificate uses. Let $y$ have density $2(1-y)$ on $(0,1)$,
and let $u=U_1$ and $v=U_2,U_3,\ldots$ be independent uniform on $(0,1)$. Let $C_i$ be defined
by~\eqref{slb-eq:rec}; their common law $\pi_{\mathcal C}$ is the stationary law of the chain
$c\mapsto\Gamma(U,c)$, computed exactly by \texttt{slb\_overlap\_prep.py}. Put
$i=\lfloor120u\rfloor$, $j=C_1$, and $v_0=\lfloor24v\rfloor$, and let $q_{lj}=\Prb(v_0=l,C_1=j)$.
The flags $h,k$ have the conditional laws \eqref{slb-eq:flaglimits} with $a=-\log u$: $h$ given
$y$, and $k$ given $(y,u)$ independently of $(h,v,U_3,\ldots)$. Let $\mu=\Ex{G_0[H,C_0]}$, where
$H$ is independent of $C_0$ with $\Prb(H>l)=(1-\theta_l)e^{\theta_l}$, the limit of
Lemma~\ref{slb-lem:flag}.

If $u<0.05$, the signal is terminal with cost $5$. Otherwise interpolate $y$ randomly to one of
the two adjacent multiples $Y$ of $1/150$ with mean $y$, and independently interpolate $u$ to an
endpoint $U$ of its bin $[i/120,(i+1)/120]$ such that $\Ex{1/U}=1/u$. The signal is
$s=(\nu,v_0,j)$ with $\nu=(i,Y,U,h,k)$, and its cost is
\begin{equation}\label{slb-eq:overlapcost}
 z_s=\frac{e^YG_0[h,G[i,j]]+e^{1-Y}G_0[k,j]/U}{2\mu(1+0.127/150^2)} .
\end{equation}
Since $\Ex{e^{\pm(Y-y)}}\le1+e^{1/150}/(8\cdot150^2)<1+0.127/150^2$ by Taylor expansion and the
variance bound for a two-point interpolation, the mean of $z_s$ over the interpolation is at most
$(e^yG_0[h,G[i,j]]+e^{1-y}G_0[k,j]/u)/(2\mu)$.

\paragraph{Policies and the certificate.}
The program \texttt{slb\_overlap\_check.cpp} assigns to every $\nu$ a lottery over $30$ policies,
the $l$th with probability $(l+1)/465$ for $l=0,\ldots,29$, a retirement probability $d_s\le1-t_s$
and a reference load $X_s$ to every signal, and the vectors $\hat g$ and $\hat B$. The program
skips the groups $(i,Y,U,k)$ whose four computed masses are all below $10^{-22}$; signals in
skipped groups are declared terminal. Terminal signals retire with certainty, never trigger, and
have $X_s=0$. A skipped group keeps its cost \eqref{slb-eq:overlapcost} in the construction, but
in conditions (O1)--(O4) we give it cost $5$. The policies are the output of a heuristic search;
no property of the search is used, only the inequalities checked afterwards.

The past type enters through $h$. In the limiting law we do not construct a past; instead the
program computes \emph{base means}, that is, means when $h$ has its conditional law given $y$, and
\emph{ranges}. For a statistic $\phi$ of the signal, write $F_\phi(\gamma,h)$ for its conditional
mean given the group $\gamma=(i,Y,U,k)$ and the flag $h$. The flag $h=l<3$ is \emph{feasible} at
$\gamma$ if $Y\le\theta_l$; since each $\theta_l$ is a multiple of $1/150$, every flag that occurs
with positive probability for some $y$ interpolated to $Y$ is feasible. The range of $\phi$ is
the mean over $\gamma$ of $\max|F_\phi(\gamma,h)-F_\phi(\gamma,h')|$ over feasible $h,h'$.
Section~\ref{slb-sec:verify-overlap} verifies the following enclosures, in which all entries
include rounding and quadrature errors, $\epsilon_0=10^{-6}$, and the residual entries are
absolute values of base means of $R_l$ and $R'_l$, that is, after subtracting $\hat g_l$ or
$\hat B_l$.
\begin{equation}\label{slb-eq:tables}
\begin{array}{c|cc}
 &\text{base mean}&\text{range}\\\hline
 d_s&[0.5083,0.5084]&0.0126\\
 \Phi_s/\epsilon_0&[18.5,18.7]&1260\\
 \Xi_s/\epsilon_0&[-163,-162]&16800\\
 t_s&<0.452&\\
 |\mathcal K_{s,1}|&<0.53&\\
 |\mathcal K_{s,l}|,\ 2\le l\le18&<1.06&
\end{array}
\qquad
\begin{array}{c|cc}
 &\text{base residual}/\epsilon_0&\text{range}/\epsilon_0\\\hline
 R_1&1.1&1275\\
 R_2&0.25&246\\
 \sum_{l=3}^{18}R_l&0.07&55\\
 R'_l\ (\text{each})&10&1175
\end{array}
\end{equation}
The total base mass of terminal signals from skipped groups is below $4\cdot10^{-9}$. For every
signal the program also verifies the pointwise conditions of (O2) and (O4), with the margins
stated in Section~\ref{slb-sec:verify-overlap}.

\paragraph{The finite trials.}
A trial with past type $\mathfrak t$ runs the pair on its block. Take $D$ divisible by $150$, so
that every $\theta_lD$ is an integer. Let $m$ be the loser's relative maximum and $y=m/D$, let
$M_1$ and $M_2$ be the maxima of the loser's second and third runs, and put $u=q^{-M_1}$,
$v=q^{-M_2}$, $i=\min(\lfloor120u\rfloor,119)$, and $v_0=\min(\lfloor24v\rfloor,23)$. The loser's
and the winner's flags are $h$ and $k$, and $j=C_1$ in the loser's recursion. The trial is
\emph{resolved} if its $K$ signs suffice to see both drawdowns, the third run, and a reset at some
index $i'\ge2$. An unresolved trial has cost $0.2$, does not trigger, and does not retire. A
resolved trial with $u<0.05$ is terminal with cost $5$. Otherwise the auxiliary bits of the trial
perform the interpolation, choose the policy, and decide retirement without trigger with
probability $d_s/(1-t_s)$, all with dyadic coins.

The third run starts at the second drawdown. Its \emph{index} $l<23$ is \emph{reached} when the
running maximum $M'$ of the third run first satisfies $q^{-M'}<(l+1)/24$, and the record is the
first visit to that level; index $23$ is reached at the start of the third run. Thus index $l$ is
reached if and only if $v_0\le l$, and for large $D$ distinct indices are reached at distinct
records. On a trigger, the listed records are those of indices $\ell^\star-1,\ldots,v_0$, and the
record of index $l$ is the anchor if $v_0=l$ and $j\in\mathcal J_l$. The parameter of index $l$ is
\[
 \lambda_{l,D}=\frac{\Prb(v_0=l,\ C_1\in\mathcal J_l)}{\Prb(v_0\le l)}
\]
for untruncated fresh runs. All listed records come before the third run's drawdown, hence at
displacements below $K$.

\begin{lemma}\label{slb-lem:overlap-scheme}
For every $\eta>0$ there are $\epsilon_{\rm T},\delta_{\rm T}>0$, namely
$\epsilon_{\rm T}=\delta_{\rm T}=10^{-8}$, with the following property. For every $A\ge1$ and
all sufficiently large $D$, then $K$, and then coin precision, the overlapping scheme satisfies
\textup{(R1)}--\textup{(R4)} for every $J>D$.
\end{lemma}

\begin{proof}
(R1). Let $j'\ge D$. If the trial is resolved, the two maxima are $j'+m$ and $j'+D-m+M_1\le
j'+K<J+K$, the loser's multiplier is $\Gamma(u,j)=G[i,j]$, and the winner's is $j$, all decided by
the $K$ signs. Hence $(B_{\rm left}+B_{\rm right})/(2w_{j'})=(q^mG_0[h,G[i,j]]+q^{D-m}G_0[k,j]/u)/
(2\mu_D)$. Since $e^{m/D}\le q^me^{1/(2D)}$ for $0\le m\le D$ and $\mu_D\to\mu$, the mean cost
over the interpolation is at most $(1-\eta)^{-1}$ times this for large $D$. If $u<0.05$, the
winner alone pays $q^{D-m}G_0[k,j]/(2u\mu_D)\ge20\cdot0.526/(2\mu_D)>5$ for large $D$, as
$\mu<1.004$. If the trial is unresolved, both maxima are at least $j'$ and both multipliers at least
$0.526$, and $0.526/\mu_D>0.2$.

(R2). The flags $h$ and $k$, the values $y$ and $u$, and hence the interpolation, the policy, the
trigger, and retirement are decided by $\mathfrak t$, the auxiliary bits, and the signs through
the second drawdown, which precedes every record of the third run; a trigger excludes retirement.
Whether an index is reached by a given displacement depends only on the signs so far.

(R3). Given everything up to a listed record of index $l$, the rest of the third run and the
later runs are fresh, and the record is the anchor if $v_0=l$ and $C_1\in\mathcal J_l$; for
untruncated runs this has conditional probability $\lambda_{l,D}$, and requiring resolution can
only decrease it.

(R4). Suppose (R4) fails along a sequence of $D\to\infty$, with $K$ and the coin precision chosen
so that nonresolution and all coin errors have probability below $1/D$. By the remark after
Definition~\ref{slb-def:scheme} we may take the violating loads to be functions of the signal.
The signals of resolved trials lie in a fixed finite alphabet. Pass to a subsequence along
which the signal laws under $\alpha$, the hazards $\lambda_{l,D}$, and the coin-implemented
probabilities converge; the limits of the latter are the exact $\lambda_l$, lottery weights, and
$d_s$, because $\lambda_{l,D}\to\lambda_l$ by the convergence of $v=q^{-M_2}$ to a uniform variable
and of the recursion, as in the proof of Lemma~\ref{slb-lem:renewal-scheme}. Let $\mathfrak L$ be
the limiting signal law. On signals of positive mass under $\mathfrak L$ the loads are bounded,
since all costs are positive and $\Ex{z_sx_s}\le p+\epsilon_{\rm T}$, so a further subsequence of
loads converges there. The probability that one of the first $A$ trials has a signal of vanishing
limiting mass tends to zero, and the product is a continuous function of the finitely many
loads and parameters on the remaining paths. Hence the limiting chain with the limiting loads has
$\Ex{\Pi_{x,A}}\le\tau+\delta_{\rm T}$ and $\Ex{z_sx_s}\le p+\epsilon_{\rm T}$.

The limiting chain is an overlap chain in the sense of Definition~\ref{slb-def:overlap}: given
$\nu$, the pair $(v_0,C_1)$ is determined by the third and later runs, which are independent of
the pair experiment and of $\mathfrak t$, and its law converges to $q$. We show below that it
satisfies (O1)--(O4). Proposition~\ref{slb-prop:overlap}, applied to the loads equal to zero on
skipped groups, gives $\Ex{\Pi_x}\ge\tau+5\epsilon_0$ for these loads, because setting the loads
of skipped groups to zero and their costs to $5$ does not increase the left side of the budget.
The original loads give the same product on all paths whose trials up to retirement avoid
skipped groups. The number of trials up to retirement has mean $1/p<2.05$, and the mass of
skipped groups under $\mathfrak L$ is at most $1.028\cdot4\cdot10^{-9}$ by the density bound
below, so $\Ex{\Pi_{x,A}}\ge\Ex{\Pi_x}\ge\tau+5\epsilon_0-10^{-8}>\tau+\delta_{\rm T}$, a
contradiction.

It remains to verify (O1)--(O4) for $\mathfrak L$. Conditions (O2) and (O4) for individual
signals, with the exact $\lambda_l$, are checked by the program. For a statistic $\phi$ of the
signal, let $E_D^{\rm base}\phi$ be its mean at parameter $D$ when $\mathfrak t$ has law $\pi$,
and $E_D\phi$ its mean under $\alpha$. As $D\to\infty$, the base law of resolved signals converges
to the limiting law above, by Lemma~\ref{slb-lem:pairflags}, \eqref{slb-eq:flaglimits}, the
coupling in the proof of Lemma~\ref{slb-lem:renewal-scheme}, and the continuity of the
interpolation probabilities; hence $E_D^{\rm base}\phi$ and the ranges at parameter $D$, defined
as above, converge to the values verified in \eqref{slb-eq:tables}. Conditional on $\mathfrak t$,
the group $\gamma$ and the variable $m$ have a law that does not depend on $\mathfrak t$, while
$h$ is a function of $(\mathfrak t,m)$ by Lemma~\ref{slb-lem:pairflags}, and the rest of the
signal is independent of $\mathfrak t$ given $(\gamma,h)$. Hence two past types give conditional
means of $\phi$ that differ by at most the range of $\phi$. In particular, every conditional
retirement probability $d(\mathfrak t)$ lies within $0.0126+o(1)$ of the base mean, so
$d(\mathfrak t)>0.495$, $p\le E_D^{\rm base}d\le0.5084+o(1)$ by the harmonic mean inequality, and
the density $p/d(\mathfrak t)$ of $\alpha$ with respect to $\pi$ is at most $1.028$ and has range at
most $0.5084\cdot0.0126/0.495^2+o(1)$. Since $E_D\phi-E_D^{\rm base}\phi$ is the covariance under
$\pi$ of this density and the conditional mean of $\phi$, and a covariance is at most a quarter of
the product of the ranges, $|E_D\phi-E_D^{\rm base}\phi|$ is at most $0.0066$ times the range of
$\phi$ for large $D$. Applying this to the entries of \eqref{slb-eq:tables} and passing to the
limit gives $0.49<p$, $|\Ex{\Xi_s}|<(163+111)\epsilon_0$, $\Ex{\Phi_s}\in((18.5-8.4)\epsilon_0,
(18.7+8.4)\epsilon_0)$, $|R_1|<9.6\epsilon_0$, $|R_2|<1.9\epsilon_0$, $\sum_{l\ge3}|R_l|<0.44
\epsilon_0$, and $|R'_l|<17.8\epsilon_0$. The density bound gives $\Ex{t_s}<1.028\cdot0.452<0.48$,
$\Ex{|\mathcal K_{s,1}|}<0.55$, and $\Ex{|\mathcal K_{s,l}|}<1.09$. This proves (O1)--(O4).
\end{proof}

\subsection{Carrying two signs to one feature}\label{slb-sec:transport}

We need polynomially many keys. A candidate edge that guesses the key $a'$ must have a definite
partner vertex, determined before the actual key $a$ is known. Ideally a sign at the partner would
flip for $a=a'$ and stay fixed otherwise. The following weaker property suffices. A feature
carries \emph{two} signs that usually agree, and we can move the source of an edge to a feature in
such a way that at a wrong key these two signs usually reproduce the signs of the two endpoints.
An edge whose endpoint signs disagree then hits features from a single small set, common to all
such edges, and no bound on the number of these edges is needed. This matters because the output
may be chosen with knowledge of the entire stream.

\begin{lemma}\label{slb-lem:transport}
Fix $0<\xi<1$. For all sufficiently large integers $B_*$ there are two finite sets $\mathcal A$ and
$\mathcal R$ of equal size $B_*^{O_\xi(1)}$ with the following properties. For each key
$a\in[B_*]$ there are bits $\chi_a$ on $\mathcal A$ and $\psi_a,\psi'_a$ on $\mathcal R$, and
subsets $\mathcal E_a,\mathcal V_a\subseteq\mathcal A$, each containing at least a $1-\xi$
fraction of $\mathcal A$, such that
\[
 \bigl|\{y\in\mathcal R:\psi_a(y)\ne\psi'_a(y)\}\bigr|\le\xi|\mathcal R| .
\]
There is a fixed bijection $\iota:\mathcal A\to\mathcal R$ with $\psi_a(\iota x)=\chi_a(x)$ for
all $a$ and $x$. For every guess $a'\in[B_*]$ there is a permutation $\phi_{a'}$ of $\mathcal A$
with $\chi_{a'}(\phi_{a'}x)=1-\chi_{a'}(x)$ for all $x$. For each bit $o$ there is a distribution
on bijections $R:\mathcal A\to\mathcal R$ with $\psi_{a'}(Rx)=\chi_{a'}(x)\oplus o$ for every $x$,
where $\oplus$ is addition modulo two, such that for each $a\ne a'$ and each
$x\in\mathcal E_{a'}$ with $x,\phi_{a'}x\in\mathcal V_a$,
\begin{equation}\label{slb-eq:joint}
 \Prb_R\bigl\{(\psi_a(Rx),\psi'_a(Rx))\ne(\chi_a(x),\chi_a(\phi_{a'}x))\bigr\}\le\xi .
\end{equation}
\end{lemma}

\begin{proof}
We move between layers of the Boolean cube while preserving the projections from both endpoints.

\emph{Directions and distances.} Let $N$ be odd and of order $\log B_*$, with a sufficiently large
constant. For a sum of $N$ independent fair signs choose constants $u_0>0$ small and $M_0$ large
such that, for all large $N$, the absolute value of the sum lies in $[u_0\sqrt N,M_0\sqrt N]$
except with probability at most $\xi/8$; this is possible because the largest binomial mass is
$O(1/\sqrt N)$ by Stirling's formula and the variance is $N$. Take also $4/M_0^2<\xi/4$. Fix
$0<\alpha_0<1/4$ so small that $8\alpha_0/u_0^2<\xi/4$, and let $k_0$ be an odd integer in
$[\alpha_0N,2\alpha_0N]$. Choose a sufficiently small constant $\omega_0>0$ depending on
$u_0,M_0,\alpha_0$. There are directions $v_a\in\{-1,1\}^N$ such that for all but a $\xi/4$
fraction of the $k_0$-subsets $\mathfrak D$ of $[N]$,
\begin{equation}\label{slb-eq:directions}
 \Bigl|\sum_{i\in\mathfrak S}v_{a,i}v_{a',i}\Bigr|\le\omega_0N
 \qquad\text{for }\mathfrak S\in\{\mathfrak D,[N]\setminus\mathfrak D\}\text{ and all }a\ne a'.
\end{equation}
Indeed, for independent random directions and a fixed $\mathfrak D$, the probability of a
violation is at most $4B_*^2\exp(-\omega_0^2N/2)$; average over $\mathfrak D$ and take the
constant in $N$ large. For a sign vector $X$ write $\varrho_a(X)=\sum_iv_{a,i}X_i$, and $X^{\mathfrak
D}$ for $X$ with its signs in $\mathfrak D$ flipped. The \emph{sign bit} of a score is the
indicator that it is positive; since $N$ is odd, no score vanishes.

\emph{The two sets.} Put $U_0=2^N\binom N{k_0}$. Let $\mathcal A$ consist of the pairs $x=(X,i)$
with $X$ a sign vector and $i\in[U_0]$; its bit $\chi_a$ is the sign bit of $\varrho_a(X)$, and
$x\in\mathcal V_a$ requires $u_0\sqrt N\le|\varrho_a(X)|\le M_0\sqrt N$. Let $\mathcal R$ consist
of the triples $(Y,\mathfrak D,i)$ with $Y$ a sign vector, $|\mathfrak D|=k_0$, and $i\in[2^N]$,
with $\psi_a$ and $\psi'_a$ the sign bits of $\varrho_a(Y)$ and $\varrho_a(Y^{\mathfrak D})$. The
two sets have the same size, at most $2^{3N}$. The bijection $\iota$ keeps $Y=X$ and reindexes
$i$ by the pairs $(\mathfrak D,i)$. For a uniform element of $\mathcal R$, the two bits disagree
only if $|\varrho_a(Y)|<u_0\sqrt N$ or $|\sum_{i\in\mathfrak D}v_{a,i}Y_i|\ge u_0\sqrt N/2$, which
has probability at most $\xi/8+4k_0/(u_0^2N)<\xi$.

\emph{A fixed partner.} Fix $a'$ and write $\varrho=\varrho_{a'}(X)$. For $|\varrho|\le M_0\sqrt N$
the number of sets $\mathfrak D$ with $\varrho_{a'}(X^{\mathfrak D})=-\varrho$ is
\[
 N_\varrho=\binom{(N+\varrho)/2}{(k_0+\varrho)/2}\binom{(N-\varrho)/2}{(k_0-\varrho)/2}=N_{-\varrho},
\]
since one must choose $(k_0+\varrho)/2$ of the positive and $(k_0-\varrho)/2$ of the negative
coordinates of the coordinatewise product $v_{a'}X$; these counts are feasible for large $N$. Call
an element $(X,i)$ \emph{usable} if $|\varrho|\le M_0\sqrt N$ and $i\le N_\varrho\lfloor
U_0/N_\varrho\rfloor$. For each $X$, index its usable copies by the pairs $(\mathfrak D,i')$ with
$\varrho_{a'}(X^{\mathfrak D})=-\varrho$ and $1\le i'\le\lfloor U_0/N_\varrho\rfloor$, and send such
a copy to the copy of $X^{\mathfrak D}$ with the same index $(\mathfrak D,i')$ in its own
enumeration. Send every other $(X,i)$ to $(-X,i)$. This defines an involution $\phi_{a'}$ with the
required bit flip.

For uniform $x$ conditional on usability and $\varrho$, the set $\mathfrak D$ is uniform among
\emph{all} $k_0$-subsets; given $\mathfrak D$ as well, $v_{a'}X$ is uniform among the vectors with
sum $\varrho$ on $\mathfrak D$ and sum zero on its complement. This follows by counting, since the
number of such vectors is the same for every $\mathfrak D$ and each has the same multiplicity. Let
$\mathcal E_{a'}$ require usability and \eqref{slb-eq:directions} for its $\mathfrak D$. The
excluded fraction is at most $\xi/8+2^{-N}+\xi/4<\xi$, since $N_\varrho/U_0\le2^{-N}$.

\emph{A random feature address.} We specify a transition from each $x\in\mathcal A$ to
$\mathcal R$. For usable $x$ keep its $\mathfrak D$. Draw the two sums of $v_{a'}Y$ on $\mathfrak
D$ and on its complement with the law they have for a uniform sign vector $Y$ conditioned on the
sign bit of $\varrho_{a'}(Y)$ being $\chi_{a'}(x)\oplus o$. On each part move from $v_{a'}X$ to
these prescribed sums by flipping a uniform subset of the required number of coordinates,
negative ones for an increase and positive ones for a decrease, independently on the two parts.
Take the last index in $\mathcal R$ uniform and independent. For uniform usable input
conditional on $\varrho$ and $\mathfrak D$, the output given the prescribed sums is uniform on
their two layers by symmetry within each part, so $Y$ is uniform conditional on the specified
bit. Since $\mathfrak D$ is uniform given $\varrho$ and the sign of $\varrho$ is balanced on usable
input, uniform usable input gives uniform output on $\mathcal R$. For unusable input take uniform
output conditional only on the specified bit; by sign symmetry this also maps uniform unusable
input to uniform output. The transition matrix is therefore doubly stochastic with rational
entries. Clearing denominators gives a regular bipartite multigraph, which satisfies Hall's
condition by counting edges; removing perfect matchings one at a time decomposes it, and a
uniform matching from the decomposition is a random bijection with the given marginals. Every
such bijection respects the required bit at $a'$.

\emph{Control at a different key.} Fix $x$ as in \eqref{slb-eq:joint} and write
$X'=X^{\mathfrak D}$, so that $\phi_{a'}x$ has sign vector $X'$. For $\mathfrak
S\in\{\mathfrak D,[N]\setminus\mathfrak D\}$ we have $|\sum_{i\in\mathfrak S}v_{a,i}X_i|\le M_0\sqrt
N$, by taking half the sum or difference of $\varrho_a(X)$ and $\varrho_a(X')$. With probability
at least $1-4/M_0^2$ both prescribed sums for $Y$ have absolute value at most $M_0\sqrt N$, by the
variance bound on each part and conditioning on an event of probability $1/2$. Fix such sums. On
each part at most $M_0\sqrt N$ coordinates are flipped, sampled from a population of size at least
$(\alpha_0N-M_0\sqrt N)/2\ge\alpha_0N/4$. Among the eligible coordinates on that part, the sum of
$v_{a,i}X_i$ has absolute value at most $(M_0\sqrt N+\omega_0N)/2$, since the indicator of
eligibility is $(1\pm v_{a',i}X_i)/2$ and \eqref{slb-eq:directions} holds. Hence the change of the
score at $a$ caused by the flips on this part has mean of absolute value at most
$\frac{4M_0}{\alpha_0}(M_0/\sqrt N+\omega_0)\sqrt N\le u_0\sqrt N/8$, after choosing $\omega_0$
small and then $N$ large, and variance at most $4M_0\sqrt N$, since sampling without replacement
gives nonpositive covariances. By Chebyshev's inequality, except with probability at most
$256M_0/(u_0^2\sqrt N)$ per part, the change is at most $u_0\sqrt N/4$. On this event for both parts,
the scores of $X$ and $Y$ at $a$ have the same sign, and so do those of $X'$ and $Y^{\mathfrak D}$,
because the latter difference just reverses the contribution from $\mathfrak D$. Adding the
exceptional probabilities proves \eqref{slb-eq:joint}.
\end{proof}

\subsection{The calendar}\label{slb-sec:calendar}

We now fix a trial scheme satisfying (R1)--(R4), with its parameters $D,K,\eta,\epsilon_{\rm T},
\delta_{\rm T}$, and build a population of centers and rows on a calendar. Populations are
described by rational masses and by words of independent uniform letters; Section~\ref{slb-sec:catalogue}
realizes these laws exactly by counting all addresses, for every sequence of keys.

\paragraph{Slots, clocks, and letters.}
There are $F_0$ \emph{slots}, each with $L$ successive \emph{slices}. There are clocks
$a=0,1,\ldots,S_0+A-1$; clock $a$ has \emph{periods} of $P_a=P^a$ slots, for an integer $P\ge2$,
beginning at slot $1$, and $F_0$ is a multiple of the longest period. A \emph{word} has one
\emph{letter} for every period of every clock. A letter consists of a fair sign and enough
independent fair bits for all auxiliary decisions of one trial. A letter is \emph{disclosed} at
the end of its period. The \emph{past} of a slot consists of the letters whose periods ended
before the slot; in particular, the current letter of every clock, even the fastest, lies outside
the past.

\paragraph{Centers.}
On each of the two sides, at each period start of each clock, start one unit of mass of
\emph{centers}. A center of clock $a$ has $P_aL$ vertices, indexed by an offset within a period and
a slice; the same vertices serve all periods of that clock. It follows a walk on its clock from
its birth, taking one step per period, with the sign of the letter of that period. A sale takes
place at the start of the period before that period's step, and it uses all slots of the period,
one vertex per slice and offset. We use only \emph{terminal} sales at levels $D\le j<J$ with the
first drawdown within $H_0$ steps of birth. A \emph{meeting} consists of a clock, a slot, and a
price. Consider a slot with $H_0$ preceding and $H_0+K$ following complete periods of a clock.
As $H_0$ grows, the mass of centers of that clock whose terminal sale is at price $w_j$, in the
period of the slot, with past type $\mathfrak t'$, tends to $\sigma q^{-j}\pi(\mathfrak t')$:
each possible age at the sale gives exactly one birth, and summing over the ages gives the
probability that $M=j$, by the strong Markov property. Fix a small rational $\eta>0$, take the
$\eta$ of (R1) equal to it, and take $H_0$ so large that these masses are at least
$\varpi_j\pi(\mathfrak t')$ for all $D\le j<J$ and all $\mathfrak t'$, where
$\varpi_j=(1-\eta)\sigma q^{-j}$. We use only such \emph{interior} slots for meetings.

\paragraph{Rows.}
At each slot and for each starting clock $a<S_0$, start mass $\varpi_j$ of \emph{rows} at price
$w_j$, for every $D\le j<J$. Rows supply features but no vertices; a unit of rows at price $w_j$
has feature weight $w_j$. The total weight is
\[
 \mathcal W=F_0S_0\sum_{D\le j<J}\varpi_jw_j=(1-\eta)F_0S_0\sigma(J-D) .
\]
Each row carries a \emph{static tuple} of $A$ past types, drawn independently from $\alpha$; this
is realized by splitting masses. A \emph{history} consists of the tuple and of $A$ blocks of $K$
letters. Trial $i$ uses clock $a+i-1$, with the block of $K$ letters of that clock beginning at
the period that contains its \emph{anchor} slot, and runs the trial of the scheme with the past
type $\mathfrak t_i$, using the signs of the letters as the block and the auxiliary bits of the
first letter. We generate all $A$ trials, even after retirement. The anchors and exposures are
as follows.
\begin{itemize}
\item The first anchor is the birth slot, and it is the sole exposure of trial $1$.
\item If the anchor of trial $i$ is the slot $s$ on clock $b$ and trial $i$ does not trigger, the
anchor and sole exposure of trial $i+1$ is $s+KP_b$.
\item If trial $i$ triggers, each listed record at displacement $\delta$ gives an exposure of
trial $i+1$ at the slot $s+\delta P_b$. The anchor is the record designated by the scheme; if
there is none, the ordinary exposure $s+KP_b$ is added as the anchor.
\end{itemize}
A row \emph{retires} at the anchor of its first retiring trial. Every displacement satisfies $1\le
\delta\le K$. We require, for each transition, that all slots from $s$ through $s+KP_b$ lie in one
period of clock $b+1$. Then all exposures of trial $i+1$ share the same block of clock $b+1$.
Moreover the block of trial $i$ ends before the slot $s+KP_b$, which lies in the same period of
clock $b+1$ as $s$; hence by the first exposure of trial $i+2$, which is at least one period of
clock $b+1$ later, the block of trial $i$ has ended.

A row is \emph{usable} if all its trials up to $A$ are resolved (where the scheme has this
notion), all transitions satisfy this alignment condition, and all exposures are interior slots
whose needed periods lie in the calendar. For the probability law we extend the clocks beyond the
calendar by fresh letters. For a fixed birth and starting clock, the blocks of a row are
independent and uniform, because the location of each block depends only on letters of earlier
clocks; we write $\mathcal L$ for this law of histories. For a fixed history every anchor and
exposure is the birth plus a fixed displacement. The fraction of births violating alignment at a
given transition is at most $K/P$, by uniformity of residues modulo $P_{b+1}$, and the loss at the
ends of the calendar is $O((A+H_0+1)KP_{S_0+A-1}/F_0)$. Consequently the weight fraction
$\beta$ of unusable rows can be made arbitrarily small by taking the scheme's nonresolution
probability small, then $P$ large, and then $F_0$ large.

\paragraph{Retiring rows at a meeting.}
Only the first retirement of a usable row, at its anchor, is used for the true matching. At a
meeting on clock $b$ at price $w_j$, the retiring rows whose current trial has past type
$\mathfrak t'$ have mass at most $\varpi_j\pi(\mathfrak t')$. Indeed, for a history and a trial
index $i$, the clock determines the starting clock $b-i+1$ and the slot determines the birth, so
the contribution is at most $\varpi_j$ times the probability of the history; summing the
probabilities that trial $i$ is the first retirement and has type $\mathfrak t'$ gives at most
$\sum_{i\ge1}(1-p)^{i-1}\alpha(\mathfrak t')d(\mathfrak t')=\pi(\mathfrak t')$. This bound holds at
every meeting, including those near the ends of the calendar.

\subsection{Keys, addresses, and the catalogue}\label{slb-sec:catalogue}

\paragraph{Keys and addresses.}
Each slice has an independent uniform \emph{key} in $[B_*]$, which is disclosed after the slice.
A \emph{path} is the sequence of all keys. We use the sets of Lemma~\ref{slb-lem:transport}, with a
small $\xi>0$ fixed later, and call a coordinate taking values in $\mathcal A$ or $\mathcal R$ a
\emph{bank}. For every bit of every letter of the calendar, an \emph{address} of a center contains
an offset bit and a bank in $\mathcal A$ for every slice from the first slice of the calendar
through the end of the letter's period. On a path with keys $(a_\varsigma)$, the decoded bit is the
offset bit plus, modulo two, the sum of $\chi_{a_\varsigma}(x_\varsigma)$ over these banks
$x_\varsigma$. An address of a row has the same format with banks in $\mathcal R$ and $\psi$ in
place of $\chi$; the second bits $\psi'$ are used only in the analysis. Let $N_{\rm b}$ be the
number of banks, a constant. A letter is decoded from the keys through the end of its period. For
every path and every choice of the banks, varying the offsets gives every word exactly once; in
particular, a uniform address has a uniform word that is independent of its banks. The
\emph{active} banks at a slice are those indexed by that slice; they belong exactly to the bits
outside the past of its slot.

\paragraph{Members.}
Multiply all masses by a common integer factor that makes them integers, and use that many
\emph{copies} of all addresses per unit of mass. Add to each copy an index in the cyclic group of
order $G$, where $G-1$ is the number of tuples consisting of a meeting, a slice of its slot, a
prefix of keys of the slot through that slice, and a word; assign distinct nonzero \emph{shifts} to
these tuples. Finally give every such object $T$ \emph{twins}, where $T\ge16$ is an integer. The
resulting objects are \emph{members}; a unit of mass contains $N_0$ members, and $N_0=B_*^{O(1)}T$
with $N_0\ge B_*$. Each center member has $P_aL$ vertices, so each side and clock has $F_0LN_0$
vertices, and the total number of vertices is
\[
 n_0=2F_0(S_0+A)LN_0 .
\]

\paragraph{Candidates and edges.}
Consider a meeting on clock $b$ at an interior slot $s$ at price $w_j$, and a slice of $s$ with
index $i$. For every left center member of clock $b$, ignoring its twin index, every \emph{guess}
$\gamma_i\in[B_*]$ of the current key, and every word $u$ that agrees with the member's decoded
past letters and under which the member has a terminal sale at this meeting, there is a \emph{base
candidate}. Write $\gamma$ for the prefix of keys of the slot, consisting of the actual keys of
slices $1,\ldots,i-1$ and the guess $\gamma_i$. The left vertex is the member's vertex at the
offset of $s$ in its period and at slice $i$. Its \emph{partner} is the right member with the same
clock, birth, copy, offset, and slice, with cyclic index shifted by the shift of
$(\text{meeting},i,\gamma,u)$, whose address is obtained by complementing all offset bits outside
the past of $s$ and applying $\phi_{\gamma_i}$ to all active banks; all other coordinates are
kept. On every path on which $\gamma_i$ is the actual key, the two changes cancel in every bit, so
the partner has the same decoded word as the source. A candidate is \emph{clean} if all its active
source banks lie in $\mathcal E_{\gamma_i}$.

For each base candidate we draw an independent uniform permutation of $[T]$ and present the $T$
edges from the left twins to the permuted right twins. The stream presents the slots in order, the
slices of a slot in order, and within a slice all its edges in a fixed order of candidates and left
twins. The \emph{catalogue} consists of all such edges for all tuples, without the requirements
that $u$ agree with the past and that $\gamma$ agree with the earlier keys, and with all choices of
right twins. The two endpoints of a catalogue edge determine the candidate: the left vertex
determines the source member, its twin, and the slice, the difference of the cyclic indices
determines the tuple, and the right vertex determines the twin. Hence the catalogue is a simple
bipartite graph. The edges actually presented depend on the earlier keys, through the
requirements above, and on the permutations; their number in each slice does not depend on
either. Indeed, for every path, a uniform address has a uniform word, so the number of pairs of a
member and a word $u$ agreeing with its past is the number of members times the number of words
with a terminal sale at the meeting, divided by the number of possible pasts. Summing over the
slices, a constant $c_{\rm E}>0$ depending only on the parameters other than $B_*$ and $T$ satisfies
\[
 \#\{\text{presented edges}\}=c_{\rm E}B_*n_0 .
\]
A \emph{true} edge has the actual current key as guess and the actual word of its source as $u$.

\paragraph{Cells and replicas.}
A \emph{cell} specifies all data of a member except the address, and specifies instead the whole
decoded word; in particular it specifies the twin. On every path every cell contains the same
number of addresses. The feature measure is built from auxiliary random choices, and it includes
all their outcomes with their probabilities as weights, so these choices add no randomness to the
input; we call an outcome a \emph{replica}. At each meeting and for each past type $\mathfrak t'$,
a replica contains a uniform injection from the cells of usable rows whose first retirement is at
this meeting with current type $\mathfrak t'$ into the left center cells whose word has its terminal
sale at this meeting with past type $\mathfrak t'$. Such injections exist by the mass bounds of
Section~\ref{slb-sec:calendar}. They are injections of labels and do not depend on the path or the
permutations.

A candidate with proposed word $u$ and left twin determines its \emph{source cell}. If no row cell
is injected into it, the candidate covers nothing in this replica. Otherwise let $u'$ be the word
of the paired row cell. The replica translates each offset bit of the source address by a bit
$\ell$:
\begin{itemize}
\item in the past of the slot, $\ell$ is the corresponding bit of $u\oplus u'$;
\item on the $K$ sign bits of clock $b$ beginning with the current period, $\ell=0$;
\item on every other bit outside the past, $\ell$ is an independent fair bit.
\end{itemize}
These bits are drawn once per pair of cells. Inactive banks are mapped by $\iota$, and each active
bank is mapped by an independent random bijection of Lemma~\ref{slb-lem:transport} for the guess
$\gamma_i$ with correction bit equal to the corresponding bit of $u\oplus u'\oplus\ell$, drawn
once per pair of cells, slice, and prefix. The candidate \emph{targets} the row member with the
non-word data of the paired row cell and the resulting address. The \emph{reference word} of the
candidate is the actual word of its source plus $\ell$. Thus the reference word agrees with $u'$
in the past, has the actual signs of the source on the $K$ sign bits that determine the trial at
this meeting, and is fresh and uniform elsewhere outside the past.

For a true candidate, the corrections give the target exactly the word $u'$, by the defining
property of the random bijections and of $\iota$. For a fixed pair of cells and a fixed slice the
map on the addresses of word $u$ is injective, as all its components are bijections, so by equal
sizes it maps them onto the addresses of word $u'$. Consequently, in every replica, every member of
a usable row at its first retirement meeting is targeted by exactly one true edge in each slice of
that meeting.

\paragraph{Marks and features.}
For every row member and meeting we also draw marks, independently. Choose uniformly a
\emph{window} of $b_0$ consecutive slices among the $L$ slices of the slot, where $1\le b_0\le L$.
The prefixes of keys of the slot form a tree, in which a node at depth $i$ is a prefix through slice
$i$. There are no marks outside the window. At local position $k$ within the window, mark each node
with probability $1/(b_0-k+1)$ if it has no marked ancestor, independently. Every full path of the
tree then has exactly one mark, uniformly located in the window. A \emph{feature} is a row member
together with an outcome of the replicas and the marks; a member at price $w_j$ gives its features
total weight $w_j/N_0$, in proportion to their probabilities. An edge of slice $i$ \emph{covers}
the feature if its candidate is clean, targets that row member in that replica, and its prefix
$\gamma$ is marked for that member and meeting. The resulting weighted coverage function is fixed
before the keys and the permutations are drawn, and the incidence of an edge does not depend on
its right twin.

\paragraph{The true matching.}
The true edges form a matching. Each center has true edges only in the period of its actual
terminal sale. In each slice, the partner map preserves the actual word, and for a fixed word and
meeting it is a bijection on addresses, a permutation of cyclic indices, and a bijection of twins;
so the right vertices of the true edges are distinct. In every replica every usable row member at
its first retirement meeting is targeted along the actual prefix path, which has exactly one mark,
so it is covered completely, and distinct rows have disjoint features. Before erasing unclean
candidates, the true matching therefore covers the full weight of the usable rows that retire
within $A$ trials. Within each source cell at each slice the banks are uniform, so a fraction at
most $N_{\rm b}\xi$ of the true candidates is unclean; true edges at the same price and slice cover
the same measure, so erasure loses at most $N_{\rm b}\xi\mathcal W$.

\begin{lemma}\label{slb-lem:window}
Fix the keys and the replica, and consider edges that all guess their current key wrongly. If
$n'$ of them target a fixed row member at a fixed meeting, then the fraction of the features of
that member at that meeting that none of them covers, averaged over the window and the marks, is
at least
\[
 \frac1{1+n'/L}-e_L,\qquad e_L=\frac1{b_0}+\frac{b_0}L .
\]
\end{lemma}

\begin{proof}
Fix the window and condition on the mark of the actual path being at local position $\kappa$. An
edge at a local position $k>\kappa$ cannot cover the feature, because its prefix agrees with the
actual keys before slice $k$ and so has a marked ancestor. For $k\le\kappa$ its node is a wrong
child of the actual prefix, and the marks at distinct such nodes are independent even under the
conditioning; repeated uses of a node only raise the miss probability. For $\kappa<b_0$ the miss
probability is therefore at least $\prod_{k=1}^\kappa((b_0-k)/(b_0-k+1))^{n_k}$, where $n_k$
counts the edges at local position $k$. This is a convex and decreasing function of the vector of
counts, being the exponential of a linear form. Over the window starts each $n_k$ has mean at most
$x=n'/(L-b_0+1)$, so Jensen's inequality and telescoping give the lower bound
$((b_0-\kappa)/b_0)^x$ after averaging over the window; use zero for $\kappa=b_0$. Averaging over
$\kappa$ gives at least $\int_0^1y^x\,dy-1/b_0=1/(1+x)-1/b_0$, by monotonicity. Replacing $x$ by
$n'/L$ in the reciprocal changes it by at most $(b_0-1)/L$.
\end{proof}

\subsection{What a matching of wrong guesses can cover}\label{slb-sec:wrong}

Fix the keys and any matching $\mathcal M$ of presented edges. We bound the measure covered by
the edges of $\mathcal M$ that guess their current key wrongly. Unclean edges cover nothing.
Call a center member \emph{exceptional} if some bank $x_\varsigma$ of its address lies outside
$\mathcal V_{a_\varsigma}$, where $a_\varsigma$ is the actual key of the slice of that bank. Since
the banks are uniform within every word, at most a fraction $N_{\rm b}\xi$ of the vertices on each
side belongs to exceptional members, so $\mathcal M$ has at most $n_0N_{\rm b}\xi$ edges with an
exceptional endpoint. Every edge covers measure at most $w_{J-1}/N_0$.

\paragraph{Transmission and bad rows.}
For a clean edge with a wrong guess and two nonexceptional endpoints, say that a replica
\emph{transmits} if the source cell is paired and, at every active bank, the two readings
$(\psi_a,\psi'_a)$ of the target bank at the actual key $a$ equal the readings $\chi_a$ of the
corresponding banks of the left and right endpoints. By \eqref{slb-eq:joint}, conditional on the
paired cells and the translation bits, a replica fails to transmit with probability at most
$N_{\rm b}\xi$; the edge therefore covers measure at most $N_{\rm b}\xi w_{J-1}/N_0$ in replicas
that do not transmit. In a transmitting replica the actual word of the target is the reference
word: at active banks the primary reading equals the left reading, at inactive banks $\iota$
preserves the reading, and the offsets are translated by $\ell$. Call a row \emph{bad} if at some
bank its two readings at the actual key differ. By Lemma~\ref{slb-lem:transport} and the
uniformity of banks, the total weight of bad rows is at most $N_{\rm b}\xi\mathcal W$, whatever
the number of edges. If the endpoint readings of an edge differ at some active bank, then in every
transmitting replica the edge targets a bad row. Let $\mathcal S$ be the set of the remaining
edges: clean edges of $\mathcal M$ with a wrong guess, nonexceptional endpoints, and endpoint
readings that agree at all active banks.

\paragraph{The charge budget.}
For $e\in\mathcal S$ the two endpoints have identical inactive banks and agreeing active readings,
so their decoded words agree in the past of the slot and are complementary outside it. In
particular both centers are at a sale at price $w(e)=w_j$ with the same past type, by agreement
of the past with the proposed word, and from then on they take opposite steps. Let $\mathfrak t_e$
be this past type and $\varepsilon_e$ the $K$ actual signs of the left endpoint on the meeting
clock beginning with the current period, and put
\[
 \Lambda_{\mathfrak t,\varepsilon}=\sum_{e\in\mathcal S:\,(\mathfrak t_e,\varepsilon_e)
 =(\mathfrak t,\varepsilon)}\frac{w(e)}{LN_0} .
\]
Then
\begin{equation}\label{slb-eq:budget}
 (1-\eta)\sum_{\mathfrak t,\varepsilon}\bar z(\mathfrak t,\varepsilon)\Lambda_{\mathfrak t,\varepsilon}
 \le F_0(S_0+A)\bigl(1+(J+K)\sigma\bigr).
\end{equation}
Indeed, extend every walk after the calendar by fresh signs, for accounting only. By (R1) each
$e\in\mathcal S$ satisfies $(1-\eta)w(e)\bar z(\mathfrak t_e,\varepsilon_e)\le(B_{\rm left}+B_{\rm
right})/2$, and each vertex lies on at most one edge, so the left side of
\eqref{slb-eq:budget} is at most $(2LN_0)^{-1}$ times the sum of $B$ over all members, each counted
once per vertex. For each side, clock, and birth period, the actual words of the members are
uniform for every path, so after averaging the extensions the mean charge of the cohort is
$1+(J+K)\sigma$ by \eqref{slb-eq:vertex}. Each side and clock has $F_0LN_0$ vertices. No
assumption on how $\mathcal M$ was selected is needed.

\paragraph{Loads.}
Sample a row member with probability proportional to its weight, and independently a replica.
The history $h$ of the sampled row on the actual path then has law $\mathcal L$. If the row is
usable, count for each trial $i\le\min(N_*,A)$ and each exposure of trial $i$ in $h$ the edges of
$\mathcal S$ that target the sampled member at the meeting of that exposure in a transmitting
replica, and divide by $L$; here $N_*$ is the first retiring trial of $h$. Set the counts to zero
for unusable rows. Define
\begin{equation}\label{slb-eq:loads}
 x_{\mathfrak t,\varepsilon}=\frac{d(\mathfrak t)\,\Lambda_{\mathfrak t,\varepsilon}}
 {\mathcal W\,\pi(\mathfrak t)\,2^{-K}} .
\end{equation}

\begin{lemma}\label{slb-lem:loads}
Conditional on $h$, the expected normalized count at an exposure of trial $i$ is at most
$\lambda x_{\mathfrak t_i,\varepsilon_i}$, where $(\mathfrak t_i,\varepsilon_i)$ are the past type
and the signs of trial $i$ in $h$, $\lambda=1$ at an ordinary exposure, and $\lambda=\lambda_l$ at
an indexed exposure of index $l$. Moreover, every transmitting edge of $\mathcal S$ that targets a
usable row member hits it at an exposure of a trial $i\le\min(N_*,A)$ of its actual history.
\end{lemma}

\begin{proof}
A retiring label refers to the last record that is the anchor, while the actual word of the
target may place the anchor elsewhere; this is why we compare the paired word with the
reference word through the past only. Fix $e\in\mathcal S$, at a meeting on clock $b$ at slot $s$
and price $w_j$, a trial index $i$, and an exposure type: ordinary, or the indexed exposure with a
given ordinal in the list of records of trial $i-1$. For a fixed history $h$ the exposure of that
type is at the birth plus a displacement determined by $h$, on clock $a+i-1$ for the starting
clock $a$; so the meeting determines the starting clock $b-i+1$ and the birth slot. Only rows of
this cohort can be hit at this exposure.

\emph{The paired cell.} The source cell of $e$ has type $\mathfrak t_e$, and each eligible row cell
is injected into it with probability one over the number of terminal left cells of type
$\mathfrak t_e$ there. That number corresponds to mass at least $\varpi_j\pi(\mathfrak t_e)$, while
the row cohort has mass $\varpi_j$ times the probability of its tuple. Hence, for any set of words,
the probability that the paired row cell lies in this cohort, has a word in the set, and retires
here at trial $i$ is at most the probability of the set under uniform words and the tuple law,
divided by $\pi(\mathfrak t_e)$; it is zero if $\mathfrak t_i\ne\mathfrak t_e$.

\emph{The past.} Disintegrate the uniform word by the letters in the past of $s$. By the alignment
condition, the blocks of trials $1,\ldots,i-2$ have ended before $s$. If the exposure is ordinary,
the block of trial $i-1$ has ended as well. If it is indexed, the letters of the block of trial
$i-1$ up to the arrival at the record have ended. By (R2), the past therefore determines the
anchors of trials $1,\ldots,i-1$, the absence of retirement before trial $i$, the trigger of trial
$i-1$, its list of records up to the current one, and so the current exposure; this holds
regardless of the letters outside the past, which may only extend the list of records or add an
ordinary anchor. Within such a past, a paired word must make trial $i$ retire, which has
probability $d(\mathfrak t_e)$ over the block of trial $i$, a block of clock $b$ beginning at the
current period and therefore outside the past. For an indexed exposure the paired word must also
designate the current record as the anchor, which by (R3) has conditional probability at most
$\lambda_l$ given the past; it concerns letters of clock $b-1$ only and is independent of the block
of trial $i$. Requiring usability can only decrease these bounds. For $i=1$ the past imposes no
condition and $\lambda=1$.

\emph{The reference word.} Under transmission the actual history of the target equals the history
read from the reference word, which agrees with the paired word in the past, carries the signs
$\varepsilon_e$ on the current $K$ sign bits, and is fresh and uniform elsewhere outside the past.
The later blocks begin after at least one further period of the current clock, so for a
specified history their letters occupy fixed coordinates outside the past, distinct from the
current sign bits. Hence the probability that the reference history is a specified $h$ is at most
its probability under $\mathcal L$ given the past, times $2^K$, and it vanishes unless
$\varepsilon_i=\varepsilon_e$. Multiplying the three estimates, the probability over replicas that
$e$ transmits to a usable member whose actual history is $h$, at the given exposure of trial $i$,
is at most
\[
 \mathcal L(h)\,\lambda\,d(\mathfrak t_e)\,2^K/\pi(\mathfrak t_e),
\]
and zero unless $(\mathfrak t_i,\varepsilon_i)=(\mathfrak t_e,\varepsilon_e)$. This needs no
assumption that the transmitted address is uniform within its cell. An edge targets at most one
member per replica, and the sampled member equals a given member with probability
$w_j/(N_0\mathcal W)$. Summing over $e\in\mathcal S$, dividing by $L$, and conditioning on $h$
proves the bound. The same analysis shows that the exposure is reached in the actual history and
that no trial before $i$ retires.
\end{proof}

\paragraph{The covered fraction.}
Different exposures of a row lie at different meetings: within a trial they are at different slots,
because the records have distinct displacements below $K$, and different trials use different
clocks. Conditional on the replica, the marks are independent across meetings, so the fraction of
the sampled member's features covered by the transmitting edges of $\mathcal S$ is at most one minus
the product, over its exposures through trial $\min(N_*,A)$, of the bounds of
Lemma~\ref{slb-lem:window}. A trial has at most $K+1$ exposures, so by telescoping for numbers in
$[0,1]$ and clipping negative bounds at zero, this fraction is at most
\[
 1-\prod\frac1{1+n'_\epsilon/L}+(K+1)Ae_L ,
\]
where $n'_\epsilon$ is the count at exposure $\epsilon$. The product is the exponential of a convex
function of the counts. By Jensen's inequality conditional on $h$, monotonicity, and
Lemma~\ref{slb-lem:loads}, its conditional expectation is at least the product $\Pi_{x,A}$ of
Definition~\ref{slb-def:chain} for the trials of $h$, with the loads \eqref{slb-eq:loads} and the
exposures of the scheme. The law $\mathcal L$ is the law of the chain in (R4). By
\eqref{slb-eq:budget} and $\sum_{\mathfrak t,\varepsilon}\alpha(\mathfrak t)2^{-K}
\bar z\,x_{\mathfrak t,\varepsilon}=(p/\mathcal W)\sum\bar z\Lambda$,
\begin{equation}\label{slb-eq:budget2}
 \Ex{\bar zx}\le p\,\frac{(1+A/S_0)\bigl(1+(J+K)\sigma\bigr)}{(1-\eta)^2(J-D)\sigma}
 \le p+\epsilon_{\rm T},
\end{equation}
once $\eta$ is small, and then $S_0$ and $J$ are large given $A,D,K$. By (R4), the edges of
$\mathcal S$ cover in transmitting replicas at most $(r-\delta_{\rm T}+(K+1)Ae_L+\beta)\mathcal W$,
where the term $\beta\mathcal W$ bounds the unusable rows.

\begin{proposition}\label{slb-prop:core}
Let a trial scheme satisfy \textup{(R1)}--\textup{(R4)} for the ratio $r$, and let $p$ be its
retirement probability. The parameters $A,S_0,J,H_0,P,F_0,b_0,L,\xi$ and those of the scheme can be
chosen, independently of $B_*$ and $T$, so that for all sufficiently large $B_*$, all $T\ge16$, and
every path the following hold.
\begin{enumerate}
\item The true edges form a matching covering measure at least
$(1-3\delta_{\rm T}/32)\mathcal W$.
\item Every matching of presented edges none of which guesses its current key correctly covers
measure at most $(r-29\delta_{\rm T}/32)\mathcal W$.
\item Every edge covers measure at most $w_{J-1}/N_0=c_1\mathcal W/n_0$, where
$c_1=2F_0(S_0+A)Lw_{J-1}/\mathcal W$ does not depend on $B_*$ and $T$.
\end{enumerate}
\end{proposition}

\begin{proof}
Choose $\eta$ for \eqref{slb-eq:budget2}; then $A$ with $(1-p)^A\le\delta_{\rm T}/32$; then the
scheme's parameters, so that (R1)--(R4) hold and nonresolution is rare; then $S_0$ and $J$ for
\eqref{slb-eq:budget2}; then $H_0$; then $P$ and $F_0$ so that $\beta\le\delta_{\rm T}/32$; then
$b_0$ and $L$ so that $(K+1)Ae_L\le\delta_{\rm T}/32$; and finally $\xi$ so small that
\[
 N_{\rm b}\xi\bigl(\mathcal W+2n_0w_{J-1}/N_0\bigr)\le\delta_{\rm T}\mathcal W/32,
\]
which is possible because $n_0/N_0$ is fixed. The usable rows that retire within $A$ trials have
weight at least $(1-\beta-(1-p)^A)\mathcal W$, and erasure loses at most $N_{\rm b}\xi\mathcal W$;
this gives (i). For (ii), add to the bound for $\mathcal S$ the bad rows, the edges with an
exceptional endpoint, and the nontransmitting replicas: together at most
$N_{\rm b}\xi(\mathcal W+n_0w_{J-1}/N_0+\tfrac{n_0}2w_{J-1}/N_0)\le\delta_{\rm T}\mathcal W/32$.
Part (iii) is immediate.
\end{proof}

\subsection{Correct guesses and the proof of part (a)}\label{slb-sec:proof-a}

Both parts of Theorem~\ref{slb-thm:main} combine Proposition~\ref{slb-prop:core} with a bound
on the number of correct guesses that an output can contain. Two facts about the permutations of
twins are used. First, for $l$ prescribed distinct edges of one slice,
\begin{equation}\label{slb-eq:perm}
 \Prb\{\text{all $l$ edges are presented}\}\le(e/T)^l .
\end{equation}
Within one permutation, $i$ prescriptions are either inconsistent or have probability
$1/(T(T-1)\cdots(T-i+1))$, and the geometric mean of these $i$ factors is at least
$(T!)^{1/T}\ge T/e$, by integrating $\log x$ from $1$ to $T$; the permutations are independent.
Second, for a deterministic algorithm whose output is always a matching of arrived edges, an edge
of the slice can be output only if it is \emph{certified} by the memory state at the end of the
slice, in the following sense. Fix all earlier keys and permutations, and let $X_\varsigma$ be the
random set of edges presented in slice $\varsigma$. The continuation, consisting of the key of
$\varsigma$, all later keys, and all later permutations, is independent of $X_\varsigma$; the
endpoints of an edge determine its slice, so no edge of $\varsigma$ arrives later; and the table is
fixed and may be evaluated on any pair. If the algorithm in state $y$ at the end of the slice outputs
an edge $e$ of slice $\varsigma$ for some continuation, then $e\in X_\varsigma$ for every
$X_\varsigma$ that leads to state $y$, since otherwise the same continuation would produce an
invalid output.

To pass to the expected value we give the algorithm, for free, each key right after its slice,
and we fix its random bits; the bounds below hold for every fixed choice and then on average. An
algorithm that ignores the disclosed keys is a special case.

\begin{proof}[Proof of Theorem~\ref{slb-thm:main}\textup{(a)}]
Apply Proposition~\ref{slb-prop:core} to the overlapping scheme of
Lemma~\ref{slb-lem:overlap-scheme}, with $r=0.258449$, $\delta_{\rm T}=10^{-8}$, and $T=16$, and
write $\delta=\delta_{\rm T}$. All parameters other than $B_*$ are now fixed. Choose $N$ in
Lemma~\ref{slb-lem:transport} as a nondecreasing function of $B_*$ that increases by at most two at
each step, and $k_0$ as the least odd integer at least $\alpha_0N$; then every factor of $N_0$
changes by a bounded factor when $B_*$ increases by one, so $n_0(B_*+1)\le C_{\rm V}n_0(B_*)$ for
a constant $C_{\rm V}$. Given a large $n$, take the largest $B_*$ with $n_0(B_*)\le n$, so that
$n_0\ge n/C_{\rm V}$, and add $n-n_0$ isolated vertices. The number of presented edges is fixed by
Section~\ref{slb-sec:catalogue}, so the vertex count and the stream length are fixed.

\emph{The table.} Draw $n^3$ independent features from the feature measure divided by
$\mathcal W$, and let $A_e\subseteq[n^3]$ be the set of indices of the drawn features covered by
the catalogue edge $e$; all other pairs get the empty set. For a fixed set of catalogue edges,
Hoeffding's inequality bounds the probability that the fraction of drawn features covered differs
from the normalized measure by more than $\delta/32$ by $2\exp(-2n^3(\delta/32)^2)$. There are at
most $2^{n^2}$ sets of catalogue edges, so for large $n$ some fixed draw approximates all of them
simultaneously. Fix such a draw. The table is fixed before the keys and the permutations, and it
cannot tell which pairs are edges.

\emph{Correct guesses.} Fix the random bits of the algorithm; its state has $s_0=O(n\log^{a+1}n)$
bits. Fix a slice $\varsigma$ and all earlier keys and permutations. For each state $y$ at the end
of $\varsigma$ let $\mathcal U(y)$ be the union, over all continuations, of the edges of
$\varsigma$ in the output. By the certification property and \eqref{slb-eq:perm}, the probability of
reaching a state with $|\mathcal U(y)|\ge l$ is at most $2^{s_0+1}(e/16)^l$, so
$\Ex{|\mathcal U(Y)|}=O(s_0+1)$. The key of $\varsigma$ is uniform and independent of the state,
and each edge of $\mathcal U(Y)$ guesses one key, so the expected number of output edges of
$\varsigma$ with a correct guess is $O((s_0+1)/B_*)$. Summing over the $F_0L$ slices, and using
Proposition~\ref{slb-prop:core}(iii), the correct guesses in the output cover in expectation a
normalized measure $O(c_1(s_0+1)/(B_*n_0))=O(\log^{a+1}n/B_*)=o(1)$, because $n_0\ge n/C_{\rm V}$
and $n=B_*^{O(1)}$.

\emph{Conclusion.} Split the output $M$ into the edges with a correct and with a wrong guess. By
Proposition~\ref{slb-prop:core}(ii), the sampling guarantee applied to $M$, and the bound on correct
guesses, averaging also over the keys, the permutations, and the random bits,
\[
 \Ex{f(M)}\le n^3\Bigl(r-\frac{29\delta}{32}+\frac{\delta}{32}+o(1)\Bigr),
\]
whereas on every input the true matching gives $\OPT\ge n^3(1-4\delta/32)$ by
Proposition~\ref{slb-prop:core}(i). For large $n$ the right side above is less than $r$ times this
lower bound. Hence the average over inputs of $\Ex{f(M)}-r\OPT$ is negative, and some fixed input
has $\Ex{f(M)}<r\OPT$.
\end{proof}

\subsection{The tradeoff: proof of part (b)}\label{slb-sec:proof-b}

For part~(b) we use the renewal scheme, independent copies of the core to obtain concentration,
and $T$ twins to make each correct guess cost $\log_2T$ bits.

\paragraph{The instance.}
Apply Proposition~\ref{slb-prop:core} to the renewal scheme of
Lemma~\ref{slb-lem:renewal-scheme}, with $r=0.259449$ and $\delta=\delta_{\rm T}=4\cdot10^{-8}$,
and fix all parameters other than $B_*$ and $T$. Let $c_{\rm E}$ be the constant of
Section~\ref{slb-sec:catalogue} and $D_1=\max(1,c_{\rm E})$. Given $n,m,T$ as in
\eqref{slb-eq:tradeoff-range}, put $B_*=\lfloor d/D_1\rfloor$; the constant $d_0$ is taken so large
that $B_*$ exceeds every lower bound needed below, and $d/(2D_1)\le B_*\le d$. The core has
$n_0=TB_*^{O(1)}$ vertices, so there is a constant $C_\star\ge2$ with $n_0\le Td^{C_\star-1}$, and
then $n_0\le n/d$. Use $N_{\rm c}=\lfloor n/(4n_0)\rfloor$ independent copies of the core on
disjoint vertex sets, each with its own keys and permutations. Then $n/8\le N_{\rm c}n_0\le n/4$.
Within each slice, present the edges of all copies, copy after copy; the keys of the slice are
disclosed after all copies. The copies have $N_{\rm c}c_{\rm E}B_*n_0\le m/4$ edges. On the
remaining vertices form two sides of $v\ge n/4$ vertices each, possibly leaving one vertex
isolated, and after the last slice present $m$ minus the number of core edges further distinct
edges between them, in a fixed order, with empty feature sets; this is possible because $m\le
n^{1+1/C_\star}\le v^2$ for large $n$. The stream has exactly $m$ distinct edges and is simple and
bipartite.

\paragraph{The table.}
In every copy the incidence of an edge depends only on its \emph{label}, consisting of its left
vertex and its tuple. Over all paths a core has at most $n_0B_*^{O(1)}$ labels, so the number of
sets of at most $n_0$ labels is $\exp(O(n_0\log B_*))$, as one sees by padding each set to size
$n_0$ with extra labels and using $\binom{m'+n_0}{n_0}\le(e(1+m'/n_0))^{n_0}$. Draw
$N_{\rm f}=\lceil C_1n_0\log B_*\rceil$ features independently from the normalized measure of a
core, with $C_1$ a large constant. By Hoeffding's inequality and a union bound, with positive
probability the covered fraction of the drawn features differs from the normalized measure by at
most $\delta/32$ simultaneously for all these sets. Fix such a draw and use disjoint copies of it in
the copies of the core, with distinct feature indices; the universe has $N_{\rm c}N_{\rm f}=O(n\log
n)\le n^3$ elements. By Proposition~\ref{slb-prop:core}(i), on every input
$\OPT\ge N_{\rm c}N_{\rm f}(1-4\delta/32)$.

\begin{lemma}\label{slb-lem:memory}
For every $0<\beta_0<1$ there is $\theta_0>0$ such that, provided the lower bound on $B_*$ is large
enough, the following holds for every algorithm whose state has at most
$\theta_0N_{\rm c}n_0B_*\log_2T$ bits. Except with probability $F_0L\cdot2e^{-\beta_0N_{\rm c}/5}$,
if the output is a matching of arrived edges, then in every slice at most $\beta_0N_{\rm c}n_0$ of
its edges guess their current key correctly.
\end{lemma}

\begin{proof}
Fix the random bits of the algorithm; count nontermination as failure. Write $y=\log_2T$ and
$s=\lceil\theta_0N_{\rm c}n_0B_*y\rceil$. Fix a slice and condition on all earlier input and
disclosed keys. Let $X_0$ be the random set of presented edges of this slice in all copies; the
continuation, which consists of the keys of the slice and all later data, is independent of $X_0$.
From a given state at the end of the slice and a given continuation the output is determined. Call
a continuation \emph{successful} for $X_0$ if the output from the actual state is a matching of
arrived edges with more than $\beta_0N_{\rm c}n_0$ correct guesses in this slice. To handle
algorithms that may output absent edges when they fail, we run several independent continuations
from the \emph{same} state. Put
\[
 k=\Bigl\lceil\frac{16s}{\beta_0N_{\rm c}n_0y}\Bigr\rceil .
\]

For a fixed set $\mathcal U$ of at most $kN_{\rm c}n_0$ edges of the slice and a fresh continuation,
let $H_c$ be the number of edges of $\mathcal U$ in copy $c$ that guess correctly. The $H_c$ are
independent, and $\sum_c\Ex{H_c}=|\mathcal U|/B_*$. A matching uses at most $n_0W_c$ of these edges
in copy $c$, where $W_c=\min(1,H_c/n_0)$, and $\sum_c\Ex{W_c}\le kN_{\rm c}/B_*\le\beta_0N_{\rm
c}/(6(e-1))$ if $\theta_0$ is small and $B_*$ large, since $k/B_*\le16\theta_0/\beta_0+2/B_*$. By
$e^w\le1+(e-1)w$ on $[0,1]$, independence, and Markov's inequality,
\begin{equation}\label{slb-eq:fresh}
 \Prb\Bigl\{\sum_cW_c>\beta_0N_{\rm c}/2\Bigr\}\le\exp\Bigl(-\frac{\beta_0N_{\rm c}}2+(e-1)
 \sum_c\Ex{W_c}\Bigr)\le e^{-\beta_0N_{\rm c}/3} .
\end{equation}

Put $p_0=e^{-\beta_0N_{\rm c}/5}$, and suppose that for a particular $X_0$ a continuation succeeds
with probability at least $p_0$. Draw $k$ independent continuations from the actual state. With
probability at least $(p_0/2)^k$ all of them succeed and each adds at least $\beta_0N_{\rm c}n_0/2$
correct edges of the slice to the union of those output by the previous ones: condition on the
previous outcomes, take their union as $\mathcal U$ in \eqref{slb-eq:fresh}, and use $p_0-e^{-\beta_0
N_{\rm c}/3}\ge p_0/2$. The size condition holds because a matching has at most $N_{\rm c}n_0$ edges
in the slice. All these edges are present, so the union is a set of at least $k\beta_0N_{\rm
c}n_0/2$ edges contained in $X_0$.

On the other hand, fix the $k$ continuations first. From each of the at most $2^{s+1}$ states the
$k$ outputs, and hence the union of their correct edges of the slice, are fixed. By
\eqref{slb-eq:perm} and $e/T\le T^{-1/2}$ for $T\ge16$, the probability over $X_0$ that some state is
reached whose union has at least $k\beta_0N_{\rm c}n_0/2$ edges, all contained in $X_0$, is at most
\[
 2^{s+1}(e/T)^{k\beta_0N_{\rm c}n_0/2}\le2^{s+1-k\beta_0N_{\rm c}n_0y/4}\le2^{1-3s} .
\]
Comparing the two bounds, the probability of an $X_0$ with success probability at least $p_0$ is
at most $2^{1-3s}(2/p_0)^k\le e^{-s}$, because $k\log(2/p_0)\le s/2$ once $n_0y$ and $B_*$ are
large. So a continuation succeeds with probability at most $p_0+e^{-s}\le2p_0$. Take a union bound
over the $F_0L$ slices and average over the random bits.
\end{proof}

\begin{proof}[Proof of Theorem~\ref{slb-thm:main}\textup{(b)}]
Choose $\beta_0$ with $F_0L\beta_0c_1\le\delta/32$, take $\theta_0$ from
Lemma~\ref{slb-lem:memory}, and put $\theta=\theta_0/(16D_1)$. Since $N_{\rm c}n_0B_*\ge
(n/8)(d/(2D_1))=m/(16D_1)$, an algorithm with at most $\theta m\log_2T$ bits satisfies the
hypothesis of the lemma. Outside the exceptional event of the lemma, consider a valid output $M$.
In each copy its edges with a wrong guess form a matching that covers normalized measure at most
$r-29\delta/32$, by Proposition~\ref{slb-prop:core}(ii), and in total its edges with a correct guess
cover normalized measure at most $F_0L\beta_0N_{\rm c}n_0\cdot c_1/n_0\le N_{\rm c}\delta/32$, by
part~(iii). With the sampling guarantee in each copy and the empty padding edges,
\[
 f(M)\le N_{\rm c}N_{\rm f}\Bigl(r-\frac{27\delta}{32}\Bigr)
 \le\frac{r-27\delta/32}{1-4\delta/32}\OPT<(r-\tfrac12\delta)\OPT<(\rho-\epsilon)\OPT,
\]
since $\delta/2=2\cdot10^{-8}>\epsilon$. Hence the probability in \eqref{slb-eq:tradeoff} is at most
$F_0L\cdot2e^{-\beta_0N_{\rm c}/5}\le e^{-c_2N_{\rm c}}$ for a constant $c_2>0$ and large $N_{\rm
c}$. All constants are uniform in $d$ and $T$ above the stated lower bounds, and $N_{\rm c}\ge
d/8$ is large when $d_0$ is. Finally $N_{\rm c}\ge n/(8n_0)\ge(d/8)\,n/(Td^{C_\star})$, so for $d_0$
large
\[
 c_2N_{\rm c}\ge\frac{c_2d}8\cdot\frac n{Td^{C_\star}}\ge\log\frac1\epsilon+\frac n{Td^{C_\star}},
\]
using $n/(Td^{C_\star})\ge1$. This proves \eqref{slb-eq:tradeoff}.
\end{proof}

\subsection{Computer verification}\label{slb-sec:verify}

Two numerical facts are verified by ancillary programs in the directory \texttt{anc}: the
inequality $\Ex{\Phi_\star(Z_\infty)}>10^{-7}$ used in Lemma~\ref{slb-lem:renewal-scheme}, and
the enclosures \eqref{slb-eq:tables} with the pointwise conditions used in
Lemma~\ref{slb-lem:overlap-scheme}. No other step of the proof depends on a computation. The
programs use only the standard libraries of Python~3 and C++17.

\subsubsection{The renewal scheme}\label{slb-sec:verify-renewal}

The program \texttt{slb\_renewal\_check.py} ($3.7$\,KB) uses exact integer and rational
arithmetic only. It is run as \texttt{python3 -I slb\_renewal\_check.py}, takes about ten seconds,
and prints \texttt{Integral lower bound in trillionths 194673}, that is,
$\Ex{\Phi_\star(Z_\infty)}\ge1.94673\cdot10^{-7}$; it asserts the bound $10^{-7}$ directly.

\paragraph{The integrand.}
Write $f(t)=\Phi_\star(t/c_\star)$. Since $\partial_d\Psi=r-c_\star>0$ where $\tau+rd\le c_\star z$
and $\partial_d\Psi=-c_\star+r\sqrt{c_\star z/(\tau+rd)}$ elsewhere, a maximizing $d$ in
\eqref{slb-eq:phistar} is $(r^2t/c_\star^2-\tau)/r$ clipped to $[0,1]$, and
\[
 f(t)=\begin{cases}
 2\sqrt{\tau t}-\tau-t,& r^2t\le\tau c_\star^2,\\
 (r-c_\star)(rt-c_\star\tau)/(c_\star r),& \tau c_\star^2\le r^2t\le c_\star^2,\\
 r-c_\star-1-t+2\sqrt t,& c_\star^2\le r^2t,\ t\le1,\\
 r-c_\star,& t\ge1 .
 \end{cases}
\]
The pieces have matching values and slopes at the junctions, so $f$ is nondecreasing and concave,
and $f\ge-1$. The function \texttt{lower\_phi} evaluates $f$ in units of $10^{-14}$, rounding
down; it uses integer square roots and division rounding toward $-\infty$.

\paragraph{The law of $C_1$.}
Given $C_1=c_i$, the variable $X=U_1/C_1$ is uniform on $[0,1/c_i]$, so the law $\pi$ of $C_1$ is
stationary for the matrix $P_{ij}=c_i\,|[0,1/c_i]\cap g^{-1}(c_j)|$. Every entry of its first
column is at least $0.65\kappa_1>0.09$. With $P'=P-0.09\,\mathbf 1e_{65}^{\mathsf T}$, the vector
$\pi$ is the unique fixed point of $\pi\mapsto0.09e_{65}^{\mathsf T}+\pi P'$, and iterating from
zero and rounding down to multiples of $10^{-14}$ gives coordinatewise lower bounds $p_i$, by
nonnegativity of $P'$. After $320$ iterations the program checks that the deficit
$e=10^{14}-\sum_ip_i$ satisfies $0\le e\le2000$. Then $\hat\mu=(\sum_iip_i+150e)/(100\cdot10^{14})$
is an upper bound on $\mu=\Ex{C_1}$, and using $\hat\mu$ in place of $\mu$ decreases the integrand.
The integral is computed with the masses $p_i$, and $e\cdot10^{-14}$ is subtracted at the end,
because the omitted mass contributes at least $-e\cdot10^{-14}$; this is needed since the
integrand changes sign.

\paragraph{Integration.}
The density of $X$ is $\sum_{i:\,x\le1/c_i}\pi_ic_i$, and $Y$ has density $2(1-y)$. For $x<1/16$ we
have $g(x)=c_{65}$ and $c_\star z\ge c_\star/(2x\hat\mu)>1$ because $\hat\mu\le1.5$, so the
integrand equals $r-c_\star$ there. The interval $[1/16,2]$, which contains all remaining mass, is
split at every breakpoint of $g$, at every $1/c_i$, and on dyadic meshes, so that on each piece
$[x_0,x_1]$ the function $g$ and the density are constant in the interior and
$x_1-x_0\le x_0/M_*$ with $M_*=1024$; the program uses these constants at both endpoints. In $y$
it uses the mesh $\{i/M_*\}$. Put $d_*=1+1/(4M_*^2)$. On a mesh interval the chords of $e^y$
and $e^{1-y}$ exceed these functions by a factor at most $d_*$, since the absolute error of
linear interpolation is at most the maximum of the second derivative divided by $8M_*^2$ and the
ratio of maximum to minimum is below $2$. The chord of $1/x$ exceeds it by the factor
$1+(x-x_0)(x_1-x)/(x_0x_1)\le d_*$. Hence the bilinear interpolation of the corner values of
$c_\star(e^yg(x)+e^{1-y}/x)/(2\hat\mu d_*^2)$ is at most the argument of $f$, and by monotonicity
and concavity of $f$ the bilinear interpolation of the values of $f$ at these corner arguments is
a lower bound on the integrand. Integrating this interpolation exactly against the densities
gives half the length to each endpoint in $x$, and in $y$ the weights $(3M_*-1,\,6(M_*-i),\,1)$
divided by $3M_*^2$ at the first, the interior, and the last node. The exponentials are bounded
below by their Taylor polynomials of degree $18$, and all corner arguments are rounded down,
which is safe by monotonicity of $f$. The rest of the computation is exact rational arithmetic.

\subsubsection{The overlapping scheme}\label{slb-sec:verify-overlap}

The ancillary files are the table \texttt{slb\_overlap\_table.txt} ($11$\,KB; the arrays $G$
and $G_0$), the script \texttt{slb\_overlap\_prep.py} ($1$\,KB), and the program
\texttt{slb\_overlap\_check.cpp} ($7.6$\,KB). They
are run with binary64 arithmetic, round to nearest, and assertions enabled:
\begin{verbatim}
clang++ -O3 -std=c++17 -ffp-contract=off slb_overlap_check.cpp -o check
python3 -I slb_overlap_prep.py slb_overlap_table.txt | ./check
\end{verbatim}
The run takes under a minute. The Python program solves the stationary equations of the chain
$c\mapsto\Gamma(U,c)$ over the rationals, replacing one redundant equation by the normalization;
the solution is unique because of the reset. It prints the table followed by $\pi_{\mathcal C}$.

\paragraph{What the program computes.}
For each group, flag pair, and corner of the interpolation, the function \texttt{calc} first runs
$30$ rounds of a heuristic that proposes policies: a policy is a starting index $n$ and, for each
index $v<n$, the set of $C_1$ values that make index $v$ the anchor. These are the $30$ policies of
the lottery, with weights $(l+1)/465$. The final round takes the computed binary numbers as the
retirement probabilities $d_s$ and reference loads $X_s$, clipping $d_s$ again at the exact
$1-t_s$; the clipping changes $d_s$ by less than $10^{-13}$. It multiplies the exposure factors
of each policy as power series in $\zeta$ (the arrays \texttt{F} and \texttt{J}, the latter with
the additional ordinary exposure) and obtains $\mathcal K_{s,l}$ from their coefficients. The
pointwise conditions (O2) and (O4) are direct assertions: the bounds on $\bar g_s$ (asserted in
$(0.3,1.3)$), on $X_s\le0.46$, on the coefficients $|\mathcal K_{s,l}|$ (asserted below $8$,
$30$, and $120$), and the slope condition, asserted with tolerance $10^{-7}$, which leaves more
than $8\cdot10^{-7}$ for rounding. The function \texttt{integ} computes the joint masses of
$(i,Y,U,h,k)$ at the four interpolation corners of each rectangle, using
\eqref{slb-eq:flaglimits}; it splits the integrals where the flag formulas change branch and uses
twelve-point Gauss--Legendre quadrature in both variables on each piece. The function
\texttt{collect} adds the statistics with these masses, skips the groups described in
Section~\ref{slb-sec:overlap-cert}, and computes the ranges.

The program prints $\mu=1.00314584\ldots$, $\max_sX_s=0.45344$, the total mass $1$, and three
blocks. The first block gives the base means of $d_s$, $\Phi_s$, and $\Xi_s$ (labelled
\texttt{dev}), the trigger probability, and for each $l$ the base means of
$\zeta(X_s)^l\bar g_s$, of $(B_0(X_s)-1)\mathcal K_{s,l}$, and of $|\mathcal K_{s,l}|$. The
second block is a diagnostic and is not used. The third block gives the ranges. Subtracting
$\hat g_l$ and $\hat B_l$, which are listed in the program as \texttt{m} and \texttt{be}, gives
the residual entries of \eqref{slb-eq:tables}; for instance the base means are $d=0.50832$,
$\Phi=18.61\epsilon_0$, $\Xi=-162.2\epsilon_0$, and the base residuals of $R_1$ and $R_2$ are
$1.01\epsilon_0$ and $0.23\epsilon_0$.

\paragraph{Error allowances.}
The enclosures in \eqref{slb-eq:tables} include the following allowances, which we state
without the routine derivations.
\begin{itemize}
\item \emph{Elementary functions.} The exponential and logarithm are compared at every call with
their series (degree $22$, and the odd series through degree $25$ after scaling the argument
into $[0.7,1.4]$); with unit roundoff below $1.12\cdot10^{-16}$ both are accurate to
$2\cdot10^{-14}$.
\item \emph{Quadrature.} On each piece the integrands extend analytically to a disk of radius
$0.05$ in $y$ and $0.025$ in $u$ about the midpoint, with bounds $10^5$ and $10^7$ there, and the
half-lengths are at most one sixth of these radii. Writing the argument as the midpoint plus
$h(\omega+1/\omega)/2$ and bounding the Laurent coefficients on the circles of radii $10$ and
$1/10$ shows that the error of an average is at most $4M'10^{-24}/(1-1/10)$ for a bound $M'$,
by exactness of Gauss quadrature through degree $23$. Over $150$ strips, $16$ flag pairs, and four
corners the total quadrature error is below $10^{-9}$. The listed nodes and weights are within
$10^{-15}$ of the exact ones.
\item \emph{Masses.} Rounded cuts, interpolation probabilities, flag probabilities, and
summation contribute less than $2\cdot10^{-9}$, so the masses are accurate to $3\cdot10^{-9}$
in total variation. In particular the skipped groups, fewer than $150000$ in number, have mass
below $4\cdot10^{-9}$.
\item \emph{Series arithmetic.} The probabilities $q_{lj}$ and the hazards $\lambda_l$ have
relative error below $4\cdot10^{-14}$, $\mu$ errs by less than $10^{-12}$, and $z_s$ by less
than $10^{-10}$. Bounding the products of exposure factors on the circle $|\zeta|=0.9$, where each
product is at most $24/v$ in modulus from index $v$ onward, shows that the coefficients
$\mathcal K_{s,l}$ err by less than $10^{-6}$; on the circle of radius $0.25$ the same argument
bounds the error of $\bar g_s$ by $3\cdot10^{-10}$, using $\sum_l|\hat g_l|4^l<1$.
\item \emph{Tables.} Multiplying the mass allowance by the largest summand (using $z_s<50$ and
$X_s\le0.46$) and adding the pointwise errors, it suffices to allow $3\cdot10^{-8}$ for $\Phi_s$,
$2\cdot10^{-7}$ for $\Xi_s$, $10^{-8}$ for $d_s$ and $t_s$, $3\cdot10^{-6}$ for every mean or range
involving one coefficient $\mathcal K_{s,l}$, and $2\cdot10^{-8}(0.187)^l$ for the $l$th moment
of $\bar g_s$; ranges get twice the pointwise errors.
\end{itemize}
All printed values satisfy the enclosures of \eqref{slb-eq:tables} with these allowances, and the
run ends without a failed assertion.

\section{Lower bounds for nonnegative objectives with polynomially many queries}\label{sec:n-lower}

This section proves Theorem~\ref{thm:nonmono-lower}. We do not build a new hard stream.
Instead, we show that every space lower bound for monotone objectives of the form of
Theorem~\ref{thm:stream-lower} transfers to nonnegative objectives with a smaller constant, as
long as the algorithm makes subexponentially many value queries. For $0<c<2/3$ put
\begin{equation}\label{nlb-eq:Lambda}
 \Lambda(c)=\frac{4c(1-c)}{(2-c)^2}.
\end{equation}
We show that if no algorithm guarantees a ratio of $c$ for monotone objectives, then no algorithm
making $2^{o(n)}$ queries guarantees any ratio above $\Lambda(c)$ for nonnegative objectives
(Theorem~\ref{nlb-thm:transfer}). Since $\Lambda(c)<c$ for every $c>0$, the ceiling for
nonnegative objectives is strictly lower than the monotone one. Applied to
Theorem~\ref{thm:stream-lower}, this gives the factor $3.956$ of Theorem~\ref{thm:nonmono-lower}.

\paragraph{Idea.}
Take a hard monotone instance on $n$ vertices, with objective $g$ and optimum $B$, and append
$2n$ isolated edges on $4n$ new vertices. A hidden split colors half of the new edges red and
the other half blue. The new objective rewards a set of new edges and at the same time
discounts the value of the old edges, and the discount depends on how the set meets the two
colors. A set consisting of one whole color earns a bonus of about $vB$ while leaving the old
value almost intact, so the optimum is about $(1+v)B$. A set that takes similar fractions $m$ of
both colors earns only $2vB(m-m^2)$ and multiplies the old value by $1-m^2$. Unless a query
is substantially imbalanced between the colors, its answer depends on the new edges only through
their number, so an algorithm with few queries cannot find the split and is left with balanced
sets. If its old part is worth at most $cB$, the best it can do is
$\max_m\{c(1-m^2)+2v(m-m^2)\}B$, and choosing $v=c^2/(2-3c)$ makes the ratio exactly
$\Lambda(c)$. This hidden-split construction is in the spirit of the symmetry gap method of
Vondr\'ak~\cite{Vondrak2013symmetry}.

The converse direction requires care, because the monotone lower bound is only a statement about
expected ratios on some instances, and because the algorithm on the extended instance may use
the scale of the objective, which the core does not reveal. We simulate the algorithm for the
extended instance on the core alone, replacing the hidden split by its balanced average and
trying all scales up to a factor $1+2\gamma$. Independent repetitions turn the expectation
bound for the monotone instance into a probability bound for each simulated run.

\paragraph{Roadmap.}
Section~\ref{nlb-sec:statement} states the model, the transfer theorem, and its consequence
Theorem~\ref{thm:nonmono-lower}. Section~\ref{nlb-sec:objective} defines the hidden-split
objective and verifies that it is a legal input. Section~\ref{nlb-sec:hiding} shows that
subexponentially many queries are unlikely to detect the split.
Section~\ref{nlb-sec:proof} proves the transfer theorem by simulation.

\subsection{Model and statements}\label{nlb-sec:statement}

We use the model of Section~\ref{sec:introduction}. The adversary fixes the graph, the objective,
and the order of the edges before the algorithm draws any random bits. The algorithm sees each
edge once, may query the value of any set of arrived edges at any time, including after the
last arrival, and must output a matching of arrived edges. All working storage counts toward the
space bound, including query workspace and candidate outputs. Here $n=\max\{2,|V|\}$, the
algorithm knows $n$, and words have $O(\log n)$ bits. The query bound of an algorithm must hold
on every execution. A lower bound in this model also holds for algorithms that do not know $n$.

For a fixed integer $\kappa\ge1$, let $\mathcal M_\kappa$ denote the set of inputs consisting of a
simple bipartite graph, an order of its edges, and a normalized monotone submodular function
$g$ on its edges whose values are integers in $[0,n^\kappa]$. Let $\mathcal N_\kappa$ denote the
set of inputs of the same kind whose objective $f$ is normalized, nonnegative, and submodular
with integer values in $[0,n^\kappa]$. In both classes the answers to queries fit in $O(1)$
words. We say that an algorithm \emph{guarantees ratio $\rho$} on a set of inputs if its output
$M$ satisfies $\Ex{f(M)}\ge\rho\,\OPT$ on each of them, where the expectation is over the
algorithm's random choices. The function $\Lambda$ of \eqref{nlb-eq:Lambda} is increasing on
$(0,2/3)$ and satisfies $\Lambda(c)/c=4(1-c)/(2-c)^2<1$ for $0<c<2/3$.

\begin{theorem}[Transfer to nonnegative objectives]\label{nlb-thm:transfer}
Let $0<c<2/3$ and $\kappa\ge1$. Suppose that for every fixed $a\ge0$ no randomized one-pass
algorithm using $O(n\log^a n)$ words, with unrestricted computation and value queries,
guarantees ratio $c$ on $\mathcal M_\kappa$. Then for every fixed $a\ge0$ and every
$\rho>\Lambda(c)$, no randomized one-pass algorithm using $O(n\log^a n)$ words and $2^{o(n)}$
value queries, with unrestricted computation, guarantees ratio $\rho$ on $\mathcal N_{\kappa+4}$.

Moreover, the inputs on which a given algorithm fails consist of an input of $\mathcal M_\kappa$
on $n$ vertices followed by $2n$ vertex-disjoint edges on $4n$ new vertices. The objective
restricted to the old edges is a positive integer multiple of the monotone one, every old edge
has nonnegative marginal value with respect to every set, and only the new edges can have
negative marginal values.
\end{theorem}

The hypothesis is needed only for the simulator constructed in Section~\ref{nlb-sec:proof},
which uses $O(\log n)$ copies of the given algorithm. In particular, if the given algorithm
makes polynomially many queries and runs in polynomial time, so does the simulator, and a
monotone lower bound for that restricted class suffices.

Theorem~\ref{thm:stream-lower} provides the hypothesis. Its hard instances use unweighted
coverage functions over a universe of at most $n^3$ elements, so they belong to $\mathcal M_3$,
and no algorithm, even with unrestricted computation and value queries, guarantees ratio
$1/3.869$ on them. We obtain the following restatement of Theorem~\ref{thm:nonmono-lower}.

\begin{corollary}\label{nlb-cor:main}
Fix $a\ge0$. No randomized one-pass algorithm using $O(n\log^a n)$ words of $O(\log n)$ bits and
$2^{o(n)}$ value queries, with unrestricted computation, guarantees $\Ex{f(M)}\ge\OPT/3.956$
for every normalized nonnegative submodular $f$ with integer values in $[0,n^7]$ on every simple
bipartite graph. This holds even when the algorithm knows $n$, and even when only the edges of
a matching on vertices of degree one can have negative marginal values.
\end{corollary}

\begin{proof}
Apply Theorem~\ref{nlb-thm:transfer} with $c=1000/3869$, $\kappa=3$, and $\rho=1000/3956$. The
hypothesis is Theorem~\ref{thm:stream-lower}. We have $1-c=2869/3869$ and $2-c=6738/3869$, so
\[
 \Lambda(c)=\frac{4\cdot1000\cdot2869}{6738^2}=\frac{11476000}{45400644}
 <\frac{1000}{3956},
\]
because $1000\cdot45400644=45400644000>45399056000=3956\cdot11476000$.
\end{proof}

\begin{remark}\label{nlb-rem:sharper}
Theorem~\ref{nlb-thm:transfer} applies to any monotone ceiling. The proof of
Theorem~\ref{thm:stream-lower} shows that no algorithm guarantees ratio $c=0.258449$ on
$\mathcal M_3$. With this value the ceiling for nonnegative objectives is
$\Lambda(0.258449)=0.2527571\ldots$, whose reciprocal is $3.95636\ldots$, and the factor
$3.956$ is again the value obtained by rounding down to three decimals.
\end{remark}

\begin{remark}\label{nlb-rem:used}
The proof uses only the following properties of the monotone lower bound: it holds for every
fixed exponent $a$ of the space bound; it holds for algorithms that know $n$, may query any
set of arrived edges at any time, and have unrestricted computation and queries; its
objectives are normalized monotone submodular functions with integer values at most
$n^{\kappa}$ for a fixed $\kappa$; and its graphs are simple and bipartite. It is used only in
its worst-case form, as the failure of a guarantee for each fixed algorithm. We do not need a
hard distribution, a known value of the optimum, or any property of the edge order.
\end{remark}

\subsection{The hidden-split objective}\label{nlb-sec:objective}

Fix an input $I=(G,\pi,g)\in\mathcal M_\kappa$ on $n$ vertices, with matching optimum $B$. Add
$4n$ new vertices $u_1,w_1,\ldots,u_{2n},w_{2n}$ and the $2n$ new edges $e_i=u_iw_i$, which
arrive after all edges of $G$ in the order $e_1,\ldots,e_{2n}$. The resulting graph is simple
and bipartite, with $u_i$ and $w_i$ on opposite sides, and has $5n$ vertices. Write $N_{\rm
new}=\{e_1,\ldots,e_{2n}\}$ and put $k=n$. A \emph{split} is a set $\sigma\subseteq N_{\rm
new}$ of $k$ red edges; the other $k$ new edges are blue.

For $J\subseteq N_{\rm new}$ let $x(J)$ and $y(J)$ be the fractions of red and of blue edges
that $J$ contains, and put
\[
 m=\frac{x+y}2,\qquad d=\frac{x-y}2 .
\]
Thus $m=|J|/2k$ does not depend on the split, while the imbalance $d$ does. Fix rationals
$v>0$ and $0<\delta<1/2$, and let
\begin{equation}\label{nlb-eq:P}
 P_\sigma(J)=m^2-\bigl(|d|-\delta\bigr)_+^2,\qquad P^0(J)=m^2,
\end{equation}
where $z_+=\max\{z,0\}$. For a positive integer scale $b$, a positive integer $K$, a set
$S$ of old edges, and $J\subseteq N_{\rm new}$, define
\begin{equation}\label{nlb-eq:f}
 f_{b,\sigma}(S\cup J)=K\bigl[g(S)\bigl(1-P_\sigma(J)\bigr)+2vb\bigl(m-P_\sigma(J)\bigr)\bigr],
\end{equation}
and define $f_b^0$ in the same way with $P^0$ in place of $P_\sigma$. Note that
$P_\sigma(J)=P^0(J)$ exactly when $|d|\le\delta$, and that every set $J$ with $|d|\le\delta$
receives the same value under all splits. We call $f_b^0$ the \emph{comparison objective}. It
is itself a legal objective, as the next lemma shows, and it does not depend on the split.

The red edges alone have $m=1/2$ and $d=1/2$, hence $P_\sigma=\delta-\delta^2$: taking an
entire color loses only a fraction $\delta-\delta^2$ of the old value and earns
$2vb(1/2-\delta+\delta^2)$. A balanced set with $|d|\le\delta$ instead loses a fraction $m^2$
of the old value and earns $2vb(m-m^2)$.

\begin{lemma}\label{nlb-lem:objective}
For every split $\sigma$, the functions $f_{b,\sigma}$ and $f_b^0$ are normalized, nonnegative,
and submodular, they equal $Kg$ on sets of old edges, and every old edge has nonnegative
marginal value with respect to every set. If $\delta=1/q_\delta$ and $v=p_v/q_v$ for positive
integers $q_\delta,p_v,q_v$, and $K=4k^2q_\delta^2q_v$, then all their values are integers at
most $K(n^\kappa+2vb)$.
\end{lemma}

\begin{proof}
We treat $P_\sigma$; the comparison case is the special case in which the function $\phi$
below vanishes. Regard $P$ as a function of $(x,y)\in[0,1]^2$, namely
$P(x,y)=m^2-\psi(d)$ with $\psi(d)=(|d|-\delta)_+^2$. The function $\psi$ is continuously
differentiable with $\psi'(d)=2\phi(d)$, where $\phi(d)=\operatorname{sgn}(d)(|d|-\delta)_+$
is nondecreasing and $1$-Lipschitz. Hence
\[
 \frac{\partial P}{\partial x}=m-\phi(d),\qquad \frac{\partial P}{\partial y}=m+\phi(d).
\]
Both partial derivatives are nonnegative, since $|\phi(d)|\le|d|\le m$ for $x,y\ge0$. Both are
nondecreasing in $x$ and in $y$: increasing $x$ by $\Delta$ increases $m$ by $\Delta/2$ and $d$
by $\Delta/2$, so $\phi(d)$ changes by an amount in $[0,\Delta/2]$; increasing $y$ increases $m$
and decreases $\phi(d)$. Adding a red edge to $J$ changes $P$ by
$\int_x^{x+1/k}\partial_xP(s,y)\,ds$. Since the integrand is nonnegative and nondecreasing in
both arguments, this increment is nonnegative and nondecreasing in $x$ and $y$, that is, in $J$.
The same holds for blue edges. Moreover $(|d|-\delta)_+^2\le d^2$ gives
$xy=m^2-d^2\le P\le m^2\le m\le1$.

A set function is submodular if and only if the marginal value of each element is a
nonincreasing function of the set to which it is added. For an old edge $e\notin S$, the
marginal value of $e$ at $S\cup J$ is $K(g(S+e)-g(S))(1-P(J))$. The first factor is
nonnegative by monotonicity of $g$ and nonincreasing in $S$ by submodularity of $g$; the second
factor lies in $[0,1]$ and is nonincreasing in $J$. The product of two nonnegative nonincreasing
functions is nonincreasing, and it is nonnegative. For a new edge $e\notin J$, the value of
$m$ grows by $1/2k$, so the marginal value of $e$ at $S\cup J$ is
\[
 K\Bigl[\frac{vb}{k}-\bigl(g(S)+2vb\bigr)\bigl(P(J+e)-P(J)\bigr)\Bigr].
\]
Here $g(S)$ is nonnegative and nondecreasing in $S$, and the increment of $P$ is nonnegative
and nondecreasing in $J$. Hence this marginal value is nonincreasing in $S$ and in $J$. This
proves submodularity. Normalization follows from $g(\varnothing)=0$ and $P(\varnothing)=0$,
nonnegativity from $1-P\ge0$ and $m-P\ge m-m^2\ge0$, and for $J=\varnothing$ the value is
$Kg(S)$.

For integrality, $2km$ and $2kd$ are integers, so $(2kq_\delta)^2P$ and $(2kq_\delta)^2m$ are
integers. Since $g$ and $b$ are integer valued, both terms of \eqref{nlb-eq:f} are integers for
$K=4k^2q_\delta^2q_v$. Finally $P\ge0$ and $m\le1$ give
$f_{b,\sigma}(S\cup J)\le K(g(S)+2vb)\le K(n^\kappa+2vb)$.
\end{proof}

On matchings we use the following estimates. Let $O$ be an
optimal matching for $g$, so $g(O)=B$, and suppose $b\ge B$. The set $O\cup\sigma$ is a
matching, because new edges are disjoint from old edges and from one another, and
\begin{equation}\label{nlb-eq:opt}
 f_{b,\sigma}(O\cup\sigma)=K\bigl[B(1-\delta+\delta^2)+2vb(\tfrac12-\delta+\delta^2)\bigr]
 \ge KB\bigl(1+v-(1+2v)\delta\bigr).
\end{equation}
For every matching $S\cup J$ we have $f_{b,\sigma}(S\cup J)\le K(B+2vb)$, and if
$g(S)\le tB$ and $b\le(1+2\gamma)B$, then
\begin{equation}\label{nlb-eq:balanced}
 f_b^0(S\cup J)\le KB\max_{0\le m\le1}\bigl\{t(1-m^2)+2v(1+2\gamma)(m-m^2)\bigr\}
 =KB\Bigl(t+\frac{v^2(1+2\gamma)^2}{t+2v(1+2\gamma)}\Bigr).
\end{equation}
The equality evaluates the maximum of the concave quadratic $t+2v'm-(t+2v')m^2$, with
$v'=v(1+2\gamma)$, at $m=v'/(t+2v')\in[0,1]$.

\begin{lemma}\label{nlb-lem:formula}
For $0<c<2/3$ and $v=c^2/(2-3c)$,
\[
 \frac{c+v^2/(c+2v)}{1+v}=\Lambda(c).
\]
\end{lemma}

\begin{proof}
We have $c+2v=c(2-c)/(2-3c)$, hence $v^2/(c+2v)=c^3/((2-3c)(2-c))$ and
\[
 c+\frac{v^2}{c+2v}=\frac{c\bigl[(2-3c)(2-c)+c^2\bigr]}{(2-3c)(2-c)}
 =\frac{4c(1-c)^2}{(2-3c)(2-c)}.
\]
Dividing by $1+v=(1-c)(2-c)/(2-3c)$ gives $4c(1-c)/(2-c)^2$.
\end{proof}

The choice $v=c^2/(2-3c)$ minimizes the left-hand side over $v>0$, which is why it is used.

\subsection{Balanced queries hide the split}\label{nlb-sec:hiding}

Let $h(z)=-z\ln z-(1-z)\ln(1-z)$ be the natural entropy function, with $h(0)=h(1)=0$, and put
\[
 I(\delta)=2\ln2-h(\tfrac12+\delta)-h(\tfrac12-\delta)=2\bigl(\ln2-h(\tfrac12+\delta)\bigr),
\]
which is positive for $0<\delta<1/2$.

\begin{lemma}\label{nlb-lem:tail}
For every fixed $J\subseteq N_{\rm new}$ and a uniformly random split $\sigma$,
\[
 \Prb\bigl[P_\sigma(J)\ne P^0(J)\bigr]\le(k+1)(2k+1)e^{-kI(\delta)}.
\]
\end{lemma}

\begin{proof}
For every integer $N\ge1$ and every $z$ with $Nz$ an integer in $[0,N]$,
\[
 \frac{e^{Nh(z)}}{N+1}\le\binom N{Nz}\le e^{Nh(z)} .
\]
Indeed $\binom N{Nz}e^{-Nh(z)}=\binom N{Nz}z^{Nz}(1-z)^{N-Nz}$ is the probability of the
outcome $Nz$ of a binomial distribution with parameters $N$ and $z$; it is at most one, and it is
the largest of $N+1$ probabilities summing to one, since $Nz$ is a mode.

Let $j=|J|$. The number $r$ of red edges in $J$ has probability
$\binom kr\binom k{j-r}/\binom{2k}j$. With $x=r/k=m+d$ and $y=(j-r)/k=m-d$, the estimates
above bound this probability by
\[
 (2k+1)\exp\bigl(-kF(m,d)\bigr),\qquad F(m,d)=2h(m)-h(m+d)-h(m-d).
\]
We have $P_\sigma(J)\ne P^0(J)$ only if $|d|>\delta$, which requires $\delta<m<1-\delta$. By
concavity of $h$, the sum $h(m+d)+h(m-d)$ is nonincreasing in $|d|$, so $F(m,d)\ge F(m,\delta)$.
As a function of $m\in[\delta,1-\delta]$, $F(m,\delta)$ is symmetric about $1/2$ because
$h(z)=h(1-z)$, and convex because its second derivative equals
$q(m+\delta)+q(m-\delta)-2q(m)\ge0$ for the convex function $q(z)=-h''(z)=1/z+1/(1-z)$. Thus
$F(m,d)\ge F(1/2,\delta)=I(\delta)$. Summing over the at most $k+1$ values of $r$ proves the
lemma.
\end{proof}

Fix a randomized algorithm $\mathcal A$ and a sequence $\omega$ of its random choices. On the
input with objective $f_b^0$, the run of $\mathcal A$ with random choices $\omega$ issues a
sequence of queries and returns an output. Call the new-edge parts of these queries and of the
output the \emph{comparison sets} of $\omega$. They depend on $I$, $b$, and $\omega$, but not on
any split.

\begin{lemma}\label{nlb-lem:coupling}
Fix $\omega$ and a split $\sigma$. If $P_\sigma(J)=P^0(J)$ for every comparison set $J$ of
$\omega$, then the runs of $\mathcal A$ with random choices $\omega$ on the inputs with
objectives $f_{b,\sigma}$ and $f_b^0$ issue the same queries, receive the same answers, and
return the same output, whose values under the two objectives are equal.
\end{lemma}

\begin{proof}
The two inputs have the same graph and the same order, and both objectives equal $Kg$ on
sets of old edges. By induction over the run, as long as all answers so far agree the two runs
are in the same state and issue the same next query. This query has the form $S\cup J$ for a
comparison set $J$, and the two objectives agree on it because $P_\sigma(J)=P^0(J)$. The same
argument applies to the output.
\end{proof}

Consequently, if the run on $f_b^0$ makes at most $Q$ queries for every $\omega$, then for a
uniformly random split chosen independently of $\omega$, the union bound and
Lemma~\ref{nlb-lem:tail} give
\begin{equation}\label{nlb-eq:hide}
 \Prb_\sigma\bigl[\text{the conclusion of Lemma~\ref{nlb-lem:coupling} fails for }\omega\bigr]
 \le(Q+1)(k+1)(2k+1)e^{-kI(\delta)}
\end{equation}
for every fixed $\omega$. The union bound is legitimate for adaptive algorithms because the
comparison sets are determined before the split is drawn.

\subsection{Proof of Theorem~\ref{nlb-thm:transfer}}\label{nlb-sec:proof}

We first record that a failed guarantee can always be found on large inputs.

\begin{lemma}\label{nlb-lem:large}
Under the hypothesis of Theorem~\ref{nlb-thm:transfer}, for every fixed $a\ge0$, every
randomized one-pass algorithm $\mathcal S$ using $O(n\log^a n)$ words, and every $N_1$, there
is an input of $\mathcal M_\kappa$ with $n\ge N_1$ on which
$\Ex{g(M_{\mathcal S})}<cB$, where $M_{\mathcal S}$ is the output of $\mathcal S$.
\end{lemma}

\begin{proof}
Otherwise consider the algorithm that runs $\mathcal S$ when $n\ge N_1$ and, when $n<N_1$, stores
all arriving edges, of which there are fewer than $N_1^2$, and at the end queries every
matching and returns one of maximum value. The second branch uses $O(1)$ words because $N_1$ is
fixed. This algorithm uses $O(n\log^a n)$ words and guarantees ratio $c$ on $\mathcal M_\kappa$,
contradicting the hypothesis.
\end{proof}

Fix $a\ge0$, $\rho>\Lambda(c)$, and a randomized one-pass algorithm $\mathcal A$ that, on
inputs with $N$ vertices, uses at most $\beta_0N\log^aN$ words for a constant $\beta_0$ and
at most $Q(N)=2^{o(N)}$ queries. We show that for every $N_0$ there is an input of
$\mathcal N_{\kappa+4}$ with at least $N_0$ vertices on which $\Ex{f(M_{\mathcal
A})}<\rho\OPT$.

\paragraph{Parameters.}
If $c\le c'<2/3$, the hypothesis of the theorem for $c$ implies the hypothesis for $c'$, since
a guarantee of ratio $c'$ is also a guarantee of ratio $c$. By continuity of $\Lambda$ we may
therefore assume that $c$ is rational. Put $v=c^2/(2-3c)$, a positive rational. For $t>c$,
$\gamma\ge0$, and $0\le\delta<1/2$ let
\[
 \Psi(t,\gamma,\delta)=\frac{t+v^2(1+2\gamma)^2/(t+2v(1+2\gamma))}{1+v-(1+2v)\delta}.
\]
By Lemma~\ref{nlb-lem:formula}, $\Psi(c,0,0)=\Lambda(c)<\rho$. By continuity we can fix a
rational $t>c$, $\gamma=1/\gamma_0$ and $\delta=1/q_\delta$ for integers $\gamma_0,q_\delta\ge3$,
and $\eta>0$, such that $\Psi(t,\gamma,\delta)\le\rho-3\eta$. Put
$\Theta=(1+2v(1+2\gamma))/(1+v-(1+2v)\delta)$, and fix an integer $l\ge1$ with
\[
 \bigl(1-(1-c/t)^{1/l}\bigr)\Theta\le\eta,
\]
which is possible because $(1-c/t)^{1/l}\to1$ as $l\to\infty$. All these parameters, and the
integer $K=4n^2q_\delta^2q_v$ of Lemma~\ref{nlb-lem:objective} with $k=n$, are determined by
$c$, $\rho$, $\mathcal A$, and $n$.

\paragraph{Scales.}
Let $T_\gamma=\{1,2,\ldots,\gamma_0\}\cup\{\lceil(1+\gamma)^j\rceil:j\ge0\}$ and let
$\mathcal B_n=T_\gamma\cap[1,3n^\kappa]$, a set of $O(\log n)$ integers. For every integer $B$
with $1\le B\le n^\kappa$ there is $b\in\mathcal B_n$ with $B\le b\le(1+2\gamma)B$: if
$B\le\gamma_0$ take $b=B$; otherwise let $j$ be least with $(1+\gamma)^j\ge B$ and take
$b=\lceil(1+\gamma)^j\rceil$, which satisfies $b<(1+\gamma)B+1<(1+2\gamma)B\le3n^\kappa$
because $\gamma B>1$.

\paragraph{The simulator.}
We define a one-pass algorithm $\mathcal S$ for inputs $I=(G,\pi,g)$ of $\mathcal M_\kappa$ on
$n$ vertices. For each $b\in\mathcal B_n$ and $i\in\{1,\ldots,l\}$, it runs a copy
$\mathcal A_{b,i}$ of $\mathcal A$ with its own independent random choices on the extended
input with $5n$ vertices described in Section~\ref{nlb-sec:objective}.
\begin{itemize}
\item While the edges of $G$ arrive, $\mathcal S$ forwards each edge to every copy and answers a
query $S$ of a copy by $Kg(S)$, using one query to $g$.
\item After the last edge of $G$, $\mathcal S$ feeds $e_1,\ldots,e_{2n}$ to every copy and then
ends their streams. It answers a query $S\cup J$ of $\mathcal A_{b,i}$, where $S$ consists of
old edges and $J\subseteq N_{\rm new}$, by $f^0_b(S\cup J)$, computed from $|J|$ and one query
to $g$.
\item Each copy returns a matching $M_{b,i}$. Let $S_{b,i}$ be the set of its old edges, a
matching of arrived edges of $G$. Then $\mathcal S$ queries $g(S_{b,i})$ for all copies and
returns a set $S_{b,i}$ of maximum value.
\end{itemize}
Every copy runs on an input of $\mathcal N_{\kappa+4}$ for large $n$: by
Lemma~\ref{nlb-lem:objective} the comparison objective is normalized, nonnegative, and
submodular, and its values are integers at most $K(n^\kappa+6vn^\kappa)\le(5n)^{\kappa+4}$ for
large $n$. Hence each copy obeys the space and query bounds of $\mathcal A$ for $N=5n$
vertices. The simulator stores $l|\mathcal B_n|=O(\log n)$ copies, each of
$O(n\log^an)$ words of $O(\log n)$ bits, a copy of the old part of the current query, and the
best output found so far. It therefore uses $O(n\log^{a+1}n)$ words. Its own queries are
unrestricted by the hypothesis, though in fact it makes at most $l|\mathcal B_n|(Q(5n)+1)$ of
them.

\paragraph{A bad core and the extended input.}
By Lemma~\ref{nlb-lem:large} applied to $\mathcal S$ with exponent $a+1$, for every $N_1$ there
is an input $I\in\mathcal M_\kappa$ on $n\ge N_1$ vertices with
$\Ex{g(M_{\mathcal S})}<cB$. Then $B>0$, so $B$ is an integer in $[1,n^\kappa]$; fix
$b\in\mathcal B_n$ with $B\le b\le(1+2\gamma)B$. Let $p$ be the probability, over the random
choices $\omega$ of $\mathcal A$, that the old part $S(\omega)$ of the output of $\mathcal A$ on
the input with objective $f_b^0$ satisfies $g(S(\omega))>tB$. The $l$ copies
$\mathcal A_{b,1},\ldots,\mathcal A_{b,l}$ are independent runs of exactly this kind, and the
output of $\mathcal S$ is at least as valuable as each of their old parts. Therefore
\[
 cB>\Ex{g(M_{\mathcal S})}\ge tB\bigl(1-(1-p)^l\bigr),
\qquad\text{so}\qquad p<1-(1-c/t)^{1/l}.
\]
This is the role of the repetitions: an expectation bound for the best of $l$ runs becomes a
bound on the probability that a single run keeps more than a $t$ fraction of the core.

Now run $\mathcal A$ on the extended input with objective $f_{b,\sigma}$ for a split $\sigma$
drawn uniformly at random, independently of $\omega$. Let $M_\sigma(\omega)$ be its output. Call
$\omega$ \emph{good} for $\sigma$ if $g(S(\omega))\le tB$ and the conclusion of
Lemma~\ref{nlb-lem:coupling} holds. If $\omega$ is good, then $M_\sigma(\omega)$ is the output
$S(\omega)\cup J$ of the comparison run and, by \eqref{nlb-eq:balanced},
\[
 f_{b,\sigma}(M_\sigma(\omega))=f_b^0(S(\omega)\cup J)
 \le KB\Bigl(t+\frac{v^2(1+2\gamma)^2}{t+2v(1+2\gamma)}\Bigr).
\]
In every case $f_{b,\sigma}(M_\sigma(\omega))\le K(B+2vb)\le KB(1+2v(1+2\gamma))$. Since the run
on $f_b^0$ makes at most $Q(5n)$ queries, \eqref{nlb-eq:hide} shows that $\omega$ fails to be good
with probability at most $p+\varepsilon_n$, where
$\varepsilon_n=(Q(5n)+1)(n+1)(2n+1)e^{-nI(\delta)}$. By \eqref{nlb-eq:opt}, the optimum of every
extended input is at least $KB(1+v-(1+2v)\delta)$. Hence
\[
 \Ex[\sigma]{\frac{\Ex[\omega]{f_{b,\sigma}(M_\sigma(\omega))}}{\OPT_\sigma}}
 \le\Psi(t,\gamma,\delta)+(p+\varepsilon_n)\Theta
 \le\rho-3\eta+\eta+\varepsilon_n\Theta .
\]
Because $Q(N)=2^{o(N)}$ and $I(\delta)>0$ is fixed, $\varepsilon_n\to0$, so we can choose $N_1$
such that $\varepsilon_n\Theta<\eta$ for all $n\ge N_1$. Then some fixed split $\sigma$ satisfies
$\Ex[\omega]{f_{b,\sigma}(M_\sigma)}<\rho\OPT_\sigma$. The input with objective $f_{b,\sigma}$
belongs to $\mathcal N_{\kappa+4}$ by Lemma~\ref{nlb-lem:objective}, has $5n\ge N_1$ vertices,
and has the structure claimed in the theorem. Since $N_1$ was arbitrary, $\mathcal A$ does not
guarantee ratio $\rho$. This proves Theorem~\ref{nlb-thm:transfer}.\qed

\begin{remark}\label{nlb-rem:queries}
The restriction on queries is essential for this construction. An algorithm that may query all
$2^{2n}$ subsets of the new edges learns the split up to exchanging the colors, because among
the sets of $k$ new edges exactly the two colors have the largest value. It can then combine its
output on the core, of value $sB$ say, with an entire color, and on the inputs above this yields
a ratio of about $(s+v)/(1+v)>s$. Thus the construction separates the nonnegative case
from the monotone case only for algorithms with subexponentially many queries, which is why
Theorem~\ref{thm:nonmono-lower} restricts the number of queries but not the computation.
\end{remark}

\section{A dynamic algorithm for monotone objectives}\label{sec:dm-alg}

This section proves Theorem~\ref{thm:dyn-mono}. Subsection~\ref{sec:dma-model} defines the fully
dynamic model, which Section~\ref{sec:dn-alg} uses as well, and restates the result with all its
hypotheses as Theorem~\ref{thm:dma-main}. Subsection~\ref{sec:dma-overview} explains the ideas of the
algorithm. The remaining subsections give the proof:
\begin{itemize}
\item Subsection~\ref{sec:dma-params} fixes the constants and two estimation tools.
\item Subsection~\ref{sec:dma-hist} introduces sampled histories and the endpoint prices.
\item Subsection~\ref{sec:dma-extract} shows how to turn a history into a matching
  (Lemma~\ref{lem:dma-extract}). It uses a linear packing with ordered resources
  (Lemma~\ref{lem:dma-packing}) and a greedy rounding scan (Lemma~\ref{lem:dma-scan}).
\item Subsection~\ref{sec:dma-alg} describes the algorithm for one numerical scale: a hierarchy of
  blocks of halving capacity whose rebuilds are spread over the updates.
\item Subsection~\ref{sec:dma-analysis} analyzes one scale at a fixed time. Its central statement is
  an exchange inequality for the local search (Lemma~\ref{lem:dma-exchange}).
\item Subsection~\ref{sec:dma-final} combines the scales and proves Theorem~\ref{thm:dma-main}.
\item Subsection~\ref{sec:dma-scan-proof} proves the rounding lemma, and
  Subsection~\ref{sec:dma-check} describes the exact verification of the constants.
\end{itemize}

\subsection{The dynamic model}\label{sec:dma-model}

Let $V$ be a fixed set of vertices and $n=\max\{2,|V|\}$. A \emph{possible edge} is an unordered pair
of distinct vertices, and $E^\star$ denotes the set of possible edges. A fully dynamic algorithm
processes a sequence of \emph{updates}. Each update either inserts a possible edge that is not
present or deletes an edge that is present. Write $E_t$ for the set of present edges after the
$t$-th update, with $E_0=\varnothing$, and $G_t=(V,E_t)$. Thus every $G_t$ is a simple graph. An edge
may be deleted and inserted again any number of times. A reinserted edge is the same element of
$E^\star$, so its contribution to the objective does not change. The objective is a fixed function
$f:2^{E^\star}\to\mathbb R_{\ge0}$. In this section $f$ is monotone and submodular with
$f(\varnothing)=0$. Section~\ref{sec:dn-alg} considers nonnegative submodular functions. A matching of
$G_t$ is a set $M\subseteq E_t$ of edges with pairwise disjoint endpoints, and
\[
 \OPT_t=\max\{f(M):M\subseteq E_t\text{ is a matching}\}.
\]

\paragraph{Adversary.}
Before the algorithm draws any random bits, the adversary fixes the vertex set, the objective, and
the entire sequence of updates. The algorithm learns the updates one at a time. In particular, the
adversary cannot choose later updates in response to the matchings that the algorithm maintains.
Such an adversary is called \emph{oblivious}. For each fixed input and each fixed time $t$, the
expectation and the success probability in Theorem~\ref{thm:dma-main} are over the algorithm's random
choices. The guarantee is a \emph{fixed-time} guarantee: it holds for every time $t$ separately, not
simultaneously for all times.

\paragraph{Value-oracle access.}
The algorithm learns about $f$ by specifying a set $A\subseteq E_t$ of edges that are present after
the most recent update $t$ and receiving the exact value $f(A)$. The set $A$ may contain edges that
share an endpoint. Sets containing an edge that is not present are not allowed, even if that edge was
present earlier. The \emph{update cost} is the number of value queries made while processing one
update. A bound is \emph{worst case} if it holds for every update of every input and every outcome of
the random choices; it is \emph{amortized} if it holds for the average over every prefix of the update
sequence. Other computation is not counted in the update cost. The algorithm may perform arbitrary
computation with the exact oracle answers, including comparisons and arithmetic on real numbers.

\paragraph{Output.}
After processing the $t$-th update, the algorithm holds a matching $M_t\subseteq E_t$. An
$R$-approximation guarantees $\Ex{f(M_t)}\ge\OPT_t/R$ at every fixed time $t$. Reporting $M_t$ means
listing its edges on request. We bound the time and the number of value queries of reporting
separately from the update cost.

\medskip
In this section we prove the following restatement of Theorem~\ref{thm:dyn-mono}.

\begin{theorem}\label{thm:dma-main}
Let the updates of a simple graph on a fixed set of $n$ vertices, starting empty, be fixed by an
oblivious adversary, and let $f:2^{E^\star}\to\mathbb R_{\ge0}$ be monotone and submodular with
$f(\varnothing)=0$. A randomized fully dynamic algorithm accessing $f$ through value queries on
present edges maintains after every update $t$ an explicitly stored matching $M_t\subseteq E_t$ such
that, for every fixed $t$,
\[
 \Ex{f(M_t)}\ge\frac{\OPT_t}{3.978}.
\]
Every update uses at most $\log^{O(1)}n$ value queries in the worst case. The bound does not depend on
the values of $f$, and the algorithm needs no advance knowledge of the range of $f$ or of the length
of the update sequence. Reporting $M_t$ takes $O(n)$ time and no value queries. For every fixed
$a>0$, a variant using $O_a(\log^{O(1)}n)$ value queries per update in the worst case also satisfies
\[
 \Prb\!\left[f(M_t)\ge\frac{\OPT_t}{3.978}\right]\ge1-n^{-a}
\]
at every fixed time $t$.
\end{theorem}

Theorem~\ref{thm:dma-main} bounds value queries only. The algorithm also solves linear programs and
enumerates local exchanges, and we do not claim a polylogarithmic bound on this other work. The
exponent in $\log^{O(1)}n$ is a large constant.

\subsection{Overview}\label{sec:dma-overview}

Banihashem et al.~\cite{DynamicMSM} gave a fully dynamic $(8+\varepsilon)$-approximation with a
polylogarithmic amortized number of queries. Our algorithm combines the primal-dual streaming approach of
Levin and Wajc~\cite{LW} with sampled histories, a local search that is spread over many updates, and a
randomized rounding step in which the two endpoints of an edge share a random rate. We describe the four
ingredients in turn.

\paragraph{A sampled history with prices.}
The algorithm builds a \emph{history}, a sequence of \emph{entries}. Each entry is an edge with a
small sampling probability. Including each entry independently with its probability gives a random
set $S$, the \emph{sample}, and $J=\Ex{f(S)}$ is the quantity that the output must recover. Most
entries are \emph{dense}: when an edge is tested, the algorithm estimates its expected marginal value
on the sample of the entries so far. If this estimate exceeds the sum of the \emph{prices} of its
endpoints, the edge is admitted as a dense entry, whose sampling probability is a small constant $p$,
and the estimate is recorded as its weight. As in the streaming algorithm of Levin and Wajc, admissions raise
the endpoint prices. Our prices are integrals of step profiles, and each admission raises the
profiles in a pattern that a dual argument can pay for. A dismissed edge is charged to the final
prices of its endpoints.

\paragraph{Settling the residual value by local search.}
A dense entry records only the expected marginal value of a small sample, and the remaining value of
the edge must be settled later. The algorithm settles it with a \emph{sparse} matching chosen by a
local search. The search maximizes the expected marginal value of an independent thinning of the
matching at rate $\kappa\approx0.336$ over the sample, minus $\kappa$ times the endpoint prices. Its
moves are bounded alternating exchanges. Each edge of the resulting matching becomes a sparse entry
with probability $\kappa$. A rejected exchange certifies that no matching of the remaining candidates
can add much more than the matching found, after a price rebate. This certificate pays for the
optimum edges that were admitted but not selected.

\paragraph{Extraction with shared release rates.}
The output must realize simultaneously the value of the sparse matchings and the recorded weights
of the dense entries. A sparse edge stays in the output with probability $\kappa$, and it must leave
both endpoints available otherwise. Each sparse edge draws one random class, which fixes one rate
shared by its two endpoints. Each endpoint then becomes available independently with this rate, and
the edge stays exactly when both endpoints are unavailable. For a rate $r$ drawn from a distribution,
the edge stays with probability $\Ex{(1-r)^2}=(1-\Ex{r})^2+\operatorname{Var}(r)$. Compared with a
constant rate equal to the mean, the variance is a pure gain. The classes form a partition of the
unit interval that matches the price profiles. In a class with a low rate, the vertex owes the dense
entries little capacity, and a linear packing with one resource per class
(Lemma~\ref{lem:dma-packing}) shows that the recorded weights can still be collected on the available
vertices. A greedy rounding scan whose acceptance probabilities are predicted in advance
(Lemma~\ref{lem:dma-scan}) turns the fractional packing into a matching while keeping the expected
marginal values of the dense entries.

\paragraph{A hierarchy of blocks with spread rebuilds.}
Recomputing a local search after each update would be too expensive. The algorithm instead
maintains a hierarchy of \emph{blocks} whose capacities halve from level to level. A block processes
the edges passed on by its parent: it tests them as dense candidates, selects a weight cutoff $T$,
settles the admitted edges of weight at most $T$ by a local search, and passes the heavier edges on to
its child. The cutoff is chosen so that the few edges passed on can damage only a negligible part of
the block's sparse matching. Each block is rebuilt periodically, and the work of a rebuild is spread
over the updates preceding the block's service period. This gives a worst-case bound on the number
of queries. Deletions occur during a rebuild, so the local search runs while its own prefix changes.
We compare the additions of an exchange with the entire history and its removals with the part of the
history that survives to the output. A candidate that is deleted during the search is charged to the
decrease in the expected sample value caused by the removal of its own dense entry.

\paragraph{The constant.}
The analysis compares the output with an optimum matching. The output collects $\alpha$ times the
sampled recorded weight $G=p\sum_iw_i$ and the prices of the vertices outside the sparse matchings,
together with the full value of the sparse entries. The optimum is bounded by $G$, the prices, and the
sparse value amplified by $(1+1/K)/\kappa$, where $K$ is the exchange size parameter. The two bounds match when
$\alpha(1+1/K)/\kappa<1-\alpha$, which allows $\alpha=0.251405$ with $\kappa>0.335994$. This gives
the factor $3.978$.

\subsection{Parameters and estimation tools}\label{sec:dma-params}

\paragraph{Marginals.}
For $X\subseteq E^\star$ and $e\in E^\star$ write $f(e\mid X)=f(X\cup\{e\})-f(X)$, and for
$Y\subseteq E^\star$ write $f(Y\mid X)=f(X\cup Y)-f(X)$. Monotonicity and submodularity give
$f(e\mid X)\ge f(e\mid X')\ge0$ for $X\subseteq X'$, also when $e\in X'$, and
$f(e\mid X)=0$ when $e\in X$. For a set marginal, $f(Y\cup Y'\mid X)\le f(Y\mid X)+f(Y'\mid X)$.
Throughout, $f(\cdot\mid\cdot)$ is applied to random sets, and an expectation such as
$\Ex{f(e\mid S)}$ is over the randomness of $S$.

\paragraph{Main constants.}
All decimals are exact. Put
\[
 \alpha=0.251405,\qquad \zeta=0.34830,\qquad b=\frac{1-\alpha-\zeta}2,\qquad
 L=1+\frac\alpha\zeta,\qquad \Delta=\frac{L}{10^8},\qquad K=4000 .
\]
Define the \emph{rate function} $\beta(A)=b+\zeta A$ for $A\in[0,L]$. Then
$\beta(0)=b$ and $\beta(L)=b+\zeta+\alpha=1-b$.
Partition $[0,1]$ into $258$ consecutive intervals: the initial interval $I_0=[0,b)$, the intervals
$I_h=[b+(h-1)q,\,b+hq)$ of length $q=(1-2b)/256$ for $1\le h\le256$, and the final interval
$I_{257}=[1-b,1]$. Interval $I_h$ has the \emph{rate}
\[
 \theta_0=0,\qquad
 \theta_h=10^{-6}\Bigl(3+\Bigl\lfloor\frac{10^6\alpha}{\zeta q}\bigl(V(b+hq)-V(b+(h-1)q)\bigr)\Bigr\rfloor\Bigr)
 \quad(1\le h\le256),\qquad \theta_{257}=1,
\]
where
\[
 V(x)=x\Bigl(2\sum_{i=0}^{35}\frac1{2i+1}\Bigl(\frac{x-b}{x+b}\Bigr)^{2i+1}-1\Bigr).
\]
The sum is a truncation of the series $\log(x/b)=2\sum_{i\ge0}y^{2i+1}/(2i+1)$ with $y=(x-b)/(x+b)$,
so $V$ approximates the antiderivative $x(\log(x/b)-1)$ of $\log(x/b)$. The rate $\theta_h$ is
therefore $\alpha/\zeta$ times the average of $\log(x/b)$ over $I_h$, rounded up with a small margin.
Finally put
\[
 \kappa=b+q\sum_{h=1}^{256}(1-\theta_h)^2 ,
\]
the mean of $(1-\theta)^2$ when the interval is chosen with probability equal to its length.

\begin{lemma}\label{lem:dma-numbers}
The constants satisfy the following inequalities.
\begin{enumerate}[label=(\alph*)]
\item\label{it:dma-num-rates} $0.004<\theta_1<\theta_2<\cdots<\theta_{256}<0.999$.
\item\label{it:dma-num-ord} $\frac\alpha\zeta\log\frac{1-b}b+\frac{\alpha\Delta}b<1-10^{-6}$.
\item\label{it:dma-num-int} For $1\le h\le256$,
 $\frac\alpha\zeta\int_{I_h}\log(x/b)\,dx+\frac{\alpha\Delta q}b\le(1-10^{-6})\,q\,\theta_h$.
\item\label{it:dma-num-kappa} $\kappa>0.335994$ and $\alpha(1+1/K)<\kappa(1-\alpha-10^{-7})$.
\end{enumerate}
\end{lemma}

\begin{proof}
For $b\le x\le1-b$ we have $0\le y\le1-2b<0.61$, and the omitted tail of the series is at most
$2y^{73}/(73(1-y^2))<10^{-16}$. The truncation underestimates $\log(x/b)$, since all terms are
nonnegative. Exact rational evaluation (Subsection~\ref{sec:dma-check}) gives (a), the bound
$\frac\alpha\zeta(\log\frac{1-b}b)<0.999971$, the bound $\alpha\Delta/b<3\cdot10^{-8}$, and (d).
These imply (b). For (c), the exact antiderivative $x(\log(x/b)-1)$ differs from $V$ by at most
$10^{-16}$ at each point of $[b,1-b]$, since $x\le1$. Hence
$\frac\alpha\zeta\int_{I_h}\log(x/b)\,dx\le\frac\alpha\zeta(V(b+hq)-V(b+(h-1)q))+10^{-12}q$, where the
check verifies $2\cdot10^{-16}\alpha/(\zeta q)<10^{-12}$. The rounding in the definition of $\theta_h$
gives $q\theta_h\ge\frac\alpha\zeta(V(b+hq)-V(b+(h-1)q))+2\cdot10^{-6}q$. Since
$10^{-12}+3\cdot10^{-8}+10^{-6}\theta_h<2\cdot10^{-6}$, (c) follows.
\end{proof}

\paragraph{Secondary constants.}
We next fix constants that are independent of $n$, in the following order.
First fix $\eta\in(0,1/100)$, then a sampling probability $p\in(0,\alpha\Delta)$, then
$\rho>0$ with $100\rho/p<10^{-8}$, and then an integer $c>10$ with $(c-1)\log_2(1+\rho/4)>4$. Each of
$\eta$ and $p$ is taken sufficiently small for the finitely many conditions stated later. We write
$O_p(\cdot)$ for bounds whose constants may depend on $\eta,p,\rho,c$, and $K$, but not on $n$, the
input, or the time. Put
\[
 C_0=1+\frac1{q^2\theta_1^2} ,
\]
an absolute constant that bounds the rescaled packing coordinates of Subsection~\ref{sec:dma-extract}.

\paragraph{Parameters depending on $n$.}
Let $H=H_0+5\lceil\log_2(n+2)\rceil$, where $H_0\ge10$ is an integer constant chosen after all constants
above, and let $N$ be the power of two with $(n+2)^4\le N<2(n+2)^4$. Put
\[
 \Gamma=2^{\lceil(c-1)\log_2H\rceil},\qquad \epsilon=H^{-100c},\qquad
 Q=2^{\lceil200c\log_2H\rceil}.
\]
Thus $H^{c-1}\le\Gamma<2H^{c-1}$ and $Q\ge H^{200c}$, and both are powers of two. Since
$(1+\rho/4)^{\log_2\Gamma}\ge H^{(c-1)\log_2(1+\rho/4)}>H^4$, we have
\begin{equation}\label{eq:dma-gamma}
 (1+\rho/4)^{\log_2\Gamma}H^{-3}>4/p
\end{equation}
once $H>4/p$. We write $o_H(1)$ for a quantity that tends to zero as $n\to\infty$, uniformly over all
inputs and times, when the constants above are fixed. Statements below hold for all $n$ larger than a
threshold depending only on the fixed constants. Small $n$ are treated directly in
Subsection~\ref{sec:dma-final}.

\paragraph{Estimating a tail.}
The algorithm estimates expected marginals by independent trials. The following two tools state how
many trials suffice.

\begin{lemma}\label{lem:dma-dkw}
Let $X_1,\dots,X_k$ be independent copies of a nonnegative random variable $X$, let
$F(u)=\Prb[X>u]$, and let $\widehat F(u)=\frac1k|\{j:X_j>u\}|$. For $\lambda\in(0,1]$ and
$\delta\in(0,1)$, if $k\ge2\lambda^{-2}\log(16/(\lambda\delta))$, then
$\sup_{u\ge0}|\widehat F(u)-F(u)|\le\lambda$ with probability at least $1-\delta$.
\end{lemma}

\begin{proof}
Let $m=\lceil2/\lambda\rceil$ and for $1\le j<m$ let $u_j=\inf\{u\ge0:F(u)\le1-j/m\}$, a point
of the nonincreasing right-continuous function $F$. Put $u_0=0$ and $u_m=\infty$. By Hoeffding's
inequality~\cite{mgHoeffding}, each of the $2m$ empirical frequencies of the events $\{X>u_j\}$ and
$\{X\ge u_j\}$ is within $\lambda/2$ of its mean with probability at least
$1-2e^{-k\lambda^2/2}$ each. By the choice of $k$ and the union bound, all are within $\lambda/2$ with
probability at least $1-4me^{-k\lambda^2/2}\ge1-\delta$. On this event, let $u\ge0$ and choose $j$ with
$u_j\le u<u_{j+1}$. Then $F(u_j)\ge F(u)\ge\Prb[X\ge u_{j+1}]$, and the definition of the $u_j$ gives
$F(u_j)-\Prb[X\ge u_{j+1}]\le1/m\le\lambda/2$. The monotone function $\widehat F$ lies between the
empirical frequencies of $\{X>u_j\}$ and $\{X\ge u_{j+1}\}$. Hence $|\widehat F(u)-F(u)|\le\lambda$.
\end{proof}

We call the following quantity the \emph{capped tail integral} of the trials:
\begin{equation}\label{eq:dma-estimator}
 w=\int_0^\infty\bigl(\widehat F(u)-\epsilon^2\bigr)_+\,du .
\end{equation}
It is a finite sum computed from the sorted trials. An estimate of this form is \emph{accurate} if
$\sup_u|\widehat F(u)-F(u)|\le\epsilon^2$.

\begin{lemma}\label{lem:dma-capped}
Let $X\le X^{\rm s}$ be nonnegative random variables on a common probability space, let $w$ be the
capped tail integral of independent copies of $X^{\rm s}$, and suppose that the estimate is accurate
for $X^{\rm s}$. Then $w\le\Ex{X^{\rm s}}$, and for every $v\in[0,\infty]$,
\[
 \Ex{\min(X,v)}\le w+\int_0^v\min\bigl(2\epsilon^2,\Prb[X>u]\bigr)\,du\le w+2\epsilon^2v .
\]
\end{lemma}

\begin{proof}
Write $F^{\rm s}(u)=\Prb[X^{\rm s}>u]$ and $F(u)=\Prb[X>u]\le F^{\rm s}(u)$. Accuracy gives
$(\widehat F-\epsilon^2)_+\le F^{\rm s}$, and integration gives $w\le\Ex{X^{\rm s}}$. It also gives
$\widehat F-\epsilon^2\ge F^{\rm s}-2\epsilon^2\ge F-2\epsilon^2$, so
$w\ge\int_0^v(F-2\epsilon^2)_+\,du$. Since $F=(F-2\epsilon^2)_++\min(F,2\epsilon^2)$ and
$\Ex{\min(X,v)}=\int_0^vF(u)\,du$, the claim follows.
\end{proof}

When a mean of bounded variables is estimated, we use Hoeffding's inequality~\cite{mgHoeffding}
directly: $k$ independent trials with values in an interval of length $\ell$ give an empirical mean
within $\lambda$ of the true mean with probability at least $1-2\exp(-2k\lambda^2/\ell^2)$.

\subsection{Sampled histories and prices}\label{sec:dma-hist}

\paragraph{Histories.}
A \emph{history} $\mathcal H$ is a finite sequence of \emph{entries}. Each entry $i$ has an
\emph{identity} $e(i)\in E^\star$, a \emph{kind}, which is \emph{dense} or \emph{sparse}, and a
probability $p_i$, equal to $p$ for dense entries and to $\kappa$ for sparse entries. A dense entry
also carries a recorded weight $w_i>0$. Every identity has at most one dense entry and at most one
sparse entry, and a sparse entry comes after the dense entry of the same identity. We say that $i$ is
\emph{earlier} than $i'$ if it comes first in the sequence. The \emph{sample} of $\mathcal H$ is the
random set $S=\{e(i):\omega_i=1\}$, where the bits $\omega_i$ are independent with
$\Prb[\omega_i=1]=p_i$. Write $S_{<i}$ for the sample of the entries earlier than $i$. Put
\[
 m_i=\Ex{f(e(i)\mid S_{<i})},\qquad J=\sum_ip_im_i .
\]
We call $m_i$ the \emph{mean marginal} of entry $i$. The sample is a device of the analysis. The
algorithm never stores it. When it needs an estimate, it draws fresh independent samples.

An entry becomes \emph{lost} at the first deletion of its identity after the entry was appended. It
remains lost even if the identity is inserted again. For a time $u$, the \emph{surviving sample}
$S^u$ is the sample of the entries that are not lost at time $u$, and $S^u_{<i}$ is defined
analogously. All identities in $S^u$ are present at time $u$, so value queries may use subsets of
$S^u$.

\begin{lemma}\label{lem:dma-hist}
Let $\mathcal H$ be a history and $u$ a time, and let $\mathcal L$ be the set of entries lost at time
$u$.
\begin{enumerate}[label=(\alph*)]
\item\label{it:dma-hist-J} $J=\Ex{f(S)}$.
\item\label{it:dma-hist-loss} For $i\notin\mathcal L$ put $m_i^u=\Ex{f(e(i)\mid S^u_{<i})}$. Then
 $m_i^u\ge m_i$ and
 \[
  \sum_{i\notin\mathcal L}p_i(m_i^u-m_i)\le\sum_{i\in\mathcal L}p_im_i,\qquad
  \Ex{f(S)}-\Ex{f(S^u)}\le\sum_{i\in\mathcal L}p_im_i .
 \]
\end{enumerate}
\end{lemma}

\begin{proof}
Adding the identities of the sample in the order of the entries gives
$f(S)=\sum_i\omega_if(e(i)\mid S_{<i})$, since a marginal is zero when the identity is already
present. The bit $\omega_i$ is independent of $S_{<i}$, so taking expectations proves (a). The same
argument gives $\Ex{f(S^u)}=\sum_{i\notin\mathcal L}p_im_i^u$. Since $S^u_{<i}\subseteq S_{<i}$,
submodularity gives $m_i^u\ge m_i$. Monotonicity gives $\Ex{f(S^u)}\le\Ex{f(S)}=\sum_ip_im_i$, and
subtracting $\sum_{i\notin\mathcal L}p_im_i$ from both sides proves the first inequality. For the
second, add the sampled lost identities to $S^u$ in the order of their entries. The identity of a
lost entry $i$ is added to a set containing $S_{<i}$, so
$f(S)-f(S^u)\le\sum_{i\in\mathcal L}\omega_if(e(i)\mid S_{<i})$. Take expectations.
\end{proof}

\paragraph{Price profiles.}
Every vertex $v$ has a \emph{profile} $A_v:[0,\infty)\to\{0,\Delta,2\Delta,\dots,L\}$, a nonincreasing
step function with finitely many steps, initially zero. Its \emph{price} is
$\phi_v=\int_0^\infty A_v(s)\,ds$. For an edge $e=vj$ write $\phi(e)=\phi_v+\phi_j$.
A dense entry $i$ with identity $vj$ and weight $w$ is appended only if $w>\phi_v+\phi_j$, and then
the profiles of $v$ and $j$ are \emph{raised} as follows. For $0<s<w$, the position $s$ of $v$ is paired
with the position $w-s$ of $j$. Split $(0,w)$ into finitely many intervals on which the pair of levels
$(A_v(s),A_j(w-s))$ is constant. Consider such an interval of length $\ell$ with levels $(A,B)$. If
$A=L$ or $B=L$, nothing is done on it; we call such positions \emph{saturated}. Otherwise, raise
the profile $A_v$ by $\Delta$ on a subset of the interval of measure $\ell p\beta(A)/(\alpha\Delta)$,
and raise $A_j$ by $\Delta$ on a subset of the reflected interval $\{w-s\}$ of measure
$\ell p\beta(B)/(\alpha\Delta)$. These fractions are less than one because $p<\alpha\Delta$ and
$\beta\le1-b$. Finally, replace each profile by its nonincreasing rearrangement. The rearranged profile
depends only on the measure of each level set, so it does not depend on the subsets chosen. In the
analysis we may therefore choose the raised subsets as convenient, for example by splitting the
intervals further at finitely many given points and raising the same fraction of each part.

\begin{lemma}\label{lem:dma-prices}
Consider an admission of weight $w$ on $vj$, and let $A(s)=A_v(s)$ and $B(s)=A_j(w-s)$ denote the
levels before the admission. Let $U\subseteq(0,w)$ be the set of unsaturated positions.
\begin{enumerate}[label=(\alph*)]
\item\label{it:dma-pr-inc} The price $\phi_v$ increases by $\frac p\alpha\int_U\beta(A(s))\,ds$, and
 $\phi_j$ increases by $\frac p\alpha\int_U\beta(B(s))\,ds$.
\item\label{it:dma-pr-mean} $\int_0^w\bigl(1-\beta(A(s))-\beta(B(s))\bigr)\,ds>\alpha w$, the integrand is
 nonpositive on saturated positions, and $|U|>\alpha w$.
\item\label{it:dma-pr-grow} Each of $\phi_v$ and $\phi_j$ increases by more than $pbw$.
\item\label{it:dma-pr-deg} If all admitted weights lie in $[D/N,D]$, then every profile vanishes on
 $(D,\infty)$, every price is at most $LD$, and every vertex is an endpoint of at most
 $d_{\max}=1+\lceil\log(LN/(pb))/\log(1+pb)\rceil=O_p(\log n)$ admissions.
\end{enumerate}
\end{lemma}

\begin{proof}
Part (a) holds because raising a set of measure $\mu$ by $\Delta$ increases the integral by $\mu\Delta$,
and rearrangement preserves the integral. For (b), $1-\beta(A)-\beta(B)=\alpha+\zeta(1-A-B)$ and
$\int_0^w(A+B)\,ds\le\phi_v+\phi_j<w$, so the integral exceeds $\alpha w$. On a saturated position
$A+B\ge L$, and then $\alpha+\zeta(1-A-B)\le\alpha-\zeta(L-1)=0$. Everywhere the integrand is at most
$1-2b<1$. Hence $\alpha w<\int_U(1-\beta(A)-\beta(B))\,ds\le|U|$. Part (c) follows from (a), (b), and
$\beta\ge b$. For (d), positions $s\ge w$ are never raised, so profiles vanish beyond the largest
weight, and levels are at most $L$. The first admission at $v$ makes $\phi_v\ge pbD/N$ by (c), and each
later one multiplies $\phi_v$ by more than $1+pb$, since its weight exceeds $\phi_v$.
\end{proof}

Part~\ref{it:dma-pr-deg} implies that the dense entries of a history form a simple graph of maximum
degree $d_{\max}$. This bound is deterministic and is used for the query bound.

\subsection{From a history to a matching}\label{sec:dma-extract}

This subsection proves that a history can be turned into a matching of present edges whose value
recovers the recorded weights, a fraction of the prices, and the value of the sparse entries. Fix a
history $\mathcal H$ whose dense weights lie in $[D/N,D]$, with the profiles obtained by applying the
price rule to its dense entries in order. Fix a time $u$ and the lost entries at $u$. Let
$\mathcal R$ be a set of sparse entries, called \emph{retained}, such that
\begin{enumerate}[label=(R\arabic*)]
\item\label{it:dma-R1} the identities of $\mathcal R$ form a matching,
\item\label{it:dma-R2} no entry of $\mathcal R$ is lost, and
\item\label{it:dma-R3} no endpoint of an entry of $\mathcal R$ is an endpoint of a dense entry later
 than it.
\end{enumerate}
Call the endpoints of retained identities \emph{flagged}. Write $G=p\sum_{i\text{ dense}}w_i$,
\[
 W_{\rm lost}=\sum_{i\text{ dense, lost}}w_i,\qquad
 E_{\rm ex}=\sum_{i\text{ dense}}(m_i-w_i)_+,\qquad
 E_{\rm def}=\sum_{i\text{ dense}}(w_i-m_i)_+ .
\]

\begin{lemma}[Extraction]\label{lem:dma-extract}
If $p$ is sufficiently small, a randomized procedure without value queries returns a matching
$M\subseteq E_u$ with
\[
 \Ex{f(M)}\ge\alpha G+\alpha\sum_{v\text{ unflagged}}\phi_v+\sum_{i\in\mathcal R}\kappa m_i
 -10^{-7}J-pW_{\rm lost}-pE_{\rm def} .
\]
\end{lemma}

The procedure has three steps: a linear packing of the recorded weights, a random choice of
availability that realizes the retained sparse samples, and a greedy rounding of the packing on the
available vertices. We describe these steps and then prove the lemma.

\paragraph{The packing.}
Each vertex receives \emph{resources}, ordered by increasing rate. An unflagged vertex has a single
\emph{ordinary} resource $o$ of mass $\mu_{vo}=1$ and rate $r_{vo}=1$. A flagged vertex has the
resources $h=1,\dots,257$ with masses $\mu_{vh}=|I_h|$ and rates $r_{vh}=\theta_h$. The initial
interval $I_0$ of rate zero receives no resource. Thus the masses at a flagged vertex sum to $1-b$,
and the resources at every vertex are ordered by increasing rate by
Lemma~\ref{lem:dma-numbers}\ref{it:dma-num-rates}. For every dense entry $i$ with identity $vj$ and
every resource $h$ at $v$ and $k$ at $j$, the \emph{cell} variable $x_i^{hk}$ must satisfy
\begin{equation}\label{eq:dma-cells}
 0\le x_i^{hk}\le p\,\mu_{vh}\mu_{jk},\qquad
 \sum_{i\ni v}\sum_kx_i^{hk}\le(1-10^{-6})\mu_{vh}r_{vh}\quad\text{for every vertex $v$ and resource $h$ at $v$,}
\end{equation}
where the sum is over the dense entries whose identity contains $v$, and $k$ ranges over the
resources at the other endpoint. Put $x_i=\sum_{h,k}x_i^{hk}$. Then $x_i\le p$. All dense entries
take part, including lost ones.

\begin{lemma}\label{lem:dma-packing}
The linear program of maximizing $\sum_iw_ix_i$ subject to~\eqref{eq:dma-cells} has optimum value at
least $\alpha G+\alpha\sum_{v\text{ unflagged}}\phi_v$.
\end{lemma}

\begin{proof}
Give the capacity constraint of resource $h$ at $v$ a dual variable $\lambda_{vh}\ge0$. After
eliminating the duals of the cell bounds, the dual program minimizes
\[
 \mathrm{Dual}(\lambda)=\sum_{v,h}(1-10^{-6})\mu_{vh}r_{vh}\lambda_{vh}
 +\sum_{i}\sum_{h,k}p\,\mu_{vh}\mu_{jk}\bigl(w_i-\lambda_{vh}-\lambda_{jk}\bigr)_+ ,
\]
where $vj$ is the identity of $i$. By linear programming duality it suffices to show
$\mathrm{Dual}(\lambda)\ge\alpha G+\alpha\sum_{v\text{ unflagged}}\phi_v$ for one optimal $\lambda$.

\emph{Optimal prices are ordered.} Fix an optimal primal solution $x$ and an optimal dual solution
$\lambda$. We claim that $\lambda_{vh}\ge\lambda_{vh'}$ whenever $h$ precedes $h'$ at $v$. Suppose
instead that $\lambda_{vh}<\lambda_{vh'}$. Then $\lambda_{vh'}>0$, so complementary slackness makes
the constraint of $h'$ at $v$ tight; its right side is positive, so some cell $x_i^{h'k}$ is positive.
For every positive cell $x_i^{h'k}$, complementary slackness gives
$w_i-\lambda_{vh'}-\lambda_{jk}\ge0$, hence $w_i-\lambda_{vh}-\lambda_{jk}>0$, which forces the cell
$x_i^{hk}$ to its upper bound $p\mu_{vh}\mu_{jk}$. Since $x_i^{h'k}\le p\mu_{vh'}\mu_{jk}$, we get
$x_i^{hk}/\mu_{vh}\ge x_i^{h'k}/\mu_{vh'}$ for all these cells. Summing over them,
\[
 (1-10^{-6})r_{vh}\ge\frac1{\mu_{vh}}\sum_{i\ni v}\sum_kx_i^{hk}
 \ge\frac1{\mu_{vh'}}\sum_{i\ni v}\sum_kx_i^{h'k}=(1-10^{-6})r_{vh'},
\]
which contradicts $r_{vh}<r_{vh'}$.

\emph{Credits.} Fix this ordered $\lambda$. For a resource $h$ at $v$ define the function
$\chi_{vh}$ on levels by $\chi_{vo}(A)=1/\beta(A)$ for the ordinary resource and
$\chi_{vh}(A)=|I_h\cap[\beta(A),1]|/\beta(A)$ for $1\le h\le257$. For a profile $A_v$ define the
\emph{credit}
\[
 \mathrm{Cr}_{vh}(A_v)=\int_0^{\lambda_{vh}}\alpha\Delta\sum_{A'<A_v(s)}\chi_{vh}(A')\,ds ,
\]
where the sum ranges over the grid levels $A'\in\{0,\Delta,\dots\}$ below $A_v(s)$. We first show that
a credit never exceeds $(1-10^{-6})\mu_{vh}r_{vh}\lambda_{vh}$. Since $A_v\le L$, it suffices to bound
$\alpha\Delta\sum_{A'<L}\chi_{vh}(A')$. For the ordinary resource, the function $1/\beta$ is decreasing,
so the left Riemann sum is at most its first term plus the integral:
\[
 \alpha\Delta\sum_{A'<L}\frac1{\beta(A')}\le\frac{\alpha\Delta}b+\alpha\int_0^L\frac{dA}{b+\zeta A}
 =\frac{\alpha\Delta}b+\frac\alpha\zeta\log\frac{1-b}b<1-10^{-6}
\]
by Lemma~\ref{lem:dma-numbers}\ref{it:dma-num-ord}. For the final interval, $\beta(A')\le1-b$ gives
$\chi_{v,257}(A')=b/\beta(A')$, so the bound is $b$ times the previous one. For $1\le h\le256$, write
$\chi_{vh}(A')=\int_{I_h}\1\{x\ge\beta(A')\}\,dx/\beta(A')$ and exchange the sum and the integral. For
fixed $x\in I_h$, the same Riemann sum argument over the levels with $\beta(A')\le x$ gives
$\alpha\Delta\sum_{A':\beta(A')\le x}1/\beta(A')\le\alpha\Delta/b+\frac\alpha\zeta\log(x/b)$. Integrating
over $I_h$ and applying Lemma~\ref{lem:dma-numbers}\ref{it:dma-num-int} bounds the sum by
$(1-10^{-6})q\theta_h$. Hence
\begin{equation}\label{eq:dma-credit-cap}
 \sum_{v,h}\mathrm{Cr}_{vh}(A_v^{\rm fin})\le\sum_{v,h}(1-10^{-6})\mu_{vh}r_{vh}\lambda_{vh},
\end{equation}
where $A_v^{\rm fin}$ are the final profiles.

\emph{Credit gained by one admission.} Consider the admission of a dense entry $i$ with identity
$vj$ and weight $w$, and use the notation of Lemma~\ref{lem:dma-prices}. Choose the raised subsets so
that every unsaturated interval is first split at the points $\lambda_{vh}$ (on the side of $v$) and at
the points $w-\lambda_{jk}$ (on the side of $j$), and the prescribed fraction is raised in each part.
Before rearrangement, raising a set of measure $\mu$ from level $A$ to $A+\Delta$ inside
$[0,\lambda_{vh}]$ increases $\mathrm{Cr}_{vh}$ by exactly $\mu\alpha\Delta\chi_{vh}(A)$. The function
$A\mapsto\alpha\Delta\sum_{A'<A}\chi_{vh}(A')$ is nondecreasing, so the nonincreasing rearrangement can
only increase $\int_0^{\lambda}(\cdot)$ for every $\lambda$. Therefore the credit at $v$ increases by at
least
\[
 \sum_h\int_{U\cap(0,\lambda_{vh}]}p\,\beta(A(s))\chi_{vh}(A(s))\,ds ,
\]
and similarly at $j$ with $B(s)$ and the positions $w-s\le\lambda_{jk}$. Fix an unsaturated position
$s$ and call a resource $h$ at $v$ \emph{covered} if $s\le\lambda_{vh}$. Because $\lambda_{vh}$ is
nonincreasing in the order of resources, the covered resources form a prefix of that order. If $v$ is
flagged, the covered intervals form $[b,x]$ for some $x\in[b,1]$ (with $x=b$ for an empty prefix), and
\[
 \sum_{h\text{ covered}}\beta(A)\chi_{vh}(A)=\bigl|[b,x]\cap[\beta(A),1]\bigr|=(x-\beta(A))_+,
\]
because $\beta(A)\ge b$. The uncovered mass at $v$ is $1-b-(x-b)=1-x$. If $v$ is unflagged, put $x=1$
if $o$ is covered and $x=0$ otherwise. Then the covered credit density is $x$, and the uncovered mass is
$1-x$. By Lemma~\ref{lem:dma-prices}\ref{it:dma-pr-inc}, the price of an unflagged $v$ increases at
density $p\beta(A)/\alpha$. Hence, after dividing by $p$ and subtracting $\alpha/p$ times the price
increase of $v$ if $v$ is unflagged, the density at $s$ contributed by $v$ is at least $x-\beta(A)$ in
both cases. Define $y$ and the analogous bound $y-\beta(B)$ at the position $w-s$ of $j$. Next, the cell
terms of the dual for the entry $i$ satisfy
\[
 \sum_{h,k}\mu_{vh}\mu_{jk}(w-\lambda_{vh}-\lambda_{jk})_+
 =\int_0^w\Bigl(\sum_{h:\lambda_{vh}<s}\mu_{vh}\Bigr)\Bigl(\sum_{k:\lambda_{jk}<w-s}\mu_{jk}\Bigr)ds
 =\int_0^w(1-x)(1-y)\,ds ,
\]
because $(w-\lambda-\lambda')_+$ is the measure of the positions $s\in(0,w)$ with $s>\lambda$ and
$w-s>\lambda'$. At an unsaturated position the total density is therefore at least
\[
 x-\beta(A)+y-\beta(B)+(1-x)(1-y)=1-\beta(A)-\beta(B)+xy\ge1-\beta(A)-\beta(B).
\]
At a saturated position there is no raise and no price increase, the cell density is nonnegative, and
$1-\beta(A)-\beta(B)\le0$ by Lemma~\ref{lem:dma-prices}\ref{it:dma-pr-mean}. Integrating over $(0,w)$
and multiplying by $p$, we obtain by Lemma~\ref{lem:dma-prices}\ref{it:dma-pr-mean}
\[
 \Delta\mathrm{Cr}_i+\sum_{h,k}p\,\mu_{vh}\mu_{jk}(w_i-\lambda_{vh}-\lambda_{jk})_+
 -\alpha\,\Delta\phi^{\rm unfl}_i\ge p\int_0^w(1-\beta(A)-\beta(B))\,ds\ge\alpha pw_i ,
\]
where $\Delta\mathrm{Cr}_i$ is the total credit increase at $v$ and $j$ caused by the admission and
$\Delta\phi^{\rm unfl}_i$ is the total price increase of its unflagged endpoints.

\emph{Summation.} Credits start at zero. Summing over all dense entries and
using~\eqref{eq:dma-credit-cap},
\[
 \mathrm{Dual}(\lambda)\ge\sum_{v,h}\mathrm{Cr}_{vh}(A_v^{\rm fin})
 +\sum_i\sum_{h,k}p\,\mu_{vh}\mu_{jk}(w_i-\lambda_{vh}-\lambda_{jk})_+
 \ge\alpha p\sum_iw_i+\alpha\sum_{v\text{ unflagged}}\phi_v .\qedhere
\]
\end{proof}

\paragraph{A greedy rounding scan.}
The second tool rounds a fractional matching by a single greedy scan in a fixed order. Its attempt
probabilities are computed from predicted vacancies, an idea that goes back to the contention
resolution schemes of Ma, MacRury, and Nuti~\cite{smaMMN} and the rounding of Blikstad, Svensson, Vintan,
and Wajc~\cite{dmaBSVW}. Put $\tau=1-\eta$ and $R_\eta=\eta^{-2}$. Let $G'$ be a simple graph with an
\emph{envelope} $\bar s$ on its edges such that
\begin{equation}\label{eq:dma-envelope}
 0\le\bar s_e\le C_0p,\qquad \sum_{e\ni v}\bar s_e\le C_0\quad\text{for every vertex $v$}.
\end{equation}
Fix a linear order of the edges that consists of $\Gamma_0=\lceil32C_0R_\eta\rceil$ consecutive
\emph{groups} such that $\sum_{e\ni v,\,e\in g}\bar s_e\le1/(8R_\eta)$ for every group $g$ and every
vertex $v$. Such an order exists: assign the edges one by one to a group in which the current loads of
both endpoints sum to at most $2C_0/\Gamma_0\le1/(16R_\eta)$, which exists by averaging. Adding
$\bar s_e\le C_0p\le1/(16R_\eta)$ keeps both loads at most $1/(8R_\eta)$.

For a vector $z$ with $0\le z\le\bar s$ and $\sum_{e\ni v}z_e\le1$ at every vertex, the \emph{scan}
processes the edges with $z_e>0$ in this order. For an edge $e=vw$ it computes the predicted
vacancies and the attempt probability
\begin{equation}\label{eq:dma-scan}
 \psi_v(e)=1-\tau\sum_{l<e,\,l\ni v}z_l,\qquad \pi_e=\frac{\tau z_e}{\psi_v(e)\psi_w(e)} ,
\end{equation}
attempts $e$ independently with probability $\pi_e$, and selects $e$ if it is attempted and both
endpoints are still unmatched. Since $\psi\ge1-\tau=\eta$, we have $\pi_e\le R_\eta z_e\le R_\eta C_0p\le1/2$
for small $p$. Write $N(z)$ for the selected matching. For an edge $e=vw$, the \emph{reference scan}
$N^{-vw}(z)$ is the scan of the same type applied to the restriction of $z$ to the edges that touch
neither $v$ nor $w$, in the same order, with $\psi$ and $\pi$ recomputed from the restriction. It
depends only on this restriction. The following lemma is proved in
Subsection~\ref{sec:dma-scan-proof}.

\begin{lemma}[Rounding scan]\label{lem:dma-scan}
There is a function $\varepsilon_\eta(p)$ with $\varepsilon_\eta(p)\to0$ as $p\to0$ for fixed $\eta$
such that the following holds for all sufficiently small $p$, all $G'$, $\bar s$, orders, and $z$ as
above, and every edge $e=vw$.
\begin{enumerate}[label=(\alph*)]
\item\label{it:dma-scan-cal} $(1-2\eta)z_e\le\Prb[e\in N(z)]\le z_e$.
\item\label{it:dma-scan-proj} The law of $N(z)$ with all edges at $v$ and $w$ removed is within total
 variation distance $\varepsilon_\eta(p)$ of the law of $N^{-vw}(z)$.
\item\label{it:dma-scan-cond} If $z_e>0$, the conditional law of $N(z)\setminus\{e\}$ given
 $e\in N(z)$ is within total variation distance $\varepsilon_\eta(p)$ of the law of $N^{-vw}(z)$.
\end{enumerate}
\end{lemma}

\paragraph{The extraction procedure.}
The procedure uses fresh randomness and no value queries.
\begin{enumerate}[label=(E\arabic*)]
\item\label{it:dma-E1} Compute an optimal solution of the packing of Lemma~\ref{lem:dma-packing}, and
 set all cells of lost dense entries to zero.
\item\label{it:dma-E2} For each retained identity $e$, draw independently a \emph{class}
 $k(e)\in\{0,\dots,257\}$ with $\Prb[k(e)=h]=|I_h|$. Both endpoints $v$ of $e$ receive the class
 $k_v=k(e)$ and the rate $r_v=\theta_{k(e)}$. An unflagged vertex has the ordinary resource and the
 rate $r_v=1$. We call a retained identity together with its two endpoints a \emph{pair}, and an
 unflagged vertex a \emph{single}. The pairs and singles partition the vertices.
\item\label{it:dma-E3} Conditional on the classes, give every vertex $v$ an independent
 \emph{availability} bit $a_v$ with $\Prb[a_v=1]=r_v$.
\item\label{it:dma-E4} For every dense entry $i$ that is not lost, with identity $vj$, define $y_i$ as
 follows. If $r_vr_j=0$, put $y_i=0$. If the identity of $i$ is retained (then $v$ and $j$ form a pair and
 share their class), put $y_i=x_i/(1-b)$. Otherwise put $y_i=x_i^{k_vk_j}/(\mu_{vk_v}\mu_{jk_j})$, where
 the class of an unflagged vertex is its ordinary resource. Put $y_i=0$ for lost entries.
\item\label{it:dma-E5} Put $s_i=y_i/(r_vr_j)$ if $y_i>0$ and $s_i=0$ otherwise. Let $\bar s_i$ be the
 maximum of $s_i$ over all class assignments. It is deterministic given the packing.
\item\label{it:dma-E6} For every vertex $v$ compute the \emph{load} $L_v=\sum_{i\ni v}s_ia_{j(i)}$,
 where $j(i)$ is the other endpoint of $i$, and draw an independent \emph{threshold} $U_v$ uniformly
 from $[1-5\cdot10^{-7},1]$. Vertex $v$ \emph{suppresses} if $L_v>U_v$.
\item\label{it:dma-E7} Put $z_i=s_i$ if $a_v=a_j=1$ and neither endpoint suppresses, and $z_i=0$
 otherwise.
\item\label{it:dma-E8} Run the scan with envelope $\bar s$, in a grouped order computed from $\bar s$
 alone, on $z$. Let $A$ be its output and return
 \[
  M=A\cup\{e(i):i\in\mathcal R,\ a_v=a_{v'}=0\text{ for both endpoints $v,v'$ of }e(i)\}.
 \]
\end{enumerate}

\begin{lemma}\label{lem:dma-extract-basic}
The following hold for all outcomes and for $p$ small.
\begin{enumerate}[label=(\alph*)]
\item\label{it:dma-eb-y} $0\le y_i\le p$, and $\Ex{y_i}=x_i$ for every dense entry $i$ that is not lost.
\item\label{it:dma-eb-env} The envelope $\bar s$ satisfies~\eqref{eq:dma-envelope}, and $0\le z\le\bar s$
 with $\sum_{i\ni v}z_i\le1$ at every vertex.
\item\label{it:dma-eb-match} $M$ is a matching of identities present at time $u$.
\item\label{it:dma-eb-kappa} The events that retained identities appear in $M$ are independent,
 independent of the analysis bits $\omega$, and each has probability $\kappa$.
\end{enumerate}
\end{lemma}

\begin{proof}
(a) If the identity of $i$ is retained, its endpoints share a class, which has positive rate with
probability $1-b$, and $x_i\le p(1-b)^2$ since the masses at a flagged vertex sum to $1-b$. Hence
$y_i\le p$ and $\Ex{y_i}=(1-b)x_i/(1-b)=x_i$. Otherwise the endpoints lie in different pairs or singles,
so their classes are independent with $\Prb[k_v=h,k_j=k]=\mu_{vh}\mu_{jk}$, and
$\Ex{y_i}=\sum_{h,k}x_i^{hk}=x_i$, since the cells of the initial interval do not exist. The bound
$y_i\le p$ follows from~\eqref{eq:dma-cells}.
(b) Every positive rate is at least $\theta_1$, so $s_i\le p/\theta_1^2\le C_0p$. For an entry $i$ at
$v$ whose identity is not retained, $\bar s_i\le\sum_{h,k}x_i^{hk}/(\mu_{vh}\mu_{jk}\theta_1^2)\le
x_i/(q^2\theta_1^2)$, since every mass is at least $q$. By~\eqref{eq:dma-cells}, $\sum_{i\ni v}x_i\le1$.
At most one retained identity contains $v$, and its term is at most $p/\theta_1^2\le1$. This proves
$\sum_{i\ni v}\bar s_i\le C_0$. If $v$ does not suppress, $\sum_{i\ni v}z_i\le L_v\le U_v\le1$; if it
suppresses, all $z_i$ at $v$ vanish.
(c) The scan output $A$ is a matching of dense identities whose entries are not lost, hence present.
Retained identities are present by~\ref{it:dma-R2} and form a matching by~\ref{it:dma-R1}. An edge of $A$
has both endpoints available, and a retained identity in $M$ has both endpoints unavailable. Hence $M$ is a
matching.
(d) A retained identity appears with probability $\sum_h|I_h|(1-\theta_h)^2=\kappa$, and these events
depend on disjoint sets of independent variables.
\end{proof}

\begin{lemma}\label{lem:dma-loads}
Call a vertex set a \emph{unit} if it is a pair or a single. Let $v$ be a vertex. Condition on the
class of the unit of $v$, with $r_v>0$, on the availability bit of the other vertex of this unit (if
any), and on the classes and availability bits of all vertices in at most two other units. Then the conditional mean of $L_v$ is at most $1-10^{-6}+5C_0p$ and its
conditional variance is at most $3C_0p$. Consequently $\Prb[L_v>1-5\cdot10^{-7}]\le10^{14}C_0p$ for $p$
small.
\end{lemma}

\begin{proof}
Group the terms of $L_v$ by the unit of the other endpoint. The groups belonging to distinct units are
independent given the class of $v$, since classes and bits of different units are independent. A
group consists of at most two terms because the graph is simple, so it is at most $2C_0p$. Consider
the entries $i$ at $v$ whose other endpoint $j$ lies outside the unit of $v$, and let $h=k_v$. Averaging
over the class $k$ of $j$ and its bit,
\[
 \Ex{s_ia_j}=\sum_k\mu_{jk}\,\frac{x_i^{hk}}{\mu_{vh}\mu_{jk}}\cdot\frac{1}{r_{vh}r_{jk}}\cdot r_{jk}
 =\sum_k\frac{x_i^{hk}}{\mu_{vh}r_{vh}} ,
\]
and~\eqref{eq:dma-cells} bounds the sum of these means over $i$ by $1-10^{-6}$. The unit of $v$ contributes
one term of at most $C_0p$, and fixing two other units changes the mean by at most $4C_0p$. The
conditional variance is a sum over the remaining independent groups, each at most $2C_0p$, so it is at
most $2C_0p$ times their total mean, which is at most $1$. Chebyshev's inequality with deviation at least
$5\cdot10^{-7}-5C_0p\ge2.5\cdot10^{-7}$ gives the last claim, since $3C_0p/(2.5\cdot10^{-7})^2\le10^{14}C_0p$.
\end{proof}

For a dense entry $i$ with identity $vj$ and a setting $\sigma\in\{0,1\}^2$, let $z^\sigma$ be the vector
obtained from the procedure when the bits $(a_v,a_j)$ are replaced by $\sigma$ and all other random
choices are kept. Call the outcome \emph{stable} for $i$ if the four vectors $z^\sigma$ agree on all
edges touching neither $v$ nor $j$, and \emph{clear} for $i$ if neither $v$ nor $j$ suppresses in the
setting $\sigma=(1,1)$.

\begin{lemma}\label{lem:dma-stable}
For every dense entry $i$ with identity $vj$, conditional on the classes of the units of $v$ and $j$,
the probability that the outcome is not stable or not clear for $i$ is $O(p)$, with an absolute
constant depending only on $C_0$.
\end{lemma}

\begin{proof}
Let $x$ be a vertex outside $\{v,j\}$. If $r_x=0$, all coordinates $s$ at $x$ vanish, and $x$ never
suppresses. Otherwise changing $(a_v,a_j)$ changes $L_x$ by at most
$s_{xv}+s_{xj}\le\bar s_{xv}+\bar s_{xj}$, with absent edges counted as zero, and the largest value of
$L_x$ occurs in the setting $(1,1)$. The decision of $x$ depends on the setting only if $L^{(1,1)}_x>1-5\cdot10^{-7}$
and $U_x$ falls in an interval of length at most $\bar s_{xv}+\bar s_{xj}$. The threshold is
independent of the loads, so by Lemma~\ref{lem:dma-loads} (fixing the units of $v$ and $j$ with both
bits equal to one) this has probability at most $10^{14}C_0p\cdot2\cdot10^6(\bar s_{xv}+\bar s_{xj})$.
A coordinate $z_f$ with $f$ avoiding $v$ and $j$ depends on the setting only through the decisions of its
endpoints. Summing over $x$ and using~\eqref{eq:dma-envelope}, the outcome is not stable with probability
at most $4\cdot10^{20}C_0^2p$. The probability that $v$ suppresses in the setting $(1,1)$ is at most
$\Prb[L_v^{(1,1)}>1-5\cdot10^{-7}]\le10^{14}C_0p$ by Lemma~\ref{lem:dma-loads}, and the same holds for $j$.
\end{proof}

\begin{proof}[Proof of Lemma~\ref{lem:dma-extract}]
We compare $M$ with the sample of $\mathcal H$ by changing the sample one entry at a time in reverse
order. Let $\omega$ be independent analysis bits with $\Prb[\omega_i=1]=p_i$ for the dense entries and the
sparse entries outside $\mathcal R$, independent of the procedure. For $i\in\mathcal R$ with identity
$vv'$ put $\omega_i=\1\{a_v=a_{v'}=0\}$. By Lemma~\ref{lem:dma-extract-basic}\ref{it:dma-eb-kappa} all
bits $\omega_i$ are independent with means $p_i$, so the set $S^{(0)}=\{e(i):\omega_i=1\}$ has the law of
the sample and $\Ex{f(S^{(0)})}=J$ by Lemma~\ref{lem:dma-hist}\ref{it:dma-hist-J}. Now process the
entries from the last to the first. At a dense entry $i$, replace $\omega_i$ by $\1\{e(i)\in A\}$. At a
sparse entry outside $\mathcal R$, replace $\omega_i$ by zero. Leave the bits of $\mathcal R$ unchanged.
After all steps the set of identities with bit one is exactly $M$. The loss of a step is the decrease of
$f$ of this set, and $\Ex{f(M)}=J-\sum_i\Ex{\mathrm{loss}_i}$.

Let $Z_i$ be the set of identities contributed by the entries other than $i$ at the step of $i$: earlier
entries with their original bits and later entries with their replaced bits. It contains $S_{<i}$, the
sample of the earlier entries. At a sparse entry $i\notin\mathcal R$ the loss is
$\omega_if(e(i)\mid Z_i)\le\omega_if(e(i)\mid S_{<i})$, and $\omega_i$ is independent of $S_{<i}$, so its
mean is at most $\kappa m_i$.

Consider a dense entry $i$ with identity $vj$, and put $U_i=f(e(i)\mid Z_i)$. The loss is
$(\omega_i-\1\{e(i)\in A\})U_i$, and $\omega_i$ is independent of $U_i$, so
$\Ex{\mathrm{loss}_i}=\Ex{(p-\1\{e(i)\in A\})U_i}$. Let $\mathcal C_i$ be the $\sigma$-algebra
generated by the analysis bits of the earlier dense entries and of the earlier sparse entries outside
$\mathcal R$, all classes, all availability bits other than $a_v$ and $a_j$, and all thresholds. By
\ref{it:dma-R3}, no earlier retained identity touches $v$ or $j$, so $S_{<i}$ is
$\mathcal C_i$-measurable. Put $Y=f(e(i)\mid S_{<i})$, so that $U_i\le Y$ and $\Ex{Y}=m_i$. Given
$\mathcal C_i$, the remaining randomness consists of the setting $\sigma=(a_v,a_j)$, with
$\Prb[\sigma=(1,1)\mid\mathcal C_i]=r_vr_j$, and the attempts of the scan. Stability and clearness for
$i$ are $\mathcal C_i$-measurable.

Suppose that the outcome is stable and clear for $i$ and that $y_i>0$. Then $z_i^{(1,1)}=s_i$ and
$r_vr_js_i=y_i$. Let $z^-$ be the common restriction of the vectors $z^\sigma$ to the edges avoiding $v$
and $j$, and let $N^-$ be the reference scan for $z^-$, so that $N^-$ has the same law in all four
settings. Let $Q$ be the set of later retained identities that appear in $M$ in the setting $(1,1)$. It
is $\mathcal C_i$-measurable, and in every setting the later retained identities appearing in $M$
include $Q$. Define
\[
 \bar u=\Ex{f\bigl(e(i)\bigm| S_{<i}\cup Q\cup(N^-\cap\mathcal D_{>i})\bigr)\bigm|\mathcal C_i},
\]
where $\mathcal D_{>i}$ is the set of identities of dense entries later than $i$ and the expectation is
over the reference scan. Then $0\le\bar u\le Y$. In every setting $\sigma$, removing from $Z_i$ the
edges of $A$ at $v$ and $j$ and the retained identities outside $Q$ can only increase the marginal, so
\[
 \Ex{U_i\mid\mathcal C_i,\sigma}\le
 \Ex{f\bigl(e(i)\bigm| S_{<i}\cup Q\cup((A\setminus\delta(v,j))\cap\mathcal D_{>i})\bigr)\bigm|\mathcal C_i,\sigma}
 \le\bar u+\varepsilon_\eta(p)Y ,
\]
where $\delta(v,j)$ is the set of edges at $v$ or $j$; the second inequality is
Lemma~\ref{lem:dma-scan}\ref{it:dma-scan-proj}, since the marginal lies in $[0,Y]$. In the setting
$(1,1)$, given $e(i)\in A$, the matching $A$ has no other edge at $v$ or $j$, and $Z_i=S_{<i}\cup Q\cup
((A\setminus\{e(i)\})\cap\mathcal D_{>i})$ because the retained identities at $v$ and $j$ do not appear.
Lemma~\ref{lem:dma-scan}\ref{it:dma-scan-cond} gives
$\Ex{U_i\mid\mathcal C_i,(1,1),e(i)\in A}\ge\bar u-\varepsilon_\eta(p)Y$. Finally,
Lemma~\ref{lem:dma-scan}\ref{it:dma-scan-cal} gives
$(1-2\eta)s_i\le\pi:=\Prb[e(i)\in A\mid\mathcal C_i,(1,1)]\le s_i$. Since $e(i)\in A$ requires the
setting $(1,1)$,
\begin{align*}
 \Ex{\mathrm{loss}_i\mid\mathcal C_i}
 &\le p(\bar u+\varepsilon_\eta(p)Y)-r_vr_j\pi(\bar u-\varepsilon_\eta(p)Y)\\
 &\le(p-r_vr_j\pi)Y+2\varepsilon_\eta(p)pY
 \le(p-y_i)Y+(2\eta+2\varepsilon_\eta(p))pY ,
\end{align*}
using $0\le\bar u\le Y$, $r_vr_j\pi\le y_i\le p$, and $r_vr_j\pi\ge(1-2\eta)y_i$. If the outcome is not
stable or not clear, or if $y_i=0$, then $\Ex{\mathrm{loss}_i\mid\mathcal C_i}\le pY$, which is at most
$(p-y_i)Y+pY\1\{\text{not stable or not clear}\}$ since $y_i\le p$. Let $Y'$ be the marginal of $e(i)$
on the analysis sample of the earlier dense entries alone. Then $Y\le Y'$, and $Y'$ is independent of
the procedure. Combining the cases and taking expectations,
\[
 \Ex{\mathrm{loss}_i}\le\Ex{(p-y_i)Y}+(2\eta+2\varepsilon_\eta(p))p\,m_i+p\,\Ex{Y'}\,O(p),
\]
by Lemma~\ref{lem:dma-stable}. The variable $y_i$ depends only on the classes of the units of $v$ and
$j$, and $Y$ depends only on analysis bits and on the classes and bits of earlier retained pairs, which
avoid $v$ and $j$. Hence $\Ex{y_iY}=x_im_i$ for entries that are not lost, and $y_i=0$ for lost entries.
Moreover $\sum_{i\text{ dense}}p\Ex{Y'}$ is the expected value of the sample of the dense entries,
which is at most $J$, and $\sum_{i\text{ dense}}pm_i\le J$. Choosing $\eta$ and then $p$ small,
\[
 \sum_{i\text{ dense}}\Ex{\mathrm{loss}_i}\le\sum_{i\text{ dense}}pm_i-\sum_{i\text{ dense, not lost}}x_im_i+10^{-7}J .
\]
Since $J=\sum_{i\text{ dense}}pm_i+\sum_{i\text{ sparse}}\kappa m_i$, we obtain
\[
 \Ex{f(M)}\ge\sum_{i\in\mathcal R}\kappa m_i+\sum_{i\text{ dense, not lost}}x_im_i-10^{-7}J .
\]
Finally $x_im_i\ge x_iw_i-p(w_i-m_i)_+$ and $x_i\le p$, so
$\sum_{\text{not lost}}x_im_i\ge\sum_ix_iw_i-pW_{\rm lost}-pE_{\rm def}$, and
Lemma~\ref{lem:dma-packing} completes the proof.
\end{proof}

\subsection{The algorithm for one scale}\label{sec:dma-alg}

\paragraph{Scales.}
For every integer $k$, the \emph{scale} $D=2^k$ runs an independent instance of the algorithm of
this subsection on its \emph{members}, the possible edges $e$ with $D/N\le f(\{e\})\le D$. The
instance sees only the updates of its members, and its \emph{ticks} number these updates
$1,2,\dots$; tick $0$ is the state before the first of them. When no member is present after an
update, the instance is discarded, and a later insertion of a member starts a new instance with a new
clock. Every quantity in this subsection and the next refers to one instance, and times are ticks of
its clock. Since members have singleton values at most $D$, all marginals of members are at most
$D$.

\paragraph{Blocks and their schedule.}
The instance uses the \emph{levels} $M=N,N/2,\dots,1$, called capacities. A level has the period
$P_M=\max(1,M/Q)$, a power of two. For every level $M$ and every $d\in\{0,P_M,2P_M,\dots\}$ there is a
\emph{block} $B(M,d)$ that \emph{serves} the ticks $d,\dots,d+P_M-1$. Its \emph{build window} consists
of the ticks $d-2P_M+1,\dots,d-P_M$ if $P_M>1$ and of the single tick $d$ if $P_M=1$. The build
\emph{starts} at the first tick of the window, after the update of that tick. If the window contains a
tick less than one, the block is \emph{void}. The \emph{parent} of $B(M,d)$ with $M<N$ is the block of
level $2M$ whose served ticks contain those of $B(M,d)$. It is unique because $P_{2M}\in\{P_M,2P_M\}$.
Blocks of level $N$ are \emph{roots}, and blocks of level $1$ are \emph{terminal}. A block, its parent,
its parent's parent, and so on, form a \emph{path}.

\begin{lemma}\label{lem:dma-schedule}
\begin{enumerate}[label=(\alph*)]
\item\label{it:dma-sch-order} The build of a parent ends before the build of its child starts, or both
 take place at the same tick with the parent first.
\item\label{it:dma-sch-void} Every ancestor of a void block is void.
\item\label{it:dma-sch-few} Let $B$ be a block of level $M$ with $P_M>1$ that serves tick $s$. Then
 at most $3P_M\le3M/Q$ updates occur after the start of its build and up to tick $s$. If $P_M=1$, the build of
 $B$ takes place at tick $s$ itself.
\item\label{it:dma-sch-arr} If a non-void block $B$ of level $M$ has a non-void parent $B'$, at most
 $3M/Q$ updates occur after the start of the build of $B'$ and up to the start of the build of $B$. If
 its parent is void, at most $3M/Q$ updates occur up to the start of the build of $B$.
\end{enumerate}
\end{lemma}

\begin{proof}
Let $B$ serve $[d,d+P_M)$ and its parent $B'$ serve $[d',d'+P_{2M})$. If $P_{2M}=2P_M$, then
$d\in\{d',d'+P_M\}$, the window of $B'$ ends at $d'-2P_M$, and the window of $B$ starts at
$d-2P_M+1>d'-2P_M$. If $P_{2M}=P_M$, then $P_M=1$ and both blocks build at tick $d=d'$; builds at one tick
are performed in order of decreasing capacity. This proves (a), and (b) follows since a parent's window
starts no later than its child's. For (c), the window of $B$ starts at $d-2P_M+1$ and $s\le d+P_M-1$. For
(d), if $P_{2M}=2P_M$ then the window of $B'$ starts at $d'-4P_M+1$ and that of $B$ at most at
$d'-P_M+1$, so at most $3P_M=3P_{2M}/2\le3M/Q$ ticks separate them. If $P_{2M}=1$, both builds take place at
the same tick. If $B'$ is void, its window starts at a tick at most $0$, and the same count applies.
\end{proof}

\paragraph{The state of a block.}
A non-void block $B$ of level $M$ owns a \emph{segment} of the history: a sequence of dense entries
appended during its \emph{dense phase}, followed by the sparse entries of a matching $X_B$ chosen in its
\emph{sparse phase}. The history of $B$ is the concatenation of the segments of its non-void
ancestors and of $B$, in order from the root. The \emph{prefix} of $B$ is the part of this history
before its own segment. By Lemma~\ref{lem:dma-schedule}\ref{it:dma-sch-order}, the prefix is complete
when the build of $B$ starts. It never changes afterwards, except that its entries may become lost. The
profiles of $B$ start as the final profiles of its parent (all zero for a root) and are raised by the
admissions of $B$. Prices do not change during sparse phases. The block also records the identities
that it \emph{dismissed}, \emph{admitted}, or \emph{bypassed}, its cutoff $T_B$, its light list, and its
\emph{heavy} list. An identity dismissed or admitted by $B$ is \emph{stopped} at $B$. It remains
stopped at $B$ even after a deletion and a reinsertion. The blocks of different paths share nothing:
each block keeps its own copy of everything it uses, and a replaced block is forgotten.

\paragraph{Forwarding.}
For a block $B$ whose build has ended, and a tick $u$, the \emph{forward set} $\mathcal F_B(u)$ is the
set of members present at tick $u$ that are not stopped at $B$ and satisfy one of the following:
(i) $B$ bypassed it; (ii) it is in the heavy list of $B$ and its dense entry is not lost; or (iii) it
belongs to $\mathcal F_{B'}(u)$ and was last inserted after the build of $B$ started, where $B'$ is the
parent of $B$. For a void block, $\mathcal F_B(u)=\mathcal F_{B'}(u)$. For a root, $\mathcal F_{B'}(u)$
is replaced by the set of all members present at $u$. The \emph{input} of a non-void block $B$ is
$\mathcal I_B=\mathcal F_{B'}(u_B)$, where $u_B$ is the first tick of its window (for a root, all
members present at $u_B$). An input identity is \emph{pending} if it has a dense entry in the prefix
and \emph{fresh} otherwise.

\paragraph{The dense phase.}
The block processes its fresh input identities in a fixed order. Let $e=vj$ be the next one, processed
at tick $u$.
\begin{enumerate}[label=(D\arabic*)]
\item If $e$ was deleted at some tick after $u_B$, skip it. (If it is present again, it may reach later
 blocks as a newly inserted identity.)
\item Otherwise compute an \emph{estimate} $w$: the capped tail integral~\eqref{eq:dma-estimator} of
 $k_{\rm d}=\lceil2\epsilon^{-4}\log(16/(\epsilon^2\delta_H))\rceil$ independent trials of
 $f(e\mid S^u)$, where $S^u$ is a fresh draw of the surviving sample of the current history of $B$ at tick
 $u$. Each trial queries $f(S^u)$ and $f(S^u\cup\{e\})$, both subsets of present edges. Here $\delta_H$
 is the failure probability fixed in~\eqref{eq:dma-delta} below.
\item If $w<D/N$ or $w\le\phi_v+\phi_j$, \emph{dismiss} $e$.
\item Otherwise, if $M=1$, admit $e$. If $M>1$, admit $e$ with probability $\min\{1,H^{4c}D/(Mw)\}$ using
 a fresh coin, and \emph{bypass} it otherwise. If the number of bypasses exceeds $M/H^{2c}$, the block
 \emph{aborts}: it ends its build, and every descendant built on it does nothing.
\item To \emph{admit} $e$, append a dense entry with identity $e$ and recorded weight $w$, raise the
 profiles, and add $pw$ to $G$, the value of $p$ times the sum of the recorded weights on the history of
 $B$. If now $G\ge D$, the \emph{global stop} occurs: $B$ ends its build, and every descendant built on
 it does nothing.
\end{enumerate}

\paragraph{The cutoff.}
After the dense phase, the \emph{pending list} consists of the pending input identities and the
identities admitted by $B$ whose dense entries are not lost. If $M=1$ put $T_B=D$. Otherwise let $T_B$
be the least $T\in\{2^jD/M:0\le j\le\log_2\Gamma\}$ such that
\begin{equation}\label{eq:dma-gap}
 T\cdot\#\{i:w_i>T\}\le\rho\sum_{i:\,w_i\le T}w_i+D/H^3 ,
\end{equation}
where $i$ ranges over the dense entries of the identities of the pending list. The identities with
$w_i\le T_B$ form the \emph{light list}; the others form the heavy list and are forwarded.

\begin{lemma}\label{lem:dma-cutoff}
A value $T$ satisfying~\eqref{eq:dma-gap} exists, and the heavy list has at most $(2\rho/p+H^{-3})M$
identities.
\end{lemma}

\begin{proof}
Put $F(T)=\sum_i\min(w_i,T)$. Recorded weights sum to $G/p<2D/p$, since $G<D$ before the last admission
and each admission adds at most $pD$. If~\eqref{eq:dma-gap} fails at $T$, then $T\#\{w_i>T\}>D/H^3$, so
$F(T)>D/H^3$, and $T\#\{w_i>T\}>\rho(F(T)-T\#\{w_i>T\})$, so $T\#\{w_i>T\}>\rho F(T)/(1+\rho)$. If it fails
at $T$ and at $2T$, then
\[
 F(2T)-F(T)\ge T\#\{w_i>2T\}>\frac{\rho F(2T)}{2(1+\rho)}\ge\frac\rho4F(2T),
\]
so $F(2T)>(1+\rho/4)F(T)$. Failure at all $\log_2\Gamma+1$ values would give
$F(\Gamma D/M)>(1+\rho/4)^{\log_2\Gamma}D/H^3>4D/p$ by~\eqref{eq:dma-gamma}, a contradiction. At the
chosen $T\ge D/M$, the heavy count is at most $(\rho\cdot2D/p+D/H^3)/T\le(2\rho/p+H^{-3})M$.
\end{proof}

\paragraph{The sparse phase.}
The light identities whose dense entries are still not lost when the sparse phase starts form the
\emph{search list} $\Lambda_B$. Let $\phi_B(e)$ denote the price sum of the endpoints of $e$ at this
moment; it does not change during the phase. The \emph{candidates} are the identities $e\in\Lambda_B$ with
$\phi_B(e)\le T_B$. Let $\mathcal H^B$ be the history of $B$ at this moment, the \emph{pre-search
history}, and let $S^B_u$ denote a fresh draw of its surviving sample at tick $u$. For a set $X$ of
candidates and a tick $u$ define
\[
 h_u(X)=\Ex{f\bigl(S^B_u\cup R_\kappa(X)\bigr)-f(S^B_u)},
\]
where $R_\kappa(X)$ is an independent random subset of $X$ containing each element with probability
$\kappa$. The search maintains a matching $X$ of candidates, initially empty, and its objective is
$h_u(X)-\kappa\phi_B(X)$, where $\phi_B(X)=\sum_{e\in X}\phi_B(e)$.
\begin{enumerate}[label=(S\arabic*)]
\item At the start of the phase, form the list $\mathcal E_B$ of all \emph{exchanges} $(A',C)$ with
 disjoint sets $A',C$ of candidates such that $A'\cup C$ is connected as a set of edges and
 $1\le|A'\cup C|\le4K+1$. The list is in a fixed order. It contains single deletions, with
 $|A'|=1$ and $C=\varnothing$.
\item A \emph{sweep} visits the list in order. An exchange $(A',C)$ is \emph{legal} at tick $u$ if
 $A'\subseteq X$, no identity of $C$ was deleted since the start of the phase, $(X\setminus
 A')\cup C$ is a matching, and no vertex of $A'\cup C$ is \emph{frozen}. A legal exchange is
 \emph{tested}: the algorithm computes an estimate $\widehat\Delta$ of the change of the objective, as
 described below, and makes the exchange if $\widehat\Delta>\gamma_B=D/(MH^3)$. A made exchange
 freezes the vertices of $A'\cup C$ until the end of the sweep.
\item When an identity of $\Lambda_B$ is deleted, it is ignored for the rest of the phase. If it lies in
 $X$, it is removed from $X$ at that update, before the deletion is applied to the surviving samples, and
 its endpoints are frozen until the end of the sweep. Such a \emph{forced removal} is not an exchange.
\item A sweep is \emph{quiet} if it makes at most $M/H^{2c}$ exchanges. The phase ends after the first
 quiet sweep, and the final $X$ is $X_B$; each identity of $X_B$ is appended as a sparse entry. If
 $H^{4c}$ sweeps pass without a quiet one, the block aborts as in (D4).
\end{enumerate}
To test $(A',C)$ at tick $u$, fix an order of $A'$ and of $C$. One \emph{trial} draws $S^B_u$ and
independent bits $\nu_e$ of mean $\kappa$ for $e\in X\cup C$. With $R=\{e\in X\setminus A':\nu_e=1\}$ it
computes
\begin{multline*}
 \sum_{c\in C}\nu_c\,\bigl[f\bigl(c\bigm| S^B_u\cup R\cup\{c'\in C:c'<c,\ \nu_{c'}=1\}\bigr)\bigr]_{V_B}\\
 -\sum_{a\in A'}\nu_a\,\bigl[f\bigl(a\bigm| S^B_u\cup R\cup\{a'\in A':a'<a,\ \nu_{a'}=1\}\bigr)\bigr]_{V_B},
\end{multline*}
where $[y]_{V}=\min(y,V)$ and $V_B=H^{30c}T_B$. The estimate $\widehat\Delta$ is the mean of
$k_{\rm x}=\lceil8(4K+1)^2V_B^2\gamma_B^{-2}\log(2/\delta_H)\rceil$ trials minus
$\kappa(\phi_B(C)-\phi_B(A'))$. Without clipping, the mean of a trial is exactly
$h_u((X\setminus A')\cup C)-h_u(X)$. A test is \emph{accurate} if $\widehat\Delta$ is within $\gamma_B/4$
of the corresponding mean with clipping. All sets queried consist of present edges.

\paragraph{Work and queries.}
In a build of level $M$ the dense phase makes at most $M$ estimates by
Lemma~\ref{lem:dma-capacity} below. In the sparse phase, the candidates are dense identities. Every trial value is at most $D$, so every
recorded weight lies in $[D/N,D]$, and the dense identities form a graph of maximum degree $d_{\max}$ by
Lemma~\ref{lem:dma-prices}\ref{it:dma-pr-deg}. A connected
set of $k$ edges containing a given edge can be listed by adding, $k-1$ times, an edge adjacent to one
of at most $2k$ endpoints, so $|\mathcal E_B|\le M\sum_{k\le4K+1}2^k(2kd_{\max})^{k-1}$. Hence a build
makes at most
\[
 \mathcal W_M=M+H^{4c}M\sum_{k\le4K+1}2^k(2kd_{\max})^{k-1}=M\cdot O_p\bigl(H^{4c}\log^{4K}n\bigr)
\]
estimates. Since $T_B\le\Gamma D/M$ and $\gamma_B=D/(MH^3)$, we have $V_B/\gamma_B\le H^{30c+3}\Gamma$, so
every estimate uses at most $\max(2k_{\rm d},2(4K+1)k_{\rm x})$ queries. Let $\mathcal W_{\rm tot}$ be the
deterministic bound $N\cdot O_p(H^{4c+1}\log^{4K}n)$ on the number of estimates made by all blocks of
one path, and put
\begin{equation}\label{eq:dma-delta}
 \delta_H=H^{-4}/\mathcal W_{\rm tot}.
\end{equation}
Then $\log(1/\delta_H)=O_p(H)$, and every estimate uses $H^{O(c)}$ queries. A build of level $M$ with
$P_M>1$ spreads its estimates over its window: at each tick of the window it performs the next
$\lceil\mathcal W_M/P_M\rceil$ estimates of its sequential procedure, with any amount of other
computation in between, and it completes the procedure at the last tick of the window. Every estimate is
performed entirely within one tick, after that tick's update. Builds with $P_M=1$ are performed
entirely at their tick, in order of decreasing capacity. The windows of distinct blocks of one level are
disjoint, so at every tick each level performs at most $\lceil Q\mathcal W_M/M\rceil$ estimates.

\paragraph{Deletions and output.}
At a deletion, every block that has an entry of the deleted identity marks it lost, and every list and
forward set drops the identity. A forced removal is performed in a block whose sparse phase is running
(S3). After the work of tick $s$, consider the blocks serving $s$, one per level, which form a path. If
one of them aborted, the instance outputs the empty matching. Otherwise it applies the extraction
procedure of Subsection~\ref{sec:dma-extract} to the history of the terminal block of this path, with the
lost marks at tick $s$ and with the retained set $\mathcal R$ consisting of the sparse entries that are
not lost and whose identity shares no endpoint with an entry of a strictly later block of the path. The
output $M^{(D)}_s$ is a matching of present members, and the instance queries $f(M^{(D)}_s)$.

\begin{algorithm}[!htbp]
\caption{The build of a non-void block $B$ of level $M$ (one scale)}
\label{alg:dma-build}
\centering
\begin{minipage}{0.97\linewidth}
\textit{Input:} the forward set of the parent at the first tick $u_B$ of the window; the parent's
profiles and history. The estimates are spread over the window as described in the text.
\begin{pseudolines}
\codephase{Dense phase}
\codeline{0}{\textbf{for} each fresh input identity $e=vj$ in a fixed order \textbf{do}}
\codeline{1}{\textbf{if} $e$ was deleted after $u_B$ \textbf{then} skip $e$}
\codeline{1}{$w\gets$ capped tail integral of $k_{\rm d}$ trials of $f(e\mid S^u)$ on fresh surviving samples}
\codeline{1}{\textbf{if} $w<D/N$ or $w\le\phi_v+\phi_j$ \textbf{then} dismiss $e$}
\codeline{1}{\textbf{else if} $M=1$ or a coin of mean $\min\{1,H^{4c}D/(Mw)\}$ succeeds \textbf{then}
 append a dense entry $(e,w)$, raise the profiles, and stop globally if $G\ge D$}
\codeline{1}{\textbf{else} bypass $e$; abort if more than $M/H^{2c}$ bypasses}
\codephase{Cutoff}
\codeline{0}{$T_B\gets D$ if $M=1$, else the least $2^jD/M$ satisfying~\eqref{eq:dma-gap} on the pending list}
\codeline{0}{forward the pending identities with $w_i>T_B$ as heavy}
\codephase{Sparse phase}
\codeline{0}{$X\gets\varnothing$; \textbf{repeat} a sweep over $\mathcal E_B$, testing legal exchanges against
 $\gamma_B$ and freezing changed vertices, with forced removals on deletions}
\codeline{0}{\textbf{until} a sweep makes at most $M/H^{2c}$ exchanges (abort after $H^{4c}$ sweeps)}
\codeline{0}{append each identity of $X_B=X$ as a sparse entry}
\end{pseudolines}
\end{minipage}
\end{algorithm}

\subsection{Analysis of one scale at a fixed time}\label{sec:dma-analysis}

Fix a scale $D$, an instance, and a tick $s\ge1$. The blocks serving $s$ form a path
$\mathcal P_s$, determined by $s$ alone. Its non-void blocks are $B_0,\dots,B_\ell$ in order from the
top, and $B_\ell$ is terminal, with $P_1=1$. Let $\mathcal H$ be the history of $B_\ell$, with sample $S$,
mean marginals $m_i$, and $J=\Ex{f(S)}$. Let $\mathcal L$ be the set of its entries lost at tick $s$, and
define $G$, $W_{\rm lost}$, $E_{\rm ex}$, and $E_{\rm def}$ as in Subsection~\ref{sec:dma-extract}. Let $\Phi$ be the
sum of the prices of all vertices in the profiles of $B_\ell$. For a block $B$ of $\mathcal P_s$ whose
sparse phase ends, put $J_B=\sum_i\kappa m_i$ over the sparse entries $i$ of $X_B$. The history of every
block of $\mathcal P_s$ is a prefix of $\mathcal H$, and mean marginals do not depend on the prefix in
which they are computed.

\begin{lemma}\label{lem:dma-capacity}
If no ancestor of a non-void block $B$ of level $M$ aborted or stopped globally, then
$|\mathcal I_B|\le M$.
\end{lemma}

\begin{proof}
A root receives the present members, at most $n^2\le N$. If all ancestors are void, the input
consists of members present at $u_B$, at most $u_B\le3M/Q\le M$ by
Lemma~\ref{lem:dma-schedule}\ref{it:dma-sch-arr}. Otherwise the parent $B'$ of level $2M$ is non-void,
and the input is contained in the bypassed identities of $B'$, its heavy list, and the identities
inserted after $u_{B'}$ and up to $u_B$. Their numbers are at most $2M/H^{2c}$, $(2\rho/p+H^{-3})2M$ by
Lemma~\ref{lem:dma-cutoff}, and $6M/Q$ by Lemma~\ref{lem:dma-schedule}\ref{it:dma-sch-arr}. The total is
at most $M$ for large $H$, since $4\rho/p<10^{-9}$.
\end{proof}

\begin{lemma}\label{lem:dma-account}
Suppose that no block of $\mathcal P_s$ aborted and that no global stop occurred on $\mathcal P_s$.
Then every member present at tick $s$ satisfies at least one of the following: (i) a block of
$\mathcal P_s$ dismissed it; (ii) it has a dense entry in $\mathcal H$ that is lost at $s$; (iii) its
dense entry is not lost at $s$, and it belongs to $\Lambda_B$ for some $B\in\mathcal P_s$.
\end{lemma}

\begin{proof}
Let $e$ be present at $s$, and let $t_e\le s$ be the tick of its last insertion. Suppose that $e$ is
stopped at a block $B$ of $\mathcal P_s$ with $u_B<t_e$. Then $e$ was deleted after $u_B$, and (D1)
skips identities deleted after $u_B$ before their test, so the test of $e$ in $B$ preceded this deletion.
Hence $e$ was dismissed, giving (i), or admitted and then deleted, giving (ii). Assume otherwise. Let $B_k$ be the first non-void block with
$u_{B_k}\ge t_e$; it exists because $u_{B_\ell}=s$. By clause~(iii) of the forward sets, applied from the top,
$e$ belongs to the forward set of every block above $B_k$ at every tick of $[t_e,s]$, hence
$e\in\mathcal I_{B_k}$. As $e$ has no dense entry in the prefix of $B_k$, it is fresh there. From $B_k$ on,
$e$ is present without interruption. A block that receives $e$ as fresh input tests it, and either dismisses
it, giving (i), or admits it, or bypasses it, and then $e$ is in the next input by clause~(i). The terminal
block never bypasses, so $e$ is eventually admitted, say by $B_j$, and its dense entry is never lost. At the
cutoff of $B_j$, and of every later block receiving $e$ as heavy by clause~(ii), the identity is light or
forwarded. The terminal cutoff $T=D$ makes it light. When it becomes light in a block $B$, it belongs to
$\Lambda_B$, since its entry is not lost, giving (iii).
\end{proof}

\paragraph{The good event.}
Let $\mathcal G$ be the event that (G1) every estimate and every test made by the blocks of
$\mathcal P_s$ is accurate, (G2) no block of $\mathcal P_s$ aborts because of bypasses, and
(G3) $W_{\rm lost}\le\epsilon D$.

\begin{lemma}\label{lem:dma-good}
$\Prb[\mathcal G]\ge1-o_H(1)$.
\end{lemma}

\begin{proof}
(G1) A capped tail integral uses $k_{\rm d}$ trials and is accurate with probability at least
$1-\delta_H$ by Lemma~\ref{lem:dma-dkw}, conditional on the past. A test uses $k_{\rm x}$ trials whose
values lie in an interval of length $(4K+1)V_B$, so Hoeffding's inequality makes it accurate with
probability at least $1-\delta_H$. At most $\mathcal W_{\rm tot}$ estimates and tests are made on one
path, so (G1) fails with probability at most $H^{-4}$.

(G2) Fix a non-terminal block $B$ of $\mathcal P_s$ of level $M$. Call a test \emph{random} if its
admission probability $\pi_e=H^{4c}D/(Mw)$ is less than one. Conditional on the past, a random test
admits weight $w$ with probability $\pi_e$, so its expected admitted weight is exactly $H^{4c}D/M$.
Hence $H^{4c}D/M$ times the expected number of random tests equals the expected weight admitted in random
tests, which is at most $2D/p$. Every bypass is a random test, so the expected number of bypasses is at
most $2M/(pH^{4c})$, and Markov's inequality bounds the probability of more than $M/H^{2c}$ bypasses by
$2/(pH^{2c})$. A union bound over at most $H$ levels gives $O_p(H^{1-2c})$.

(G3) A dense entry appended by $B$ at a tick $u\ge u_B$ and lost at $s$ belongs to an identity deleted in
$(u_B,s]$. If $P_M=1$, then $u_B=s$ and there is no such identity. Otherwise the set of identities
deleted in $(u_B,s]$ is determined by the input and has at most $3M/Q$ elements by
Lemma~\ref{lem:dma-schedule}\ref{it:dma-sch-few}. Each is tested at most once by $B$, and its expected
admitted weight is at most $H^{4c}D/M$ by the coin. Summing over the blocks,
$\Ex{W_{\rm lost}}\le3H^{4c+1}D/Q$, and Markov's inequality gives
$\Prb[W_{\rm lost}>\epsilon D]\le3H^{4c+1}/(Q\epsilon)\le3H^{1-96c}$.
\end{proof}

\paragraph{Errors on the good event.}
For a dense entry $i$ define the \emph{light} sample as the sample with the probabilities
$p'_j=1-\sqrt{1-p_j}\ge p_j/2$, and let $Y_i$ be the marginal of $e(i)$ on the light sample of the entries
earlier than $i$.

\begin{lemma}\label{lem:dma-errors}
On (G1) and (G3), the history $\mathcal H$ satisfies the following.
\begin{enumerate}[label=(\alph*)]
\item\label{it:dma-er-ex} $\sum_{i\text{ dense}}\Ex{Y_i}\le2J/p$, and $E_{\rm ex}\le4\epsilon J/p$.
\item\label{it:dma-er-J} $J\le8D/p$.
\item\label{it:dma-er-lost} $\sum_{i\in\mathcal L}p_im_i\le2(W_{\rm lost}+E_{\rm ex})=O_p(\epsilon D)$.
\item\label{it:dma-er-def} $pE_{\rm def}=O_p(\epsilon D)$.
\end{enumerate}
\end{lemma}

\begin{proof}
(a) The sum $\sum_ip'_i\Ex{Y'_i}$ over all entries, where $Y'_i$ is the marginal of $e(i)$ on the light
sample of the earlier entries, is the expected value of the light sample by
Lemma~\ref{lem:dma-hist}\ref{it:dma-hist-J}, hence at most $J$. This gives the first bound. Let $i$ be a
dense entry and $X_i=f(e(i)\mid S_{<i})$. The union of two independent light samples has the law of the
sample, and $X_i>u$ implies that the marginal exceeds $u$ on each of them, so $\Prb[X_i>u]\le\Prb[Y_i>u]^2$.
The estimate of $w_i$ was made on the surviving sample at its tick, which is contained in $S_{<i}$ under
the natural coupling. By Lemma~\ref{lem:dma-capped} with $v=\infty$ and
$\min(2\epsilon^2,x)\le2\epsilon\sqrt x$,
\[
 m_i\le w_i+\int_0^\infty2\epsilon\sqrt{\Prb[X_i>u]}\,du\le w_i+2\epsilon\,\Ex{Y_i} .
\]
Summing gives the second bound.
(b) The dense part of $J$ is at most $G+pE_{\rm ex}$. A sparse entry comes after the dense entry of the
same identity, so its mean marginal is at most that of the dense entry, and the sparse part is at most
$\sum_{i\text{ dense}}m_i\le G/p+E_{\rm ex}$. With $G<2D$ and (a), $J\le2D+2D/p+8\epsilon J/p$, so
$J\le8D/p$ for large $H$.
(c) A lost identity has a lost dense entry, and its sparse entry, if any, is lost as well. Both have
mean marginals at most $m_i\le w_i+(m_i-w_i)_+$, where $i$ is the dense entry. This gives the bound, and
(a), (b), and (G3) give $O_p(\epsilon D)$.
(d) Let $i$ be a dense entry that is not lost at $s$, estimated at tick $u$. By
Lemma~\ref{lem:dma-capped}, $w_i$ is at most the mean marginal $m_i^u$ on the surviving sample at $u$,
which is at most the mean marginal $m_i^s$ on the surviving sample at $s$, since more entries are lost at
$s$. Hence $(w_i-m_i)_+\le m_i^s-m_i$, and Lemma~\ref{lem:dma-hist}\ref{it:dma-hist-loss} bounds the sum of
$p(m_i^s-m_i)$ by part (c). Lost dense entries contribute at most $pW_{\rm lost}$.
\end{proof}

\paragraph{Tails of the candidates.}
Let $B\in\mathcal P_s$ be a block whose sparse phase starts, at tick $u_0$, with pre-search history
$\mathcal H^B$, its full sample $S^B$, and its surviving samples $S^B_u$. For $i\in\Lambda_B$, identified
with its dense entry, define a random variable $X'_i$ on the analysis sample as follows. If $e(i)$ is not
deleted in $(u_0,s]$, let $X'_i=f(e(i)\mid S^s_{<i})$, where $S^s_{<i}$ is the surviving sample at $s$
of the entries earlier than $i$. Otherwise let $u_i$ be the first deletion of $e(i)$ after $u_0$ and
$X'_i=f(e(i)\mid S^B_{u_i-1})$.

\begin{lemma}\label{lem:dma-tails}
On (G1) and (G3) there are numbers $\xi_i\ge0$ for $i\in\Lambda_B$ such that:
\begin{enumerate}[label=(\alph*)]
\item\label{it:dma-t-dom} $f(e(i)\mid S^B)\le X'_i$, and $f(e(i)\mid S^B_u)\le X'_i$ at every tick
 $u\in[u_0,s]$ at which $e(i)$ has not been deleted since $u_0$;
\item\label{it:dma-t-tail} $\Ex{X'_i}\le w_i+\xi_i$ and $\Ex{(X'_i-V_B)_+}\le\xi_i$, where
 $V_B=H^{30c}T_B$;
\item\label{it:dma-t-sum} $\sum_{i\in\Lambda_B}\xi_i=O_p(H^{-15c}D)$, and
 $\sum_i\Ex{X'_i}=O_p(\epsilon D)$ over the $i\in\Lambda_B$ deleted in $(u_0,s]$.
\end{enumerate}
\end{lemma}

\begin{proof}
(a) Losses only accumulate, and $S^B\supseteq S^B_u$. For an identity not deleted in $(u_0,s]$,
$S^B_u$ contains $S^s_{<i}$ for $u\le s$. For a deleted identity, $S^B_u\supseteq S^B_{u_i-1}$ for
$u\le u_i-1$. Submodularity gives the claims.

(b), (c) for identities not deleted in $(u_0,s]$. Let $X_i=f(e(i)\mid S_{<i})\le X'_i$. Then
$\Ex{X'_i}=m_i^s$ in the notation of Lemma~\ref{lem:dma-hist}\ref{it:dma-hist-loss}, and
$(X'_i-V_B)_+\le(X_i-V_B)_++(X'_i-X_i)$. For $u\ge V_B$, Lemma~\ref{lem:dma-capped} with $v=u$ and
Markov's inequality give $\Prb[X_i>u]\le(w_i+2\epsilon^2u)/u\le H^{-30c}+2\epsilon^2\le2H^{-30c}$, since
$w_i\le T_B$. Combined with $\Prb[X_i>u]\le\Prb[Y_i>u]^2$ this gives
$\Prb[X_i>u]\le2H^{-15c}\Prb[Y_i>u]$, and integration gives $\Ex{(X_i-V_B)_+}\le2H^{-15c}\Ex{Y_i}$. Put
\[
 \xi_i=(m_i-w_i)_++(m_i^s-m_i)+2H^{-15c}\Ex{Y_i} .
\]
Both bounds of (b) hold. By Lemma~\ref{lem:dma-errors} and
Lemma~\ref{lem:dma-hist}\ref{it:dma-hist-loss}, the sum of the three terms is at most
$E_{\rm ex}+p^{-1}\sum_{j\in\mathcal L}p_jm_j+4H^{-15c}J/p=O_p(H^{-15c}D)$.

(b), (c) for identities deleted in $(u_0,s]$. Put $\xi_i=\Ex{X'_i}$; then (b) holds trivially. At tick
$u_i$, exactly one identity is deleted, and its only entry in $\mathcal H^B$ is its dense entry $i$, since
its sparse entry, if any, comes after the sparse phase starts. Writing $Z=S^B_{u_i-1}$ and conditioning on
the bits of the other entries,
\[
 \Ex{f(S^B_{u_i-1})}-\Ex{f(S^B_{u_i})}=p\,\Ex{f(e(i)\mid Z\setminus\{e(i)\})},\qquad
 \Ex{X'_i}=(1-p)\,\Ex{f(e(i)\mid Z\setminus\{e(i)\})},
\]
where in both expressions $Z\setminus\{e(i)\}$ denotes the sample without the bit of $i$. The left
differences are nonnegative and telescope over distinct ticks, so their total is at most
$\Ex{f(S^B)}-\Ex{f(S^B_s)}\le\sum_{j\in\mathcal L}p_jm_j$ by
Lemma~\ref{lem:dma-hist}\ref{it:dma-hist-loss}. Hence
$\sum\Ex{X'_i}\le\frac{1-p}p\sum_{j\in\mathcal L}p_jm_j=O_p(\epsilon D)$ by
Lemma~\ref{lem:dma-errors}\ref{it:dma-er-lost}.
\end{proof}

\paragraph{The exchange inequality.}
For the block $B$ define, for sets $Y$ of identities,
\[
 g_B(Y)=\Ex{f(S^B\cup Y)-f(S^B)},\qquad h_B(Y)=\Ex{g_B(R_\kappa(Y))},
\]
where $R_\kappa$ is an independent thinning at rate $\kappa$, and write $g_B(Y'\mid Y)=g_B(Y\cup Y')-g_B(Y)$
and similarly for $h_B$. Both functions are monotone and submodular with value zero at $\varnothing$.
Adding the sparse entries of $X_B$ in order shows $h_B(X_B)=J_B$, also if some of them are lost later.

\begin{lemma}[Exchange inequality]\label{lem:dma-exchange}
On $\mathcal G$, let $B\in\mathcal P_s$ be a block whose sparse phase starts. Then the phase ends without
aborting, and for every matching $O\subseteq\Lambda_B$ whose identities are present at $s$ and whose dense
entries are not lost at $s$,
\begin{equation}\label{eq:dma-exchange}
 \kappa\,\Ex{g_B\bigl(O\bigm| R_\kappa(X_B)\bigr)}-\kappa\phi_B(O)
 \le(1+1/K)J_B-\kappa\phi_B(X_B)+O_p(D/H^3) .
\end{equation}
\end{lemma}

\begin{proof}
Write $T=T_B$, $V=V_B$, $\gamma=\gamma_B$, and $M$ for the level of $B$. For a tick $u$ let $g_u$ and
$h_u$ be defined as $g_B$ and $h_B$ with $S^B_u$ in place of $S^B$, and let $g_*$ and $h_*$ use $S^B_s$.
Since $S^B\supseteq S^B_u\supseteq S^B_s$ for $u\le s$, submodularity gives, for all sets $Y,Y'$,
\begin{equation}\label{eq:dma-three}
 h_B(Y'\mid Y)\le h_u(Y'\mid Y)\le h_*(Y'\mid Y),
\end{equation}
where the thinnings of shared identities are coupled. Note that $h_u$ is the function used by the
search. A candidate $e$ satisfies $\phi_B(e)\le T$ and, by Lemma~\ref{lem:dma-tails},
$h_B(\{e\})\le h_u(\{e\})\le\kappa\Ex{X'_e}\le\kappa(T+\xi_e)$ while $e$ is live.

\emph{Bias of a test.} Consider a test of $(A',C)$ at tick $u$ against the current matching $X$, and let
$\Delta_u$ be the true change of the objective. Every unsigned marginal in a trial is the marginal of a
live identity $c$ on a superset of $S^B_u$, hence at most $X'_c$ by Lemma~\ref{lem:dma-tails}, and clipping
it at $V$ changes its mean by at most $\Ex{(X'_c-V)_+}\le\xi_c$. Additions are reduced by clipping and
removals are reduced as well, so the clipped mean $\Delta^{\rm c}$ satisfies
$\Delta^{\rm c}-\sum_{a\in A'}\xi_a\le\Delta_u\le\Delta^{\rm c}+\sum_{c\in C}\xi_c$. On (G1), a made exchange
therefore has $\Delta_u>3\gamma/4-\sum_{A'\cup C}\xi$, and a rejected legal exchange has
$\Delta_u\le2\gamma+\sum_{A'\cup C}\xi$.

\emph{The phase ends.} Consider the objective $h_u(X)-\kappa\phi_B(X)$ along the phase. It is zero at the
start. A made exchange increases it by $\Delta_u$. When an identity outside $X$ is deleted, $S^B_u$
shrinks, which can only increase $h_u(X)$. A forced removal of $e$ at tick $u_e$ decreases the objective by
at most $\kappa\Ex{f(e\mid S^B_{u_e-1})}\le\kappa\Ex{X'_e}$, and these decreases total $O_p(\epsilon D)$ by
Lemma~\ref{lem:dma-tails}\ref{it:dma-t-sum}. The objective is at most $\sum_{e\in X}h_u(\{e\})\le\kappa
\sum_{e\in\Lambda_B}(w_e+\xi_e)\le2D/p+o_H(1)D$. Within a sweep, made exchanges are vertex disjoint, so
every identity occurs in at most one of them. Hence the made exchanges of a sweep increase the objective by
more than $-\sum_{\Lambda_B}\xi$, and by more than
$(M/H^{2c})(3\gamma/4)-\sum_{\Lambda_B}\xi=3D/(4H^{2c+3})-O_p(H^{-15c}D)\ge D/(2H^{2c+3})$ if the sweep is not
quiet. Every sweep before the last is not quiet, so fewer than $5H^{2c+3}/p<H^{4c}$ sweeps take place, and
the phase ends without aborting.

\emph{The final sweep.} Let $X_\cap$ and $X_\cup$ be the intersection and the union of all matchings held
during the final sweep, including the states before and after forced removals, so that
$X_\cap\subseteq X_B\subseteq X_\cup$. Let $Z$ be the set of vertices frozen at some time during this sweep.
The sweep makes at most $M/H^{2c}$ exchanges, each touching at most $2(4K+1)$ vertices, and at most
$3M/Q$ forced removals by Lemma~\ref{lem:dma-schedule}\ref{it:dma-sch-few} (none if $P_M=1$), so
$|Z|\le(8K+2)M/H^{2c}+6M/Q$. Every identity of $X_\cup\setminus X_\cap$ was added or removed during the
sweep, so it touches $Z$, and there are at most $(4K+1)M/H^{2c}+3M/Q$ of them. No identity of $X_\cap$
touches $Z$: a made exchange touching a vertex removes the edge of $X$ at that vertex or conflicts with
it, and a forced removal removes it. Since $T\le\Gamma D/M$ and $\Gamma<2H^{c-1}$,
\begin{equation}\label{eq:dma-frozen}
 \sum_{e\in X_\cup\setminus X_\cap}\bigl(h_B(\{e\})+\kappa\phi_B(e)\bigr)
 +|Z|\,T\le O_K\bigl(\Gamma D(H^{-2c}+Q^{-1})\bigr)+\sum_{\Lambda_B}\xi=O_p(D/H^3).
\end{equation}

\emph{Restricting the comparator.} Let $O$ be as in the statement. Remove from $O$ the identities with
$\phi_B(e)>T$, and then those touching $Z$; call the rest $O'$. For a removed identity $e$,
$\kappa\Ex{g_B(e\mid\cdot)}\le h_B(\{e\})\le\kappa\Ex{X'_e}\le\kappa(w_e+\xi_e)$. If $\phi_B(e)>T\ge w_e$,
its net contribution $\kappa\Ex{g_B(e\mid\cdot)}-\kappa\phi_B(e)$ is at most $\kappa\xi_e$; otherwise it
touches $Z$, and its contribution is at most $\kappa(T+\xi_e)$, with at most $|Z|$ such identities.
Submodularity splits $g_B(O\mid R)$ into $g_B(O'\mid R)$ plus the marginals of the removed identities, so
by~\eqref{eq:dma-frozen} it suffices to prove~\eqref{eq:dma-exchange} for $O'$. Every identity of $O'$ is a
candidate that is live throughout the phase.

\emph{Rejected exchanges.} Let $A'\subseteq X_\cap$ and $C\subseteq O'\setminus X_\cap$ be such that
$A'\cup C$ is connected, $|A'\cup C|\le4K+1$, and $(X_\cap\setminus A')\cup C$ is a matching. We claim
\begin{equation}\label{eq:dma-reject}
 h_B(C\mid X_\cup)-\kappa\phi_B(C)\le h_*(X_\cap)-h_*(X_\cap\setminus A')-\kappa\phi_B(A')
 +2\gamma+\sum_{e\in A'\cup C}\xi_e .
\end{equation}
The exchange is in $\mathcal E_B$. Its vertices avoid $Z$, so during the final sweep the matching never
changes at these vertices, and at every such vertex it agrees with $X_\cap$. Hence, when the sweep visits
the exchange at some tick $u$, it is legal for the current matching $X$ and not frozen, and it is rejected,
since a made exchange would freeze its vertices. Therefore $\Delta_u\le2\gamma+\sum_{A'\cup C}\xi$. Write
$\Delta_u+\kappa(\phi_B(C)-\phi_B(A'))=h_u(C\mid X\setminus A')-h_u(A'\mid X\setminus A')$. Since
$X\setminus A'\subseteq X_\cup$, \eqref{eq:dma-three} and submodularity give $h_u(C\mid X\setminus
A')\ge h_B(C\mid X_\cup)$; note that $C$ is disjoint from $X_\cup$, because $X_\cup\setminus X_\cap$ touches
$Z$. Since $X_\cap\setminus A'\subseteq X\setminus A'$, they give $h_u(A'\mid X\setminus A')\le h_*(A'\mid
X_\cap\setminus A')$. This proves~\eqref{eq:dma-reject}.

\emph{Decomposition of the comparator.} The symmetric difference of $X_\cap$ and $O'$ consists of
alternating paths and cycles. Put the common identities $X_\cap\cap O'$ aside. On each path, number the
comparator edges consecutively and cut the sequence into groups of $2K$ consecutive edges at the positions
congruent to a uniform random offset modulo $2K$. On a cycle with $m$ comparator edges, use
$\lceil m/(2K)\rceil$ groups of consecutive edges of size at most $2K$, with a uniform random rotation. For
each group $C$, let $A'$ be the set of edges of $X_\cap$ adjacent to $C$. Then $A'\cup C$ is connected,
has at most $4K+1$ edges, and $(X_\cap\setminus A')\cup C$ is a matching. Every edge of $X_\cap$ adjacent to
a comparator edge lies in at least one such $A'$, and in two only if a group boundary falls between its two
neighbours. On a path this has probability $1/(2K)$. On a cycle with $m>2K$ comparator edges it has
probability $\lceil m/(2K)\rceil/m\le1/K$, and on a shorter cycle there is a single group. For each edge of
$X_\cap$ not adjacent to $O'$ and not common, use the single deletion $A'=\{a\}$, $C=\varnothing$. For a common
edge $e\in X_\cap\cap O'$, let $\nu'_e$ be a fresh bit of mean $\kappa$. Since $e\in X_\cup$,
\begin{align*}
 \Ex{\nu'_e\,f\bigl(e\bigm| S^B\cup R_\kappa(X_\cup)\bigr)}
 &=\kappa(1-\kappa)\Ex{f\bigl(e\bigm|S^B\cup R_\kappa(X_\cup\setminus e)\bigr)}\\
 &\le\kappa\,\Ex{f\bigl(e\bigm|S^B_s\cup R_\kappa(X_\cap\setminus e)\bigr)}
 =h_*(X_\cap)-h_*(X_\cap\setminus e),
\end{align*}
and its price appears with the same sign on both sides.

\emph{Summation.} Add~\eqref{eq:dma-reject} over the groups and the single deletions, add the inequalities
for common edges, and take expectations over the random offsets. On the left, let $R'$ be a fresh
thinning of $O'$ at rate $\kappa$. Since every group is disjoint from $X_\cup$, $h_B(C\mid
X_\cup)=\Ex{g_B(R'(C)\mid R_\kappa(X_\cup))}$, and submodularity shows that the left sides add up to at
least
\[
 \Ex{g_B\bigl(R'(O')\bigm|R_\kappa(X_\cup)\bigr)}-\kappa\phi_B(O')
 \ge\kappa\,\Ex{g_B\bigl(O'\bigm|R_\kappa(X_\cup)\bigr)}-\kappa\phi_B(O'),
\]
where the inequality adds the identities of $O'$ one at a time, each with probability $\kappa$, to a set
containing the previous ones. On the right, fix an order of $X_\cap$. For every removed set,
$h_*(X_\cap)-h_*(X_\cap\setminus A')\le\sum_{a\in A'}h_*(a\mid\{a'\in X_\cap:a'<a\})$, by adding the edges of
$A'$ in order to $X_\cap\setminus A'$. Every edge of $X_\cap$ is removed at least once and in expectation at
most $1+1/K$ times, so the removal losses add up to at most $(1+1/K)h_*(X_\cap)$ in expectation, and the
prices to at most $-\kappa\phi_B(X_\cap)$. There are at most $3M$ inequalities, and every identity occurs in
at most two, so the errors add up to at most $6M\gamma+2\sum_{\Lambda_B}\xi=O_p(D/H^3)$. Hence
\[
 \kappa\,\Ex{g_B\bigl(O'\bigm|R_\kappa(X_\cup)\bigr)}-\kappa\phi_B(O')
 \le(1+1/K)h_*(X_\cap)-\kappa\phi_B(X_\cap)+O_p(D/H^3).
\]
Finally, $g_B(O'\mid R_\kappa(X_B))\le g_B(O'\mid R_\kappa(X_\cup))+\sum_{e\in X_\cup\setminus X_B}g_B(\{e\})\1\{e\in
R_\kappa(X_\cup)\}$, whose expected extra term is at most $\sum_{X_\cup\setminus X_\cap}h_B(\{e\})$. Next,
$h_*(X_\cap)\le h_*(X_B)$ by monotonicity, and
\[
 h_*(X_B)-h_B(X_B)\le\Ex{f(S^B)}-\Ex{f(S^B_s)}\le\sum_{j\in\mathcal L}p_jm_j=O_p(\epsilon D)
\]
by monotonicity of $f$ and Lemma~\ref{lem:dma-hist}\ref{it:dma-hist-loss}. Also
$\kappa\phi_B(X_\cap)\ge\kappa\phi_B(X_B)-\kappa\phi_B(X_\cup\setminus X_\cap)$. With $h_B(X_B)=J_B$
and~\eqref{eq:dma-frozen}, this proves~\eqref{eq:dma-exchange}.
\end{proof}

\paragraph{Combining the blocks.}

\begin{lemma}\label{lem:dma-scale}
For every tick $s$ and every matching $O$ of members present at $s$ with $f(O)\le D$,
\[
 \Ex{f(M^{(D)}_s)}\ge\alpha f(O)-\bigl(3\cdot10^{-7}+o_H(1)\bigr)D .
\]
\end{lemma}

\begin{proof}
Condition on the randomness of the blocks of $\mathcal P_s$, and assume $\mathcal G$. By
Lemma~\ref{lem:dma-exchange} no search aborts, and by (G2) no block aborts, so the instance applies the
extraction procedure to $\mathcal H$ with the retained set $\mathcal R$. We check
\ref{it:dma-R1}--\ref{it:dma-R3}. Entries of $\mathcal R$ are not lost. Two retained entries of one block
belong to the matching $X_B$, and if they come from distinct blocks, the earlier one shares no endpoint with
the later one. Dense entries later than a sparse entry of $X_B$ belong to strictly later blocks, so they
share no endpoint with a retained entry. Recorded weights lie in $[D/N,D]$ by the dismissal rule and because every trial value is at most
$D$.

\emph{Dropped sparse entries.} We claim that $\sum\kappa m_i\le10^{-7}D+o_H(1)D$ over the sparse entries
$i\notin\mathcal R$. Lost entries contribute $O_p(\epsilon D)$ by
Lemma~\ref{lem:dma-errors}\ref{it:dma-er-lost}. Consider a non-terminal block $B$ of level $M$. The
identities with entries in strictly later blocks of $\mathcal P_s$ are bypassed by $B$, heavy in $B$, or
inserted after $u_B$, so there are at most $M/H^{2c}+\#\{w_i>T_B\}+3M/Q$ of them. Each touches at most two
identities of $X_B$. A sparse entry of $X_B$ has $\kappa m_i$ at most the mean marginal of its dense entry,
which is at most $T_B+(m-w)_+$. Using $T_B\le\Gamma D/M$ and~\eqref{eq:dma-gap}, the dropped entries of $B$
contribute at most
\[
 2\Gamma D(H^{-2c}+3Q^{-1})+2\rho\sum_{\text{light in }B}w_i+2D/H^3 ,
\]
plus their share of $E_{\rm ex}$. The light lists of different blocks are disjoint, and all recorded weights
add up to at most $2D/p$. Summing over at most $H$ blocks gives at most $4\rho D/p+o_H(1)D\le10^{-7}D+o_H(1)D$.

\emph{Lower bound.} The flagged vertices are the endpoints of retained identities. A retained identity of
$X_B$ has no later dense entry at its endpoints, and prices change only by admissions, so the final prices
of its endpoints sum to $\phi_B(e)$. Hence
$\sum_{v\text{ unflagged}}\phi_v\ge\Phi-\sum_B\phi_B(X_B)$. The sparse part of $J$ is $\sum_BJ_B$, so
$J\le G+pE_{\rm ex}+\sum_BJ_B$. Lemma~\ref{lem:dma-extract}, the claim, $G<2D$, and
Lemma~\ref{lem:dma-errors} give
\begin{equation}\label{eq:dma-lower}
 \Ex{f(M^{(D)}_s)\mid\mathcal P_s}\ge\alpha G+\alpha\Phi-\alpha\sum_B\phi_B(X_B)
 +(1-10^{-7})\sum_BJ_B-3\cdot10^{-7}D-o_H(1)D .
\end{equation}

\emph{Case of a global stop.} Then $G\ge D$. For every block whose sparse phase ended,
Lemma~\ref{lem:dma-exchange} with $O=\varnothing$ gives $\kappa\phi_B(X_B)\le(1+1/K)J_B+O_p(D/H^3)$. By
Lemma~\ref{lem:dma-numbers}\ref{it:dma-num-kappa}, $1-10^{-7}-\alpha(1+1/K)/\kappa>\alpha>0$, so the right
side of~\eqref{eq:dma-lower} is at least $\alpha D-3\cdot10^{-7}D-o_H(1)D\ge\alpha f(O)-3\cdot10^{-7}D-o_H(1)D$.

\emph{Case without a global stop.} By monotonicity and Lemma~\ref{lem:dma-hist}\ref{it:dma-hist-J},
$f(O)\le\Ex{f(S\cup O)}=J+\Ex{f(O\mid S)}$. Split $O$ by Lemma~\ref{lem:dma-account} into the dismissed
identities $O_{\rm dis}$, the identities $O_{\rm lost}$ with a lost dense entry, and for each block $B$ the
identities $O_B\subseteq\Lambda_B$ with dense entries that are not lost. Order $O$ with $O_{\rm dis}$ first, then
$O_{\rm lost}$, then the sets $O_B$ in the order of the blocks, and write $O_{<e}$ for the identities before $e$.
Then $f(O\mid S)=\sum_{e\in O}f(e\mid S\cup O_{<e})$.

Let $e\in O_{\rm dis}$ be dismissed at tick $u$ with estimate $w_e$, and let $X_e$ be its marginal on the full
sample of the history at $u$, which is contained in $S$. Put $v_e=f(e\mid O_{<e})$. Then $f(e\mid S\cup
O_{<e})\le\min(X_e,v_e)$, and Lemma~\ref{lem:dma-capped} gives $\Ex{\min(X_e,v_e)}\le w_e+2\epsilon^2v_e$.
Dismissal means $w_e<D/N$ or $w_e\le\phi(e)$ at tick $u$, which is at most the final price sum. Since
$\sum_ev_e\le f(O)\le D$, the identities of $O_{\rm dis}$ contribute at most their final price sums plus
$nD/N+2\epsilon^2D$. For $e\in O_{\rm lost}$ with dense entry $i$, $\Ex{f(e\mid S\cup O_{<e})}\le m_i\le
w_i+(m_i-w_i)_+$, so these contribute at most $W_{\rm lost}+E_{\rm ex}$. For a block $B$, the full sample of the
history of $B$ after its sparse phase is $S^B\cup R_\kappa(X_B)$ with an independent thinning, and it is
contained in $S$. Hence the contribution of $O_B$ is at most $\Ex{g_B(O_B\mid R_\kappa(X_B))}$, and
Lemma~\ref{lem:dma-exchange} bounds it by
\[
 \phi_B(O_B)+\bigl((1+1/K)J_B-\kappa\phi_B(X_B)\bigr)/\kappa+O_p(D/H^3) .
\]
Prices only increase, and $O$ is a matching, so the price terms add up to at most $\Phi$. With
$J\le G+pE_{\rm ex}+\sum_BJ_B$, $n/N=o_H(1)$, and Lemma~\ref{lem:dma-errors},
\[
 f(O)\le G+\Phi+\sum_B\Bigl(J_B+\frac{1+1/K}\kappa J_B-\phi_B(X_B)\Bigr)+o_H(1)D .
\]
Multiplying by $\alpha$ and comparing with~\eqref{eq:dma-lower},
\begin{align*}
 \Ex{f(M^{(D)}_s)\mid\mathcal P_s}-\alpha f(O)
 &\ge\Bigl(1-10^{-7}-\alpha-\frac{\alpha(1+1/K)}\kappa\Bigr)\sum_BJ_B-3\cdot10^{-7}D-o_H(1)D\\
 &\ge-3\cdot10^{-7}D-o_H(1)D ,
\end{align*}
where the coefficient is nonnegative by Lemma~\ref{lem:dma-numbers}\ref{it:dma-num-kappa}.

\emph{Removing the conditioning.} Outside $\mathcal G$ the output has nonnegative value, and
$\alpha f(O)\le D$. Lemma~\ref{lem:dma-good} completes the proof.
\end{proof}

\subsection{Proof of Theorem~\ref{thm:dma-main}}\label{sec:dma-final}

\paragraph{The algorithm.}
If $n$ is at most a threshold $n_0$ depending only on the fixed constants, the algorithm queries $f$ on
every matching of $E_t$ after every update and stores a best one. This uses a constant number of
queries. Otherwise it runs the instances of all scales. At an insertion of $e$, one query of $f(\{e\})$
determines the scales of which $e$ is a member; at a deletion, the stored value is used. Edges with
$f(\{e\})=0$ are members of no scale; they never matter, since all their marginals vanish. Each update is
an update of at most $\log_2N+1$ scales, whose instances advance by one tick, perform the work of that tick,
extract a matching $M^{(D)}$, and query its value. The other instances do nothing, and their stored
matchings and values remain valid, since none of their members changed. The algorithm stores, as an explicit
list of edges, a matching $M_t$ of largest stored value among the current matchings of all instances (the
empty matching if there are none). Selecting it requires comparisons of stored values only.

\paragraph{Queries and reporting.}
At each tick of an instance, each of the at most $\log_2N+1=O(H)$ levels performs at most
$\lceil Q\mathcal W_M/M\rceil=O_p(H^{204c}\log^{4K}n)$ estimates, and every estimate uses $H^{O(c)}$
queries. With the extraction query, an instance uses $H^{O(c+K)}$ queries per tick, and an update uses
$O(\log N)$ times this number plus one. Since $c$ and $K$ are constants and $H=O(\log n)$, this is
$\log^{O(1)}n$ in the worst case, for every input and every outcome of the random choices, and it does not
depend on the values of $f$. Reporting lists the stored matching in $O(n)$ time without queries. All queried
sets consist of present edges: estimates and tests query subsets of surviving samples together with present
identities, and extraction queries a matching of present edges.

\paragraph{Approximation.}
Fix a time $t$. If $\OPT_t=0$ there is nothing to prove. Otherwise let $D$ be the least power of two
with $D\ge\OPT_t$. Every present edge has $f(\{e\})\le\OPT_t\le D$, and an optimal matching $O^\star$
contains at most $n/2$ edges with singleton values below $D/N$. Let $O$ be the set of its members of scale
$D$. By submodularity, $f(O)\ge\OPT_t-nD/(2N)$, and $f(O)\le D$. A member of largest singleton value has
value at least $\OPT_t/n\ge D/N$, so the instance of scale $D$ exists; let $s$ be its tick corresponding to
time $t$. Its stored matching was extracted at tick $s$, so Lemma~\ref{lem:dma-scale} and $D<2\OPT_t$ give
\[
 \Ex{f(M_t)}\ge\Ex{f(M^{(D)}_s)}\ge\alpha\OPT_t-\alpha nD/N-(3\cdot10^{-7}+o_H(1))D
 \ge\bigl(\alpha-6\cdot10^{-7}-o_H(1)\bigr)\OPT_t .
\]
For $n$ above the threshold, this is at least $0.251402\,\OPT_t\ge\OPT_t/3.978$.

The input of each instance, and hence the path $\mathcal P_s$, is determined by the input sequence and
the singleton values, which the oblivious adversary fixes in advance. This is what makes the expectation
over the random choices of the blocks in Lemma~\ref{lem:dma-scale} meaningful at a fixed time.

\paragraph{High probability.}
Since $f(M_t)\le\OPT_t$ always, the bound $\Ex{f(M_t)}\ge0.251402\,\OPT_t$ implies
$\Prb[f(M_t)\ge\OPT_t/3.978]\ge(0.251402-1/3.978)/(1-1/3.978)\ge10^{-5}$. The variant runs
$k=\lceil10^5a\ln n\rceil$ independent copies of the algorithm and stores the matching of largest stored
value among them. At a fixed time the copies succeed independently, so all fail with probability at most
$(1-10^{-5})^k\le n^{-a}$. The expectation bound also holds for the variant, since its matching is at least
as valuable as that of the first copy. Its query bound is $k$ times the previous one, which is
$O_a(\log^{O(1)}n)$. This completes the proof of Theorem~\ref{thm:dma-main}, and with it of
Theorem~\ref{thm:dyn-mono}. \qed

\subsection{Proof of the rounding lemma}\label{sec:dma-scan-proof}

This subsection proves Lemma~\ref{lem:dma-scan}. Fix $G'$, $\bar s$, the grouped order, and $z$. Write $R$
for $R_\eta=\eta^{-2}$. All edges below have $z_e>0$; we identify an edge with its position in the order.
The scan uses independent attempt bits $\varsigma_e$ with $\Prb[\varsigma_e=1]=\pi_e$. By
$z\le\bar s$ and the choice of the groups,
\begin{equation}\label{eq:dma-pi-bounds}
 \pi_e\le Rz_e\le RC_0p\le\tfrac12,\qquad \sum_{e\ni v}\pi_e\le R,\qquad
 \sum_{e\ni v,\,e\in g}\pi_e\le\tfrac18\quad\text{for every group $g$}.
\end{equation}
A \emph{sub-scan} is the scan restricted to a subset of the edges with the same attempt probabilities; it
satisfies~\eqref{eq:dma-pi-bounds} as well. For a sub-scan and a vertex $v$, write $\sigma_v$ for the
position of the edge that matches $v$, and $\sigma_v=\infty$ if $v$ stays unmatched.

\paragraph{Chains.}
An \emph{increasing chain} from an edge $e_0$ is a sequence $e_0<e_1<\dots<e_l$ of edges, $l\ge0$, in
which consecutive edges share a vertex. Its \emph{weight} is $\prod_{k=1}^l\pi_{e_k}$, which excludes the
first edge. \emph{Decreasing chains} are defined in the same way with $e_0>e_1>\dots>e_l$.

\begin{lemma}\label{lem:dma-chains}
The total weight of the increasing chains from any edge, and of the decreasing chains from any edge, is at
most a constant $C_1$ depending only on $\eta$ and $C_0$.
\end{lemma}

\begin{proof}
Let $W(e)$ be the total weight of the increasing chains from $e$, and write $e'\sim e$ if two edges
share a vertex. Then $W(e)=1+\sum_{e'>e,\,e'\sim e}\pi_{e'}W(e')$. By
\eqref{eq:dma-pi-bounds}, for every group $g$ the edges $e'\in g$ adjacent to $e$ have total attempt
probability at most $1/4$. Put $c_g=\frac43(1+\frac14\sum_{g'>g}c_{g'})$, going backwards over the
$\Gamma_0$ groups. By induction backwards along the order, $W(e)\le c_g$ for $e$ in group $g$: the terms
with $e'\in g$ contribute at most $\frac14c_g$, and the others at most $\frac14\sum_{g'>g}c_{g'}$, so
$W(e)\le1+\frac14c_g+\frac14\sum_{g'>g}c_{g'}=c_g$. Hence $C_1=\max_gc_g$ works. Decreasing chains are
handled in the same way.
\end{proof}

\begin{lemma}\label{lem:dma-var}
Let $\Lambda$ be a real function of the vector $(\sigma_v)_v$ of a sub-scan, and suppose that changing
the single coordinate $\sigma_v$, with all others fixed, changes $\Lambda$ by at most $c_v\ge0$, for all
vectors, whether or not they arise from the scan. Then
$\operatorname{Var}\Lambda\le2RC_1^2\sum_vc_v^2$.
\end{lemma}

\begin{proof}
Reveal the attempt bits in order, and let $D_e$ be the martingale difference at edge $e$. With
$\Delta_e$ the difference of the conditional means of $\Lambda$ given the past and $\varsigma_e=1$ or
$\varsigma_e=0$, we have $\Ex{D_e^2}\le\pi_e\Ex{\Delta_e^2}$. Compare the two runs that share all bits
except $\varsigma_e$. An edge whose selection differs in the two runs is attempted, and an endpoint of it was
unmatched at its turn in one run only, so an earlier edge at that endpoint has a different selection.
Hence every edge with a different selection is the last edge of an increasing chain from $e$ whose edges
after $e$ are all attempted. A vertex whose coordinate differs is an endpoint of such an edge. Changing the
coordinates one at a time, $\Lambda$ changes by at most the sum of $c_x+c_y$ over these last edges $xy$. By
independence of the later bits,
$|\Delta_e|\le\sum_Pa_Pc(P)$ over the increasing chains $P$ from $e$, where $a_P$ is the weight and $c(P)$
is the sum of $c$ over the endpoints of the last edge. By Cauchy--Schwarz and Lemma~\ref{lem:dma-chains},
$\Delta_e^2\le C_1\sum_Pa_Pc(P)^2$. Now $\pi_ea_P$ is the product of $\pi$ over all edges of $P$, which
equals $\pi_{e'}$ times the weight of the reversed chain, a decreasing chain from the last edge $e'$.
Grouping the chains by their last edge and applying Lemma~\ref{lem:dma-chains} again,
\[
 \operatorname{Var}\Lambda=\sum_e\Ex{D_e^2}\le C_1^2\sum_{e'=xy}\pi_{e'}(c_x+c_y)^2
 \le2C_1^2\sum_{e'=xy}\pi_{e'}(c_x^2+c_y^2)\le2RC_1^2\sum_vc_v^2 .\qedhere
\]
\end{proof}

\paragraph{Removing vertices.}
For a sub-scan $N$ and a vertex $v$, let $N_{-v}$ denote the sub-scan without the edges at $v$, and
$N\setminus v$ the matching $N$ with its edge at $v$ removed. Similarly for two vertices.

\begin{lemma}\label{lem:dma-onevertex}
There is a constant $C_2$ depending only on $\eta$ and $C_0$ such that for every sub-scan $N$ and vertex
$v$, the laws of $N\setminus v$ and of $N_{-v}$ are within total variation distance $C_2\sqrt p$, and so are
the conditional law of $N$ given that $v$ is unmatched and the law of $N_{-v}$.
\end{lemma}

\begin{proof}
Let $\sigma$ be the coordinate vector of $N_{-v}$. The probability of an outcome of a scan is the product of
$\pi_e$ over the selected edges and of $1-\pi_e$ over the unselected edges whose endpoints are both unmatched
at their turn. Comparing these products shows that, relative to the law of $N_{-v}$, the law of $N\setminus v$
has density
\[
 \Lambda(\sigma)=W(\sigma)+\sum_{i=vw}\pi_iW_{<i}(\sigma)\1\{\sigma_w=\infty\}
 \prod_{l=wu,\,l>i}(1-\pi_l)^{-\1\{\sigma_u>l\}},
\]
where
\[
 W_{<i}(\sigma)=\prod_{l=vu,\,l<i}(1-\pi_l)^{\1\{\sigma_u>l\}},
\]
and $W=W_{<\infty}$. Indeed, an outcome $N$ in which $v$ is unmatched equals $N\setminus v$, and its
probability carries the extra factors $1-\pi_l$ for the edges $l=vu$ whose other endpoint is unmatched at
their turn. An outcome $(N\setminus v)\cup\{i\}$ with $i=vw$ requires $w$ to be unmatched in $N_{-v}$, the
failures at $v$ before $i$, and the success of $i$; the failures at $w$ after $i$, which $N_{-v}$ requires,
are blocked in $N$.

By~\eqref{eq:dma-pi-bounds} and $-\log(1-x)\le2x$ for $x\le\frac12$, each product above lies in
$[e^{-2R},e^{2R}]$. Changing $\sigma_u$ alone changes $W$ and every $W_{<i}$ by at most $\pi_{vu}$, changes the
indicator only in the term $i=vu$, and changes the last product in the term $i=vw$ by at most
$2e^{2R}\pi_{wu}$. Hence the hypothesis of Lemma~\ref{lem:dma-var} holds for $\Lambda$ and for $W$ with
\[
 c_u=e^{2R}(R+3)\Bigl(\pi_{vu}+\sum_w\pi_{vw}\pi_{wu}\Bigr),
\]
with absent edges contributing zero. Then $\max_uc_u\le e^{2R}(R+3)(1+R)RC_0p$ and
$\sum_uc_u\le e^{2R}(R+3)(R+R^2)$, so $\sum_uc_u^2=O(p)$ and both variances are $O(p)$. Since
$\Ex{\Lambda}=1$, the total variation distance is $\frac12\Ex{|\Lambda-1|}\le\frac12\sqrt{\operatorname{Var}\Lambda}$.
The conditional law given that $v$ is unmatched has density $W/\Ex W$, and $\Ex W\ge e^{-2R}$, so its distance
is at most $\frac12e^{2R}\sqrt{\operatorname{Var}W}$.
\end{proof}

\begin{lemma}\label{lem:dma-twovertex}
For every sub-scan $N$ and distinct vertices $v,w$, the law of $N$ without its edges at $v$ and $w$, and the
conditional law of $N$ given that both $v$ and $w$ are unmatched, are within total variation distance
$C_3\sqrt p$ of the law of $N_{-vw}$, where $C_3$ depends only on $\eta$ and $C_0$. Moreover
$|\Prb[v,w\text{ unmatched}]-\Prb[v\text{ unmatched}]\Prb[w\text{ unmatched}]|\le C_3\sqrt p$.
\end{lemma}

\begin{proof}
For the first claim, apply Lemma~\ref{lem:dma-onevertex} to $v$ in $N$ and to $w$ in $N_{-v}$, and use that
removing the edges at $w$ does not increase total variation distance. For the second, the conditional law of
$N$ given that $v$ is unmatched is within $C_2\sqrt p$ of $N_{-v}$. Whether $w$ is unmatched is a function of
the matching, and conditioning two laws on an event of probability at least $\varrho$ under the first law
increases their distance by a factor of at most $2/\varrho$. Here $\varrho\ge e^{-4R}$, since all attempts at
$v$ and $w$ fail with at least this probability. Then apply the conditional part of
Lemma~\ref{lem:dma-onevertex} to $w$ in $N_{-v}$. For the third claim, the probability that $w$ is unmatched
given that $v$ is unmatched is within $C_2\sqrt p$ of the probability that $w$ is unmatched in $N_{-v}$, and
so is the probability that $w$ is unmatched in $N\setminus v$. The latter differs from the probability that
$w$ is unmatched in $N$ by at most $\pi_{vw}\le RC_0p$.
\end{proof}

\paragraph{Calibration.}
Let $m_e=\Prb[e\in N(z)]$ for the full scan. Before $e=vw$, the probability that $v$ is unmatched is exactly
$1-\sum_{l<e,\,l\ni v}m_l$, while the scan predicts $\psi_v(e)=1-\sum_{l<e,\,l\ni v}\tau z_l$. The attempt at
$e$ is independent of the earlier bits, so $m_e=\pi_e\Prb[v,w\text{ unmatched before }e]$. Put
$\mathrm{err}_e=|m_e-\tau z_e|/\pi_e=|\Prb[v,w\text{ unmatched before }e]-\psi_v(e)\psi_w(e)|$. The last claim of
Lemma~\ref{lem:dma-twovertex}, applied to the sub-scan of the edges before $e$, and the inequality
$|xy-x'y'|\le|x-x'|+|y-y'|$ for numbers in $[0,1]$ give
\[
 \mathrm{err}_e\le C_3\sqrt p+\sum_{l<e,\,l\sim e}\pi_l\,\mathrm{err}_l ,
\]
because two distinct edges of a simple graph share at most one vertex. By induction along the order,
$\mathrm{err}_e\le C_3\sqrt p\,W^-(e)$, where $W^-(e)=1+\sum_{l<e,\,l\sim e}\pi_lW^-(l)$ is the total weight of
the decreasing chains from $e$. Lemma~\ref{lem:dma-chains} gives $\mathrm{err}_e\le C_1C_3\sqrt p$, so
\[
 |m_e-\tau z_e|\le C_1C_3\sqrt p\,\pi_e\le C_1C_3R\sqrt p\,z_e .
\]
For $p$ small this gives $(1-2\eta)z_e\le m_e\le z_e$, which is part~\ref{it:dma-scan-cal} of
Lemma~\ref{lem:dma-scan}.

\paragraph{Projection.}
Let $e=vw$ and let $N^{\circ}=N(z)_{-vw}$ be the sub-scan without the edges at $v$ and $w$, with the
\emph{original} attempt probabilities. By Lemma~\ref{lem:dma-twovertex}, the law of $N(z)$ without its edges at
$v$ and $w$ is within $C_3\sqrt p$ of the law of $N^\circ$. Now suppose $z_e>0$ and condition on $e\in N(z)$.
This event is the intersection of the event that $v$ and $w$ are unmatched by the edges before $e$ and the
independent event $\varsigma_e=1$. Given it, the selections before $e$ have the conditional law of the sub-scan
of the earlier edges given that $v,w$ are unmatched, which is within $C_3\sqrt p$ of the law of the earlier
part of $N^\circ$ by Lemma~\ref{lem:dma-twovertex}. After $e$, the vertices $v$ and $w$ are matched, so the
later selections of $N(z)$ away from $v,w$ are the same function of the earlier selections and the later bits
as in $N^\circ$. Applying the same random map does not increase total variation distance. Hence the
conditional law of $N(z)\setminus\{e\}$ is within $C_3\sqrt p$ of the law of $N^\circ$.

\paragraph{Recalibration.}
It remains to compare $N^\circ$ with the reference scan $N^{-vw}(z)$, which recomputes the predicted vacancies
without the edges at $v$ and $w$. For a remaining vertex $x$, let $b_x=z_{xv}+z_{xw}$, with absent edges
counted as zero. Then $\sum_xb_x\le2$ and $\max_xb_x\le2C_0p$. For a remaining edge $l=xy$, the recomputed
vacancies exceed the original ones by at most $\tau b_x$ and $\tau b_y$, and all vacancies are at least
$\eta$, so the new attempt probability $\pi'_l$ satisfies $|\pi'_l-\pi_l|\le\delta_l\pi_l$ with
$\delta_l=2(b_x+b_y)/\eta\le1$ for small $p$. For Bernoulli laws with these means, the squared Hellinger
distance $(\sqrt{\pi_l}-\sqrt{\pi'_l})^2+(\sqrt{1-\pi_l}-\sqrt{1-\pi'_l})^2$ is at most $2\delta_l^2\pi_l$, by
rationalizing the differences and using $\pi_l\le\frac12$. The attempt bits are independent, so the
Bhattacharyya coefficient of the two product laws is the product of the coefficients
$1-\frac12(\text{squared distance})$, and the total variation distance between the product laws is at most
the square root of the sum of the squared distances:
\[
 \sum_{l=xy}2\delta_l^2\pi_l\le\frac{16}{\eta^2}\sum_{l=xy}\pi_l(b_x^2+b_y^2)
 \le\frac{16R}{\eta^2}\sum_xb_x^2\le\frac{16R}{\eta^2}\cdot2C_0p\cdot2 .
\]
Both scans are the same function of their attempt bits, so their laws are within $O(\sqrt p)$. With the
previous paragraph this proves parts~\ref{it:dma-scan-proj} and~\ref{it:dma-scan-cond} of
Lemma~\ref{lem:dma-scan}, with $\varepsilon_\eta(p)=C_3\sqrt p+8\eta^{-1}\sqrt{2RC_0p}$. \qed

\subsection{Verification of the constants}\label{sec:dma-check}

The ancillary script \texttt{anc/dma\_constants.py} checks Lemma~\ref{lem:dma-numbers} and the final
numerical steps in exact rational arithmetic. It computes $b$, $q$, the $256$ rates $\theta_h$ from the
truncated series $V$, and $\kappa$ exactly. It then asserts: the tail bound $2y^{73}/(73(1-y^2))<10^{-16}$ at
$y=1-2b$, the largest value of $y$ on $[b,1-b]$; the bound $\frac\alpha\zeta(\log\frac{1-b}b)<0.999971$ using
the truncated series plus $10^{-16}$; $\alpha\Delta/b<3\cdot10^{-8}$; $0.004<\theta_1$, strict monotonicity of
the rates, and $\theta_{256}<0.999$; the margin $q\theta_h\ge\frac\alpha\zeta(V(b+hq)-V(b+(h-1)q))+2\cdot10^{-6}q$
for every $h$; $2\cdot10^{-16}\alpha/(\zeta q)<10^{-12}$; $\kappa>0.335994$; and
$\alpha(1+1/K)<0.335994\,(1-\alpha-10^{-7})$. It also checks $\beta(L)=1-b$,
$\alpha-6\cdot10^{-7}\ge0.251402\ge1/3.978$, and $(0.251402-1/3.978)/(1-1/3.978)\ge10^{-5}$. The script has
about $100$ lines, runs in well under a second with \texttt{python3 -I anc/dma\_constants.py}, and passes. For
information, it reports $\theta_1=0.00421$, $\theta_{256}=0.998915$, and $\kappa=0.3359941\ldots$.

\section{A dynamic algorithm for nonnegative objectives}\label{sec:dn-alg}

This section proves Theorem~\ref{thm:dyn-nonmono}. We first fix the model. A
vertex set $V$ with $|V|=n\ge1$ is fixed, and $E$ denotes the set of all
unordered pairs of distinct vertices; we call the members of $E$
\emph{identities}. The objective $f:2^E\to\mathbb R_{\ge0}$ is submodular,
\[
 f(X)+f(Y)\ge f(X\cup Y)+f(X\cap Y)\qquad(X,Y\subseteq E).
\]
It need not be monotone, and $f(\varnothing)$ may be positive. The graph
starts empty. Update $t\ge1$ inserts one identity that is not present or
deletes one that is present; an identity may be inserted again after a
deletion. Let $E_t$ be the set of present identities (the current edges) after
update $t$, and let $\OPT_t$ be the largest value $f(M)$ of a matching
$M\subseteq E_t$. As in Section~\ref{sec:introduction}, the adversary is
\emph{oblivious}: it fixes $f$ and the entire update sequence before the
algorithm draws any random bits. After update $t$ the algorithm may query the
exact value $f(X)$ of any set $X\subseteq E_t$, including sets that are not
matchings, and it must hold a matching $M_t\subseteq E_t$. We count value
queries only. Other computation is unrestricted and uses exact real
arithmetic and exact comparisons of oracle values.

\begin{theorem}\label{dna-thm}
There is a randomized fully dynamic algorithm in the above model with the
following properties. At every fixed time $t$,
\[
 \Ex{f(M_t)}\ge 0.1881\,\OPT_t\ge \OPT_t/5.317 .
\]
On every execution and for every $T\ge1$, the first $T$ updates cost
$O(T\log^{O(1)}(n+2))$ value queries in total, with constants independent of
$f$ and of its range of values. The matching $M_t$ is stored explicitly and
can be reported in $O(n)$ time without queries. Moreover, for every fixed
integer $j\ge1$ there is a variant with $O_j(T\log^{O(1)}(n+2))$ queries for
the first $T$ updates that also satisfies
$\Prb[f(M_t)\ge0.1881\,\OPT_t]\ge1-(n+2)^{-j}$ at every fixed time $t$.
\end{theorem}

The statement is for each fixed time: the guarantee holds for every $t$
chosen independently of the algorithm's coins, and it says nothing about a
time selected by looking at the algorithm's behavior. The query bound is
deterministic. The hidden exponent of the logarithm and the constant in the
query bound are very large.

\paragraph{Roadmap.}
Section~\ref{dna-sec-overview} explains the main ideas.
Section~\ref{dna-sec-prelim} collects facts about submodular functions and
product samples, fixes the numerical constants, and describes the estimator
used for all statistical queries. Section~\ref{dna-sec-alg} specifies the
algorithm for a single scale of values: the history of sampled entries, the
vertex prices, the hierarchy of blocks that spreads the work over updates, the
capped local search over a population of matchings, and the extraction of the
output matching. Section~\ref{dna-sec-scales} combines the scales, bounds the
number of queries, and gives the high-probability variant.
Sections~\ref{dna-sec-path}--\ref{dna-sec-extraction} analyze one scale at
one fixed time: the probability of a good execution, the accuracy of the
estimates, the exchange inequality for the search, an upper bound on the
value of an optimal matching added to the history, the linear packing behind
the prices, a projection lemma for a greedy rounding scan, and the lower bound
on the extracted value. Section~\ref{dna-sec-final} averages over the
population draws and completes the proof. Section~\ref{dna-sec-check}
describes the exact verification of the numerical constants.

\subsection{Overview}\label{dna-sec-overview}

We describe one \emph{scale} $D$, which handles the edges whose singleton
marginal $f(e\mid\varnothing)$ lies in $[D/N,D]$ for a power of two
$N\approx n^4$; the scale with $4\OPT_t\le D<8\OPT_t$ is the one analyzed.

\paragraph{Histories and prices.}
The algorithm maintains a \emph{history}: an ordered list of entries, each an
identity together with a sampling probability. A \emph{dense} entry has
probability $p$, a small constant, and a \emph{sparse} entry has probability
$\sigma\approx0.336$. The history defines a product distribution on sets of
identities, and every marginal value the algorithm needs is an expectation
over fresh samples from it, in the spirit of the sampled histories of
earlier streaming algorithms for submodular matching. An arriving edge whose
estimated positive marginal $w$ on the history exceeds the sum of its
endpoint prices becomes a dense entry with weight $w$, and its endpoint prices
grow. The prices follow the primal-dual approach of Levin and
Wajc~\cite{LW}, but each vertex carries a nonincreasing step profile whose
integral is the price. Profiles are raised at a rate $b+\zeta\alpha$
depending on the current level $\alpha$, and a linear packing argument
(Lemma~\ref{dna-lem-packing}) turns the dense weights and prices into a
fractional matching of weight $a(G+\Phi-P_\ast)$, where $G$ is $p$ times the
total dense weight, $\Phi$ is the sum of all final prices, and $P_\ast$ is the
price at the vertices reserved for sparse edges. The coefficient is
$a=0.251405$.

\paragraph{Sparse matchings and the population.}
After the dense entries of a block of the hierarchy are recorded, a local
search chooses a sparse matching among the new dense edges. Its objective is
$h(X)-\sigma P(X)$, where $h(X)$ is the expected signed gain from adding a
$\sigma$-sample of $X$ to the history and $P(X)$ is the price of $X$. The
nonnegative (rather than monotone) objective causes two difficulties. First,
each identity that enters a sample may destroy value of the optimum: if every
identity is sampled with probability at most $d$, then only a $(1-d)$
fraction of $f(O)$ survives in $\Ex{f(O\cup Z)}$
(Lemma~\ref{dna-lem-sampling}). A single sparse matching gives $d\approx0.336$.
Second, removing an edge from a matching can lose a large amount of value,
because signed marginals are not bounded by the recorded weights.

To lower the inclusion probability without weakening the exchange
inequality, each block searches jointly over a population of $m=10{,}000$
matchings in which an identity may occur in at most $k=7{,}486$ of them. A
move in one row may insert an edge that already has $k$ copies, provided it
simultaneously removes a copy from another row. When the search stops, a
uniformly random row is drawn and only that row enters the history. An
identity then enters the sparse part of the sample with probability at most
$\sigma(k+1)/m<0.2516$. The exchange inequality survives because every donor
of a capped edge $e$ of the optimum already contains $e$, and the comparison
with the optimum gains a factor $1-\sigma$ on such a common edge: its marginal
vanishes whenever its own sparse bit is present. The saving $\sigma$ pays for
the $(m-k)/k\le\sigma$ copies that the other rows borrow on average.

\paragraph{Adaptivity and averaging.}
The row is drawn at the time the block is built, so the later blocks of the
hierarchy are built on the chosen row. Their decisions depend on the draw,
which rules out averaging the final history over rows with later decisions
fixed. Instead the comparison for each block is expressed through a
discrepancy $\Delta_{B,j}$ that is determined before the draw; its average over
rows is small by the exchange inequality, and the deviation of the drawn
discrepancy from that average has mean zero by successive conditioning
(Section~\ref{dna-sec-final}).

\paragraph{Extraction.}
The output is extracted from the history by drawing, for every retained sparse
edge, one interval of a fixed partition of $[0,1]$ shared by its endpoints,
and independent availability bits at the vertices. The sparse edge is output
exactly with probability $\sigma$, independently, while the available vertices
receive a fractional matching built from the linear packing, which is rounded
by a greedy scan whose output projects correctly away from any edge
(Section~\ref{dna-sec-scan}). Comparing with the history then gives
$\Ex{f(M)}\gtrsim a\,\Ex{f(O\cup Z)}\ge a(1-0.2516)f(O)>0.18815f(O)$.

\paragraph{Spreading the work.}
A hierarchy of blocks with capacities $N,N/2,\dots,1$, rebuilt on a fixed
schedule as in the hierarchy of Banihashem et al.~\cite{DynamicMSM}, spreads
the queries so that each update costs $\log^{O(1)}n$ queries in amortization.
Random subsampling of admissions keeps the weight of later deletions small,
and a threshold between light and heavy dense entries keeps each search on a
list that the next update cannot disturb much.

\subsection{Preliminaries}\label{dna-sec-prelim}

\subsubsection{Submodular facts and product samples}

We write $f(X\mid Y)=f(X\cup Y)-f(Y)$ and $f(e\mid Y)=f(\{e\}\mid Y)$, which is
zero for $e\in Y$; also $[x]_+=\max(x,0)$ and $[x]_-=\max(-x,0)$, so that
$x=[x]_+-[x]_-$. Put $f_0=f(\varnothing)\ge0$. Submodularity is equivalent to
$f(e\mid Y)\le f(e\mid Y')$ for $Y'\subseteq Y$ and $e\notin Y$. We use three
consequences repeatedly. For $Y'\subseteq Y$ and a set $X$ with $X\cap
Y\subseteq Y'$,
\begin{equation}\label{dna-eq-setmarg}
 f(X\mid Y)\le f(X\mid Y'),
\end{equation}
since $f(X\cup Y')+f(Y)\ge f(X\cup Y)+f((X\cup Y')\cap Y)$ and
$(X\cup Y')\cap Y=Y'$. For every identity $e$ and $Y'\subseteq Y$,
\begin{equation}\label{dna-eq-posmarg}
 [f(e\mid Y)]_+\le[f(e\mid Y')]_+,
\end{equation}
because the left side is zero when $e\in Y$; similarly $[f(e\mid
Y)]_-\ge[f(e\mid Y')]_-$ when $e\notin Y$. Finally, for disjoint sets $X,Y$,
submodularity and $f_0\ge0$ give $f(X\cup Y)\le f(X)+f(Y)$, and for every
matching $X$ and every order of its members,
\begin{equation}\label{dna-eq-posopt}
 \sum_{e\in X}[f(e\mid X_{<e})]_+\le \OPT,
\end{equation}
where $X_{<e}$ is the set of members before $e$ and $\OPT$ is the largest value
of a matching in the graph that contains $X$. Indeed, let $X^+$ consist of the
members with positive term. Then $\sum_{e\in X^+}f(e\mid X_{<e})\le
\sum_{e\in X^+}f(e\mid X^+_{<e})=f(X^+)-f_0\le\OPT$.

A vector $x\in[0,1]^E$ defines the random set $R(x)$ containing each identity
$e$ independently with probability $x_e$, and $\bar f(x)=\Ex{f(R(x))}$. For a
set $X$ and $\sigma\in[0,1]$, $R_\sigma(X)$ contains each member of $X$
independently with probability $\sigma$. All such samples are drawn
independently of each other unless a coupling is specified.

\begin{lemma}\label{dna-lem-sampling}
Let $g:2^E\to\mathbb R_{\ge0}$ be submodular and let $Z$ be a random subset of
$E$ with $\Prb[e\in Z]\le d$ for every $e$. Then $\Ex{g(Z)}\ge(1-d)g(\varnothing)$.
\end{lemma}

\begin{proof}
Order the identities as $e_1,e_2,\dots$ so that $\pi_i=\Prb[e_i\in Z]$ is
nonincreasing, and let $E_i=\{e_1,\dots,e_i\}$. Telescoping and submodularity
give $g(Z)\ge g(\varnothing)+\sum_i\1[e_i\in Z]\,g(e_i\mid E_{i-1})$. Taking
expectations and summing by parts,
\[
 \Ex{g(Z)}\ge g(\varnothing)+\sum_i\pi_i\bigl(g(E_i)-g(E_{i-1})\bigr)
 =(1-\pi_1)g(\varnothing)+\sum_i(\pi_i-\pi_{i+1})g(E_i)
 \ge(1-d)g(\varnothing),
\]
with $\pi_{|E|+1}=0$, since all coefficients and values are nonnegative.
\end{proof}

\begin{lemma}\label{dna-lem-product}
Let $x\le y$ be vectors in $[0,1]^E$ with $\max_e y_e\le d<1$.
\begin{enumerate}[label=(\alph*)]
\item\label{dna-it-sub} $\bar f(x)\le\bar f(y)/(1-d)$.
\item\label{dna-it-ray} For $0\le\beta\le1$, $\bar f(\beta x)\ge\beta\bar f(x)$. For every
set $W$, every finite set $C$, and $0\le\sigma\le1$,
$\Ex{f(R_\sigma(C)\mid W)}\ge\sigma f(C\mid W)$.
\item\label{dna-it-ordered} Let $Z=R(x)$ and let the identities in the support of $x$ be
listed in some order, with $Z_{<e}$ the members of $Z$ listed before $e$. Then
\[
 \sum_e x_e\Ex{[f(e\mid Z_{<e})]_-}\le\frac{d}{1-d}\,\bar f(x),
 \qquad
 \sum_e x_e\Ex{[f(e\mid Z_{<e})]_+}\le\frac{\bar f(x)}{1-d}.
\]
\end{enumerate}
\end{lemma}

\begin{proof}
\ref{dna-it-sub} Couple $R(y)=R(x)\cup\Delta$ with $\Delta$ an independent product sample
with probabilities $(y_e-x_e)/(1-x_e)\le y_e\le d$. For fixed $R(x)$, the
function $Y\mapsto f(R(x)\cup Y)$ is nonnegative and submodular, so
Lemma~\ref{dna-lem-sampling} gives $\Ex{f(R(x)\cup\Delta)\mid R(x)}\ge(1-d)f(R(x))$.

\ref{dna-it-ray} The function $\beta\mapsto\bar f(\beta x)$ is a polynomial whose second
derivative is $\sum_{e\ne e'}x_ex_{e'}\partial_e\partial_{e'}\bar f(\beta x)\le0$
by submodularity, since the multilinear extension has no pure second
derivatives. Hence it is concave, and $\bar f(\beta x)\ge(1-\beta)\bar
f(0)+\beta\bar f(x)\ge\beta\bar f(x)$. The second claim is the same argument
applied to the function $\beta\mapsto\Ex{f(R_\beta(C)\mid W)}$: it is concave by
the same computation for the submodular function $Y\mapsto f(Y\cup W)$, it
vanishes at $\beta=0$, and it equals $f(C\mid W)$ at $\beta=1$.

\ref{dna-it-ordered} For each $e$, the set $Z_{<e}$ is independent of the event $e\notin
Z$, which has probability $1-x_e\ge1-d$. On that event
$[f(e\mid Z_{<e})]_-\le[f(e\mid Z)]_-$ by~\eqref{dna-eq-posmarg}. Hence
\[
 \sum_ex_e\Ex{[f(e\mid Z_{<e})]_-}\le\frac{d}{1-d}\,\Ex{\sum_{e\notin Z}[f(e\mid Z)]_-}
 \le\frac d{1-d}\,\bar f(x),
\]
where the last step adds to $Z$ all identities of negative marginal, one at a
time, and uses $f\ge0$. The second bound follows from the first, since
$\sum_ex_e\Ex{f(e\mid Z_{<e})}=\bar f(x)-f_0$.
\end{proof}

We use the following convention for histories with repeated identities: a
list of entries, each an identity with a probability, defines a random set
consisting of the identities with at least one present entry, with
independent entries. Its law is that of $R(x)$ with
$x_e=1-\prod(1-\text{probabilities of the entries of }e)$, so
Lemma~\ref{dna-lem-product} applies to it, and part~\ref{dna-it-ordered}
applies to an ordered list of entries in which each identity appears once.

\subsubsection{Constants}\label{dna-sec-constants}

All decimals below are exact. Put
\[
 a=0.251405,\quad \zeta=0.34830,\quad b=\tfrac{1-a-\zeta}2=0.2001475,\quad
 \bar\alpha=1+\frac a\zeta,\quad \delta=\frac{\bar\alpha}{10^8},
\]
\[
 K=4000,\qquad m=10^4,\qquad k=7486 .
\]
Partition $[0,1]$ into the \emph{initial interval} $[0,b)$, the $256$
consecutive \emph{intermediate intervals} $Q_1,\dots,Q_{256}$ of length
$q=(1-2b)/256$ covering $[b,1-b)$, and the \emph{final interval} $[1-b,1]$.
The \emph{rates} of the initial and the final interval are $0$ and $1$, and
$Q_h=[x_h,x_h+q)$ has rate
\[
 \theta_h=10^{-6}\Bigl(3+\Bigl\lfloor\frac{10^6a}{\zeta q}\bigl(\mathcal
 W(x_h+q)-\mathcal W(x_h)\bigr)\Bigr\rfloor\Bigr),
 \qquad
 \mathcal W(x)=x\Bigl(2\sum_{i=0}^{35}\frac{y^{2i+1}}{2i+1}-1\Bigr),\ y=\frac{x-b}{x+b}.
\]
Since $2\sum_i y^{2i+1}/(2i+1)$ is the series of $\log(x/b)$, the function
$\mathcal W$ is a truncation of $x(\log(x/b)-1)$, an antiderivative of
$\log(x/b)$; on $[b,1-b]$ the omitted part of $\log(x/b)$ is at most
$2(0.6)^{73}/(73\cdot0.64)<10^{-16}$. The \emph{retention probability} is
\[
 \sigma=b+q\sum_{h=1}^{256}(1-\theta_h)^2 ,
\]
the probability that two independent bits with the rate of a uniformly random
point of $[0,1]$ are both zero.

\begin{lemma}\label{dna-lem-numbers}
The following hold.
\begin{enumerate}[label=(\roman*)]
\item\label{dna-it-num-ord} $\frac a\zeta\log\frac{1-b}b+\frac{a\delta}b\le1-10^{-6}$.
\item\label{dna-it-num-int} For every $h$,
$\frac a\zeta\int_{Q_h}\log\frac xb\,dx+\frac{a\delta q}b\le(1-10^{-6})q\theta_h$.
\item\label{dna-it-num-rates} $0.004<\theta_1<\theta_2<\cdots<\theta_{256}<0.999$ and
$0.335994<\sigma<0.33601$.
\item\label{dna-it-num-exch} $a(1+1/K)<\sigma(1-a-10^{-7})$ and $k(1+\sigma)>m$.
\item\label{dna-it-num-final} For $p\le10^{-8}$, the numbers $d=\sigma+(1-\sigma)p$ and
$d_\ast=p+\sigma(k+1)/m$ satisfy $d<0.337$ and $d_\ast<0.25159$; moreover
$a-2\cdot10^{-6}>1/4$ and $a(1-0.25159)-16\cdot10^{-6}>0.18812$.
\end{enumerate}
\end{lemma}

\begin{proof}
All items are verified in exact rational arithmetic by the script described in
Section~\ref{dna-sec-check}, using the truncation bound above for the
logarithms. For~\ref{dna-it-num-int}, the true integral differs from
$\mathcal W(x_h+q)-\mathcal W(x_h)$ by at most $10^{-16}$, and the rounding in
$\theta_h$ adds more than $2\cdot10^{-6}$ to
$\frac{a}{\zeta q}(\mathcal W(x_h+q)-\mathcal W(x_h))$, while $a\delta/b<3\cdot10^{-8}$.
\end{proof}

The rates increase along $Q_1,\dots,Q_{256}$ and the final interval. The
remaining constants are chosen in the following order. First a constant
$\eta\in(0,1/100)$ and then the dense probability $p\in(0,10^{-8})$, both
sufficiently small; we also require $p<a\delta$. Then
\[
 \Gamma=10^{12}/p^2,
\]
then $\rho>0$ with $100\Gamma\rho/p<10^{-8}$, then an integer $c>10$ with
$(c-1)\log_2(1+\rho/4)\ge4$. Finally
\[
 H=H_0+5\lceil\log_2(n+2)\rceil ,
\]
where the integer constant $H_0\ge 4/p$ is chosen last and is large enough
for every condition of the form ``for sufficiently large $H$'' below; inputs
with $n$ below a constant are handled separately. We write $N$ for the power
of two in $[(n+2)^4,2(n+2)^4)$, and
\[
 r=H^{-100c},\qquad \Xi=2^{\lceil 200c\log_2H\rceil},\qquad
 J_0=\lceil(c-1)\log_2H\rceil .
\]
Notation $O_p(\cdot)$ hides constants that may depend on all constants chosen
before $H_0$, and $o_H(1)$ denotes a quantity that tends to zero as $H_0\to\infty$,
uniformly over all inputs and times. The number of levels of the hierarchy,
$\log_2N+1$, is at most $H$.

\subsubsection{Trimmed tail estimates}\label{dna-sec-estimates}

All statistical quantities are expectations of nonnegative observations
$X=\phi(R)$ of a product sample $R$, where $\phi$ is computed with two value
queries. The algorithm estimates $\Ex X$ by drawing $s$ independent copies
$X_1,\dots,X_s$, forming the empirical tail $\widehat F(u)=\frac1s|\{i:X_i>u\}|$,
and returning the \emph{trimmed estimate}
\[
 \mathcal T(X)=\int_0^\infty\bigl(\widehat F(u)-r^2\bigr)_+\,du .
\]
The estimate is \emph{accurate} if $\sup_u|\widehat F(u)-\Prb[X>u]|\le r^2$.

\begin{lemma}\label{dna-lem-dkw}
For $\epsilon\in(0,1)$ and $s\ge 8r^{-4}\log(8r^{-2}/\epsilon)$ samples, the
estimate is accurate with probability at least $1-\epsilon$.
\end{lemma}

\begin{proof}
Let $\Psi(u)=\Prb[X>u]$, which is nonincreasing and right-continuous, and let
$\Psi(u^-)=\Prb[X\ge u]$. Put $L=\lceil 2/r^2\rceil$ and choose points
$u_0=0\le u_1\le\dots\le u_L$ with $u_l=\inf\{u:\Psi(u)\le1-l/L\}$ for $l\ge1$
(and $u_l=\infty$ if the set is empty). By Hoeffding's inequality and a union
bound, with probability at least $1-4(L+1)e^{-sr^4/2}\ge1-\epsilon$ the
empirical frequencies of the events $\{X>u_l\}$ and $\{X\ge u_l\}$ are within
$r^2/2$ of $\Psi(u_l)$ and $\Psi(u_l^-)$ for all $l$. For $u\in[u_l,u_{l+1})$,
both $\Psi$ and $\widehat F$ are nonincreasing, and
$\Psi(u_l)-\Psi(u_{l+1}^-)\le1/L\le r^2/2$, so $|\widehat F(u)-\Psi(u)|\le r^2$.
\end{proof}

\begin{lemma}\label{dna-lem-trim}
Suppose the estimate of $X$ is accurate. Then $\mathcal T(X)\le\Ex X$, and for
every random variable $Y$ coupled with $X$ so that $0\le Y\le X$,
\[
 \Ex Y-\mathcal T(X)\le\int_0^\infty\min\bigl(2r^2,\Prb[Y>u]\bigr)\,du
 \le 2r\int_0^\infty\sqrt{\Prb[Y>u]}\,du .
\]
In particular $\Ex Y-\mathcal T(X)\le2r^2v$ if $Y\le v$. Moreover, if $Y=\phi(R)$ for a
product sample $R$ with probabilities $x$ and a function $\phi\ge0$ of the
sampled set, then
\[
 \int_0^\infty\sqrt{\Prb[Y>u]}\,du\le
 \begin{cases}
 \Ex{\phi(R(x'))},\ x'_e=1-\sqrt{1-x_e}, & \text{if $\phi$ is nonincreasing},\\
 \Ex{\phi(R(x''))},\ x''_e=\sqrt{x_e}, & \text{if $\phi$ is nondecreasing}.
 \end{cases}
\]
\end{lemma}

\begin{proof}
On accuracy, $\mathcal T(X)\le\int(\Prb[X>u]+r^2-r^2)_+du=\Ex X$ and
$\mathcal T(X)\ge\int(\Prb[X>u]-2r^2)_+du\ge\int(\Prb[Y>u]-2r^2)_+du$, while
$\Ex Y=\int\Prb[Y>u]du$; this gives the first bound, and the second follows
from $\min(2r^2,P)\le\sqrt{2r^2P}$. For a nonincreasing $\phi$, write
$R(x)=R_1\cup R_2$ with independent $R_1,R_2$ distributed as $R(x')$. Then
$\phi(R_1\cup R_2)>u$ implies $\phi(R_1)>u$ and $\phi(R_2)>u$, so
$\sqrt{\Prb[Y>u]}\le\Prb[\phi(R_1)>u]$; integrate. For a nondecreasing $\phi$
use $R(x)=R_1\cap R_2$ with $R_1,R_2$ distributed as $R(x'')$.
\end{proof}

Each estimate uses $s=\lceil8r^{-4}\log(8r^{-2}/\epsilon)\rceil$ samples, where
$\epsilon$ is $H^{-4}$ divided by a fixed polynomial bound on the number of
estimates made for one output (Section~\ref{dna-sec-path}). Thus every estimate
uses $\mathrm{poly}(H)$ queries, and all queried sets consist of current
edges.

\subsection{The algorithm for one scale}\label{dna-sec-alg}

Fix a scale $D>0$. The \emph{members} of the scale are the current identities
$e$ with $D/N\le f(e\mid\varnothing)\le D$. The scale has its own clock: its
\emph{ticks} $\tau=1,2,\dots$ are the updates that insert or delete a member
(Section~\ref{dna-sec-scales} explains how the scales are combined and
restarted). In this section ``current'' refers to members.

\subsubsection{Histories}\label{dna-sec-hist}

A \emph{history} is a finite sequence of \emph{entries}. Each entry consists
of an identity, a kind, which is \emph{dense} or \emph{sparse}, and a
probability, which is $p$ for dense entries and $\sigma$ for sparse ones. A
dense entry also carries a \emph{recorded weight} $w_e\in[D/N,D]$. Every
identity has at most one dense and at most one sparse entry, and a sparse entry
always comes after the dense entry of the same identity. An entry becomes
\emph{lost} when its identity is deleted, and it remains lost even if the
identity is inserted again; entries that are not lost are \emph{surviving}.
Surviving entries are current edges.

A history defines two random sets, using the convention of
Section~\ref{dna-sec-prelim} for repeated identities. The \emph{full sample}
$Z$ includes every entry independently with its probability, and the
\emph{surviving sample} does the same for the surviving entries only. The
full sample is an object of the analysis. The algorithm only draws fresh,
independent surviving samples, so all its queries involve current edges. For
a dense entry $e$ we write $Z_{<e}$ for the members of $Z$ coming from entries
before $e$, and
\[
 m^+_e=\Ex{[f(e\mid Z_{<e})]_+},\qquad G=p\sum_{e\text{ dense}}w_e ,\qquad
 F=\Ex{f(Z)} .
\]
$W_{\rm loss}$ denotes the sum of the recorded weights of the lost dense
entries.

\subsubsection{Vertex prices}\label{dna-sec-prices}

Every vertex $v$ has a \emph{profile} $\alpha_v$: a nonincreasing,
right-continuous step function on $[0,\infty)$ with finitely many steps and
values in the grid $\{0,\delta,2\delta,\dots,\bar\alpha\}$, initially zero. Its
\emph{price} is $\phi_v=\int_0^\infty\alpha_v(s)\,ds$, and the price of an edge
$e=vu$ is $\phi_v+\phi_u$. Put $P(\alpha)=b+\zeta\alpha$; note that
$P(\bar\alpha)=1-b$.

When an edge $e=vu$ with weight $w>\phi_v+\phi_u$ is admitted as a dense entry,
the profiles of $v$ and $u$ are updated as follows. Pair position $s\in(0,w)$
of $\alpha_v$ with position $w-s$ of $\alpha_u$, and partition $(0,w)$ into
finitely many intervals on which both $\alpha_v(s)$ and $\alpha_u(w-s)$ are
constant. On such an interval $I$ with values $(\alpha,\alpha')$, do nothing
if $\alpha=\bar\alpha$ or $\alpha'=\bar\alpha$; otherwise raise $\alpha_v$ by
$\delta$ on a subset of $I$ of measure $pP(\alpha)|I|/(a\delta)$, and raise
$\alpha_u$ by $\delta$ on a subset of $\{w-s:s\in I\}$ of measure
$pP(\alpha')|I|/(a\delta)$. These measures are at most $|I|$ because
$P\le1$ and $p<a\delta$. Finally replace each profile by its nonincreasing
rearrangement. The result does not depend on the chosen subsets, because the
rearrangement depends only on the measure of each level set.

\begin{lemma}\label{dna-lem-prices}
Each admission of an edge of weight $w$ raises the price of each endpoint by
at least $pbw$ and at most $pw/a$. All prices are at most $\bar\alpha D$, the
sum $\Phi$ of all prices satisfies $\Phi\le2G/a$, and every vertex is an
endpoint of at most $O_p(\log N)$ dense entries of a history.
\end{lemma}

\begin{proof}
The increase of $\phi_v$ is $\frac pa\int_{\mathcal S}P(\alpha_v(s))\,ds$, where
$\mathcal S\subseteq(0,w)$ is the set of positions that are not skipped. This
is at most $pw/a$. The quantity
\[
 1-P(\alpha_v(s))-P(\alpha_u(w-s))=a+\zeta\bigl(1-\alpha_v(s)-\alpha_u(w-s)\bigr)
\]
has mean $a+\zeta(1-(\phi_v+\phi_u)/w)>a$ over $s\in(0,w)$ by the admission
condition. It is at most $a+\zeta\le1$ everywhere, and it is at most
$a+\zeta(1-\bar\alpha)=0$ on skipped positions. Hence $|\mathcal S|\ge aw$, and
since $P\ge b$ the increase is at least $pbw$. Raises happen only at positions
below $w\le D$, so every profile vanishes on $[D,\infty)$ and $\phi_v\le\bar\alpha
D$. Summing the upper bound over both endpoints gives $\Phi\le 2p\sum w_e/a=2G/a$.
After its first admission a vertex has price at least $pbD/N$, and every later
admission at $v$, with weight $w>\phi_v$, multiplies $\phi_v$ by at least
$1+pb$. Since $\phi_v\le\bar\alpha D$, the number of admissions at $v$ is at most
$1+\log_{1+pb}(\bar\alpha N/(pb))=O_p(\log N)$.
\end{proof}

\subsubsection{The hierarchy of blocks}\label{dna-sec-hier}

The scale maintains \emph{levels} $\ell=0,1,\dots,\lambda$ with
$\lambda=\log_2N$. Level $\ell$ has \emph{capacity} $M_\ell=N/2^\ell$ and
\emph{period} $P_\ell=\max(1,M_\ell/\Xi)$. Both are powers of two, and
$P_{\ell+1}$ divides $P_\ell$. Each level holds one \emph{block}, and the
blocks $B_0,\dots,B_\lambda$ form the \emph{path}. The history of the path is
the concatenation of the entries of $B_0,B_1,\dots,B_\lambda$, where each block
contributes its dense entries followed by its sparse entries; ``earlier'' and
``later'' refer to this order. Prices are the deterministic function of the
dense entries described above, applied in history order, and $G$ is computed
over the whole path. A block is \emph{terminal} if $\ell=\lambda$.

At tick $0$ every level holds an empty block, built at tick $0$. After the
update of tick $\tau\ge1$, the algorithm rebuilds, in the order
$\ell=\ell^\ast,\ell^\ast+1,\dots,\lambda$, every level whose period divides
$\tau$; these are exactly the levels from the least such level $\ell^\ast$
downward. A rebuild of level $\ell$ discards the old block of that level
together with all its records. Let $\tau_\ell$ denote the tick at which the
current block of level $\ell$ was built.

An identity is \emph{stopped} at a block if the block holds a dismissal record
or an entry of it. The \emph{input} of a new block at level $\ell$ is a list of
current identities, each \emph{fresh} (without entries) or \emph{pending}
(with a surviving dense entry and no sparse entry). For $\ell=0$ it consists of
all current identities, all fresh. For $\ell\ge1$ it consists of the current
members of the parent's \emph{forward list} $\mathrm{Fw}_{\ell-1}$, together
with the identities inserted at ticks in $(\tau_{\ell-1},\tau_\ell]$ that are
current and not stopped at any level $\ell'<\ell$; the latter are fresh. When an
identity is deleted, its entries become lost and it is removed from every
forward list. When an identity is inserted and it is stopped at some block of
the path, nothing else happens; in particular, an identity with a lost
dense entry never receives a sparse entry on this path.

A block at level $\ell$ with capacity $M=M_\ell$ is built by
Algorithm~\ref{dna-alg-block}. It uses the trimmed estimates of
Section~\ref{dna-sec-estimates} with fresh surviving samples of the current
history, the search of Section~\ref{dna-sec-search}, and the following
choice of a \emph{light threshold}. For the pending list
$\mathrm{Pd}$ at the end of the dense phase, a value $\omega$ is
\emph{admissible} if
\begin{equation}\label{dna-eq-gap}
 \omega\cdot\bigl|\{e\in\mathrm{Pd}:w_e>\omega\}\bigr|
 \le\rho\sum_{e\in\mathrm{Pd}:\,w_e\le\omega}w_e+\frac D{H^3}.
\end{equation}

\begin{algorithm}[!htbp]
\caption{Building the block of level $\ell$ at tick $\tau$ (capacity $M=M_\ell$)}
\label{dna-alg-block}
\begin{pseudolines}
\codephase{Dense phase}
\codeline{0}{$\mathrm{Pd}\gets$ the pending members of the input; $\mathrm{Fw}_\ell\gets\varnothing$.}
\codeline{0}{\textbf{for} each fresh input identity $e=vu$, in a fixed order, \textbf{do}}
\codeline{1}{$w\gets\mathcal T\bigl([f(e\mid S)]_+\bigr)$ for a surviving sample $S$ of the current history.}
\codeline{1}{\textbf{if} $w<D/N$ or $w\le\phi_v+\phi_u$ \textbf{then} record a dismissal of $e$.}
\codeline{1}{\textbf{else} with probability $\pi=1$ if $\ell=\lambda$ and
$\pi=\min\bigl(1,H^{4c}D/(Mw)\bigr)$ otherwise: append a dense entry $e$ with
$w_e=w$, update the prices of $v,u$, and add $e$ to $\mathrm{Pd}$; with
probability $1-\pi$ add $e$ to $\mathrm{Fw}_\ell$ as fresh (a \emph{bypass}).}
\codeline{1}{\textbf{if} $G\ge D$ \textbf{then} the path is \emph{stopped}; end the build.}
\codeline{0}{\textbf{if} $\ell<\lambda$ and there were more than $M/H^{2c}$ bypasses \textbf{then} the path is \emph{aborted}; end the build.}
\codephase{Threshold}
\codeline{0}{$\omega\gets D$ if $\ell=\lambda$; otherwise $\omega\gets2^iD/M$ for
the least $i\in\{0,\dots,J_0\}$ such that $\omega$ is admissible.}
\codeline{0}{Move every $e\in\mathrm{Pd}$ with $w_e>\omega$ to $\mathrm{Fw}_\ell$ as pending. The rest is the \emph{light list} $\mathcal L_B$.}
\codephase{Sparse phase}
\codeline{0}{Run the capped search on $\mathcal L_B$ (Algorithm~\ref{dna-alg-search}). If it aborts, the path is aborted.}
\codeline{0}{Otherwise append a sparse entry with probability $\sigma$ for every
identity of the returned list $U_B$. All identities of $\mathcal L_B$ are now \emph{settled}.}
\end{pseudolines}
\end{algorithm}

If the path is stopped or aborted during a build, the build ends, the forward
list of that block is empty, and every deeper level is \emph{suspended}: it
holds an empty block and is not rebuilt until the stopped or aborted block, or
one of its ancestors, is rebuilt. An aborted path outputs the empty matching.
Lemma~\ref{dna-lem-threshold} below shows that the threshold always exists.

\begin{lemma}\label{dna-lem-threshold}
Suppose $G\le2D$. At a nonterminal block some $\omega\in\{2^iD/M:0\le
i\le J_0\}$ is admissible. For the chosen $\omega$,
$|\{e\in\mathrm{Pd}:w_e>\omega\}|\le(2\rho/p+H^{-3})M$. If the build is not
aborted, the forward list has at most $M/4$ members, and every input list has
at most its capacity of members.
\end{lemma}

\begin{proof}
Let $\Upsilon(\omega)=\sum_{e\in\mathrm{Pd}}\min(w_e,\omega)\le\sum
w_e\le2D/p$. If $\omega$ is not admissible, then
$\Upsilon(\omega)\ge\omega|\{w_e>\omega\}|>D/H^3$ and
$\omega|\{w_e>\omega\}|>\rho(\Upsilon(\omega)-\omega|\{w_e>\omega\}|)$, that
is, $\omega|\{w_e>\omega\}|>\rho\Upsilon(\omega)/(1+\rho)$. If neither
$\omega$ nor $2\omega$ is admissible, then
\[
 \Upsilon(2\omega)-\Upsilon(\omega)\ge\omega|\{w_e>2\omega\}|
 >\frac{\rho\,\Upsilon(2\omega)}{2(1+\rho)},
\]
so $\Upsilon(2\omega)>(1+\rho/4)\Upsilon(\omega)$ for $\rho\le2$. If no candidate
were admissible, then $\Upsilon(2^{J_0}D/M)>(1+\rho/4)^{J_0}D/H^3\ge
H^{(c-1)\log_2(1+\rho/4)-3}D\ge HD>2D/p$ by the choice of $c$ and $H\ge4/p$, a
contradiction. Since $\omega\ge D/M$, the admissibility condition gives
$|\{w_e>\omega\}|\le(\rho\cdot2D/p+D/H^3)M/D$. The forward list consists of at
most $M/H^{2c}$ bypasses and at most $(2\rho/p+H^{-3})M$ heavy identities, and the
next input adds at most $P_\ell-1<M/\Xi$ identities inserted after the build
(none if $P_\ell=1$). For large $H$ and since $2\rho/p<10^{-20}$, the total is at
most $M/4<M_{\ell+1}$. The root input has at most $n^2\le N$ members.
\end{proof}

\subsubsection{The capped search}\label{dna-sec-search}

Consider the sparse phase of a block $B$ with capacity $M$ and light threshold
$\omega$. Let $S$ be the surviving sample of the history at this time (after
the dense phase of $B$), and let $P_B(e)$ denote the price of an edge at this
time; $P_B(X)=\sum_{e\in X}P_B(e)$. For each $e\in\mathcal L_B$ the algorithm
computes $\widehat u_e=\mathcal T([f(e\mid S)]_+)$, an estimate of
$u_e=\Ex{[f(e\mid S)]_+}$. The \emph{searched list} is
\[
 \mathcal L^\circ_B=\bigl\{e\in\mathcal L_B:\ P_B(e)\le\omega\ \text{and}\
 \widehat u_e\le\Gamma w_e\bigr\}.
\]
For $X\subseteq\mathcal L^\circ_B$ define
\[
 h_B(X)=\Ex{f(R_\sigma(X)\mid S)}=\Ex{f(S\cup R_\sigma(X))}-\Ex{f(S)},
\]
with $S$ and $R_\sigma(X)$ independent; we write $h$ when $B$ is clear. For
fixed $S$ the function $Y\mapsto f(Y\mid S)$ is submodular, and coupling the
samples through the same independent bits shows that $h$ is submodular with
$h(\varnothing)=0$. It may take both signs. For $e\notin X$,
\begin{equation}\label{dna-eq-hstep}
 h(X\cup\{e\})-h(X)=\sigma\,\Ex{f\bigl(e\mid S\cup R_\sigma(X)\bigr)} .
\end{equation}
All weights, prices, and distributions defining $h$ are fixed during the
search. Put $\gamma=D/(MH^3)$.

The search maintains $m$ \emph{rows} $X_1,\dots,X_m$, each a matching contained
in $\mathcal L^\circ_B$, initially empty, such that every identity belongs to
at most $k$ rows. Its objective is
\[
 \sum_{j=1}^m\bigl(h(X_j)-\sigma P_B(X_j)\bigr).
\]
A \emph{move} is specified by a receiving row $j$, disjoint sets $A,C\subseteq
\mathcal L^\circ_B$ such that $A\cup C$ is nonempty, connected as an edge set,
and has at most $4K+1$ members, and a \emph{donor map} that assigns to some
members of $C$ a row other than $j$. The move is \emph{legal} in the current
state if $A\subseteq X_j$, $C\cap X_j=\varnothing$, $(X_j\setminus A)\cup C$ is a
matching, no vertex of $A\cup C$ is frozen, and the donor map is defined
exactly on the members of $C$ that currently belong to $k$ rows and assigns to
each of them a row containing it. Applying the move replaces $X_j$ by
$(X_j\setminus A)\cup C$ and removes each $e$ in the domain of the donor map from
its assigned row; we write $B_l$ for the set removed from row $l$. Thus the cap is
preserved. The algorithm fixes, before the search, a list of all moves
(receiving row, labeled connected set, donor map); since the dense entries
form a graph of maximum degree $O_p(H)$ (Lemma~\ref{dna-lem-prices}), the
list has $M\,\mathrm{poly}(H)$ members.

The \emph{estimated increase} of a legal move is computed by telescoping. In
row $j$ the members of $A$ are removed one at a time and then the members of
$C$ are added one at a time; in each row $l$ the members of $B_l$ are removed
one at a time. Adding $e$ to a current set $X$ contributes
$\sigma\bigl(\mathcal T([f(e\mid S\cup R_\sigma(X))]_+)-\mathcal T([f(e\mid S\cup
R_\sigma(X))]_-)\bigr)$, an estimate of~\eqref{dna-eq-hstep}, removing $e$
from $X$ contributes the negative of the same estimate at $X\setminus\{e\}$, and
the prices contribute $-\sigma P_B(C)+\sigma P_B(A)+\sigma\sum_lP_B(B_l)$.

\begin{algorithm}[!htbp]
\caption{The capped search of block $B$}
\label{dna-alg-search}
\begin{pseudolines}
\codeline{0}{Compute $\widehat u_e$ for $e\in\mathcal L_B$ and form $\mathcal L^\circ_B$. Set $X_1=\dots=X_m=\varnothing$.}
\codeline{0}{\textbf{for} $\mathrm{sweep}=1,\dots,H^{4c}$ \textbf{do}}
\codeline{1}{Unfreeze all vertices and record the initial rows $X^0_1,\dots,X^0_m$ of the sweep.}
\codeline{1}{\textbf{for} each move in the fixed list \textbf{do}}
\codeline{2}{\textbf{if} the move is legal and its estimated increase exceeds $\gamma$ \textbf{then} apply it and freeze every vertex of $A\cup C$.}
\codeline{1}{\textbf{if} at most $M/H^{2c}$ moves were applied in this sweep \textbf{then} (the sweep is \emph{quiet})}
\codeline{2}{Let $\mathcal F_B$ be the set of frozen vertices. For each row $j$ let
$U_j$ be the union of all states of $X_j$ during the sweep, including $X^0_j$,
and let $I_j$ be the set of edges of $X^0_j$ with no endpoint in $\mathcal F_B$.}
\codeline{2}{Draw $j(B)$ uniformly from $\{1,\dots,m\}$, independently of everything else.}
\codeline{2}{\textbf{return} $U_B=U_{j(B)}$, and record $I_B=I_{j(B)}$, $\mathcal F_B$, and all $U_j,I_j$.}
\codeline{0}{Abort (no quiet sweep).}
\end{pseudolines}
\end{algorithm}

The sparse entries of $U_B$ are appended with independent bits even if
$U_B$ is not a matching. Only the matching $I_B$ can contribute to the output.

\begin{lemma}\label{dna-lem-search}
In the quiet sweep of a search, the following hold for every row $j$.
\begin{enumerate}[label=(\alph*)]
\item\label{dna-it-persist} $I_j\subseteq X_j$ at all times during the sweep.
Every edge of $U_j\setminus I_j$ either belongs to $X^0_j$ and has an endpoint in
$\mathcal F_B$, or was inserted during the sweep and has both endpoints in
$\mathcal F_B$.
\item\label{dna-it-size} $|\mathcal F_B|\le(8K+2)M/H^{2c}$ and
$|U_j\setminus I_j|\le(12K+3)M/H^{2c}$.
\item\label{dna-it-cap} Every identity belongs to at most $k+1$ of the sets
$U_1,\dots,U_m$.
\item\label{dna-it-const} An edge with no endpoint in $\mathcal F_B$ belongs to
the same rows throughout the sweep.
\end{enumerate}
\end{lemma}

\begin{proof}
Every applied move changes only edges of $A\cup C$ (including the donated
members of $C$), and it freezes all their endpoints until the end of the sweep.
An edge with no endpoint in $\mathcal F_B$ is therefore never inserted or
removed, which gives~\ref{dna-it-const} and the first claim
of~\ref{dna-it-persist}; an edge inserted during the sweep has both endpoints
frozen, which gives the second claim. Each applied move freezes at most
$2(4K+1)$ vertices and inserts at most $4K+1$ edges into each row, and each
frozen vertex lies on at most one edge of the matching $X^0_j$; this
gives~\ref{dna-it-size}. For~\ref{dna-it-cap}, an identity belongs to at most
$k$ initial rows. Once an applied move inserts or removes it, its endpoints
are frozen and no later move of the sweep involves it. Hence it is inserted
into at most one row during the sweep.
\end{proof}

The parameter $k$ caps the number of rows that contain an identity, and part
\ref{dna-it-cap} transfers this cap, up to one extra copy, to the unions that may
enter the history.

\subsubsection{Extraction}\label{dna-sec-extract-alg}

The output of a path that has not aborted is computed with fresh randomness
and no queries, as follows.

\paragraph{Retained matching.}
For every block $B$ whose sparse phase was completed, let $J_B$ consist of the
edges of $I_B$ that are surviving and share no endpoint with any dense or
sparse entry of a later block. Let $J=\bigcup_BJ_B$. An edge of $J_B$ shares no
endpoint with an edge of $J_{B'}$ for a later block $B'$, since the latter is a
sparse entry of $B'$. Hence $J$ is a matching of current edges. Its vertices are
\emph{flagged}.

\paragraph{Resources and the linear packing.}
An unflagged vertex $v$ has one \emph{ordinary} resource of mass
$c_{v}=1$ and rate $d_{v}=1$. A flagged vertex has the resources $Q_1,\dots,Q_{256}$
of mass $q$ and rates $\theta_1,\dots,\theta_{256}$, and the final interval of
mass $b$ and rate $1$; the initial interval is not a resource. We write
$c_{vh},d_{vh}$ for the mass and rate of resource $h$ at $v$, so that
$\sum_hc_{vh}$ is $1$ or $1-b$. For each dense entry $e=vu$ of the history and
each pair of resources $(h,k)$ of $v$ and $u$ there is a variable
\[
 0\le x_e^{hk}\le p\,c_{vh}c_{uk},
\]
and for every resource the \emph{capacity constraint}
$\sum_{e\ni v}\sum_kx_e^{hk}\le(1-10^{-6})c_{vh}d_{vh}$ must hold. Let $x$ be an
optimal solution of the linear program maximizing $\sum_ew_ex_e$, where
$x_e=\sum_{h,k}x_e^{hk}\le p$. (Lost dense entries are included here.) Then set
$x_e^{hk}=0$ for every lost dense entry.

\paragraph{Classes and availability.}
For every $e\in J$, draw one interval of the partition of $[0,1]$, choosing
each interval with probability equal to its length; both endpoints of $e$
receive this interval as their \emph{class}, and the rate $d_v$ of a flagged
vertex is the rate of its class. Unflagged vertices have $d_v=1$. Then draw
independent \emph{availability bits} $\beta_v\in\{0,1\}$ with
$\Prb[\beta_v=1]=d_v$. The \emph{sparse output} is
$M^{\rm s}=\{e=vu\in J:\beta_v=\beta_u=0\}$. Each $e\in J$ belongs to $M^{\rm
s}$ independently with probability $b+q\sum_h(1-\theta_h)^2+b\cdot0=\sigma$.

\paragraph{Dense coordinates.}
For each surviving dense entry $e=vu$, define $y_e$ from the classes as
follows. If $d_v=0$ or $d_u=0$, then $y_e=0$. Otherwise, if $e\in J$, then
$y_e=x_e/(1-b)$. Otherwise $y_e=x_e^{hk}/(c_{vh}c_{uk})$, where $h$ and $k$ are
the resources given by the classes of $v$ and $u$ (the ordinary resource for an
unflagged vertex). Since each class is drawn with probability equal to its
mass, $\Ex{y_e}=x_e$. For $e\in J$ the two endpoints have the same class, and
$x_e\le p(1-b)^2$ because both endpoints offer total mass $1-b$; hence $0\le
y_e\le p$ in all cases. Put $s_e=y_e/(d_vd_u)$ if $y_e>0$ and $s_e=0$
otherwise, and let $\bar s_e$ be the largest value of $s_e$ over all class
realizations; $\bar s$ is computed before any draw.

There is an absolute constant $C$ such that $\bar s_e\le Cp$ and $\sum_{e\ni
v}\bar s_e\le C$ for every $v$. Indeed, positive rates are at least
$\theta_1>0.004$, positive masses are at least $q$, so each term
$x_e^{hk}/(c_{vh}c_{uk}d_{vh}d_{uk})$ is at most $x_e^{hk}/(q\cdot 0.004)^2$,
and $\bar s_e$ is at most the sum of these terms over all pairs $(h,k)$, plus
$x_e/((1-b)\theta_1^2)$ if $e\in J$. The capacity constraints bound the sum of
$x_e^{hk}$ over the edges and resources at $v$ by $1$.

\paragraph{Loads and suppression.}
For every vertex $v$ let $\Lambda_v=\sum_{e=vu}s_e\beta_u$, the sum over the
surviving dense entries at $v$, and draw an independent \emph{threshold}
$\xi_v$ uniformly from $[1-5\cdot10^{-7},1]$. Vertex $v$ \emph{suppresses} if
$\Lambda_v>\xi_v$. For each surviving dense entry $e=vu$ put $z_e=s_e$ if
$\beta_v=\beta_u=1$ and neither endpoint suppresses, and $z_e=0$ otherwise.
Then $0\le z_e\le\bar s_e$, and $\sum_{e\ni v}z_e\le\Lambda_v\le1$ whenever
some $z_e$ at $v$ is positive.

\paragraph{Rounding.}
Run the greedy scan of Section~\ref{dna-sec-scan} with parameter $\eta$,
envelopes $\bar s$, and weights $z$; call its output $M^{\rm d}$. Every edge
of $M^{\rm d}$ has two endpoints with bit $1$ and every edge of $M^{\rm s}$
has two endpoints with bit $0$, so the output $M^{\rm s}\cup M^{\rm d}$ is a
matching of current edges.

\subsection{Scales, queries, and amplification}\label{dna-sec-scales}

\paragraph{The complete algorithm.}
If $n$ is below a constant fixed after $H_0$, the algorithm queries every
matching of current edges after each update and outputs the best; this costs
$O(1)$ queries per update. Otherwise, it queries $f_0=f(\varnothing)$ at the
first update, and $f(\{e\})$ whenever an identity $e$ is inserted, and stores
$f(e\mid\varnothing)$. Identities with $f(e\mid\varnothing)\le0$ are ignored:
by submodularity, removing such an identity from any set does not decrease the
value. An identity with $f(e\mid\varnothing)>0$ is a member of exactly the
$\log_2N+1$ scales $D\in\{2^i:i\in\mathbb Z\}$ with $D/N\le f(e\mid\varnothing)\le
D$, found by comparisons with powers of two. Only scales with at least one
current member are kept. When an update makes a scale empty, the scale is
discarded; a later member starts it again from tick $0$. After each update, each
scale containing the updated identity performs its tick, runs the extraction
with fresh coins, and queries the value of the resulting matching. The output
$M_t$ is the most valuable of the stored outputs of all kept scales and the
empty matching. A stored output remains a matching of current edges, because
an update changes the members only of the scales it touches. The output is
stored as an array of partners and reported in $O(n)$ time.

\begin{lemma}\label{dna-lem-queries}
On every execution, the first $T$ updates cost $O(T\log^{O(1)}(n+2))$ queries.
\end{lemma}

\begin{proof}
A build at level $\ell$ makes at most $M_\ell$ estimates in its dense phase and
$M_\ell$ for the searched list. The search makes at most $H^{4c}$ sweeps over a
list of $M_\ell\mathrm{poly}(H)$ moves, each estimated with at most
$4(8K+2)$ estimates, and every estimate uses $\mathrm{poly}(H)$ queries.
These bounds hold on every execution, by the degree bound of
Lemma~\ref{dna-lem-prices} and the caps in Algorithms~\ref{dna-alg-block}
and~\ref{dna-alg-search}, so a build costs $M_\ell\mathrm{poly}(H)$ queries. In
$\tau$ ticks, level $\ell$ is rebuilt at most $\tau/P_\ell$ times, since its
first rebuild happens at tick $P_\ell$, and $M_\ell\le\Xi P_\ell$. The
$\lambda+1\le H$ levels of a scale therefore cost $\tau\,\Xi\,\mathrm{poly}(H)$
queries over $\tau$ ticks. Each update is a tick of at most $\log_2N+1$ scales, and
each such tick also costs one query for the extracted matching. Since $\Xi$ and
$H$ are polynomial in $\log(n+2)$, the total for $T$ updates is
$O(T\log^{O(1)}(n+2))$.
\end{proof}

\paragraph{Amplification.}
For the high-probability variant, run $\lceil10^5j\ln(n+2)\rceil$ independent
copies of the algorithm and output the most valuable of their matchings. We
show in Section~\ref{dna-sec-final} that each copy satisfies
$\Ex{f(M_t)}\ge0.18812\OPT_t$. Since $f(M_t)\le\OPT_t$, Markov's inequality
applied to $\OPT_t-f(M_t)$ gives $\Prb[f(M_t)\ge0.1881\OPT_t]\ge
(0.18812-0.1881)/(1-0.1881)\ge10^{-5}$. The copies are independent, so all of
them fail with probability at most $(1-10^{-5})^{10^5j\ln(n+2)}\le(n+2)^{-j}$, and
the best copy also satisfies the bound in expectation.

\subsection{A fixed scale at a fixed time}\label{dna-sec-path}

From now until Section~\ref{dna-sec-final} we fix the update sequence, a
time $t$ with $\OPT_t>0$, and the power of two $D$ with
\[
 4\OPT_t\le D<8\OPT_t .
\]
We write $\OPT=\OPT_t$. Every current edge has $f(e\mid\varnothing)\le
f(\{e\})\le\OPT\le D$. Assume that the scale $D$ has a current member at time
$t$, and let $\tau^\ast$ be its last tick at or before $t$; the members of the
scale at time $t$ are those at tick $\tau^\ast$, and the analysis concerns the
output computed at tick $\tau^\ast$. Since the scale and its ticks are
determined by the update sequence, the input of the scale is an oblivious
sequence. For each level $\ell$ let $\tau_\ell$ be the largest multiple of
$P_\ell$ that is at most $\tau^\ast$ (or $0$); these \emph{scheduled build ticks}
are deterministic. Unless the path is aborted or stopped, the block of level
$\ell$ at tick $\tau^\ast$ is the block built at tick $\tau_\ell$, and we call
these blocks \emph{the path}.

\paragraph{Exposure order.}
A build uses only the state of the shallower blocks at its tick and fresh
coins, and losses are determined by the update sequence. Hence the randomness
of the path can be exposed level by level: the coins of the build of
$B_0$, then those of $B_1$, and so on; within a build, the coins of the dense
phase, then those of the search, then the row draw $j(B)$. The extraction and
the samples used only in the analysis are independent of all of these. Let
$\mathcal G_B$ denote the information exposed just before the row draw of block
$B$.

\paragraph{Good paths.}
The path is \emph{good} if (G1) every estimate made by the builds of the path
is accurate, (G2) no block of the path aborts, and (G3) $W_{\rm loss}\le rD$
at tick $\tau^\ast$.

\begin{lemma}\label{dna-lem-good}
The path is good with probability $1-O(H^{-4})$.
\end{lemma}

\begin{proof}
The builds of the path make at most $N\,\mathrm{poly}(H)$ estimates, a fixed
polynomial bound, and each fails with probability at most $H^{-4}$ divided by
that bound; so (G1) fails with probability at most $H^{-4}$. Since $G<D+pD\le
2D$ at all times, the dense weights admitted in one block sum to at most
$2D/p$. In a nonterminal block $B$ of capacity $M$, an identity can be
bypassed only if its admission probability is
$\pi=H^{4c}D/(Mw)<1$, and then its expected admitted weight is $\pi w=H^{4c}D/M$
given the past. Summing over the tests of the block, the expected number of
such tests is at most $(2D/p)/(H^{4c}D/M)=2M/(pH^{4c})$, and by Markov's
inequality more than $M/H^{2c}$ bypasses occur with probability at most
$2/(pH^{2c})$. Under (G1) no search aborts (Lemma~\ref{dna-lem-terminate} below).
Hence (G1) holds and (G2) fails with probability at most $2H^{1-2c}/p$. A dense entry of
the block of level $\ell$ is lost at tick $\tau^\ast$ only if its identity
belongs to the deterministic set of identities deleted at ticks in
$(\tau_\ell,\tau^\ast]$, which has fewer than $P_\ell$ members, and is empty when
$P_\ell=1$, in particular for the terminal block. Each such identity is tested
at most once in that block and contributes expected recorded weight at most
$H^{4c}D/M_\ell$. Therefore
$\Ex{W_{\rm loss}}\le\sum_\ell(M_\ell/\Xi)H^{4c}D/M_\ell\le H^{1+4c}D/\Xi$, and
(G3) fails with probability at most $H^{1+4c}/(\Xi r)\le H^{1-96c}$.
\end{proof}

\subsubsection{Product estimates}\label{dna-sec-prodest}

The next lemma holds on every path satisfying (G1), and also for the history
at any intermediate moment of a build, for instance just before a search,
which is all that some later arguments need. Recall that $d=\sigma+(1-\sigma)p<0.337$
bounds the merged probability of every identity in a full sample.

\begin{lemma}\label{dna-lem-excess}
Assume (G1). The \emph{dense excess} $E_d=\sum_e(m_e^+-w_e)_+$, the sum over
all dense entries, satisfies $E_d\le8rF/p$. Moreover $F\le f_0+G/p+E_d\le3D/p$.
\end{lemma}

\begin{proof}
Let $e$ be a dense entry, tested on the surviving sample $S_e$ of the history
before it. The full sample $Z_{<e}$ contains $S_e$ under the natural
coupling, so $Y=[f(e\mid Z_{<e})]_+\le X=[f(e\mid S_e)]_+$
by~\eqref{dna-eq-posmarg}, and $w_e=\mathcal T(X)$. By
Lemma~\ref{dna-lem-trim}, $m_e^+-w_e\le2r\int\sqrt{\Prb[Y>u]}\,du$. The
variable $Y$ is at most $[f(e\mid Z^{\rm d}_{<e})]_+$, where $Z^{\rm d}_{<e}$
uses only the dense entries before $e$; this is a nonincreasing function of a
product sample with probabilities $p$, so the integral is at most
$\Ex{[f(e\mid Z'_{<e})]_+}$, where $Z'$ includes every dense entry
independently with probability $p'=1-\sqrt{1-p}\ge p/2$.
Lemma~\ref{dna-lem-product}\ref{dna-it-ordered} and~\ref{dna-it-sub} give
\[
 E_d\le\frac{2r}{p'}\sum_ep'\Ex{[f(e\mid Z'_{<e})]_+}\le\frac{4r}{p}\cdot\frac{\Ex{f(Z')}}{1-p'}
 \le\frac{4r}{p}\cdot\frac{F}{(1-p')(1-d)}\le\frac{8rF}p .
\]
For the second claim expand $F=f_0+\sum$ over entries of the probability of
the entry times the expected marginal of its identity on the earlier part of
$Z$. A dense entry contributes at most $pm_e^+$, and the sparse entry of $e$
contributes at most $\sigma m_e^+$ by~\eqref{dna-eq-posmarg}. Hence $F\le
f_0+(p+\sigma)\sum_em_e^+\le f_0+\sum_e w_e+E_d$. Finally $f_0\le\OPT\le D$, $G\le2D$, and
$8r/p<1/10$.
\end{proof}

\begin{lemma}\label{dna-lem-errors}
Consider the search of a block $B$, let $S$ be its surviving sample, and let
$F_{\rm pre}$ be the full sample value of the history at that moment. There are
numbers $\epsilon_e\ge0$ for $e\in\mathcal L_B$, determined by the history at
that moment, with $\sum_{e\in\mathcal L_B}\epsilon_e\le16rF_{\rm pre}/p\le48rD/p^2$,
such that under (G1) the following hold for every $e\in\mathcal L_B$ and every
$X\subseteq\mathcal L_B\setminus\{e\}$: $|\widehat u_e-u_e|\le\epsilon_e$, and the
signed estimate of $\Ex{f(e\mid S\cup R_\sigma(X))}$ used by the search has
error at most $\epsilon_e$.
\end{lemma}

\begin{proof}
By Lemma~\ref{dna-lem-trim}, the error of the trimmed estimate of a
nonnegative observation $Y$ is at most $2r\int\sqrt{\Prb[Y>u]}\,du$, and this
integral can only grow if $Y$ is replaced by a larger coupled variable. For
the positive part $Y=[f(e\mid S\cup R_\sigma(X))]_+$ we use the larger variable
$[f(e\mid S^{\rm d}_{<e})]_+$, where $S^{\rm d}_{<e}$ is the surviving sample
of the dense entries before the dense entry of $e$. As in the proof of
Lemma~\ref{dna-lem-excess}, this gives an error at most
$\epsilon^+_e=2r\Ex{[f(e\mid S'_{<e})]_+}$ for a product $S'$ of rate $p'$ on
the surviving dense entries, and $\sum_e\epsilon^+_e\le8rF_{\rm pre}/p$; the same
bound covers $\widehat u_e$.

For the negative part $Y=[f(e\mid S\cup R_\sigma(X))]_-$, note that $Y>0$
forces $e\notin S$, and that conditioning on $e\notin S$ leaves the other
coordinates of $S$ unchanged. Hence $\Prb[Y>u]\le\Prb[Y'>u]$ for
$Y'=[f(e\mid W_{-e})]_-$, where $W$ is the merged product sample of $S$ and of
independent rate-$\sigma$ trials on all of $\mathcal L_B$, and $W_{-e}$ omits the
coordinate of $e$; here we used that negative parts increase with the context
when $e$ is absent. Let $x$ be the vector of probabilities of $W$. Every identity
of $\mathcal L_B$ has a surviving dense entry and no sparse entry, and every
other identity has merged probability at most $d$ in $S$, so $x\le d$.
Since $Y'$ is nondecreasing in $W_{-e}$, Lemma~\ref{dna-lem-trim} bounds the
error by $\epsilon^-_e=2r\Ex{[f(e\mid W'_{-e})]_-}$, where $W'$ has probabilities
$\sqrt x$. Imposing $e\notin W'$ costs a factor at most $1/(1-\sqrt d)<2.4$, and
then $[f(e\mid W'_{-e})]_-\le[f(e\mid W')]_-$ on that event. Adding all
identities of negative marginal to $W'$ gives
$\sum_e\epsilon^-_e\le4.8r\,\bar f(\sqrt x)$. Every positive coordinate of $x$
belongs to an identity with a dense entry, whose merged probability $y_e$ in the
full sample of the history is at least $p$; hence $p\sqrt x\le y$ and, by
Lemma~\ref{dna-lem-product}, $\bar f(\sqrt x)\le\bar f(p\sqrt x)/p\le
F_{\rm pre}/(p(1-d))$. Thus $\sum_e\epsilon^-_e\le8rF_{\rm pre}/p$. Put
$\epsilon_e=\epsilon^+_e+\epsilon^-_e$; the signed estimate is the difference
of the two trimmed estimates. Finally $F_{\rm pre}\le3D/p$ by
Lemma~\ref{dna-lem-excess} applied to the history at that moment.
\end{proof}

These bounds hold simultaneously for all sets $X$, without a union bound over
the exponentially many possible sets; accuracy is needed only for the
estimates that are actually made.

\begin{lemma}\label{dna-lem-terminate}
Under (G1), every search on the path has a quiet sweep among its first
$H^{4c}$ sweeps.
\end{lemma}

\begin{proof}
By~\eqref{dna-eq-hstep} and~\eqref{dna-eq-posmarg},
$h(X)\le\sigma\sum_{e\in X}u_e$, and $u_e\le\widehat u_e+\epsilon_e\le\Gamma
w_e+\epsilon_e$ on the searched list. Since the light weights sum to at most
$2D/p$, the objective never exceeds $m\sigma(2\Gamma D/p+48rD/p^2)\le2m\Gamma
D/p$. It starts at zero. The estimated increase of a move differs from its
true increase by at most the sum of $\epsilon_e$ over the identities changed by
the move, counted once per affected row, and the estimate of an applied move
exceeds $\gamma$. Moves applied in one sweep have disjoint vertex sets, so each
identity is changed in at most two rows per sweep. Hence a sweep changes the
objective by at least $-2\sum_e\epsilon_e$, and a sweep with more than $M/H^{2c}$
applied moves increases it by at least $\gamma M/H^{2c}-96rD/p^2\ge
D/(2H^{2c+3})$. Therefore fewer than $4m\Gamma H^{2c+3}/p<H^{4c}$ sweeps are
not quiet.
\end{proof}

\subsubsection{The exchange inequality}\label{dna-sec-exchange}

Fix a block $B$ of the path whose search ended with a quiet sweep, and
write $h=h_B$, $P=P_B$, and $I_j,U_j$ for the sets of
Algorithm~\ref{dna-alg-search}. The \emph{excluded vertices} of $B$ are the
vertices of $\mathcal F_B$ and their neighbors in the matchings
$X^0_1,\dots,X^0_m$; there are at most $(m+1)|\mathcal F_B|=O(M/H^{2c})$ of
them. Let $O'\subseteq\mathcal L^\circ_B$ be a matching that avoids all
excluded vertices. For each row $j$ define
\[
 g_j=\Ex{f\bigl(O'\mid S\cup R_\sigma(U_j)\bigr)},\qquad
 \Delta_j=\sigma\bigl(g_j-P(O')\bigr)-(1+1/K)\,h(I_j)+\sigma P(I_j),
\]
with $S$ and $R_\sigma(U_j)$ independent. All these quantities are determined
before the row draw.

\begin{lemma}\label{dna-lem-exchange}
Assume (G1). Then
\[
 \frac1m\sum_{j=1}^m\Delta_j\le\frac{4D}{H^3}.
\]
Moreover, for $O'=\varnothing$ and every row $j$, $h(I_j)\ge-2D/H^3$ and
$\sigma P(I_j)\le(1+1/K)h(I_j)+4D/H^3$.
\end{lemma}

\begin{proof}
\emph{Rejected exchanges.} Fix a row $j$, a set $C\subseteq O'\setminus I_j$,
and let $A$ be the set of edges of $I_j$ that share a vertex with $C$. Suppose that
$A\cup C$ is nonempty, connected, and has at most $4K+1$ members. For each
member of $C$ that belongs to $k$ rows, choose one of these rows as its donor,
and let $B_l$ be the set of members of $C$ assigned to row $l$. We claim that
this move was legal when the quiet sweep visited it. By
Lemma~\ref{dna-lem-search}\ref{dna-it-persist}, every edge of $X_j$ at that
moment is either in $I_j$ or has both endpoints excluded: an edge of $X^0_j$
with an endpoint in $\mathcal F_B$ has its other endpoint among the neighbors
of $\mathcal F_B$. As $C$ avoids the excluded vertices, $C\cap X_j=\varnothing$
and the only edges of $X_j$ meeting $C$ are those of $A\subseteq I_j\subseteq
X_j$; so $(X_j\setminus A)\cup C$ is a matching. No vertex of $A\cup C$ is
frozen at the end of the sweep, hence none at the visit. By
Lemma~\ref{dna-lem-search}\ref{dna-it-const} the rows containing a member $e$
of $C$ are the same throughout the sweep, and $e\in I_l$ for each of them. Hence
the donor map is legal. The move was not applied, since otherwise its vertices
would be frozen. So its estimated increase was at most $\gamma$, and its true
increase at most $\gamma+\epsilon(A,C)$, where $\epsilon(A,C)$ is the sum of
$\epsilon_e$ over $A$, $C$, and the donated copies. At the visit $X_j\supseteq
I_j$, $X_j\setminus A\subseteq U_j$, $C\cap U_j=\varnothing$, and $X_l\supseteq I_l$
for every donor $l$. Submodularity of $h$ in the form~\eqref{dna-eq-setmarg}
shows that the removal losses at the visit are at most the losses
$h(I)-h(I\setminus A)$ on the persistent sets, and that the gain of $C$ is at
least $h(C\mid U_j)$. Therefore
\begin{equation}\label{dna-eq-reject}
 h(C\mid U_j)-\sigma P(C)\le
 h(I_j)-h(I_j\setminus A)-\sigma P(A)
 +\sum_{l\ne j}\bigl(h(I_l)-h(I_l\setminus B_l)-\sigma P(B_l)\bigr)
 +\gamma+\epsilon(A,C).
\end{equation}
With $C=\varnothing$ and $A=\{e\}$ we get, for every $e\in I_j$, the
\emph{single-deletion} bound
\begin{equation}\label{dna-eq-single}
 \lambda_j(e):=h(I_j)-h(I_j\setminus\{e\})\ge\sigma P(e)-\gamma-\epsilon_e .
\end{equation}

\emph{Increments.} List each $I_j$ in a fixed order and let $\kappa_j(e)$ be the
increment of $h$ when $e$ is added to the members of $I_j$ before it, so that
$\sum_{e\in I_j}\kappa_j(e)=h(I_j)$. By submodularity $\lambda_j(e)\le\kappa_j(e)$,
and for every $A\subseteq I_j$,
$h(I_j)-h(I_j\setminus A)\le\sum_{e\in A}\kappa_j(e)$ (remove the members of
$A$ in the fixed order and compare each loss with the corresponding increment).
In particular, by~\eqref{dna-eq-single} each negative increment satisfies
$[\kappa_j(e)]_-\le\gamma+\epsilon_e$, so
\begin{equation}\label{dna-eq-negincr}
 \sum_{e\in I_j}[\kappa_j(e)]_-\le M\gamma+\sum_e\epsilon_e\le\frac{D}{H^3}+\frac{48rD}{p^2},
\end{equation}
using $|\mathcal L_B|\le M$.

\emph{The comparator in row $j$.} Call the edges of $O'\cap I_j$ \emph{common}.
The remaining edges of $O'$ and $I_j$ form vertex-disjoint alternating paths and
cycles. On a path with comparator edges $e_1,\dots,e_s$ in order, choose an
offset $o$ uniformly from $\{0,\dots,2K-1\}$ and cut between $e_i$ and $e_{i+1}$
whenever $i\equiv o\pmod{2K}$; on a cycle with $s\le2K$ comparator edges, use the
whole cycle as one group; on a cycle with $s>2K$ comparator edges, cut it into
$\lceil s/(2K)\rceil$ runs of consecutive comparator edges of length at most
$2K$, rotated by a uniform offset. Each run $C$ is a \emph{group}; its set $A$
of adjacent edges of $I_j$ satisfies the hypotheses above. A noncommon edge of
$I_j$ adjacent to some comparator edge is removed by one or two groups, and by
two only if a cut separates its two neighboring comparator edges, which happens
with probability at most $1/(2K)+1/s<1/K$. A noncommon edge of $I_j$ adjacent
to no comparator edge is called \emph{isolated}. For each capped comparator
edge we choose its donor uniformly among the $k$ rows containing it,
independently.

Now telescope $g_j$ over the groups and the common edges in any order, with
increments $\Ex{f(Y\mid S\cup R_\sigma(U_j)\cup Y_{\rm prev})}$ for the
current piece $Y$ and the earlier pieces $Y_{\rm prev}$. For a group $C$, by~\eqref{dna-eq-setmarg}
and Lemma~\ref{dna-lem-product}\ref{dna-it-ray},
\[
 \sigma\,\Ex{f(C\mid S\cup R_\sigma(U_j)\cup Y_{\rm prev})}\le
 \sigma\,\Ex{f(C\mid S\cup R_\sigma(U_j))}\le\Ex{f(R_\sigma(C)\mid S\cup
 R_\sigma(U_j))}=h(C\mid U_j),
\]
where we used $C\cap U_j=\varnothing$. For a common edge $e$, the increment
vanishes when the sparse bit of $e$ in $R_\sigma(U_j)$ is present. On the
independent event that it is absent, the context contains $S\cup
R_\sigma(I_j\setminus\{e\})$ and not $e$, unless $e\in S$, in which case both
marginals below vanish; hence by submodularity and~\eqref{dna-eq-hstep}
\[
 \sigma\,\Ex{f(e\mid S\cup R_\sigma(U_j)\cup Y_{\rm prev})}\le
 (1-\sigma)\,\sigma\,\Ex{f(e\mid S\cup R_\sigma(I_j\setminus\{e\}))}
 =(1-\sigma)\lambda_j(e).
\]
A dense copy of $e$ in $S$ is kept in both contexts in this comparison.

Sum~\eqref{dna-eq-reject} over the groups of row $j$, add
$0\le\lambda_j(e)-\sigma P(e)+\gamma+\epsilon_e$ from~\eqref{dna-eq-single} for
the isolated edges, and combine with the telescoped bound. Every edge of $I_j$
then has its price subtracted at least once (donor prices are dropped,
being nonnegative), and we obtain
\[
 \sigma\bigl(g_j-P(O')\bigr)\le\sum_{e\in I_j}c_j(e)\kappa_j(e)
 +\sum_{l\ne j}\sum_{e\in B_{l\leftarrow j}}\kappa_l(e)-\sigma P(I_j)
 +\mathrm{err}_j ,
\]
where $c_j(e)$ is the number of groups removing $e$ if $e$ is noncommon and not
isolated, $c_j(e)=1$ if $e$ is isolated, and $c_j(e)=1-\sigma$ if $e$ is common;
$B_{l\leftarrow j}$ is the multiset of edges that row $j$ borrows from row $l$;
and $\mathrm{err}_j$ collects at most $2M$ terms $\gamma$ and the errors
$\epsilon_e$, each with multiplicity at most $3+m$.

\emph{Averaging over rows.} Take expectations over the cuts and donors and
average over $j$. A borrowed edge $e$ is a comparator edge that belongs to $k$ rows,
and it is common in each of them. Each of the $m-k$ rows not containing it has
$e\in O'\setminus I_j$, so $e$ lies in exactly one of its groups and is borrowed
once, from a uniformly random owner. Hence the expected number of times row
$l$ lends $e$ is $(m-k)/k$, and the total expected coefficient of
$\kappa_l(e)$ is $1-\sigma+(m-k)/k\le1$ by
Lemma~\ref{dna-lem-numbers}\ref{dna-it-num-exch}. Every other coefficient has
expectation in $[0,1+1/K]$. If a coefficient $\bar c\in[0,1+1/K]$ multiplies
$\kappa$, then $\bar c\kappa\le(1+1/K)(\kappa+[\kappa]_-)$. Hence
\[
 \frac1m\sum_j\sigma\bigl(g_j-P(O')\bigr)\le\frac1m\sum_j\Bigl((1+1/K)h(I_j)
 +(1+1/K)\sum_{e\in I_j}[\kappa_j(e)]_--\sigma P(I_j)+\Ex{\mathrm{err}_j}\Bigr).
\]
By~\eqref{dna-eq-negincr}, $M\gamma=D/H^3$, and $\sum_e\epsilon_e\le48rD/p^2$,
the error terms are at most $3.01D/H^3+(m+6)48rD/p^2\le4D/H^3$, which proves the
first claim. For $O'=\varnothing$ every edge is isolated; summing~\eqref{dna-eq-single}
over $I_j$ gives $\sigma P(I_j)\le h(I_j)+M\gamma+\sum_e\epsilon_e$, so that
$h(I_j)\ge-2D/H^3$ and $\sigma P(I_j)\le(1+1/K)h(I_j)+4D/H^3$.
\end{proof}

\subsection{Two histories and an upper bound}\label{dna-sec-upper}

The analysis compares two histories. The \emph{full history} contains all
entries of the path, including the sparse entries of $U_B\setminus I_B$ and lost
entries; it is what the estimates of later blocks refer to, and its full sample $Z$
is what the optimum is compared with. The extraction can only reproduce a
\emph{reduced history} built from the retained matchings $J_B$. This
subsection shows that the difference is small and proves an upper bound on
$\Ex{f(O\cup Z)}$ for an optimal matching $O$.

For a block $B$ whose search was completed, let $u^B_e$ denote the quantity
$u_e$ of that search, and put
\[
 S_\ast=\sum_Bh_B(J_B),\qquad P_\ast=\sum_BP_B(J_B).
\]
No dense entry after the sparse phase of $B$ touches a vertex of $J_B$, and
prices change only at admissions. Hence the endpoints of $J$ keep their prices
from the end of the dense phase of their block, and $P_\ast$ is the sum of the
final prices of the flagged vertices.

\begin{lemma}\label{dna-lem-twohist}
On a good path, $\sum_B\sum_{e\in U_B\setminus J_B}u^B_e\le10^{-9}D$, the sum
over blocks with a completed search.
\end{lemma}

\begin{proof}
On the searched list, $u^B_e\le\widehat u_e+\epsilon_e\le\Gamma w_e+\epsilon_e\le
\Gamma\omega_B+\epsilon_e$, and $\omega_B\le2^{J_0}D/M\le2H^{c-1}D/M$ at a
nonterminal block of capacity $M$. The set $U_B\setminus I_B$ has at most
$(12K+3)M/H^{2c}$ members, which contribute $O(\Gamma KD/H^{c+1})$ plus error
terms. An edge of $I_B\setminus J_B$ is lost or shares an endpoint with an
entry of a later block. The lost ones contribute at most $\Gamma
W_{\rm loss}\le\Gamma rD$ plus error terms. Every identity with an entry in a
later block belongs to the input of some later block, and by induction over the
levels every such input is contained in $\mathrm{Fw}_B$ together with the
identities inserted at ticks in $(\tau_B,\tau^\ast]$; there are fewer than
$P_B\le M/\Xi$ of the latter, and none for the terminal block. As $I_B$ is a
matching, each of these identities touches at most two of its edges. The
forward list consists of at most $M/H^{2c}$ bypasses and of the heavy pending
entries, whose number times $\omega_B$ is bounded by~\eqref{dna-eq-gap}. Hence
the touched edges of a nonterminal block contribute at most
\[
 2\Gamma\Bigl(\bigl(\Xi^{-1}+H^{-2c}\bigr)2H^{c-1}D+\rho\sum_{e\in\mathcal L_B}w_e+\frac D{H^3}\Bigr)
\]
plus error terms. The light lists of different blocks are disjoint and their
weights sum to at most $2D/p$. Summing over at most $H$ blocks, and bounding
all error terms by $4H\cdot48rD/p^2$ (Lemma~\ref{dna-lem-errors}), the total is at
most $4\Gamma\rho D/p+o_H(1)D\le4\cdot10^{-10}D+o_H(1)D$, by the choice of
$\rho$.
\end{proof}

Adding the members of $U_B\setminus J_B$ to $J_B$ one at a time and
using~\eqref{dna-eq-hstep} and~\eqref{dna-eq-posmarg} for each step shows
$h_B(U_B)\le h_B(J_B)+\sigma\sum_{e\in U_B\setminus J_B}u^B_e$, and similarly for
$I_B$. Lemma~\ref{dna-lem-exchange} with $O'=\varnothing$, applied to the drawn
row, and $P_B(J_B)\le P_B(I_B)$ give on every good path
\begin{equation}\label{dna-eq-pstar}
 \sigma P_\ast\le(1+1/K)S_\ast+10^{-7}D,\qquad S_\ast\ge-10^{-7}D .
\end{equation}

\begin{lemma}\label{dna-lem-upperF}
On a good path, $F\le f_0+G+S_\ast+10^{-7}D$.
\end{lemma}

\begin{proof}
Expand $F$ over the entries in history order. The dense entries contribute at
most $p\sum_em^+_e\le G+pE_d$. Consider the sparse entries of a block $B$,
appended after its search. The full sample before them contains the surviving
sample $S_B$ of the search under the natural coupling. An identity of $U_B$
can be present in that full sample only through its dense entry, which was
surviving at the search and is therefore present in $S_B$ as well. Hence
by~\eqref{dna-eq-setmarg} the sparse entries of $B$ contribute at most
$\Ex{f(R_\sigma(U_B)\mid S_B)}=h_B(U_B)\le
h_B(J_B)+\sigma\sum_{e\in U_B\setminus J_B}u^B_e$. Lemmas~\ref{dna-lem-excess}
and~\ref{dna-lem-twohist} complete the proof.
\end{proof}

Let $O$ be a matching of maximum value among the matchings of members of the
scale at tick $\tau^\ast$; it is fixed independently of all coins. Every
identity of an optimal matching at time $t$ that is not a member has
$f(e\mid\varnothing)<D/N$, so by submodularity
\begin{equation}\label{dna-eq-Orestrict}
 f(O)\ge\OPT-\frac{nD}{2N}.
\end{equation}
For a block $B$ with a completed search, let $O'_B$ consist of the edges of
$O\cap\mathcal L^\circ_B$ whose dense entry is surviving at tick $\tau^\ast$ and
that avoid the excluded vertices of $B$. It is determined before the row draw
of $B$, since the losses are determined by the update sequence. Let
$\Delta_{B,j}$ be the quantity $\Delta_j$ of Lemma~\ref{dna-lem-exchange} for
$O'=O'_B$, and let $\Phi$ be the sum of all final prices.

\begin{lemma}\label{dna-lem-upper}
On a good path that is not stopped, with $Z$ the full sample of the path,
\begin{equation}\label{dna-eq-up}
 \Ex{f(O\cup Z)}\le f_0+G+\Phi-P_\ast+\Bigl(1+\frac{1+1/K}{\sigma}\Bigr)S_\ast
 +10^{-6}D+\frac1\sigma\sum_B\Delta_{B,j(B)} .
\end{equation}
\end{lemma}

\begin{proof}
\emph{Every member is accounted for.} We claim that each member $e$ at tick
$\tau^\ast$ satisfies exactly one of: (i) $e$ has a dismissal record at a block
of the path; (ii) $e$ has a lost dense entry; (iii) $e$ belongs to the light
list of a block of the path and its dense entry is surviving. We show by
induction on $\ell$ that a member satisfying none of (i)--(iii) with respect to
the blocks above level $\ell$ either belongs to the input of the block of
level $\ell$ and has been present since $\tau_\ell$, or was last inserted at a
tick in $(\tau_\ell,\tau^\ast]$. For $\ell=0$ this is the definition of the root
input. If $e$ belongs to the input of level $\ell$ and is not dismissed or
settled there, it is bypassed or heavy, hence in $\mathrm{Fw}_\ell$, and it
belongs to the input of level $\ell+1$ because it was not deleted. If $e$ was
last inserted at a tick in $(\tau_\ell,\tau_{\ell+1}]$, then it has no
surviving entry above level $\ell+1$, so it is not stopped there, and it
belongs to the input of level $\ell+1$. Since $\tau_\lambda=\tau^\ast$ and the terminal
block dismisses or admits every fresh input identity and settles every pending
one, the claim follows.

\emph{Increments.} Order $O$ so that each set $O'_B$ is contiguous, and let
$O_{<e}$ denote the edges of $O$ before $e$. Then $\Ex{f(O\cup Z)}-F$ is the
sum of the expected increments of the members of $O$ (taken group by group for
the sets $O'_B$). For an individual edge $e$ the increment is at most
$\Ex{[f(e\mid Z\cup O_{<e})]_+}$, which is at most $m_e^+$ if $e$ has a dense
entry. Put $v_e=[f(e\mid O_{<e})]_+$; by~\eqref{dna-eq-posopt},
$\sum_ev_e\le\OPT\le D$.

(i) If $e=vu$ was dismissed when tested on a surviving sample $S_e$, then
$Y=[f(e\mid Z\cup O_{<e})]_+$ satisfies $Y\le[f(e\mid S_e)]_+$ and $Y\le v_e$.
By Lemma~\ref{dna-lem-trim} its increment is at most $\mathcal
T([f(e\mid S_e)]_+)+2r^2v_e\le D/N+\phi_v+\phi_u+2r^2v_e$, since prices never
decrease. (ii) A member with a lost dense entry contributes at most
$w_e+(m^+_e-w_e)_+$. (iii) Let $e$ be in the light list of $B$. If
$P_B(e)>\omega_B$, its increment is at most $w_e+(m^+_e-w_e)_+\le P_B(e)+(m^+_e-w_e)_+$.
If $\widehat u_e>\Gamma w_e$, it is at most $w_e+(m^+_e-w_e)_+$, and the weights of
all such members sum to at most $10^{-11}D$: indeed $\Gamma
w_e<\widehat u_e\le u^B_e\le\Ex{[f(e\mid Y_{<e})]_+}$, where $Y$ samples with
probability $p$ the dense entries surviving at $\tau^\ast$ (all of which were
surviving at the search), and Lemma~\ref{dna-lem-product} bounds the sum of the
right side by $F/(p(1-p)(1-d))\le2F/p\le6D/p^2$. If $e$ is searched but touches an excluded
vertex of $B$, its increment is at most $\omega_B+(m^+_e-w_e)_+$; there are
$O(M/H^{2c})$ such edges, contributing $O(H^{-c-1}D)$ per block.

(iv) For the group $O'_B$, the full sample $Z\cup O_{<O'_B}$ contains
$S_B\cup R_\sigma(U_{j(B)})$ under the natural coupling, and a member of
$O'_B$ present in the larger set is present in the smaller one: its dense
entry is surviving and hence in $S_B$, its only sparse entry is in
$R_\sigma(U_{j(B)})$, and the other edges of $O$ are different identities. By~\eqref{dna-eq-setmarg}
the increment is at most $g_{j(B)}$, and by the definition of $\Delta_{B,j}$,
\begin{align*}
 g_{j(B)}-P_B(O'_B)&=\frac{\Delta_{B,j(B)}}\sigma+\frac{1+1/K}\sigma h_B(I_B)-P_B(I_B)\\
 &\le\frac{\Delta_{B,j(B)}}\sigma+\frac{1+1/K}\sigma h_B(J_B)-P_B(J_B)
 +2\sum_{e\in I_B\setminus J_B}u^B_e .
\end{align*}

\emph{Summing.} The prices charged in (i), (iii), and (iv) are endpoint prices of
distinct edges of the matching $O$, so they sum to at most $\Phi$. The
remaining terms are at most $nD/(2N)+2r^2D+W_{\rm loss}+2E_d+10^{-11}D+O(H^{-c})D$
and the sums controlled by Lemma~\ref{dna-lem-twohist}. With
Lemma~\ref{dna-lem-upperF}, (G3), and Lemma~\ref{dna-lem-excess}, all errors
together are at most $10^{-6}D$ for large $H$.
\end{proof}

\subsection{The linear packing}\label{dna-sec-packing}

\begin{lemma}\label{dna-lem-packing}
Let a history be given with its final profiles, and flag an arbitrary set of
vertices. The linear program of Section~\ref{dna-sec-extract-alg}, over all dense
entries of the history, has optimal value at least
\[
 aG+a\sum_{v\ \text{unflagged}}\phi_v .
\]
\end{lemma}

\begin{proof}
\emph{The dual.} With a dual price $\varpi_{vh}\ge0$ for each capacity constraint,
the dual objective is
\[
 \sum_{v,h}(1-10^{-6})c_{vh}d_{vh}\varpi_{vh}+\sum_{e=vu}\sum_{h,k}p\,c_{vh}c_{uk}
 \bigl(w_e-\varpi_{vh}-\varpi_{uk}\bigr)_+ ,
\]
and by linear programming duality it suffices to show that some optimal dual
solution has value at least the claimed bound. Fix an optimal primal solution
$x$ and an optimal dual solution $\varpi$. We first show that at every flagged
vertex the prices $\varpi_{vh}$ are nonincreasing along the resources ordered by
increasing rate, $Q_1,\dots,Q_{256}$, final. Suppose that $h$ precedes $h'$ and
$\varpi_{vh}<\varpi_{vh'}$. By complementary slackness, resource $h'$ is tight, so its
load $(1-10^{-6})c_{vh'}d_{vh'}$ is positive. Whenever $x^{h'k}_e>0$, the
reduced cost $w_e-\varpi_{vh'}-\varpi_{uk}$ is nonnegative, so $w_e-\varpi_{vh}-\varpi_{uk}>0$
and complementary slackness forces $x^{hk}_e=p\,c_{vh}c_{uk}$. Summing over the
pairs $(e,k)$ with $x^{h'k}_e>0$, the load of $h$ divided by $c_{vh}$ is at least
the load of $h'$ divided by $c_{vh'}$, that is,
$(1-10^{-6})d_{vh}\ge(1-10^{-6})d_{vh'}$, contradicting $d_{vh}<d_{vh'}$.

\emph{Credits.} For a resource $h$ of $v$ define $\chi_h(\alpha)=1/P(\alpha)$
for the ordinary resource, and
$\chi_h(\alpha)=|Q\cap[P(\alpha),1]|/P(\alpha)$ if $h$ is the interval $Q$. Each
$\chi_h$ is nonnegative and nonincreasing in $\alpha$. Let
$\Sigma_h(\alpha)=a\delta\sum_{\alpha'<\alpha}\chi_h(\alpha')$, the sum over
grid levels $\alpha'\in\{0,\delta,\dots\}$ below $\alpha$, and define the
\emph{credit} of $h$ with respect to a profile $\alpha_v$ as
\[
 \mathrm{Cr}_h(\alpha_v)=\int_0^{\varpi_{vh}}\Sigma_h(\alpha_v(s))\,ds .
\]
We claim $\Sigma_h(\bar\alpha)\le(1-10^{-6})c_{vh}d_{vh}$, so that every credit is at
most the capacity term $(1-10^{-6})c_{vh}d_{vh}\varpi_{vh}$ of the dual. Since
$\chi_h$ is nonincreasing, the left Riemann sum $\Sigma_h(\bar\alpha)$ is at most
$a\delta\chi_h(0)+a\int_0^{\bar\alpha}\chi_h(\alpha)\,d\alpha$. For the ordinary
resource this is $a\delta/b+\frac a\zeta\log\frac{1-b}b$, which is at most
$1-10^{-6}$ by Lemma~\ref{dna-lem-numbers}\ref{dna-it-num-ord}. For the final
interval $\chi_h\le b/P$, which gives at most $b(1-10^{-6})$. For $Q=Q_h$, the
substitution $y=b+\zeta\alpha$ gives
\[
 a\int_0^{\bar\alpha}\frac{|Q\cap[P(\alpha),1]|}{P(\alpha)}\,d\alpha
 =\frac a\zeta\int_b^{1-b}\frac{|Q\cap[y,1]|}{y}\,dy
 =\frac a\zeta\int_Q\log\frac xb\,dx ,
\]
and $a\delta\chi_h(0)\le a\delta q/b$; Lemma~\ref{dna-lem-numbers}\ref{dna-it-num-int}
gives the claim.

\emph{Potential.} Consider the potential
$\Psi=\sum_{v,h}\mathrm{Cr}_h(\alpha_v)-a\sum_{v\text{ unflagged}}\phi_v$ along
the history, starting at zero with zero profiles. It suffices to show that
each admission of an entry $e=vu$ with weight $w$ increases $\Psi$ by at least
$apw$ minus the dual term $\sum_{h,k}p\,c_{vh}c_{uk}(w-\varpi_{vh}-\varpi_{uk})_+$ of
$e$. Summing over the admissions then shows that the dual objective is at least
$\sum_{v,h}\mathrm{Cr}_h+\sum_e(\text{dual term of }e)\ge aG+a\sum_{v\text{
unflagged}}\phi_v$.

Since $\Sigma_h$ is nondecreasing, the nonincreasing rearrangement maximizes
$\int_0^{\varpi_0}\Sigma_h(\alpha(s))\,ds$ among profiles with the same distribution,
for every $\varpi_0\ge0$, while $\phi_v$ depends only on the distribution. Hence it
suffices to bound the increase of $\Psi$ for the profile before rearrangement.
Refine the partition of $(0,w)$ in the update so that no $\varpi_{vh}$ lies inside
an interval at $v$ and no $\varpi_{uk}$ lies inside the corresponding reflected
interval at $u$, and raise the prescribed fraction on each piece; the
distribution of the result is unchanged. Consider a position $s$ with
values $\alpha=\alpha_v(s)$ and $\alpha'=\alpha_u(w-s)$, not skipped. Per unit length,
raising a fraction $pP(\alpha)/(a\delta)$ of the profile of $v$ from $\alpha$ to
$\alpha+\delta$ increases the credit of every resource $h$ with $\varpi_{vh}>s$ by
$pP(\alpha)\chi_h(\alpha)$. If $v$ is flagged, the covering resources (those with
$\varpi_{vh}>s$) form an initial segment of the order by the monotonicity shown
above; their intervals form $[b,x)$ for some $x\in[b,1]$, and their credits
increase by $p\,|[b,x)\cap[P(\alpha),1]|=p(x-P(\alpha))_+$ per unit length. If
$v$ is unflagged, the credit increases by $p$ if the ordinary resource covers
$s$ and by $0$ otherwise, and $a\phi_v$ increases by $a\delta\cdot
pP(\alpha)/(a\delta)=pP(\alpha)$; with $x=1$ or $x=0$ accordingly, the net change
is $p(x-P(\alpha))$. In both cases the uncovered resources of $v$ have total
mass $1-x$. Define $y$ in the same way at $u$ and position $w-s$. Since
$(w-\varpi_0-\varpi_1)_+$ is the measure of the positions $s\in(0,w)$ with $s\ge\varpi_0$ and
$w-s\ge\varpi_1$, the dual term of $e$ equals $p\int_0^w(1-x(s))(1-y(s))\,ds$, up to
the boundary convention, which has measure zero. Per unit length, the
increase of $\Psi$ plus the dual term is therefore at least
\[
 p\bigl[(x-P(\alpha))+(y-P(\alpha'))+(1-x)(1-y)\bigr]
 =p\bigl[1-P(\alpha)-P(\alpha')+xy\bigr]\ge p\bigl(1-P(\alpha)-P(\alpha')\bigr).
\]
On skipped positions $\Psi$ does not change, the dual term is nonnegative, and
$1-P(\alpha)-P(\alpha')\le0$. Integrating over $s\in(0,w)$ and using the
admission condition as in Lemma~\ref{dna-lem-prices} gives at least $apw$.
\end{proof}

\subsection{A greedy rounding scan and its projections}\label{dna-sec-scan}

This subsection is self-contained. It concerns a simple graph with
nonnegative \emph{envelopes} $\bar s_e$ on its edges, where $\bar s_e\le Cp$ and
$\sum_{e\ni v}\bar s_e\le C$ for every vertex $v$. Put $R=\eta^{-2}$ and assume
$Cp\le1/(16R)$. Assign the edges one at a time to
$G_0=\lceil32CR\rceil$ \emph{groups} so that, within each group, the envelopes
at every vertex sum to at most $1/(8R)$: an edge $vu$ fits into a group in
which the envelope sums at $v$ and at $u$ total at most $2C/G_0\le1/(16R)$, and
such a group exists by averaging. Order the edges group by group, in any fixed
order within a group. This order depends only on $\bar s$.

\paragraph{The scan.}
Let $0\le z_e\le\bar s_e$ with $\sum_{e\ni v}z_e\le1$ for every $v$. Remove the
edges with $z_e=0$. For $e=vu$ put
\[
 q_v(e)=1-(1-\eta)\sum_{l<e,\ l\ni v}z_l,\qquad
 \psi_e=\frac{(1-\eta)z_e}{q_v(e)q_u(e)} .
\]
In the fixed order, \emph{attempt} each edge independently with probability
$\psi_e$, and select it if it is attempted and both endpoints are free. The
output is a matching. Since $q_v(e)\ge\eta$, we have $\psi_e\le Rz_e\le RCp\le1/16$,
the values $\psi_e$ at a vertex sum to at most $R$, and within a group they sum
to at most $1/8$ at each vertex.

More generally, a \emph{$\psi$-scan} is the same greedy procedure for an
arbitrary subset of the edges, in the fixed order, with attempt probabilities
$\psi_e\le RCp$ such that the sums at each vertex are at most $R$ overall and
at most $1/8$ within each group. Restricting a $\psi$-scan to a subset of edges
gives a $\psi$-scan. In this subsection, $C_1,C_2,\dots$ denote constants that
depend only on $C$ and $\eta$.

\paragraph{Sequence sums.}
For an edge $e$ of a $\psi$-scan, let $\Pi^+(e)$ be the sum, over all sequences
$e=e_0<e_1<\dots<e_l$ ($l\ge0$) of edges in which consecutive edges share a
vertex, of $\prod_{i=1}^l\psi_{e_i}$; define $\Pi^-(e)$ in the same way for
decreasing sequences. Then $\Pi^\pm(e)\le C_2=(4/3)^{G_0}$. Indeed, the edges
of one group that share a vertex with a given edge have total weight at most
$1/4$. A sequence leaves a group forever once it moves on, so the sum over
sequences from $e$ that use only groups from $g$ onward is at most $4/3$ times
the corresponding sum from $g+1$ onward: either the sequence avoids group $g$,
or it spends a run of $i\ge1$ steps there, of total weight at most $4^{-i}$.

\begin{lemma}\label{dna-lem-var}
Consider a $\psi$-scan, and let $\tau_v\in\{1,2,\dots\}\cup\{\infty\}$ be the
position of the edge selected at $v$. Let $\mathcal L$ be a function of the
vector $(\tau_v)_v$ that changes by at most $c_v\ge0$ when only the
coordinate $\tau_v$ changes. Then $\operatorname{Var}\mathcal L\le
2RC_2^2\sum_vc_v^2$.
\end{lemma}

\begin{proof}
Expose the attempt indicators $\mathcal A_1,\mathcal A_2,\dots$ in order. The
martingale difference at edge $i$ equals $(\mathcal A_i-\psi_i)(\varphi_1-\varphi_0)$,
where $\varphi_a$ is the conditional mean of $\mathcal L$ given the earlier
indicators and $\mathcal A_i=a$. Couple the two continuations through the same
later indicators. If the selection of an edge $e'$ differs between them, then $e'=i$, or
$e'$ is attempted and shares a vertex with an earlier edge whose selection
differs. Hence $e'$ ends a sequence from $i$ whose edges after $i$ are all
attempted. Every changed coordinate $\tau_v$ belongs to an endpoint of such an
edge, so $|\varphi_1-\varphi_0|\le\sum_Pa_Pc(P)$, the sum over sequences $P$
from $i$, where $a_P$ is the product of $\psi$ over the edges of $P$ after $i$
and $c(P)$ is the sum of $c_x+c_y$ over the last edge $xy$ of $P$. By
Cauchy--Schwarz and $\sum_Pa_P\le C_2$,
\[
 \operatorname{Var}\mathcal L\le\sum_i\psi_i\Bigl(\sum_Pa_Pc(P)\Bigr)^2
 \le C_2\sum_i\psi_i\sum_Pa_Pc(P)^2 .
\]
Grouping the sequences by their last edge $e'=xy$ and reading them backwards,
the right side is $C_2\sum_{e'}\psi_{e'}\Pi^-(e')(c_x+c_y)^2\le2C_2^2\sum_{e'}\psi_{e'}(c_x^2+c_y^2)$,
which is at most $2RC_2^2\sum_vc_v^2$.
\end{proof}

For a $\psi$-scan with output $\mathcal A$ and a vertex $v$, let
$\mathcal A_{-v}$ be the output of the same $\psi$-scan restricted to the edges
not containing $v$, and let $\mathrm{pr}_v(\mathcal A)$ be $\mathcal A$ without its
edge at $v$. For a set $\Sigma$ of vertices, $\mathcal A_{-\Sigma}$ and
$\mathrm{pr}_\Sigma$ are defined in the same way. We write $d_{\rm TV}$ for total
variation distance.

\begin{lemma}\label{dna-lem-del}
For every $\psi$-scan, every vertex $v$, and all distinct vertices $v,u$,
\begin{align*}
 d_{\rm TV}\bigl(\mathrm{pr}_v(\mathcal A),\mathcal A_{-v}\bigr),\
 d_{\rm TV}\bigl(\mathcal A\mid v\text{ free},\ \mathcal A_{-v}\bigr)&\le C_3\sqrt p,\\
 d_{\rm TV}\bigl(\mathrm{pr}_{\{v,u\}}(\mathcal A),\mathcal A_{-\{v,u\}}\bigr),\
 d_{\rm TV}\bigl(\mathcal A\mid v,u\text{ free},\ \mathcal A_{-\{v,u\}}\bigr)&\le C_4\sqrt p .
\end{align*}
\end{lemma}

\begin{proof}
For a matching $A$ avoiding $v$, let $\tau_x=\tau_x(A)$ denote positions in
$A$ and put $W_{<i}(A)=\prod_{l=vx,\,l<i}(1-\psi_l)^{\1[\tau_x>l]}$ and
$W(A)=W_{<\infty}(A)$. The probability of a given output is the product, over
the edges in order, of $\psi_l$ for selected edges, of $1-\psi_l$ for unselected
edges with both endpoints free at their turn, and of $1$ for blocked edges.
Comparing the scan with its restriction edge by edge gives
$\Prb[\mathrm{pr}_v(\mathcal A)=A]=\Prb[\mathcal A_{-v}=A]\cdot\mathcal L(A)$,
where
\[
 \mathcal L(A)=W(A)+\sum_{i=vw}\psi_iW_{<i}(A)\,\1[\tau_w=\infty]
 \prod_{l=wx,\ l>i,\ x\ne v}(1-\psi_l)^{-\1[\tau_x>l]} .
\]
The first term is the outcome $A$ with $v$ free. The term for $i=vw$ is the
outcome $A\cup\{i\}$: it requires $w$ to be free in $A$, the failure of the earlier
edges at $v$ whose other endpoint is free, and the success of $i$; the later
edges at $w$ are blocked in the full scan, while in the restriction they need
to fail. Thus $\Ex{\mathcal L(\mathcal A_{-v})}=1$ and
$d_{\rm TV}=\frac12\Ex{|\mathcal L-1|}\le\frac12\sqrt{\operatorname{Var}\mathcal L}$.

Every product above is at most $e^{2R}$, since $-\log(1-y)\le2y$ for $y\le1/2$.
Extend $\mathcal L$ to all vectors of positions by the same formula. Changing
$\tau_x$ alone changes $W$ by at most $\psi_{vx}$, changes the term $i=vx$ by at
most $e^{2R}\psi_{vx}$, and changes the term $i=vw$, $w\ne x$, by at most
$e^{2R}\psi_{vw}(\psi_{vx}+2\psi_{wx})$, where absent edges have $\psi=0$.
Hence $c_x\le3Re^{2R}(\psi_{vx}+\sum_w\psi_{vw}\psi_{wx})$, so $\max_xc_x=O(p)$
and $\sum_xc_x=O(1)$, and Lemma~\ref{dna-lem-var} gives $\operatorname{Var}\mathcal
L=O(p)$. Conditioning on $v$ free gives the density $W/\Ex W$ with respect to
$\mathcal A_{-v}$; since $\Ex W\ge\prod_{l\ni v}(1-\psi_l)\ge e^{-2R}$ and $W$
satisfies the same coordinate bounds, the second distance is also
$O(\sqrt p)$.

For two vertices, the unconditional claim follows by applying the one-vertex
result to $v$ in $\mathcal A$ and to $u$ in $\mathcal A_{-v}$, since projection
does not increase total variation. For the conditional one, the law $\mu$ of
$\mathcal A$ given $v$ free is within $C_3\sqrt p$ of the law $\nu$ of
$\mathcal A_{-v}$, and whether $u$ is free is a function of the matching. Both
$\mu$ and $\nu$ give this event probability at least $e^{-4R}$, because it
contains the event that all edges at $v$ and $u$ fail. Conditioning on an event
of probability at least $\epsilon_0$ multiplies the distance by at most
$2/\epsilon_0$. Finally apply the one-vertex conditional result to $u$ in
$\mathcal A_{-v}$.
\end{proof}

\begin{lemma}\label{dna-lem-scan}
Let $\mathcal A$ be the output of the scan with weights $z$ and let $e=vu$ with
$z_e>0$.
\begin{enumerate}[label=(\alph*)]
\item\label{dna-it-cal} $\Prb[e\in\mathcal A]=(1+\vartheta)(1-\eta)z_e$ with
$|\vartheta|\le C_5\sqrt p$.
\item\label{dna-it-proj} Let $\mathcal A^{\rm ref}$ be the output of the scan with
weights $z$ restricted to the edges that avoid $v$ and $u$, with $q$ and $\psi$
computed afresh from these weights, in the same order. Then
$\mathrm{pr}_{\{v,u\}}(\mathcal A)$ is within $C_6\sqrt p$ of $\mathcal A^{\rm ref}$ in
total variation, both unconditionally and conditionally on $e\in\mathcal A$.
\end{enumerate}
\end{lemma}

\begin{proof}
\ref{dna-it-cal} First, in every $\psi$-scan, for distinct $v,u$,
\begin{equation}\label{dna-eq-pairfree}
 \bigl|\Prb[v,u\text{ free}]-\Prb[v\text{ free}]\Prb[u\text{ free}]\bigr|\le C_7\sqrt p .
\end{equation}
Indeed, by Lemma~\ref{dna-lem-del} the two probabilities
\[
 \Prb[u\text{ free}\mid v\text{ free}]\quad\text{and}\quad
 \Prb[u\text{ free in }\mathrm{pr}_v(\mathcal A)]
\]
are within $C_3\sqrt p$ of $\Prb[u\text{ free in }\mathcal A_{-v}]$, and the latter event differs from
``$u$ free in $\mathcal A$'' only when $vu$ is selected, which has probability at
most $RCp$.

Let $m_l=\Prb[l\in\mathcal A]$ and $t_l=(1-\eta)z_l$, so that $q_v(e)=1-\sum_{l<e,\,l\ni
v}t_l$ and $t_e=\psi_eq_v(e)q_u(e)$. The probability that $v$ is free before $e$
is exactly $1-\sum_{l<e,\,l\ni v}m_l$. Applying~\eqref{dna-eq-pairfree} to the scan
restricted to the edges before $e$, and using $|xy-x'y'|\le|x-x'|+|y-y'|$ on
$[0,1]$, we get for $\epsilon_l=|m_l-t_l|/\psi_l$
\[
 \epsilon_e\le C_7\sqrt p+\sum_{l<e,\ l\cap e\ne\varnothing}\psi_l\epsilon_l .
\]
Iterating along decreasing sequences gives $\epsilon_e\le C_7C_2\sqrt p$, and
$\psi_e\le t_e/\eta^2$ gives the claim.

\ref{dna-it-proj} The unconditional comparison of $\mathrm{pr}_{\{v,u\}}(\mathcal A)$
with the restriction $\mathcal A_{-\{v,u\}}$ (old attempt probabilities) is
Lemma~\ref{dna-lem-del}. Conditionally on $e\in\mathcal A$, the edges before
$e$ form the prefix scan conditioned on $v,u$ free (the attempt at $e$ is
independent), which is within $C_4\sqrt p$ of its restriction away from $v,u$.
After $e$, all edges at $v$ and $u$ are blocked, and the remaining edges are
processed with the same later attempts in both processes as a fixed function
of the projected state, which does not increase the distance.

It remains to replace the old attempt probabilities $\psi_l$ of the
restriction by the recalibrated ones $\psi'_l$. For a remaining vertex $x$ let
$\beta_x=z_{xv}+z_{xu}$ (zero for absent edges); then $\sum_x\beta_x\le2$ and
$\max_x\beta_x\le2Cp$. For a remaining edge $l=xy$, the new vacancy factors
exceed the old ones by at most $\beta_x$ and $\beta_y$, and all of them are at
least $\eta$, so $0\le\psi_l-\psi'_l\le\psi_l(\beta_x+\beta_y)/\eta$. For
Bernoulli laws with parameters $\psi\ge\psi'$ and $\psi\le1/2$, the squared
Hellinger distance
$(\sqrt\psi-\sqrt{\psi'})^2+(\sqrt{1-\psi}-\sqrt{1-\psi'})^2$ is at most
$3(\psi-\psi')^2/\psi\le3\psi_l(\beta_x+\beta_y)^2/\eta^2$. Since one minus half
the squared Hellinger distance is multiplicative over independent coordinates,
the squared distance of the attempt vectors is at most the sum,
\[
 \frac3{\eta^2}\sum_{l=xy}\psi_l(\beta_x+\beta_y)^2\le\frac{6R}{\eta^2}\sum_x\beta_x^2
 \le\frac{6R}{\eta^2}\cdot2Cp\cdot2 .
\]
Total variation is at most the Hellinger distance (by Cauchy--Schwarz), and the
output is a function of the attempts.
\end{proof}

\subsection{The extraction lemma}\label{dna-sec-extraction}

Throughout this subsection the path is fixed and good, and expectations are
over the extraction and over the samples of the analysis; the latter are
independent of the extraction. Let $\mathcal D$ be the set of dense entries
that are surviving at tick $\tau^\ast$, in history order, and write $Z_{\rm out}=f(M^{\rm
s}\cup M^{\rm d})$.

\begin{lemma}\label{dna-lem-extract}
On a good path,
\[
 \Ex{Z_{\rm out}}\ge f_0+a(G+\Phi-P_\ast)+S_\ast-pW_{\rm loss}-10^{-8}(D+F),
\]
and consequently
$\Ex{Z_{\rm out}}\ge a(f_0+G+\Phi-P_\ast)+(1-10^{-7})S_\ast-10^{-6}D$.
\end{lemma}

\begin{proof}
\emph{The reduced history.} Let $Y$ contain each $e\in\mathcal D$ independently
with probability $p$, independently of the extraction. The \emph{reduced
history} consists of the entries of $\mathcal D$ (probability $p$) and the
sparse entries of $J$ (probability $\sigma$), in history order. Since every
$e\in J$ belongs to $M^{\rm s}$ independently with probability $\sigma$, the set
$R_0=Y\cup M^{\rm s}$ is a sample of the reduced history. Let $R_{0,<e}$ be the
part of $R_0$ coming from entries before $e$, and
$\mu_e=\Ex{[f(e\mid R_{0,<e})]_+}$ for $e\in\mathcal D$.

The entries of $R_{0,<e}$ are surviving at tick $\tau^\ast$, hence they were
surviving when $e$ was tested, so the surviving sample $S_e$ of that test contains
$R_{0,<e}$ under the natural coupling. By~\eqref{dna-eq-posmarg} and
Lemma~\ref{dna-lem-trim}, $\mu_e\ge\Ex{[f(e\mid S_e)]_+}\ge w_e$. For the sparse
entries of a block $B$, the reduced sample before them is contained in $S_B$,
and an identity of $J_B$ present in $S_B$ is present through its dense entry,
which belongs to $\mathcal D$ and precedes $J_B$. By~\eqref{dna-eq-setmarg} their
expected increment is at least $\Ex{f(R_\sigma(J_B)\mid S_B)}=h_B(J_B)$. For the
dense entries, impose that $e\notin R_0$, an event independent of $R_{0,<e}$
of probability at least $1-d$; on it,
$[f(e\mid R_{0,<e})]_-\le[f(e\mid R_0)]_-$. Summing and adding all identities of
negative marginal to $R_0$,
$p\sum_e\Ex{[f(e\mid R_{0,<e})]_-}\le\frac p{1-d}\Ex{f(R_0)}\le4pF$, where
$\Ex{f(R_0)}\le F/(1-d)$ by Lemma~\ref{dna-lem-product}\ref{dna-it-sub}, since the
reduced history only removes entries. Hence
\begin{equation}\label{dna-eq-R0}
 \Ex{f(R_0)}\ge f_0+p\sum_{e\in\mathcal D}\mu_e+S_\ast-4pF .
\end{equation}

\emph{Replacing the dense bits.} Process $e\in\mathcal D$ in reverse history
order, replacing the indicator of $e\in Y$ by that of $e\in M^{\rm d}$. Before
the step for $e$ the set is $Y_{<e}\cup(\{e\}\cap Y)\cup M^{\rm d}_{>e}\cup M^{\rm
s}$, where $Y_{<e}=Y\cap\mathcal D_{<e}$ and $M^{\rm d}_{>e}=M^{\rm
d}\cap\mathcal D_{>e}$; at the end it is $M^{\rm s}\cup M^{\rm d}$. Let
$K_e=Y_{<e}\cup M^{\rm d}_{>e}\cup(M^{\rm s}\setminus\{e\})$ and
$L_e=f(e\mid K_e)$. The step changes the value by
$(\1[e\in M^{\rm d}]-\1[e\in Y])\1[e\notin M^{\rm s}]L_e$. As $\1[e\in Y]$ is
independent of everything else in this expression and $e\in M^{\rm d}$ implies
$e\notin M^{\rm s}$, the expected loss of the step is
\[
 \Ex{\bigl(p\1[e\notin M^{\rm s}]-\1[e\in M^{\rm d}]\bigr)L_e}
 \le\Ex{\bigl(p-\1[e\in M^{\rm d}]\bigr)[L_e]_+}+\Ex{\1[e\in M^{\rm d}][L_e]_-}.
\]

\emph{Two structural facts.} (1) No edge of $J$ whose sparse entry precedes $e$
touches $e$: such an edge lies in $J_{B'}$ for a block $B'$ before the block
of $e$, and $e$ would be a dense entry of a later block touching it. (2) The
coordinate $y_e$ depends only on the classes of the endpoints of $e$.

\emph{Positive parts.} Fix $e=vu\in\mathcal D$ and condition on $\mathcal G_e$:
the set $Y_{<e}$, all classes, all bits except $\beta_v,\beta_u$, and all
thresholds. By (1), the edges of $M^{\rm s}$ with sparse entries before $e$ are
determined by $\mathcal G_e$; let $M^{\rm s}_{<e}$ denote them and
$\bar m=[f(e\mid Y_{<e}\cup M^{\rm s}_{<e})]_+$. Then $[L_e]_+\le\bar m$, and the
law of $Y_{<e}\cup M^{\rm s}_{<e}$ is that of $R_{0,<e}$, so $\Ex{\bar m}=\mu_e$. Call
$\mathcal G_e$ \emph{stable} if the weights $z_{e'}$ of the edges $e'$ avoiding
$v,u$ are the same for all four values of $(\beta_v,\beta_u)$, and neither $v$
nor $u$ suppresses when $\beta_v=\beta_u=1$. Stability is determined by
$\mathcal G_e$.

If $\mathcal G_e$ is not stable, we bound the loss by $p\bar m\le p\bar m'$ with
$\bar m'=[f(e\mid Y_{<e})]_+$. Otherwise let $M^{\rm s}_{\rm off}$ be the edges of
$M^{\rm s}$ avoiding $v,u$ (determined by $\mathcal G_e$), let $\mathcal A^{\rm
ref}$ be the reference scan of Lemma~\ref{dna-lem-scan}\ref{dna-it-proj} for the
common weights away from $v,u$, and let
\[
 u^{\rm ref}=\Ex{\bigl[f\bigl(e\mid Y_{<e}\cup M^{\rm s}_{\rm off}\cup(\mathcal A^{\rm ref}\cap\mathcal D_{>e})\bigr)\bigr]_+}\le\bar m .
\]
For every value of $(\beta_v,\beta_u)$, removing from $K_e$ the edges at $v$ and $u$
can only increase $[L_e]_+$, and the remaining set is
$Y_{<e}\cup M^{\rm s}_{\rm off}\cup(\mathrm{pr}_{\{v,u\}}(M^{\rm d})\cap\mathcal
D_{>e})$. By Lemma~\ref{dna-lem-scan}\ref{dna-it-proj} and $[L_e]_+\le\bar m$,
$\Ex{[L_e]_+\mid\mathcal G_e}\le u^{\rm ref}+C_6\sqrt p\,\bar m$. If $y_e>0$, the
edge $e$ can be selected only when $\beta_v=\beta_u=1$, which has probability
$d_vd_u$ given $\mathcal G_e$; then $z_e=s_e$, and by
Lemma~\ref{dna-lem-scan}\ref{dna-it-cal} the selection probability is
$(1+\vartheta)(1-\eta)s_e$, which lies in $[(1-2\eta)s_e,s_e]$ for small $p$. Given
the selection, $M^{\rm s}$ and $M^{\rm d}\setminus\{e\}$ have no edge at $v,u$, so $K_e$
equals the set above and the conditional mean of $[L_e]_+$ is at least
$u^{\rm ref}-C_6\sqrt p\,\bar m$. With $y_e=d_vd_us_e\le p$ and $u^{\rm
ref}\le\bar m$ we obtain
\begin{align*}
 \Ex{(p-\1[e\in M^{\rm d}])[L_e]_+\mid\mathcal G_e}&\le
 p\bigl(u^{\rm ref}+C_6\sqrt p\,\bar m\bigr)-(1-2\eta)y_eu^{\rm ref}+y_eC_6\sqrt p\,\bar m\\
 &\le(p-y_e)\bar m+(2\eta+2C_6\sqrt p)\,p\bar m ,
\end{align*}
which also holds if $y_e=0$. By (1) and (2), $y_e$ is independent of $\bar m$,
and $\Ex{y_e}=x_e$. Moreover $\bar m'$ depends only on $Y$, hence is independent
of stability. Using Lemma~\ref{dna-lem-stable} below,
\[
 \Ex{\text{positive part of the loss at }e}\le(p-x_e)\mu_e+(2\eta+2C_6\sqrt p+C_8p)\,p\,\Ex{\bar m'} .
\]
By Lemma~\ref{dna-lem-product}\ref{dna-it-ordered} and~\ref{dna-it-sub},
$\sum_ep\Ex{\bar m'}\le\Ex{f(Y)}/(1-p)\le2F$. Choosing $\eta$ and then $p$ small,
the total positive part is at most $\sum_e(p-x_e)\mu_e+10^{-9}F$.

\emph{Negative parts.} Fix all classes, bits, and thresholds, which fixes the
weights $z$, and all bits of $Y$ other than that of $e$. Removing $e$ from a
scan output that contains it is injective and does not change $L_e$. The ratio
of the probabilities of the two outputs is at most
\[
 \frac{\psi_e}{1-\psi_e}\prod_{e'>e,\ e'\cap e\ne\varnothing}(1-\psi_{e'})^{-1}
 \le2RCp\,e^{4R},
\]
since only the later edges at $v$ and $u$ can become unblocked. In the modified
output $e\notin M^{\rm d}$, and $e\notin M^{\rm s}$ because $\beta_v=\beta_u=1$.
Imposing also $e\notin Y$ costs a factor $1/(1-p)$, since $L_e$ does not depend
on the bit of $e$. On these events $[L_e]_-\le[f(e\mid X)]_-$ for
$X=M^{\rm d}\cup M^{\rm s}\cup Y$. Summing over $e$ and adding the identities of
negative marginal to $X$,
\[
 \sum_e\Ex{\1[e\in M^{\rm d}][L_e]_-}\le\frac{2RCp\,e^{4R}}{1-p}\Ex{f(X)}
 \le10^{-9}(D+F)
\]
for small $p$. Here $f(X)\le f(M^{\rm d}\cup M^{\rm s})+f(Y\setminus(M^{\rm d}\cup M^{\rm s}))$,
the first term is at most $\OPT\le D$, and given the matching the second set is
a product sample of a subvector of the law of $Y$, so its expectation is at most
$\Ex{f(Y)}/(1-p)\le2F$.

\emph{Conclusion.} Combining~\eqref{dna-eq-R0} with the losses,
$\Ex{Z_{\rm out}}\ge f_0+\sum_{e\in\mathcal D}x_e\mu_e+S_\ast-(4p+3\cdot10^{-9})F-10^{-9}D$.
Since $\mu_e\ge w_e$, $x_e\le p$ for lost entries, and the flagged vertices are
those of $J$, Lemma~\ref{dna-lem-packing} gives $\sum_{e\in\mathcal
D}x_e\mu_e\ge a(G+\Phi-P_\ast)-pW_{\rm loss}$. This proves the first bound. For the
second, use $F\le f_0+G+S_\ast+10^{-7}D$ (Lemma~\ref{dna-lem-upperF}),
$G\le2D$, $W_{\rm loss}\le rD$, $1-10^{-8}\ge a$, and
$S_\ast\ge-10^{-7}D$ from~\eqref{dna-eq-pstar}.
\end{proof}

\begin{lemma}\label{dna-lem-stable}
For every $e=vu\in\mathcal D$, the conditioning $\mathcal G_e$ is unstable with
probability at most $C_8p$, where $C_8$ depends only on $C$.
\end{lemma}

\begin{proof}
\emph{Loads.} Fix a vertex $x$, condition on its class, and also fix the classes and
bits of at most two other $J$-edges or unflagged vertices. We claim that
$\Prb[\Lambda_x\ge1-5\cdot10^{-7}]\le C_9p$. If the rate of $x$ is zero, then
$\Lambda_x=0$. Otherwise let $h$ be the resource of $x$. A neighbor $w$ that is
not fixed and not the $J$-partner of $x$ contributes in expectation
$\sum_kc_{wk}\frac{x^{hk}_{xw}}{c_{xh}c_{wk}d_{xh}d_{wk}}d_{wk}=\frac{\sum_kx^{hk}_{xw}}{c_{xh}d_{xh}}$,
so by the capacity constraint these contributions sum to at most $1-10^{-6}$.
The partner and the at most four fixed neighbors contribute at most $5Cp$. The
contributions of the neighbors in different $J$-edges or unflagged are
independent, each group has size at most $2Cp$ and the groups have total mean at most
$C$, so the variance is at most $2C^2p$. Chebyshev's inequality proves the claim for
$p$ small.

\emph{Suppression at $v$ or $u$.} With $\beta_v=\beta_u=1$ and the classes of $v$ and $u$
fixed, the claim shows that $v$ or $u$ suppresses with probability at most $2C_9p$.

\emph{Weights away from $v,u$.} The weight $z_{e'}$ of an edge $e'=xy$ avoiding
$v,u$ depends on $(\beta_v,\beta_u)$ only through the suppression decisions at
$x$ and $y$, and only if $x$ or $y$ is adjacent to $v$ or $u$. As
$(\beta_v,\beta_u)$ varies, $\Lambda_x$ varies within an interval of length at most
$\bar s_{xv}+\bar s_{xu}$ whose upper end is the load with
$\beta_v=\beta_u=1$. The decision at $x$ can differ only if this load is at least
$1-5\cdot10^{-7}$ and the independent threshold $\xi_x$ falls into that
interval, which has probability at most $2\cdot10^6(\bar s_{xv}+\bar s_{xu})$.
By the claim, applied with the classes and bits of the $J$-edges at $v$ and $u$ fixed,
the first event has probability at most $C_9p$. Summing over $x$ gives at most
$C_9p\cdot2\cdot10^6\cdot2C$.
\end{proof}

\subsection{Averaging over the population draws}\label{dna-sec-final}

We return to the setting of Section~\ref{dna-sec-path} and average over the
randomness of the path.

\begin{lemma}\label{dna-lem-nostop}
A good path is not stopped.
\end{lemma}

\begin{proof}
On a stopped good path $G\ge D$ and $\Phi\ge P_\ast$, so by
Lemma~\ref{dna-lem-extract} and~\eqref{dna-eq-pstar},
$\Ex{Z_{\rm out}}\ge(a-2\cdot10^{-6})D>D/4\ge\OPT$ by
Lemma~\ref{dna-lem-numbers}\ref{dna-it-num-final}. But the extraction always returns a
matching of members, which are current edges at time $t$, so $Z_{\rm
out}\le\OPT$, a contradiction.
\end{proof}

On a good path, therefore, Lemmas~\ref{dna-lem-upper} and~\ref{dna-lem-extract}
both apply. Eliminating $f_0+G+\Phi-P_\ast$ between them gives
\[
 \Ex{Z_{\rm out}\mid\text{path}}\ge a\,\Ex{f(O\cup Z)\mid\text{path}}
 +\Bigl(1-10^{-7}-a-\frac{a(1+1/K)}\sigma\Bigr)S_\ast-(1+a)10^{-6}D
 -\frac a\sigma\sum_B\Delta_{B,j(B)} .
\]
The coefficient of $S_\ast$ lies in $(0,1)$ by
Lemma~\ref{dna-lem-numbers}\ref{dna-it-num-exch}, and $S_\ast\ge-10^{-7}D$, so
\begin{equation}\label{dna-eq-pathbound}
 \Ex{Z_{\rm out}\mid\text{path}}\ge a\,\Ex{f(O\cup Z)\mid\text{path}}-2\cdot10^{-6}D
 -\frac a\sigma\sum_B\Delta_{B,j(B)}\qquad\text{on good paths.}
\end{equation}

\begin{lemma}\label{dna-lem-average}
$\Ex{\1[\text{good}]\sum_B\Delta_{B,j(B)}}\le o_H(1)D$.
\end{lemma}

\begin{proof}
On a good path, $|\Delta_{B,j}|\le C_pD$ for every block $B$ and \emph{every}
row $j$, with $C_p=5\Gamma/p$. Indeed, for $W=S\cup R_\sigma(U_j)$,
$f(O'\cup W)-f(W)$ is at most $\sum_{e\in O'}[f(e\mid O'_{<e})]_+\le\OPT\le D$
by~\eqref{dna-eq-posmarg} and~\eqref{dna-eq-posopt}, and at least $-f(W)$; moreover
$\Ex{f(S)}\le F_{\rm pre}/(1-d)\le5D/p$, $|h(X)|\le\max(\Ex{f(S)},\sigma\sum_{e\in
X}u_e)$ for $X\subseteq\mathcal L^\circ_B$, $\sigma\sum_{e\in\mathcal L^\circ_B}u_e\le2\Gamma
D/p+48rD/p^2$, and prices of matchings are at most $\Phi\le2G/a\le16D$
(Lemma~\ref{dna-lem-prices}).

For each level, let $\mathcal E_B\in\mathcal G_B$ be the event that the scheduled
build of that level reaches its row draw and $\max_j|\Delta_{B,j}|\le C_pD$, and put
\[
 \mathcal X_B=\1[\mathcal E_B]\Bigl(\Delta_{B,j(B)}-\frac1m\sum_{j=1}^m\Delta_{B,j}\Bigr),
\]
and $\mathcal X_B=0$ if the build does not reach its draw. Each $\Delta_{B,j}$ is
determined before the draw, which is uniform and independent of $\mathcal G_B$,
so $\Ex{\mathcal X_B\mid\mathcal G_B}=0$ and $|\mathcal X_B|\le2C_pD$. On a good path all
events $\mathcal E_B$ hold, and the row means are at most $4D/H^3$ by
Lemma~\ref{dna-lem-exchange}. Hence
\begin{align*}
 \Ex{\1[\text{good}]\sum_B\Delta_{B,j(B)}}&\le\Ex{\1[\text{good}]\sum_B\mathcal X_B}+\frac{4D}{H^2}
 =-\Ex{\1[\text{bad}]\sum_B\mathcal X_B}+\frac{4D}{H^2}\\
 &\le2HC_pD\cdot\Prb[\text{bad}]+\frac{4D}{H^2},
\end{align*}
which is $o_H(1)D$ by Lemma~\ref{dna-lem-good}.
\end{proof}

\begin{lemma}\label{dna-lem-incl}
Let $Z'$ be the full sample $Z$ of the path if the path is good and
$Z'=\varnothing$ otherwise. Then $\Prb[e\in Z']\le d_\ast=p+\sigma(k+1)/m$ for
every identity $e$, and $\Ex{f(O\cup Z')}\ge(1-d_\ast)f(O)$.
\end{lemma}

\begin{proof}
An identity has at most one dense entry, present in $Z$ with probability $p$
independently of the path. Its sparse entry exists only if $e\in\mathcal
L^\circ_B$ and $e\in U_{j(B)}$ for some block $B$. For each level, the event that
the scheduled build of that level reaches its row draw with $e$ on its
searched list belongs to $\mathcal G_B$, and these events are disjoint over the
levels, because an identity is settled at most once on a path. Given such an
event, $e\in U_{j(B)}$ has conditional probability at most $(k+1)/m$ by
Lemma~\ref{dna-lem-search}\ref{dna-it-cap}, and then its sparse bit is present
with probability $\sigma$. Summing over levels proves the first claim. The
second follows from Lemma~\ref{dna-lem-sampling} applied to the nonnegative
submodular function $X\mapsto f(O\cup X)$.
\end{proof}

The disjointness argument uses the scheduled path for a fixed time; it would
need further care if the time were chosen depending on the algorithm's
behavior.

\begin{proof}[Proof of Theorem~\ref{dna-thm}]
The query bound and the reporting time are Lemma~\ref{dna-lem-queries} and the
paragraph before it, and the high-probability variant follows from the
expectation bound as shown in Section~\ref{dna-sec-scales}. Small $n$ and
$\OPT_t=0$ are trivial. Otherwise fix $t$ and the scale $D$ as above. If the
scale has no member at time $t$, then every edge $e$ of an optimal matching has
$f(e\mid\varnothing)<D/N$, so $\OPT_t\le f_0+nD/(2N)$ by submodularity, and the empty
matching, which is always a candidate, has value $f_0\ge(1-4n/N)\OPT_t$.

Otherwise the output $M_t$ is at least as valuable as the output $Z_{\rm out}$
of the scale $D$ at tick $\tau^\ast$. An aborted path gives value $f_0\ge0$, and
every output is nonnegative, so by~\eqref{dna-eq-pathbound},
Lemma~\ref{dna-lem-average}, and Lemma~\ref{dna-lem-incl},
\begin{align*}
 \Ex{Z_{\rm out}}\ge\Ex{\1[\text{good}]Z_{\rm out}}
 &\ge a\,\Ex{f(O\cup Z')}-a\Prb[\text{bad}]f(O)-2\cdot10^{-6}D-o_H(1)D\\
 &\ge a(1-d_\ast)f(O)-2\cdot10^{-6}D-o_H(1)D .
\end{align*}
By~\eqref{dna-eq-Orestrict}, $D<8\OPT_t$, and $N\ge n^4$, this is at least
$\bigl(a(1-d_\ast)-16\cdot10^{-6}-o_H(1)\bigr)\OPT_t\ge0.18812\,\OPT_t$ for $H_0$
large, by Lemma~\ref{dna-lem-numbers}\ref{dna-it-num-final}. Since
$0.18812>0.1881>1/5.317$, the theorem follows.
\end{proof}

\subsection{Verification of the constants}\label{dna-sec-check}

The ancillary script \texttt{anc/dna\_check.py} (about 4\,KB, no data files)
verifies every item of Lemma~\ref{dna-lem-numbers} in exact rational arithmetic
with Python's \texttt{fractions} module. It computes the rates $\theta_h$ and
$\sigma$ from their definitions, bounds the truncation error of the logarithm
series by $10^{-16}$ on $[b,1-b]$, checks the credit inequalities
\ref{dna-it-num-ord} and~\ref{dna-it-num-int} for all $256$ intervals, the
monotonicity and range of the rates, the bounds $0.335994<\sigma<0.33601$, the
cap inequality $k(1+\sigma)>m$, the exchange inequality $a(1+1/K)<\sigma(1-a-10^{-7})$, and
the final bounds $d<0.337$, $d_\ast<0.25159$, $a-2\cdot10^{-6}>1/4$, and
$a(1-0.25159)-16\cdot10^{-6}>0.18812$. It runs in under a second with
\texttt{python3 -I anc/dna\_check.py} and prints \texttt{all checks passed}. The
computed values are $\sigma=0.3359941\ldots$, $\theta_1=0.00421$,
$\theta_{256}=0.998915$, and $a(1-d_\ast)>0.18815$.

\section{Lower bounds for dynamic algorithms}\label{sec:d-lower}

This section proves Theorem~\ref{thm:dyn-lower}. Throughout, $r=0.258449$ and $T=1-r$.

\paragraph{Model.}
The vertex set is fixed and has $n$ vertices. The graph is initially empty, and each update
inserts or deletes one edge. Before the algorithm draws any random bits, the adversary fixes
the objective and the entire update sequence; the algorithm may even know the sequence in
advance. In the inputs below the union of all edges ever present is a simple bipartite graph,
and every edge is inserted once and deleted at most once. The algorithm learns about $f$ by
specifying a set $A$ of currently present edges, which need not be a matching, and receiving the
exact value $f(A)$. Answers are nonnegative integers of $O(\log n)$ bits. After every update the
algorithm holds a matching $M_t$ of present edges, which it reports without further queries.
Space and computation other than queries are unrestricted. The cost of an execution is its
expected total number of queries divided by the number of updates. For a time $t$ write
$\OPT_t=\max\{f(M):M\text{ a matching of edges present at time }t\}$.

\begin{theorem}\label{thm:dlb-main}
There is an absolute constant $c_\star>0$ such that the following holds for all sufficiently
large $n$. Let $\mathcal A$ be a randomized fully dynamic algorithm such that for every input
of the above form on $n$ vertices and every normalized monotone submodular $f$ with
nonnegative integer values of $O(\log n)$ bits, $\Ex{f(M_t)}\ge r\,\OPT_t$ at every fixed time
$t$. Then on some such input the expected number of queries of $\mathcal A$ divided by the
number of updates is at least
\[
 \exp\Bigl(c_\star\Bigl(\frac{\log\log n}{\log\log\log n}\Bigr)^2\Bigr).
\]
The same holds if monotonicity is dropped and $r$ is replaced by $r'=0.2527572$. In that case
the hard inputs are monotone except on $O(\log n)$ isolated edges, which are present
throughout and are the only edges that can have negative marginal values.
\end{theorem}

Since $1/3.869=0.25846\ldots>r$ and $1/3.956=0.25278\ldots>r'$, an algorithm guaranteeing
$\OPT_t/3.869$ (respectively $\OPT_t/3.956$) also guarantees ratio $r$ (respectively $r'$), so
Theorem~\ref{thm:dlb-main} implies Theorem~\ref{thm:dyn-lower}. The bound exceeds every
power of $\log n$, because the ratio of $(\log\log n/\log\log\log n)^2$ to $\log\log n$ tends to
infinity.
The proof follows Yao's principle: we construct a distribution over inputs on which every
algorithm making few queries earns less than $r$ times the optimum in expectation at a uniformly
random evaluation time.

\paragraph{Roadmap.}
Section~\ref{sec:dlb-overview} explains the construction informally.
Section~\ref{sec:dlb-test} states an inequality for chains of offers, the only place where
the constant $r$ enters; it is verified by computer.
Section~\ref{sec:dlb-walks} realizes the chains by opposite random walks and defines
vertex charges. Section~\ref{sec:dlb-calendar} arranges the trials of many rows in a calendar
with clocks of several speeds. Section~\ref{sec:dlb-tree} builds the update sequence, a
traversal of a tree of hidden scenarios, together with the addresses that decode walks.
Sections~\ref{sec:dlb-local} and~\ref{sec:dlb-objective} define the objective,
Section~\ref{sec:dlb-info} bounds what queries reveal, and Section~\ref{sec:dlb-compare}
compares the optimum with the output and proves the monotone part of
Theorem~\ref{thm:dlb-main}. Section~\ref{sec:dlb-signed} treats nonnegative objectives, and
Section~\ref{sec:dlb-verify} describes the computer verification.

\subsection{Overview}\label{sec:dlb-overview}

\paragraph{Prices set by walks.}
Every vertex follows a fair random walk, stopped at its first \emph{drawdown}, when the position
is $D$ below its running maximum. The first visit to a level $j$ is a \emph{sale} at price
$q^j$, where $q=1+1/D$, and the first visit to the final maximum is the terminal sale. A hidden
matching joins vertices at their terminal sales, and the optimum collects their prices. An edge
chosen without knowledge of the hidden matching joins two vertices that have the same past but,
by construction, take opposite steps from the sale onwards. Exactly one of them stops first. The
loser then starts a new run whose steps agree with the continuing winner's steps. This coupling
lets us bound the price of such an edge, multiplied by a random \emph{grade} that depends on
the next steps, by the average of two vertex charges whose expectations are fixed. Summed
over any matching, the grade-weighted price of wrong edges is at most about the total price
collected by the optimum.

\paragraph{Offers and chains.}
The value of a matching is measured in units of \emph{rows} of features. A row is offered in a
sequence of trials, each reading a block of steps that determines a grade. A trial retires the
row with a probability depending on its grade, and the hidden matching covers the row exactly at
its retirement. Wrong edges reaching the row in a trial with load $x$ leave a fraction about
$1/(1+x)$ uncovered. As observed in the streaming setting, the next trial can be scheduled at
records of the current walk before the current grade is known, which correlates the number of
its exposures with the preceding price. Section~\ref{sec:dlb-test} shows that for a specific
finite family of such schedules, any loads whose grade-weighted mean is at most the retirement
rate leave more than a fraction $T$ of the rows uncovered. Since the optimum covers almost every
row, every matching built from wrong guesses earns less than $r$ times the optimum.

\paragraph{The dynamic realization.}
An algorithm with unlimited memory can remember every edge, so in the dynamic model the
difficulty must come from queries. The update sequence is a depth-first traversal of a tree. At a
node, edges are inserted for every guess of the scenario label at every position; the
traversal then visits one child per scenario and deletes the edges. Correct guesses form the
hidden matchings, and a small random subset of them is \emph{planted}. The oracle only rewards
planted edges, and it sees the planting through Gaussian weights. Each query reveals one linear
measurement per coloring of the edges, and a dimension count shows that a strategy with few
queries reports few planted edges. The objective must let a single row receive edges from
many positions without remembering the positions; we achieve this with addresses whose
modular readings implement an approximate equality test through Chebyshev polynomials.

\paragraph{Antecedents.}
Opposite walks with complementary positions and modular translations are adapted from the
streaming lower bounds of Assadi, Jiang, and Xiang~\cite{ajx1,ajx2}; hidden matchings combined
with later submodular opportunities go back to Feldman et al.~\cite{fnsz}; record prices, retiring
rows of features and staggered slices are adapted from~\cite{dlbHMM}; and hiding the current
branch of a traversal from a query algorithm follows Chen and Peng~\cite{dlbChenPeng}. We give all
arguments in full.

\paragraph{Smoothing and colorings.}
A query may involve all rows simultaneously, so the oracle cannot afford a separate
measurement per row. We smooth the local oracle, approximate it by polynomials in the hidden
weights, and delete all products in which two factors share a color, for several colorings.
After conditioning on all weights outside one color class in every coloring, an answer is affine
in the remaining weights. A small strictly submodular correction absorbs the approximation
errors. Finally, within one offer the oracle walks through the slices of a slot with a
geometric stopping time from a uniformly random start, which turns an arbitrary distribution
of load over slices into the missed fraction $1/(1+x)$ at mean load $x$.

\subsection{A renewal test for chains of offers}\label{sec:dlb-test}

This subsection concerns a one-dimensional accounting problem; graphs play no role. The
construction of the later subsections reduces the analysis of an arbitrary output matching to
the inequality \eqref{eq:dlb-test} below.

\paragraph{Chains of trials.}
A \emph{trial law} consists of a finite set of \emph{signals} $s$ with probabilities, and for each
signal a cost $z_s\ge0$, a retirement probability $d_s\in[0,1]$, and a lottery over finite lists of
\emph{exposures} that the trial grants to the \emph{next} trial; each exposure carries a parameter
$\lambda\in(0,1]$, and exposures with $\lambda=1$ are called ordinary. The trials have independent
signals. The first trial has one ordinary exposure. A trial whose lottery returns a nonempty list
is said to \emph{trigger}; it does not retire, and the next trial receives the listed exposures.
A trial that does not trigger retires with probability $d_s/(1-t_s)$, where $t_s$ is its trigger
probability (we always have $d_s\le 1-t_s$), and otherwise grants a single ordinary exposure to
the next trial. Thus $d_s$ is the retirement probability of a trial with signal $s$, and we write
$p=\Ex{d_s}$. Given nonnegative \emph{loads} $x_s$, every exposure with parameter $\lambda$
contributes the \emph{miss factor} $1/(1+\lambda x_s)$, where $s$ is the signal of the trial
\emph{receiving} the exposure. The \emph{product} of a chain is the product of all miss factors
of all trials up to and including the first retiring trial.

The meaning is as follows. A row of features is offered at every exposure; a wrong matching
covers at an exposure of load $\lambda x$ a fraction $1-1/(1+\lambda x)$ of what is still
uncovered, and the optimum covers the row when it retires. The cost $z_s$ is the grade that a
wrong edge must pay to reach a trial with signal $s$.

\begin{proposition}\label{prop:dlb-test}
For the trial law defined below, every choice of loads $x_s\ge0$ satisfies
\begin{equation}\label{eq:dlb-test}
 \Ex{z_sx_s}\le p+10^{-7}\quad\Longrightarrow\quad \Ex{\text{product}}>T+10^{-7}.
\end{equation}
\end{proposition}

When every trial grants a single ordinary exposure, an inequality of the form \eqref{eq:dlb-test}
reduces to a one-dimensional integral, and the resulting independent-trial version of the argument
yields only the weaker constant $0.259449$ in place of $r$. The improvement to $r$ comes from scheduling the next trial on records
of the current walk, which makes its number of exposures depend on the current price.

\paragraph{The base signal.}
Let $y$ have density $2(1-y)$ on $(0,1)$, and let $U_1,U_2,\ldots$ be independent uniform
variables on $(0,1)$, independent of $y$. Put $u=U_1$, $a=-\log u$ and $v=U_2$. The ancillary
file \texttt{slb\_overlap\_table.txt} contains $124$ rows of $31$ numbers. Its first $120$ rows form an integer
array $G[i,c]$ with $0\le i<120$ and states $0\le c<31$, indexed from zero. Define states by
\[
 C_{l-1}=G[\lfloor120U_l\rfloor,C_l],\qquad l\ge1 .
\]
The first row of $G$ is identically zero, so $U_l<1/120$ forces $C_{l-1}=0$ whatever $C_l$ is;
we call this a \emph{reset}. Reading forward to the first reset after index $l$ and evaluating
backwards determines every $C_l$ almost surely, all $C_l$ have a common law $\varrho$ (the
stationary law of the transition matrix defined by $G$), and $C_l$ is independent of $U_l$.
Write $j=C_1$, $v_0=\lfloor24v\rfloor$, and $q_{ij}=\Prb(v_0=i,\,C_1=j)$; in this subsection $j$
denotes a state.

Use the thresholds $\theta_0=0.4$, $\theta_1=0.62$, $\theta_2=0.8$ and $\theta_3=1$. Two flags
$h,k\in\{0,1,2,3\}$ have, for $0\le l\le3$ and $b=\theta_l$, the conditional tails
\begin{align}
 \Prb(h>l\mid y)&=\begin{cases}1,&y\ge b,\\ (1-b)e^{b-y}/(1-y),&y<b,\end{cases}\label{eq:dlb-hflag}\\
 \Prb(k>l\mid y,u)&=\begin{cases}(1-b)e^b,&a\ge b,\\
 \dfrac{(1-y+a-b)_+(1-b)e^a}{(1-y)(1+a-b)^2},&a<b .\end{cases}\label{eq:dlb-kflag}
\end{align}
Here $h$ is a function of $y$ and of a \emph{past} $\omega$ that is independent of
$(y,U_1,U_2,\ldots)$, and $k$ is drawn independently of $\omega,U_2,U_3,\ldots$ given $(y,u)$.
Any such representation will do; the estimates below apply equally to limits of the finite
models of Section~\ref{sec:dlb-walks}, so no continuous past needs to be constructed.

Let $G_0[h,c]$ denote the last four rows of \texttt{slb\_overlap\_table.txt}, and let
$\mu=\Ex{G_0[H,C_0]}$ where $H$ is independent of $C_0$ with $\Prb(H>l)=(1-\theta_l)e^{\theta_l}$.
All entries of $G_0$ lie in $[0.5266,1.507]$.

\paragraph{Costs.}
If $u\ge0.05$, put $i=\lfloor120u\rfloor$. Using private randomness, round $y$ to one of the two
adjacent multiples $Y$ of $1/150$ with $\Ex{Y}=y$, and independently round $u$ to one of the two
endpoints $U$ of the interval $[i/120,(i+1)/120]$ with $\Ex{1/U}=1/u$. The cost is
\[
 z=\frac{e^{Y}G_0[h,G[i,j]]+e^{1-Y}G_0[k,j]/U}{2\mu\,(1+0.127/150^2)} .
\]
Since $\Ex{e^{\pm(Y-y)}}\le1+e^{1/150}/(8\cdot150^2)$ by Taylor expansion and the variance bound
$(1/150)^2/4$, the mean cost at fixed $(y,u,h,k,j,C_0)$ is at most
$(e^yG_0[h,G[i,j]]+e^{1-y}G_0[k,j]/u)/(2\mu)$. If $u<0.05$, the cost is $5$, the trial does
not trigger and always retires, and its reference load below is zero. Otherwise the finite signal is
$s=(i,Y,U,h,k,v_0,j)$. The rounding is private randomness, so allowing the load to depend
on its outcome only weakens the hypothesis of \eqref{eq:dlb-test}.

\paragraph{Schedules.}
At fixed $(i,Y,U,h,k)$ a private lottery, independent of $(v_0,j)$, selects a \emph{schedule}:
a start $n\in\{0,\ldots,24\}$ and sets $S_l$ of states for $0\le l<n$. If $v_0<n$ the trial
triggers and grants exposures at the indices $l=n-1,n-2,\ldots,v_0$ with parameters
\begin{equation}\label{eq:dlb-lambda}
 \lambda_l=\frac{24}{l+1}\sum_{j'\in S_l}q_{lj'},
\end{equation}
together with one additional ordinary exposure if $j\notin S_{v_0}$. If $v_0\ge n$ there is no
trigger. Since $\Prb(v_0\le l)=(l+1)/24$, we have $\lambda_l=\Prb(v_0=l,\,C_1\in S_l\mid v_0\le l)\le1/(l+1)$.

Write $b(x)=1/(1+x)$, and let $K_s(x)$ be the lottery average of the trigger indicator times the
difference between the product of the granted miss factors at load $x$ and $b(x)$. Then
\begin{equation}\label{eq:dlb-center}
 \Ex[v_0,j]{K_s(x)}=0\qquad\text{at every fixed }(i,Y,U,h,k).
\end{equation}
Indeed, for a fixed schedule, conditional on $v_0\le l$ the expected product of the factors
granted from index $l$ downwards equals $b(x)$, by induction on $l$ and the identity
$(\lambda_l+(1-\lambda_l)b(x))/(1+\lambda_lx)=b(x)$: with conditional probability $\lambda_l$
the chain stops at index $l$ with no further factor, and otherwise it either stops at $l$ with an
ordinary factor or continues below $l$.

\paragraph{Changing the law of the past.}
Let $d(\omega)$ be the retirement probability conditional on the past in the base law just
described. Change only the law of $\omega$, by the density $p/d(\omega)$ with
$p=1/\Ex[\rm base]{1/d(\omega)}$. The retirement probability becomes $p$, and conditional on
retirement the past has its base law. The centering \eqref{eq:dlb-center} persists, since the law
of $(v_0,j)$ given the remaining signal is unchanged. From now on expectations refer to the
changed law unless marked otherwise.

\paragraph{The certificate.}
The schedules, retirement probabilities $d_s$ and reference loads $X_s$ are produced by the
program described in Section~\ref{sec:dlb-verify}. Signals of total base mass below
$4\cdot10^{-9}$ are omitted by the program; for them we retire with certainty and temporarily
use cost $5$ and reference load zero. Put $\epsilon_0=10^{-6}$, $c=0.20097$ and $w(x)=x/(2+x)$.
Since $1/(1+\lambda x)=(1-w)/(1-(1-2\lambda)w)$ with $w=w(x)$, each $K_s$ is a power series
$K_s(x)=\sum_{l\ge1}K_{sl}w(x)^l$ without constant term. Let $m_l$ and $e_l$ ($1\le l\le18$)
be the vectors \texttt{m} and \texttt{be} of \texttt{slb\_overlap\_check.cpp}, extended by zeros, and set
\[
 f_s=T+rd_s+\sum_lK_{sl}m_l,\qquad B_0(x)=b(x)+\sum_le_lw(x)^l .
\]
Here $f_s$ is a proxy for the value of a chain started after a trial with signal $s$, and $B_0$ is
a proxy for the adjoint function $B$ introduced below. With $w_s=w(X_s)$ define
\begin{gather*}
 \Phi_s=(r-c)d_s+X_s\bigl(cz_s-b(X_s)f_s\bigr),\qquad D_s=z_sX_s-d_s,\\
 R_l=\Ex{w_s^lf_s}-m_l,\qquad A_l=\Ex{(B_0(X_s)-1)K_{sl}}-e_l .
\end{gather*}
For the small-$u$ rule and for omitted signals put $f_s=1$ and $K_s=0$. The certificate
establishes, for $1\le l\le18$ where indicated,
\begin{gather}
 0.49<p,\quad \Ex{t_s}<0.48,\quad 9\epsilon_0<\Ex{\Phi_s}<28\epsilon_0,\quad
 |\Ex{D_s}|<280\epsilon_0,\label{eq:dlb-stats}\\
 0.299<f_s<1.301,\quad 0\le X_s\le0.46,\quad cz_s+f_sB_0'(X_s)\ge-\epsilon_0,\quad
 |cz_s+f_sB_0'(X_s)|\le\epsilon_0\text{ if }X_s>0,\nonumber\\
 |A_l|\le23\epsilon_0,\qquad |R_1|\le11\epsilon_0,\quad |R_2|\le2.3\epsilon_0,\quad
 \textstyle\sum_{l=3}^{18}|R_l|\le0.55\epsilon_0,\nonumber\\
 |K_{sl}|\le8.1,\ 30.1,\ 121\ \text{ for }l=1,\ l=2,\ l\ge3,\qquad
 \Ex{|K_{s1}|}\le0.56,\quad \Ex{|K_{sl}|}\le1.14\ (l\ge2).\nonumber
\end{gather}
The inequality $cz_s+f_sB_0'(X_s)\approx0$ says that $X_s$ is a stationary point of the Lagrangian
in which the budget $\Ex{z_sx_s}\le p$ has multiplier $c$.

\begin{proof}[Proof of Proposition~\ref{prop:dlb-test} from \eqref{eq:dlb-stats}]
\emph{Reduction to chains ending at the first nontrigger.} Consider a chain stopped at its first
trial that does not trigger, which pays $1$ if that trial retires and $T$ otherwise, multiplied by
all miss factors so far; write $Q(x)$ for its expectation at loads $x$. After a nontrigger
without retirement the next trial has one ordinary exposure, exactly like the first trial, so the
process regenerates. Writing $Q(x)=A_*+TB_*$ according to the two payments, the expected product
through retirement equals $A_*/(1-B_*)$ with $0\le B_*<1$. Hence $Q(x)\ge T+\epsilon$ implies
$\Ex{\text{product}}\ge T+\epsilon$, and it suffices to bound $Q$.

\emph{Linear equations.} Let $F_s(x)=t_sb(x)+K_s(x)$ be the lottery average of the trigger
indicator times the product of the granted factors. Let $g_s$ be the expected payment of the stopped
chain counted from the moment just after the own exposures of a trial with signal $s$ have been
applied. Conditioning on the next signal $t$ (an independent copy) gives
\[
 g_s=T(1-t_s)+rd_s+\Ex[t]{F_s(X_t)g_t},\qquad Q=\Ex[s]{b(X_s)g_s}
\]
at the reference loads $X$. The integral operator $g\mapsto\Ex[t]{F_s(X_t)g_t}$ has norm at most
$\Ex{t_s}<0.48$ since $0\le F_s\le t_s$. Let $\mathsf K$ be the operator with kernel
$K_s(X_t)$. Since $K_s(x)\le t_s(1-b(x))$ and $\Ex[s]{K_s(x)}=0$, its norm is at most
$2(0.48)(1-b(0.46))<0.31$. Define the adjoint function and the constant
\[
 B(x)=b(x)+\Ex[s]{B(X_s)K_s(x)},\qquad S=1/(1-\Ex[s]{B(X_s)t_s}) ;
\]
the equation for $B$ is a contraction on $[0,0.46]$ in the uniform norm.

\emph{Tails.} On $|w|=0.9$ an exposure factor $(1-w)/(1-(1-2\lambda)w)$ has modulus at most
$1/(1-18\lambda/19)$; the maximum over the circle is attained at $w=-0.9$, since the squared
modulus is a monotone linear fractional function of $\operatorname{Re}w$. The indexed factors
with $l\ge1$ multiply to at most $\prod_{l=1}^{23}(l+1)/l=24$ by $\lambda_l\le1/(l+1)$, and
index zero and a possible ordinary factor contribute at most $19$ each; hence $|K_s|\le9000$ on
this circle. Cauchy's estimate $|K_{sl}|\le9000\cdot0.9^{-l}$ shows that for $w\le0.187$, which
covers all loads in $[0,0.46]$, the tail of $K_s$ from $l=19$ on is below $2\cdot10^{-9}$ and its
derivative in $x$ below $2\cdot10^{-7}$, using $dw/dx\le1/2$.

\emph{The adjoint function.} By the definition of $A_l$ and the centering, the residual
$B_0(x)-b(x)-\Ex[s]{B_0(X_s)K_s(x)}$ equals $-\sum_lA_lw(x)^l$ up to the tail, which has modulus
below $5.4\epsilon_0$ and $x$-derivative below $18\epsilon_0$ on $[0,0.46]$. The contraction gives
$\|B-B_0\|_\infty<8\epsilon_0$. Since $F'_s\le0$ and $\Ex[s]{K'_s(x)}=0$, we have
$\Ex[s]{|K'_s(x)|}\le2\Ex{t_s}|b'(x)|\le1$, and differentiating the equation for $B-B_0$ gives
$\|B'-B_0'\|_\infty<27\epsilon_0$. In particular $0<B\le1.01$, $|B'|\le1.01$ and $1\le S<2$.

\emph{The value at the reference loads.} Put $R^*_s=\sum_{l\ge1}K_{sl}R_l$. The coefficient
bounds of \eqref{eq:dlb-stats} and the tail give $\|R^*\|_\infty<230\epsilon_0$ and
$\Ex{|R^*_s|}<10\epsilon_0$. By the centering $\Ex{f_s}=T+r\Ex{d_s}$, and
$\Ex[t]{K_s(X_t)f_t}=\sum_lK_{sl}m_l+R^*_s$. Subtracting the definition of $f$ from the equation
for $g$ therefore gives
\[
 g_s-f_s=\Ex[t]{K_s(X_t)(g_t-f_t)}+R^*_s+(Q-T)t_s .
\]
Multiply by $B(X_s)$ and take expectations. Using the identity
$\Ex[s]{B(X_s)K_s(X_t)}=B(X_t)-b(X_t)$ and $\Ex{b(X_s)g_s}=Q$, we obtain
$(Q-T)(1-\Ex{B(X_s)t_s})=\Ex{b(X_s)f_s}-T+\Ex{B(X_s)R^*_s}$. Since
$b(x)-1=-xb(x)$ and $\Ex{f_s}-T=r\Ex{d_s}$, the first two terms equal $\Ex{\Phi_s-cD_s}$. Thus
\begin{equation}\label{eq:dlb-QT}
 (Q-T)/S=\Ex{\Phi_s}-c\,\Ex{D_s}+\Ex{B(X_s)R^*_s}.
\end{equation}
For $l\le18$ we have $|\Ex{B(X_s)K_{sl}}|\le|e_l|+|A_l|+8\epsilon_0(1.14)<0.012$, so
$|\Ex{B(X_s)R^*_s}|<0.2\epsilon_0$ including the tail. Consequently $|Q-T|<170\epsilon_0$. The
displayed equation and the norm bound $0.31$ give $\Ex{|g_s-f_s|}<134\epsilon_0$, and then, using
$|K_s(x)|\le1$ for real $x\ge0$, also $\|g-f\|_\infty<535\epsilon_0$.

\emph{Other loads.} Let $x$ be arbitrary nonnegative loads with $\Ex{z_sx_s}\le p+10^{-7}$, and
put $\Delta_s=x_s-X_s$. Varying the loads gives $(I-F)\,dg=(dF)g$, and one checks by
substitution that the adjoint of $I-F$ applied to $b$ is $SB$. Hence the derivative of $Q$ in the
direction $\Delta$ equals
\[
 \Ex[t]{g_t\Delta_t\bigl(b'(X_t)+S\,\Ex[s]{B(X_s)F'_s(X_t)}\bigr)}=S\,\Ex[t]{g_t\Delta_tB'(X_t)},
\]
using $F'_s=t_sb'+K'_s$ and the definition of $S$; differentiating along paths is justified by
the geometric decay of the number of triggers. The product along a path is the exponential of a
convex function of the loads. Bounding it below by its exponential tangent, and retaining the
excess of the very first factor over its logarithmic tangent, which is
$\upsilon-\log(1+\upsilon)\ge\upsilon^2/(2(1+|\upsilon|))$ for $\upsilon=\Delta_s/(1+X_s)>-1$,
we get
\[
 \frac{Q(x)-T}{S}\ge\frac{Q-T}{S}-c\,\Ex{z_s\Delta_s}
 +\Ex{0.022\frac{\Delta_s^2}{1+|\Delta_s|}-a_s|\Delta_s|},\qquad a_s=37\epsilon_0+1.01|g_s-f_s|.
\]
Here we used $b(X_s)g_s/(2S(1+X_s)^2)>0.022$, the slope conditions of \eqref{eq:dlb-stats}
(only the one-sided one where $X_s=0$, since then $\Delta_s\ge0$), $|B'-B_0'|<27\epsilon_0$ and
$|B_0'|\le1.01$. Now $\max_sa_s<0.00058$ and $\Ex{a_s}<0.000173$. The last expectation is at least
$-\Ex{a_s^2}/0.044>-2.3\epsilon_0$, by completing the square when $|\Delta_s|\le1$ and
because the bracket is nonnegative otherwise. By the budget,
$c\,\Ex{z_s\Delta_s}\le c(p+10^{-7}-\Ex{z_sX_s})=-c\,\Ex{D_s}+c\cdot10^{-7}$, which cancels the
term $-c\Ex{D_s}$ in \eqref{eq:dlb-QT}. Altogether $(Q(x)-T)/S>(9-0.2-2.3-0.03)\epsilon_0$, so
$Q(x)>T+6\epsilon_0$.

\emph{Omitted signals.} Given loads for the actual costs, set the loads of omitted signals to
zero; this preserves the budget computed with the temporary cost. The products differ only on
chains that meet an omitted signal before or at retirement, which has probability below
$10^{-8}$ since the density of the changed law is at most $1.028$ and the expected number of
trials through retirement is $1/p<2.05$. Hence $\Ex{\text{product}}>T+6\epsilon_0-10^{-8}$.
For the small-$u$ rule the cost $5$ is a lower bound on the cost formula, which is the
direction used later.
\end{proof}

The verification of \eqref{eq:dlb-stats}, including the effect of the change of measure on the
past, is described in Section~\ref{sec:dlb-verify}.

\subsection{Opposite walks, vertex charges, and finite trials}\label{sec:dlb-walks}

\paragraph{Runs and records.}
Fix an integer $D\ge1$, divisible by $50$, and put $q=1+1/D$ and $\sigma=1/(D+1)$. A \emph{run}
starts at zero and takes independent fair unit steps until its first drawdown, the first time
the position is $D$ below its running maximum. A run ends almost surely, since $D$ consecutive
negative steps end it. Write $M$ for its maximum. At a new record, the probability of reaching
the next level before the drawdown is $D/(D+1)$, by the exit probabilities of the fair walk from
the interval $(-D,1)$; these follow by stopping the bounded position martingale. By
independence of the steps after each hitting time,
\begin{equation}\label{eq:dlb-max}
 \Prb(M\ge j)=q^{-j},\qquad \Prb(M=j)=\sigma q^{-j},\qquad
 \Ex{q^{\min(M,h)}}=1+h\sigma\qquad(j,h\in\mathbb Z_{\ge0}),
\end{equation}
where the last formula follows by summing the point masses below $h$ and the tail at $h$. The
first hit of a level $j\ge0$ is a \emph{sale} at price $w_j=q^j$, including the initial sale at
zero, and the first hit of $M$ is the \emph{terminal} sale.

\paragraph{The multiplier.}
After a run stops, start another run at zero with the signs reversed, reverse the convention
again after that run, and so on. Let $M_1,M_2,\ldots$ be the maxima of these subsequent runs and
$U_i=e^{-M_i/D}$. They are independent copies of $e^{-M/D}$, independent of the first run. With
the table $G$ of Section~\ref{sec:dlb-test} put $C_{i-1}=G[\lfloor120U_i\rfloor,C_i]$, using
index $119$ when $U_i=1$. A reset occurs when $U_i<1/120$, so as before all $C_i$ exist almost
surely and have a common law.

For a run with $M\ge D$ define its \emph{flag} $H$ as the least $l\in\{0,1,2\}$ such that,
between the first hit of $M-\theta_lD$ and the first hit of $M$, the walk visits $M-D$; if
there is no such $l$, then $H=3$. Given $M\ge D$ and its value, the last $D$ record increments
are independent walk segments conditioned to reach the next record before the drawdown. The
walk started at the first hit of $M-\theta_lD$ reaches $M$ before $M-D$ with probability
$1-\theta_l$, and avoiding $M-D$ implies avoiding the drawdown since the running maximum never
exceeds $M$. Dividing by the probability $q^{-\theta_lD}$ of reaching $M$ without drawdown,
\[
 \Prb(H>l\mid M)=(1-\theta_l)q^{\theta_lD}\qquad(M\ge D).
\]
For $M<D$ draw $H$ independently with this law. Thus $H$ is independent of $M$ and of the
subsequent runs. Let $\mu_D=\Ex{G_0[H,C_0]}$, and assign to a vertex whose first run has
maximum $M$, flag $H$ and multiplier $C_0$ the \emph{charge}
\begin{equation}\label{eq:dlb-charge}
 B=q^{\min(M,J+K)}G_0[H,C_0]/\mu_D,\qquad\Ex{B}=1+(J+K)\sigma,
\end{equation}
for integers $J,K\ge1$ fixed below. Only the first run determines the sales of the vertex.

\paragraph{What a pair pays at a sale.}
Consider two vertices just setting records at the same level $j'$, and give them opposite steps
from now on. Relative to these records their positions are $S$ and $-S$. The first drawdown of
either occurs exactly when the range of $S$ first reaches $D$. Call that vertex the
\emph{loser} and let $m$ be its relative maximum; the other vertex, the \emph{winner}, is then
setting the record $D-m$. For fresh fair signs,
\begin{equation}\label{eq:dlb-m}
 \Prb(m=i)=\frac{2(D-i)}{D(D+1)},\qquad0\le i<D .
\end{equation}
Indeed, for a specified losing side the walk must hit $i$ before $i-D$ and then $i-D$ before
$i+1$; these conditions are necessary and sufficient by the range rule and have joint
probability $(D-i)/(D(D+1))$, and either side can lose.

At this moment the winner continues from a record, while the loser reverses its signs and
starts a new run. Their future steps now \emph{agree}. Hence the further increase of the winner's
maximum is exactly the maximum $M_1$ of the loser's next run, and when the winner stops, both
reverse together, so that the winner's subsequent runs are the loser's runs $2,3,\ldots$ and its
multiplier is the loser's $C_1$. This is why the multiplier uses the steps after the run stops.

We use sales with $D\le j'<J$ in which both vertices share their past. The \emph{past type}
$\omega$ of such a sale records, for each of the last $D$ record increments before it, the
minimum position relative to the start of the increment. Its law $\pi(\omega)$, given that these
increments succeed, is a finite rational law that does not depend on $j'$ or on whether the sale
is terminal. Put $y=m/D$, $a=M_1/D$ and $u=e^{-a}$, so that $u=U_1$ for the loser. The loser's
flag plays the role of $h$ and the winner's flag the role of $k$; their conditional laws converge
to \eqref{eq:dlb-hflag} and \eqref{eq:dlb-kflag}, as follows.

For the loser, the path after the sale avoids $m-D$ before first hitting $m$, by the range rule.
If $y\ge\theta_l$ the flag window starts after the sale and contains no visit. If $y<\theta_l$,
the window starts before the sale, and the pre-sale increments from height $m-\theta_lD$ up to the
sale must avoid $m-D$; as in the computation of the flag law this has probability
$(1-\theta_l)q^{\theta_lD-m}/(1-y)$ given success. Thus $h$ is a function of $\omega$ and $y$.

For the winner, if $a\ge\theta_l$ the window lies inside the successful extension and the flag
computation applies directly. If $a<\theta_l$ write $e=1+a-\theta_l$. In winner coordinates
the window runs from the first hit of $(e-y)D$, checking for a visit to $(a-y)D$. If $e\le y$
there is always a visit, since the winner later reaches $-m$ before the first drawdown.
Otherwise avoidance requires three events in order: until the loser reaches $m$ the winner stays
below $(e-y)D$, of probability $(e-y)/(e(1-y))$ relative to the first exit in \eqref{eq:dlb-m};
after the loser's maximum, conditional on the depth below it reaching $D$ before $-1$, after
reaching $eD$ the depth reaches $D$ before $aD$, of probability $(D+1)(e-a)/((eD+1)(1-a))$ by
two exit computations; and from the first drawdown until the extension maximum the winner avoids
its fixed barrier, of probability $(1-a)q^{M_1}$ given a successful extension. The product
converges to the right side of \eqref{eq:dlb-kflag}. The terminal excursion after the extension
maximum is unrestricted apart from terminality. The computation also shows independence of $k$
from the past and from the runs after the second drawdown. The boundary cases $a=0$, $y=0$ and
equality with a threshold may use the actual flags and have vanishing mass in the limit.

\paragraph{Finite trials.}
A \emph{trial} reads a block of $K$ signs and independent auxiliary bits. It runs the pair
experiment from a common record, the sign being the first walk's step and its negative the
other's. By the second drawdown (the end of the loser's second run) the values $y,u,h,k$ are
known given $\omega$; at this point the trial performs the rounding of $y$ and $u$ and draws its
schedule, using auxiliary bits. Its third run is the loser's run following the second drawdown;
put $v=e^{-M_2/D}$. Index $l$ is \emph{reached} at the first record of this run at which the
reciprocal $e^{-(\text{current maximum})/D}$ is strictly less than $(l+1)/24$; index $23$ is
reached at the initial record. Thus index $l$ is reached exactly when $v_0\le l$, and for large
$D$ distinct indices are reached at distinct records. On a trigger, the indexed exposures reached
are granted in decreasing order from $n-1$, each at its record. The exposure of index $l$ is the
\emph{anchor} of the next trial exactly when $v_0=l$ and $C_1\in S_l$. At its record the
conditional probability of this event is
\[
 \lambda_{l,D}=\Prb(v_0=l,\,C_1\in S_l)/\Prb(v_0\le l),
\]
by independence of the steps after the record; we use this value, computed without any
truncation, as the parameter of the exposure. If no index is the anchor, an ordinary anchor is
placed $K$ steps after the start of the block. Without a trigger only this ordinary anchor
exists, subject to retirement. The next trial is always generated, even after retirement. We
clamp $v_0$ at $23$ and use the last bin at $u=1$.

A trial is \emph{resolved} if its $K$ signs suffice to see both drawdowns and a completed reset
run of index at least $2$. An unresolved trial gets cost $0.2$, no trigger and no retirement,
and the ordinary anchor. The auxiliary decisions use finitely many dyadic coins. Let $d(\omega)$
denote the resulting retirement probability given the past type, put
$p=1/\Ex[\pi]{1/d(\omega)}$, and draw the past types of successive trials independently with
probabilities
\begin{equation}\label{eq:dlb-alpha}
 \alpha(\omega)=p\,\pi(\omega)/d(\omega) .
\end{equation}

\begin{lemma}\label{lem:dlb-pay}
For every fixed $\eta>0$ and all sufficiently large $D$, and then $K$, the following holds.
Let two vertices have the same past up to a common record at level $j'$ with $D\le j'<J$, and
opposite steps during the $K$ steps that follow. Let $\bar z$ be the mean cost over the rounding,
at the given past type and signs. Then
\begin{equation}\label{eq:dlb-pay}
 (1-\eta)\,w_{j'}\,\bar z\le(B_{\rm left}+B_{\rm right})/2
\end{equation}
for every extension of the steps beyond the block on which the charges exist.
\end{lemma}

\begin{proof}
For a resolved trial the two maxima are $j'+m$ and $j'+D-m+M_1$, both at most $J+K$, the
multipliers are $G[i',C_1]$ for the loser, where $i'=\lfloor120u\rfloor$, and $C_1$ for the
winner, and the flags are $h$ and $k$. These quantities are determined before the paths can
cease to have opposite steps, because the reset run lies inside the block. By the bound on the
mean cost, the uniform convergence of $q^l/e^{l/D}$ to one for $l\le 5D$ (recall $M_1\le D\log20$ when $u\ge0.05$), and $\mu_D\to\mu$
(shown below), the inequality holds with room $\eta$. For $u<0.05$ we have
$M_1\ge D\log20$, and the winner's charge alone exceeds $(1-\eta)\cdot5w_{j'}$ since every entry
of $G_0$ is at least $0.5266$ and $\mu<1.004$. For an unresolved trial both maxima are at least
$j'$ and both multipliers at least $0.5266>0.2\mu_D$.
\end{proof}

\begin{proposition}\label{prop:dlb-finite}
There are $\epsilon_1,\delta_1>0$ with the following property. For arbitrarily large $A$, for all
sufficiently large $D$, and then $K$ and coin precision, every assignment of nonnegative loads
to the pairs (past type, sign block) satisfies
\begin{equation}\label{eq:dlb-finite}
 \Ex{\bar z\,x}\le p+\epsilon_1\quad\Longrightarrow\quad
 \Ex{\text{product through retirement or trial }A}\ge T+\delta_1 ,
\end{equation}
for chains of finite trials with past types drawn from $\alpha$. Moreover the probability of
no retirement among the first $A$ trials, or of an unresolved trial among them, can be made
arbitrarily small.
\end{proposition}

\begin{proof}
Couple each $M_i$ with $\lfloor-\log_qU'_i\rfloor$ for continuous uniform $U'_i$, and couple
$m/D$ with $y$ through the inverse distribution functions of \eqref{eq:dlb-m}. All bin and reset
choices stabilize almost surely off boundaries, which proves convergence of the states and
$\mu_D\to\mu$. The flag computations above, independence and the rounding give convergence of the
finite base signal probabilities and of the hazards $\lambda_{l,D}$. For fixed $D$, the
probability of nonresolution tends to zero as $K$ grows. The small-$u$ rule keeps every
$d(\omega)$ bounded below uniformly.

The finite signal ranges over a fixed finite set. Any subsequential limit of the changed signal
laws satisfies the same estimates \eqref{eq:dlb-stats}: the certificate bounds the ranges of
conditional means given the past by averaging over $(i,Y,U,k)$, which has the same law for every
past, since $h$ is determined by the past and $y$ and $Y\le\theta_h$ when $h<3$; the pair
$(v_0,C_1)$ has a common independent law before truncation; and unresolved mass is uniformly
negligible, since resolution depends only on the signs. Hence the base means, the range bounds
and the covariance estimates of Section~\ref{sec:dlb-verify}, and the centering, pass to the
limit, without any convergence of the past types themselves.

Now condition on the finite signals including the rounding, and then on the schedules and
retirement decisions; given the signals these use no further information. Since trials are
independent and the product is log-convex in the loads, Jensen's inequality allows us to replace
the loads by their conditional means given the signals, and this preserves the expected cost by
the definition of $\bar z$. For fixed $A$ these means are bounded on atoms of positive limiting
mass by the budget, and the atoms of vanishing mass together have vanishing probability of
occurring. If \eqref{eq:dlb-finite} failed for $\epsilon_1=\delta_1=10^{-8}$ along a sequence
of parameters, with nonresolution and coin errors below $1/D$, a further subsequence of the
means would contradict Proposition~\ref{prop:dlb-test}, since truncation at trial $A$ only
increases the product. The last assertion follows from independence and the uniform lower bound
on the retirement probability.
\end{proof}

\subsection{A calendar of slots and clocks}\label{sec:dlb-calendar}

All parameters in this subsection are constants; the dimension that grows is introduced in
Section~\ref{sec:dlb-tree}. Populations are described by rational masses and independent uniform
words; Section~\ref{sec:dlb-tree} realizes them exactly by counting addresses.

\paragraph{Slots, clocks and letters.}
The calendar consists of $F$ \emph{slots}, numbered $1,\ldots,F$, each divided into $L$
\emph{slices}. Fix an integer $P\ge2$, the clock ratio. Clock $a$, for $0\le a<S_0+A$, has
\emph{periods} of $P^a$ consecutive slots, beginning at slot $1$; we take $F$ to be a multiple of
$P^{S_0+A-1}$. Every period of every clock carries one \emph{letter}, consisting of a sign bit and
enough independent bits for all auxiliary decisions of one trial. A letter is \emph{disclosed}
at the end of its period, and the \emph{past} of a slot $t$ consists of the letters whose periods
end before $t$. In particular the current letter of every clock, even of the fastest clock $a=0$,
lies outside the past of $t$. A \emph{word} assigns a letter to every period of every clock; for
probability calculations we extend the clocks beyond slot $F$ by fresh letters.

\paragraph{Centers.}
On each side of the graph, a unit mass of \emph{centers} is born at the start of every period of
every clock. A center of clock $a$ owns $P^aL$ vertex slots, indexed by an offset within a period
and a slice; the same vertices serve all periods of that clock. The center follows the walk of
Section~\ref{sec:dlb-walks} on its own clock from its birth, taking one step per period with the
sign of that period's letter. A sale takes place at the start of the corresponding period, before
that period's step, and \emph{occupies} the whole period: at slot $t$ of the period and slice
$\ell$, the vertex with the offset of $t$ and slice $\ell$ is used. We use only terminal sales at
levels $D\le j<J$ whose run ends within $H_0$ steps of the birth.

A slot $t$ is \emph{interior} for clock $b$ if the calendar contains $H_0$ complete periods of
clock $b$ before the period containing $t$ and $H_0+K$ complete periods after it. At such a slot the
mass of centers of clock $b$ whose terminal sale at level $j$ with past type $\omega$ occupies
$t$ tends to $\sigma q^{-j}\pi(\omega)$ as $H_0$ grows: each possible age of the terminal sale
has exactly one birth, and summing over ages gives the untruncated probability. Fix a small
rational $\eta>0$, put $h_j=(1-\eta)\sigma q^{-j}$, and take $H_0$ so large that all these masses
are at least $h_j\pi(\omega)$ for $D\le j<J$ and all $\omega$. A \emph{meeting} is a triple
$(b,t,j)$ of a clock, a slot interior for it, and a level.

\paragraph{Rows and their trials.}
At each slot and for each starting clock $0\le a<S_0$, a mass $h_j$ of \emph{rows} of price $w_j$ is
born for every $D\le j<J$. Rows own no vertices. Each unit of rows of price $w_j$ carries feature
weight $w_j$, so the total weight is
\[
 \mathcal W=F S_0\sum_{D\le j<J}h_jw_j .
\]
Each row has a static tuple of $A$ past types, drawn independently from $\alpha$ in
\eqref{eq:dlb-alpha} by splitting masses. Its \emph{history} consists of this tuple and of $A$
blocks of $K$ letters: the block of trial $i$ consists of the letters of clock $a+i-1$ in $K$
consecutive periods, beginning with the period that contains the anchor of trial $i$. Trial $i$
runs the pair experiment of Section~\ref{sec:dlb-walks} on its block with the $i$th past type,
taking all auxiliary decisions from the first letter of the block. Trials are generated even
after retirement. The anchors and exposures are placed as follows.
\begin{itemize}
\item The birth slot is the anchor and the only exposure of trial $1$.
\item If trial $i$ has anchor $s$ on clock $b$ and does not trigger, the anchor and only
exposure of trial $i+1$ is $s+KP^b$.
\item If trial $i$ triggers, then for each indexed exposure reached, at a record that is
$\delta$ steps after the beginning of the block, trial $i+1$ has an exposure at $s+\delta P^b$.
The anchor of trial $i+1$ is the last of these if it is designated, and otherwise an additional
ordinary exposure at $s+KP^b$, which is then the anchor.
\end{itemize}
Every displacement satisfies $1\le\delta\le K$. We require \emph{alignment}: for each
transition, all slots from $s$ through $s+KP^b$ lie in one period of clock $b+1$. Then all
exposures of trial $i+1$ lie in one period of clock $b+1$, and so they share the block of trial
$i+1$. Moreover, the block of trial $i$ has ended by slot $s+KP^b$, and if $P\ge K$ it has ended
before any exposure of trial $i+2$, since those are at least $P^{b+1}\ge KP^b$ slots after an
anchor of trial $i+1$.

A row is \emph{usable} if all its trials are resolved, alignment holds at every transition, and
every exposure is at a slot interior for the clock of its trial. Even without alignment the
anchor rule defines blocks, with unresolved trials using the ordinary displacement. Conditional on
the birth and the starting clock, the blocks are independent and uniform, because the location of
each block depends only on earlier blocks, which use other clocks. We write $\mathcal L$ for the
resulting product law of histories, with past types drawn from $\alpha$; it is the law of the
chains in Proposition~\ref{prop:dlb-finite}. For a fixed history and starting clock, every anchor
and exposure is the birth slot plus a fixed displacement. Since the birth is uniform, the fraction
of births that violate alignment at a given transition is at most $K/P$, by uniform residues modulo
$P^{b+1}$, and the loss at the ends of the calendar is $O((A+H_0+1)KP^{S_0+A-1}/F)$. Hence the
weight fraction $\beta_\star$ of unusable rows, and the fraction of rows that do not retire within
$A$ trials, can be made arbitrarily small by choosing $A$ and $K$ as in
Proposition~\ref{prop:dlb-finite}, then $P$, and then $F$.

\begin{lemma}\label{lem:dlb-retire-mass}
For every meeting $(b,t,j)$ and past type $\omega$, the mass of usable rows of price $w_j$ whose
first retirement occurs at a trial on clock $b$ with anchor $t$ and past type $\omega$ is at most
$h_j\pi(\omega)$.
\end{lemma}

\begin{proof}
Fix the trial index $i$; it determines the starting clock $a=b-i+1$. For each history, the
displacement of the anchor of trial $i$ from the birth is fixed, so at most one birth slot
contributes, with mass $h_j$ times the probability of the history. Summing over histories,
the contribution of index $i$ is at most $h_j$ times the probability that the first retirement
is at trial $i$ with past type $\omega$, which is $(1-p)^{i-1}\alpha(\omega)d(\omega)
=(1-p)^{i-1}p\,\pi(\omega)$. Summing over $i$ gives $h_j\pi(\omega)$.
\end{proof}

\subsection{The update sequence and the addresses}\label{sec:dlb-tree}

Besides the calendar constants we fix a small constant $\gamma\in(0,1/4)$, then the number $L$ of
slices, then small constants $\epsilon,\xi>0$; the order and the role of these constants are
specified in Section~\ref{sec:dlb-compare}. The growing parameter is an integer $m$, and $o(1)$
denotes a quantity that tends to zero as $m\to\infty$ with all constants fixed.

\paragraph{Stages and scenarios.}
There are $d_0=FL$ \emph{stages}, ordered by slot and, within a slot, by slice; stage $i$ belongs
to slot $t(i)$ and slice $\ell(i)$. At stage $i$ put
\[
 m_i=\lfloor m/256^{i-1}\rfloor,\quad s_i=2^{3m_i},\quad N_i=\lfloor2^{m_i/4}\rfloor,\quad
 \mathcal S_i=\prod_{i'\le i}s_{i'},\quad\mathcal S_0=1 .
\]
Fix $s_i$ binary words of length $1000m_i$ with pairwise relative Hamming distance at least
$0.4$, called the \emph{scenarios} of stage $i$; uniformly random words have this property with
positive probability, by Hoeffding's bound $e^{-20m_i}$ for one pair and a union bound over
$2^{6m_i}$ pairs. A \emph{position} at stage $i$ is an ordered list of $m_i$ coordinates in
$[1000m_i]$, repetitions allowed. The \emph{label} of a scenario at a position is the projected
binary word of length $m_i$. Two distinct scenarios have the same label on at most a fraction
$0.6^{m_i}$ of all positions.

The update sequence is the depth-first traversal of a tree. There is one node at stage $1$. A node
at stage $i$ inserts its edges, then visits its $s_i$ children, one for each scenario of stage $i$,
in a fixed order, and then deletes its edges. A node below the last stage inserts a private
isolated \emph{clock edge}, after which the algorithm's output is \emph{evaluated}, and then
deletes it. A root-to-leaf \emph{path} specifies one scenario for every stage. The edges of a node
at stage $i$ depend only on the scenarios of earlier stages, which identify the node; they encode
guesses about the scenario of stage $i$. All orders and graphs are deterministic. At an evaluation
the present edges are those of the nodes on its path.

\paragraph{Modular readings.}
For each position and each guessed label we need a translation that every scenario with this label
reads as a half turn, and every other scenario reads as almost nothing. Fix stage $i$ and write
$\bar m=m_i$. For a guess $g$ at a position with coordinates $o_1,\ldots,o_{\bar m}$, the number of
mismatches $k(\mathsf a)=\sum_{l}[\mathsf a_{o_l}\neq g_l]$ of a binary word $\mathsf a$ of
length $1000\bar m$ is an affine function of the bits of $\mathsf a$. Let $\mathrm{Ch}_\tau$ be the Chebyshev
polynomial with $\mathrm{Ch}_\tau(\cos\phi)=\cos(\tau\phi)$, given by $\mathrm{Ch}_0=1$, $\mathrm{Ch}_1(z)=z$ and
$\mathrm{Ch}_{\tau+1}=2z\mathrm{Ch}_\tau-\mathrm{Ch}_{\tau-1}$, and put
\[
 \mathcal B(k)=\frac{\mathrm{Ch}_\tau((\bar m+1-2k)/(\bar m-1))}{\mathrm{Ch}_\tau((\bar m+1)/(\bar m-1))},\qquad\tau=\tau_i=\lceil C_\xi\sqrt{\bar m}\,\rceil ,
\]
where $\cosh C_\xi=1/\xi$. Then $\mathcal B(0)=1$, and for $1\le k\le\bar m$ the numerator has absolute
value at most one while the denominator equals $\cosh(\tau\operatorname{arcosh}(1+2/(\bar m-1)))\ge
\cosh(C_\xi)$, because $\operatorname{arcosh}(1+2/(\bar m-1))\ge 1/\sqrt{\bar m}$; thus $|\mathcal B(k)|\le\xi$.
Substituting $k(\mathsf a)$ and reducing with $z^2=z$ expresses $\mathcal B(k(\mathsf a))$ as a
multilinear polynomial of degree at most $\tau$ in the bits of $\mathsf a$. Its coefficients
have a common denominator dividing $\Delta_i=(\bar m-1)^\tau \mathrm{Ch}_\tau((\bar m+1)/(\bar m-1))$, a positive integer
of $O_\xi(\tau\log\bar m)$ bits by the recurrence.

Let $\mathfrak M_i$ be the set of monomials of degree at most $\tau_i$ in $1000m_i$ variables,
including the constant monomial, and fix an even multiple $M_i\ge m_i$ of $\Delta_i$ with the same
bit bound. A \emph{bank} of stage $i$ is a vector $x\in(\mathbb Z/M_i)^{\mathfrak M_i}$. Its
\emph{reading} under a scenario $\mathsf a$ is $\langle x,\mathfrak m(\mathsf a)\rangle/M_i
\bmod1$, where $\mathfrak m(\mathsf a)$ is the vector of monomial values. A uniform bank reads
uniformly on the grid $M_i^{-1}\mathbb Z/\mathbb Z$, because of the constant monomial.
Translating a bank by $M_i/2$ times the coefficient vector of $\mathcal B(k(\cdot))$ for the guess
$g$, an integer vector which we call the \emph{guess vector}, adds $\mathcal B(k(\mathsf a))/2$
to every reading. Distinct realizable guesses at the same position have distinct guess vectors,
since the multilinear representation is unique and the two functions differ at a word realizing
one of the guesses.

\paragraph{Addresses and decoding.}
A \emph{letter bit} is one bit of one letter of the calendar; let $W$ be the number of letter
bits, and let $e(\beta)$ be the last slot of the period of a letter bit $\beta$. An \emph{address}
consists of an offset bit for every letter bit $\beta$, and a bank of stage $i$ for every stage $i$
and every letter bit $\beta$ with $e(\beta)\ge t(i)$. On a path, the decoded value of $\beta$ is
the half-circle index of
\[
 \tfrac12\,\mathrm{offset}_\beta+\sum_{i:\,t(i)\le e(\beta)}\mathrm{reading}_i(\beta)\pmod1,
\]
where $\mathrm{reading}_i(\beta)$ is the reading of the corresponding bank under the scenario of
stage $i$; it is $0$ on $[0,1/2)$ and $1$ on $[1/2,1)$. The decoded value of $\beta$ is known at
every node after the last stage of slot $e(\beta)$; in particular the past of a slot $t$ is decoded
at every node of slot $t$. Let $U$ be the number of addresses. For fixed banks, every word is
decoded from exactly one choice of offsets, so on every path every word is decoded from exactly
$U2^{-W}$ addresses. An address is \emph{exceptional} on a path if one of these $W$ sums lies
within $\xi$ of $\{0,1/2\}$. By uniformity of the readings and a union bound, at most a fraction
$O(\xi)+o(1)$ of the addresses are exceptional on any fixed path, with a constant depending on the
calendar.

\paragraph{Members and vertices.}
Fix an integer $C_{\rm cp}$ that clears all denominators of the rational masses $h_j$, $\pi$ and
$\alpha$. A \emph{tag} is an element of a cyclic group whose order exceeds the number of pairs
(node, word) by one; assign a distinct nonzero \emph{shift} to every such pair. On each side, for
every clock $a$ and every birth period, there are $C_{\rm cp}$ center copies, and a
\emph{member} of the corresponding cohort consists of a copy, an address, a position and an index
in $[N_i]$ for every stage $i$, and a tag. Let $R$ be the product of the numbers of positions,
indices and tags, so that each cohort has $V=C_{\rm cp}UR$ members on each side. A member of clock
$a$ owns $P^aL$ vertices, indexed by offset and slice; the graph has
$\sum_a 2(F/P^a)VP^aL=2F(S_0+A)LV$ such vertices, besides the endpoints of clock edges. On a path,
a member follows the walk of the word decoded from its address.

For every starting clock $a<S_0$, birth slot and level $j$ there are $C_{\rm cp}h_j$ row copies,
split among static tuples of past types in proportion to $\alpha^{\otimes A}$, and a \emph{row}
consists of such a copy and an address. A row has weight $w_j/(C_{\rm cp}U)$; thus the rows of a
unit of mass carry total weight $w_j$, as in Section~\ref{sec:dlb-calendar}. Rows do not have
positions.

\paragraph{Edges.}
Consider a node at stage $i$, with $t=t(i)$ and slice $\ell=\ell(i)$. For each left member of a
clock $b$ for which $t$ is interior, and for each \emph{proposed word} $\mathsf w$ that agrees with the
member's decoded past of slot $t$ and specifies a terminal sale at a level $D\le j<J$ occupying $t$
(with the run ending within $H_0$ steps of birth), and for each realizable guess $g$ of the label
at the member's stage-$i$ position, we insert the edges from the member's vertex with the offset of
$t$ and slice $\ell$ to the following right partners. A partner is the right member of the same
cohort and copy, with the same positions and indices except that the stage-$i$ index is arbitrary,
with tag shifted by the shift of the pair (node, $\mathsf w$), and with the address obtained by
complementing the offset of every letter bit outside the past of $t$ and translating each bank of
stage $i$ by the guess vector of $g$; the vertex used has the same offset and slice. These are the
\emph{candidate edges} of the meeting $(b,t,j)$. The shift identifies the node and proposal, and
then the translation identifies the guess, so the union of all edges is a simple bipartite graph,
and every edge is inserted once and deleted once.

For a scenario $\mathsf a$ of stage $i$, let $E_{\mathsf a}$ be the set of edges of the node whose
guess is the label of $\mathsf a$ at the member's position, regardless of the proposed word. On any
path through $\mathsf a$ the two endpoints of an edge of $E_{\mathsf a}$ decode identical words:
outside the past the offset complement and the translation, which reads $\mathcal B(0)/2=1/2$, add
a full turn, and nothing else changes. An edge outside $E_{\mathsf a}$ is \emph{wrong}; if its left
address is not exceptional, the translation changes each relevant sum by at most $\xi/2$, so the two
endpoints decode opposite values of every letter bit outside the past and identical past letters.
An edge of $E_{\mathsf a}$ whose proposal is the actual decoded word is \emph{true}. On a fixed path
the true edges form vertex-disjoint complete bipartite blocks with $N_i$ vertices on each side:
given a right member, its word and positions determine the shift, and the actual scenario and the
position determine the guess vector, so the map from left to right members, apart from the
stage-$i$ index, is a bijection on the members with a given word; membership in a block does not
depend on the stage-$i$ index. Every vertex is used only at the slot of its offset in its terminal
period and at its own slice, so true edges at different stages share no vertices.

\paragraph{Replicas.}
A \emph{cell} is a set of members or rows with a specified cohort, copy, and word; for rows it
also specifies the starting clock, birth, level and static tuple. A cell is identified by these
labels, independently of any path. A \emph{replica} consists of the following independent random
choices, all fixed independently of the scenarios and of the hidden data introduced later. For
every meeting $(b,t,j)$ and past type $\omega$, take a uniform injection of the row cells of
usable rows whose first retirement is at a trial on clock $b$ with anchor $t$, level $j$ and current
past type $\omega$, into the left center cells of clock $b$ whose word has its terminal sale at
level $j$ occupying $t$ with past type $\omega$ and run ending within $H_0$ steps. Since each word
gives one cell per copy, Lemma~\ref{lem:dlb-retire-mass} and the choice of $H_0$ show that the
first set has at most as many elements as the second. For every pair of cells with words $\mathsf w$
(center) and $\mathsf w'$ (row), choose bits $\ell_\beta$ for all letter bits $\beta$: on the past of $t$ put
$\ell_\beta=\mathsf w_\beta\oplus\mathsf w'_\beta$; on the $K$ sign bits of clock $b$ starting with the period
containing $t$ put $\ell_\beta=0$; all other $\ell_\beta$ are independent fair bits. These choices
are shared by all slices of the slot.

An edge with left member of address $x$ and proposal $\mathsf w$ at a meeting is \emph{sent} as follows.
If the center cell of the member with word $\mathsf w$ is not in the image of the injection, the edge is
sent nowhere in this replica. Otherwise let the row cell with word $\mathsf w'$ be its preimage. The target
is the row of that row cell whose address is obtained from $x$ by adding $\ell_\beta$ to every
offset and by translating the stage-$i$ bank of every letter bit $\beta$ with
$\mathsf w_\beta\oplus\mathsf w'_\beta\oplus\ell_\beta=1$ by the guess vector; these bits lie outside the past.
For a true edge the target decodes $\mathsf w'$. For fixed positions and a paired true cell this is a
bijection between the addresses decoding $\mathsf w$ and those decoding $\mathsf w'$, so every row in the image
receives, in every slice of the meeting slot, exactly $R$ true left members, with all their
blocks. A wrong edge whose left address is not exceptional reaches the row that decodes the
\emph{reference word} $\hat{\mathsf w}$, defined as the actual word of the left member with the bits
$\ell_\beta$ added. Thus $\hat{\mathsf w}$ agrees with $\mathsf w'$ on the past of $t$, agrees with the actual left
member on the $K$ sign bits of the meeting clock starting with the current period, and has fresh
independent bits elsewhere outside the past.

\begin{lemma}\label{lem:dlb-intersect}
In every replica, at every node, for distinct scenarios $\mathsf a\neq\mathsf a'$ and every row,
the number of edges of $E_{\mathsf a}\cap E_{\mathsf a'}$ sent to the row is
$O(RN_i0.6^{m_i})=o(R)$.
\end{lemma}

\begin{proof}
Such an edge has a left member whose stage-$i$ position is one where $\mathsf a$ and $\mathsf a'$
have the same label. Fix the positions, the indices and the tag of the left member. The number of
center cells is a constant depending on the calendar, and for each cell the address map is
invertible, so at most a constant number of left members with these data send edges to the row,
each through $N_i$ partners. The positions with agreement form a fraction at most $0.6^{m_i}$ of
all positions, and $0.6^{m_i}N_i\le(0.6\cdot2^{1/4})^{m_i}\to0$. It is essential here that rows
forget the positions.
\end{proof}

\paragraph{Size.}
By the monomial count, $\log U\le\exp(O(\sqrt m\log m))$, and $\log R=O(m\log m)$; hence
$\log V\le\exp(O(\sqrt m\log m))$, and $V\ge2^m$ for large $m$. A node at stage $i$ has
$O(V2^{m_i}N_i)$ edges, since there are $O(1)$ proposals per member and at most $2^{m_i}$ guesses.
The number of updates is therefore at most
$2\mathcal S_{d_0}+O(V\sum_i\mathcal S_{i-1}2^{m_i}N_i)=O(V\mathcal S_{d_0})$.

\subsection{The local oracle}\label{sec:dlb-local}

\paragraph{Hidden weights.}
Independently for every node at stage $i$ and every \emph{incidence} $(\mathsf a,e)$ with
$e\in E_{\mathsf a}$, a bit is \emph{planted} with probability $\varpi_i=C_{\rm pl}/N_i$, where
$C_{\rm pl}$ is a large constant depending on $\epsilon$. The \emph{nominal weight} of an incidence
is $1-2\epsilon$ if it is planted and $2\epsilon$ otherwise. The oracle uses $\Gamma$ colorings of
the edges, introduced below, and in every coloring each incidence has its own perturbed weight;
in this subsection $Y_{\mathsf ae}$ denotes the perturbed weights of one coloring, all within
$\epsilon$ of nominal. Constants hidden in $O_\gamma(\epsilon)$ may depend on $\gamma$ and on the
calendar but not on $m$.

Work at one node, in one replica, with the set $E$ of edges sent to one row, and restrict each
$E_{\mathsf a}$ to $E$. The local oracle is defined on mass vectors $x\in[0,1/R]^E$; a set of edges
corresponds to the vector with $x_e=1/R$ on the set and zero elsewhere. Write $s=\sum_ex_e$.

\paragraph{Scenario minima.}
For a set $I$ of scenarios and an edge $e$, let $u_e(I)$ be $1$ if $e$ lies in none of the lists
$E_{\mathsf a}$, $\mathsf a\in I$, let it be $Y_{\mathsf ae}$ if $e$ lies in exactly one of them,
$E_{\mathsf a}$, and $0$ otherwise. Let $k=\lceil20/(\gamma\epsilon)\rceil$,
$\vartheta=\epsilon/(20k)$ and $r_I=\epsilon|I|-\vartheta\binom{|I|}2$. For a coefficient vector
$d$, which is either $d_e=1$ for all $e$ (the plain choice) or, for a scenario $\mathsf a$,
$d_e=1/\gamma$ on $E_{\mathsf a}$ and $d_e=1$ elsewhere (the boosted choice), let $G_d$ be the
minimum of the \emph{cap} $2/\gamma$ and of the brackets
\[
 r_I+\sum_ex_ed_eu_e(I),\qquad|I|\le2k .
\]
Independent noise, with a common infinitely differentiable density supported in
$(-\vartheta/10,\vartheta/10)$, is added to the cap and to every nonempty penalty $r_I$, with
independent draws for the plain and the boosted choice. For the boosted choice we further subtract
$\vartheta|I|/2$ from every penalty and $k\vartheta$ from the cap. The noise is integrated out
exactly below. Write $G$ for the plain minimum and $G^{\mathsf a}$ for the boosted one.

\begin{lemma}\label{lem:dlb-min}
At every value of the noise, $G$ and $G^{\mathsf a}$ are normalized, monotone, and have
decreasing increments along every coordinate as any coordinates increase. Moreover
$G^{\mathsf a}\ge G-2k\vartheta$, and along every coordinate the increments of
$\gamma G^{\mathsf a}$ are at most those of $G$.
\end{lemma}

\begin{proof}
Within any family of at most $2k$ scenarios the brackets are jointly submodular in $(I,x)$:
the coefficients $d_eu_e(I)$ decrease as $I$ grows, and adding two scenarios $\mathsf a,\mathsf a'$
has mixed difference at most $-\vartheta+0.4\vartheta+|E_{\mathsf a}\cap E_{\mathsf
a'}|/(\gamma R)<0$ for large $m$, by Lemma~\ref{lem:dlb-intersect}. A bracket with $|I|\ge k$
exceeds the cap since $r_I\ge0.9\epsilon|I|$, so a minimizing bracket below the cap has fewer
than $k$ scenarios. For two mass vectors with minimizers $I$ and $I'$ below the cap, the brackets
of $I\cap I'$ and $I\cup I'$ prove the lattice inequality at the coordinatewise minimum and
maximum; if a cap binds, monotonicity suffices. The empty bracket shows normalization, all
coefficients are nonnegative, and concavity in each coordinate holds for a minimum of affine
functions. Lattice submodularity and coordinatewise concavity give the decreasing increments.

Every boosted bracket is at least the plain one minus $k\vartheta+0.2\vartheta$, and so is the boosted
cap, so $G^{\mathsf a}\ge G-2k\vartheta$. Along one coordinate, the boosted brackets are the plain
brackets $\mathcal H(I)$ plus a function $\mathcal D(I)$ that decreases strictly as $I$ grows,
since the change of the noise difference per added scenario is at most $0.4\vartheta$ and is
covered by the extra decrement $\vartheta/2$, and since $d^{\mathsf a}\ge d$ and $u$ decreases.
When both minima are below their caps and $I$, $J$ minimize $\mathcal H$ and $\mathcal H+\mathcal
D$ respectively, submodularity gives
$\mathcal H(I)+\mathcal H(J)+\mathcal D(J)\ge\mathcal H(I\cap J)+\mathcal H(I\cup J)+\mathcal
D(I\cup J)$, so $I\cup J$ minimizes $\mathcal H+\mathcal D$. Away from finitely many breakpoints
the slope of $\gamma G^{\mathsf a}$ is therefore $\gamma d^{\mathsf a}_eu_e(I\cup J)\le
d_eu_e(I)$, the slope of $G$. If the plain cap binds, every boosted bracket below size $k$ is at
least the plain cap minus $k\vartheta/2+\vartheta/5$, which exceeds the boosted cap, so the boosted
slope vanishes on that piece; if only the boosted cap binds the claim is trivial. Integrating the
slopes proves the comparison.
\end{proof}

\paragraph{Switched values.}
Let $\mathsf h(v)$ be the average of $\min(v,c)$ over $c$ with a smooth density supported in
$(1-\epsilon,1)$, and put
\[
 g=1-e^{-\gamma G},\qquad H_{\mathsf a}=\mathsf h\bigl((1-\gamma)\gamma G^{\mathsf a}\bigr),\qquad
 g_{\mathsf a}=\gamma\bigl[1-e^{-\gamma G}(1-H_{\mathsf a})\bigr].
\]
For a set $Z$ of \emph{activated} child scenarios, the local value is $g$ if $Z=\varnothing$,
$1-\gamma+g_{\mathsf a}$ if $Z=\{\mathsf a\}$, and $1$ if $|Z|\ge2$, averaged over the noise.

\begin{lemma}\label{lem:dlb-switch}
The local value is normalized, jointly monotone and submodular in the edge set and $Z$, with values
in $[0,1]$.
\end{lemma}

\begin{proof}
The functions $1-e^{-\gamma G}$ and $1-(1-H_{\mathsf a})e^{-\gamma G}$ have decreasing nonnegative
increments, since a product of nonincreasing missed fractions in $[0,1]$ with this property has
it as well: the increment of one factor is multiplied by the other factor, evaluated at the old
and new states successively. The derivative of $g_{\mathsf a}$ along any edge coordinate is at
most $\gamma e^{-\gamma G}(\gamma+1-\gamma)\partial G=\partial g$, by $\mathsf h'\le1$ and
Lemma~\ref{lem:dlb-min}; so edge increments do not increase with activations. Since
$g_{\mathsf a}\ge\gamma g$, the first activation gain $1-\gamma+g_{\mathsf a}-g$ is nonnegative,
and it dominates the second activation gain $\gamma-g_{\mathsf a'}$ because
$1-2\gamma+g_{\mathsf a}+g_{\mathsf a'}-g\ge(1-2\gamma)(1-g)>0$, where $1-g\ge e^{-3}$. Further
activations have zero gain. Averaging over the noise preserves all these properties.
\end{proof}

\paragraph{Why approximate in the hidden weights.}
A query may involve all rows simultaneously. To keep the information argument of
Section~\ref{sec:dlb-info} affordable we replace the averaged local values by functions that are
within $O_\gamma(\epsilon)$ in value, retain the exact order properties, and for zero or one
activation are an average over $\Gamma=O_{\gamma,\epsilon}(\log V)$ colorings of terms each of
which is affine in the perturbed weights of any single color class of that coloring when all other
weights are fixed. The same family of colorings is used at all nodes and rows, every coloring has
its own perturbed weights, and colors are attached to edges, so all incidences of an edge have the
same color in a given coloring.

\paragraph{Reduction to boundedly many inputs.}
Let $s_*=10/(\gamma\epsilon)$. If $s\ge s_*$, every minimum equals its noisy cap: in every bracket
all but $o(1)$ of the mass has coefficient at least $\epsilon$, by Lemma~\ref{lem:dlb-intersect},
so the bracket exceeds $10/\gamma-o(1)$. There the averaged answer is a deterministic constant.
Suppose $s\le2s_*$ and put $\zeta=\gamma\epsilon/8$. A list of mass
$s_{\mathsf a}=\sum_{e\in E_{\mathsf a}}x_e\le2\zeta$ never occurs in a minimizing bracket, since
removing it saves at least $\epsilon/2$ of penalty at a cost of at most $2\zeta/\gamma$. Any $j$
lists of mass above $\zeta$ carry total mass at least $j\zeta-o(1)$, by the pairwise intersection
bound, so only boundedly many lists have mass above $\zeta$, or even above $\zeta/2$.

Independently include each list in a subfamily with a smooth probability $\psi(s_{\mathsf a})$,
where $\psi$ vanishes up to $\zeta$ and equals one from $2\zeta$ on, restrict the brackets to
subsets of the subfamily, and average over the subfamilies. This changes no value. For a given
subfamily the minima depend on finitely many inputs: the deterministic aggregates of the masses
in the Boolean combinations of its lists, and the hidden sums of masses times perturbed weights. The
noise-averaged function is smooth in these inputs, with derivatives of every fixed order bounded on
compact boxes. Indeed, subtract the empty bracket from all candidates including the cap; the
remaining minimum with zero is convolved in all differences with a smooth kernel, and the
subtracted scalar enters smoothly through the exponential and $\mathsf h$. The plain and boosted
averages factor by independence. The number of inputs and the boxes are bounded in terms of
$\gamma$ and $\epsilon$ alone.

\paragraph{Polynomial approximation and colorings.}
On a box containing all inputs, approximate each such smooth function by a polynomial, uniformly
together with its derivatives through order two. For instance, on a rescaled unit cube use the
tensor Bernstein polynomial of order $n'$ in each variable, which is the expectation of the
function at independent binomial counts divided by $n'$; differentiating replaces values by
forward differences times falling factorials with reduced binomial order, scaled differences of
order at most two converge uniformly to derivatives by integration over mesh intervals, and the
random arguments concentrate by the variance bound $1/(4n')$. There are finitely many templates up
to relabeling. Blend the approximation with the constant cap answer by a smooth cutoff in $s$ that
equals one up to $s_*$ and zero from $2s_*$ on, and subtract the value error at the origin, for each
activation type, times the same cutoff, so that no error remains at the origin. By the chain rule
the resulting functions have arbitrarily small errors in values and in first and second partial
derivatives in the mass coordinates, uniformly in $m$, since every aggregate is linear with
bounded coefficients, the cutoffs and the subfamily probabilities have bounded derivatives, and
only boundedly many lists are relevant near any point.

Expand each polynomial in the hidden sums, keeping deterministic inputs as coefficients. A hidden
factor has the form $\sum_ex_ev_e$, where $v_e$ is a bounded multiple of a perturbed weight or zero.
In every expanded product, delete the terms in which two hidden factors use edges of the same color,
and average the resulting answers over the colorings. Choose a small constant $\kappa>0$ and a
constant number of colors such that two edges receive the same color with probability below
$\kappa/2$. Independent uniform colorings, a binomial tail bound and a union bound over the
$V^{O(1)}$ pairs of edges give a fixed family of $\Gamma=O_\kappa(\log V)$ colorings in which every
pair of distinct edges has the same color in at most a fraction $\kappa$ of the colorings. Use the
same family for both activation types.

For values, first partial derivatives, and mixed partial derivatives on \emph{distinct} edges, the
deletion costs $O(\kappa+1/R)$ after averaging, with a constant depending on the polynomials. For a
product of degree $j$, bound the absolute values of the deleted terms by products of masses, with at
most two factors fixed by differentiation. For a specified colliding pair of distinct edges the
averaged collision indicator is at most $\kappa$, and each unrestricted sum of masses is at most
$2s_*$. A colliding pair with equal edges costs at most $1/R$ times a bounded factor, since at least
one of the two masses is summed against a fixed edge or equals the other. Summing over pairs proves
the claim; derivatives falling on deterministic coefficients obey the same bounds, and the argument
allows the weights to differ between colorings.

\paragraph{Restoring exact order properties.}
Finally mix the approximate local value with weight $\epsilon$ of a deterministic \emph{switch}
whose values at zero, one, and at least two activations are
\[
 0.2(1-e^{-s}),\qquad0.8+0.1(1-e^{-s}),\qquad1,
\]
and keep the answer for at least two activations exactly equal to one. On $s\le2s_*$ the switch
supplies strictly positive uniform slack in all first derivatives, strictly negative mixed second
derivatives for zero and one activation, a positive gap between the edge derivatives at zero and at
one activation, positive activation gains, and a positive difference between the first and second
activation gains. Choose the polynomial accuracy, then $\kappa$, then $m$, so that all errors,
including those in differences, are below this slack. For $s\ge2s_*$ the cap answers are unchanged
before mixing. Integrating the derivative inequalities along coordinate segments and rectangles
proves exact monotonicity and submodularity on sets. The value of the empty set with no activation
is zero, and monotonicity in the activations bounds all values by one. All choices are deterministic
except for the planted bits and their perturbations, and the polynomial formulas extend to arbitrary
weights for simulation without any test of validity. We call the result the \emph{local oracle}; it
differs from the switched values by $O_\gamma(\epsilon)$.

\subsection{The objective}\label{sec:dlb-objective}

\paragraph{Scores.}
Fix a replica and a row. For every slot $t$ we define an \emph{offer score}, using the local oracles
of the nodes of slot $t$ for this row and replica. Fix a starting slice $\ell_0\in[L]$. At a node of
the last slice the score is the local oracle with no activation. At a node of an earlier slice
$\ell\ge\ell_0$ the score is the expected local oracle when each child scenario is activated
independently with probability equal to the score of that child's node. The scores of all nodes of
the starting slice $\ell_0$ are combined as one minus the product of their missed fractions, where
the \emph{missed fraction} of a score is one minus the score. The offer score of slot $t$ is the
average of this quantity over $\ell_0\in[L]$. The \emph{row score} is one minus the product over all
slots of the missed fractions of the offer scores. Let $\mathcal F$ be the average of the row scores
over rows, with probability proportional to weight, and over replicas. Clock edges do not affect
$\mathcal F$.

All scores are normalized monotone submodular functions with values in $[0,1]$, also on sets
containing edges of incompatible branches. In the recursion, the local increments decrease under a
coupling of the activated sets by inclusion. The increment of an edge below a child equals the
increase of that child's score times the expected activation gain given the other switches; both
factors are nonnegative and decreasing, by induction and Lemma~\ref{lem:dlb-switch}, because the
local node and the different children have disjoint sets of edges. Combinations by one minus a
product of missed fractions over disjoint grounds are handled in the same way.

On a \emph{legal} set, one consisting of edges present at a single time, only the nodes on one path
contain edges, so at most the child on the path can be activated, with probability equal to its
score. Hence, with all other stages fixed, $\mathcal F$ on a legal set is an affine combination of
the two local oracles (no activation and one activation) of the stage-$i$ node for each row and
replica, with coefficients that do not depend on the hidden weights of stage $i$: the stage lies in
one slot, so only one offer score of a row depends on it, and offer scores are averages over
starting slices of compositions of maps that are affine in the activation probability.

\paragraph{Integer values.}
If the planted bits and the perturbed weights are \emph{regular}, meaning that every perturbed
weight is within $\epsilon$ of its nominal value, let $m_\cup$ be the number of edges ever inserted
and define
\[
 f(B)=\lfloor m_\cup^4\mathcal F(B)\rfloor+3\bigl(2m_\cup|B|-|B|^2\bigr)
\]
for sets $B$ of inserted edges; edges outside the union are ignored. Otherwise $f\equiv0$. The
correction has first differences at least three and mixed differences $-6$ on sets of at most
$m_\cup$ edges, which absorbs the rounding, so $f$ is normalized, monotone and submodular with
integer values of $O(\log n)$ bits, and $f/m_\cup^4$ differs from $\mathcal F$ by $O(m_\cup^{-2})$.
We express values in units of $m_\cup^4$ from now on.

\paragraph{Two local estimates.}
Consider a path, a row, a replica and a stage on the path, with $\mathsf a$ the actual scenario of
the stage. For a set of edges sent to the row at this node, let $\bar x$ be the mass of its wrong
edges, $\bar x_{\rm pl}$ the mass of its edges in $E_{\mathsf a}$ whose incidence with $\mathsf a$ is planted,
and $\bar x_{\rm un}$ the mass of its other edges in $E_{\mathsf a}$. The bracket $I=\{\mathsf a\}$ gives
\[
 G\le2\epsilon+\bar x+\bar x_{\rm pl}+3\epsilon\bar x_{\rm un},\qquad\gamma G^{\mathsf a}\le2\epsilon+\gamma\bar x+\bar x_{\rm pl}+3\epsilon\bar x_{\rm un} .
\]
Let $D'$ be the missed fraction of the child's score ($D'=1$ at the last slice). Before the
approximation the missed fraction of the node is the noise average of
$e^{-\gamma G}[D'+\gamma(1-D')(1-H_{\mathsf a})]$, and $H_{\mathsf a}\le\gamma G^{\mathsf a}$;
hence it is at least
\begin{equation}\label{eq:dlb-lower-rec}
 e^{-\gamma\bar x}\bigl[(1-\gamma)D'+\gamma\bigr]-\gamma^2\bar x-O_\gamma(\epsilon+\bar x_{\rm pl}+\epsilon\bar x_{\rm un}).
\end{equation}
In the other direction, suppose the set consists of edges of $E_{\mathsf a}$ with planted incidences,
of total mass $z\le1$. All brackets then satisfy $G\ge z-O_\gamma(\epsilon)-o(1)$ and $\gamma
G^{\mathsf a}\ge z-O_\gamma(\epsilon)-o(1)$, because only $o(1)$ of the mass lies in pairwise
intersections of the boundedly many relevant lists and the caps exceed $z$. Since
$1-H_{\mathsf a}\le\gamma+1-z+O_\gamma(\epsilon)+o(1)$, the missed fraction is at most
\begin{equation}\label{eq:dlb-upper-rec}
 e^{-\gamma}D'+\gamma^2+O_\gamma(\epsilon+1-z)+o(1).
\end{equation}
Both estimates hold for the local oracle as well, since it differs from the switched values by
$O_\gamma(\epsilon)$.

\begin{lemma}\label{lem:dlb-geometric}
Let nonnegative numbers $\bar x_1,\ldots,\bar x_L$ be the wrong masses at the nodes of one slot on a
path, and $\bar x=L^{-1}\sum_\ell\bar x_\ell$. If the missed fractions satisfy
\eqref{eq:dlb-lower-rec} with the error terms omitted, then the offer missed fraction is at least
$1/(1+\bar x)-3\sqrt\gamma$. If instead every node has planted mass $z_\ell$ and satisfies
\eqref{eq:dlb-upper-rec} with the error terms omitted, then the offer missed fraction is at most
$2/(\gamma L)+2\gamma$. Error terms add up over the slices of the slot.
\end{lemma}

\begin{proof}
Unrolling the recursion without the term $\gamma^2\bar x_\ell$ from a uniformly random start
$\ell_0$ shows that the mean missed fraction equals
\[
 \Ex{\exp\Bigl(-\gamma\sum_{\ell=\ell_0}^{\min(L,\ell_0+N-1)}\bar x_\ell\Bigr)},
\]
where $N$ is independent of $\ell_0$ and geometric with success probability $\gamma$ on the positive
integers: at each node the walk stops with probability $\gamma$ and continues otherwise. Given $N$,
the expected sum over $\ell_0$ is at most $N\bar x$, since every slice is covered by at most $N$
starts. By Jensen's inequality the display is at least
$\sum_{k\ge1}\gamma(1-\gamma)^{k-1}e^{-\gamma k\bar x}=\gamma/(e^{\gamma\bar x}-1+\gamma)$. If
$\bar x>\gamma^{-1/2}$ the claim is trivial. Otherwise $t=\gamma\bar x\le\sqrt\gamma$ and
$e^t-1\le t(1+2\sqrt\gamma)$, so the display is at least $1/(1+\bar x(1+2\sqrt\gamma))\ge
1/(1+\bar x)-2\sqrt\gamma$. The recursion is monotone in $D'$ with slopes at most $1-\gamma$, so the
accumulated terms $\gamma^2\bar x_\ell$ contribute at most $\gamma^2\sum_\ell\bar
x_\ell\,L^{-1}\sum_{\ell_0\le\ell}(1-\gamma)^{\ell-\ell_0}\le\gamma\bar x\le\sqrt\gamma$ on average.
For the second claim, unrolling gives at most $L^{-1}\sum_{\ell_0}e^{-\gamma(L-\ell_0+1)}
+\gamma^2/(1-e^{-\gamma})\le2/(\gamma L)+2\gamma$ for small $\gamma$. Errors propagate with slopes at
most one.
\end{proof}

\subsection{Queries reveal few planted edges}\label{sec:dlb-info}

Conditional on the planted bits, the perturbed weights are independent normal variables with the
nominal means and standard deviation $\varsigma=1/\log V$, independently for every incidence and
every coloring. By a union bound over the polynomially many incidences, the weights are regular
with probability $1-o(1)$.

\paragraph{Gaussian measurements.}
Consider a deterministic procedure that receives exact linear measurements of a vector $X$ with law
$N(\mu,\varsigma^2I)$, chosen adaptively. For each new measurement direction, subtract its
projection onto the preceding directions and normalize the remainder, ignoring zero remainders; let
$\upsilon_1,\upsilon_2,\ldots$ be the resulting orthonormal directions and define the
\emph{leverage} of a coordinate $\alpha$ as $\Lambda_\alpha=\sum_j\upsilon_{j,\alpha}^2$. The sum of
all leverages is at most the number of measurements. Under means $\mu^0$ and $\mu^1$ the relative
entropy between the two transcripts equals
\[
 \frac1{2\varsigma^2}\,\mathbb E_0\sum_j\langle\upsilon_j,\mu^1-\mu^0\rangle^2 :
\]
given the measurements so far, the Gaussian in the orthogonal complement keeps its projected mean
and its variance, so the transcript splits into one-dimensional normal observations, and the
expected log-likelihood ratios add (stopped procedures are padded with null steps). If at most $b'$
coordinates of the mean change, each by at most one, Cauchy--Schwarz and Pinsker's inequality show
that the probability of any event, and the expectation of any $[0,1]$-valued statistic of the
transcript, changes by at most
\begin{equation}\label{eq:dlb-pinsker}
 \frac1{2\varsigma}\sqrt{b'\,\mathbb E_0\textstyle\sum_{\alpha\ \rm changed}\Lambda_\alpha}.
\end{equation}

\paragraph{The simulation.}
Fix a randomized algorithm and cap its number of queries at
\[
 Q=\lfloor V\mathcal S_{d_0}2^{m_{d_0}/16}\rfloor,
\]
after which it outputs empty matchings; fix its random tape, which can be averaged back in at the
end. We simulate the oracle by the formulas of Sections~\ref{sec:dlb-local}
and~\ref{sec:dlb-objective} without testing regularity, so the simulated and the true answers agree
on regular outcomes.

Fix a stage $i$ and an incidence $\alpha=(\text{node},\mathsf a,e)$ of stage $i$. Condition on all
planted bits other than that of $\alpha$, on all perturbed weights of other stages, and, in each
coloring, on all stage-$i$ weights whose edges do not have the color of $e$ in that coloring. The
remaining unknowns form, in each coloring, the \emph{block} of stage-$i$ weights of edges with the
color of $e$. These unknowns are independent Gaussians, and the conditioned quantities have the same
law under both values of the bit, because every copy of the changed mean is among the unknowns. By
Section~\ref{sec:dlb-objective}, the answer to a legal query is an affine combination of local
oracles at stage $i$, and each of those is an average over colorings of terms affine in the block of
that coloring. Hence one exact linear measurement of each block, followed by the prescribed
rounding, produces the answer; the strategy sees only the rounded value. The direction of the
measurement in a block depends on the query, on the weights of the other colors of that coloring and
on the other stages, but not on which blocks are retained in the other colorings.

On a realized transcript compute, for every coloring and every color, the leverages of the block of
that color, by orthonormalizing the sequence of its measurement directions over the queries made.
Since the directions of a block do not depend on the blocks retained in other colorings,
orthogonalization across the retained blocks is separate orthogonalization within each block. So the
leverages are defined simultaneously for all target incidences. Let $\Lambda_\alpha$ be the sum of the
leverages of the $\Gamma$ copies of $\alpha$. On every transcript of at most $Q$ queries,
$\sum_\alpha\Lambda_\alpha\le O(\Gamma Q)$ at stage $i$, since the number of colors is constant.

\begin{lemma}\label{lem:dlb-info}
At a uniformly random evaluation, the expected number of output edges that lie in $E_{\mathsf a}$ for
the actual scenario $\mathsf a$ of their stage and whose incidence with $\mathsf a$ is planted is
$o(V)$.
\end{lemma}

\begin{proof}
Fix stage $i$. For an incidence $\alpha$ let $P^b_\alpha$ be the conditional probability, given that
its bit equals $b$, that its edge is output at a uniformly random evaluation below the scenario of
$\alpha$; the uniform evaluation may be chosen after the simulation. By \eqref{eq:dlb-pinsker} with
$b'=\Gamma$, averaging over the conditioning and Jensen's inequality,
\[
 P^1_\alpha\le P^0_\alpha+\frac1{2\varsigma}\sqrt{\Gamma\,\Ex{\Lambda_\alpha}/(1-\varpi_i)},
\]
since the unconditional expected leverage is at least $1-\varpi_i$ times its expectation given bit
zero. Counting source members, proposals and partner indices, there are $O(\mathcal S_iVN_i)$
incidences at stage $i$. A matching uses $O(V)$ edges of any single node, so the same conditioning
gives $\sum_\alpha P^0_\alpha=O(\mathcal S_iV/(1-\varpi_i))$. Each pair (node, scenario) is above a
uniform evaluation with probability $1/\mathcal S_i$, so the expected number of output edges with a
planted incidence for the actual scenario of stage $i$ is, by Cauchy--Schwarz over $\alpha$,
\[
 \frac{\varpi_i}{\mathcal S_i}\sum_\alpha P^1_\alpha
 \le O\Bigl(\varpi_iV+\frac{\varpi_i\Gamma}{\mathcal S_i\varsigma}\sqrt{\mathcal S_iVN_iQ}\Bigr)
 =O\Bigl(\frac V{N_i}+V\sqrt{\frac{\Gamma^2Q}{\varsigma^2V\mathcal S_iN_i}}\Bigr).
\]
This includes queries made before the scenario starts. Now $\log_2(\mathcal S_{d_0}/\mathcal
S_i)\le3(m_i+1)/255$, while $\log\log V=O(\sqrt m\log m)$ and $m_i\ge m_{d_0}=\Omega(m)$, so
$\Gamma^2Q/\varsigma^2=O(\log^4V)\,V\mathcal S_{d_0}2^{m_{d_0}/16}=o(V\mathcal S_iN_i)$. Summing over
the $d_0$ stages and averaging over the random tape proves the lemma for the simulation; the true
oracle agrees with it except with probability $o(1)$, and the output has $O(V)$ edges.
\end{proof}

\subsection{Comparing the optimum with the output}\label{sec:dlb-compare}

We use a uniformly random evaluation, independent of the hidden data, and values in units of
$m_\cup^4$.

\paragraph{The optimum.}
In each true block of the actual scenario take a matching of edges whose incidences are planted.
Its expected size is at least $(1-2\epsilon)N_i$: process the first $\lceil(1-\epsilon)N_i\rceil$ left
vertices greedily; each still has at least $\epsilon N_i$ available partners and fails with
probability at most $e^{-C_{\rm pl}\epsilon}\le\epsilon$. The blocks are vertex-disjoint, so the union
over all stages of the path is a matching of present edges. In every replica, every usable row whose
first retirement occurs within $A$ trials receives in each slice of its retirement slot all the
blocks of $R$ true left members, hence expected planted mass at least $1-2\epsilon$ per slice. By
\eqref{eq:dlb-upper-rec} and Lemma~\ref{lem:dlb-geometric}, its offer score there is at least
$1-2/(\gamma L)-2\gamma-O_{\gamma,L}(\epsilon)-o(1)$ in expectation. Irregular outcomes cost at most
their probability. Therefore
\begin{equation}\label{eq:dlb-witness}
 \Ex{\OPT}\ge(1-\beta_\star-\beta_A)\bigl(1-2/(\gamma L)-2\gamma\bigr)-O_{\gamma,L}(\epsilon)-o(1),
\end{equation}
where $\beta_A$ is the $\mathcal L$-probability of no retirement within $A$ trials.

\paragraph{Arbitrary outputs.}
Fix a regular outcome, an evaluation and an output matching. Delete the wrong edges whose left
address is exceptional; there are $O(\xi)V+o(V)$ of them for fixed calendar and slice count. Deleting
any $j'$ edges lowers $\mathcal F$ by at most $O(j'/V)+O_\gamma(\epsilon)$: before approximation the
local increase per edge is at most $\gamma/R$, by the slope bound of the empty bracket and the switch
comparison; all combinations are one-Lipschitz in each argument, and each row has normalized weight
$O(1/U)$. Set aside the edges in $E_{\mathsf a}$ for the actual scenarios; let $j_*$ be the number of
those with planted incidences. Let $\mathsf S$ be the set of remaining (wrong) edges.

For $e\in\mathsf S$ at the meeting $(b,t,j)$ let $\omega_e$ be the past type of the sale and $\mathbf s_e$
the block of $K$ actual signs of the left endpoint on clock $b$ starting with the period containing
$t$. Put
\[
 L_{\omega,\mathbf s}=\sum_{e\in\mathsf S:\,(\omega_e,\mathbf s_e)=(\omega,\mathbf s)}\frac{w_j}{LV},\qquad
 x_{\omega,\mathbf s}=\frac{d(\omega)L_{\omega,\mathbf s}}{\mathcal W\,\pi(\omega)\,2^{-K}} .
\]
Both endpoints of $e$ set the record $j$ at the sale, since they decode the same past, and their next
$K$ signs are opposite. Summing \eqref{eq:dlb-pay} over the matching $\mathsf S$, bounding the sum of
the charges of the used vertices by the sum over all vertices, and averaging over fresh extensions of
the walks beyond the calendar, we get
\begin{equation}\label{eq:dlb-budget}
 (1-\eta)\sum_{\omega,\mathbf s}\bar z_{\omega,\mathbf s}L_{\omega,\mathbf s}\le F(S_0+A)\bigl(1+(J+K)\sigma\bigr).
\end{equation}
Indeed, on the fixed path every cohort decodes uniform words, so by \eqref{eq:dlb-charge} the
charges of the $V$ members of a cohort of clock $a$ sum to $V(1+(J+K)\sigma)$ in expectation over the
extension; each member owns $P^aL$ vertices, and clock $a$ has $F/P^a$ cohorts on each side. This uses
no independence between the output and the input. Since past types are drawn from $\alpha$ and blocks
are uniform under $\mathcal L$, and since $\mathcal W=FS_0(1-\eta)\sigma(J-D)$,
\[
 \Ex{\bar zx}=\frac p{\mathcal W}\sum_{\omega,\mathbf s}\bar z_{\omega,\mathbf s}L_{\omega,\mathbf s}
 \le p\,\frac{(1+A/S_0)(1+(J+K)\sigma)}{(1-\eta)^2(J-D)\sigma}\le p+\epsilon_1,
\]
once $\eta$ is small and then $S_0$ and $J$ are large, with $A$, $D$ and $K$ fixed.

\begin{lemma}\label{lem:dlb-loads}
Sample a row with probability proportional to its weight and an independent replica, and let $h$ be
the history of the row decoded on the path (its static past types and its blocks; the starting clock
and birth are not part of $h$). For each exposure of trial $i$ of the row, let $X$ be the total mass
of edges of $\mathsf S$ sent to the row in the slot of this exposure, divided by $L$, if the row is
usable and the exposure is not after its first retirement, and $X=0$ otherwise. Then the history $h$
has law $\mathcal L$, and
\[
 \Ex{X\mid h}\le\lambda\,x_{\omega_i(h),\mathbf s_i(h)},
\]
where $\omega_i(h)$ and $\mathbf s_i(h)$ are the past type and the signs of trial $i$, and $\lambda$ is the
parameter of the exposure. Every edge of $\mathsf S$ sent to a usable row is counted in some $X$.
\end{lemma}

\begin{proof}
Within a row cell the decoded words are uniform on the path, and copies are split according to
$\alpha^{\otimes A}$, so $h$ has law $\mathcal L$ independently of the starting clock, birth and
level. Fix an edge $e\in\mathsf S$ at the meeting $(b,t,j)$, a trial index $i$, and, for an indexed
exposure, its index. For a given history, the meeting determines the starting clock $b-i+1$ and the
birth slot uniquely, by subtracting the earlier anchor displacements and the displacement of the
exposure.

The edge is sent to a row only if its center cell is the image of a row cell retiring at this meeting
with type $\omega_e$; each eligible row cell has this property with probability one over the number of
terminal left cells of that type, which is at least $C_{\rm cp}2^Wh_j\pi(\omega_e)$. A row cell is
specified by its copy and its word; there are $C_{\rm cp}h_j\alpha^{\otimes A}(\tau)$ copies with
static tuple $\tau$. Hence the probability that the edge is paired with a row cell from any given
set of eligible (copy, word) pairs is at most the $(\alpha^{\otimes A}\times\text{uniform})$-probability
of that set divided by $\pi(\omega_e)$.

Now disintegrate the uniform word of the paired row cell according to its letters in the past of $t$.
All blocks of trials up to $i-2$ are in the past, by alignment and $P\ge K$. If the exposure is
ordinary, the block of trial $i-1$ is in the past as well; if it is indexed, the part of the block of
trial $i-1$ up to the arrival at the listed record, excluding the next step, is in the past, and in
particular the schedule of trial $i-1$, which was drawn from the first letter of its block, the
trigger and the reached index are fixed. For trial $1$ there is nothing to fix. Thus the past fixes
all anchors before trial $i$ and the exposure at $t$, and it shows that the row has not retired before
trial $i$ (a triggering trial does not retire). Given the past, an eligible word must make trial $i$
retire, which has probability $d(\omega_e)$ over the block of trial $i$ and its auxiliary bits, all
outside the past; and, for an indexed exposure, the preceding record must be designated as the
anchor, which has probability at most $\lambda$ over the remaining letters of the block of trial
$i-1$, by independence after the record. Conditions of resolution and usability only lower these
bounds.

The target row decodes the reference word: the letters of the past are those of the paired word, the
current $K$ signs of clock $b$ are $\mathbf s_e$, and all other letters outside the past are fresh. The later
blocks of the target history use other clocks and begin after the current period of clock $b$ has
started, and none of their periods has ended at $t$; for a fixed history the letters it reads are
fixed coordinates, disjoint between the past part and the fresh part. Hence the probability that the
target has history $h$, and that this exposure is the one of index $i$ at the slot $t$, is at most
\[
 \mathcal L(h)\,\lambda\,d(\omega_e)\,2^K/\pi(\omega_e),
\]
and it is zero unless $(\omega_e,\mathbf s_e)=(\omega_i(h),\mathbf s_i(h))$; the factor $2^K$ arises because the
current signs are forced rather than uniform. The probability of sampling a given row of level $j$ is
$w_j/(C_{\rm cp}U\mathcal W)$, and an edge has mass $1/R$ in the slice, so dividing by $L$, summing over
the edges of $\mathsf S$ and dividing by $\mathcal L(h)$ yields the bound.

Finally, if an edge of $\mathsf S$ is sent to a usable row, the paired word and the target share the
past, so the argument above shows that the target has an exposure at $t$ that is not after its first
retirement. Different exposures of a row lie in different slots.
\end{proof}

\paragraph{The upper bound.}
For a row, the product of the missed fractions of its offer scores is at least the product over the
slots of exposures, by Lemma~\ref{lem:dlb-loads}, of $1/(1+X)-3\sqrt\gamma$, minus the error terms of
\eqref{eq:dlb-lower-rec}, if the row is usable; for an unusable row we use the lower bound zero. Every
row has at most $25A$ exposures. Conditional on $h$, the function $\prod(1+X)^{-1}$ of the loads is
convex, being the exponential of a convex function. Jensen's inequality, Lemma~\ref{lem:dlb-loads},
monotonicity in the loads, and Proposition~\ref{prop:dlb-finite} with the budget just proved, show
that the average over rows and replicas of $\prod(1+X)^{-1}$, taken over exposures through the first
retirement or trial $A$, is at least $T+\delta_1$. The error terms $O_\gamma(\bar x_{\rm pl}+\epsilon\bar x_{\rm un})$, averaged
with the row weights, cost at most a constant times $j_*/V+\epsilon$, as in the deletion estimate.
Altogether, every output matching on a regular outcome satisfies
\begin{equation}\label{eq:dlb-upper}
 \mathcal F(M)\le r-\delta_1+\beta_\star+75A\sqrt\gamma+O_{\gamma,L}(\xi+\epsilon+j_*/V)+o(1).
\end{equation}

\paragraph{Choice of parameters and conclusion.}
Let $\epsilon_1,\delta_1$ be as in Proposition~\ref{prop:dlb-finite}. Choose $A$ with $\beta_A\le\delta_1/16$,
then $D$, $K$ and the coins as in Proposition~\ref{prop:dlb-finite} and $\eta$ small enough for
Lemma~\ref{lem:dlb-pay}; then $S_0$ and $J$ for the budget, $H_0$, the clock ratio $P$ and the
calendar length $F$ such that $\beta_\star\le\delta_1/16$. Next choose $\gamma$ with
$75A\sqrt\gamma+2\gamma\le\delta_1/8$, then $L$ with $2/(\gamma L)\le\delta_1/16$, then $\epsilon$ and
$\xi$ so small that the error terms in \eqref{eq:dlb-witness} and \eqref{eq:dlb-upper} are at most
$\delta_1/16$, then the polynomial accuracy and $\kappa$, and finally $m$ large. By
Lemma~\ref{lem:dlb-info} the expected value of $j_*/V$ at a uniform evaluation is $o(1)$ for the
capped algorithm. Thus the capped algorithm earns at most $r-3\delta_1/4$ in expectation at a uniform
evaluation, whereas $\Ex{\OPT}\ge1-\delta_1/2$ by \eqref{eq:dlb-witness}; note that
$r(1-\delta_1/2)\ge r-3\delta_1/4+\delta_1/2$.

Suppose the algorithm guarantees $\Ex{f(M_t)}\ge r\OPT_t$ at every fixed time on every input. Then
this holds on average over the hidden data and a uniform evaluation. The algorithm and its capped
version agree unless the algorithm makes more than $Q$ queries, and all values are at most two in
our units, so the probability of making more than $Q$ queries is at least $\delta_1/4-o(1)$.
Hence some fixed input forces $\Omega(Q)$ expected queries, while the number of updates is
$O(V\mathcal S_{d_0})$. The expected amortized number of queries is therefore
$\Omega(2^{m_{d_0}/16})=2^{\Omega(m)}$.

\paragraph{Size.}
The number of vertices, including the endpoints of clock edges, has logarithm at most
$\exp(O(\sqrt m\log m))$. Given a sufficiently large $n$, take
$m=\lfloor c_0(\log\log n/\log\log\log n)^2\rfloor$ for a sufficiently small constant $c_0>0$, so that
the construction has at most $n$ vertices, and add isolated vertices. The answers have $O(\log n)$
bits. This proves the monotone part of Theorem~\ref{thm:dlb-main}.

\subsection{Nonnegative objectives}\label{sec:dlb-signed}

We extend the monotone construction by a hidden partition of a few isolated edges, in the spirit of
Vondr\'ak's symmetry gap~\cite{Vondrak2013symmetry}. Before the tree, insert $2k'$ isolated edges on
new vertices, present throughout, where $k'=\lceil C'\log V\rceil$. Independently color a uniformly
random half of them red and the others blue. For a set of edges let $\chi_{\rm r}$ and $\chi_{\rm b}$ be the fractions of
red and of blue isolated edges it contains, put $\tilde u=(\chi_{\rm r}+\chi_{\rm b})/2$, $\tilde z=(\chi_{\rm r}-\chi_{\rm b})/2$ and
$H=\tilde u^2-(|\tilde z|-\xi')_+^2$ for a small rational $\xi'>0$, and with $c_1=r^2/(2-3r)$ define the value
of a set whose old part (edges of the monotone construction) is $B$ by
\[
 (1-H)\,f(B)/m_\cup^4+2c_1(\tilde u-H).
\]
This is normalized and nonnegative, since $0\le\chi_{\rm r}\chi_{\rm b}\le H\le\tilde u^2\le\tilde u$. The partial derivatives
of $H$ in $\chi_{\rm r}$ and $\chi_{\rm b}$ are $\tilde u\mp\operatorname{sgn}(\tilde z)(|\tilde z|-\xi')_+$, which are
nonnegative and nondecreasing in each variable, because the signed threshold
$\tilde z\mapsto\operatorname{sgn}(\tilde z)(|\tilde z|-\xi')_+$ is one-Lipschitz and nondecreasing. Hence old
marginals are scaled by $1-H\ge0$ and decrease, and the marginal of an isolated edge is
$c_1/k'-(f(B)/m_\cup^4+2c_1)\Delta H$, which decreases as edges are added; so the function is
submodular, and only the isolated edges can have negative marginals. Multiplying by $4k'^2m_\cup^4$
times the denominator of $c_1$ and the squared denominator of $\xi'$ gives integer answers of $O(\log
n)$ bits.

Simulate the oracle with $H=\tilde u^2$, which does not depend on the colors. For any fixed set,
$\Prb(|\tilde z|>\xi')\le2\exp(-k'\xi'^2/4)$: reveal the colors of the isolated edges of the set
one at a time and apply the Azuma--Hoeffding inequality to the Doob martingale of the number of red
edges in the set, whose increments are at most one because exchanging the colors of two edges
changes that number by at most one. Since the simulation does not depend on the colors, the sets it
queries and outputs are independent of the coloring. With $C'$ large, a
union bound over the $Q$ queries and the $\mathcal S_{d_0}$ evaluations shows that the simulation
agrees with the true oracle, and the true outputs with the simulated ones, except with probability
$o(1)$. The information argument therefore applies unchanged, and the pointwise bound
\eqref{eq:dlb-upper}, with negligible expected count errors, bounds the expected value of the
output, up to arbitrarily small errors, by
\[
 \max_{0\le\tilde u\le1}\bigl\{r(1-\tilde u^2)+2c_1(\tilde u-\tilde u^2)\bigr\}=r+\frac{c_1^2}{r+2c_1}
 =\frac{4r(1-r)^2}{(2-3r)(2-r)} ,
\]
the maximum being attained at $\tilde u=c_1/(r+2c_1)$. On the other hand, the witness together with
all red edges has $\tilde u=1/2$ and $H\le\xi'$, hence value at least $1+c_1$ up to arbitrarily small
errors, where $1+c_1=(1-r)(2-r)/(2-3r)$. The ratio of the two leading terms is
\[
 \frac{4r(1-r)}{(2-r)^2}=0.2527571666\ldots<r'=0.2527572 .
\]
Choosing $\xi'$ and all error terms small enough as before, an algorithm guaranteeing ratio $r'$ must
exceed $Q$ queries with probability bounded below by a positive constant, and the bound on the number
of vertices is unchanged up to the $O(\log V)$ new vertices. This proves the second part of
Theorem~\ref{thm:dlb-main}. For $r=0.258449$ the guaranteed ratio corresponds to the factor
$1/r'=3.95636\ldots$, and we state Theorem~\ref{thm:dyn-lower} with the smaller factor $3.956$.

\subsection{Verification of the certificate}\label{sec:dlb-verify}

The certificate is the one of Section~\ref{sec:s-lower}. The ancillary files are \texttt{slb\_overlap\_table.txt} (the tables $G$ and $G_0$, 11\,KB), \texttt{slb\_overlap\_prep.py}
(exact stationary law, 1\,KB) and \texttt{slb\_overlap\_check.cpp} (schedules, integration and checks, 8\,KB).
With binary64 round-to-nearest arithmetic and assertions enabled, run
\begin{verbatim}
clang++ -O3 -std=c++17 -ffp-contract=off anc/slb_overlap_check.cpp \
    -o check
python3 -I anc/slb_overlap_prep.py anc/slb_overlap_table.txt \
    | ./check
\end{verbatim}
The run takes about a minute on one core, all assertions pass, and it prints the three blocks of
numbers summarized below.

\paragraph{What the programs compute.}
The Python program solves the stationary equations of the state chain exactly over the rationals,
replacing one redundant equation by the normalization; uniqueness follows from the reset. The
\texttt{C++} program forms the joint probabilities $q_{ij}$. For each signal, the function
\texttt{calc} first runs $30$ iterations that generate schedules: it proposes sets $S_l$ of states
with large current reciprocals and chooses the start $n$ from the resulting scores. The schedules of
these iterations are then used with exact probabilities $(l+1)/465$ for $l=0,\ldots,29$. The final
iteration uses the computed binary numbers $d$ and $x$ as $d_s$ and $X_s$, clipping $d$ again at the
exact $1-t_s$; the array \texttt{D} averages trigger indicators with successive weights $2/(l+2)$, so
this clipping changes $d$ by less than $10^{-13}$. The array \texttt{F} multiplies the exposure
factors as power series in $w$, and \texttt{J} includes the extra ordinary factor; subtracting the
coefficients of $b$ gives $K_{sl}$. The coefficient bounds, the bounds on $f_s$ and $X_s$, and the
slope conditions of \eqref{eq:dlb-stats} are direct assertions; the slope conditions hold with more
than $8\cdot10^{-7}$ to spare. The search can resolve ties arbitrarily; only the produced schedules
and the checked inequalities matter, and no optimality of any parameter is used.

\paragraph{From base means to the changed law.}
The first printed block gives the base means of $d$, $\Phi$, $D$ (labelled \texttt{dev}) and of the
trigger probability, and for each $l$ the means of $w_s^lf_s$, of $(B_0(X_s)-1)K_{sl}$ and of
$|K_{sl}|$. The second block is diagnostic. The third block bounds the ranges of the conditional
means given the past: conditional on the past only the law of $h$ changes, since $(i,Y,U,k)$ has the
same law for every past, so the program averages over $(i,Y,U,k)$ the largest difference between the
values for the possible $h$, after averaging over $(v_0,j)$; the test $Y\le\theta_h$ includes all
possibilities because each threshold is a mesh point. Including the arithmetic allowances below, the
output gives the following enclosures, in units of $\epsilon_0$ except for the first, fourth and last
two rows of the left table.
\[
\begin{array}{c|cc}
 &\text{base mean}&\text{range}\\\hline
 d&[0.5083,0.5084]&0.0126\\
 \Phi&[18.5,18.7]&1260\\
 D&[-163,-162]&16800\\
 t&<0.452&\\
 |K_{s1}|&<0.53&\\
 |K_{sl}|,\ 2\le l\le18&<1.06&
\end{array}
\qquad
\begin{array}{c|rr}
 &|\text{base residual}|&\text{range}\\\hline
 R_1&1.1&1275\\
 R_2&0.25&246\\
 \sum_{l=3}^{18}|R_l|&0.07&55\\
 A_l\ (\text{each})&10&1175
\end{array}
\]
Here the residuals are computed from the base means, subtracting $m_l$ or $e_l$ before taking absolute
values. The run of the ancillary programs prints, for instance, the base means $0.508321936$ for $d$,
$18.609\epsilon_0$ for $\Phi$, $-162.25\epsilon_0$ for $D$ and $0.45054$ for $t$.

Since every conditional retirement probability is at least $0.5083-0.0126>0.495$, we get $p>0.495$,
and $p\le0.5084$ by the harmonic mean inequality; so the density $p/d(\omega)$ of the change of
measure is at most $1.028$ and has range at most $0.5084\cdot0.0126/0.495^2<0.0262$. For a nonnegative
statistic the changed mean is at most $1.028$ times the base mean, which gives the bounds on $\Ex{t_s}$
and $\Ex{|K_{sl}|}$ in \eqref{eq:dlb-stats}. For the other statistics the changed mean differs from
the base mean by a covariance, which is at most a quarter of the product of the ranges; thus each
mean moves by at most $0.0066$ times its displayed range, and the bounds on $\Ex{\Phi_s}$,
$\Ex{D_s}$, $R_l$ and $A_l$ in \eqref{eq:dlb-stats} follow.

\paragraph{Integration.}
The function \texttt{integ} accumulates joint masses at the four interpolation corners of each
rectangle. It multiplies the two flag probabilities (absorbing $1-y$ into the second), the factor
$2$, and the interpolation probabilities. It splits at $a=\theta_l$ and where $1+a-\theta_l$ crosses
a horizontal side, and then splits the inner $y$ integral at $1+a-\theta_l$; the apparent quotient
at $\theta_3=1$ vanishes identically. On each piece it uses twelve-point Gauss quadrature in both
variables; the constants \texttt{X} and \texttt{W} are within $10^{-15}$ of the nodes and weights on
$[-1,1]$, as one checks by the sign changes of the Legendre polynomial $P_{12}$ at the listed nodes
$\pm2\cdot10^{-16}$, bisection to width $10^{-23}$, and the weight formula
$2/((1-x^2)P_{12}'(x)^2)$.

The quadrature error is bounded as follows. For a function bounded by $M'$ in the disk of radius
$\varrho'$ about the midpoint of an interval of half-length at most $\varrho'/6$, the error of the
twelve-point rule for its average is at most $4M'10^{-24}/(1-1/10)$: substitute the midpoint plus
$h(\zeta+1/\zeta)/2$; on the circles $|\zeta|=10$ and $|\zeta|=1/10$ the argument stays in the disk,
so the Laurent coefficients are at most $M'10^{-|j|}$, the truncation at $|j|\le23$ is a polynomial
of degree at most $23$ in the argument, and Gauss quadrature is exact on it and positive. In $y$ use
radius $0.05$ and the bound $10^5$ for a single integrand. In $u$ apply the rule to the exact inner
integral with radius $0.025$ and the bound $10^7$; for the latter, integrate each analytic piece
along the linear interpolation of its endpoints. Below $u=0.4$ these endpoints are constant, since
$a>\theta_l$ there for the three nontrivial thresholds; otherwise the complex change of $a$ is below
$0.066$ by the logarithm series. Hence moving endpoints shift by at most $0.066$, $|1-y|>0.13$ where
it is a denominator, $|1+a-\theta_l|>0.13$ where used, $|u|\ge0.025$, and $|u|>0.374$ for moving
endpoints. The two interpolation factors have moduli below $12$ and $9$ (for the reciprocal one use
$|(u-l)r'/(u(r'-l))|$ on the bin $[l,r']$), the first flag differences are bounded by $25$ and the
second weighted ones by $400$, and each of at most four inner segments has complex length below
$0.14$. Summing over $150$ strips, $16$ flag pairs and four corners, the total quadrature error is
below $10^{-9}$.

\paragraph{Rounding.}
The unit roundoff is below $1.12\cdot10^{-16}$. The exponential and logarithm are checked against
series through degrees $22$ and $25$, with absolute errors below $2\cdot10^{-14}$. The stored outer
cuts differ from the true cuts by less than $10^{-13}$; when a crossing moves past a side, the inner
formula continued from the midpoint differs only on a segment of length at most $4\cdot10^{-13}$, or
by at most $10^{-11}$ in a weighted flag probability at $a=\theta_l$. Node errors are below
$7\cdot10^{-14}$, interpolation probabilities err by less than $1.2\cdot10^{-11}$, the first flag tails
by less than $10^{-12}$ and the second weighted tails by less than $4\cdot10^{-12}$. Summing the
absolute mass errors, including at most $4\cdot10\cdot4\cdot144$ additions per entry, costs less than
$2\cdot10^{-9}$, and we allow $3\cdot10^{-9}$ in total variation. Omitted groups, with all four
computed weights below $10^{-22}$ and fewer than $150000$ in number, have mass below $4\cdot10^{-9}$.

The probabilities $q_{ij}$ have relative error below $3\cdot10^{-14}$, each $\lambda_l$ has absolute
error at most $4\cdot10^{-14}\lambda_l$, $\mu$ errs by less than $10^{-12}$ and $z$ by less than
$10^{-10}$. For the power series, replacing $1-2\lambda$ by its computed value perturbs any product
on $|w|=0.9$ by at most $8700\cdot10\cdot4\cdot10^{-13}$, by the product bound in the proof of
Proposition~\ref{prop:dlb-test}, $\sum_l\lambda_l\le\sum_{l=1}^{24}1/l<3.78$, and the geometric
series for perturbed denominators. Viewing the rounding at index $v$ of the recurrence as an additive
polynomial in the numerator of degree at most $18$, the coefficients before and after the step have
magnitude at most $25/v$ for $v\ge1$ (the exact bound on the unit circle is $24/v$), so subtraction,
multiplication and addition produce numerator errors below $3\cdot10^{-14}/v$ per coefficient; at
index zero use $4\cdot10^{-13}$, by the assertions. On the circle of radius $0.9$ each error
polynomial costs at most ten times its coefficient bound, division by the current denominator at most
ten, and the remaining product, including an ordinary factor, at most $19^2(v+1)$. The propagated
error on this circle is therefore at most
$100(4\cdot10^{-13}\cdot19+19^2\sum_{v=1}^{23}(v+1)3\cdot10^{-14}/v)<3.2\cdot10^{-8}$; the
$25/v$ bound follows inductively, since even the asserted bound $500$ with $4\cdot10^{-13}$ throughout
gives coefficient errors below $0.001$ after multiplying by $0.9^{-18}$. Truncations are harmless
since higher coefficients never enter lower ones. Including the final weighted sum of $30$ terms, the
errors in $K_{sl}$ are below $10^{-6}$. For $f$ the same computation on the radius $0.25$, where a
denominator inverse costs at most $4/3$ and the product bound is below $12$, gives errors below
$5\cdot10^{-11}$, and with $\sum_l|m_l|4^l<1$ the error in $f$ is below $3\cdot10^{-10}$.

In the tables we allow $3\cdot10^{-8}$ for $\Phi$, $2\cdot10^{-7}$ for $D$, $10^{-8}$ for $d$ and $t$,
$3\cdot10^{-6}$ for means or ranges involving a single coefficient, and $2\cdot10^{-8}(0.187)^l$ for the
moment of order $l$ of $f$. These follow by multiplying the mass allowance by the largest absolute
summand (for $D$ and $\Phi$ use $z<50$ and $X\le0.46$), adding the pointwise errors above, and
charging $200$ inner and fewer than $560000$ outer summands at $7\cdot10^{-11}$ times their absolute
sum; ranges are charged twice the pointwise errors. Omitted signals contribute zero moments, and the
small-$u$ constants are used for the other statistics.

\section{Extensions}\label{sec:extensions}

This section proves Theorem~\ref{thm:extensions}. It has three parts. For monotone
objectives, an exact one-pass reduction from $b$-matching to ordinary matching preserves the
optimum, and applying the algorithm of Theorem~\ref{thm:stream-mono} to the reduced stream gives
the factor $3.916$ for $b$-matching. For nonnegative objectives, a different one-pass algorithm,
with its own fractional optimization and two-layer rounding, gives the factor \NMFactor{} for
$b$-matching and in particular for matching; its proof is in Appendix~\ref{sec:old-stream}.
Finally, the historical certificate behind a fully dynamic algorithm for monotone matching extends
to $b$-matching and to hypergraph matching; Appendix~\ref{sec:old-dynamic} proves these results.

Throughout, $G=(V,E)$ is a simple graph on $n$ vertices and every vertex $v$ has a capacity
$b_v\in\mathbb Z_{\ge0}$. A \emph{$b$-matching} is a set of edges containing at most $b_v$ edges
incident to each vertex $v$, and $\OPT$ is the largest value of $f$ on a $b$-matching. We write
$\nu_b$ for the maximum cardinality of a $b$-matching and
\[
 N_b=\sum_{v\in V}\min\{b_v,n-1\}
\]
for the number of \emph{slots}. Every $b$-matching of a simple graph has at most $n-1$ edges at
a vertex, so capping the capacities at $n-1$ changes no feasible set, and $\nu_b\le N_b/2$.

\subsection{Monotone \texorpdfstring{$b$}{b}-matching in one pass}
\label{sec:ext-mono-b}

The reduction emits, for each arriving edge, one or more edges between slots of its two
endpoints. It keeps a greedy $b$-matching to decide how many: an edge that fits is pinned to one
pair of slots, and an edge that does not fit is offered on every pair of slots. The objective of a
set of slot edges is the value of their distinct source edges.

\begin{proposition}[Exact monotone capacity reduction]\label{prop:exact-monotone-capacity}
Let $f$ be a nonnegative monotone submodular function on the edges of a simple graph with
vertex capacities $b$. A deterministic one-pass procedure transforms the stream into a stream
of distinct edges of a simple graph $G'$ on a vertex set of size $n'=n+N_b$, fixed before the
stream, together with a nonnegative monotone submodular function $g$ on the edges of $G'$, such
that:
\begin{enumerate}
\item every matching $M'$ of $G'$ projects to a $b$-matching $\pi(M')$ of $G$ with
 $f(\pi(M'))=g(M')$, and $\max_{M'}g(M')=\OPT$, where $M'$ ranges over matchings of $G'$;
\item each value query to $g$ on a set $A$ of arrived edges of $G'$ is answered by one value
 query to $f$ on a set of arrived edges of $G$, using $O(|A|)$ additional words, and $g(\varnothing)=f(\varnothing)$;
\item the procedure stores $O(\nu_b+1)$ words and emits at most $n^2$ edges of $G'$ per arriving
 edge, each in $O(1)$ time and words.
\end{enumerate}
\end{proposition}

\begin{proof}
Discard edges with a zero-capacity endpoint and replace each $b_v$ by $\min\{b_v,n-1\}$. Represent
vertex $v$ by slots $(v,1),\dots,(v,b_v)$; the vertex set of $G'$ consists of these $N_b$ slots
and $n$ isolated padding vertices, which only make $n'\ge n$. Maintain a greedy $b$-matching $B$
of $G$, initially empty. When $e=uv$ arrives, if both endpoints have room in $B$, add $e$ to $B$
and emit one edge joining the next unused slot of $u$ to the next unused slot of $v$. These slot
assignments are permanent. Otherwise emit every pair consisting of a slot of $u$ and a slot of
$v$. Each emitted edge carries its source label $e$, which its endpoints identify because $G$ is
simple.

The graph $G'$ is simple. It has no loops, since $u\ne v$ for every edge $uv$ of $G$. An edge of
$G'$ between a slot of $u$ and a slot of $v$ can only be emitted at the arrival of the edge $uv$,
which arrives once because $G$ is simple, and that arrival emits each pair of slots at most
once. Hence the emitted edges are distinct and no two of them join the same pair of slots.

For any set $A$ of emitted edges, let $\pi(A)$ be its set of distinct
source labels and give $A$ value $g(A)=f(\pi(A))$. This objective is
monotone and submodular. Indeed, the marginal value of a first copy of a label is the
original marginal value, and a repeated copy has marginal value zero. For nested
sets, the first-copy marginals decrease by submodularity of $f$,
and the transition from a first to a repeated copy respects diminishing
returns because $f$ is monotone.

Every matching $M'$ of $G'$ projects to a $b$-matching, since $\pi(M')$ has at most as many edges at
$v$ as $M'$ has at the $b_v$ slots of $v$. Conversely, given a $b$-matching $S$ of $G$,
seat the edges of $S\cap B$ in their permanent slots. These slots are distinct at every vertex.
At each vertex $v$ there remain at least $b_v-|S\cap B\cap\delta(v)|\ge|(S\setminus B)\cap\delta(v)|$
slots not used by $S\cap B$; assign distinct ones of them to the incidences of $S\setminus B$ at $v$.
Every edge of $S\setminus B$ was emitted on all slot pairs, so these
assignments lift $S$ to a matching of $G'$ of value $f(S)$.
Thus the optima agree, and projection preserves the value returned by
any algorithm for ordinary matching on $G'$.

The reduction stores the number of edges of $B$ at each vertex incident to $B$, which is
$O(\nu_b+1)$ words, and it enumerates the slot pairs one at a time. A query to $g$ computes
$\pi(A)$ by one scan and makes one query to $f$. The emitted edges and the queried sets consist
of arrived edges, and the vertex set of $G'$ is determined by $n$ and $b$.
\end{proof}

The reduction does not change the optimum, so the guarantee of Theorem~\ref{thm:stream-mono}
transfers with its factor. Its space bound is stated in the number of vertices, which for $G'$
is $n+N_b$ rather than $n$.

\begin{theorem}[Monotone $b$-matching]\label{thm:ext-mono-b}
Let $G$ be a simple graph on $n$ vertices whose capacities are known before the stream, and let
$f$ be a nonnegative monotone submodular function on its edges. A randomized one-pass algorithm
uses $O((n+N_b)\log^2n)$ words of $O(\log n)$ bits and returns a $b$-matching $M$ with
\[
 \Ex{f(M)}\ge\frac{\OPT}{3.916}.
\]
For every fixed $c>0$, a variant also satisfies
$\Prb[f(M)\ge\OPT/3.916]\ge1-n^{-c}$, using $O_c((n+N_b)\log^3n)$ words. Both run in polynomial time and make polynomially many
value queries, all on sets of arrived edges.
\end{theorem}

\begin{proof}
Apply the algorithm of Theorem~\ref{thm:stream-mono} to the stream produced by
Proposition~\ref{prop:exact-monotone-capacity}, with the objective $g-g(\varnothing)$, which is
normalized, monotone, and submodular. The graph $G'$ is simple and has $n'=n+N_b\le n^2$
vertices, a number the algorithm can use because the capacities are known before the stream.
Its output is a matching $M'$ of $G'$, and we return $M=\pi(M')$. Since $f(\varnothing)\ge0$, a
factor $R\ge1$ for $g-g(\varnothing)$ gives the factor $R$ for $g$, and hence for $f$ by the first
part of the proposition. Since $\log n'\le2\log n$, the space of the algorithm is
$O(n'\log^2n')=O((n+N_b)\log^2n)$ words, which dominates the $O(\nu_b+1)$ words of the reduction
and the query workspace of the second part. For the high-probability variant, the failure
probability $n'^{-c}$ is at most $n^{-c}$ because $n'\ge n$. The reduced stream has at most $n^4$
edges, so time and queries remain polynomial in $n$.
\end{proof}

When all capacities are at most a constant $b_{\max}$, Theorem~\ref{thm:ext-mono-b} uses
$O(b_{\max}n\log^2n)$ words. In general $N_b\le n\min\{\max_vb_v,n-1\}$. If the capacities are
revealed only with the edges, any upper bound $\overline N\ge N_b$ known in advance can replace
$N_b$, by padding $G'$ with isolated vertices. The space bound of Theorem~\ref{thm:ext-mono-b}
depends on $N_b$ rather than on $\nu_b$, because Theorem~\ref{thm:stream-mono} bounds space by
the number of vertices. The nonmonotone algorithm below has a space bound of
$O((\nu_b+1)\log^2n)$ words, which is never larger, since $\nu_b\le N_b/2$.

\subsection{Nonnegative objectives}
\label{sec:ext-nonmono-b}

For nonmonotone objectives the reduction above fails: a repeated copy of a label has marginal
value zero, which may exceed the negative marginal value of a first copy, so $g$ need not be
submodular. Appendix~\ref{sec:old-stream} instead runs the streaming selection rule directly on
the slots, keeping one copy of each stored edge, and rounds with two independent Shearer layers
followed by a Gibbs matching on the free slots.

\begin{theorem}[Restatement of Theorem~\ref{thm:os-nonmono-b}]
For every simple graph with vertex capacities available when each edge is processed, a randomized
one-pass algorithm uses $O((\nu_b+1)\log^2n)$ words and returns a $b$-matching $M$ with
$\Ex{f(M)}\ge\OPT/\NMFactor$ for every nonnegative submodular $f$. For every fixed $c>0$, the same
space bound supports $\Prb[f(M)\ge\OPT/\NMFactor]\ge1-n^{-c}$. The algorithm runs in polynomial
time with polynomially many value queries. For $b\equiv1$ it gives the factor \NMFactor{} for
nonnegative submodular matching with $O((\nu+1)\log^2n)$ words.
\end{theorem}

The factor \NMFactor{} is larger than the factor $4.112$ of Theorem~\ref{thm:stream-nonmono}
for matching, but this algorithm handles capacities, and its space is bounded by
$\nu_b$ rather than by $n$.

\subsection{Fully dynamic \texorpdfstring{$b$}{b}-matching and hypergraph matching}
\label{sec:ext-dynamic}

In the fully dynamic model, an oblivious adversary fixes a sequence of edge insertions and
deletions in advance, and the algorithm must maintain a feasible solution $M_t$ of the current
edge set $E_t$ whose expected value at every fixed time $t$ is at least $\OPT_t/R$. The algorithm
of Appendix~\ref{sec:old-dynamic} keeps a short history of accepted edges with endpoint potentials,
in the spirit of the one-pass algorithm of Levin and Wajc~\cite{LW}, and rebuilds parts of this
history in random batches. Its approximation argument uses only two facts about the constraint:
a feasible optimum charges each vertex potential a bounded number of times, and a reverse greedy
pass over the surviving history charges every skipped edge to a later selected edge sharing a
vertex. Both facts hold for $b$-matching, with potential increments divided by $b_v$, and for
hypergraphs with edges of size at most $p$, with the endpoint sum taken over all $p$ vertices.
With $\Lambda=\log((n+2)/\varepsilon)$, Appendix~\ref{sec:old-dynamic} proves the following.
\begin{itemize}
\item Theorem~\ref{thm:od-bmatching}: for fixed capacities known in advance and every
 $0<\varepsilon\le1$, a $(3+2\sqrt2+\varepsilon)$-approximation for fully dynamic monotone
 submodular $b$-matching in expectation at every fixed time, with $O(\varepsilon^{-1}\Lambda^6)$
 amortized value queries per update on every execution, all on sets of currently present edges.
\item Theorem~\ref{thm:od-hypergraph}: for every fixed $p\ge1$, a
 $(p+1+2\sqrt p+\varepsilon)$-approximation for fully dynamic monotone submodular matching in
 simple hypergraphs with edges of size at most $p$, with $O_p(\varepsilon^{-1}\Lambda^6)$
 amortized value queries per update.
\end{itemize}
For $p=2$ the hypergraph factor is $3+2\sqrt2+\varepsilon$, the one-pass factor of Levin and
Wajc~\cite{LW}. Both results are proved as special cases of one theorem on capacitated hypergraph
matching (Theorem~\ref{thm:od-main}). Together with Theorem~\ref{thm:ext-mono-b} and
Theorem~\ref{thm:os-nonmono-b}, these statements prove Theorem~\ref{thm:extensions}.

\section{Open questions}
\label{sec:open}

The optimal one-pass approximation factor for monotone submodular matching on simple graphs
lies between $3.869$ and $3.916$, and the same lower bound applies to dynamic algorithms with
polylogarithmically many queries per update, whose best factor is $3.978$. Closing these gaps,
and deciding whether the optimal one-pass and dynamic factors coincide, remain open. Our
algorithms have very large polynomial running times and polylogarithmic exponents; obtaining
comparable factors with near-linear postprocessing, or with small polylogarithmic query
complexity, is a separate question.

For nonnegative objectives, the one-pass factors $4.112$ and $3.956$ leave a wider gap, and
the dynamic factor $5.317$ is far from the lower bound $3.956$. Our lower bounds for
nonnegative objectives use the limit on queries; with unlimited queries, the best lower bound
we know is the monotone one. It is also open whether nonnegative submodular $b$-matching
admits the same factor as matching in one pass: the reduction of Section~\ref{sec:extensions}
does not apply to objectives that are not monotone.

\section*{AI Use Statement}
This work resulted from extensive interaction between the authors and
OpenAI Astra, with the authors providing suggestions and critically
checking Astra's responses through iterative exchanges. OpenAI Astra
was also used in writing and revising the manuscript through detailed
prompts from the authors, with Gemini Argon and Claude Opus 5.5
assisting in some parts.
The authors directed the process and evaluated the proposed ideas and
arguments.

\bibliographystyle{alpha}
\bibliography{refs}

\appendix
\section{Multigraphs}\label{sec:multigraph}

\newcommand{\mgp}[1]{[#1]_+}
\newcommand{\mgm}[1]{[#1]_-}
\newcommand{\mgR}{\mathsf R}

This section proves Theorem~\ref{thm:multigraph}. On a multigraph, several edges
can join the same two vertices. They are distinct elements of the ground set, and the
objective may value them differently. Arguments for simple graphs often charge the
gain of an edge to distinct neighbors at its two endpoints; a parallel neighbor
occupies both endpoints at once, and a long list of parallel copies can concentrate
an unbounded number of such charges on one pair of vertices. The algorithms of this
section never identify or average parallel copies, and every argument below works
with edge identities.

All three algorithms follow the primal-dual approach of Levin and Wajc~\cite{LW}. An
online phase records a \emph{history}: an ordered list of edges, each with a positive
\emph{gain}, where the price of a vertex is the total gain recorded at it. The
total gain $G$ of the history bounds the optimum from above, up to a constant factor.
A randomized \emph{reverse scan} of the history then extracts a matching of
expected value at least $G$. The value side compares the output with an independent
sample of the history through a sequence of hybrid sets. The constant factor in the
upper bound is the approximation factor.

The reverse scans are where parallel edges matter. For monotone objectives we use a
scan in which an edge may \emph{reserve} its two endpoints while its membership in the
output is still undecided; a reservation is a probability that is updated by martingale
steps that keep the membership indicators of the reserved edges independent. A
potential function, certified by a finite computation, measures what a reservation
must still earn. For nonnegative objectives we use a scan with deterministic
reservation masses, together with a split of the vertex prices into a dismissal
price and an extraction adjustment.

\paragraph{Roadmap.}
Section~\ref{sec:mg-model} fixes the model and restates the theorem in full.
Section~\ref{sec:mg-tools} collects tools used by all three algorithms: formal copies,
trimmed estimates of expected marginals, a hybrid comparison, and the handling of
the unknown scale of $f$. Section~\ref{sec:mg-scan} defines and analyzes the reverse scan
for monotone objectives, in two parameter versions. Section~\ref{sec:mg-stream} proves
the one-pass monotone guarantee. Section~\ref{sec:mg-calendar} develops the dynamic
framework (value windows, a sampling rule with a moving threshold, and a calendar of
rebuilt blocks) shared by both dynamic algorithms, and Section~\ref{sec:mg-dyn} proves
the dynamic monotone guarantee. Section~\ref{sec:mg-nonneg} proves both guarantees for
nonnegative objectives. Section~\ref{sec:mg-check} describes the verification programs.

\subsection{Model and statement}\label{sec:mg-model}

A loopless multigraph on a vertex set $V$ with $|V|\le n$ is given by a set $E$ of edge
\emph{identities}. Each identity is a name of $O(1)$ words and has two distinct
endpoints. Distinct identities may have the same endpoints; we call them
\emph{parallel}. The universe of possible identities has size polynomial in $n$, so
that $\log|E|=O(\log n)$. A \emph{matching} is a set of identities with pairwise disjoint
endpoints; in particular it contains at most one of any set of parallel edges. We write
$\nu$ for the maximum cardinality of a matching of the input graph.

The objective $f:2^E\to\mathbb R_{\ge0}$ is submodular: writing
$f(e\mid A)=f(A\cup\{e\})-f(A)$, we have $f(e\mid A)\ge f(e\mid B)$ whenever
$A\subseteq B$ and $e\notin B$. It is \emph{normalized monotone} if in addition
$f(\varnothing)=0$ and $f(e\mid A)\ge0$ for all $A$ and $e$. A \emph{nonnegative}
objective is only required to be submodular with nonnegative values. The algorithm
accesses $f$ through a value oracle that returns $f(A)$ for any set $A$ of edges
that have already arrived (streaming) or are currently present (dynamic); $A$ need
not be a matching.

\paragraph{One-pass streaming.}
Before the algorithm draws any random bits, the adversary fixes the graph, the
objective, and an order of the $m$ distinct edges; $m$ is polynomial in $n$. The
algorithm sees each edge once in that order and must output a matching of arrived edges.
All working storage counts toward the space bound, measured in words of $O(\log n)$
bits, including query sets, sampled sets, and candidate outputs. The algorithm may use
$n$ but receives no bound on the values of $f$. For arbitrary real values we use the
following oracle arithmetic: the algorithm may compare $k_1f(A)$ with $k_2f(B)$ for
two freshly queried sets and nonnegative integers $k_1,k_2$ of $O(\log n)$ bits, and it
never stores an oracle answer. When answers are rationals of $O(1)$ words, ordinary word
operations suffice.

\paragraph{Fully dynamic updates.}
Starting from the empty graph, a sequence of updates is fixed in advance by an
oblivious adversary. Each update inserts an identity that is not present or deletes
one that is present; an identity may be deleted and reinserted any number of times.
Let $E_t$ be the set present after update $t$ and $\OPT_t$ the maximum of $f$ over
matchings in $E_t$. The algorithm maintains a matching $M_t\subseteq E_t$, and its
guarantee holds at every fixed time $t$ over its own random bits. Queries after update
$t$ use subsets of $E_t$. We count value queries; storage and work are only claimed to
be polynomial, with exact arithmetic on oracle answers and on quantities derived from them.

\medskip
We prove the following precise version of Theorem~\ref{thm:multigraph}. Throughout,
$n\ge2$.

\begin{theorem}\label{thm:mg-main}
Let multigraphs, objectives, and access be as above.
\begin{enumerate}[label=(\alph*)]
\item\label{it:mg-a} \emph{One pass, monotone.} For every fixed $\varepsilon>0$ and $c>0$
there is a randomized one-pass algorithm that, for normalized monotone submodular $f$,
returns a matching $M$ of arrived edges with
\[
 \Ex{f(M)}\ge\Big(\frac{16000}{84513}-\varepsilon\Big)\OPT
 \quad\text{and}\quad
 \Prb\Big[f(M)\ge\Big(\frac{16000}{84513}-\varepsilon\Big)\OPT\Big]\ge1-n^{-c}.
\]
It uses $O_{\varepsilon,c}(\nu+1)$ words of $O(\log n)$ bits on every execution,
polynomial time, and $O_{\varepsilon,c}((m+1)\log^2n)$ value queries.
\item\label{it:mg-b} \emph{Fully dynamic, monotone.} There is a randomized fully dynamic
algorithm that, for normalized monotone submodular $f$, maintains a matching
$M_t\subseteq E_t$ with $\Ex{f(M_t)}\ge 0.190912\,\OPT_t\ge\OPT_t/5.239$ at every fixed
time $t$. Each update makes $O(\log^2n)$ value queries in the worst case. The matching
is stored explicitly and can be reported in $O(n)$ time without queries.
\item\label{it:mg-c} \emph{Nonnegative objectives.} For nonnegative submodular $f$, the
ratio $0.148176\ge1/6.749$ is achieved in both models: by a one-pass algorithm with
$O(n\log n)$ words of $O(\log n)$ bits, polynomial time, and $O((m+1)\log^2n)$ value
queries, in expectation, and for every fixed $c>0$ also with probability at least
$1-n^{-c}$ with constants depending on $c$; and by a fully dynamic algorithm with the
query, reporting, and work bounds of part~\ref{it:mg-b}.
\end{enumerate}
\end{theorem}

The factors in Theorem~\ref{thm:multigraph} follow: $1/(16000/84513-\varepsilon)$ is at
most $84513/16000+\varepsilon'$ for $\varepsilon'$ tending to zero with $\varepsilon$,
$1/5.239<0.190912$, and $1/6.749<0.148176$.

\paragraph{Conventions.}
For an ordered list $H$ of elements and $\pi\in[0,1]^H$, $\mgR_\pi(H)$ denotes a
random subset containing each entry $i$ independently with probability $\pi_i$; for a
constant vector we write $\mgR_p(H)$. A \emph{$p$-sample} of $H$ is a set with the law of
$\mgR_p(H)$. For an entry $i$, $H_{<i}$ is the prefix before $i$, and $H_{>i}$, $M_{>i}$,
etc.\ are defined similarly. We write $\mgp x=\max\{x,0\}$ and $\mgm x=\max\{-x,0\}$.
All decimal constants in this section are exact rationals. Symbols introduced inside one
of Sections~\ref{sec:mg-scan}--\ref{sec:mg-nonneg} are local to it unless stated otherwise.

\subsection{Common tools}\label{sec:mg-tools}

\paragraph{Formal copies.}
The monotone algorithms test one edge several times and may record several
\emph{formal copies} of it in a history. A copy $c$ has an underlying identity $\iota(c)$
and the same endpoints. For a set $S$ of copies put $f'(S)=f(\iota(S))$.

\begin{lemma}\label{lem:mg-copies}
If $f$ is normalized monotone submodular, then so is $f'$. If $S$ is a matching of
copies, then $\iota$ is injective on $S$, $\iota(S)$ is a matching, and $f(\iota(S))=f'(S)$.
\end{lemma}

\begin{proof}
For $c\notin S$, $f'(c\mid S)$ is zero if $\iota(c)\in\iota(S)$ and equals
$f(\iota(c)\mid\iota(S))\ge0$ otherwise. If $S\subseteq S'$ and $c\notin S'$, either
$\iota(c)\in\iota(S')$ and $f'(c\mid S')=0\le f'(c\mid S)$, or $\iota(c)\notin\iota(S')$ and
diminishing returns of $f$ apply. Copies of one identity share both endpoints, so a
matching contains at most one of them.
\end{proof}

\paragraph{Trimmed estimates.}
Fix $\delta\in(0,1/100)$. Let $Z\ge0$ be a random variable and let $z_1,\dots,z_s$ be
independent trials of $Z$. Write $\widehat Q(u)$ for the fraction of trials exceeding $u$,
and define the \emph{trimmed estimate}
\[
 T(Z)=\int_0^\infty\mgp{\widehat Q(u)-\delta^2}\,du .
\]
It equals $1/s$ times the sum of the sorted trials after removing a total empirical mass
$\delta^2$ from the top (including a fractional part of one trial), so it is a weighted
sum of sorted observations. We call the trials \emph{accurate} if
$|\widehat Q(u)-\Prb[Z>u]|\le\delta^2$ for all $u\ge0$.

\begin{lemma}\label{lem:mg-trim}
Suppose the trials of $Z$ are accurate.
\begin{enumerate}[label=(\roman*)]
\item $T(Z)\le\Ex{Z}$.
\item If $0\le Y\le Z$ under some coupling, then for all $v\ge0$
\begin{equation}\label{eq:mg-tail}
 \Ex{\min(Y,v)}-T(Z)\le\int_0^v\min\bigl(2\delta^2,\Prb[Y>u]\bigr)\,du
 \le\min\Big(2\delta^2v,\ 2\delta\int_0^\infty\sqrt{\Prb[Y>u]}\,du\Big).
\end{equation}
\item Let $Y=\phi(\mgR_\pi(S))$ for a nonnegative function $\phi$ of subsets of a finite set $S$.
If $\phi$ is nonincreasing under inclusion, then
$\int_0^\infty\sqrt{\Prb[Y>u]}\,du\le\Ex{\phi(\mgR_{\pi^-}(S))}$ with
$\pi^-=1-\sqrt{1-\pi}$ coordinatewise. If $\phi$ is nondecreasing, the same holds with
$\pi^+=\sqrt\pi$.
\end{enumerate}
Moreover, for $\gamma\in(0,1)$, $s\ge 2\delta^{-4}\ln(6/(\delta^2\gamma))$ independent
trials are accurate with probability at least $1-\gamma$.
\end{lemma}

\begin{proof}
(i) On accuracy, $\mgp{\widehat Q(u)-\delta^2}\le\Prb[Z>u]$; integrate.
(ii) Since $\Prb[Y>u]\le\Prb[Z>u]\le\widehat Q(u)+\delta^2$, either
$\widehat Q(u)\ge\delta^2$ and $\Prb[Y>u]\le\mgp{\widehat Q(u)-\delta^2}+2\delta^2$, or
$\Prb[Y>u]<2\delta^2$. In both cases
$\Prb[Y>u]\le\mgp{\widehat Q(u)-\delta^2}+\min(2\delta^2,\Prb[Y>u])$. Integrating over
$[0,v]$ gives the first inequality. The second uses $\min(2\delta^2,x)\le2\delta\sqrt x$
for $x\in[0,1]$.
(iii) The union of two independent copies of $\mgR_{\pi^-}(S)$ has the law of
$\mgR_\pi(S)$. If $\phi$ is nonincreasing and exceeds $u$ on the union, it exceeds $u$ on
both copies, so $\Prb[Y>u]\le\Prb[\phi(\mgR_{\pi^-}(S))>u]^2$; take square roots and
integrate. For nondecreasing $\phi$ use the intersection of two copies of
$\mgR_{\pi^+}(S)$.
For the last claim, realize each trial as $F^{-1}(U_k)$ for independent uniform $U_k$,
where $F^{-1}$ is the generalized inverse of the distribution function of $Z$; then
$\{Z>u\}=\{U_k>F(u)\}$. At each point of a grid of mesh at most $\delta^2/2$ in $[0,1]$
(at most $3/\delta^2$ points), the empirical fraction of the $U_k$ above the point
deviates from its mean by more than $\delta^2/2$ with probability at most
$2\exp(-s\delta^4/2)$ by Hoeffding's inequality~\cite{mgHoeffding}. On the complement of
the union of these events, monotonicity gives deviation at most $\delta^2$ everywhere.
\end{proof}

\paragraph{The hybrid comparison.}
The value of every extracted matching is compared with an independent sample of the
history, by replacing the sample by the output one entry at a time in reverse order.

\begin{lemma}\label{lem:mg-hybrid}
Let $H$ be a finite ordered list, $g:2^H\to\mathbb R$ submodular, and $p\in(0,1)$. Put
$m_i=\Ex{g(i\mid\mgR_p(H_{<i}))}$. Let a random process output indicators $I_i$ and
$M=\{i:I_i=1\}$, and let $\mgR$ be a $p$-sample of $H$ independent of the process. Put
$L_i=\Ex[\mgR]{g(i\mid \mgR_{<i}\cup M_{>i})}$ and $\Delta_i=m_i-L_i$, a nonnegative
nondecreasing function of $M_{>i}$. If $\Ex{(I_i-p)\Delta_i}\le0$ for every $i$, then
\[
 \Ex{g(M)}\ge g(\varnothing)+\sum_{i\in H}\Ex{I_i}\,m_i .
\]
\end{lemma}

\begin{proof}
For $k=|H|+1,\dots,1$ let $X_k=\mgR_{<k}\cup M_{\ge k}$. Then $\Ex{g(X_{|H|+1})}
=g(\varnothing)+p\sum_im_i$ by telescoping along $H$ and independence, and $X_1=M$.
Moreover $g(X_i)-g(X_{i+1})=(I_i-\1[i\in\mgR])\,g(i\mid\mgR_{<i}\cup M_{>i})$. The event
$i\in\mgR$ is independent of everything else, so the expectation of this difference is
$\Ex{(I_i-p)L_i}=\Ex{(I_i-p)m_i}-\Ex{(I_i-p)\Delta_i}\ge(\Ex{I_i}-p)m_i$. Sum over $i$.
That $\Delta_i$ is nonnegative and nondecreasing in $M_{>i}$ is diminishing returns.
\end{proof}

\paragraph{Augmentation.}
For nonnegative objectives we also need the following standard fact.

\begin{lemma}\label{lem:mg-augment}
Let $f$ be nonnegative submodular, $A$ a set, and $\mgR$ a random set containing each
element independently with probability at most $r$. Then $\Ex{f(A\cup\mgR)}\ge(1-r)f(A)$.
If $f$ is monotone, $\Ex{f(A\cup\mgR)}\ge f(A)$.
\end{lemma}

\begin{proof}
Let $q$ be the vector of probabilities and $\phi(\theta)=\Ex{f(A\cup\mgR_{\theta q/r})}$ for
$\theta\in[0,1]$ (the case $r=0$ is trivial). The multilinear extension of
$S\mapsto f(A\cup S)$ has nonpositive mixed second partial derivatives and vanishing
pure ones, so $\phi$ is concave. Hence $\phi(r)\ge(1-r)\phi(0)+r\phi(1)\ge(1-r)f(A)$.
\end{proof}

\paragraph{Unknown scale in one pass.}
Both one-pass algorithms run instances of a procedure that needs a reference value
$\tau$ within a polynomial factor of the optimum.

\begin{lemma}\label{lem:mg-scale}
Let $F\ge2$. Track the running maximum $B$ of the singleton values $f(\{e\})$ over arrived
edges, by identity. Open an instance with anchor $\tau=B$ at the first arrival with $B>0$,
and again whenever $B$ reaches at least $F$ times the anchor of the newest instance;
the triggering edge is processed by the new instance. Keep only the newest instance and
its immediate predecessor, and drop the predecessor as soon as the newest anchor exceeds
$F^2$ times the predecessor's anchor. At the end, if $B=0$ return the empty set;
otherwise use the older of the at most two surviving instances. Then every edge that
arrived before the chosen instance opened has singleton value at most $B/F$, every
singleton value during the chosen instance is at most $F^3\tau$, and $\tau\le B\le\OPT$.
\end{lemma}

\begin{proof}
Let the anchors be $\tau_1<\tau_2<\dots<\tau_K$, so $\tau_{k+1}\ge F\tau_k$ and every
singleton value before instance $k+1$ opened is below $F\tau_k$; also $B<F\tau_K$ at the end.
If instance $K-1$ survives, then $\tau_K\le F^2\tau_{K-1}$, earlier singletons are below
$F\tau_{K-2}\le\tau_{K-1}\le\tau_K/F\le B/F$ (or zero if $K-1=1$), and singletons during the
instance are at most $B<F\tau_K\le F^3\tau_{K-1}$. Otherwise the chosen instance is $K$; if
$K>1$ the predecessor was dropped, so earlier singletons are below
$F\tau_{K-1}<\tau_K/F\le B/F$. In all cases $\tau\le B\le\OPT$ because singletons are matchings.
\end{proof}

\paragraph{Finite randomness.}
The analyses below use ideal rational coins. An implementation draws each categorical
choice by comparing a uniform $J$-bit dyadic fraction with cumulative probabilities.
For the $l$-th draw with at most $k$ outcomes, $J=O(\log(lk/\beta))$ bits give total
variation error at most $\beta/(2l^2)$ for that draw. Coupling the ideal and the
implemented algorithm until their first discrepancy, the probability of any discrepancy
is at most $\beta$. When the output value always lies in $[0,\OPT]$, this changes
expectations and success probabilities by at most $\beta\OPT$ and $\beta$, respectively.

\subsection{A reverse scan with tentative reservations}\label{sec:mg-scan}

This section concerns normalized monotone objectives. It isolates the part of both
monotone algorithms that does not touch the oracle: given a history of priced edges, a
randomized backward scan returns a matching whose expected value is at least the total
gain. The online algorithms of Sections~\ref{sec:mg-stream} and~\ref{sec:mg-dyn} build
the history.

\paragraph{Priced histories.}
A \emph{priced history} is an ordered list $H$ of edges of a multigraph (possibly formal
copies) with gains $g_i>0$. The \emph{price} of a vertex $v$ before entry $i$ is the total
gain of the entries $j<i$ with $v\in j$, and $P_i$ is the sum of the prices of the two
endpoints of $i$; an earlier entry parallel to $i$ is counted twice. Throughout this
section
\[
 h=.06,\qquad p=h^2=.0036,
\]
and we use two pairs of constants $(a,d)$:
\begin{equation}\label{eq:mg-versions}
 \text{version S: } a=.8,\ d=.17475;\qquad
 \text{version D: } a=.84,\ d=.19824 .
\end{equation}
Put $U=1+a-d$ and $R=U(2+1/a)$. Version S gives $R=84513/16000$, and version D gives
$R=687487/131250<5.23800$. The \emph{weight} of entry $i$ is
\begin{equation}\label{eq:mg-weight}
 w_i=g_i/p+(1-d)P_i ,
\end{equation}
and $H$ is \emph{admissible} if $g_i\ge paP_i$ for every $i$. Write $G=\sum_ig_i$. For
admissible histories $P_i\le g_i/(pa)$, so
\begin{equation}\label{eq:mg-wbound}
 pw_i\le (U/a)\,g_i\qquad\text{and}\qquad w_i\le \frac{U}{pa}g_i<600\,g_i .
\end{equation}
The online algorithms accept an edge exactly when an estimate of its expected marginal
exceeds $UP_i$, and then set the gain so that the weight equals the estimate; this is
where the factor $R$ comes from (Sections~\ref{sec:mg-stream} and~\ref{sec:mg-dyn}).

\begin{proposition}\label{prop:mg-scan}
For each version there is a randomized procedure, using only the endpoints and gains of
an admissible priced history $H$ and a finite table of constants independent of the
input, that returns a matching $M\subseteq H$ with indicators $I_i=\1[i\in M]$ and
$z_i=\Ex{I_i}$ such that
\begin{enumerate}[label=(\roman*)]
\item $\sum_{i\in H}z_iw_i\ge G$, and
\item for every submodular $g:2^H\to\mathbb R$, the hypothesis
$\Ex{(I_i-p)\Delta_i}\le0$ of Lemma~\ref{lem:mg-hybrid} holds for all $i$; hence
$\Ex{g(M)}\ge g(\varnothing)+\sum_iz_im^g_i$ with $m^g_i=\Ex{g(i\mid\mgR_p(H_{<i}))}$.
\end{enumerate}
\end{proposition}

The procedure scans $H$ backwards. An entry that has been scanned may be \emph{live}:
it holds its endpoints and carries a parameter $r\in(0,1]$, the probability that it will
belong to the output. Parameters are moved by mean-preserving random steps, and two
parameters that collide with an earlier entry are moved in opposite directions so that
the membership indicators remain independent. Independence is what makes part (ii)
work. Part (i) is proved with a potential that values a live entry by its parameter and
by its two remaining balances.

\subsubsection{The scan}

During the scan, live entries have pairwise disjoint endpoints. At the end, each live
entry joins $M$ independently with probability equal to its parameter. Setting a
parameter to zero \emph{releases} the entry: it stops being live and never joins $M$. A
parameter equal to one stays live and joins $M$. To \emph{split} a parameter $r$ means to
replace it by a random value with mean $r$, using fresh randomness. Write $\zeta$ for the
\emph{free opening parameter} and $\bar r$ for the \emph{parallel activity cap}:
\[
 \text{version S: }\zeta=.12,\ \bar r=1-p;\qquad
 \text{version D: }\zeta=.08,\ \bar r=1-p/.08 .
\]

\paragraph{Processing an entry.}
Let $i$ be the next entry in reverse order.
\begin{enumerate}[label=(\arabic*)]
\item \emph{Pre-test splits.} Each live entry meeting $i$ is split independently by the
rule of Section~\ref{sec:mg-potential}, and each outcome is designated \emph{passive} or
\emph{active}. An outcome may be active only if its parameter is at most $1-h$ when it
shares one endpoint with $i$, and at most $\bar r$ when it is parallel to $i$. The live
entries meeting $i$ after the splits are the \emph{blockers}. There are at most two, and a
parallel blocker is the only one. Write $b\in\{1,2\}$ for the number of endpoints a
blocker shares with $i$.
\item \emph{Free.} If there is no blocker, open $i$ with parameter $\zeta$ with probability
$p/\zeta$; otherwise discard $i$.
\item \emph{Passive.} If there are blockers but none is active, discard $i$.
\item \emph{Lone.} If there is exactly one blocker and it is active, choose an
\emph{opening parameter} $z$ by the rule below, possibly by a lottery. With probability
$e=p/z$ release the blocker and open $i$ with parameter $z$. Otherwise discard $i$ and
replace the blocker's parameter $r$ by $r/(1-e)$.
\item \emph{Joint.} If there are two blockers and both are active, run the joint
experiment below.
\item \emph{Mixed designation.} If there are two blockers, one active and one passive,
discard $i$ and leave the passive one unchanged. In version S, the active one undergoes the
lone transition of step (4) for its own opening parameter, without opening $i$. In
version D, it undergoes the transition of its own side in the joint experiment for a
mixed pair (defined below) with the same prices, treating the passive partner as belonging
to the opposite class; this includes release with probability $p$.
\end{enumerate}
Discarded entries never become live.

\paragraph{The joint experiment.}
Let $\ell_1,\ell_2$ be the two blockers, at the endpoints of $i$ with prices $A$ and $B$
just before $i$, and let $r,s$ be their parameters. An experiment has parameters
$z\in(0,1]$, $\gamma>0$, and $L>0$ with $e=p/z\le\gamma^2$. With probability $e$ release
both blockers and open $i$ with parameter $z$. Otherwise discard $i$; then with conditional
probability $e/\gamma^2$ draw
\[
 (X,Y)=\begin{cases}(\gamma,-\gamma/L)&\text{with probability }L/(1+L),\\
 (-\gamma L,\gamma)&\text{with probability }1/(1+L),\end{cases}
\]
and otherwise put $(X,Y)=(0,0)$; replace $r,s$ by $r(1+X)/(1-e)$ and $s(1+Y)/(1-e)$.
On the survival event the shifts satisfy
\begin{equation}\label{eq:mg-shift}
 \Ex{X}=\Ex{Y}=0,\qquad \Ex{XY}=-e,\qquad \Ex{X^2}=eL,\qquad \Ex{Y^2}=e/L ,
\end{equation}
since both nonzero outcomes have $XY\in\{-\gamma^2/L,-\gamma^2L\}$ with the stated
probabilities. Thus $L$ decides how the variance needed to compensate the common release
is divided between the two sides.

The parameters are read from a \emph{column}, an interval of the ratio $B/A$; positive
over zero counts as $+\infty$ and $0/0$ as $1$. Each column has a lower endpoint $l$, a
multiplier $L$, and a charge share $\lambda\in(0,1)$. Columns are symmetric under
reciprocation: the reflected column, used for the other side, has reciprocal endpoints,
multiplier $1/L$, and share $1-\lambda$. At a boundary either adjacent column may be used,
the other side using the reflected choice. In either orientation, the lower endpoint of
the column of a blocker bounds from below the ratio of the opposite price to its own
price.
\begin{itemize}
\item \emph{Version S.} Let $\ell_1$ be at the endpoint with the smaller price. There are
fifteen columns. The first eight have lower endpoints $l$ and multipliers $L$
\[
 \begin{array}{c|cccccccc}
 l&0&.055&.11&.18&.27&.39&.55&.8\\
 L&.095&.18&.27&.37&.46&.60&.79&1
 \end{array}
\]
and the remaining seven are the reflections of the first seven; the last extends to infinity. All shares are $1/2$. Always use $z=1$
and $\gamma=h$, so $e=p$ and the shift is always drawn.
\item \emph{Version D.} Order the two sides by vertex name. There are 97 columns: 48 below
one, a central column with $L=1$ and $\lambda=1/2$, and the 48 reflections. The lower
endpoints, multipliers, and shares of the first 48 are the arrays \texttt{lows},
\texttt{amps}, and \texttt{shares} in the file \texttt{mg\_dyn\_rows.py}, divided by $10^6$.
Call a parameter \emph{low} if it is at most $1/4$ and \emph{high} otherwise. If both are
low, use $z=.58$ and $\gamma=\gamma_*=.07878386$ (note $\gamma_*^2>p/.58$). Otherwise use
$z=1$ and $\gamma=h$. In a \emph{mixed} pair (one low, one high) replace the multiplier of
the low side by $\min\{100/7,\max\{7/100,33L/20\}\}$, where $L$ is that side's column
multiplier, and give the high side the reciprocal.
\end{itemize}

\paragraph{Opening parameters of a lone blocker.}
If the blocker is parallel to $i$, use $z=1$ in version S and $z\in\{.08,.20\}$ in version
D. Otherwise let $A$ be the price before $i$ at the shared endpoint and $B$ the other
price, and locate $B/A$ in an \emph{interval} (either one at ties). Version S uses the
thirteen intervals with boundaries
\[
 0,.025,.055,.09,.13,.17,.21,.26,.32,.4,.55,.7,1.25,+\infty ,
\]
and version D uses 92 intervals whose lower endpoints are the list \texttt{bounds} in
\texttt{mg\_dyn\_rows.py} divided by 1000, the last extending to infinity. In both
versions $z\in\{1,.85,.70,.55,.40,.25\}$; version D may use a lottery between two of these
values. Every interval and column has a lower endpoint $l$, and $B/A\ge l$.

All choices left open (splits, designations, $z$) are functions of the current
parameter, the balances defined below, and the interval or column, and are given by
finite tables produced by the verification programs of Section~\ref{sec:mg-check}.

\paragraph{Legality.}
Parameters stay in $[0,1]$. A lone nonparallel blocker has $r\le1-h$ and
$e\le p/.25<h$, so $r/(1-e)\le1$. A lone parallel blocker has $r\le\bar r$ and $e\le1-\bar r$.
In a joint experiment with $\gamma=h$, $r(1+h)/(1-p)\le(1-h)(1+h)/(1-p)=1$, and
$X\ge-hL\ge-1$ because all multipliers lie in $[.07,100/7]$ (version S:
$[.095,1/.095]$). With $\gamma=\gamma_*$ both parameters are at most $1/4$, $e=p/.58$, and
the multipliers lie in $[.1,10]$, so $r(1+\gamma_*)/(1-e)<1$ and $X\ge-10\gamma_*>-1$.

\begin{lemma}[product law]\label{lem:mg-product}
Conditional on the history of the scan up to any moment, the eventual membership
indicators of the entries live at that moment are independent Bernoulli variables with
their current parameters.
\end{lemma}

\begin{proof}
At the end of the scan this is the definition of $M$. By backward induction it suffices
that every operation, averaged over its fresh randomness, preserves the joint law of the
indicators of the entries that were live before it, treating released entries as zeros.
Splits preserve means. A lone transition gives mean $(1-e)\cdot r/(1-e)=r$. In a joint
experiment the new means are $(1-e)\Ex{r(1+X)}/(1-e)=r$ and $s$, and by~\eqref{eq:mg-shift}
the probability that both join is
$(1-e)\,rs\,\Ex{(1+X)(1+Y)}/(1-e)^2=rs(1-e)/(1-e)=rs$; these three moments determine the
joint law of two binary variables. The version D transition in step (6) is the marginal of
a joint experiment. Entries not involved are untouched and the randomness is fresh. The
choices of the scan may depend on its past, which is allowed because the claim is
conditional on that past.
\end{proof}

\begin{lemma}\label{lem:mg-scan-hybrid}
Part~(ii) of Proposition~\ref{prop:mg-scan} holds.
\end{lemma}

\begin{proof}
Fix $i$ and condition on the history $\mathcal F$ of the scan through the pre-test splits
at $i$. Every entry after $i$ that is not live at this point is not in $M$, so $M_{>i}$ is
the set of live entries that eventually join $M$, and $\Delta_i$ is a nondecreasing
function of their indicators. Without blockers, the old live entries are untouched and,
by Lemma~\ref{lem:mg-product} applied after the step, $I_i$ has conditional mean
$(p/\zeta)\zeta=p$ and is independent of their indicators; thus
$\Ex{(I_i-p)\Delta_i\mid\mathcal F}=0$. In steps (3) and (6), $I_i=0$ and
$(I_i-p)\Delta_i\le0$. In steps (4) and (5), $\Prb[I_i=1\mid\mathcal F]=(p/z)z=p$. On
$\{I_i=1\}$ all blockers are released, and the other old live entries keep, by
Lemma~\ref{lem:mg-product}, the product law they have given $\mathcal F$ alone. Since
$\Delta_i$ is nondecreasing, $\Ex{\Delta_i\mid\mathcal F,I_i=1}\le\Ex{\Delta_i\mid\mathcal F}$,
so $\Ex{(I_i-p)\Delta_i\mid\mathcal F}\le0$.
\end{proof}

\subsubsection{The potential}\label{sec:mg-potential}

For a live entry and one of its endpoints $v$, the \emph{remaining balance} at $v$ is the
total gain of the entries at $v$ that have not been scanned yet; when the scan is about to
process $i$, this includes $g_i$ if $v\in i$. An entry opened while processing $i$ starts
with balances equal to the prices of its endpoints before $i$, whose sum is $P_i$. For
balances $P,Q$ with $T=P+Q$ and a parameter $r$, the potential is
\[
 W(P,Q,r)=T\max\{0,V(P/T,r)-\eta r\},\qquad W=0\text{ if }T=0,
\]
with $\eta=.00041$ in version S and $\eta=.00004$ in version D. The function
$V:[0,1]^2\to\mathbb R_{\ge0}$ is given by a table: $V(x,r)=V(1-x,r)$,
$V(x,0)=V(x,1)=0$, $V$ is piecewise linear in $x$ between fixed knots, and piecewise linear
in $r$ between the grid points $0,\zeta,\zeta+.01,\dots,.99,1$. The table satisfies
\begin{equation}\label{eq:mg-open}
 V(x,\zeta)\ge\zeta(d+\eta)\qquad(0\le x\le1).
\end{equation}
For an interval $I\subseteq[0,+\infty]$ of price ratios let $I'$ be its image under
$t\mapsto t/(1+t)$, with $+\infty\mapsto1$, and define the \emph{credit}
\[
 D_z(I)=\max\Big\{0,\min\Big\{d,\ \min_{x\in I'}V(x,z)/z-\eta\Big\}\Big\}.
\]
For a lone blocker sharing one endpoint, version D uses the same definition without the
truncation at $d$; for a lone parallel blocker, version D uses the constant credits
$D_{.08}=d$ and $D_{.20}=.178$, justified by~\eqref{eq:mg-open} and by the check
$V(x,.20)\ge.20(.178+\eta)$. Always $D_1=0$. If $B/A\in I$, then $B/(A+B)\in I'$, so by
symmetry of $V$,
\begin{equation}\label{eq:mg-credit}
 W(A,B,z)\ge z\,D_z(I)\,(A+B),
\end{equation}
also when $A+B=0$. The same table thus pays for surviving old entries and sets the credit
for opening a replacement, even when the opposite price is arbitrarily large.

\paragraph{Charges.}
Let $j$ be the entry being processed and $g=g_j$. To each outcome of the pre-test split of
a blocker we assign a \emph{charge} in units of $g$, depending on the case that occurs:
\begin{itemize}
\item release in the split: $0$; passive: $br-1$;
\item lone (step (4)): $br-\mgp{d-D_z}/a$, plus, in version D for $b=1$, the term
$p\,\mgp{D_z-d}(1+l)(P-g)/g$, where $P$ is the blocker's balance at the shared endpoint and
$l$ the lower endpoint of the interval;
\item joint, version S: $r-d/(2a)$; step (6), version S: the lone charge;
\item joint or step (6), version D: for $z=1$ in a mixed pair and in step (6),
$r-.31d/a$ if the blocker is low and $r-.69d/a$ if it is high; for two high blockers
$r-d/(2a)$; for two low blockers ($z=.58$) $r-\lambda(d-D_{.58})/a$, where $\lambda$ is
the share of the blocker's column and $D_{.58}$ is computed for that column.
\end{itemize}
Every charge of a blocker that is not lone is at most $br$.

\begin{lemma}\label{lem:mg-budget}
Let $j$ be processed with $q_j=\Prb[I_j=1\mid\mathcal F]$, where $\mathcal F$ is the
history through the pre-test splits, and let $\Psi_j$ be the expected potential of $j$ just
after the step (zero if $j$ is not opened). Then for every outcome of the splits,
\[
 g\Big(\sum_{\text{blockers}}br+\frac{q_j}p-1\Big)-q_jdP_j+\Psi_j\ \ge\ g\sum_{\text{blockers}}\text{charge}.
\]
\end{lemma}

\begin{proof}
Admissibility gives $pP_j\le g/a$. Free: $q_j=p$, and by~\eqref{eq:mg-open} the opened
entry has expected potential at least $(p/\zeta)P_j\zeta d=pdP_j$. Passive: $q_j=0$, one
charge is $br-1$, and the other is at most $br$. Step (6): $q_j=0$, the passive charge is
$br-1$, and the active charge is at most $r$. Lone: $q_j=p$ and
$\Psi_j\ge(p/z)\,zD_zP_j$ by~\eqref{eq:mg-credit}, so the left side is at least
$gbr-p(d-D_z)P_j$. If $D_z\le d$ this is at least $g(br-(d-D_z)/a)$. If $D_z>d$ (version D,
$b=1$), $P_j\ge(1+l)A=(1+l)(P-g)$ gives at least $gbr+p(D_z-d)(1+l)(P-g)$. Joint: $q_j=p$
and $\Psi_j\ge pD_zP_j$. For $z=1$ the left side is at least $g(r_1+r_2)-dg/a$, which is the
sum of the charges (the shares $.31+.69$ and $\frac12+\frac12$ add to one). For $z=.58$ it
is at least $g(r_1+r_2)-(d-D_{.58})g/a$, again the sum since the shares of the two sides
are $\lambda$ and $1-\lambda$.
\end{proof}

\paragraph{Score inequalities.}
Consider a blocker of the entry $j$ with $b$ shared endpoints and balances $P$ and $Q$, where
for $b=1$ the balance $P$ is at the shared endpoint and for $b=2$ it is the smaller one.
Put $T=P+Q$, $x=P/T$, and $t=g/T$. After the step, its total balance is $T(1-bt)$ and its
fraction is $y=(x-t)/(1-bt)$ (arbitrary if the total vanishes). Since the balance at a
shared endpoint includes $g$, $t\le x$; for $b=2$, $x\le1/2$. Admissibility gives a lower
bound $t\ge t_0$:
\[
 t_0=\rho_lx,\quad \rho_l=\frac{pa(1+l)}{1+pa(1+l)}\quad(b=1),\qquad
 t_0=\frac{pa}{1+2pa}\quad(b=2).
\]
For $b=1$ the price before $j$ at the shared endpoint is $P-g$, and in a test with
interval or column of lower endpoint $l$ we have $P_j\ge(1+l)(P-g)$; we use $l=0$ when no
interval is involved. For $b=2$, $P_j=T-2g$. Observing the ratio of the two prices thus
changes the worst case over the remaining order.

A \emph{test} is a pair $(F,c)$ of a function $F$ of the new fraction $y$ and a number
$c$; its \emph{score} at $(x,t)$ is
\begin{equation}\label{eq:mg-score}
 (1-bt)F(y)+ct .
\end{equation}
With $e=p/z$, $u=\mgp{D_z-d}$, $v=\mgp{d-D_z}$, the tests are:
\[
\begin{array}{l|l|l}
 \text{test} & F(y) & c\\\hline
 \text{passive} & V(y,r) & (1+\eta)br-1\\
 \text{lone} & (1-e)V\bigl(y,r/(1-e)\bigr)+p\,u(1+l)y\ \ (\text{D only, }b=1) & (1+\eta)br-v/a\\
 \text{joint} & (1-e)\,\Ex{V\bigl(y,r(1+X)/(1-e)\bigr)} & (1+\eta)r-C
\end{array}
\]
where the expectation is over the survival law of the blocker's own shift and $C$ is the
deduction in its joint charge (for example $C=d/(2a)$ in version S). The term with $u$ is
present only in version D for $b=1$; for a lottery over $z$, average the lone scores.

The \emph{score requirement} for a grid parameter $r$ and a fraction $x$ is a split of $r$
into grid parameters $r_k$ with probabilities $\pi_k$, $\sum_k\pi_kr_k=r$, with a
designation of each outcome, such that
\[
 \sum_k\pi_kS_k\ge V(x,r),
\]
where $S_0=0$ for $r_k=0$, $S_k=0$ is allowed for $r_k=1$ (designated passive), a passive
outcome scores the minimum of the passive test over $t\in[\rho_0x,x]$ (resp.\
$[pa/(1+2pa),x]$), and an active outcome scores the minimum, over all tests that can apply
to it and over $t\in[t_0,x]$ with the $t_0$ of each test, of the score. For $b=1$ the
applicable tests of an active outcome are: in version S, the lone test of each of the 13
intervals with that interval's opening parameter and the joint test of each of the 15
columns; in version D, the lone test of each of the 92 intervals (with a lottery over $z$
per interval), and, for each of the 97 columns, the mixed test of the blocker's class and
the test for a pair of its own class. For $b=2$ the only test is the lone test: in version
S with $z=1$; in version D the better of $z=.08$ and $z=.20$. Since the split does not see
the other blocker, taking the minimum over all tests makes the requirement valid whatever
the other blocker does.

\begin{lemma}\label{lem:mg-score}
The table $V$ of each version meets the score requirement for every grid parameter
$\zeta\le r<1$ and every admissible $x$.
\end{lemma}

This is the finite verification of Section~\ref{sec:mg-check}.

\paragraph{The rule for pre-test splits.}
For a live entry meeting $j$ with parameter $r$, if $V(x,r)-\eta r<0$, resolve $r$ at once
to $0$ or $1$ (mean $r$) and designate a unit outcome passive. Otherwise first split $r$ to
the two adjacent grid points and then use the split of Lemma~\ref{lem:mg-score} for the
grid point reached.

\begin{lemma}\label{lem:mg-potential-step}
Let $\mathcal G$ be the history before the pre-test splits at $j$. For a blocker with old
potential $W_{\rm old}$, $\Ex{W_{\rm old}-W_{\rm new}\mid\mathcal G}\le g\,\Ex{\text{charge}\mid\mathcal G}$,
where $W_{\rm new}$ is its potential after the step.
\end{lemma}

\begin{proof}
Take an outcome $r_k$ with test $(F,c)$ and write $r'$ for the parameter after the step
(zero if released). By construction of $F$, $T(1-bt)F(y)=\Ex{T(1-bt)V(y,r')}$ plus, for the
lone test of version D, $pu(1+l)T(x-t)=pu(1+l)(P-g)$. By Lemma~\ref{lem:mg-product} the mean
of $r'$ is $r_k$, so $\eta r_kT=\Ex{\eta r'}T(1-bt)+\eta br_kg$. Hence
\[
 T(S_k-\eta r_k)\le\Ex{T(1-bt)\bigl(V(y,r')-\eta r'\bigr)}+g\cdot\text{charge}
 \le\Ex{W_{\rm new}}+g\cdot\text{charge},
\]
because $c-\eta br_k$ is the charge minus the $u$-term. For the zero outcome both sides
vanish, and for a unit outcome $T(0-\eta)\le0\le g(b-1)$ and the new potential is zero.
Averaging over the split and using linearity of $V$ in $r$ between grid points,
$T(V(x,r)-\eta r)\le\Ex{W_{\rm new}}+g\,\Ex{\text{charge}}$. If $V(x,r)-\eta r\ge0$, the left
side is $W_{\rm old}$. Otherwise $W_{\rm old}=0$, and outright resolution gives zero new
potential and charges $0$ or $b-1\ge0$.
\end{proof}

\begin{proof}[Proof of Proposition~\ref{prop:mg-scan}]
Part (ii) is Lemma~\ref{lem:mg-scan-hybrid}. For part (i) expand
\[
 \sum_iz_iw_i-G=\sum_i\Big(z_i\frac{g_i}p-g_i+z_iP_i-dz_iP_i\Big).
\]
The sum $\sum_iz_iP_i$ counts each $g_j$ once for every endpoint of $j$ covered by an
entry of $M_{>j}$, in expectation; each endpoint is covered at most once because $M$ is a
matching. The entries of $M_{>j}$ meeting $j$ are blockers of $j$ that eventually join $M$,
so by Lemma~\ref{lem:mg-product} the expected number of covered endpoints given the
history through the pre-test splits is $\sum_{\text{blockers}}br$. Hence
$\sum_iz_iw_i-G=\sum_j\Ex{\kappa_j}$ with
$\kappa_j=g_j(\sum_{\text{blockers}}br+q_j/p-1)-q_jdP_j$.

Let $\Phi$ be the total potential of the live entries. It is zero before the scan (no
live entry) and after it (all balances vanish). Processing $j$ changes only the
potentials of the blockers and adds the potential of $j$ if it is opened. By
Lemma~\ref{lem:mg-potential-step} and Lemma~\ref{lem:mg-budget} (applied to each outcome of
the splits and then averaged),
$\Ex{\Phi_{\text{before }j}-\Phi_{\text{after }j}}\le\Ex{\kappa_j}$. Summing over $j$ gives
$0\le\sum_j\Ex{\kappa_j}$.
\end{proof}

\subsection{One pass for monotone objectives}\label{sec:mg-stream}

This section proves part~\ref{it:mg-a} of Theorem~\ref{thm:mg-main}. We use version S of
Section~\ref{sec:mg-scan}: $h=.06$, $p=.0036$, $a=.8$, $d=.17475$, $U=1+a-d$, and
$R=U(2+1/a)=84513/16000$. Fix $\varepsilon>0$, $c>0$, and a rational $\delta$ with
$0<\delta<\min\{.01,\varepsilon/20\}$. The objective is evaluated on formal copies through
$f'$ (Lemma~\ref{lem:mg-copies}); we keep writing $f$.

\paragraph{Overview.}
The algorithm runs instances as in Lemma~\ref{lem:mg-scale} with
$F=\lceil10^8(n+2)^3/\delta\rceil$. Inside an instance with anchor $\tau$, each arrival is
tested repeatedly. A successful test appends a new formal copy of the arriving edge to the
history, and the first failed test ends the arrival; so every edge of an optimal matching
ends with a failed test, and its contribution can be compared with its price at that
moment. To keep the space linear in $\nu$, an \emph{archive} retains only a bounded
number of entries at every vertex. At the end of the stream, the scan of
Section~\ref{sec:mg-scan} is run on the final archive.

\subsubsection{The history and its upper bound}

Fix an instance. All accepted copies, in order, form the conceptual history $H$, with
gains $g_i>0$ and $G=\sum_{i\in H}g_i$. The archive is a subsequence of $H$; vertex prices
are computed from the current archive, and $P_i$ is the sum of the two prices just before
test $i$. Each accepted copy is appended to the archive at once, but evictions caused by
the copies of one arrival are delayed until its final (failed) test. At test $i$ let $m_i$
be the expected marginal of a fresh copy of the arriving edge on an independent $p$-sample
of the current archive, and let $X_i$ be its marginal on a $p$-sample of the whole prefix
$H_{<i}$, evictions included; the latter is used only in the analysis. Each test produces
an estimate $E_i$. Call the instance \emph{good} if every test satisfies
\begin{equation}\label{eq:mg-est}
 0\le E_i\le m_i,\qquad
 \Ex{\min(X_i,v)}\le E_i+\int_0^v\min\bigl(2\delta^2,\Prb[X_i>u]\bigr)\,du\quad(v\ge0).
\end{equation}
The implementation below works with a tolerance $\omega_i>0$ (fixed during an arrival) and
ensures that
\begin{align}
 &g_i\ge paP_i,\qquad w_i=g_i/p+(1-d)P_i,\qquad 0\le E_i-w_i\le410\,\omega_i
 \quad\text{if test $i$ accepts},\label{eq:mg-accept}\\
 &E_i\le UP_i+410\,\omega_i\quad\text{if test $i$ rejects}.\label{eq:mg-reject}
\end{align}
All distributions in~\eqref{eq:mg-est} are analytical ones on fixed prefixes; they are not
conditioned on the decisions of the algorithm.

\begin{lemma}\label{lem:mg-upper}
Let $\omega_{\max}\ge\omega_i$ for all $i$, and let $B_0$ be the largest singleton value of
an edge that arrived before the instance opened ($0$ if none). On a good instance,
\[
 (1-5\delta)\OPT\le RG+410\Big(\sum_{i\in H}\omega_i+n\,\omega_{\max}\Big)+nB_0 .
\]
\end{lemma}

\begin{proof}
Let $S$ be a $p$-sample of $H$ and $J=\Ex{f(S)}$. Telescoping along $H$ and $f(\varnothing)=0$
give $J=p\sum_{i\in H}\Ex{X_i}$. The marginal $X_i$ is a nonincreasing function of the
sample, so~\eqref{eq:mg-est} with $v\to\infty$ and Lemma~\ref{lem:mg-trim}(ii),(iii) give
$\Ex{X_i}\le E_i+2\delta\Ex{X'_i}$, where $X'_i$ is the marginal on a $p'$-sample of $H_{<i}$
with $p'=1-\sqrt{1-p}$. Since $p\le2p'$, monotonicity gives
$p\sum_i\Ex{X'_i}\le2p'\sum_i\Ex{X'_i}=2\Ex{f(S')}\le2J$, where $S'$ is a $p'$-sample. With
$E_i\le w_i+410\omega_i$ and $pw_i\le(U/a)g_i$ from~\eqref{eq:mg-wbound},
\[
 J\le(U/a)G+410\sum_{i\in H}\omega_i+4\delta J .
\]
Let $O^*$ be an optimal matching of the stream and $O$ its edges arriving during the
instance. Subadditivity gives $\OPT\le f(O)+nB_0/2$. Add fresh copies of the edges of $O$
to $S$ in a fixed order. Their successive marginals from the empty set are numbers $v_e$
with $\sum_ev_e=f(O)$. The increment of $e$ is at most $v_e$, and it is at most the marginal
on $S\cap H_{<i}$, where $i$ is the failed test of $e$; this set is a $p$-sample of $H_{<i}$,
so the increment is at most $\min(X_i,v_e)$ under this coupling, and by~\eqref{eq:mg-est}
and~\eqref{eq:mg-reject} its expectation is at most $UP_i+410\omega_i+2\delta^2v_e$. The
price at a vertex at any time is at most the total gain recorded at that vertex, evictions
included, and $O$ has disjoint endpoints, so these prices sum to at most $2G$. By
monotonicity,
\[
 \OPT\le J+2UG+410n\,\omega_{\max}+2\delta^2\OPT+nB_0 .
\]
Multiply by $1-4\delta$, substitute the bound on $(1-4\delta)J$, and use
$(U/a)+2U=R$ and $4\delta+2\delta^2\le5\delta$.
\end{proof}

\paragraph{Eviction and replay.}
Fix an integer $L_{\rm ev}$ with $2/(pa(1+pa)^{L_{\rm ev}-1})\le\delta$. After the failed test
of an arrival, simulate the insertions of its accepted copies one at a time, starting from
the archive as it was before the arrival. At each insertion, check the endpoints in label
order, and if a vertex now has more than $L_{\rm ev}$ incident entries, remove its oldest
incident entry from the archive (at both of its endpoints). Adopt the resulting archive.

\begin{lemma}\label{lem:mg-evict}
The final archive has total gain at least $(1-\delta)G$, at most $2L_{\rm ev}\nu$ entries
between arrivals, and, in its own order with the original gains, it is an admissible
priced history (version S) whose replayed weights satisfy $m^{\rm rep}_i\ge w^{\rm rep}_i$.
Here $P^{\rm rep}_i$ is the price sum computed from the replayed prefix,
$w^{\rm rep}_i=g_i/p+(1-d)P^{\rm rep}_i$, and $m^{\rm rep}_i$ is the expected marginal of $i$
on a $p$-sample of the replayed prefix.
\end{lemma}

\begin{proof}
Suppose an insertion of $j$ evicts $i$ at a vertex $v$. Then $L_{\rm ev}-1$ entries
$k_1,\dots,k_{L_{\rm ev}-1}$ at $v$ lie strictly between $i$ and $j$ in the simulated
archive. Because evictions are delayed, the actual archive at each of their tests contained
the simulated one, hence $i$ and the earlier $k$'s. By~\eqref{eq:mg-accept} inductively the
total gain of $i,k_1,\dots,k_s$ is at least $(1+pa)^sg_i$, so
$g_j\ge pa(1+pa)^{L_{\rm ev}-1}g_i$. Each insertion evicts at most two entries, so the
evicted gain is at most $\delta G$. Every edge of the arrived graph has an endpoint among
the $2\nu$ endpoints of a maximum matching, and each vertex keeps at most $L_{\rm ev}$
entries. Finally, each replayed prefix is a subset of the archive at the corresponding test,
so $P^{\rm rep}_i\le P_i$ and $m^{\rm rep}_i\ge m_i$ by submodularity. Hence
$g_i\ge paP_i\ge paP^{\rm rep}_i$ and $m^{\rm rep}_i\ge m_i\ge E_i\ge w_i\ge w^{\rm rep}_i$.
\end{proof}

Running the scan of Proposition~\ref{prop:mg-scan} (version S) on the final archive, part
(ii) with $g=f$ and part (i) give, on a good instance, a matching of copies with
\begin{equation}\label{eq:mg-stream-extract}
 \Ex{f(M)}\ge\sum_iz_im^{\rm rep}_i\ge\sum_iz_iw^{\rm rep}_i\ge(1-\delta)G ,
\end{equation}
and Lemma~\ref{lem:mg-copies} turns it into a matching of identities of the same value.

\subsubsection{Implementation}

\paragraph{Scale and grid.}
Run instances as in Lemma~\ref{lem:mg-scale} with the above $F$; the anchor $\tau$ is the
singleton value of an identified edge. For the $j$-th arrival of an instance ($j\ge1$) use
the tolerance $\omega=\tau/(F^4\,4^{\lceil\log_2j\rceil})$, and put $\omega_{\max}=\tau/F^4$.
Tolerances only shrink by factors of four, so all earlier gains and prices are multiples of
the current $\omega$. Every value queried during the instance is at most
$(|H|+1)F^3\tau$ by subadditivity and Lemma~\ref{lem:mg-scale}.

\paragraph{Observations.}
A test of the arriving edge $e$ draws $s$ independent $p$-samples $S_1,\dots,S_s$ of the
current archive and observes the marginals $f(e\mid S_k)$ (copies coalesced to identities
in the queries). Each value is located on the grid $\omega\mathbb Z$ by binary search, using
fresh comparisons of $f(A)$ with $f(\{e_\tau\})$ scaled by integers of $O(\log n)$ bits,
where $e_\tau$ is the anchor edge. We round $f(S_k\cup\{e\})$ down and $f(S_k)$ up and clip
the difference at zero; each observation decreases by at most $2\omega$ and stays below the
exact marginal, which is nonnegative. Let $T_i$ be the trimmed estimate of the exact
observations and $e^{\rm fresh}_i$ the trimmed estimate of the rounded ones, rounded down
to the grid. The trimmed estimate is a weighted sum of sorted observations with total
weight at most one and is monotone in them, so $T_i-3\omega\le e^{\rm fresh}_i\le T_i$.

\paragraph{Estimates and decisions.}
Within one arrival, let $e_i$ be the minimum of $e^{\rm fresh}_j$ over the tests $j\le i$ of
this arrival, and define $E_i=\min\{m_i,\min_jT_j\}$ over the same tests. If all these
tests are accurate, $T_j\le m_j\le m_i$ (the archive only grows during an arrival), so
$e_i\le E_i$ and $e_i\ge E_i-3\omega$. Moreover each $T_j$ satisfies the second condition
in~\eqref{eq:mg-est}: the archive at test $j$ is a subset of $H_{<i}$, so under the coupling
by restriction $X_i$ is at most the marginal on a $p$-sample of that archive, whose tail
is within $\delta^2$ of the empirical tail of test $j$ (Lemma~\ref{lem:mg-trim}(ii)); $m_i$
satisfies it trivially. Hence $E_i$ satisfies~\eqref{eq:mg-est}.

The candidate gain is $p(e_i-(1-d)P_i)$ rounded down to a multiple of $\omega$. Test $i$
accepts exactly if the candidate is at least $\omega$ and at least $paP_i$; then $g_i$ is
the candidate. On acceptance $w_i\le e_i\le E_i$ and
$E_i-w_i\le3\omega+\omega/p\le410\omega$, proving~\eqref{eq:mg-accept}. On rejection the
unrounded candidate is below $paP_i+\omega$, so $E_i\le e_i+3\omega\le UP_i+(3+1/p)\omega$,
proving~\eqref{eq:mg-reject}.

\paragraph{Few tests per arrival.}
Let $e$ be the first fresh estimate of an arrival; later running minima are at most $e$. If
the first test accepts and its price sum $P$ was below $pe/2$, the unrounded candidate
exceeds $pe/2$, and rounding a number at least $\omega$ down to the grid loses at most half
of it; in either case the price sum after the first acceptance is at least $pe/2$. Each
acceptance adds $2g_i\ge2paP_i$ to the price sum of the arriving edge's endpoints, and an
acceptance needs $e_i>(1-d)P_i$, so $P_i<e/(1-d)$. Since
$(1+2pa)^{4998}>2/(p(1-d))$, every arrival has fewer than $5000$ acceptances, on every
execution. Consequently
$\sum_{i\in H}\omega_i\le5000\,\tau F^{-4}\sum_{j\ge1}j^{-2}<10^4\tau F^{-4}$.

\paragraph{Accuracy.}
Number the tests across the stream by $\ell=1,2,\dots$. Using Lemma~\ref{lem:mg-trim} with
failure probability $\gamma/(4\ell^2)$ for test $\ell$, $s=O_\delta(\log(\ell/\gamma))$
trials per test make all tests accurate with probability at least $1-\gamma$, conditionally
on any past. Since the number of tests is polynomial, $s=O_\delta(\log(n/\gamma))$.

\begin{lemma}\label{lem:mg-stream-good}
On a good chosen instance, the scan on its final archive returns a matching with
conditional expected value at least $(1-8\delta)\OPT/R$.
\end{lemma}

\begin{proof}
By Lemma~\ref{lem:mg-scale}, $B_0\le\OPT/F$ and $\tau\le\OPT$. Lemma~\ref{lem:mg-upper}
with the bounds on $\sum\omega_i$ and $\omega_{\max}$, $n/F\le\delta$, and
$410(10^4+n)/F^4\le\delta$ gives $RG\ge(1-7\delta)\OPT$. Apply~\eqref{eq:mg-stream-extract}.
\end{proof}

\paragraph{Expectation guarantee.}
Use $\gamma=\delta$. Outputs are matchings, so their values lie in $[0,\OPT]$. With ideal
coins, Lemma~\ref{lem:mg-stream-good} and the failure probability give expected value at
least $(1-\delta)(1-8\delta)\OPT/R$. Rounding the coins of the scan with total
discrepancy probability $\delta$ costs at most $\delta\OPT$. The result is at least
$(1/R-10\delta)\OPT\ge(16000/84513-\varepsilon)\OPT$.

\paragraph{High probability.}
Assume $\OPT>0$ (otherwise there is nothing to prove). Use $\gamma=\delta(n+2)^{-c}/4$ for
the estimates and give their coin rounding the same budget. Then the chosen instance is good
with probability at least $1-2\gamma$. Conditional on a good history, one extraction (with
its own rounding budget $\delta$) returns a ratio $X\in[0,1]$ with
$\Ex{X}\ge(1-8\delta)/R-\delta$, so $\Prb[X\ge1/R-12\delta]\ge\Ex{X}-(1/R-12\delta)\ge2\delta$.
Run $O_{\delta,c}(\log n)$ independent extractions on the same archive one after another,
reusing the workspace, and keep the best by fresh comparisons of values. Conditional on a
good history, all of them fail with probability at most $(n+2)^{-c}/2$. The first extraction
alone already gives the expectation bound. Thus
$\Prb[f(M)\ge(16000/84513-\varepsilon)\OPT]\ge1-n^{-c}$.

\paragraph{Space, queries, and time.}
The algorithm keeps two instances. An archive has at most $2L_{\rm ev}\nu$ entries between
arrivals and at most $5000$ more during an arrival; only vertices incident to archived
entries need stored prices, found by linear search. Gains and prices are integer multiples
of the current $\omega$ bounded by $(|H|+1)F^3\tau$, hence of $O(\log n)$ bits. For the
trials, each archived entry stores one bit per trial indicating its membership in $S_k$;
with $s=O(\log n)$ this is $O(1)$ words per entry, and it avoids storing $s$ observations
of $O(\log n)$ bits each when $\nu$ is small. An observation is recomputed when needed by
the same binary searches. The trimmed estimate needs the order statistic at which the top
mass $\delta^2$ is cut, and then a sum over the retained observations (with a fractional
boundary term). We select the order statistic by the linear-time median-of-medians
algorithm of Blum, Floyd, Pratt, Rivest, and Tarjan~\cite{mgBFPRT}, breaking ties by trial
number: on a list of length $t$, group consecutive entries by fives (an incomplete group is
ignored for the pivot), select recursively a median of the group medians, and recurse on
the required side; below a constant size, sort directly. Both sides of the pivot contain at
least $3\lfloor\lfloor t/5\rfloor/2\rfloor$ entries, so the two recursive lengths sum to at
most $.9t+O(1)$ and the number of observation reads is $O(t)$. A sublist is a $t$-bit mask
over its parent list in inherited order, and indices are recovered by tracing masks without
reading observations. Lengths decrease geometrically along a recursion path, so masks,
counters, and indices take $O(s)$ bits, that is, $O(1)$ words.

The extraction uses grid balances, the constant tables of the scan, and comparisons of
ratios of polynomial integers. A live parameter is a grid point transformed by one constant
rational operation, because every blocker is split back to grid points before it moves
again; so parameters occupy $O(1)$ words. Query sets are subsets of the archive and are
written explicitly. Altogether the algorithm uses $O_{\varepsilon,c}(\nu+1)$ words on every
execution. Each arrival causes at most $10^4$ tests over the two instances, each with
$s=O_{\varepsilon,c}(\log n)$ trials of $O(\log n)$ queries for the binary searches, which
gives $O_{\varepsilon,c}((m+1)\log^2n)$ queries; extraction makes no queries other than the
final comparisons, $O_{\varepsilon,c}(\log n)$ of them. All other work is polynomial. This
proves part~\ref{it:mg-a} of Theorem~\ref{thm:mg-main}.

\subsection{The dynamic framework}\label{sec:mg-calendar}

Both dynamic algorithms maintain, for each of several \emph{value windows}, a hierarchy of
\emph{blocks} that are rebuilt on a fixed calendar. A block processes candidate identities
by a sampling rule with a moving threshold, and appends some of them to a history; the
history of the blocks on a root-to-leaf path is the input of a reverse scan. This section
describes the framework for an abstract \emph{refresh} procedure; Sections~\ref{sec:mg-dyn}
and~\ref{sec:mg-nonneg} supply the refresh and the analysis of the resulting histories.
Fix $\delta\in(0,10^{-15}]$; each algorithm specifies its value.

\paragraph{Windows.}
Let $N_0$ be a polynomial upper bound on the number of possible identities, enlarged to at
least $(n+2)^2$, and $N$ the least power of two with $N\ge N_0$. Put $Q'=n/\delta$. On
insertion of an identity, query its singleton value $x=f(\{e\})$; identities with $x=0$ are
ignored, since they contribute nothing to any matching by diminishing returns (for
nonnegative objectives, $f(e\mid A)\le f(e\mid\varnothing)\le x$). For $x>0$, create a
permanent \emph{anchor} at $x$ unless an anchor already lies in $[x/Q',Q'x]$. Each anchor
$u$ owns the window $[\tau,W]=[u/Q'^2,uQ'^2]$. The insertion is sent to every existing
window containing $x$, and a later deletion of the identity is sent to exactly the same
windows; earlier insertions are never backfilled into a new window. Anchors are separated
by factors larger than $Q'$, so at most five windows receive an update, and there are at
most $N_0$ anchors. Each window has local ticks, one per update it receives.

For every window, the structure below produces after each of its ticks a matching of
current window members. We query its value and keep the best among these answers and the
empty set. An answer of a window that has not changed is still a matching of current
edges, so the stored maximum is always valid.

\begin{lemma}\label{lem:mg-window}
At any fixed time with $\OPT>0$ there is a window, determined by the update sequence alone,
whose current members contain all current edges with singleton value at least $x_*/Q'$,
where $x_*$ is the largest current singleton value; its lower end satisfies
$n\tau\le\delta\OPT$, and the optimum over its current members is at least
$(1-\delta)\OPT$.
\end{lemma}

\begin{proof}
Take the earliest still-present insertion with value in $[x_*/Q',x_*]$. At that insertion
an anchor $u$ within a factor $Q'$ of its value existed or was created, and every later
insertion with value in $[x_*/Q',x_*]$ lies in $[u/Q'^2,uQ'^2]$ and reached that window.
Since $u\le Q'x_*$, $n\tau=nu/Q'^2\le nx_*/Q'=\delta x_*\le\delta\OPT$. Removing from an
optimal matching its edges outside the window costs at most $(n/2)x_*/Q'\le\delta\OPT$ by
submodularity, because each such edge has singleton value below $x_*/Q'$ and
$f(e\mid A)\le f(\{e\})$.
\end{proof}

\paragraph{Refreshes.}
Inside a window, the algorithm keeps for each \emph{path} (defined below) a history: an
ordered list of appended \emph{units} with gains, where a unit is one identity (for
nonnegative objectives) or a batch of formal copies of one identity (for monotone
objectives). Vertex prices are sums of earlier gains and never decrease. A unit is marked
\emph{lost} forever at the first deletion of its identity after its append, even if the
identity is reinserted. A pending identity carries stored \emph{caps}, initially its
singleton value. A \emph{refresh} of a pending identity uses the current nonlost history,
makes $O(\log n)$ value queries on current edges, may decrease the caps (decreases are kept
whatever happens next), and returns a \emph{score} $x\in[0,\bar W]$ together with a
tentative unit of total gain $x$ if $x>0$. Here $\bar W$ is a bound polynomial in $W$ fixed
by the algorithm. We require a query-free \emph{dismissal test}, computed from stored caps
and current prices, that holds after every refresh with score zero and, once true, stays
true as long as the path is not replaced.

\paragraph{The draw rule.}
Put $t_0=\tau/(1000N^2)$ and $h_{\rm c}=\lceil\log_2(2\bar W/t_0)\rceil=O(\log n)$. A
\emph{sampling experiment} starts with at most $M\le N$ candidates, $M>h_{\rm c}$, and a
threshold $T=t_0$. Candidates may \emph{retire} and never return to the experiment. While
more than $M/4$ candidates remain, refresh one uniformly random remaining candidate,
obtaining a score $x$:
\begin{itemize}
\item if $x\le T$, remove the candidate, append its unit if $x>0$ and dismiss it otherwise,
and set $T\gets\max\{t_0,T/2\}$;
\item if $x>T$, with probability $T/x$ append its unit and remove it, and otherwise keep it
pending; in either case set $T\gets2T$.
\end{itemize}
Scores may change arbitrarily between steps, and only the refreshed candidate is examined.
Since $x\le\bar W$, the threshold stays in $[t_0,2\bar W]$. Each non-upward step removes a
candidate, and upward steps exceed non-upward ones by at most $h_{\rm c}$, so there are at
most $2M+h_{\rm c}\le3M$ refreshes on every execution.

\begin{lemma}\label{lem:mg-draw}
Suppose that before every draw the set of candidates whose appended gain would later be
lost is determined by the past and has size at most $\delta M/16$. Let $A$ be the total
appended gain of the experiment and $D$ its lost part. Then $\Ex{D}\le(3\delta/4)\Ex{A}+(3\delta M/4)t_0$.
\end{lemma}

\begin{proof}
Condition on the past before a draw, and write $r=\Prb[x>T]$ for the drawn score. The
expected gain of the step is $\Ex{\min(x,T)}\ge rT$, and the expected change of the
threshold satisfies $\Ex{\Delta T}\le rT-(1-r)(T-t_0)/2\le(3r-1)T/2+t_0/2$. A candidate is
drawn with probability less than $4/M$, and its expected gain is at most $T$, so the lost
gain of the step has expectation at most $(\delta/4)T\le(\delta/4)(3\Ex{\min(x,T)}-2\Ex{\Delta T}+t_0)$.
Pad the experiment with idle steps (no draw, no change) to exactly $3M$ steps. Summing,
the threshold changes telescope to $T_{\rm end}-t_0\ge0$.
\end{proof}

This potential argument pays for a run of draws at thresholds far above the typical
score, even if all scores have just fallen. It is why a constant number of refreshes per
candidate suffices without finding a representative score.

\paragraph{Blocks.}
Blocks have capacities $M=N,N/2,\dots$; the first capacity at most $h_{\rm c}$ is
\emph{terminal}. A block at capacity $M$ has an \emph{input}: a dictionary of at most $M$
current window members, routed by its ancestors, each with fixed inherited caps; the root
input is the whole window. It extends the history of its parent (an immutable list with
mutable loss marks). A processed identity is appended at most once on a path and is
\emph{stopped} there permanently, even after reinsertion. A nonterminal block proceeds in
three phases.
\begin{itemize}
\item \emph{Intake.} Starting from the input as it is after the current update, scan the
initial identities, omitting any deleted before their visit, and enroll the survivors with
their inherited caps. Insertions are ignored during intake and sampling. A deletion after
enrollment retires the identity from sampling, even if it is reinserted. Cap decreases,
processed status, prices, and loss marks are retained. No refresh happens before intake
ends.
\item \emph{Sampling.} Run the draw rule on the enrolled identities until at most $M/4$
remain. A refresh and its decision occur within one tick.
\item \emph{Routing.} Freeze the following map. Processed identities are stopped. Every
other identity gets its inherited caps reduced by all saved decreases of this block
(including those made before a retirement); it is dismissed if the dismissal test holds
at the completed prices, and otherwise forwarded with the reduced caps. Materialize the
child input by a second scan of the then current input, applying the map to every
identity; during and after this scan, apply the map at once to every inserted identity and
erase deleted identities. Both scans use a cursor on a doubly linked list: insertions go to
the head without moving the cursor, and the cursor advances if its next item is deleted.
Each scan visits at most $M$ items, and later changes of the input cause at most one change
of the child input each. Routing does not depend on loss marks.
\end{itemize}
An identity present throughout from the start of intake and forwarded must have been
pending when sampling ended. Hence at age $\alpha$ ticks from the start of intake, the
mapped input has size at most
\begin{equation}\label{eq:mg-size}
 M/4+\alpha ,
\end{equation}
since every other present identity needed an insertion. The terminal block is rebuilt at
every tick: it refreshes each identity of its input once, in order, appends every positive
score, and dismisses the others.

\paragraph{Calendar.}
The period of capacity $M$ is $d=\max\{1,2^{\lfloor\log_2(\delta M/32)\rfloor}\}$. For every
multiple $t$ of $d$ a block is constructed that serves the output ticks $[t,t+d-1]$; empty
blocks with trivial routing stand for ticks $\le0$. For $d\ge8$ construction uses the $d/2$
ticks $[t-d+1,t-d/2]$: $d/8$ for intake, $d/4$ for sampling, and $d/8$ for routing, with
$\lceil8M/d\rceil$ visits per intake or routing tick and $\lceil12M/d\rceil$ draws per
sampling tick. For $d\in\{2,4\}$ everything is done at tick $t-d+1$, and for $d=1$ at tick
$t$. Operations see post-update data, parents before children. Loss marks are maintained
at every deletion in all existing blocks, including unfinished ones.

A block uses as parent the block of capacity $2M$ that serves its first output tick $t$,
including during its construction. If the parent's period is $2d$, the parent's service
starts at $t$ or $t-d$, so the parent is ready by $t-d$ and its service covers the child's.
Equal unit periods are ordered within the tick, and the terminal block reads the completed
path at the present tick. Hence the required map is always available, possibly different
from the map serving the present tick, and the input assumptions hold inductively. From
the start of its construction to its last output tick, a block ages by less than
$2d\le\delta M/16$ ticks (zero for $d=1$). By~\eqref{eq:mg-size} the child input never
exceeds $M/2$, and the input of the terminal block is fully processed at every tick.

\begin{lemma}\label{lem:mg-calendar}
Fix a window and one of its ticks (the output tick). The blocks serving it form a path
that is determined by the update sequence, and each uses its own randomness and receives
input only from its ancestors. Along this path:
\begin{enumerate}[label=(\roman*)]
\item every identity present at the output tick was either appended on the path or
dismissed by its stored caps or by a zero score; every saved cap was computed on a subset
of the history preceding its use, and no processed identity recurs;
\item if $G$ is the total appended gain of the path and $D_0$ its lost part at the output
tick, then $\Ex{D_0}\le(3\delta/4)\Ex{G}+\delta\tau$;
\item there are fewer than $7N$ refreshes on the path;
\item every window tick costs $O(1)$ refreshes per nonterminal capacity and $O(\log n)$
refreshes for the terminal block, hence $O(\log n)$ refreshes in total.
\end{enumerate}
\end{lemma}

\begin{proof}
(i) follows from the routing rules and the terminal block. (ii) Condition on the
construction of the ancestors and on the past within a block. The identities deleted
between a draw and the output tick are determined by the oblivious sequence, and there are
fewer than $2d\le\delta M/16$ of them by the age bound. Thus Lemma~\ref{lem:mg-draw} applies
to every nonterminal block, also when loss marks of ancestors changed since the previous
draw. The terminal block appends at the output tick, so its gains are not lost. Summing over
capacities, $\sum M\le2N$, and
$(3\delta/4)\cdot2N\cdot t_0\le\delta\tau$. (iii) Nonterminal blocks make at most $3M$
refreshes each, and the terminal block at most $N$. (iv) For $d\ge8$, $d>\delta M/64$, so
$M/d<64/\delta$; for $d<8$, $M<256/\delta$. The terminal capacity is at most $h_{\rm c}$, and
there are $O(\log N)=O(\log n)$ capacities.
\end{proof}

For an amortized implementation one may instead build every block at its first service
tick, with the same periods and parents; the age bounds only improve. Both dynamic
algorithms store polynomial arrays for all live blocks, update loss marks, and scan the
full path to write each query, look up prices, and locate reservations. At each capacity
only constantly many scheduled blocks are alive, since construction starts at most one
period before service and the service intervals of descendants lie inside the parent's.
Tick phases can be kept modulo $4N$.

\subsection{Fully dynamic algorithm for monotone objectives}\label{sec:mg-dyn}

This section proves part~\ref{it:mg-b} of Theorem~\ref{thm:mg-main}. We use version D of
Section~\ref{sec:mg-scan}: $h=.06$, $p=.0036$, $a=.84$, $d=.19824$, $U=1+a-d$,
$R=U(2+1/a)<5.238$, together with $\delta=10^{-16}$ and the batch limit $C_0=12000$. The
objective is evaluated on formal copies through $f'$.

In one pass, every edge of an optimal matching ends with a failed test. A dynamic
algorithm cannot keep testing an identity whenever it likes, because an appended unit may
later be lost. Instead, a refresh builds a whole \emph{batch} of copies of one identity,
stopping at its first failed test, and the draw rule of Section~\ref{sec:mg-calendar}
competes for admission with the total gain of the batch. A batch enters the history as one
unit and is lost as one unit, and only the first estimate of a declined batch is kept.

\paragraph{The refresh.}
Work in one window and on one path. A unit is a batch of at most $C_0$ formal copies of an
identity, with at most one batch per identity. Vertex prices are sums of the gains of all
earlier copies, lost ones included, and $P_k$ is the sum of the two prices just before
test $k$. A refresh of a pending identity $e$ tentatively builds a batch by successive
tests. Test $k$ draws $s=O(\log n)$ independent trials of the marginal $Z$ of a fresh copy
of $e$ on a $p$-sample of the preceding nonlost copies (including earlier tentative copies
of the batch) and forms the trimmed estimate $E$ of Section~\ref{sec:mg-tools}. At the first
test, the stored cap of $e$ is replaced by $\min\{\text{cap},E\}$, and this reduced cap is
used as $w_k$; at later tests $w_k=E$. The batch stops at the first test with
$w_k\le UP_k$. Otherwise the copy is appended tentatively with gain
\[
 g_k=p\bigl(w_k-(1-d)P_k\bigr)>paP_k,
\]
the tentative prices are updated, and the batch also stops on reaching $C_0$ copies. The
score is the total tentative gain; since $w_k$ never exceeds the singleton value, it lies in
$[0,\bar W]$ with $\bar W=C_0W$. If the draw selects the batch, it is committed with its
copies and prices. Otherwise all tentative changes are undone except the first cap
reduction. The dismissal test is ``the stored cap is at most $U$ times the current price
sum of the endpoints of $e$''; it holds after a zero score, and it persists because caps
only decrease and prices only increase. A test is \emph{accurate} if its trials are
accurate in the sense of Lemma~\ref{lem:mg-trim}; with $s=O(\log n)$ trials its conditional
failure probability is below any fixed inverse polynomial in $n$.

\begin{lemma}\label{lem:mg-dyn-hist}
Fix an output tick and its path (Lemma~\ref{lem:mg-calendar}), and let $H$ be the list of
all committed copies, lost ones included, with gains $g_k$, total gain $G$, and lost gain
$D_0$. Suppose all tests on the path are accurate. Then $H$ is an admissible priced
history for version D, every nonlost copy $k$ satisfies $m_k\ge w_k$, where $m_k$ is the
expected marginal of $k$ on a $p$-sample of the earlier nonlost copies, and for an optimal
matching $O$ of the current window members,
\[
 f(O)\le RG+6\delta\OPT .
\]
\end{lemma}

\begin{proof}
Admissibility is the acceptance rule. At commitment, $w_k\le E\le\Ex{Z}$ by
Lemma~\ref{lem:mg-trim}(i); copies that become lost later only shrink the conditioning
set, which increases the mean marginal, so $m_k\ge w_k$.

For the upper bound work with all copies, lost ones included. For each copy $k$ let $X_k$
be the marginal of $k$ on a $p$-sample of all its predecessors in $H$. Every estimate
that contributed to $w_k$ (the trimmed estimates of the earlier first tests of the
identity, its singleton value, and the estimate of test $k$) was computed for a subset of
these predecessors (Lemma~\ref{lem:mg-calendar}(i)); coupling by restriction and
Lemma~\ref{lem:mg-trim}(ii) give
\[
 \Ex{\min(X_k,v)}\le w_k+\int_0^v\min\bigl(2\delta^2,\Prb[X_k>u]\bigr)\,du\qquad(v\ge0),
\]
because the empirical integrand of each such estimate dominates
$\mgp{\Prb[X_k>u]-2\delta^2}$ and the singleton bounds $X_k$. Let $J$ be the expected value
of a $p$-sample of $H$. As in the proof of Lemma~\ref{lem:mg-upper}, with $p'$-samples and
$pw_k\le(U/a)g_k$,
\[
 J=p\sum_{k\in H}\Ex{X_k}\le(U/a)G+4\delta J .
\]
Add the edges of $O$ to a $p$-sample of $H$ in a fixed order, with successive marginals
$v_e$ from the empty set summing to $f(O)$. By Lemma~\ref{lem:mg-calendar}(i), each
$e\in O$ was committed or dismissed on the path. If its batch ended with a failed test, its
increment is at most $\min(X,v_e)$ for the marginal $X$ of a fresh copy on the sample
restricted to the prefix of that test, so its expectation is at most $UP+2\delta^2v_e$,
where $P$ is the price sum at that test. If the batch has $C_0$ copies, the increment
vanishes whenever one of them is sampled, so its expectation is at most
$(1-p)^{C_0}v_e\le\delta v_e$ (note $e^{-43.2}<10^{-16}$). If $e$ was dismissed, a stored cap
computed on a subset of the prefix at dismissal is at most $U$ times the price sum $P$
there, and the expected increment is at most $UP+2\delta^2v_e$. Prices at any time are at
most the final gains at the same vertices and $O$ is a matching, so these price sums total
at most $2G$. By monotonicity $f(O)\le J+2UG+2\delta\OPT$. Multiplying by $1-4\delta$ and
substituting the bound on $J$ gives $(1-4\delta)f(O)\le RG+2\delta\OPT$, hence
$f(O)\le RG+6\delta\OPT$.
\end{proof}

\paragraph{The answer of a window.}
After each tick of a window, run the scan of Proposition~\ref{prop:mg-scan} (version D) on
the history $H$ of the path serving that tick, including lost copies, and output the
identities of the nonlost selected copies. Apply part (ii) with
$g(S)=f(S\setminus\{\text{lost copies}\})$, which is submodular. For a nonlost copy,
$m^g_k=m_k\ge w_k$; for a lost copy $m^g_k=0$ and $w_k<600g_k$ by~\eqref{eq:mg-wbound}.
With part (i), on an accurate path the answer has conditional expected value
\begin{equation}\label{eq:mg-dyn-answer}
 \Ex{f(M)}\ge\sum_{k\ \rm nonlost}z_kw_k\ge G-600D_0 .
\end{equation}
The scan makes no queries; one query evaluates the answer.

\begin{proof}[Proof of part~\ref{it:mg-b} of Theorem~\ref{thm:mg-main}]
Fix a time; we may assume $\OPT>0$, since otherwise all singletons vanish and the empty
set is optimal. Take the window of Lemma~\ref{lem:mg-window} and its last tick; both are
determined by the update sequence, and the window's members have not changed since that
tick. Let $Z_w$ be its answer and $Z\ge Z_w$ the reported value. On the path there are
fewer than $7N$ refreshes with at most $C_0$ tests each. Make every test fail with
probability small enough that some test on the path is inaccurate with probability at most
$\delta\tau/(10NC_0W)$. Always $G\le NC_0W$, because each identity is appended at most once.
Using~\eqref{eq:mg-dyn-answer} on accuracy, $Z_w\ge0$ otherwise, and
Lemma~\ref{lem:mg-calendar}(ii) with $\tau\le\delta\OPT/n$,
\[
 \Ex{Z_w}\ge\Ex{G}-600\,\Ex{D_0}-\delta\tau\ge(1-450\delta)\Ex{G}-601\delta\OPT .
\]
On accuracy, Lemmas~\ref{lem:mg-window} and~\ref{lem:mg-dyn-hist} give
$(1-\delta)\OPT\le RG+6\delta\OPT$; taking expectations over the accurate event,
$(1-8\delta)\OPT\le R\,\Ex{G}$. Hence with ideal coins
\[
 \Ex{Z}\ge\Big(\frac{(1-450\delta)(1-8\delta)}{R}-601\delta\Big)\OPT .
\]
Implement every categorical draw (including uniform candidate choices) by $J$-bit
fractions with $J=O(\log n)$. Only polynomially many draws are used on the designated path,
its ancestors, its tests, and the final scan, and no other randomness affects $Z_w$; the
coupling of Section~\ref{sec:mg-tools} costs at most $\delta\OPT$, and the best cached
answer dominates $Z_w$ pointwise. Since $1/R>0.1909127$ and $\delta=10^{-16}$, the result
exceeds $0.190912\,\OPT$.

An update reaches at most five windows. Per window tick, Lemma~\ref{lem:mg-calendar}(iv)
gives $O(\log n)$ refreshes, each with at most $C_0$ tests of $O(\log n)$ trials and two
queries per trial, plus one query for the answer: $O(\log^2n)$ queries in the worst case,
all on current identities, because the sampled copies are nonlost. The matching is stored
explicitly. Storage and work are polynomial.
\end{proof}

\subsection{Nonnegative objectives}\label{sec:mg-nonneg}

This section proves part~\ref{it:mg-c} of Theorem~\ref{thm:mg-main}. Now $f$ is only
nonnegative and submodular. Formal copies are no longer available (the extension $f'$ of
Lemma~\ref{lem:mg-copies} is not submodular when marginals can be negative), so every
identity is appended at most once and edges of an optimal matching may end their
processing with an acceptance. They are paid for by a separate \emph{dismissal price},
which grows faster than the vertex price used for extraction. The difference between the
two prices is recovered in the extraction by a reverse scan with deterministic
reservation masses; on multigraphs this scan stops assigning reservations at the first
parallel neighbor. Marginals may be negative, so the weights are \emph{signed} estimates.

Symbols of this section are local. Put
\[
 C=1.77,\quad a=C-1,\quad k=.053241,\quad Q=kC,\quad U_0=C-Q,
\]
\[
 B_0=2C+C/a,\qquad R_0=(1-k)B_0=U_0(2+1/a),
\]
and $p=.180903$, $\beta=p/(1-p)$, $s=1-p$. By substitution
\begin{equation}\label{eq:mg-nn-numbers}
 1/p<R_0,\qquad s/R_0>0.148176+10^{-7}.
\end{equation}
(Here $R_0=5.52784\ldots$ and $1/p=5.52782\ldots$.)

\subsubsection{Separate prices for dismissal and extraction}\label{sec:mg-nn-price}

Let $\bar e=.016$ and $L_c=1+(1-p)a/(pU_0)$. Each vertex $v$ keeps the sum $P_v$ of the gains of
the appended edges at $v$ and a coefficient $e_v\in[-\bar e,\bar e]$, both initially zero.
Its \emph{dismissal price} is
\[
 \phi_v=(U_0+e_v/L_c)\,P_v .
\]
For a tested edge $i$ write $P_i,\phi_i$ for the sums over its two endpoints and $P_{iv}$
for the summand at $v$. The edge \emph{qualifies} if its estimated weight $w_i$ (defined in
Section~\ref{sec:mg-nn-est}) satisfies $w_i>\phi_i$ and $w_i\ge\tau$, for a cutoff $\tau>0$.
A qualifying edge is appended to the history; otherwise it is dismissed.

At an append, let $t_v=P_{iv}/P_i$ (both $1/2$ if $P_i=0$) and $x=\sum_{v\in i}e_vt_v$. Split
$[0,1]$ into $12400$ equal \emph{bins}. The two shares lie in complementary bins (indices
$j$ and $12399-j$); at a tie, the endpoint with the smaller label takes the lower bin and
the other the complementary one. A fixed table (Section~\ref{sec:mg-check}) assigns to the
bin of each endpoint a new coefficient $e'_v$. Put $z=\sum_ve'_v$ and let $m$ be the maximum
of $\sum_ve'_vt'_v$ over shares $t'_v$ in the two closed bins with sum one. Define
\[
 D^*=Q+\frac{m+p\bigl(za+|z|(1-1/L_c)\bar e\bigr)}{pU_0L_c/a-pz},\qquad
 d_i=(D^*-x)P_i,\qquad g_i=p(w_i-P_i+d_i).
\]
Increase both $P_v$ by $g_i$ and replace both coefficients by $e'_v$. The adjustment $d_i$
of the extraction account pays for the change of the dismissal prices. Put
\[
 g_*(x)=p\bigl(a+D^*-Q-(1-1/L_c)x\bigr),\qquad h_i=1-\beta(D^*-x)/g_*(x).
\]
The table is verified to give $.08\le D^*\le.115$, $.13<g_*(x)<.15$, and $0<h_i<1$ at
$x=\pm\bar e$, hence for all $x\in[-\bar e,\bar e]$ (the first two are affine in $x$, the last
is a ratio of affine functions with positive denominator). From the definitions,
\begin{equation}\label{eq:mg-nn-gain}
 g_i=g_*(x)P_i+p(w_i-\phi_i).
\end{equation}
Since $L_c>3$, we have $1.66P_i\le\phi_i\le1.69P_i$. Hence $g_i>.13P_i$ on appends,
$w_i\le\phi_i+(g_i-.13P_i)/p\le18g_i$, $pw_i\le g_i+(1.69p-.13)P_i\le3g_i$, and
$g_i\le pw_i$ (as $D^*-x<1$). Both dismissal prices increase at an append, because
$1.66(1+.13)>1.69$ (and a zero price becomes positive).

\begin{lemma}\label{lem:mg-paid}
Let $\Delta\phi$ be the total increase of the two dismissal prices at the append of $i$.
Then
\[
 pw_i+\max\{\Delta\phi,(1-p)w_i-\phi_i\}\le R_0g_i .
\]
\end{lemma}

\begin{proof}
By~\eqref{eq:mg-nn-gain}, $w_i-\phi_i\le g_i/p\le R_0g_i$, which handles the second term.
For the first,
$\Delta\phi=(2U_0+z/L_c)g_i+(\sum_ve'_vt_v-x)P_i/L_c\le(2U_0+z/L_c)g_i+(m-x)P_i/L_c$. Increasing
$w_i$ by $\Delta$ increases $g_i$ by $p\Delta$, the left side by at most
$p\Delta(1+2U_0+z/L_c)$, and the right side by $R_0p\Delta$; and $1+2U_0+z/L_c<R_0$ because
$|z|\le2\bar e$. So it suffices to take $w_i=\phi_i$, that is, $g_i=g_*(x)P_i$. Using
$\phi_i=(U_0+x/L_c)P_i$ and $R_0-2U_0=U_0/a$, and multiplying by $L_c/P_i$, the claim becomes
\[
 m+pU_0L_c-(1-p)x\le g_*(x)\,(U_0L_c/a-z).
\]
Since $p(L_c-1)U_0/a=1-p$, the right side equals
$pU_0L_c-paz+p(D^*-Q)(U_0L_c/a-z)-(1-p)x+p(1-1/L_c)zx$. With $|x|\le\bar e$ it remains to show
$m+paz+p|z|(1-1/L_c)\bar e\le p(D^*-Q)(U_0L_c/a-z)$, which holds with equality by the
definition of $D^*$ (the denominator $pU_0L_c/a-pz$ is positive because $|z|\le2\bar e$).
\end{proof}

\subsubsection{The reverse scan}\label{sec:mg-nn-scan}

Fix a history $H$ of distinct edges with gains as above, and a \emph{usable} subsequence
$H^\circ$ (in the dynamic algorithm, the entries that are not lost). Let $D_0$ be the total
gain of the other entries. These are scanned as \emph{dummies}: they block vertices as
usual and are discarded at the end, so the price sums are exactly those used when the
gains were determined. All value comparisons for the extraction use
$\bar f(S)=f(S\cap H^\circ)$, which is submodular.

Two entries are \emph{neighbors} if they share an endpoint; a parallel neighbor is counted
once. For each entry $j$ we prescribe \emph{masses} $y_{ji}\ge0$ for its earlier neighbors
$i$ and put $z_{ji}=\sum_ly_{jl}$ over the earlier neighbors $l$ of $j$ older than $i$. We
impose
\begin{equation}\label{eq:mg-limits}
 y_{ji}\le\beta(1+z_{ji}),\qquad p\Big(1+\sum_iy_{ji}\Big)\le1 .
\end{equation}

\paragraph{The scan.}
Scan $H$ backwards. A selected entry occupies its endpoints permanently. A reservation by
$j$ for a \emph{target} $i$ holds both endpoints of $j$ until just before $i$ is tested.
At the test of $i$, first release the reservations with target $i$. If an endpoint of $i$
is still occupied, skip $i$. Otherwise, if a reservation was just released for $i$, select
$i$ (a \emph{forced} step). In the remaining case, an \emph{ordinary} step, select $i$ with
probability $p$, reserve for each earlier neighbor $l$ with probability $py_{il}$, and
otherwise skip $i$, these outcomes being mutually exclusive and drawn with fresh
randomness. Let $M$ be the set of selected entries; the output is $M\cap H^\circ$.

\paragraph{Hits.}
Fix a test $i$ and a later ordinary entry $j$ that is a neighbor of $i$. Group the outcomes
\emph{selection}, \emph{reservation expiring at $i$} (target $i$), and \emph{reservation
crossing $i$} (a target older than $i$) into a \emph{hit}; their relative masses are $1$,
$y=y_{ji}$, and $z=z_{ji}$. Reveal only whether a hit occurred, and reveal the precise
outcome otherwise. All three kinds of hits block the same vertices until the test of $i$,
and the scan uses no other information about them before that test. Hence, conditional on
this partially revealed past, the kinds of the hits are independent with these relative
masses. Hits occupy disjoint endpoints, so there are at most two. A parallel hit occupies
both endpoints and excludes every other hit and blocker. Any other blocker of $i$ is a
permanent selection made at a forced step.

\begin{lemma}\label{lem:mg-nn-hybrid}
For every $i$, the hypothesis $\Ex{(I_i-p)\Delta_i}\le0$ of Lemma~\ref{lem:mg-hybrid} holds
for $g=\bar f$. Hence, with $m_i=\Ex{\bar f(i\mid\mgR_p(H_{<i}))}$ and $z_i=\Prb[i\in M]$,
\begin{equation}\label{eq:mg-nn-hybrid}
 \Ex{\bar f(M)}\ge f(\varnothing)+\sum_{i\in H}z_im_i .
\end{equation}
\end{lemma}

\begin{proof}
Here $M_{>i}$ is determined when $i$ is tested. Let $q_i$ be the conditional selection
probability of $i$ given the fully revealed past. Condition on the partially revealed past.
The factor $\Delta_i$ is at least its value $\Delta^0_i$ with all hits omitted from $M_{>i}$,
since the kinds of hits can only add selections. With an extra blocker $q_i=0$; with no
hits and no blocker $q_i=p$. Otherwise $q_i=1$ exactly when all hits expire at $i$, and
$q_i=0$ otherwise; on that event $\Delta_i=\Delta^0_i$. Each hit expires with probability
$y/(1+y+z)\le p$ by~\eqref{eq:mg-limits}, so all expire with probability $\pi\le p$, and
$\Ex{(q_i-p)\Delta_i}\le\pi(1-p)\Delta^0_i-(1-\pi)p\Delta^0_i=(\pi-p)\Delta^0_i\le0$.
\end{proof}

\paragraph{Pricing exposure to another hit.}
For the target $i$ use the complementary bins fixed at its append, and write $h=h_i$.
\emph{Parallel sources} follow a separate rule: if the newest earlier neighbor of $j$ is
parallel to $j$, set $y$ to $\beta$ on it and to zero on all other neighbors; for every
other parallel pair set $y=0$. No reservation ever crosses a parallel neighbor (see the
choice of reservations below), so $z_{ji}=0$ on parallel pairs. These rules
satisfy~\eqref{eq:mg-limits}. The following definitions concern nonparallel pairs.

The \emph{rank} of $j$ at $i$ is its position in the forward list of the entries after $i$
at their common endpoint; parallel copies count in this list although they receive no
ranked option. The options at each endpoint have \emph{types} in the rank groups
\[
 I_1=\{1,4\},\qquad I_2=\{2\},\qquad I_3=\{3\}.
\]
Type 1 is allowed only if no entry strictly between $i$ and $j$ touches either endpoint of
$j$; then $j$ is an \emph{immediate} source. Type 4 is used for the first neighbor on the
opposite side after a nonempty initial run, as specified below. Every option, read from
the table at the bin of $i$ at the shared endpoint, has a \emph{rate} $\lambda>0$ and a
\emph{discount} $D\ge0$ with $\mu=h\lambda-D>0$. A source may also \emph{disable} an option,
setting both to zero; all other ranks are disabled. For an enabled option of type $a'$ we
require
\begin{equation}\label{eq:mg-mass}
 y_{ji}=\beta\lambda(1+z_{ji}),\qquad\lambda\le L^*_{a'},\qquad p(1+z_{ji})\le P^*_{a'},
\end{equation}
where $L^*=(1,.97,.87,1)$ and $P^*_{a'}=p\prod_{s>a'}(1+\beta L^*_s)$. Disabled options have
$y_{ji}=0$ even if $z_{ji}>0$.

Fix an option of type $a'$ with pair $(\lambda,D)$, and let $(l_s,d_s)$ be the tabulated
pairs of the types $s$ at the opposite endpoint. With $x_0=0$ we require
\begin{equation}\label{eq:mg-disc}
\begin{aligned}
 c&=\begin{cases}1/P^*_1&a'=1,\\1+\beta\lambda&a'\ne1,\end{cases}\\
 x_r&=x_{r-1}+\max_{s\in I_r}P^*_s\,
 \mgp{h(\lambda+l_s+\beta\lambda l_s)-1-cd_s-(1+\beta l_s)x_{r-1}}\quad(1\le r\le3),\\
 D&\ge x_3 .
\end{aligned}
\end{equation}
The coefficient $1/P^*_1$ is the gain from pooling, explained below.

Write $o_j$ for the probability that $j$ is ordinary, $B_i$ for the number of endpoints
of $i$ permanently occupied just before its test, and $\epsilon_i$ for the indicator of a
forced selection of $i$. Put
\[
 c_i=(1-h)/\beta=(D^*-x)/g_*(x)\ge d_i/g_i,\qquad
 \alpha_{ji}=(1+z_{ji})(h\lambda-D)-z_{ji},
\]
and $\alpha_{ji}=1+hy_{ji}/\beta$ for parallel pairs.

\begin{lemma}\label{lem:mg-net}
For every entry $i$,
\begin{equation}\label{eq:mg-net}
 \Ex{B_i+q_i/p-1-c_i\epsilon_i}\ge\sum_{j>i,\ j\cap i\ne\varnothing}o_jp\,\alpha_{ji}.
\end{equation}
\end{lemma}

\begin{proof}
Condition on the partially revealed past. A source $j$ hits with probability
$o_jp(1+y+z)$, so it suffices to collect $\alpha_{ji}/(1+y+z)$ per hit in conditional
expectation. Temporarily ignore the discounts, that is, use the undiscounted payment
$(1+z)h\lambda-z$. Without hits the left side is nonnegative. A parallel hit selects
($B_i=2$) or expires (forced selection), so its conditional left side times $1+y$ is
$1+y(1/p-1-c_i)=1+hy/\beta$, which pays exactly, since $1/p-1-c_i=h/\beta$. For one
nonparallel hit and no other blocker, a selection contributes $0$, an expiration
$1/p-1-c_i=h/\beta$, and a crossing $-1$; the conditional value $(yh/\beta-z)/(1+y+z)$
equals the undiscounted payment because $y=\beta\lambda(1+z)$. For one hit and a forced
blocker the conditional value is $1/(1+y+z)$, which suffices because
$h\lambda(1+z)-z\le1$.

With two hits (necessarily nonparallel, at different endpoints) and no other blocker, the
conditional left side multiplied by both normalizers $1+y_k+z_k$ is
\[
 1-(y_1+z_1)(y_2+z_2)+(1/p-c_i)y_1y_2 .
\]
Subtracting it from the two undiscounted payments on the same scale and dividing back gives
the \emph{excess}
\[
 \frac{h(\lambda+l+\beta\lambda l)-1}{(1+\beta\lambda)(1+\beta l)},
\]
by direct substitution of $y_k=\beta\lambda_k(1+z_k)$, where $\lambda$ belongs to the newer
source and $l$ to the older one. A discount $D$ saves $D/(1+\beta\lambda)$ in conditional
payment. It remains to show that the expected excess of pairs is at most the expected
total of the discounts.

\emph{Pooling.} Call a hit \emph{relevant} if it is nonparallel and its rate is positive.
If either rate vanishes the excess is nonpositive, so hits of rate zero can be ignored in
the excess calculation (their effect on the scan is kept), and single hits or hits with
an extra blocker need no payment. Thus only occurrences of hits matter, not their hidden
kinds. For a fixed target $i$, stop the backward scan at the first of the following events:
an ordinary step with an enabled type-1 option at $i$, just before its fresh choice; or a
relevant hit of any other type, just after it is recognized. If neither occurs there is
nothing to pay. Let $j$ be the source at the stopping point. If $j$ is not immediate, it
has hit; put $q=1$. If $j$ is immediate, it hits with probability
$q=p(1+z_{ji})(1+\beta\lambda)\le P^*_1(1+\beta\lambda)$. In the latter case, until the test
of $i$, all intervening decisions have the same law on a hit and on a miss of $j$: couple
their fresh coins identically; no intervening entry touches an endpoint of $j$, and no new
reservation by $j$ can expire in this interval, since its targets touch $j$. Every
intervening test therefore sees the same blocking and expiration information in both runs.
There is no further source on the side of $j$. Hence every relevant opposite hit has the
same occurrence probability, and its discount is entirely available, whether or not $j$
hits. For nonimmediate sources there is no further hit on the same side once $j$ has hit.

Let $r_s$ be the conditional probability of a relevant opposite hit of type $s$ after the
stopping point, and $E_s$ the excess with $l=l_s$. The expected pair excess less the
available discounts is at most
\[
 q\sum_sr_sE_s-\frac{qD}{1+\beta\lambda}-\sum_s\frac{r_sd_s}{1+\beta l_s}.
\]
In units of $q/(1+\beta\lambda)$ the source supplies $D$, and the remaining cost of an
opposite relevant hit of type $s$ is at most
$\mgp{h(\lambda+l_s+\beta\lambda l_s)-1-cd_s}/(1+\beta l_s)$, because the exact coefficient
of $d_s$ is $(1+\beta\lambda)/q\ge c$. Each discount is used once, since there is one
stopping experiment per target. If relevant opposite ranks at most $r$ remain, the expected
remaining cost is at most $x_r$: at rank $r$ an enabled ordinary step of type $s\in I_r$
hits with probability at most $P^*_s(1+\beta l_s)$ by~\eqref{eq:mg-mass}, a hit ends the
opposite side, and a miss leaves the bound $x_{r-1}$; maximizing over skipping and the
largest allowed probability of each type gives~\eqref{eq:mg-disc}. Absent, disabled, or
nonordinary sources can be skipped, and intervening decisions do not change this uniform
bound. Since $D\ge x_3$, the discounts cover the pair excess. The stopping argument
concerns only expectations after the partial revelation, so no future hit is revealed
before a source is tested.
\end{proof}

Let $V=\sum_{i\in H}z_iw_i$. The prices $P_j$ of the selected entries cover each $g_i$ once
per endpoint of $i$ permanently occupied at its test, and $w_i=P_i+g_i/p-d_i$. Summing
\eqref{eq:mg-net} with multipliers $g_i$, the subtractions $d_i$ of forced selections are
paid by $c_ig_i\epsilon_i$, and ordinary selections cost $o_jpd_j$ in expectation. Put
$T_{ji}=\sum g_l$ over the neighbors $l$ of $j$ with $i<l<j$, and $\mu_{ji}=h_i\lambda-D$ for
the chosen option at $i$ ($\mu_{ji}=1+h_iy_{ji}/\beta$ for parallel pairs). Interchanging
sums, $\sum_iz_{ji}g_i=\sum_iy_{ji}T_{ji}$, so
\begin{equation}\label{eq:mg-target}
 V\ge G+\sum_jo_jp\,(F_j-d_j),\qquad
 F_j=\sum_i\bigl[(1+z_{ji})\mu_{ji}g_i-y_{ji}T_{ji}\bigr].
\end{equation}

\paragraph{Choosing the reservations.}
Read the earlier neighbors of $j$ from newest to oldest. With no neighbors all masses
vanish. If the newest neighbor is parallel, use the parallel rule. Otherwise the newest
neighbor touches only one endpoint $v$ of $j$; the \emph{initial run} is the maximal
sequence of newest neighbors touching $v$ but not the other endpoint $u$, and the
\emph{opposite candidate} is the first neighbor touching $u$, if any (it may be parallel).
The candidates are the first (at most) three members of the run, with types $1,2,3$ and
ranks $1,2,3$ at their targets, and the opposite candidate, with type $4$ and rank $1$. The
first member of the run is immediate. A parallel opposite candidate receives no reservation
and is used only for the numerical comparison below. All other neighbors get mass zero.
Beginning with $F=0$, process the nonparallel candidates in this order, reading the option of
the candidate's type at the candidate's bin at the shared endpoint, and enable it exactly
when the increment in
\[
 F\gets F+\mgp{\mu g_i-\beta\lambda(T_{ji}-F)}
\]
is positive. Enabling multiplies all previously assigned masses by $1+\beta\lambda$ and gives
the candidate mass $\beta\lambda$; this multiplies every earlier $1+z_{ji}$ by $1+\beta\lambda$
and changes $F_j$ in~\eqref{eq:mg-target} exactly by the displayed increment. Parallel
neighbors are older than every reserving candidate, so they have $y=z=0$ and $\mu=1$ and
contribute their full gain to $F_j$; we omit this nonnegative contribution except for a
parallel opposite candidate $i$, which contributes $g_i\ge\mgp{\mu_4g_i-\beta\lambda_4(T_{ji}-F)}$
because $\mu_4\le1$ and $T_{ji}\ge F$. (By induction $F$ never exceeds the gain passed so
far, since $\mu\le1$.) The opposite share for that comparison is taken at $u$, so a parallel
copy belonging to both endpoint lists does not invalidate the run or the comparison. For an
option of type $a'$, at most one enabled option of each higher type and no others are
older, which proves~\eqref{eq:mg-mass}; and $p(1+\beta)^4<1$ proves~\eqref{eq:mg-limits}.

\begin{lemma}\label{lem:mg-extract}
Every source satisfies $F_j\ge d_j$. Consequently $V=\sum_{i\in H}z_iw_i\ge G$.
\end{lemma}

\begin{proof}
The consequence follows from~\eqref{eq:mg-target}. If $j$ has no neighbors, $P_j=0=d_j$.
If its newest neighbor $i$ is parallel, then $P_j=P_i+2g_i$, and $i$ alone contributes
$(1+h_i)g_i$ to $F_j$, while all other contributions are nonnegative. Since
$h_i\ge1-\beta(.115+.016)/.13>.77$ and $g_i\ge.13P_i$, we get
$(1+h_i)g_i\ge1.77g_i\ge.131(P_i+2g_i)\ge d_j$. The remaining case, a nonparallel newest
neighbor, is the finite verification described next.
\end{proof}

\paragraph{Tables.}
The table has $32$ rows of five numbers each: the four rates and the new coefficient on one
side, at the points $0,1,\dots,31$ of a scale for the share. For a bin, evaluate the rows
at the bin midpoint on this scale by piecewise linear interpolation, rounding arguments in
$(15,16)$ to the nearer endpoint, and pair them with the complementary bin. The new
coefficients of the pricing rule are these exact fifth-column values. For each pair of bins
the script \texttt{mg\_nm\_rows.py} checks the stated bounds on $D^*$, $g_*$, and $h_i$ and
finds discounts at $x=\pm\bar e$: a floating-point iteration proposes multiples of $10^{-8}$,
which are verified in exact rational arithmetic to satisfy~\eqref{eq:mg-disc}. For
intermediate $x$ interpolate the discounts linearly in $h_i$, which lies between its two
endpoint values. This is feasible because $x_3$ in~\eqref{eq:mg-disc} is a convex function of
$h$ and the opposite discounts: each step is a maximum of affine functions of these arguments
and of the previous value, with nonnegative coefficient of the previous value since
$p(1+\beta)^4<1$.

At one endpoint $v$ of a candidate target $i$ let
\[
 S=P_{iv}+g_i,\qquad r=g_i/S,\qquad r_0=g_*(x)/(t_v+g_*(x)),
\]
where $t_v,x$ refer to the append of $i$; then $1\ge r\ge r_0$ by~\eqref{eq:mg-nn-gain}, also
if $P_i=0$. For each bin the script emits, on the scale $A=10^8$ with lower bounds rounded
down and upper bounds rounded up: an upper bound on $D^*$; a lower bound $e$ on the new
coefficient; an upper bound $u$ on $r_0$ (at the lower bin boundary and $x=-\bar e$); and for
each type $l$ bounds $m_l\le\mu_lr_0$ and $W_l\ge\beta\lambda_l$. For $m_l$ it uses the upper
bin boundary and the minimum over $x=\pm\bar e$, which suffices because $\mu_lg_*(x)$ is affine
in $x$ and the denominator is positive and affine; positivity is checked at both ends.
Consequently, for $r'=\max(r,u)$,
\begin{equation}\label{eq:mg-boost}
 \mu_lr\ge m_lr'/u ,
\end{equation}
because $\mu_l\ge m_l/u$ and $\mu_lr\ge\mu_lr_0\ge m_l$.

\paragraph{Reduction to two credits.}
Let $Y$ and $X$ be the price sums before $j$ at $v$ (the side of the initial run) and at $u$;
$Y>0$ since the newest neighbor touches $v$, and $P_j=Y+X$. Write $t=Y/(Y+X)$, so the bin of $j$
at $v$ is the bin of $t$. Let $T$ be the total gain of the initial run divided by $Y$ and
$R$ the value of $F$ after the run's candidates divided by $Y$; thus $0\le R\le T\le1$. Let
$e,e'$ be the rounded coefficient bounds of the rows of the first run member and of the
opposite candidate (any row if $X=0$). They bound the current coefficients at $v$ and $u$
from below, since these candidates are the latest appends at their vertices; hence
$x_j\ge te+(1-t)e'$. The opposite candidate has $S=X$ and its $T_{ji}$ is the run's total
gain $TY$. From the update of $F$ and $\mu_4g_i\ge m_4X$, it suffices to show
\begin{equation}\label{eq:mg-goal}
 t(R+e)+(1-t)e'+\mgp{(1-t)m_4-\beta\lambda_4t(T-R)}\ge D^*
\end{equation}
with the row of the opposite candidate for type $4$ and the bin of $t$ for $D^*$. When $X=0$
the positive part is zero.

Let $H_c=.2275$ and $J_c=.0602$. We are in the \emph{long case} if the run has at least three
members, or if the row of the first member passes both tests $m_1+e\ge H_c$ and
$m_1+e-\beta(1-m_1)\ge J_c$ (with $\beta$ rounded up). In this case we certify
\begin{equation}\label{eq:mg-long}
 R+e\ge H_c,\qquad R+e-\beta(1-R)\ge J_c .
\end{equation}
For rows passing both tests this is immediate, because $R\ge\mu_1r\ge m_1$ with $r=g_{i_1}/Y$,
and later increments are nonnegative.

\paragraph{Three members.}
During the first three steps the unpassed gain on the initial side equals $S$ just before
each step. Normalize the \emph{deficit} (gain already passed minus credit already earned)
by $S$. If this ratio is at most $\theta$, the new credit divided by $S$ is at least
$\mgp{m_lr'/u-W_l\theta}$ by~\eqref{eq:mg-boost}. Given a lower bound $\chi$ on this normalized
credit and an upper bound $\upsilon<1$ on $r'$, the new remaining gain is at least
$(1-\upsilon)S$ and the next deficit ratio is at most $(\theta+\upsilon-\chi)/(1-\upsilon)$;
deficits are nonnegative because increments never exceed the passed gain. The program
\texttt{mg\_nm\_run.cpp} implements this lower-bound recursion with $N=4000$. Arrays
indexed by $t'=0,\dots,N-1$ bound from below the remaining credit relative to the remaining
gain for an incoming deficit ratio at most $t'/N$; index $N$ supplies zero for arbitrary
ratios. The third-step array takes the least $\mgp{m_3-W_3t'/N}$ over rows, rounded down.
For the second-step array, enumerate $r'\in(j/N,(j+1)/N]$ and set $\upsilon=(j+1)/N$; the
eligible rows are those with $u\le\upsilon$. Group them by $\ell=\lfloor Km_2/u\rfloor$ with
$K=10$; since $r'\ge u$, $m_2r'/u\ge m_2-(\ell/K)u+(\ell/K)j/N$. The program maintains the
minimum intercept after subtracting $W_2t'/N$ in each group while inserting rows in order
of $u$, rounding subtractions against the bound and added terms down, takes the minimum
over groups and then the positive part to get $\chi$, and adds the fraction $1-\upsilon$ of
the next array at the next ratio bound rounded up to the grid (rounding the product down;
it adds zero at $\upsilon=1$ or ratio at least one). It minimizes over intervals with
eligible rows; initializing minima at one only weakens the bounds. For each first row
separately it does the same with incoming ratio zero, the second-step array as tail, and
$\chi$ the rounded-down maximum of $m_1$ and $m_1j/(Nu)$. The result bounds $R$ from below
and is tested in both inequalities of~\eqref{eq:mg-long} through global minima. The
recursion remains valid when $r'>r$, because the larger value is only used to bound the
deficit and the remaining gain, and~\eqref{eq:mg-boost} justifies the credit.

\paragraph{Short case.}
Let $D_{\max}$ be the largest rounded-up $D^*$. For every row the program checks
$m_2/u\ge p$ and $W_2u/m_2\le.39$. At incoming ratio $\theta$, the normalized second
increment $I$ therefore satisfies $I-pr\ge-.39p\theta$: if $r\le.39\theta$ use $I\ge0$, and
otherwise $I\ge(m_2/u)(r-.39\theta)$. Thus $(1+\beta)I-\beta r\ge-.39\beta\theta$. Let now $r$
be the first fraction and $M=\mu_1r$; the deficit ratio after the first step is
$(r-M)/(1-r)$. Multiplying by the remaining fraction after the first step,
\[
 R+e-\beta(T-R)\ge M+e-1.39\beta(r-M)\ge m_1+e-.31(u-m_1)\ge D_{\max}.
\]
The first inequality also holds without a second step (the run has at most two members in
this case). The second uses $1.39\beta<.31$, \eqref{eq:mg-boost}, and the check
$m_1\ge.31(u-m_1)$, which ensures that the bound does not deteriorate for $r>u$. The final
inequality is the minimum over first rows failing at least one long test. Since
$m_4+e'\ge D_{\max}$ is also checked and $\lambda_4\le1$, dropping the positive part
in~\eqref{eq:mg-goal} proves it in this case.

\paragraph{Combining the sides.}
In the long case, by~\eqref{eq:mg-long} and $T\le1$, the left side of~\eqref{eq:mg-goal} is at
least
\[
 \max\bigl\{tH_c+(1-t)e',\ t[H_c-(H_c-J_c)\lambda_4]+(1-t)(m_4+e')\bigr\}.
\]
The last loop of the program uses the certified minima capped at $H_c$ and $J_c$, replaces
$\lambda_4$ by $W_4$ divided by the upward-rounded $\beta$ less one grid unit, and checks every
opposite row against every source bin, taking the lower end of the bin for the first affine
term (since $H_c>e'$) and the worse end for the second. Its output is a nonnegative gap,
which proves~\eqref{eq:mg-goal} and Lemma~\ref{lem:mg-extract}.

\subsubsection{Signed estimates and the two certificates}\label{sec:mg-nn-est}

Write $f_0=f(\varnothing)$ and, for a product vector $\pi$ on a list $S$,
$F_S(\pi)=\Ex{f(\mgR_\pi(S))}$. Negative marginals are controlled by the following
inequalities.

\begin{lemma}\label{lem:mg-neg}
Let $S$ be ordered and $r=\max_i\pi_i<1$. Then
\[
 \sum_i\pi_i\Ex{\mgm{f(i\mid\mgR_\pi(S_{<i}))}}\le\frac r{1-r}F_S(\pi),\qquad
 \sum_i\pi_i\Ex{\mgp{f(i\mid\mgR_\pi(S_{<i}))}}\le\frac{F_S(\pi)}{1-r}.
\]
\end{lemma}

\begin{proof}
For any set $A$, $\sum_{i\notin A}\mgm{f(i\mid A)}\le f(A)$: add all elements with negative
marginal; by submodularity the value drops by at least the sum, and it stays nonnegative.
In the first sum, restricting each term to the event $i\notin\mgR_\pi(S)$ costs a factor at
most $1/(1-r)$ (the event is independent of $\mgR_\pi(S_{<i})$), and enlarging the
conditioning set to $\mgR_\pi(S)$ only increases negative parts. The second inequality follows
from the first, because the signed sum telescopes to $F_S(\pi)-f_0\le F_S(\pi)$.
\end{proof}

Let $\delta=10^{-15}$. A history consists of edges appended at most once each; in the dynamic
algorithm an entry may be lost. At a \emph{refresh} of an unprocessed edge $e$, draw $s$
independent $p$-samples of the current nonlost history, observe $X=f(e\mid\cdot)$ on each,
and compute the trimmed estimates $T(\mgp X)$ and $T(\mgm X)$ of the positive and negative
parts from the same trials. The refresh is \emph{accurate} if both empirical tails are
within $\delta^2$ of the true ones uniformly; $s=O(\log n)$ trials make its failure
probability smaller than any fixed inverse polynomial, by Lemma~\ref{lem:mg-trim} applied to
each part. The \emph{cap} of $e$ starts at $f(\{e\})$ and each refresh replaces it by
$\min\{\text{cap},T(\mgp X)-T(\mgm X)\}$; the weight used at a test is the current cap.
Appending requires a refresh at the appending prefix; dismissal may use any stored cap.

Let $H$ be the full history (lost entries included), $H^\circ$ its nonlost part, and
$F_H=F_H(p)$, $F_{H^\circ}=F_{H^\circ}(p)$. Suppose that every refresh used was accurate and
was computed on a subset of the history preceding its use.

\begin{lemma}\label{lem:mg-FH}
$F_H\le f_0+\sum_{i\in H}pw_i+12\delta F_H\le f_0+3G+12\delta F_H$.
\end{lemma}

\begin{proof}
Telescoping, $F_H=f_0+p\sum_i\Ex{X_i}$ with $X_i$ the marginal of $i$ on $\mgR_p(H_{<i})$. If
the cap $w_i$ is the singleton value, $X_i\le f(i\mid\varnothing)\le w_i$. Otherwise take the
refresh attaining it, with observed marginal $X$ on a sample of a subset of $H_{<i}$; under
the coupling by restriction $X_i\le X$, so $\mgm{X_i}\ge\mgm X$ and, by
Lemma~\ref{lem:mg-trim}(i), $\Ex{\mgm{X_i}}\ge T(\mgm X)$. By Lemma~\ref{lem:mg-trim}(ii),(iii),
since $\mgp{X_i}$ is nonincreasing in the sample,
$\Ex{\mgp{X_i}}\le T(\mgp X)+2\delta\,\Ex{\mgp{f(i\mid\mgR_{p^-}(H_{<i}))}}$ with
$p^-=1-\sqrt{1-p}$. Hence $\Ex{X_i}\le w_i+2\delta(\cdots)$. Since $p\le2p^-$,
Lemma~\ref{lem:mg-neg} bounds the sum of the error terms times $p$ by
$4\delta F_H(p^-)/(1-p^-)$, and Lemma~\ref{lem:mg-augment} ($\mgR_p$ is the union of two
independent $\mgR_{p^-}$) gives $F_H(p^-)\le F_H/(1-p^-)$; as $p^-<.1$ the total is at most
$12\delta F_H$. Finally $pw_i\le3g_i$.
\end{proof}

\begin{lemma}\label{lem:mg-cmp}
Suppose every member of a matching $O$ was appended or dismissed, and a dismissed member
$e$ has a stored cap at most $\phi_e+\tau$, where $\phi_e$ is its dismissal price sum when
it was dismissed. Then
\[
 s\,f(O)\le f_0+R_0G+12\delta F_H+n\tau/2+2\delta^2\OPT .
\]
\end{lemma}

\begin{proof}
Add $O$ to $\mgR_p(H)$ in a fixed order and let $v_e$ be the positive parts of the successive
marginals of $O$ from the empty set; $\sum_ev_e\le\OPT$, because keeping only the positive
steps gives a submatching of value at least $f_0+\sum_ev_e$. Conditional on $e$ being absent
from the sample, its increment is at most $v_e$ and at most its marginal on the sample of
the prefix of any of its refreshes. Applying~\eqref{eq:mg-tail} with cap $v_e$ to the
positive part and Lemma~\ref{lem:mg-trim}(i) to the negative part, its expected increment
given absence is at most $w_e+2\delta^2v_e$ (also for the singleton cap). An appended member
is absent with probability $1-p$, and a dismissed one always. An appended member $e$ is
charged its dismissal price sum $\phi_e+\Delta\phi_e$ just after its append plus
$\mgp{(1-p)w_e-\phi_e-\Delta\phi_e}$; a dismissed one is charged $\phi_e+\tau$. Dismissal
prices never decrease and $O$ is a matching, so the price parts total at most the final
sum of all dismissal prices, which is $\sum_{i\in H}\Delta\phi_i$. Adding the positive parts
of all entries, Lemma~\ref{lem:mg-paid} bounds the total by $\sum_i(R_0g_i-pw_i)+n\tau/2$.
By Lemma~\ref{lem:mg-augment}, $sf(O)\le\Ex{f(O\cup\mgR_p(H))}$, and
Lemma~\ref{lem:mg-FH} bounds $F_H$.
\end{proof}

For the other direction, let $e\in H^\circ$. Its nonlost predecessors were present when it
was appended, so its marginal $Y$ on $\mgR_p(H^\circ_{<e})$ dominates, under the coupling by
restriction, the marginal $X$ observed at its appending refresh. Thus
$\Ex{\mgp Y}\ge T(\mgp X)$, and by Lemma~\ref{lem:mg-trim}(ii),(iii) with $p^+=\sqrt p$ (the
negative part is nondecreasing in the sample)
$\Ex{\mgm Y}\le T(\mgm X)+\epsilon_e$ with
$\epsilon_e=2\delta\Ex{\mgm{f(e\mid\mgR_{p^+}(H^\circ_{<e}))}}$. Since the cap never exceeds
the estimate of that refresh, the mean of $Y$ is at least $w_e-\epsilon_e$. By
Lemma~\ref{lem:mg-neg} at rate $p^+<1/2$, concavity of $\theta\mapsto F_{H^\circ}(\theta)$ (so
$F_{H^\circ}(p^+)\le F_{H^\circ}(p)/\sqrt p$), and Lemma~\ref{lem:mg-augment}
($F_{H^\circ}\le F_H/s$),
\[
 \sum_{e\in H^\circ}p\,\epsilon_e\le\frac{2\delta\sqrt p}{(1-p^+)\,s}F_H\le2\delta F_H .
\]
Combining this with Lemma~\ref{lem:mg-nn-hybrid}, Lemma~\ref{lem:mg-extract}, $m_i=0$ for lost
entries, $w_i\le18g_i$, and $z_i\le1$, a fresh scan of an accurate history returns
$M\cap H^\circ$ with
\begin{equation}\label{eq:mg-nn-answer}
 \Ex{f(M\cap H^\circ)}\ge f_0+G-18D_0-12\delta F_H .
\end{equation}
The scan makes no queries, and no query on a lost entry is ever needed.

\subsubsection{The two algorithms}

\paragraph{Fully dynamic.}
Use the framework of Section~\ref{sec:mg-calendar} with $\delta=10^{-15}$, units equal to single
identities, and $\bar W=W$. A refresh of a pending identity updates its cap as above and
returns the score $g_e=p(w_e-P_e+d_e)$ if $e$ qualifies at the current prices (with the
cutoff $\tau$ of the window), and zero otherwise; an append performs the price update of
Section~\ref{sec:mg-nn-price}. The score is at most $pw_e\le W$. The dismissal test ``the cap
is at most $\phi_e$ or below $\tau$'' holds after a zero score and persists, since caps only
decrease and dismissal prices only increase; a dismissed identity therefore satisfies the
hypothesis of Lemma~\ref{lem:mg-cmp}. After every window tick, run a fresh scan on the path
serving it and query the value of the result.

Fix a time with $\OPT>0$ (otherwise the empty set is optimal), the window of
Lemma~\ref{lem:mg-window}, and its last tick. On the path there are fewer than $7N$
refreshes; make the probability that one of them is inaccurate at most $\delta\tau/(10NW)$.
Always $G\le NW$. On accuracy, Lemma~\ref{lem:mg-FH} gives $F_H\le2f_0+4G$, and
Lemmas~\ref{lem:mg-window} and~\ref{lem:mg-cmp} apply to an optimal matching $O$ of the window
with $f(O)\ge(1-\delta)\OPT$ and $n\tau\le\delta\OPT$. Lower-bounding the answer $Z_w$ by zero on
failure, charging $s\OPT$ to the comparison on failure, and using
Lemma~\ref{lem:mg-calendar}(ii) and $f_0\le\OPT$, we get
\[
 \Ex{Z_w}\ge f_0+\Ex{G}-100\delta(\OPT+\Ex{G}),\qquad
 s\OPT\le f_0+R_0\Ex{G}+100\delta(\OPT+\Ex{G}).
\]
The first inequality and $Z_w\le\OPT$ give $\Ex{G}\le2\OPT$. Substituting into the second
and using $R_0\ge1$, $s\OPT\le R_0\Ex{Z_w}+2000\delta\OPT$. Coin rounding on the designated
path costs at most $\delta\OPT$, and the reported answer dominates $Z_w$. By
\eqref{eq:mg-nn-numbers} the expected value is at least $0.148176\,\OPT$. The query count
is $O(\log^2n)$ per update in the worst case by Lemma~\ref{lem:mg-calendar}(iv), all queries
are on current identities, and storage and work are polynomial.

\paragraph{One pass.}
Use Lemma~\ref{lem:mg-scale} with $F=K=N/\delta$, where $N$ is a power of two bounding the
number of possible identities, but let the running maximum $B$ include $f_0$, counted before
the first arrival; the anchor is represented by the empty set or by its singleton. Since the
empty set is a matching, $f_0\le\OPT$ and the conclusions of the lemma remain valid with
$f_0$ included. If the final maximum is zero, return the empty set. In the chosen instance
with anchor $u$, put $W=K^3u$ and the cutoff $\tau=u/K$, and dismiss arrivals with
singleton below $\tau$. Removing these and all earlier arrivals from an optimal matching
costs at most $nB/K\le\delta\OPT$, so some matching $O$ of processed or dismissed edges has
$f(O)\ge(1-\delta)\OPT$. Every other arrival gets one refresh (with its singleton as initial
cap) on the whole history, and is then appended or dismissed at once; nothing is lost, so
$D_0=0$.

Let $\omega=\tau/(100N)$. Round every queried value down to a multiple of $\omega$; every
queried value is at most $NW$ by subadditivity, so binary search uses $O(\log n)$ fresh
comparisons of two answers scaled by nonnegative integers of $O(\log n)$ bits. Each
observed marginal changes by less than $\omega$; each trimmed estimate is monotone in the
observations and changes by at most $\omega$ under such a perturbation. Subtracting
$2\omega$ from the resulting capped signed estimate gives $\widehat w$ with
$\text{ideal}-4\omega\le\widehat w\le\text{ideal}$, where ``ideal'' is the capped signed
estimate of the exact observations. Dismiss unless $\widehat w\ge\tau+10\omega$ and
$\widehat w>\phi_i+10\omega$. Otherwise round $p(\widehat w-P_i+d_i)$ down to a multiple $g_i$
of $\omega$ and regard $w_i=P_i-d_i+g_i/p$ as the weight; since $1/p<6$, it passes both
qualification tests and lies in $[\text{ideal}-10\omega,\text{ideal}]$. For a dismissed
edge, the ideal estimate is at most $\phi_i+\tau+14\omega$. Consequently
Lemmas~\ref{lem:mg-FH} and~\ref{lem:mg-cmp} hold with an added $30N\omega\le\delta\OPT$ on
their right sides, and~\eqref{eq:mg-nn-answer} holds because stored weights only decrease.
All prices are sums of grid units; the bin and coefficient tables are fixed rationals; shares
are ratios of polynomial integers; and the empirical functional uses sorted grid values with
a common denominator. The scan performs $O(1)$ rational operations per option. Hence every
stored number and every temporary value fits in $O(1)$ words.

Take the probability of any inaccurate refresh at most $\delta\tau/(10NW)$, which requires
$O(\log n)$ trials because $W/\tau=K^4$ is polynomial. Exactly as in the dynamic case, with
the final scan value $Z$,
$\Ex{Z}\ge f_0+\Ex G-200\delta(\OPT+\Ex G)$ and $s\OPT\le f_0+R_0\Ex G+200\delta(\OPT+\Ex G)$,
hence $\Ex{Z}\ge(s/R_0-1000\delta)\OPT$, and coin rounding with discrepancy probability
$\delta$ gives the expectation claim.

\emph{Space and queries.} Positive prices start at least at $\tau/18$ (as $w_i\ge\tau$ and
$w_i\le18g_i$), grow by a factor at least $1.13$ at every later incident append, and stay
below $W$ because $P_i+g_i\le W/1.66+pW$. So every vertex has $O(\log n)$ incident entries,
parallel copies included, and the history has $O(n\log n)$ entries. The two instances, one
explicit sample at a time, the trial values, the scan, and its output use $O(n\log n)$
words. Each arrival costs $O(\log n)$ trials per instance with $O(\log n)$ queries for the
binary searches, so $O((m+1)\log^2n)$ queries in total; all work is polynomial.

\emph{High probability.} Fix $c>0$ and increase the number of trials so that the history is
inaccurate with probability at most $(n+2)^{-c}/4$. On an accurate history, the two bounds
above hold with $G$ fixed and expectation over one scan alone, since inaccuracy was the only
discarded event; they give $G\le2\OPT$ and a conditional expected ratio of at least
$s/R_0-1000\delta>0.148176+5\cdot10^{-8}$ for $\OPT>0$. A matching never exceeds $\OPT$, so a
scan reaches ratio $0.148176$ with probability at least $5\cdot10^{-8}$. Run $O_c(\log n)$
independent scans one after another, keeping the best by fresh comparisons, for conditional
failure at most $(n+2)^{-c}/4$, and make the total coin discrepancy probability at most
$\min\{\delta,(n+2)^{-c}/4\}$. The first scan alone preserves the expectation bound. For
$\OPT=0$ success is automatic. This proves part~\ref{it:mg-c} of Theorem~\ref{thm:mg-main}.

\subsection{Verification programs}\label{sec:mg-check}

The ancillary directory contains the data and exact verifiers for the finite claims of this
section. They check fixed constants once; they do not depend on the graph, the objective, or
the update sequence. Floating-point searches only proposed the data and play no role in the
checks, which use integer and rational arithmetic.
\begin{center}
\small
\begin{tabular}{@{}lll@{}}
\toprule
file & size & role\\\midrule
\texttt{mg\_stream\_table.txt} & 153\,KB & table $V$ of version S (121 rows)\\
\texttt{mg\_stream\_verify.py} & 7\,KB & Lemma~\ref{lem:mg-score} for version S, $b=1,2$\\
\texttt{mg\_dyn\_table.txt} & 637\,KB & table $V$ of version D (481 rows)\\
\texttt{mg\_dyn\_rows.py}, \texttt{mg\_dyn\_check.cpp} & 5\,KB, 5\,KB & Lemma~\ref{lem:mg-score} for version D, $b=1$\\
\texttt{mg\_dyn\_parallel.py} & 6\,KB & Lemma~\ref{lem:mg-score} for version D, $b=2$\\
\texttt{mg\_nm\_rows.py}, \texttt{mg\_nm\_run.cpp} & 4\,KB, 3\,KB & pricing table and Lemma~\ref{lem:mg-extract}\\
\bottomrule
\end{tabular}
\end{center}
With assertions enabled, the commands
\begin{verbatim}
python3 -I mg_stream_verify.py mg_stream_table.txt
c++ -std=c++17 -O2 mg_dyn_check.cpp -o mg_dyn_check
python3 -I mg_dyn_rows.py mg_dyn_table.txt | ./mg_dyn_check
python3 -I mg_dyn_parallel.py mg_dyn_table.txt
c++ -std=c++17 -O3 mg_nm_run.cpp -o mg_nm_run
python3 -I mg_nm_rows.py | ./mg_nm_run
\end{verbatim}
print, respectively, \texttt{1 240 266} and \texttt{2 99 99}; \texttt{One touch verified};
\texttt{2 393 393}; and \texttt{22780337 6025969 10992683 10742992} followed by
\texttt{100000000}. Each run takes a few minutes or less.

\paragraph{The tables $V$.}
Each row of a table file gives a knot $x\in[0,1/2]$ as a numerator over $K=10^7$, followed by
the numerators over $D=10^{14}$ of $V(x,j/100)$ for $j=12,\dots,99$ (version S) or
$j=8,\dots,99$ (version D). The knots and rows are reflected about $1/2$ without repeating
the middle, giving $240$ (resp.\ $960$) cells; $V$ is interpolated linearly in $x$ between
knots, and in $r$ as stated in Section~\ref{sec:mg-potential}. The verifiers check that the
first data column is at least $D\zeta(d+\eta)$, proving~\eqref{eq:mg-open}, and (version D)
that $V(x,.20)\ge.20(.178+\eta)$ at every knot. Credits $D_z(I)$ are computed as the minimum
over the knots inside $I'$ and its two endpoints, which suffices by linear interpolation.

\paragraph{Reduction to finitely many tests.}
Fix a test $(F,c)$ and a grid state. The score~\eqref{eq:mg-score} is affine in $t$ while the
new fraction $y=(x-t)/(1-bt)$ stays in one cell, and $y$ decreases to zero as $t$ increases
(as $bx\le1$). So its minimum over $t\in[t_0,x]$ is attained at $t_0$ or where $y$ equals a
knot $z\le y_0=(x-t_0)/(1-bt_0)$ with $bz<1$; at such a crossing the score is
\[
 cx+(1-bx)\frac{F(z)-cz}{1-bz},
\]
so prefix minima of the fraction over knots suffice. (If $bx=1$, $y$ is constant until the
end and the formula for the knot zero gives the terminal value.) For $t_0=\rho x$ with $b=1$,
the crossing of knot $z$ happens at $x=z/(1-\rho+\rho z)$; for $b=2$ at $x=t_0+(1-2t_0)z$.
Between consecutive points of the union of these partitions and the knots, the minimum score
is concave in $x$: the $t_0$ term is affine there, the crossing terms are affine, and at a
boundary a newly available crossing coincides with the $t_0$ term. The minimum over a fixed
set of tests preserves concavity.

The programs avoid subdividing at every crossing. On an interval between consecutive cuts
(initially the knots in the allowed domain and its endpoints), they join the lower scores at
the two endpoints by a chord. At each interior crossing they subtract from both endpoint
values the positive part of the excess of the chord over the $t_0$ term there (rounding the
deduction up); for one touch in version D the largest such deduction is used, extended to
both neighboring cells. The resulting line is a lower bound for the score on the whole
interval: it is below the $t_0$ term at both ends and at each crossing, hence everywhere by
piecewise affinity; and each crossing term is affine from its first availability to the
right end and dominates the line at both of those points. The target $V(x,r)$ is affine on
the interval.

At the two ends of an interval the programs choose, for each split outcome, an action
maximizing the sum of the two endpoint bounds (the lone choice per interval is common to
both ends), and propose a split by the upper concave hull of these sums over the grid index
of the parameter. With these choices fixed, the minimum of the lower lines of the required
tests is concave, so it suffices to test at both ends of the interval, for every grid index
$j$ covered by a hull segment with ends $u<v$,
\[
 (v-j)\,w_u+(j-u)\,w_v\ \ge\ (v-u)\,\mathrm{target}_j ,
\]
or a direct action at $j$ passing both endpoint inequalities. If a test fails, the interval
is split at a median interior crossing (or bisected) and the procedure repeats; the
correctness check does not depend on the optimality of the proposals. In version D with one
touch, when the best single opening parameter has negative excess at an end, the program
tests pairs of options with endpoint excesses $(A_1,B_1)$ and $(A_2,B_2)$, $A_1>B_1$,
$A_2<B_2$; the lottery with probability $(B_2-A_2)/(A_1-B_1+B_2-A_2)$ on the first has excess
$(A_1B_2-B_1A_2)/(A_1-B_1+B_2-A_2)$ at both ends, and if this is nonnegative the target itself
serves as the lower line. The numbers of intervals initially and after subdivision are $240$
and $266$ (version S, $b=1$), $99$ and $99$ (version S, $b=2$), $960$ without subdivision
(version D, $b=1$), and $393$ and $393$ (version D, $b=2$).

\paragraph{Arithmetic.}
The verifiers compute lower integer bounds on $SD$ times $F$ at knots and on $SD$ times $c$
($S=10^{13}$, or $S=100$ for one touch in version D), flooring every summand; for one touch in
version D the nonnegative interpolation weights, including survival and transition
probabilities, are floored in units of $1/(SD)$, and $\rho=t_0/x$ is rounded down to a
multiple of $10^{-9}$, which enlarges the tested range. Continuations below the lowest grid
parameter may round down interpolated numerators. All roundings weaken the tests. For the
one-touch kernel \texttt{mg\_dyn\_check.cpp} the code asserts that scaled values lie in
$[-10^{16},10^{16}]$, that rate denominators are at most $4\cdot10^9$ and knot spans at most
$40000$, so all products fit in signed 128-bit integers; its input stream indexes passive as
$0$, mixed transitions as $2,\dots,98$, equal-class transitions as $99,\dots,195$, and groups of
six lone choices as $196,\dots,747$, omitting unavailable options (an unavailable active slot
duplicates passive).

\paragraph{The nonnegative tables.}
\texttt{mg\_nm\_rows.py} contains the $32\times5$ table, checks~\eqref{eq:mg-nn-numbers}, the
bounds on $D^*$, $g_*$, and $h_i$, the rate caps $\lambda\le L^*$, and the discount
inequalities~\eqref{eq:mg-disc} at $x=\pm\bar e$ in exact arithmetic, and emits for each bin the
integers of Section~\ref{sec:mg-nn-scan} on scale $A=10^8$. \texttt{mg\_nm\_run.cpp} implements
the recursion of the long case, the short-case checks, and the final loop over pairs of rows
and source bins in 64-bit integers (one product uses 128 bits). Its first output line gives
the two long-case minima before capping ($.22780337\ge H_c$, $.06025969\ge J_c$), the
short-case minimum $.10992683$, and the largest $D^*$, $.10742992$; the second line is the
smallest gap, capped at $A$ (it is $A$, so all gaps are nonnegative). In the integer program
scaled probabilities are at most $A$, intercepts at most $3A$ in magnitude, and tail entries at
most $A$; products of two scaled quantities are below $4A^2$, grid-index products in the step
function below $4N^2A$, and bin comparisons below $10\cdot12400\,A$, all within signed 64 bits.

\section{The nonmonotone \texorpdfstring{$b$}{b}-matching algorithm}\label{sec:old-stream}

This section proves the one-pass nonmonotone part of Theorem~\ref{thm:extensions}. The
algorithm is a different algorithm from the one of Theorem~\ref{thm:stream-nonmono}: it extends
to vertex capacities, and its space is bounded in terms of the maximum $b$-matching cardinality.

Let $G=(V,E)$ be a simple graph, let $n=\max\{2,|V|\}$, and let each vertex $v$ have a
capacity $b_v\in\mathbb Z_{\ge0}$. A \emph{$b$-matching} is a set of edges with at most $b_v$
edges at every vertex $v$; taking $b\equiv1$ gives matchings. Let $\nu_b$ be the maximum
cardinality of a $b$-matching. For a nonnegative submodular $f:2^E\to\mathbb R_{\ge0}$, write
$\OPT=\max\{f(M):M\text{ is a }b\text{-matching}\}$. The edges arrive once each in an order fixed
by the adversary before the algorithm draws any random bits, and the capacities of the two
endpoints are available when an edge is processed. The algorithm accesses $f$ by value queries
on sets of arrived edges, in the value-oracle arithmetic model of
Section~\ref{sec:os-select}, and it knows $n$.

\begin{theorem}[Nonmonotone $b$-matching]\label{thm:os-nonmono-b}
For every simple graph with vertex capacities, a randomized one-pass algorithm uses
$O((\nu_b+1)\log^2n)$ words of $O(\log n)$ bits and returns a $b$-matching $M$ with
\[
 \Ex{f(M)}\ge\frac{\OPT}{\NMFactor}
\]
for every nonnegative submodular $f$. For every fixed $c>0$, the same space bound, with
constants depending on $c$, supports
$\Prb[f(M)\ge\OPT/\NMFactor]\ge1-n^{-c}$. The algorithm runs in polynomial time and makes
polynomially many value queries. It requires no advance knowledge of $\nu_b$ or of the range of
$f$. Taking $b\equiv1$ gives the same guarantees for nonnegative submodular matching, with
$\nu$ in place of $\nu_b$.
\end{theorem}

If capacities are announced only on the first appearance of each vertex,
an additional $O(n)$ words suffice to store them.
The factor improves on $4+2\sqrt3$ for nonmonotone matching and $b$-matching~\cite{LW,HS}.

\paragraph{Overview.}
The algorithm reads the stream once and keeps, for each of $O(\log n)$ guesses of the objective
scale, an ordered set $S$ of accepted edges, their weights recorded at arrival, and vertex
potentials (Section~\ref{sec:os-select}). The potentials bound the value of the optimum edges
that were discarded (Lemma~\ref{lem:os-charge}) and the number of stored edges. After the pass,
everything uses only the stored edges. The optimum is compared with two quantities on the stored
graph: the recorded weights, collected by a linear program whose value is bounded below by a
dual argument with two piecewise-linear profiles (Lemma~\ref{lem:os-certificate}), and the
residual function $g$, collected by a fractional point found by projected gradient ascent with
a linear comparison~\eqref{eq:nm-linear-comparison}. Two independent Shearer matchings round
the residual part, keeping only copies that precede their conflicts in a random priority order.
A Gibbs matching on the vertices left free rounds the linear part; a variance bound on unmatched
indicators makes this possible on every simple graph with small coordinates
(Lemma~\ref{lem:ext-sparse}). Section~\ref{sec:nm-direct-b} replaces vertices by slots to handle
capacities, and Section~\ref{sec:nm-asymmetric-certificate} fixes the constants and describes the
exact verification of the factor. The tools used after the pass---a linear packing solver in
linear working space, the Shearer distribution and its sampler, and the Gibbs distribution and
its sampler---are collected in Section~\ref{sec:os-tools}.

\subsection{The streaming selection rule and vertex potentials}
\label{sec:os-select}

Only the selection step reads the stream. Once it ends, all queries and all rounding steps use
the retained edges. This subsection specifies the selection step for ordinary matching;
Section~\ref{sec:nm-direct-b} runs it on the slots of the capacitated vertices.

\paragraph{Notation.}
Recall that $f(e\mid A)=f(A\cup\{e\})-f(A)$, which is zero if $e\in A$. We do not normalize
the objective: write $f_0=f(\varnothing)\ge0$. For an edge vector $z\in[0,1]^E$, let $R_z$
include each edge $e$ independently with probability $z_e$. Its expected value
$F_f(z)=\Ex{f(R_z)}$ is the multilinear extension~\cite{CCPV2011,CVZ}. The
notation $R_p(S)$ sets the probability to $p$ on $S$ and zero elsewhere. For a vertex $v$,
$\delta(v)$ is the set of incident edges, and $z(\delta(v))=\sum_{e\ni v}z_e$ is its fractional
degree~\cite{GKPS2006}. For a set $O$ of edges, $V(O)$ is the set of vertices incident to $O$.

\paragraph{Parameters.}
The streaming selection rule uses a constant $p>0$, ratio boundaries
$1/2=c_0<\cdots<c_k=1$, and positive rational rates
$A_j\ge B_j$ satisfying the direction condition
\begin{equation}
 A_1=B_1,\qquad
 A_j<c_{j-1}(A_j+B_j)\quad(2\le j\le k).
 \tag{SP0}\label{eq:source-drift}
\end{equation}
This condition makes the ratio of the larger endpoint potential to their sum move toward
$1/2$ during each ideal update (Section~\ref{sec:joint-source-path}). Write $C_j=A_j+B_j$,
$C_{\max}=\max_jC_j$, $A_{\max}=\max_j A_j$, $A_{\min}=\min_j A_j$,
$B_{\min}=\min_j B_j$, and $\kappa=\min\{A_{\min},2B_{\min}\}>0$; we assume $\kappa p\le1$.
All these quantities are constants independent of the input size, and so are the accuracy
parameters $\varepsilon_0\in(0,1/4)$, with $2/\varepsilon_0$ an integer, and the failure
allowance $\omega$ chosen in Section~\ref{sec:nm-two-layers}. The rates actually used are
fixed in Section~\ref{sec:nm-asymmetric-certificate}.

\paragraph{The rule.}
For each guess $\tau$ of the objective scale, the algorithm stores an ordered set $S$ and
nonnegative vertex potentials $\phi_v$, as in~\cite{LW}. Only vertices incident to $S$ need
stored potentials; all other potentials are zero. For an arriving edge $e=uv$, define its weight
to be the expected marginal value
\[
 w_e=\Ex{f(e\mid R_p(S_{<e}))},
\]
where $S_{<e}$ is the set of edges stored before the arrival of $e$. For a nonmonotone objective
this weight can be negative. The algorithm computes a conservative estimate $\widehat w_e\ge0$
and accepts $e$ only if this estimate exceeds the sum of its endpoint vertex potentials and a
small threshold. Upon acceptance it stores $e$ and $\widehat w_e$ permanently in this instance.
It then raises the endpoint vertex potentials during an interval of length $p\widehat w_e$.
When the higher potential is a fraction $c$ of the potential sum, the two rates are
$(A_j,B_j)$ for the interval containing $c$. The interval index only decreases during this
ideal update: at a boundary the algorithm continues in the interval for $c$ on its left. The
first interval uses equal rates for the remaining duration of the update.
Section~\ref{sec:joint-source-path} proves that this rule is well defined, including at zero
vertex potentials. The complete increments are then rounded upward once.
Algorithms~\ref{alg:upper-stream} and~\ref{alg:upper-source} give the details.

At the end of the stream, define
\begin{equation}\label{eq:os-residual}
 h(T)=\Ex{f(T\cup R_p(S))},\qquad
 h_0=h(\varnothing),\qquad
 g(T)=h(T)-h_0,\qquad
 G=p\sum_{e\in S}\widehat w_e .
\end{equation}
Thus $h$ is nonnegative and submodular, while $g$ may be signed. All queries to $h$ and $g$ use
stored edges. The estimates $\widehat w_e$ are recorded at arrival and never recomputed using a
later stored set.

\paragraph{Oracle and arithmetic conventions.}
During the stream, queries use the current arrival and stored edges;
afterward they use only stored edges. We count arithmetic operations
and value queries separately. The state stores a bounded number of
original objective scales and integer indices of $O(\log n)$ bits
relative to those scales. Thus the word bound is in the value-oracle
arithmetic model; the representation of an arbitrary original real
scale is additional if it is charged. All persistent state and query workspace count
toward memory.

\subsubsection{Geometric guesses and the stored edges}
\label{sec:os-guesses}

If $n<2$, return the empty matching. Let
\[
 B=\max\Bigl\{f_0,\ \max_{e\in E}f(\{e\})\Bigr\}
\]
be the objective scale. If $B=0$, nonnegativity and submodularity imply that the objective is
identically zero, and the empty matching is optimal. Retain the empty set and a largest input
singleton as candidate solutions. Let $V_i$ be the running scale after arrival $i$: it is
initialized at $f_0$ before the first arrival and replaced by $\max\{V_{i-1},f(\{e_i\})\}$ at
arrival $i$. Put $W=n/\varepsilon_0$ and
\[
 L=2+\lceil\log_2(n/\varepsilon_0)\rceil .
\]
The total allowed probability of estimation failure is $\omega$; assign failure probability
$\omega/(2n^2L)$ to each estimate made during the stream. There are at most $n^2L$ such
estimates, including those made in discarded instances. Before the stream, choose the least
integers $K_{\rm src},b_{\rm hist}$ satisfying
\[
 2^{K_{\rm src}}\ge\frac{4n^2L}{\omega},\qquad
 2^{b_{\rm hist}}\ge\frac{64n^4(n^2+2)}{\varepsilon_0},
\]
and set
\begin{equation}
 N_{\rm src}=\left\lceil\frac{2n^4(n^2+2)^2K_{\rm src}}{\varepsilon_0^2}\right\rceil,
 \qquad
 p_{\rm bit}=2^{-b_{\rm hist}}\lfloor2^{b_{\rm hist}}p\rfloor.
 \tag{SF0}\label{eq:os-sample-count}
\end{equation}

\begin{algorithm}[!htbp]
\caption{One-pass selection of the stored edges}
\label{alg:upper-stream}
\centering
\begin{minipage}{0.97\linewidth}
\textit{Input:} a stream of distinct edges of a simple graph, vertex bound
$n$, value oracle $f$, and fixed admissible parameters.\par
\textit{State:} the empty set and the best singleton as candidates, a reference value denoted by
$\mathrm{anchor}$, and at most $L$ streaming instances.
\begin{pseudolines}
\codephase{Initialization}
\codeline{0}{$W\gets n/\varepsilon_0$, $L\gets 2+\lceil\log_2 W\rceil$, $V\gets f(\varnothing)$.}
\codeline{0}{\textbf{if} $V>0$ \textbf{then} set $\mathrm{anchor}\gets V$ and open the guesses $\tau=2^j\,\mathrm{anchor}$ in $[V,WV]$ with empty storage and zero potentials.}
\codephase{Edge stream}
\codeline{0}{\textbf{for each} arriving edge $e=uv$ \textbf{do}}
\codeline{1}{Query $f(\{e\})$ and update the best singleton and the running scale $V$.}
\codeline{1}{\textbf{if} $V=0$ \textbf{then continue}.}
\codeline{1}{\textbf{if} no anchor exists or $V>W$ times the preceding running scale \textbf{then}}
\codeline{2}{Discard all instances and set $\mathrm{anchor}\gets V$.}
\codeline{1}{Keep exactly the guesses $\tau=2^j\,\mathrm{anchor}$ in $[V,WV]$. Initialize each new instance with empty storage and zero potentials.}
\codeline{1}{\textbf{for each} active guess $\tau$ \textbf{do}}
\codeline{2}{Run $\textsc{ProcessEdge}(\tau,e)$ (Algorithm~\ref{alg:upper-source}).}
\codephase{Postprocessing}
\codeline{0}{\textbf{if} $V=0$ \textbf{then return} $\varnothing$.}
\codeline{0}{For each surviving instance, run the postprocessing of Section~\ref{sec:nm-two-layers} (Section~\ref{sec:nm-direct-b} for capacities) and compare its candidates with the empty set and the best singleton.}
\end{pseudolines}
{\small The edge loop makes the only scan of the input.  All later work
uses only stored edges.  A newly created instance processes
the edge that caused its creation.\par}
\end{minipage}
\end{algorithm}

\begin{algorithm}[!htbp]
\caption{ProcessEdge$(\tau,e=uv)$}
\label{alg:upper-source}
\centering
\begin{minipage}{0.97\linewidth}
\textit{Instance state:} stored edges $S$ in arrival order, their
weight estimates, and vertex potentials $\phi$, initially zero.
\begin{pseudolines}
\codephase{Estimate the marginal gain}
\codeline{0}{$\theta\gets\varepsilon_0\tau/n$, $d\gets\varepsilon_0\tau/n^2$, $\zeta\gets p\varepsilon_0^2\tau/n^4$, $J\gets0$.}
\codeline{0}{\textbf{for} $i=1,\ldots,N_{\rm src}$ \textbf{do}}
\codeline{1}{Draw a fresh independent sample $R_i\sim R_{p_{\rm bit}}(S)$.}
\codeline{1}{$\Delta_i\gets f(R_i\cup\{e\})-f(R_i)$.}
\codeline{1}{$J\gets J+\lfloor4\Delta_i/d\rfloor$ and discard $R_i$.}
\codeline{0}{$\widehat w\gets d\max\{0,\lfloor J/(4N_{\rm src})\rfloor-1\}$.}
\codephase{Decide and update}
\codeline{0}{\textbf{if} $\widehat w<\theta$ or $\widehat w<\phi_u+\phi_v+d$ \textbf{then return}.}
\codeline{0}{Append $e$ to $S$ with permanent weight estimate $\widehat w$.}
\codeline{0}{Label the endpoints $H,L$ in decreasing order of potential, breaking ties by vertex identifier. Fix these labels for this update.}
\codeline{0}{$(\Delta_H,\Delta_L)\gets\textsc{UpdatePotentials}(\phi_H,\phi_L,p\widehat w)$.}
\codeline{0}{\textbf{for each} $v\in\{H,L\}$ \textbf{do}}
\codeline{1}{$\phi_v\gets\phi_v+\zeta\lceil\Delta_v/\zeta\rceil$.}
\end{pseudolines}
{\small The weight estimate is computed at arrival from independent
samples of the earlier stored edges.  Each complete potential increment
is rounded once; boundary crossings are evaluated exactly.\par}
\end{minipage}
\end{algorithm}

Maintain geometric guesses with common ratio two, keeping exactly
those in $[V_i,WV_i]$. The first positive running scale initializes the
reference value from which these guesses are generated; if $f_0>0$, this happens before
the first arrival. If the running scale jumps from $B_{\rm old}$ to
$B_{\rm new}>WB_{\rm old}$, discard all old instances, reset the
reference value to $B_{\rm new}$, and create the eligible guesses.
Otherwise retain the reference value, discard guesses below $V_i$,
and create newly eligible guesses above the old interval.
Every new instance processes the edge that triggered its creation.
There are always at most $L$ active guesses. Between resets of the reference value, each
increase of the running scale is at most a factor $W$, and there are at most $n^2$ arrivals.
Thus the exponent of every guess relative to the reference value is
$O(n^2\log W)$ and occupies $O(\log n)$ bits for fixed accuracy. Only $O(L)$ doublings and
comparisons are needed at an arrival, even after an arbitrarily large value jump.

For each active guess $\tau$, set
\[
 \theta_\tau=\varepsilon_0\tau/n,\qquad
 d_\tau=\varepsilon_0\tau/n^2.
\]
The instance starts with an empty set $S$ of stored edges and zero
vertex potentials. Every set $A$ queried while processing an arrival consists of arrived
edges, so it has at most $n^2$ elements, each with singleton value at most $\tau$. Since
$f_0\le\tau$ and $f$ is submodular, $f(A)\le f_0+\sum_{a\in A}[f(\{a\})-f_0]\le(n^2+1)\tau$.
Consequently every sampled marginal $f(e\mid A)$ lies in $[-(n^2+1)\tau,\tau]$, an interval of
length $(n^2+2)\tau$.
At edge $e$, estimate $w_e$ to accuracy $d_\tau$.
Subtract $d_\tau$, truncate at zero, and round down to the
$d_\tau$ grid, obtaining the weight estimate $\widehat w_e$.
On the event that all estimates made during the stream are accurate,
\begin{equation}
 0\le\widehat w_e\le\tau,\qquad
 \widehat w_e\le w_e\ \text{ if }\widehat w_e>0,\qquad
 w_e\le\widehat w_e+3d_\tau .
 \tag{SF1}\label{eq:os-sf1}
\end{equation}
The first inequality holds on every transcript because each rounded sample is at most $\tau$.
The last holds for all edges, including those with negative true marginal.
With $P_e=\phi_u^-+\phi_v^-$, the potentials just before the arrival of $e$, accept $e$
precisely when
\begin{equation}
 \widehat w_e\ge\theta_\tau,\qquad
 \widehat w_e\ge P_e+d_\tau.
 \tag{SF2}\label{eq:os-sf2}
\end{equation}
In particular $0<\widehat w_e\le w_e$ for every accepted edge on an accurate transcript.
Set $r_e=p\widehat w_e$ and store the edge and its weight estimate.
Starting from the current potentials, apply the ideal update of
Section~\ref{sec:joint-source-path} over an interval of length $r_e$.
Ties between endpoint potentials are broken by vertex identifier.

For this instance use the fixed rounding step
\begin{equation}
 \zeta_\tau=p\,d_\tau\varepsilon_0/n^2
                =p\varepsilon_0^2\tau/n^4.
 \tag{SF3}\label{eq:os-sf3}
\end{equation}
Round each complete ideal increment up to a multiple of
$\zeta_\tau$, and then add the rounded increments to the actual
potentials. This is done only once per endpoint per edge, after all
changes of interval during that update.
Retain every accepted edge, in arrival order, until the instance is
discarded. Every input edge appears at most once in $S$.
The operational inequality $r_e\ge pP_e$ holds on every
transcript, including inaccurate ones.

\paragraph{Estimation.}
When estimating weights, round each sample down to
$d_\tau/4$ and allow Hoeffding deviation $d_\tau/2$.
Draw each independent inclusion indicator with probability $p_{\rm bit}$ from
\eqref{eq:os-sample-count}. The resulting independent sample has total-variation error at most
$n^2 2^{-b_{\rm hist}}$ from $R_p(S_{<e})$.
Since the samples range over an interval of length $(n^2+2)\tau$, its contribution to the
marginal mean error is at most $d_\tau/64$.
Including sample rounding, the total error is at most
$(1/4+1/2+1/64)d_\tau<d_\tau$.
Hoeffding's inequality with range $(n^2+2)\tau$ and $N_{\rm src}$ samples bounds the failure
probability of each estimate by $2^{1-K_{\rm src}}\le\omega/(2n^2L)$. Each sample, subset, and
accumulator is processed individually. Rounding can be implemented by a bounded binary search
among integer grid indices. Polynomial sample counts and bounded index
ranges give $O(\log n)$-bit accumulators relative to $\tau$.

\subsubsection{Implementing the updates of vertex potentials}
\label{sec:joint-source-path}
An accepted edge raises both endpoint potentials over a prescribed amount of time. If the ratio
of the two potentials crosses an interval boundary, their rates change before the update ends.
Condition~\eqref{eq:source-drift} ensures that boundaries are crossed in one direction. We can
therefore compute the entire update by visiting each crossed interval once and round the two
increments only at the end.

The procedure below is denoted \textsc{UpdatePotentials}. Its input
consists of potentials $P_H\ge P_L\ge0$ and an update length $b\ge0$.
Save the starting potentials, and keep the endpoint labels fixed. All operations within the
procedure are exact.
\begin{enumerate}[leftmargin=2em,itemsep=3pt]
\item If $b=0$, return zero increments. Otherwise choose the smallest
      $j\in\{1,\ldots,k\}$ such that $P_H\le c_j(P_H+P_L)$.
\item If $j=1$, add $b(A_1,B_1)$ to the potentials and finish.
\item For $j\ge2$, set $c=c_{j-1}$ and compute
      \[
       s=\frac{P_H-c(P_H+P_L)}{c(A_j+B_j)-A_j}.
      \]
      Both numerator and denominator are positive. If $b\le s$,
      add $b(A_j,B_j)$ to the potentials and finish.
\item Otherwise add $s(A_j,B_j)$, replace $b$ by $b-s$, decrease
      $j$ by one, and return to Step 2.
\end{enumerate}
Return the differences between the final and starting potentials.
The initial comparison uses cross-multiplication, so it selects interval 1
even when both potentials are zero. At an internal boundary it selects
the interval on the left.

Condition~\eqref{eq:source-drift} makes the share of each increment assigned to the
endpoint with larger potential smaller than its share of the current
potential sum, except when the two potentials are equal. Thus both
potentials rise while the larger endpoint's fraction of their sum
moves toward $1/2$. In detail, in interval $j$, after an update of length $s$,
the fraction of the potential sum at $H$ is
\[
 r(s)=\frac{P_H+A_js}{P_H+P_L+C_js}.
\]
If $P=P_H+P_L>0$ and $r_0=P_H/P$, then
\[
 r'(s)=\frac{P(A_j-r_0C_j)}{(P+C_js)^2}.
\]
For $j\ge2$ and $r_0\in(c_{j-1},c_j]$, condition~\eqref{eq:source-drift} makes this
derivative negative. The next boundary is $c_{j-1}$, reached after
an update of finite positive length
\begin{equation}
 s_{\rm hit}=
 \frac{P_H-c_{j-1}(P_H+P_L)}{c_{j-1}C_j-A_j}.
 \tag{SP1}
\end{equation}
The numerator is positive by the interval convention; the denominator
is positive by~\eqref{eq:source-drift}. If the specified update ends earlier, the procedure stops
within the interval. Otherwise it reaches the boundary exactly and, if part of
the update remains, continues in interval $j-1$. At that boundary
the fraction is still nonincreasing, so no additional boundary rule
is needed.

In interval 1, the two rates are equal. The potential difference therefore
stays fixed while the sum increases. The ratio stays in
$[1/2,c_1]$ and moves toward $1/2$; when the starting potentials differ,
it does not reach $1/2$ during an update of finite length. The
remaining update can consequently be performed in this interval. If both starting potentials
are zero, the comparison $P_H\le c_j(P_H+P_L)$ selects interval 1,
and its equal increments keep the ratio $1/2$ thereafter.

This proves the correctness of \textsc{UpdatePotentials}. It crosses at most
$k-1$ boundaries and uses $O(k)$ rational operations, including the
initial interval search. Each rate pair has $A_j\ge B_j>0$,
so the potential at $H$ remains at least the potential at $L$, and
both endpoint potentials increase during every positive-length stage.
During each stage, the endpoint ratio belongs to $[c_{j-1},c_j]$, and throughout the ideal
update the potential sum is at most $(1+C_{\max}p)\widehat w_e$, because it starts at most at
$\widehat w_e$ and increases by at most $C_{\max}p\widehat w_e$.
Finally, round each complete ideal endpoint increment upward to a
multiple of $\zeta_\tau$, adding less than $\zeta_\tau$ at either endpoint.
There is no rounding between stages. The monotonicity just proved
concerns one ideal update; the final rounding can perturb its ratio.
Every later edge starts anew from its actual rounded endpoint potentials.

\subsubsection{Deterministic space and bounded numerical indices}
\label{sec:joint-source-foundations}
The space guarantee must hold even on a run in which some estimates are inaccurate. We first
bound how large and how small a positive potential can be at a fixed guess. Each accepted
incidence after the first multiplies the potential by a constant greater than one. Combining
these facts bounds the number of edges retained at a vertex and the number of bits needed for
its indices.

Since $0\le\widehat w_e\le\tau$ on every transcript,
before an accepted update each endpoint potential is at most $\tau$.
After the ideal update and rounding, it is at most
\[
 (1+A_{\max}p)\tau+\zeta_\tau
       \le[1+(A_{\max}+1)p]\tau.
\]
A vertex's first positive potential is at least
$B_{\min}p\theta_\tau$.
Throughout any ideal update, the rate at $H$ is at least
$A_{\min}$ and the rate at $L$ is at least $B_{\min}$.
Since $r_e\ge p(\phi_H^-+\phi_L^-)$ and $\phi_H^-\ge\phi_L^-$, every later accepted
incidence multiplies a positive endpoint potential by at least
$1+\kappa p$. Upward rounding only increases this factor.
Consequently each vertex has at most
\begin{equation}
 D_{\rm inc}
 =1+\frac2{\kappa p}
       \log\frac{[1+(A_{\max}+1)p]n}{B_{\min}p\varepsilon_0}
 \tag{SF4}\label{eq:os-sf4}
\end{equation}
accepted incidences in one instance, using $\log(1+\kappa p)\ge\kappa p/2$ for $\kappa p\le1$.

For analysis only, take the endpoints of a maximum-cardinality
matching of the input, whose cardinality we denote by $\nu$. They form a vertex cover of size at most
$2\nu$, so each set $S$ has at most $2\nu D_{\rm inc}$ edges.
The algorithm need not know or construct this cover.
Vertices with positive potential are kept in sparse dictionaries with
default value zero; each is incident to a stored edge.
All postprocessing arrays use consecutive identifiers for vertices incident to stored edges.
Across all guesses the word bound for the stored data is
\begin{equation}
 O\left(
 \frac{\nu+1}{\kappa p}
       \log\frac n{B_{\min}p\varepsilon_0}
       \log\frac n{\varepsilon_0}\right)
       =O((\nu+1)\log^2n).
 \tag{SF5}\label{eq:os-sf5}
\end{equation}

Weight estimates are multiples of $d_\tau$, update lengths are
multiples of $pd_\tau$, and actual vertex potentials are multiples
of $\zeta_\tau$.
The respective indices are bounded by
$n^2/\varepsilon_0$, $n^2/\varepsilon_0$, and
$[1+(A_{\max}+1)p]n^4/(p\varepsilon_0^2)$.
All have $O(\log n)$ bits for the fixed parameters.
Ideal boundary times and stage increments are rational expressions
with fixed rational
coefficients in the indices of the current potentials and the
remaining update length.
There are at most $O(k)$ stages per edge.
Since $k$ and all parameters are fixed, intermediate numerators
and denominators have $O(\log n)$ bits.
Compute each complete endpoint increment exactly, take its ceiling
in $\zeta_\tau$ units by integer division, and retain only that
integer. Rounding is not performed between stages, and temporary
denominators do not accumulate across accepted edges.

\subsubsection{Charging the optimum}
\label{sec:ext-nonmonotone}

We first record how random augmentation changes a nonnegative objective. If $k$ is
nonnegative and submodular and $R$ is a random set with coordinate
marginals $r_e$, then
\begin{equation}\label{eq:ext-lovasz}
 \Ex{k(R)}\ge \int_0^1 k(\{e:r_e\ge t\})\,dt.
\end{equation}
To see this, order the coordinates by decreasing $r_e$ and let $P_i$
be the first $i$ elements in this order. Submodularity bounds $k(A)$
below by $k(\varnothing)+\sum_{e_i\in A}[k(P_i)-k(P_{i-1})]$.
Taking expectations gives $k(\varnothing)+\sum_i r_{e_i}[k(P_i)-k(P_{i-1})]$, which is the
integral after summation by parts. In particular, adding a random set
with maximum inclusion probability $p$ to a fixed set preserves at
least a $1-p$ fraction of its value in expectation. This follows by
applying~\eqref{eq:ext-lovasz} to the function with the fixed set
already included, since the level sets for $t>p$ are empty and $k\ge0$.

Let $M^*$ be an optimal matching and $O=M^*\cap S$. Write $\psi_v$ for the sum of the ideal
increments at $v$, before upward rounding, and put
\[
 P=\sum_{v\notin V(O)}\psi_v,\qquad X=G+P .
\]
\begin{lemma}[Charging the optimum]\label{lem:os-charge}
Assume $B>0$. The selection rule uses $O((\nu+1)\log^2n)$ words on every execution. Except with
probability $\omega$, all estimates made during the stream are accurate, and then the final guess
$\tau\in[B,2B)$ has
\begin{equation}\label{eq:ext-charge}
 (1-p)\OPT\le f_0+X+g(O)+6\varepsilon_0\tau,
 \qquad 0\le h_0-f_0-G\le3\varepsilon_0\tau .
\end{equation}
\end{lemma}
\begin{proof}
The space bound is~\eqref{eq:os-sf5}, and the failure probability follows from the union bound
over the at most $n^2L$ estimates. First consider the ideal analysis, ignoring numerical errors
and thresholds and supposing that the guess was present from the start. Then $\widehat w=w$,
$h_0=f_0+G$ by telescoping in arrival order, and $\psi=\phi$.
By~\eqref{eq:ext-lovasz}, $h(M^*)\ge(1-p)\OPT$. Submodularity of $h$
bounds $h(M^*)\le h(O)+\sum_{e\in M^*\setminus S}g(\{e\})$.
For a rejected edge $e$, the value $g(\{e\})=\Ex{f(e\mid R_p(S))}$ is at most its weight at
arrival $\Ex{f(e\mid R_p(S_{<e}))}$, by submodularity, hence at most the sum of endpoint
potentials that caused its rejection. This also holds when $g(\{e\})$ is negative, since
potentials are nonnegative.
The rejected optimum edges have distinct endpoints outside $V(O)$, because $M^*$ is a matching
containing $O$. Their total charge is therefore at most $P$. Since $h(O)=h_0+g(O)=f_0+G+g(O)$,
this proves the first inequality of~\eqref{eq:ext-charge} in the ideal analysis.

For the finite statement, condition on all estimates being accurate.
For the final guess $B\le\tau<2B$ used in the analysis, every arrival
before its instance was created has singleton value below
$\theta_\tau=\varepsilon_0\tau/n$. This follows from the interval of guesses when a guess
becomes newly eligible, and from the rule for resetting the reference value after a large value
jump. Deleting the ignored prefix from $M^*$ loses at most the sum of its singleton marginals
$f(\{e\})-f_0$, by submodularity, hence at most $\varepsilon_0\tau/2$.
By~\eqref{eq:os-sf1}, telescoping in the arrival order gives
$0\le h_0-f_0-G=p\sum_{e\in S}(w_e-\widehat w_e)\le3pd_\tau|S|\le3\varepsilon_0\tau$,
since $|S|\le n^2$.
For a rejected edge, the final value $g(\{e\})$ is at most
$w_e\le P_e+\theta_\tau+4d_\tau$ by~\eqref{eq:os-sf1} and~\eqref{eq:os-sf2}.
The threshold and marginal allowances total at most
$(n/2)(\theta_\tau+4d_\tau)\le3\varepsilon_0\tau/2$.
Upward rounding adds at most $2n^2\zeta_\tau\le\varepsilon_0\tau/4$
to the sum of the vertex potentials. These additive terms total at most $6\varepsilon_0\tau$.
\end{proof}

The second inequality in~\eqref{eq:ext-charge} lets us replace $h_0$ by $f_0+G$ at the cost of
another $3\varepsilon_0\tau$. This bound is uniform over the accepted transcript and does not
depend on the auxiliary potential functions of Section~\ref{sec:nm-two-layers}.

\subsection{Tools for the postprocessing}
\label{sec:os-tools}
\subsubsection{Solving linear packing problems in linear working space}
\label{sec:linear-space-positive-packing}
The fractional optimization in Section~\ref{sec:nm-two-layers} repeatedly maximizes a linear
function over packing constraints. Storing an
explicit constraint matrix could already exceed our space bound. We therefore use a solver that
stores one price per constraint and an accumulated choice per variable. Each iteration needs
only products with the constraint matrix and its transpose; Section~\ref{sec:nm-two-layers}
computes both products directly on the stored edges.

\begin{lemma}[Linear packing in linear working space]
\label{lem:linear-space-positive-packing}
Let $A\in\mathbb Q^{M\times N}$ have entries in $[0,1]$, let
$c\in\mathbb Q^N$ have entries in $[0,1]$, and suppose $M,N\ge1$.
For $0<\epsilon\le1$, consider
\[
 V=\max\{c\cdot t:At\le\mathbf1,\ 0\le t\le\mathbf1\}.
\tag{PK1}
\]
There is a deterministic algorithm returning a feasible $t^{\rm out}$
with $c\cdot t^{\rm out}\ge V-\epsilon$.
It stores $O(M+N)$ numbers, in addition to whatever representation is
used to multiply by $A$ and $A^\top$.
If all matrix entries lie on a common rational grid of denominator
$Q$, the working numbers have
$O(\log(MNQ/\epsilon))$ bits, up to the bit length of the supplied
objective coefficients.  The number of iterations is polynomial in
$M,N,\epsilon^{-1}$.
\end{lemma}

\paragraph{Algorithm.}
First replace the requested accuracy by a dyadic number in
$(\epsilon/2,\epsilon]$, and call that dyadic accuracy $\epsilon$
for the remainder of the algorithm and proof.  This can only strengthen
the requested guarantee, changes the stated polynomial bounds by a
constant factor in the accuracy parameter, and prevents an irrelevant
large denominator in a rational request from entering the update grid.
Set
\begin{equation}
 R=\left\lceil\frac{4N^2}{\epsilon}\right\rceil,
 \qquad \eta=\frac{\epsilon}{2MN^2},
 \qquad J=\left\lceil\frac{2R^2M}{\eta\epsilon}\right\rceil,
 \qquad \delta=\frac{\epsilon}{2N}.
\tag{PK2}
\end{equation}
Start with $u_1=0\in[0,R]^M$ and integer accumulators $b_i=0$.
For $j=1,\ldots,J$ do the following:
\begin{enumerate}
\item Compute $A^\top u_j$ and choose the following binary vector
\[
 t_{j,i}=\mathbf1\{c_i>(A^\top u_j)_i\}.
\]
Either tie choice is valid; the displayed rule chooses zero.
\item Add $t_{j,i}$ to $b_i$ and compute $At_j$.
\item For each row $h$, update
\[
 u_{j+1,h}=\min\{R,\max\{0,u_{j,h}
                         +\eta((At_j)_h-1)\}\}.
\]
\end{enumerate}
Return
\[
 t_i^{\rm out}=\frac{b_i}{J(1+\delta)}.
\tag{PK3}
\]
Every iteration and all rational comparisons are exact after the
objective coefficients have been supplied on their stated finite grid.

\begin{proof}
Put
$\mathcal L(t,u)=c\cdot t+u\cdot(\mathbf1-At)$.
The binary vector $t_j$ maximizes $\mathcal L(\cdot,u_j)$ over
$[0,1]^N$.  The dual update is gradient descent on the affine function
$u\mapsto\mathcal L(t_j,u)$ followed by projection onto $[0,R]^M$.
For every $u\in[0,R]^M$, nonexpansiveness of Euclidean projection
and a telescoping squared-distance calculation give
\begin{equation}
 \frac1J\sum_{j=1}^J
 [\mathcal L(t_j,u_j)-\mathcal L(t_j,u)]
 \le\frac{R^2M}{2\eta J}+\frac{\eta MN^2}{2}
 \le\frac\epsilon2.
\tag{PK4}
\end{equation}
Indeed, each coordinate of $\mathbf1-At_j$ has absolute value at
most $N$, and $\|u-u_1\|_2^2\le MR^2$.

If $t^*$ is a feasible optimum of (PK1), then for every $j$,
\[
 \mathcal L(t_j,u_j)\ge\mathcal L(t^*,u_j)
 \ge c\cdot t^*=V,
\]
because $u_j\ge0$ and $At^*\le\mathbf1$.
Let $\bar t=J^{-1}\sum_j t_j$.  It follows from (PK4) that,
simultaneously for every $u\in[0,R]^M$,
\begin{equation}
 V\le c\cdot\bar t+u\cdot(\mathbf1-A\bar t)
       +\epsilon/2.
\tag{PK5}
\end{equation}
Taking $u=0$ gives $c\cdot\bar t\ge V-\epsilon/2$.
Taking $u_h=R$ precisely on the violated rows and zero elsewhere gives
\[
 R\sum_h[(A\bar t)_h-1]_+
 \le c\cdot\bar t-V+\epsilon/2
 \le N+\epsilon/2.
\]
Since $N\ge1$ and $\epsilon\le1$, (PK2) implies
\begin{equation}
 \sum_h[(A\bar t)_h-1]_+\le\frac\epsilon{2N}=\delta.
\tag{PK6}
\end{equation}
Therefore $A\bar t\le(1+\delta)\mathbf1$, and (PK3) is feasible.
Finally $0\le V\le N$ gives
\[
 c\cdot t^{\rm out}
 \ge\frac{V-\epsilon/2}{1+\delta}
 \ge V-\epsilon/2-\delta N\ge V-\epsilon.
\]
The second inequality remains valid if $V-\epsilon/2<0$; alternatively
that case follows immediately from the nonnegative returned objective.

Only the current $M$ dual coordinates, the $N$ integer accumulators,
one binary vector, and the two matrix products are stored.
If $A$ has denominator $Q$ and the chosen dyadic accuracy is
$\epsilon=2^{-b}$, then each update increment has denominator
dividing $2^{b+1}MN^2Q$.
The clipping values $0,R$ are integers, so every dual iterate remains
on that common grid.  Its magnitude is at most $R$, and every
accumulator is at most $J$.  Formula (PK2) is polynomial in the
listed parameters, so these bounds prove the claimed bit lengths.
\end{proof}

\subsubsection{A matching distribution with prescribed marginals}
\label{sec:referee-shearer-sampler}
The first rounding step requires a random matching with prescribed edge marginals. Both the expected submodular value and the second rounding step also depend on the conditional law of the remaining edges after one edge is selected. We construct a distribution in
which disjoint edges have product inclusion probabilities. A recursion on vertex deletions
gives a sampler without enumerating matchings.
Let $G=(V,E)$ be a finite simple graph, and let $x\in\mathbb Q_{\ge0}^E$.
Fix a rational $r\in(1/2,1)$ and put $D=r(1-r)$.
Assume that $\sum_{e\ni v}x_e\le D$ for every vertex $v$.
We use the distribution associated with Shearer's lemma on the line
graph of $G$; the inclusion--exclusion formula follows the notation of
Guo, Jerrum, and Liu~\cite{GJL2019}.  We give the distribution and its
sampling algorithm explicitly.  For a subgraph $H$ of $G$, define
\[
 Z_H=\sum_{T\text{ a matching of }H}(-1)^{|T|}\prod_{e\in T}x_e,
 \qquad
 R_H(v)=\frac{Z_H}{Z_{H-v}}.
\]
The polynomial $Z_H$ equals one when $H$ is empty.  All vertex deletions
below retain the original parameters $x_e$, which will be the marginal
probabilities of the distribution.

\paragraph{Positivity and ratios.}
Induction on $|V(H)|$ proves $Z_H>0$ and $R_H(v)\ge r$ for every $H,v$.
Indeed, the matching recurrence gives
\[
 R_H(v)=1-\sum_{u:uv\in E(H)}\frac{x_{uv}}{R_{H-v}(u)}
 \ge1-\frac{D}{r}=r.
\tag{RS1}
\]
The induction also shows $R_H(v)\le1$.

\paragraph{The target distribution.}
For every matching $M$ of $G$, set
\[
 \mu_x(M)=\Bigl(\prod_{e\in M}x_e\Bigr)Z_{G-V(M)}.
\tag{RS2}
\]
These numbers are nonnegative.  Expanding the polynomial $Z_{G-V(M)}$ and
collecting terms by the disjoint union of two compatible matchings gives
$\sum_M\mu_x(M)=1$: every nonempty matching $U$ contributes
$x^U\sum_{M\subseteq U}(-1)^{|U\setminus M|}=0$.
The same expansion gives the joint moments
\[
 \Pr_{\mu_x}(T\subseteq M)=
 \begin{cases}
 \prod_{e\in T}x_e,&T\text{ is a matching},\\
 0,&T\text{ is not a matching}.
 \end{cases}
\tag{RS3}
\]

\paragraph{Comparison with independent rounding.}
For an edge $e$ with $x_e>0$, condition (RS3) on $e\in M$.
The joint moments of all edges disjoint from $e$ remain unchanged,
while all edges meeting $e$ are absent.  Joint moments determine a
distribution on subsets of a finite set by inclusion--exclusion.  Hence the distribution
of $M\setminus\{e\}$ conditional on $e\in M$ is precisely the distribution
of $M\setminus N[e]$ without conditioning, where $N[e]$ contains $e$
and every edge meeting it.  In particular, the two remainders can be coupled so that the conditional
remainder is a subset of the unconditional remainder.

For completeness this coupling proves
\[
 \Ex[M\sim\mu_x]{f(M)}\ge F_f(x)
 \quad\text{for every submodular set function }f.
\tag{RS3a}
\]
Order the edges and replace independent Bernoulli coordinates by the
corresponding coordinates of $M$ one at a time.  At coordinate $e$,
let $S$ be the already replaced prefix and let $Q$ be the remaining
independent suffix.  The change in expected value is
\[
 x_e\left(\Ex{f(e\mid S\cup Q)\mid e\in M}
                   -\Ex{f(e\mid S\cup Q)}\right)\ge0.
\]
The inequality follows by coupling the conditional prefix as a subset
of the unconditional prefix and keeping $Q$ identical, then applying
diminishing returns.  Coordinates with $x_e=0$ give zero change.
Telescoping proves (RS3a).  This particular rounding inequality does
not require monotonicity or normalization.

\paragraph{Sampling a Bernoulli variable recursively.}
The following procedure $\operatorname{Coin}(v,H)$ returns one with
probability $t_H(v)=r/R_H(v)$.
The procedure draws each random choice when it is needed.
\begin{enumerate}
\item Independently stop and return one with probability $r$.
\item Otherwise choose a neighbor $u$ with probability $x_{uv}/D$ for
each $uv\in E(H)$, and choose a null symbol with the remaining
probability.
\item A null symbol returns zero.  For a nonnull $u$, recursively call
$\operatorname{Coin}(u,H-v)$ using fresh random bits.  Return zero if
that call returns zero, and otherwise return to step~1.
\end{enumerate}
Different calls use independent random bits, including calls with
identical arguments.  Depth is at most $|V|$, since each recursive call
deletes the parent vertex.  On an empty neighborhood the success
probability is $r$.
For the induction step, the probability of a successful continuation
in step~3 is
\[
 S=\sum_{u:uv\in E(H)}\frac{x_{uv}}D
       \frac r{R_{H-v}(u)}.
\]
Consequently the return-one probability is
\[
 \sum_{k\ge0}r\bigl((1-r)S\bigr)^k
 =\frac r{1-\sum_{u:uv\in E(H)}x_{uv}/R_{H-v}(u)}
 =\frac r{R_H(v)}.
\tag{RS4}
\]
The procedure requires no oracle for evaluating $Z_H$.

\paragraph{Sampling a matching.}
Process all edges in any fixed order.  Maintain a matching $A$ of
accepted edges and the graph $H$ of previously rejected edges whose
endpoints are both unmatched by $A$.  Initially both are empty.  Edges
incident to $A$ are skipped.  At a remaining edge $e=uv$, flip three
independent coins, with success probabilities
\[
 \frac{x_e}{r^2},\qquad
 \Pr(\operatorname{Coin}(u,H)=1),\qquad
 \Pr(\operatorname{Coin}(v,H-u)=1).
\tag{RS5}
\]
Accept $e$ if all three succeed; then insert it into $A$ and delete
$u,v$ from $H$.  Otherwise insert $e$ into $H$.
The first probability is valid because
$x_e/r^2\le D/r^2=(1-r)/r<1$.

To prove correctness, condition on the current accepted set $A$ and
all prior rejections.  From (RS3), conditioning on $A\subseteq M$
leaves the distribution $\mu_x$ on $G-V(A)$ with the same marginal
probabilities for the remaining edges.
Inclusion--exclusion on the prior rejected edges then yields
\[
 \Pr(e\in M\mid\text{current history})
 =x_e\frac{Z_{H-u-v}}{Z_H}
 =\frac{x_e}{r^2}\frac r{R_H(u)}\frac r{R_{H-u}(v)}.
\tag{RS6}
\]
This is exactly the probability in (RS5).  Histories have positive
probability because all the relevant $Z_H$ are positive.  Induction on
the processed edge order proves that the final $A$ has distribution $\mu_x$.

\paragraph{Expected running time and exponential truncation.}
The recursive computation is dominated by the family tree of a
Galton--Watson process whose offspring distribution is
\[
 \Pr(K=k)=r(1-r)^k,\qquad k=0,1,\ldots.
\]
Null choices and failed children can only reduce the explored part
of this tree.  Count requested children, including null
children, when bounding the number of recursive steps.  The expected full progeny is
$r/(2r-1)$, since $\Ex{K}=(1-r)/r<1$.
More explicitly, if $T$ is the full progeny, then the ordered-tree
count gives
\[
 \Pr(T=k)=C_{k-1}r^k(1-r)^{k-1}
 \le r(4D)^{k-1},
 \qquad
 \Pr(T\ge L)\le\frac{r(4D)^{L-1}}{1-4D},
\tag{RS7}
\]
where $C_j=\frac1{j+1}\binom{2j}{j}$.
For fixed $r>1/2$ this is an exponential tail.  For a prescribed
$0<\delta<1$, the following stopping rule gives total variation distance
at most $\delta$.
Write $m=|E|\ge1$, and choose the least integer $L\ge1$ satisfying
\[
 \frac{2mr(4D)^{L-1}}{1-4D}\le\frac\delta2.
\]
This integer is found by rational comparisons and is
$O_r(\log((m+1)/\delta))$.  Stop each of the at most $2m$ top-level
calls to $\operatorname{Coin}$ after $L$ requested children, counting null requests,
and return the empty matching if this stopping rule is invoked.  By (RS7) and a
union bound, the total variation distance between the resulting
distribution and $\mu_x$ is at most $\delta/2$.  Couple the procedure with this stopping rule and the original procedure
using the same random choices until the stopping rule is invoked.
This coupling remains valid when later inputs depend on earlier outcomes.

An adjacency representation of $G$, edge flags for $H$, matching flags,
and a depth-first recursion stack suffice.  Vertex exclusions are marked
on entry and unmarked on return.  One may sample neighbors from the
original graph with probabilities $x_{uv}/D$, treating an excluded
vertex or an edge not currently in $H$ as a null outcome.  Hence no
subgraph copies are needed.  Straight adjacency scans give polynomial
time, and the working space is $O(|V|+|E|)$ words.

To bound the number of random bits as well, observe that there are at most
$Q=10m(L+1)$ elementary rational choices in the procedure with this stopping rule,
including neighbor choices and final edge decisions.  Indeed, one
call to $\operatorname{Coin}$ uses at most $3L+1$ such choices, and there are at most
$2m$ calls and $m$ final edge decisions.  Implement each
Bernoulli or categorical choice by drawing a uniform integer from its
denominator: with denominator $q$, draw $\lceil\log_2q\rceil$ fair
bits and reject integers at least $q$.  Each attempt succeeds with
probability at least $1/2$.  Allow at most $B$ attempts per choice,
where $B$ is the least integer with $2^B\ge2Q/\delta$; on failure,
return the empty matching.  A union bound contributes at most
$Q2^{-B}\le\delta/2$ additional error.  The two stopping rules therefore
give total variation distance at most $\delta$ from $\mu_x$ and bounded
worst-case polynomial running time.  In the streaming application all edge probabilities
share a short rational grid, so the denominators and the neighbor
choice intervals are computed in linear workspace.

\paragraph{Free vertices after a Shearer matching.}
The rounding steps in Section~\ref{sec:nm-two-layers} rescale a second vector by the probability
that both endpoints of an edge are left free by a Shearer matching. The joint moments (RS3)
determine this probability exactly. Let $T\sim\mu_y$ for a vector $y$ with fractional degrees
$\ell_v=y(\delta(v))\le D$, put $s_v=1-\ell_v$, and let $X_v=\mathbf1\{v\notin V(T)\}$. Set
$y_{uv}=0$ for absent edges, and define
\[
 t_{uv}=\sum_{w\in V\setminus\{u,v\}}y_{uw}y_{vw},\qquad
 q_{uv}=s_us_v+y_{uv}(1-\ell_u-\ell_v+y_{uv})-t_{uv}.
 \tag{GJ2}\label{eq:os-gj2}
\]
\begin{lemma}[Free-vertex moments]\label{lem:os-free-moments}
For distinct vertices $u,v$, $\Ex{X_v}=s_v$ and $\Ex{X_uX_v}=q_{uv}\ge1-\ell_u-\ell_v$.
Moreover
\begin{equation}
 \operatorname{Cov}(X_u,X_v)
 =y_{uv}(1-\ell_u-\ell_v+y_{uv})-t_{uv}\le y_{uv}s_u .
 \tag{GJ6}\label{eq:os-gj6}
\end{equation}
\end{lemma}
\begin{proof}
Write $J_e=\mathbf1\{e\in T\}$ and $I_v=1-X_v$.
By (RS3), $\Ex{J_e}=y_e$,
$\Ex{J_eJ_{e'}}=y_ey_{e'}$ for disjoint distinct edges, and
$J_eJ_{e'}=0$ for conflicting edges. Since $T$ is a matching,
$I_v=\sum_{e\in\delta(v)}J_e$, so $\Ex{X_v}=s_v$. In the product
$I_uI_v=\sum_{e\ni u,\,e'\ni v}J_eJ_{e'}$, the pair $e=e'=uv$ contributes $y_{uv}$, pairs that
share a third vertex $w$ contribute zero, and every other pair is disjoint. Consequently
\[
 \Ex{I_uI_v}
 =y_{uv}+(\ell_u-y_{uv})(\ell_v-y_{uv})-t_{uv},
\]
and therefore $\Ex{X_uX_v}=1-\ell_u-\ell_v+\Ex{I_uI_v}=q_{uv}$. The union bound gives
$q_{uv}\ge1-\ell_u-\ell_v$. Subtracting $s_us_v$ gives the covariance identity. Finally
$1-\ell_u-\ell_v+y_{uv}\le1-\ell_u$ because $y_{uv}\le\ell_v$, and $t_{uv}\ge0$.
\end{proof}
The sums $t_{uv}$ can be computed for all stored edges by adjacency scans, without storing a
list of triangles.

\subsubsection{Rounding small coordinates using the Gibbs distribution}
\label{sec:gibbs-small-coordinate}
After the first matching has used some vertices, the remaining vector can still have degree
close to one, but each individual edge receives little mass. We prove
Lemma~\ref{lem:ext-sparse} below by comparing a random matching on these vertices to independent
edge choices. Deleting a vertex changes matched status along one alternating path. This
controls the effect of conditioning on one edge and lets us charge the comparison error to that
edge's marginal contribution. We then choose the edge activities so that the resulting
probabilities track the target vector. Throughout the graph is finite, loopless, and simple.
For positive edge activities $\lambda_e$, let
\[
 \mu_G(M)=Z_G^{-1}\prod_{e\in M}\lambda_e
\]
be the Gibbs distribution on all matchings, including the empty matching,
where $Z_G$ denotes the partition function of this distribution~\cite{JS1989,CLV2026}.  The parameters
$\lambda_e$ are edge activities, as in Jerrum, Sinclair, and
Vigoda~\cite{JSV2004}.  Edges of activity zero can be removed.  For a set function $k$ on the
edges, write $F_k(y)=\Ex{k(R_y)}$, where
$R_y$ contains each edge independently with probability $y_e$.

Qiu and Singla~\cite{QS} give sufficient conditions for comparing the
expected value of a submodular function under dependent and independent
rounding.  Here we prove the comparison with an explicit error term for
the Gibbs distribution and every nonnegative submodular objective, together with the coupling and
marginal probability estimates needed in the proof.

\paragraph{Vertex deletion and a variance bound.}

Let $X_v$ be the indicator that $v$ is unmatched, and put
$a_v=\mathbb P(X_v=1)$.

\begin{lemma}[Coupling after deleting a vertex]\label{lem:one-monomer}
There is a coupling of $M\sim\mu_G$ and $N\sim\mu_{G-v}$ in which,
when the absent vertex $v$ is regarded as unmatched in $N$, the
two vectors of unmatched indicators agree outside $v$ except possibly at one other
vertex.  They agree everywhere whenever $v$ is unmatched in $M$.
Consequently,
\begin{equation}
 \sum_{u\ne v}|\operatorname{Cov}(X_u,X_v)|
 \le a_v(1-a_v).
 \tag{GM1}
\end{equation}
\end{lemma}
\begin{proof}
Induct on the number of vertices.  First sample the status of $v$
in $M$ according to $\mu_G$.  If $v$ is unmatched, sample
$M=N$ on $G-v$.  If $v$ is matched to $w$, put $vw$ in $M$ and
apply the inductive coupling at $w$ in the graph $G-v$.  This
couples a matching $N$ with distribution $\mu_{G-v}$ to a matching $P$
with distribution $\mu_{G-v-w}$; set $M=P+vw$.  In each branch the
comparison matching $N$ has distribution $\mu_{G-v}$, and the resulting
marginal distribution of $M$ is $\mu_G$.

In the matched branch, the symmetric difference is an alternating
simple path starting at $v$.  All its interior vertices are matched
in both matchings, so outside $v$ only its other endpoint can
change unmatched status.  In the unmatched branch the two matchings
coincide.

The distribution $\mu_{G-v}$ is the conditional distribution of $M$ on
$G-v$ given $X_v=1$.
For $u\ne v$,
\[
 \operatorname{Cov}(X_u,X_v)
 =a_v\bigl(\Ex{X_u\mid X_v=1}-\Ex{X_u}\bigr).
\]
The coupled vectors of unmatched indicators differ in at most one coordinate
outside $v$, and only on an event of probability $1-a_v$.
Summing absolute differences of their means and multiplying by
$a_v$ proves (GM1).
\end{proof}

\begin{lemma}[A variance bound for unmatched indicators]
\label{lem:monomer-weighted-variance}
For every real vector $c=(c_v)$,
\begin{equation}
 \operatorname{Var}\!\left(\sum_v c_vX_v\right)
 \le 2\sum_v c_v^2a_v(1-a_v).
 \tag{GM2}
\end{equation}
In particular, if $0\le c_v\le h$ and $L=\sum_vc_vX_v$, then
\begin{equation}
 \operatorname{Var}(L)\le2h\Ex{L},
 \qquad
 \frac{\operatorname{Var}(L)}{(1+\Ex{L})^2}
 \le\frac h2.
 \tag{GM3}
\end{equation}
\end{lemma}
\begin{proof}
Let $C$ be the covariance matrix of the unmatched indicators.
By (GM1), including the diagonal gives
$\sum_u|C_{vu}|\le2a_v(1-a_v)$.  Symmetry of $C$ and
$2|c_uc_v|\le c_u^2+c_v^2$ imply
\[
 \begin{aligned}
 c^TCc
 &\le\sum_{u,v}|c_uc_v|\,|C_{uv}|\\
 &\le\frac12\sum_{u,v}(c_u^2+c_v^2)|C_{uv}|\\
 &=\sum_vc_v^2\sum_u|C_{vu}|
 \le2\sum_vc_v^2a_v(1-a_v).
 \end{aligned}
\]
If the coefficients lie in $[0,h]$, the last expression is at
most $2h\sum_v c_va_v=2h\Ex{L}$.  Finally,
$t/(1+t)^2\le1/4$ for every $t\ge0$, proving the second bound
in (GM3).
\end{proof}

\paragraph{Conditioning on one edge.}
To compare a Gibbs matching with independent edge choices, we replace one coordinate at a time.
For an edge $uv$, the comparison depends on the conditional distribution of the remaining edges given its inclusion. Conditioning on $uv$ deletes both its endpoints. We first bound
the effect of deleting one vertex and then use this estimate twice.

Suppose all edge activities are at most $h$. For $H\subseteq G$, write $\mu_G\downarrow H$ for
the law obtained by sampling a matching of $G$ and keeping its edges in $H$. The distribution
$\mu_H$ instead samples directly on $H$. The two can differ because edges outside $H$ may have
occupied vertices of $H$.

\begin{lemma}[Deleting a vertex]
\label{lem:gibbs-deletion-stability}
For every vertex $v$,
\[
 d_{\rm TV}(\mu_G\downarrow(G-v),\mu_{G-v})\le\sqrt{h/8}.
\]
\end{lemma}
\begin{proof}
Put $H=G-v$ and sample $N\sim\mu_H$.  Every extension of $N$ to
$G$ either leaves $v$ unmatched or matches it to one unmatched neighbor.
The total relative weight of these extensions is $1+L$, where
\[
 L=\sum_{a\in V(H)}\lambda_{va}X_a(N).
\]
Thus the probability of $N$ under $\mu_G\downarrow H$ is its
probability under $\mu_H$ multiplied by $(1+L(N))/(1+\Ex{L})$.  Simplicity ensures that every
coefficient in $L$ is at most $h$.  By (GM3),
\[
 \begin{aligned}
 d_{\rm TV}(\mu_G\downarrow H,\mu_H)
 &=\frac{\Ex{\lvert L-\Ex{L}\rvert}}{2(1+\Ex{L})}\\
 &\le\frac{\sqrt{\operatorname{Var}(L)}}{2(1+\Ex{L})}
 \le\sqrt{h/8}.
 \end{aligned}
\]
\end{proof}

Set
\begin{equation}
 D_h=\sqrt{h/2}.
 \tag{GM4}
\end{equation}
No bound on the sum of activities at a vertex is needed.

\begin{lemma}[Conditional expectations]
\label{lem:gibbs-approx-regression}
For every edge $e$ of positive activity and every nonnegative
decreasing function $g$ of the other edge indicators, with
$0\le g\le B$,
\begin{equation}
 \Ex{g\mid e\notin M}
 \le\Ex{g\mid e\in M}+D_hB.
 \tag{GM5}
\end{equation}
The same inequality applies to every projection retaining $e$,
with the same constant.
\end{lemma}
\begin{proof}
Write $e=uv$ and $H=G-u-v$.  Conditional on $e$ being absent,
the matching has distribution $\mu_{G-e}$.  Delete $u$, and then $v$.
Lemma~\ref{lem:gibbs-deletion-stability}, contraction of total
variation distance under restriction, and the triangle inequality give
\begin{equation}
 d_{\rm TV}(\mu_{G-e}\downarrow H,\mu_H)
 \le2\sqrt{h/8}=D_h.
 \tag{GM6}
\end{equation}
Indeed, the intermediate Gibbs distribution is $\mu_{G-u}$; deleting $u$
has already removed $e$.

Regard a matching on $H$ as a vector on all edges other than $e$,
with zeros on the omitted edges.  Restriction removes incident edges,
so it can only increase the decreasing function $g$.  Hence
\[
 \Ex{g\mid e\notin M}
 \le\Ex[\mu_{G-e}\downarrow H]{g}
 \le\Ex[\mu_H]{g}+D_hB.
\]
Conditional on $e$ being present, every other edge at $u$ or $v$
is absent and the remainder has distribution $\mu_H$.  Thus the last
expectation is $\Ex{g\mid e\in M}$, proving (GM5).
A decreasing function of a projection extends to the full vector
by ignoring omitted coordinates, which proves the final assertion.
\end{proof}

\paragraph{Choosing the edge activities.}
The previous comparison uses the actual Gibbs marginals. The algorithm is given a target vector
$x$, so it still needs a way to choose activities from $x$. Scale $x$ by $\gamma<1$ to leave
some free capacity at every vertex. An edge can be inserted only when both endpoints are free.
Dividing its target mass by the product of the two proposed free probabilities compensates for
this restriction. The estimates below bound the error in that product approximation and show
that the resulting marginals are close enough coordinate by coordinate.

Let $x\ge0$ satisfy $x(\delta(v))\le1$ and $x_e\le p$.
Fix $0<\gamma<1$, put $z=\gamma x$, and let
$q_v=1-z(\delta(v))\ge1-\gamma$.  Set
\begin{equation}
 \lambda_{uv}=\frac{z_{uv}}{q_uq_v},\qquad
 R=\frac{\gamma}{(1-\gamma)^2},\qquad h=Rp.
 \tag{GM8}
\end{equation}
Then $\lambda_e\le h$ and
$\sum_{e\ni v}\lambda_e\le R$ for every vertex.

\begin{lemma}[Edge marginals]\label{lem:gibbs-calibration}
With $K=5(1+R)h$, the edge marginal probabilities under $\mu_G$ satisfy
\begin{equation}
 e^{-K}z_e\le m_e\le e^Kz_e.
 \tag{GM9}
\end{equation}
\end{lemma}
\begin{proof}
For an induced subgraph $H$, write $a_v^H$ for the probability that $v$
is unmatched under $\mu_H$.  Lemma~\ref{lem:one-monomer} also gives
\[
 \sum_{u\in V(H)\setminus\{v\}}
 |a_u^{H-v}-a_u^H|\le1-a_v^H\le1.
\]
The exact partition-function recursion therefore yields
\[
 (a_v^H)^{-1}
 =1+\sum_{u\in N_H(v)}\lambda_{uv}a_u^{H-v},
 \qquad
 \left|(a_v^H)^{-1}
  -\left(1+\sum_{u\in N_H(v)}\lambda_{uv}a_u^H\right)\right|
 \le h.
\]
Both denominators are at least one.  For
$T_H(a)_v=(1+\sum_{u\in N_H(v)}\lambda_{uv}a_u)^{-1}$,
this implies the conservative bound
\[
 \|\log a^H-\log T_H(a^H)\|_\infty\le2h.
\]
In logarithmic coordinates $T_H$ contracts the maximum norm by
the factor $\rho=R/(1+R)$ on $(0,1]^{V(H)}$, because each row
of its logarithmic derivative has absolute sum
\[
 \frac{\sum_{u\in N_H(v)}\lambda_{uv}a_u}
 {1+\sum_{u\in N_H(v)}\lambda_{uv}a_u}\le\rho.
\]

On the full graph, $q$ is an exact fixed point:
\[
 1+\sum_u\lambda_{uv}q_u
 =1+\frac{z(\delta(v))}{q_v}=\frac1{q_v}.
\]
The triangle inequality and contraction thus give
\[
 \|\log a^G-\log q\|_\infty\le2(1+R)h.
\]
On $G-u$, the restricted vector $q|_{G-u}$ has logarithmic
fixed-point error at most $h$.  Indeed, the full denominator
$1/q_v$ loses at most the single term
$\lambda_{uv}q_u\le h$, while the remaining denominator is
still at least one.  Comparing logarithms therefore changes the
fixed-point equation by at most $h$.  Applying the same
contraction argument, now adding this error for $q$
to the error for the actual probabilities of being unmatched, gives
\[
 \|\log a^{G-u}-\log q|_{G-u}\|_\infty
 \le3(1+R)h.
\]
Finally, exact partition-function identities give
\[
 m_{uv}=\lambda_{uv}a_u^Ga_v^{G-u},
 \qquad z_{uv}=\lambda_{uv}q_uq_v.
\]
The sum of the two logarithmic errors is at most $K$, proving
(GM9) for edges of positive activity.  Edges with $z_e=0$ have
$m_e=0$, so the same inequalities hold for them.
\end{proof}

\paragraph{Rounding for nonnegative objectives.}
The following lemma compares a Gibbs matching with independent rounding for every nonnegative submodular objective. It allows negative marginals,
which appear when the matching rounded here is added to an earlier matching.

\begin{lemma}[Rounding small coordinates]\label{lem:ext-sparse}
For every $\xi>0$, there are constants $\gamma\in(0,1)$ and $p_\xi>0$ such that the following
holds for every $p\le p_\xi$. Let $z\ge0$ on a simple graph satisfy $z_e\le p$ and
$z(\delta(v))\le1$ for all edges and vertices, and let $N$ be drawn from the Gibbs distribution
with the activities (GM8) for $x=z$. Then
$\Ex{k(N)}\ge (1-\xi)F_k(z)$ for every nonnegative submodular function
$k$, including unnormalized functions.
\end{lemma}
\begin{proof}
Omit coordinates of zero activity. Write $m_i=\Pr(i\in N)$,
$m_*=\max_i m_i<1$, $\lambda_*=\max_i\lambda_i$, and
$D_h=\sqrt{\lambda_*/2}$. If there are no positive activities,
the claim holds with $N=\varnothing$.
For any set $A$, nonnegativity and submodularity imply
\begin{equation}\label{eq:ext-negative}
 \sum_{i\notin A}[-k(i\mid A)]_+\le k(A),
\end{equation}
by adjoining simultaneously all elements with negative marginal: submodularity bounds the change
by the sum of these negative marginals, and the resulting value is nonnegative.
Order the edges and independently draw a product set $R$ with
probabilities $m$. In the coordinate hybrid from $R$ to $N$, put
$L_i=k(i\mid N_{<i}\cup R_{>i})$ and $B_i=k(i\mid R_{>i})$.
The hybrid change at coordinate $i$ is $m_i(\Ex{L_i\mid i\in N}-\Ex{L_i})$.
For fixed $R_{>i}$, the function $[L_i]_+$ of the other coordinates of $N$ is nonnegative,
decreasing, and at most $[B_i]_+$, so (GM5) applies to it with this bound.
For the negative part keep only the possible loss upon
inclusion. Thus the total loss is at most
\[
 D_h\sum_i m_i\Ex{[B_i]_+}
   +\sum_i m_i\Ex{[-L_i]_+\mid i\in N}.
\]
The signed sum of the $m_i\Ex{B_i}$ telescopes to
$F_k(m)-k(\varnothing)$. On $i\notin R$,
$[-B_i]_+\le[-k(i\mid R)]_+$ by submodularity, so~\eqref{eq:ext-negative},
applied to $A=R$ after paying the factor $1/(1-m_i)$ for the event $i\notin R$,
bounds the negative part of this sum by
$m_* F_k(m)/(1-m_*)$. Consequently the first displayed loss
is at most $D_h F_k(m)/(1-m_*)$.

For the second loss, the injection $N\mapsto N\setminus\{i\}$
divides a Gibbs weight by $\lambda_i$ and leaves $L_i$ unchanged.
Hence $m_i\Ex{[-L_i]_+\mid i\in N}$ is at most
$\lambda_i\Ex{\mathbf1_{i\notin N}[-L_i]_+}$.
We may further restrict to $i\notin R$ at a cost of $1/(1-m_i)$,
since $R_i$ is independent of the integrand. On the resulting event,
$[-L_i]_+\le[-k(i\mid N\cup R)]_+$.
Summing and using~\eqref{eq:ext-negative} gives the bound
$\lambda_*\Ex{k(N\cup R)}/(1-m_*)$, which is at most
$\lambda_*(\Ex{k(N)}+F_k(m))/(1-m_*)$ by nonnegative
submodularity. Rearranging, we obtain
\[
 \Ex{k(N)}\ge
 \frac{1-(D_h+\lambda_*)/(1-m_*)}
      {1+\lambda_* /(1-m_*)}F_k(m).
\]
For a fixed $\gamma<1$,
the activities in (GM8) and the calibration (GM9) have
$\lambda_*\le h=O_\gamma(p)$ and $m_*\le e^Kp=O_\gamma(p)$.
Writing $\alpha_\gamma=\gamma e^{-K}$ with $K$ from (GM9), we have
$m\ge\alpha_\gamma z$. Couple $R_m$ to a superset of $R_{\alpha_\gamma z}$
by adding independent coordinates whose conditional inclusion
probabilities are at most $m_*$. By~\eqref{eq:ext-lovasz} and concavity
of $F_k$ along the ray from zero, together with $F_k(\mathbf0)=k(\varnothing)\ge0$,
$F_k(m)\ge(1-m_*)F_k(\alpha_\gamma z)\ge(1-m_*)\alpha_\gamma F_k(z)$.
Take $\gamma$ sufficiently close to one and then $p$ sufficiently
small.
\end{proof}

\subsubsection{Polynomial-time sampling from the Gibbs distribution}
\label{sec:gibbs-sampling-audit}
The small-coordinate lemma specifies a probability distribution by assigning a weight to every
matching. Computing its normalizing constant by summing over matchings would take too long.
Instead, a Markov chain updates a single stored edge at a time. We bound the number of
transitions and random bits needed for a given sampling accuracy, then translate this accuracy
into a loss in the value of the returned matching.
Let the stored graph have $n$ vertices and $m$ edges of positive activity.
Vertices incident to no edge of positive activity can be omitted; thus
the vertex arrays in this section use compressed identifiers only for
vertices incident to the stored edges.  If $m=0$, return the empty matching.
The all-matchings Markov chain of Jerrum and Sinclair~\cite{JS1989},
with the analysis of Sinclair~\cite{sinclair1992},
uses the following local transitions.  Choose an edge $e$ uniformly.
Delete it, if present, with probability $1/(1+\lambda_e)$;
insert it, if both endpoints are unmatched, with probability
$\lambda_e/(1+\lambda_e)$; or, if exactly one endpoint is matched
by an edge $h$, swap $h$ for $e$ with probability
$\lambda_e/(\lambda_e+\lambda_h)$.  Otherwise stay put.
Add a holding probability $1/2$ to make the chain lazy.
Its stationary distribution is the desired Gibbs distribution.
The canonical-path bound in Section 3(i) of that paper gives a
spectral gap at least $1/(8nm c_{\max}^2)$ for the lazy version,
where $c_{\max}=\max(1,\max_e\lambda_e)$.

In the present application $c_{\max}=1$ once $p$ is sufficiently
small.  Start the chain from the empty matching.  Its stationary
probability satisfies
\[
 \log\mu(\varnothing)^{-1}=\log Z
 \le\sum_e\log(1+\lambda_e)
 \le\sum_e\lambda_e\le nR/2.
\]
For a prescribed total variation distance $0<\delta<1$, let $k$
be the least integer with $2^k\ge1/\delta$, and take
\begin{equation}
 T_{\rm mix}=\left\lceil
 8nm c_{\max}^2\left(\frac{nR}{4}+k\right)
 \right\rceil.
 \tag{GS1}
\end{equation}
The standard spectral-gap bound for a lazy reversible chain gives
\[
 d_{\rm TV}(\mathcal L(M_{T_{\rm mix}}),\mu)
 \le\tfrac12\exp\!\left(\frac{nR}{4}
             -\frac{T_{\rm mix}}{8nm c_{\max}^2}\right)
 \le\delta/2.
\]
Thus (GS1) specifies the number of transitions using integer and rational
operations, with half the error allowance reserved for approximating the
transition probabilities.
The resulting running-time bound is polynomial for fixed accuracy parameters.
There is no dependence on an inverse minimum positive activity.

Each transition uses an indexed stored edge and a mate array
indexed by vertices.  Insertion, deletion, and a one-edge swap
update only constantly many mate entries.  Thus the sampler uses
$O(m+n)$ stored words, including the stored edges and their activities.
It uses no additional pass over the input stream and no value
oracle calls during its Markov-chain transitions.  An oracle
query is needed only to compare the resulting matching against
other candidate solutions.

For a fractional matching on a common rational grid, write
$x_e=n_e/Q$ and $\gamma=a/b$ in lowest terms.  Put
$N_v=\sum_{e\ni v}n_e\le Q$.  The activities in (GM8) are
\[
 \lambda_{uv}
 =\frac{abQn_{uv}}{(bQ-aN_u)(bQ-aN_v)}.
\]
The denominator factors are positive.  The grid denominator and
indices have polynomial bit length; every transition uses only a
fixed number of such quantities.  

Finite random bits supply the other half of the same allowance
$\delta$.  For the $T_{\rm mix}$ transitions in (GS1), choose a binary
grid satisfying
$2^b\ge2T_{\rm mix}(m+1)/\delta$.
Map a $b$-bit uniform integer into $m$ nearly equal index intervals
for the stored edge, and round the rational acceptance probability
down to the $2^{-b}$ grid.  The total variation distance between the exact and approximate
transition distributions is at most $(m+1)2^{-b}$ at each step; use an exact fair bit for the holding probability.
Coupling successive transitions bounds the accumulated total variation
distance by $\delta/2$.
This gives bounded worst-case polynomial running time, with no
unbounded rejection loop, and linear workspace.

\paragraph{Effect of approximate sampling on the objective.}
An ideal and an approximate sample can be coupled so that their disagreement probability equals the total variation distance. Multiplying this probability by an upper bound on the value of a feasible solution bounds the loss in expected value. Let
$B=\max\{f(\varnothing),\max_{e\in E}f(\{e\})\}$, and retain the empty set and a singleton
attaining the maximum as additional candidate solutions.  By submodularity, every set $M$ of
edges obeys
\[
 0\le f(M)\le f(\varnothing)+\sum_{e\in M}[f(\{e\})-f(\varnothing)]\le(|M|+1)B.
\]
Every matching has at most $n/2$ edges and every $b$-matching of the graph has at most $n^2$ edges.
Hence total variation distance at most $\delta_{\rm samp}$ changes the
expected objective by at most
\begin{equation}
 \delta_{\rm samp}(n^2+1)B.
 \tag{GS2}\label{eq:os-gs2}
\end{equation}
This bound uses the range on matchings; it does not require
bounding the value of the full stored set, which need not be a matching.

\subsection{Nonmonotone matching}
\label{sec:nm-two-layers}

We prove the result first for ordinary matching. The capacitated
construction in Section~\ref{sec:nm-direct-b} uses the same optimization and rounding
parameters. We use the charge of Lemma~\ref{lem:os-charge}, the signed comparison of
marginal values below, and the rounding of Lemma~\ref{lem:ext-sparse}. Here we use two
independent rounding layers and a fractional optimizer based on
a linear comparison with the retained optimum. The streaming
certificate uses separate coefficients for $G$ and $P$.

After the pass, we optimize over the retained edges and use the resulting
fractional solution to sample two Shearer matchings independently. We keep
a sampled copy if it precedes every conflicting copy in the priority order
and its estimated marginal gain against the earlier disjoint copies is
positive. We reserve every vertex touched by either sample, including the
endpoints of rejected copies. On the free vertices, we rescale and alter
the remaining fractional solution and use Gibbs rounding to complete the
matching. We repeat the rounding independently and include the empty set
and the best singleton in the final comparison.

\paragraph{Recovering the recorded value.}
Suppose a later choice $T$ already supplies value counted in an earlier weight. Keeping the
original weight might then credit this value twice. The next inequality bounds the total
overcount, even if $T$ was chosen using $S$. Here $p$ is the probability used to record the
original weights and $z_e$ is the probability assigned to $e$ in a new independent sample.
\begin{lemma}[Comparison of marginal values]\label{lem:os-history}
Suppose $0\le\widehat w_e\le w_e$ for every $e\in S$. For every set $T$ of edges and every
$0\le z\le p\mathbf1_S$, the function $k(A)=f(T\cup A)$ satisfies
\begin{equation}\label{eq:os-history}
 F_k(z)\ge f_0+g(T)+\widehat w\cdot z .
\end{equation}
\end{lemma}
\begin{proof}
Let $w_e^T=\Ex{f(e\mid T\cup R_p(S_{<e}))}$ for $e\in S$. If $e\notin T$, submodularity gives
$w_e^T\le w_e$. If $e\in T$, then $w_e^T=0\le\widehat w_e\le w_e$. For each
stored edge $a$, draw one independent uniform number $U_a\in[0,1]$. Include $a$ in the
$z$-sample if $U_a\le z_a$ and in the $p$-sample if $U_a\le p$. Since $z_a\le p$, the former is
a subset of the latter. Thus the expected marginal of $e$ on the earlier part of the $z$-sample,
with $T$ already present, is at least $w_e^T$. Telescoping in arrival order gives
\[
 F_k(z)-f(T)\ge\sum_e z_e w_e^T.
\]
Telescoping in arrival order, with and without $T$, gives the exact identity
\[
 p\sum_e(w_e-w_e^T)=[h_0-f_0]-[h(T)-f(T)]=f(T)-f_0-g(T).
\]
Since $z_e\le p$ and each difference $w_e-w_e^T$ is nonnegative,
\[
 \widehat w\cdot z-F_k(z)+f(T)
 \le\sum_e z_e(w_e-w_e^T)
 \le f(T)-f_0-g(T).
\]
Rearrange to obtain the claim.
\end{proof}
On an accurate transcript the hypothesis holds by~\eqref{eq:os-sf1}, because every stored edge
was accepted with a positive estimate.

\paragraph{The joint constraints and the linear certificate.}
Fix the rational $r\in(1/2,1)$ and the first-layer degree $D_0=r(1-r)<1/4$ of
Section~\ref{sec:nm-asymmetric-certificate}. Fix a degree $d>D_0$
as in that section and set
\[
 \theta_1=D_0/d,\qquad \theta_2=1-\theta_1,\qquad
 s=d-D_0.
\]
We use the rational lower bound $\gamma$ on priority-rounding
retention specified in Section~\ref{sec:nm-asymmetric-certificate}.
The coefficients needed from the linear certificate are
\[
 \beta=\frac{\gamma d}{(1+d/2)^2},\qquad
 \alpha=\beta(1+d/4).
\]
For a vector $Y$ on the retained edges let $\ell_v=Y(\delta(v))$.
Use one diffuse vector $x$ and the nonnegative packing region
\begin{equation}\label{eq:nm-two-packing}
 \ell_v\le d,\quad Y_e\le d,\qquad
 x(\delta(v))+B_v\ell_v\le A_v,\qquad
 \frac{x_{uv}}p+B_e(\ell_u+\ell_v)\le A_e .
\end{equation}
Here the constants $A_v,B_v,A_e,B_e$ are the same at all vertices
and edges, respectively. Put $\vartheta=\theta_1\theta_2$.
They are specified by two tangents to $Q(L)=1-L+\vartheta L^2$:
\begin{equation}\label{eq:nm-cap-tangents}
 A_v=1-\vartheta t_v^2,\quad B_v=1-2\vartheta t_v,\qquad
 A_e=1-\vartheta t_e^2,\quad B_e=1-2\vartheta t_e .
\end{equation}
We choose rational tangent points in
Section~\ref{sec:nm-asymmetric-certificate}.
In particular, the upper bounds on $x$ in~\eqref{eq:nm-two-packing}
are no greater than the corresponding values of $Q$.
Since $Q$ is convex, each tangent line lies below it, so $A_v-B_vL\le Q(L)$ and
$A_e-B_eL\le Q(L)$ for all $L$.
Define $\mathcal L(x)=\widehat w\cdot x$. For binary flags
$i_v=\mathbf1[v\in V(O)]$, let $W(O)$ be the maximum of $\mathcal L(x)$ over $x\ge0$ satisfying
\eqref{eq:nm-two-packing} with $\ell_v=d i_v$. Write
\[
 \chi_i=A_v-B_vdi\quad(i\in\{0,1\}),\qquad
 \chi_{il}=A_e-B_e d(i+l)\quad(i,l\in\{0,1\}),
\]
so that $W(O)=\max\{\mathcal L(x):x\ge0,\ x(\delta(v))\le\chi_{i_v},\ x_{uv}\le p\chi_{i_ui_v}\}$.
These capacities are positive for our parameters. The bound on $W(O)$ uses two
nonnegative, nondecreasing, bounded functions $H_0^\star,H_1^\star$ that vanish near zero, one for
vertices outside $V(O)$ and one for vertices in $V(O)$. With
$t_*=(1+pC_{\max})^{-1}$, they must satisfy the integral condition
\begin{equation}\label{eq:main-integral}
 \int_0^\infty H_i^\star(a)a^{-2}\,da\le t_*\qquad(i=0,1),
\end{equation}
and, for every interval $j$, every ratio $c\in\{c_{j-1},c_j\}$, all $a_1,a_2\ge0$, and all
$(i,l)\in\{0,1\}^2$, the local inequality
\begin{equation}\label{eq:nm-asymmetric-local}
 \chi_i A_j H_i^\star(a_1)+\chi_l B_j H_l^\star(a_2)
 +\chi_{il}(1-ca_1-(1-c)a_2)_+
 \ge \alpha+\beta[(1-i)A_j+(1-l)B_j].
\end{equation}
Here $c$ is the high endpoint's fraction of the potential sum, $A_j,B_j$ are the update rates
in its interval, $i$ is the flag of the high endpoint, and $l$ is the flag of the low endpoint.
The rates $A_j,B_j$ are those used by the streaming rule; in
Section~\ref{sec:nm-asymmetric-certificate} they are positive multiples of fixed reference
rates.

\begin{lemma}[Lower bound on $W(O)$]\label{lem:os-certificate}
Under~\eqref{eq:main-integral} and~\eqref{eq:nm-asymmetric-local}, every matching
$O\subseteq S$ satisfies
\begin{equation}\label{eq:nm-asymmetric-source}
 W(O)\ge\alpha G+\beta P .
\end{equation}
\end{lemma}
We fix arbitrary prices for the vertex constraints, check the inequality for one accepted edge,
and sum over the stream. The accumulated increases at each vertex telescope.
\begin{proof}
Fix $O$ and write $I_v=i_v$. Eliminating the dual variables for the coordinate bounds, the dual
of the linear program defining $W(O)$ has objective
\[
 \sum_v\chi_{I_v}\lambda_v+p\sum_{uv\in S}\chi_{I_uI_v}(\widehat w_{uv}-\lambda_u-\lambda_v)_+,
 \qquad\lambda\ge0 .
\]
By strong duality it suffices to show that this objective is at least $\alpha G+\beta P$ for
every $\lambda\ge0$. The vector $\lambda$ belongs only to this dual
argument; it is distinct from the streaming vertex potentials $\phi$.
For this fixed dual vector, assign vertex $v$ the auxiliary potential function
\[
 \Phi_v(\phi)=\chi_{I_v}\int_0^\phi
 H^\star_{I_v}\!\left(\frac{\lambda_v}{t_*s}\right)ds
 \quad(\lambda_v>0),
 \qquad \Phi_v(\phi)=0\quad(\lambda_v=0).
\]
The integrand at $s=0$ is its limiting value. These functions are
nondecreasing and initially zero. Substituting $a=\lambda_v/(t_*s)$ and
using~\eqref{eq:main-integral} gives the final bound
\[
 \Phi_v(\phi)
 \le\frac{\chi_{I_v}\lambda_v}{t_*}\int_0^\infty H^\star_{I_v}(a)a^{-2}\,da
 \le\chi_{I_v}\lambda_v .
\]
Thus the vertex part of the dual bounds the terminal values of the auxiliary potential functions.

Consider an accepted edge $e$ with endpoints $H,L$ labeled as in its update. During its ideal
update, the derivative of $\Phi_H+\Phi_L$ with respect to the update parameter is
\[
 \chi_{I_H}A_j H^\star_{I_H}\!\left(\frac{\lambda_H}{t_*\phi_H}\right)
 +\chi_{I_L}B_j H^\star_{I_L}\!\left(\frac{\lambda_L}{t_*\phi_L}\right).
\]
When both potentials are positive, set
$c=\phi_H/(\phi_H+\phi_L)$ and use the displayed two arguments
as $a_1,a_2$. At every point of the update,
$t_*(\phi_H+\phi_L)\le\widehat w_e$, as shown in Section~\ref{sec:joint-source-path}. Consequently
\[
 ca_1+(1-c)a_2=\frac{\lambda_H+\lambda_L}{t_*(\phi_H+\phi_L)}
              \ge\frac{\lambda_H+\lambda_L}{\widehat w_e}.
\]
Since the positive-part term decreases with its argument,~\eqref{eq:nm-asymmetric-local} implies
\[
 \frac{d}{ds}(\Phi_H+\Phi_L)
 \ge\alpha+\beta[(1-I_H)A_j+(1-I_L)B_j]
           -\chi_{I_HI_L}\frac{(\widehat w_e-\lambda_H-\lambda_L)_+}{\widehat w_e}.
\]
Checking only the endpoint ratios of an interval is enough: the potential terms do
not depend on $c$, and the positive-part term is minimized when its
affine argument in $c$ is largest, which occurs at an interval endpoint.
At an internal boundary, the next stage uses the interval on the left;
its endpoint inequality is among the conditions already checked.
Both ideal endpoint rates are strictly positive, so both potentials
are positive away from the initial point of each update. The functions $\Phi_v$ are Lipschitz
because $H_0^\star,H_1^\star$ are bounded, and the ideal paths are piecewise linear, so the
derivative inequality holds almost everywhere and may be integrated.
The flag $I_v$ is fixed throughout the stream, even when $v$ switches between the high and low
roles in successive updates.

Integrate over the update interval of length $p\widehat w_e$. The constant $\alpha$ contributes
$\alpha p\widehat w_e$, and the terms weighted by $\beta$ contribute $\beta$ times the ideal
increments at endpoints outside $V(O)$. Upward rounding of the vertex potentials cannot decrease
the values of the auxiliary potential functions. Summing over all accepted edges and using the
terminal bounds on $\Phi_v$ gives
\[
 \alpha G+\beta P
 \le\sum_v\chi_{I_v}\lambda_v+p\sum_{uv\in S}\chi_{I_uI_v}(\widehat w_{uv}-\lambda_u-\lambda_v)_+ .
\]
This holds for every dual vector, which proves the lemma.
\end{proof}
Section~\ref{sec:nm-asymmetric-certificate} gives the functions
$H_i^\star$, checks the integral condition, and verifies
\eqref{eq:nm-asymmetric-local} with a strict margin.

\paragraph{Fractional optimization by a linear comparison.}
The union of the two independent nonlinear layers, before removing
conflicts, has marginal
$m_e(Y_e)=1-(1-\theta_1Y_e)(1-\theta_2Y_e)$ on an ordinary edge.
This map satisfies $m_e(0)=0$ and $m'_e\ge1-m_e$ on $[0,d]$.
The capacitated analogue below satisfies the same inequalities.

Use a feasible state $(x,du)$ in
\eqref{eq:nm-two-packing}, so $u\in[0,1]^S$, and put $\bar c=1/d$.
The action uses nonlinear marginals
\[
 a_e=\frac{u_e}{\bar c+u_e}.
\]
Indeed $a_e=du_e/(1+du_e)\le1-e^{-du_e}\le m_e(du_e)$, where the last inequality follows from
$m_e(0)=0$ and $m_e'\ge1-m_e$. Thus we may round at the
unique $Y_e^*\in[0,du_e]$ with $m_e(Y_e^*)=a_e$. Decreasing the
nonlinear coordinates preserves the linear constraints.

Let $H=F_h$ be the multilinear extension of the nonnegative
submodular function $h$. We use the two coordinate chains of
Aggarwal and Lu~\cite{AggarwalLu26}. Order the edges by increasing
$\mu_e=u_e(1-u_e)/\bar c$. Start a lower chain at $\mathbf0$ and an
upper chain at $\mathbf1$. Process coordinates in that order,
moving each to $a_e$ in both chains. Write $\Delta^-_e$ and $\Delta^+_e$ for
the corresponding partial derivatives of $H$ on the lower and
upper chains before moving coordinate $e$. A partial derivative
of a multilinear extension does not depend on its own coordinate.
Let $q_e=(1-a_e)\Delta^-_e+a_e \Delta^+_e$. Then for every $o\in[0,1]^S$,
\begin{equation}\label{eq:nm-linear-comparison}
 H(o)+\bar cH(\mathbf0)
 \le \left(1+\bar c+\frac1{4\bar c}\right)H(a)
            +q\cdot(o-u).
\end{equation}
For completeness, moving $o$ to $a$ in the same coordinate order
gives a value decrease at coordinate $e$ of at most
$(1-a_e)o_e \Delta^-_e-a_e(1-o_e)\Delta^+_e$. This follows from the lower and
upper bounds $\Delta^+_e\le\partial_eH\le\Delta^-_e$ on the intermediate derivative, which hold by
submodularity because the intermediate point lies between the two chain points, and from the
identity
$o_e-a_e=(1-a_e)o_e-a_e(1-o_e)$. Summing and adding and subtracting
$q\cdot u$, the remaining terms are
$u_e(1-a_e)\Delta^-_e-a_e(1-u_e)\Delta^+_e$. The lower-chain terms sum to
$\bar c[H(a)-H(\mathbf0)]$ because $u_e(1-a_e)=\bar c a_e$.
The upper-chain terms are the changes in $H$ along that chain
weighted by $\mu_e$, since $a_e(1-u_e)=\mu_e(1-a_e)$.
These nondecreasing weights and $H\ge0$ give an upper bound of
$\max_e\mu_e\,H(a)\le H(a)/(4\bar c)$ by summation by parts.
Adding the terms proves~\eqref{eq:nm-linear-comparison}.

With $\bar c=1/d$, the coefficients defined above are
$\beta=\gamma/(1+\bar c+1/(4\bar c))$ and
$\alpha=\gamma-\beta\bar c=\beta(1+1/(4\bar c))$.
Consider successive feasible states of projected gradient ascent,
using the vector with linear function
\[
 (v_x,v_u)
     \longmapsto
 \mathcal L(v_x)+\beta q\cdot v_u
\]
at each state. The feasible region for $(x,u)$
is \eqref{eq:nm-two-packing} with $Y=du$.
These are linear payoffs for the ascent iterations. The usual
squared-distance projection inequality bounds the average
advantage of any one fixed comparator by an arbitrarily small
additive tolerance. Compare to an optimizer $x^O$ of $W(O)$ together
with $u=o=\mathbf1_O$; this pair is feasible. Multiply~\eqref{eq:nm-linear-comparison} by
$\beta$, note that $H(\mathbf1_O)=h(O)=h_0+g(O)$, and average over the states. Some state's
action has
\begin{equation}\label{eq:nm-two-flow}
 \mathcal L(x)+\gamma F_g(a)
 \ge W(O)+\beta g(O)-(\alpha-\beta)h_0
\end{equation}
up to the additive tolerance. The algorithm keeps the state with
the largest estimated left side and decodes $Y^*$ for that state.

\paragraph{Rounding in priority order.}
Independently draw Shearer matchings $T_1,T_2$ at the two layer
vectors. The expected $h$-value of the union is at least $F_h(a)$,
by the last assertion of Lemma~\ref{lem:nm-projected-shearer} (for ordinary matching every
fiber is a single copy).
The layer vectors $\theta_1Y^*$ and $\theta_2Y^*$ have fractional degrees at most
$D_0=r(1-r)$ and $s$, respectively. Since $s<1/4$, there is a rational $r'\in(1/2,1)$ with
$s\le r'(1-r')<1/4$, and the sampler of Section~\ref{sec:referee-shearer-sampler} applies to the
second layer with $r'$ in place of $r$.
Give copies in the first layer independent uniform times in
$[0,D_0]$ and those in the second independent uniform times in
$[0,s]$. An edge may survive only if its time is earlier than
the time of every other sampled copy incident to either endpoint.
Equalities have probability zero. In the capacitated case the
endpoints here are slots.

For a sampled copy $e$ at time $t$, let $w_e(t)$ be the positive
part of the $h$-marginal of its label against the labels of all
earlier sampled copies disjoint from its endpoints. Retain a
surviving copy if this score is positive. Write $T$ for the
projected output. The sum of all scores is at least
$h(\pi(T_1\cup T_2))-h_0$ by telescoping in time order and
diminishing returns. The sum of retained scores is at most $g(T)$,
since earlier retained copies are disjoint and therefore their labels
belong to the context used for each retained score. If a label has
several disjoint copies, a later copy has zero score once the label
is in its context. Here $\pi$ is the identity on original labels
for ordinary matching.

Fix a copy and its time $t$ conditional on being drawn in one
layer. Its conditional score has the same expected value in
either layer. Indeed, conditioning on a copy being drawn leaves
the Shearer law outside its closed neighborhood unchanged by
(RS3), and the other layer is independent. The expected score
is nonincreasing in $t$: in a coupling with the same sampled
copies and times, the context outside that neighborhood increases.

Given the exact set of earlier copies outside the neighborhood
in the opposite layer, the chance of having no earlier conflict
in that layer is at least $r(z)^2$, where
$r(z)=(1+\sqrt{1-4z})/2$ and $z=\min(t,s)$ for the time schedule
above. To see this, the earlier copies in the opposite layer have
the Shearer law with their layer probabilities multiplied by the
probability that their time precedes $t$. Condition on the
observed outside copies being present, which deletes their
endpoints, then on all other outside copies being absent. The
conditional probability that the remaining neighbors of $e$ are
also absent is $Z_H/Z_{H-\{u,v\}}$ for the resulting graph $H$
and endpoints $u,v$ of $e$. This ratio is at least $r(z)^2$
by applying the deletion recurrence (RS1) twice. During
$[0,s]$ the two earlier degree caps are both $t$; after $s$
only first-layer times occur and the opposite cap is $s$.
The conditioning makes the score independent of the remaining
test against opposite-layer conflicts in the sense that the
score is determined by the two outside contexts.

For every copy, the total time density from both layers, including
the probability of drawing the copy, is proportional to two on
$[0,s]$ and to one on $(s,D_0]$. The conditional mean score and
the lower bound on survival probability are both nonincreasing
in time. Their covariance under this time measure is
nonnegative, by averaging the product of differences over two
independent times. Thus the expected surviving score is at least
the expected score times
\begin{align*}
 \gamma_{\rm pr}
 &= 1-\frac{2J(s)+(D_0-s)k(s)}{d},
   \qquad k(s)=1-r(s)^2, \\
 J(s)&=\int_0^s k(z)\,dz
     =\frac{s+s^2}{2}-\frac{1-(1-4s)^{3/2}}{12}.
\end{align*}
Summing over copies and using the two telescoping bounds gives
$\Ex{g(T)}\ge\gamma(F_h(a)-h_0)=\gamma F_g(a)$ for the rational
lower bound $\gamma\le\gamma_{\rm pr}$ of Section~\ref{sec:nm-asymmetric-certificate}.
For this last inequality when $F_g(a)<0$, use $g(T)\ge0$, which
follows from retaining only positive scores.

\paragraph{Adding the diffuse matching.}
Reserve all vertices used by either layer,
even if some of its edges are subsequently dropped. Let $X_v$
indicate a free vertex
and put $p_v=\Ex{X_v}$, $q_{uv}=\Ex{X_uX_v}$. Write $\ell_v$ for the fractional degree of the
decoded vector $Y^*$; it is at most the fractional degree of $du$.
Independence between layers and the marginals of the Shearer distributions give
$p_v=(1-\theta_1\ell_v)(1-\theta_2\ell_v)=Q(\ell_v)$ and
$q_{uv}\ge(1-\theta_1 L)(1-\theta_2 L)=Q(L)\ge1-2d$ for
$L=\ell_u+\ell_v$, by the union bound within each layer.
Since $Q$ is decreasing on $[0,2d]$ and lies above its tangents, the constraints
\eqref{eq:nm-two-packing} give
$x(\delta(v))\le p_v$ and $a_{uv}:=x_{uv}/q_{uv}\le p$.
For the degree alteration use $Z_u=\sum_{uv\in S} a_{uv}X_v$
with mean $\mu_u$; this sum ignores whether $u$ itself is free.
If $X_v^j$ is the free indicator of $v$ in layer $j$, write $p_v^j=\Ex{X_v^j}$, so
$X_v=X_v^1 X_v^2$. Let $y^j=\theta_jY^*$ be the vector of layer $j$.
By~\eqref{eq:os-gj6},
$\operatorname{Cov}(X_v^j,X_w^j)\le y^j_{vw}p_v^j$ for
distinct vertices. Write $\Ex{X^j_vX^j_w}=p^j_vp^j_w+\kappa_j$. Expanding,
\[
 \operatorname{Cov}(X_v,X_w)=\kappa_1\Ex{X^2_vX^2_w}+p^1_vp^1_w\kappa_2
 \le y^1_{vw}p^1_vp^2_v+y^2_{vw}p^1_vp^2_v=(y^1_{vw}+y^2_{vw})p_v,
\]
where a negative $\kappa_j$ only decreases the middle expression.
Also $\operatorname{Var}(X_v)=p_v(1-p_v)\le d p_v$, since $1-p_v\le\ell_v\le d$.
Since the graph is simple, each neighbor $v$ of $u$ contributes one coefficient $a_{uv}\le p$.
The diagonal terms of $\operatorname{Var}(Z_u)$ are at most $pd\sum_va_{uv}p_v=pd\mu_u$, and the
off-diagonal terms are at most
$\sum_v a_{uv}p_v\sum_{w}a_{uw}(y^1_{vw}+y^2_{vw})\le pd\mu_u$, because the summed degrees of
the two layers are at most $d$. Hence
$\operatorname{Var}(Z_u)\le 2pd\mu_u\le p\mu_u$.
Finally $\Ex{X_u Z_u}=\sum_va_{uv}q_{uv}=x(\delta(u))\le p_u$. Thus
$p_u(\mu_u-1)\le-\operatorname{Cov}(X_u,Z_u)$, and Cauchy--Schwarz gives
\[
 p_u(\mu_u-1)\le
 \sqrt{p_u(1-p_u)\operatorname{Var}(Z_u)} .
\]
Since $1-p_u\le d<p_u$, this gives $(\mu_u-1)_+^2\le p\mu_u$, so $\mu_u\le1+2\sqrt p$ and
$\operatorname{Var}(Z_u)\le2p$ for $p\le1/16$.

For a constant $\varepsilon_A\in(0,1)$ with $2\sqrt p\le\varepsilon_A/2$, set
\[
 z_{uv}(T)=\frac{a_{uv}X_uX_v}{1+\varepsilon_A}
   \mathbf1_{Z_u\le1+\varepsilon_A}
   \mathbf1_{Z_v\le1+\varepsilon_A}.
\]
This vector is supported on edges with both endpoints free, has fractional degree at most
$Z_u/(1+\varepsilon_A)\le1$ at every vertex where it is positive, and satisfies $z_e(T)\le p$.
Chebyshev's inequality gives $\Pr(Z_u>1+\varepsilon_A)\le2p/(\varepsilon_A/2)^2=8p/\varepsilon_A^2$
at each of the two endpoints of an edge, so
\[
 \Ex{z_{uv}(T)}\ge\frac{a_{uv}}{1+\varepsilon_A}\Bigl(q_{uv}-\frac{16p}{\varepsilon_A^2}\Bigr)
 \ge\frac{x_{uv}}{1+\varepsilon_A}\Bigl(1-\frac{16p}{(1-2d)\varepsilon_A^2}\Bigr).
\]
No union bound over all vertices is needed. For any prescribed $\xi>0$, taking
$\varepsilon_A=\xi/2$ and $p$ sufficiently small gives $\Ex{z_e(T)}\ge(1-\xi)x_e$ for every
stored edge.

Round the altered diffuse vector by Lemma~\ref{lem:ext-sparse} with accuracy $\xi$ and the
objective $k(A)=f(T\cup A)$, and add the resulting matching to $T$; it avoids the reserved
vertices, so the union is a matching. Lemma~\ref{lem:os-history} applies to $z(T)$ for every
fixed $T$. Together with the priority
estimate $\Ex{g(T)}\ge\gamma F_g(a)$ and $\mathcal L(x)\le G$, which holds because
$x_e\le pA_e\le p$, it gives
\begin{equation}\label{eq:nm-two-combine}
 \Ex{f(M)}\ge(1-\xi)
 \left[f_0+\mathcal L(x)+\gamma F_g(a)-\xi G\right].
\end{equation}

\paragraph{Finishing the approximation and the finite algorithm.}
Combine~\eqref{eq:nm-two-flow} and~\eqref{eq:nm-asymmetric-source}.
In the ideal analysis $h_0=f_0+G$, and before rounding losses the bound inside
\eqref{eq:nm-two-combine} is at least
\[
 (1-\alpha+\beta) f_0+\beta[G+P+g(O)]
 \ge \beta[f_0+G+P+g(O)],
\]
because $\alpha\le1$.
The coefficient of $g(O)$ is the same throughout, even for
negative $g(O)$. By~\eqref{eq:ext-charge}, the last quantity is
at least $\beta(1-p)\OPT$. The strict slack in the checked
local inequalities allows $\xi G$ to be absorbed by choosing
a sufficiently small constant $\xi$. Indeed, every checked slack is at least $10^{-3}$
(Section~\ref{sec:nm-asymmetric-certificate}), so~\eqref{eq:nm-asymmetric-local} still holds
with $\alpha+\eta$ in place of $\alpha$ for $\eta=10^{-3}/2$. The proof of
Lemma~\ref{lem:os-certificate} then gives $W(O)\ge(\alpha+\eta)G+\beta P$, and the extra
$\eta G$ pays for $\xi G$ whenever $\xi\le\eta$. In the finite analysis, $h_0\le f_0+G+3\varepsilon_0\tau$
by Lemma~\ref{lem:os-charge}, and this replacement costs at most $3\varepsilon_0\tau$ more, since
$0\le\alpha-\beta\le1$.

The finite streaming implementation of Section~\ref{sec:os-select} applies with the rescaled
rates, and Lemma~\ref{lem:os-charge} replaces the ideal charge with additive error
$6\varepsilon_0\tau$ and $h_0$ by $f_0+G$ with error $3\varepsilon_0\tau$.
For the postprocessing, scale the $x$ coordinates by $pA_e$
so the feasible region lies in a unit cube and the normalized
packing rows are in $[0,1]$. The $u$ coordinates already lie in $[0,1]$.
Dividing the linear payoff by the singleton scale bounds its
coordinates by a polynomial in $n$. Estimate each $\Delta^-_e$ or $\Delta^+_e$ by product-sample
marginal queries at its corresponding chain prefix. The action's value is estimated by product sampling
from $a$. All quantities are bounded by a polynomial times the
singleton scale, so polynomially many queries and a union bound
give inverse-polynomial additive errors simultaneously, including
when the queries depend on prior estimates.

We detail the projection implementation to account for space.
Let $K$ be the normalized packing region and $z_t$ the current
feasible state. With step size $\eta$, project
$z_t+\eta\widehat g_t$ to $K$, where $\widehat g_t$ is the vector of
normalized estimated payoff coefficients. Approximate this projection
by minimizing the squared distance on $K$ with conditional gradient
steps. Each step uses the linear packing oracle of
Section~\ref{sec:linear-space-positive-packing}. After the normalization above, the packing rows are, for every vertex $v$ and stored
edge $e=uv$,
\[
 \sum_{e'\ni v}u_{e'}\le1,\qquad
 \sum_{e'\ni v}\frac{pA_{e}}{A_v}t_{e'}+\frac{B_vd}{A_v}\sum_{e'\ni v}u_{e'}\le1,\qquad
 t_e+\frac{B_ed}{A_e}\Bigl(\sum_{e'\ni u}u_{e'}+\sum_{e'\ni v}u_{e'}\Bigr)\le1,
\]
together with the box $0\le t,u\le\mathbf1$, where $x_e=pA_et_e$. All coefficients lie in
$[0,1]$ for our parameters. Both matrix products reduce to the vertex sums
$\sum_{e'\ni v}t_{e'}$, $\sum_{e'\ni v}u_{e'}$, and, for the transpose, the sums of the edge-row
prices at each vertex; each is computed by one scan of the stored edges. Thus no dense matrix is
stored, and each product takes $O(|S|+|V(S)|)$ operations and words. A direction
can set every coordinate with a negative objective coefficient
to zero because $K$ is downward closed.
Round each new state downward on a fixed dyadic grid to keep it
feasible. If the fixed step is $\lambda$, the projection objective
gap after one step is at most $(1-\lambda)$ times the old gap
plus $O(\lambda^2\operatorname{diam}(K)^2)$, the linear oracle
error times $\lambda$, and the grid error times a polynomial.
The inequality follows from the quadratic expansion of the distance
function. Taking $\lambda$ and all errors inverse-polynomial and
iterating polynomially many times gives any prescribed
inverse-polynomial objective error. Strong convexity then gives
inverse-polynomial Euclidean error in the projection.
For the outer iterations the squared-distance projection
inequality gives average regret at most
\[
 \frac{\operatorname{diam}(K)^2}{2\eta T}
 +\frac{\eta L^2}{2}
 +O\left(\frac{\operatorname{diam}(K)\epsilon_{\rm proj}}{\eta}
          +\operatorname{diam}(K)\epsilon_{\rm grad}\right)
\]
after $T$ steps, where $L$ bounds the norm of the estimated vector
and $\epsilon_{\rm proj},\epsilon_{\rm grad}$ bound the respective
Euclidean errors. Choose $T$ polynomially large, $\eta$ proportional
to $T^{-1/2}/L$, and the errors polynomially small. State vectors,
gradients, and projection iterates use linear working space and
grid indices of logarithmic bit length. If packing coefficients
are rounded upward because of capacities, the comparator may be
scaled down as in the capacitated proof, losing only an
inverse-polynomial additive amount.

The action probabilities can be decoded using binary search on
a common grid because $m_e'$ is bounded below by $1-d$ and above
by one. In the capacitated case use lower and upper evaluations
of the probability polynomial. Round the decoded value downward,
so it remains at most $du_e$; the error in $H$ is controlled by
the same derivative bound. Keeping the best estimated action
introduces only another additive estimation loss.

For priority rounding, sample times on a common dyadic grid.
Coupling to continuous times changes the ordering only if two
times share a grid cell. There are polynomially many potential
copies and the time densities are constant, so inverse-polynomial
precision makes this error arbitrarily small. Estimate the score
marginals to inverse-polynomial additive accuracy relative to the
guess. Keeping surviving copies with positive estimated score
can lose at most the marginal error per copy, by the same
diminishing returns comparison. A separate inverse-polynomial
failure allowance covers inaccurate estimates within a trial.
Feasible values are polynomially bounded relative to $B$, so
all these errors can be made arbitrarily small relative to $B$.
\paragraph{Expectation and amplification.}
Finish the streaming computations and the fractional optimization before drawing
the random choices used for rounding. Conditional on any execution in
which all estimates are accurate, which has probability at least $1-\omega$, the preceding bounds
show that a rounding trial for the guess $B\le\tau<2B$ has conditional expected value at least
$\Theta\beta\OPT-C_0\varepsilon_0B$, where $\Theta=(1-\xi)^2(1-p)$ and $C_0$ is an absolute
constant collecting the additive errors of Lemma~\ref{lem:os-charge}, the optimization and
estimation tolerances, and the sampling errors (each made at most $\varepsilon_0B$ by the
choices above and~\eqref{eq:os-gs2}).
Compare all candidate solutions, the empty set, and the best singleton by flooring
their $f$-values on the $\varepsilon_0B/2$ grid. This costs
at most $\varepsilon_0B/2$ against the best true candidate. The empty set and the
best singleton are candidates, so the returned value is always at least $B$.
Let $Y$ be its conditional expectation over the rounding randomness. Then
\[
 Y\ge B,\qquad Y+(C_0+1)\varepsilon_0 B\ge\Theta\beta\OPT,
\]
so $(1+(C_0+1)\varepsilon_0)Y\ge\Theta\beta\OPT$.
Thus keeping the empty set and one singleton converts the entire additive error budget
into a multiplicative loss. Taking $\omega=\varepsilon_0$ and averaging gives
\[
 \Ex{f(M)}\ge\frac{(1-\varepsilon_0)\Theta\beta}{1+(C_0+1)\varepsilon_0}\OPT .
\]
Since $1/\beta<4.726494$ (Section~\ref{sec:nm-asymmetric-certificate}), fixed sufficiently small
constants $\xi,p,\varepsilon_0$ make this at least $\OPT/4.7265$.

For high probability choose the failure probability for the estimates
$\omega=\min\{\varepsilon_0,\delta/2\}$ with $\delta=n^{-c}$.
Conditional on each execution with accurate estimates, repeat the
rounding steps independently. A trial whose value is replaced by the maximum of its value and
$B$ lies in $[0,\OPT]$ and has conditional expectation at least $\OPT/R_0$ for $R_0=4.7265$.
For $R_1=4.7268$, its probability of reaching $\OPT/R_1$ is therefore at least
$(R_1-R_0)/(R_0(R_1-1))>0$. Repeat a fixed constant times $\log(2/\delta)$ trials and keep the
best candidate on the comparison grid; the grid loses at most $\varepsilon_0\OPT/2$, and
$1/R_1-\varepsilon_0/2\ge1/\NMFactor$ for small $\varepsilon_0$. The total failure probability is
at most $\delta$. All trials reuse the same stored sets and fractional vectors and are processed
sequentially, so no extra stream pass or asymptotic space is required.

\subsection{Nonmonotone \texorpdfstring{$b$}{b}-matching}
\label{sec:nm-direct-b}

We first establish that projecting a Shearer matching to edge labels
preserves its submodular comparison at the \emph{projected}
marginals. This will let us use several copies of a stored edge
while evaluating the objective only on original edges.

Here a Shearer distribution is the distribution $\mu_x$ of
Section~\ref{sec:referee-shearer-sampler} on a simple graph, with all fractional degrees at most
some $r(1-r)<1/4$; its coordinates are edges, and two coordinates conflict when they share a
vertex. The union of independent Shearer matchings on several graphs is the Shearer matching on
their disjoint union.

\begin{lemma}[Shearer comparison after projection]\label{lem:nm-projected-shearer}
Let $M$ have a Shearer distribution, and partition its coordinates into fibers with distinct
labels. Let $\pi(M)$ be the set of labels with some coordinate in $M$,
and put $m_e=\Prb(e\in\pi(M))$. Then every submodular function $h$ on
the labels satisfies
\[
 \Ex{h(\pi(M))}\ge F_h(m).
\]
The same conclusion holds for the union of the label projections of
independent Shearer matchings.
\end{lemma}
\begin{proof}
Use $\preceq$ for stochastic domination with respect to set
inclusion. For any set of forbidden coordinates $B$ and a coordinate
$i\notin B$, we claim that, on the other coordinates outside $B$,
\[
 \mathcal L(M\mid B\cap M=\varnothing,\ i\in M)
 \preceq \mathcal L(M\mid B\cap M=\varnothing)
 \preceq \mathcal L(M\mid B\cap M=\varnothing,\ i\notin M).
\]
The restriction to those other coordinates is implicit. We omit
zero-marginal coordinates, and all absence events used here have
positive probability.

Induct on $|B|$. By the Shearer inclusion moments (RS3),
conditioning on $i\in M$ leaves the unconditioned law outside
$N[i]$ and removes all neighbors $N(i)$ of $i$ in the conflict
graph. After imposing $B\cap M=\varnothing$, the retained part
outside $N[i]$ therefore has the law of the unconditioned sample
restricted outside $N[i]$, conditioned only on the absence of
$B'=B\setminus N(i)$. If $B'=B$, this is obtained by deletion
from the law conditioned on the absence of $B$. If $B'\ne B$,
forbid the coordinates of $B\setminus B'$ one at a time. At each
step the conditioning set has size smaller than $|B|$, so the
inductive claim shows that this can only increase the law on
coordinates outside $B\cup N[i]$. After reinserting the
coordinates in $N(i)\setminus B$, which are zero in the law with
$i$ included, this proves the first comparison in either case.
The second comparison then follows because the middle law is
a mixture of the laws with $i$ included and excluded. This
also covers $B=\varnothing$.

Fix a label $e$ and order its fiber. Conditional on $e\in\pi(M)$,
disintegrate by the first selected coordinate $i$ in that order.
This specifies that the earlier coordinates of the fiber are absent
and $i$ is present. The claim shows that, on the other fibers, this
law is dominated by conditioning only on the earlier absences.
Forbidding the rest of the fiber one coordinate at a time can only
increase the law on those other fibers. Hence the law conditioned
on $e\in\pi(M)$ is dominated on other labels by the law conditioned
on $e\notin\pi(M)$. A coordinate hybrid from the independent
Bernoulli sample at marginals $m$ to $\pi(M)$ now proves the
inequality. In each hybrid step, conditioning the projected
prefix on inclusion of the current label decreases the prefix
and thereby increases the current marginal of $h$ by submodularity.
The independent suffix is the same in both terms. For the last
assertion, the independent Shearer matchings together are the
Shearer distribution on the disjoint union of their conflict
graphs. Group the copies of each label across all layers.
\end{proof}

\paragraph{Streaming on slots.}
Discard edges with a zero-capacity endpoint and cap each other
capacity at $n-1$. Give vertex $v$ slots $1,\ldots,b_v$, initially
with zero potentials. On arrival of $e=uv$, find the slot of least
potential at each endpoint with ties broken by index. Run the same
streaming test and update on these two slots. Upon acceptance store
one copy, called the assigned copy of $e$, with its original label
and weight. The history sample includes each retained original
edge independently with probability $p$. In particular, its
ground set is the set $S$ of original labels, with each label
appearing once. Slots without positive potentials are implicit and
the smallest unused index can be found by a scan.

For a $b$-matching of original edges, let $O$ consist of its
retained labels and put $I_v=|O\cap\delta(v)|/b_v$. Let
$\psi_{v,a}$ be the cumulative ideal increment to slot $(v,a)$.
In the comparison with a fixed optimal $b$-matching, each
unretained optimum edge at $v$ is charged at most the final
minimum slot potential there, apart from the streaming
allowances. There are at most $b_v-|O\cap\delta(v)|$ such
incidences. The minimum is at most the average of the slot
potentials, so the charge to ideal increments is at most
\[
 P_b(O)=\sum_v(1-I_v)\sum_{a=1}^{b_v}\psi_{v,a}.
\]
The augmentation argument from
Section~\ref{sec:ext-nonmonotone}, with the potentials replaced by slot potentials, thus gives
$(1-p)\OPT\le f_0+G+P_b(O)+g(O)$, up to its finite additive
allowance.

Define $W^b(O)$ as the optimum of $\mathcal L$ on assigned
copies when the load at each slot of $v$ is $dI_v$ in
\eqref{eq:nm-two-packing}.
At each vertex independently inject the incidences of $O$ into
its slots uniformly. For every resulting injection, the source
certificate applies with the binary flags given by the occupied
slots. Its local inequality~\eqref{eq:nm-asymmetric-local}
depends only on these flags and on the updates of the assigned
copies, so the injection need not agree with the assigned
copies of $O$. Averaging the comparator vectors over the injections gives
the affine bounds defining $W^b(O)$.
The average of the unoccupied-slot potential charge is $P_b(O)$.
Consequently $W^b(O)\ge\alpha G+\beta P_b(O)$, with the same
slack in the $G$ coefficient as in the ordinary comparison.

\paragraph{The fractional solution and its projected probabilities.}
Use the diffuse vector on assigned copies and $Y$ on the
original labels, with total degree bound $d$ for the two layers.
The load of each slot of $v$ is
$\ell_v(Y)=\sum_{e\ni v}Y_e/b_v$. In the joint packing constraints,
use these loads in place of the ordinary vertex loads. Also impose
$Y_e\le d$. The comparator uses $d\mathbf1_O$ on the labels and
the linear comparison vector on the assigned copies. The load of
$d\mathbf1_O$ at each slot of $v$ is $dI_v$. Thus the same
comparison of degree and coordinate bounds as in ordinary matching
applies with the averaged flags $I_v$.

The two independent Shearer layers use proportions $\theta_j$ of
$Y$, with $\theta_1+\theta_2=1$. For $e=uv$ put $a=b_u$, $b=b_v$.
In layer $j$, every pair of slots over $e$ has marginal
$\theta_jY_e/(ab)$. Thus the slot-degree bound of the layer is
at most $\theta_j d$. Write
\[
 Z_{a,b}(s)=\sum_{k=0}^{\min(a,b)}
       (-1)^k\binom ak\binom bk k!s^k .
\]
The probability of no $e$-copy in layer $j$ is
$Z_{a,b}(\theta_jY_e/(ab))$ by (RS3) and inclusion--exclusion.
For the projection of the union before removing conflicts, the
marginal of $e$ is consequently
\[
 m_e(Y_e)=1-\prod_{j=1}^2 Z_{a,b}(\theta_jY_e/(ab)).
\]
The derivative of $Z_{a,b}(Y/(ab))$ with respect to $Y$ is
$-Z_{a-1,b-1}(Y/(ab))$, by the sum formula or by deleting the
endpoints of a copy. Under the Shearer law, the probability of
avoiding the full fiber is at most the probability of avoiding
only the copies disjoint from this pair of endpoints. The product
rule thus gives $m_e'(Y_e)\ge 1-m_e(Y_e)\ge1-d$.
It also gives $|m'_e|,|m''_e|\le1$, as the corresponding
avoidance probabilities lie in $[0,1]$ and
$\sum_j\theta_j=1$.

Consequently the same decoding step finds the layer mass
$Y^*_e\le du_e$ for each label whose union marginal is
$a_e=u_e/(1/d+u_e)$. By Lemma~\ref{lem:nm-projected-shearer},
the unaltered union of the label projections has the required
comparison to its independent multilinear value.

\paragraph{Reserving slots for the linear term.}
Reserve all slots occupied in either layer. The resulting
slot matching projects to a $b$-matching. A label
can occur in both layers or in several disjoint copies in a
layer, and projection counts it only once. In the diffuse step
there is exactly one assigned copy per original label. Hence
for each fixed projected first-stage set $T$, the objective on
the diffuse support is $U\mapsto f(T\cup\pi(U))$, a nonnegative
submodular function. The history inequality applies to the
same original labels even if $T$ intersects this support.

Each layer's matching is on a simple graph of slots with the
same degree bound as in ordinary matching. Thus the conflict
bound, the product occupancy bounds, and the alteration apply
with the slots as vertices. The signed Gibbs step uses only
the assigned copies and the projected objective above.

\paragraph{Finite implementation.}
The complete slot graph is implicit throughout. Its edges can
be enumerated in original-edge order and then slot-pair order.
In the Shearer sampler the current rejection graph consists
of the edges earlier in this order whose endpoints are unused
by the current partial matching. A prefix index, the list of
matched slots, and the recursion's exclusion stack therefore
replace a materialized rejection graph. At most $n^2|S|$
implicit edges need scanning in any one layer. If the partial
matching reaches a cap $K$, abort the sample. The inclusion
moments give
\[
 \Prb(|T^j|\ge K)\le
 \frac{(\sum_e\theta_jY_e)^K}{K!}
 \le \left(\frac{\mathrm e\,d|S|}{K}\right)^K .
\]
A cap $K=O(|S|+\log(1/\delta))$ bounds this event by any
prescribed $\delta>0$. Independently truncate every
$\operatorname{Coin}$ call as in (RS7) and use a union bound
over the polynomial number of implicit edges. This maintains
a worst-case recursion stack of $O(\log((n+1)/\delta))$ words.
Neighbor choices use dyadic probabilities obtained by scanning
the incident waiting copies, rounding each probability
downward, and reserving the residual probability for a null
choice. With inverse-polynomial grid width, the sum of
per-choice errors over all implicit scans and truncated calls
is at most $\delta$ after adjusting the polynomial precision.
Consequently each approximate sample has arbitrarily small
inverse-polynomial total variation error and uses
$O(|S|+\log((n+1)/\delta))$ words on every transcript.

The other postprocessing steps also require no dense slot
arrays. Store $Y$ by label and $x$ by assigned copy. For example,
when $i$ is a slot of $u$ and $k$ is a slot of $v\ne u$,
the common-neighbor term for layer $j$ in~\eqref{eq:os-gj2} equals
\[
 t^j_{ik}=\frac{\theta_j^2}{b_ub_v}
        \sum_{w\ne u,v}\frac{Y_{uw}Y_{vw}}{b_w},
\]
with zero coordinates for absent original edges. This and the
individual slot loads can be computed by scans of the retained
labels. Compute upper approximations of the pair-availability
denominators $q_{ik}$ on an inverse-polynomial grid and round
the corresponding diffuse coordinate divided by $q_{ik}$
conservatively downward. Since the exact denominators are at least
$1-2d$ and the approximations can be made arbitrarily close, this preserves the cap $p$ and
changes the weighted alteration bound by arbitrarily small
additive error relative to the active guess. Only slots
incident to assigned copies need the alteration load array.

The packing matrix has $O(|S|+1)$ rows and columns after
discarding rows for unassigned slots that repeat identical
original-vertex degree bounds. Its coefficients involving
$b_v^{-1}$ need not share an exact polynomial-size denominator.
Round positive coefficients upwards on a common
inverse-polynomial dyadic grid. With $N$ columns and entry
error $\epsilon_{\rm row}$, dividing any feasible vector by
$1+N\epsilon_{\rm row}$ makes it feasible for the rounded matrix
after normalization of the rows. This changes its linear payoff
by at most an inverse-polynomial additive amount when
$\epsilon_{\rm row}$ is sufficiently small. The avoidance
polynomials and their derivatives can be estimated on the
same type of grid. Successive unsigned terms in $Z_{a,b}(s)$
satisfy the recurrence
$T_{k+1}=T_k(a-k)(b-k)s/(k+1)$, starting from $T_0=1$, and
are bounded by $d^k/k!$ for all needed parameters.
The derivative lower bound $m'_e\ge1-d$ ensures that fixed-grid
evaluations give the desired accuracy in the decoding step.
Projection and all oracle estimates operate on the original
labels and assigned copies.

Finally, each slot stores $O(\log n)$ assigned incidences per
guess by the potential-growth bound. If $K^*$ is a
maximum-cardinality original $b$-matching, every edge outside
$K^*$ meets a vertex saturated by $K^*$, and those vertices
have at most $2\nu_b$ slots in total. The stored labels outside
$K^*$ charge to these slots, while at most $\nu_b$ stored
labels lie in $K^*$. This gives $O((\nu_b+1)\log n)$ words
per guess, deterministically. Using $n^2$ as an upper bound
on the virtual vertex count in the guessing and precision
schedules leaves $O((\nu_b+1)\log^2 n)$ total space.
Every remaining singleton and the empty set are feasible,
and all feasible values are at most $(n^2+1)B$, so the
finite errors are absorbed by the same singleton scale.
There is no new randomness in streaming beyond the estimates.
The independent final rounding trials and probability
amplification therefore use the same space as in ordinary
matching.

\subsection{Exact verification of the nonmonotone factor}
\label{sec:nm-asymmetric-certificate}

The reference rates $A_j,B_j$, the $27648$ ratio intervals, and the first-layer degree are those
in the ancillary file \texttt{nonmonotone\_rates.json}:
\[
 r=\frac{128882864927}{250000000000},\qquad
 D_0=r(1-r)=\frac{15609923359958673284671}{62500000000000000000000}<\frac14 .
\]
Every number in the file is an exact integer or rational fraction stored as a string; an
internal boundary belongs to the interval on its left, and the first interval also contains
$1/2$. In Section~\ref{sec:nm-two-layers} use $d=\NMDegree$,
$t_v=\NMVertexTangent\,d$ and $t_e=\NMEdgeTangent\,d$.
Both layer degrees $D_0$ and $d-D_0$ are strictly below $1/4$.
To certify a lower bound on $\gamma_{\rm pr}$, set $\Delta=1-4s$
and enclose $\sqrt{\Delta}$ between adjacent multiples $\varrho_-,\varrho_+$
of $10^{-12}$ using integer square root. In the priority-rounding loss
$k(s)=\tfrac12+s-\sqrt{\Delta}/2$, use $\varrho_-$; in its integral
$J(s)=(s+s^2)/2-(1-\Delta\sqrt{\Delta})/12$, use $\varrho_+$.
This gives the rational upper bounds
\[
 k_+=\tfrac12+s-\varrho_-/2,\qquad
 J_+=(s+s^2)/2-(1-\Delta \varrho_+)/12.
\]
Since $0<s\le D_0$, the retention coefficient
$\gamma=1-[2J_++(D_0-s)k_+]/d$ satisfies
$\gamma\le\gamma_{\rm pr}$.

The ancillary file \texttt{nonmonotone\_profiles.json} gives the
rational knot positions and heights of $H_0^\star,H_1^\star$
and a table of 64 positive rational rate multipliers.
Number the original rate intervals from $0$ to $k-1$.
On interval $j$, multiply both rates by the table entry
of index $\lfloor 64j/k\rfloor$. Multiplying both by a
positive number preserves~\eqref{eq:source-drift}.

The ancillary driver \texttt{check\_nonmonotone.py} and its C++ checker
verify the local inequalities, the integrals, and the ratio; the driver also checks
\eqref{eq:source-drift} for the reference rates and $D_0=r(1-r)$. They are described at the end
of this section.

The driver verifies that both integrals
$\int_0^\infty H_i^\star(a)a^{-2}\,da$ are at most $0.999990001$.
On each affine segment the integral equals a rational contribution
and a nonnegative slope times a logarithm of a ratio of knots.
The driver bounds this logarithm above using the series for
$2\operatorname{arctanh}((z-1)/(z+1))$ with the geometric
tail bound, after reducing the ratio to $[1,2]$.
Choosing $p$ sufficiently small therefore gives
\eqref{eq:main-integral} under the new rates.

The check of the local inequalities uses a grid of denominator
$10^8$.
\begin{enumerate}
\item For the local check, drop knots beyond $1000$. Round remaining
knot positions up and heights down, interpolate linearly, and extend
the last retained height constantly. These modified
profiles are pointwise lower bounds on the true profiles, as
the corresponding point in the original affine segment has the
same interpolation fraction and lies weakly to the left.
The driver checks that the rounded knots are strictly increasing.
\item For each rate interval separately, round all left-side
coefficients down and the rates on the right up. Round the
enclosing endpoints of the ratio interval outwards. For fixed
$a_1,a_2$, the positive part is monotone as a function of the endpoint
ratio, so the minimum over the enlarged interval occurs at an
endpoint. The right-side constants $\alpha,\beta$ are rational
and are rounded up on the same grid.
\item In the retained rectangle, check the horizontal and vertical
grid vertices at or below the line $ca_1+(1-c)a_2=1$ and the
intersections of the line with the grid. The expression is affine
on each such cell, and above the line it is coordinatewise
nondecreasing. The checker uses prefix minima for the grid
vertices and rounds the interpolated heights at line intersections
down. Outside the rectangle the single last height of either
profile suffices by itself, as checked separately.
\end{enumerate}
The checker subtracts an upper bound on the right side
of~\eqref{eq:nm-asymmetric-local} from each local lower bound,
using integer units of $10^{-24}$. In order
$(0,0),(0,1),(1,0),(1,1)$, the lower slack bounds are at least
\[
 10^{-6}\NMSlacks.
\]
With the two-sided square-root enclosure above, the driver verifies
$1/\beta<4.726494<\NMFactor$, leaving a strict margin for the finite losses.

\paragraph{Reproducing the verification.}
The ancillary directory contains the following files.
\begin{itemize}
\item \texttt{check\_nonmonotone.py}: the driver;
\item \texttt{check\_nonmonotone.cpp}: the checker of the local inequalities;
\item \texttt{nonmonotone\_rates.json}: the reference rates, the ratio boundaries, $r$, and $D_0$;
\item \texttt{nonmonotone\_profiles.json}: the profiles $H_0^\star,H_1^\star$ and the multipliers;
\item \texttt{README\_nonmonotone.txt}: a short description.
\end{itemize}
With Python~3 and a C++17 compiler (\texttt{g++}), the command
\begin{verbatim}
python3 check_nonmonotone.py
\end{verbatim}
run in the directory containing these files checks \eqref{eq:source-drift} on all $27648$
intervals, the identity $D_0=r(1-r)$, both integral bounds, the four endpoint cases of
\eqref{eq:nm-asymmetric-local} with the slack bounds displayed above, and $1/\beta<4.726494$.
It takes a few seconds. The checks are exact rational or integer computations.

\section{Dynamic hypergraph matching and b-matching}\label{sec:old-dynamic}

This section proves the dynamic parts of Theorem~\ref{thm:extensions}: a
$(3+2\sqrt2+\varepsilon)$-approximation for fully dynamic monotone submodular
$b$-matching and a $(p+1+2\sqrt p+\varepsilon)$-approximation for fully dynamic
monotone submodular matching in hypergraphs with edges of size at most $p$. Both
follow from one algorithm for a common generalization, which we call capacitated
hypergraph matching. The algorithm is a dynamic version of the primal-dual streaming
algorithm of Levin and Wajc~\cite{LW}. It shares delayed deletion, hierarchical
filtering, buffered insertion, and parallel numerical guesses with the dynamic
algorithm of Banihashem et al.~\cite{DynamicMSM}, but it uses a different acceptance
process and a different witness for the approximation.

\paragraph{Roadmap.}
Section~\ref{sec:od-certificates} defines the historical acceptance process and proves
two certificates: an upper bound on the optimum in terms of the total accepted gain
$W$, and a feasible solution whose value is at least the gain $G$ of the accepted
elements that are still present. The rest of the section maintains such a history
under insertions and deletions so that $\Ex{G}$ is close to $\Ex{W}$ and few value
queries are made. Section~\ref{sec:od-filtering} shows how to filter candidates using
numerical upper bounds on historical marginals, without querying deleted elements.
Section~\ref{sec:od-batch} accepts the candidates of one layer in randomly ordered
batches whose expected loss under a fixed set of deletions is small.
Section~\ref{sec:od-hierarchy} organizes the layers into a hierarchy with
reconstruction triggers, and Section~\ref{sec:od-queries} bounds the number of
queries. Section~\ref{sec:od-proof} removes the dependence on the numerical range of
$f$ and proves the theorems.

\subsection{Model and results}\label{sec:od-model}

Let $V$ be a fixed set of $n$ vertices, let $p\ge1$ be a fixed integer, and let
$b:V\to\{1,2,\dots\}$ be fixed vertex capacities. A \emph{possible element} is a
nonempty set $e\subseteq V$ with $|e|\le p$. A set of possible elements is
\emph{feasible} if every vertex $v$ lies in at most $b_v$ of its members. Hypergraph
matching is the case $b\equiv1$, and $b$-matching in a simple graph is the case
$p=2$ in which every element has exactly two vertices. Let $f$ be a nonnegative
monotone submodular function on the set of possible elements.

At each time $t$ the input is a set $E_t$ of possible elements, so the hypergraph is
simple. It is initially empty, and each update inserts one possible element not in
$E_t$ or deletes one member of $E_t$. Write
$\OPT_t=\max\{f(S):S\subseteq E_t\text{ feasible}\}$.

\paragraph{Adversary.}
The adversary is oblivious: it fixes the update sequence before the algorithm draws
any random bits. Guarantees are stated at every fixed time $t$, with expectations
over the algorithm's random choices.

\paragraph{Value-oracle access.}
The algorithm learns about $f$ by specifying a set $A\subseteq E_t$ of elements present
at the current time and receiving $f(A)$. We call such queries \emph{active-only}. We
count value queries. Potentials, scores, and oracle answers are stored as arithmetic
words, as in the value-oracle arithmetic model; we do not bound the bit length of an
arbitrary real oracle value. The approximation guarantee concerns a matching that the
algorithm maintains implicitly. Reporting it requires no value queries.

Throughout, $\Lambda=\log((n+2)/\varepsilon)$.

\begin{theorem}[Dynamic hypergraph matching]\label{thm:od-hypergraph}
Fix an integer $p\ge1$ and $0<\varepsilon\le1$. Against an oblivious adversary that
inserts and deletes hyperedges of size at most $p$ in a simple hypergraph on $n$
vertices, a randomized fully dynamic algorithm maintains a matching $M_t\subseteq E_t$
satisfying
\[
 \Ex{f(M_t)}\ge\frac{\OPT_t}{p+1+2\sqrt p+\varepsilon}
\]
at every fixed time $t$, for every nonnegative monotone submodular $f$. All value queries
are active-only. On every execution, the first $T$ updates use
$O_p(T\varepsilon^{-1}\Lambda^6)$ value queries in total. Reporting $M_t$ takes
$O_p(n\Lambda)$ arithmetic operations and no value queries.
\end{theorem}

\begin{theorem}[Dynamic $b$-matching]\label{thm:od-bmatching}
Fix $0<\varepsilon\le1$ and positive integer capacities $b_v$ known in advance.
Against an oblivious adversary that inserts and deletes edges of a simple graph on
$n$ vertices, a randomized fully dynamic algorithm maintains a $b$-matching
$M_t\subseteq E_t$ satisfying
\[
 \Ex{f(M_t)}\ge\frac{\OPT_t}{3+2\sqrt2+\varepsilon}
\]
at every fixed time $t$, for every nonnegative monotone submodular $f$. All value queries
are active-only. On every execution, the first $T$ updates use
$O(T\varepsilon^{-1}\Lambda^6)$ value queries in total. Reporting $M_t$ requires no
value queries.
\end{theorem}

Both theorems are special cases of Theorem~\ref{thm:od-main} below: take $b\equiv1$
for the first, and $p=2$ for the second, where $p+1+2\sqrt p=3+2\sqrt2$. The bounds
are amortized but hold on every execution; only the approximation guarantee is in
expectation. For $p=2$ and $b\equiv1$ the algorithm maintains an ordinary matching
with factor $3+2\sqrt2+\varepsilon$, the one-pass factor of~\cite{LW}.

\begin{theorem}[Capacitated hypergraph matching]\label{thm:od-main}
Fix an integer $p\ge1$ and $0<\varepsilon\le1$, and put $R=p+1+2\sqrt p$. In the model
above, a randomized algorithm maintains a feasible set $M_t\subseteq E_t$ with
$\Ex{f(M_t)}\ge\OPT_t/(R+\varepsilon)$ at every fixed time $t$, using only
active-only value queries, $O(p^7T\varepsilon^{-1}\Lambda^6)$ of them during the first
$T$ updates on every execution. Reporting $M_t$ requires no value queries. If
$b\equiv1$, it takes $O_p(n\Lambda)$ arithmetic operations.
\end{theorem}

We may assume $f(\varnothing)=0$, because the algorithm can subtract the value of one
legal query $f(\varnothing)$. If $f(M)-f(\varnothing)\ge(\OPT_t-f(\varnothing))/R'$
for some $R'\ge1$, then $f(M)\ge\OPT_t/R'$.

\paragraph{Generations.}
An element may be inserted, deleted, and inserted again. Each insertion creates a new
\emph{generation} of the element, which becomes permanently \emph{inactive} when that
element is next deleted. At most one generation of each element is active. Extend $f$
to sets of generations by $f(A)=f(\pi(A))$, where $\pi(A)$ is the set of elements with
a generation in $A$. The extension is monotone and submodular: $\pi$ preserves unions
and $\pi(A\cap B)\subseteq\pi(A)\cap\pi(B)$, so monotonicity of $f$ gives
$f(\pi(A))+f(\pi(B))\ge f(\pi(A\cup B))+f(\pi(A\cap B))$. Sets of generations that
contain inactive members are used only in the analysis. The algorithm queries only
the set of active generations of a set, which is a legal argument. We write
$f(e\mid A)=f(A\cup\{e\})-f(A)$.

\subsection{The historical process and its two certificates}\label{sec:od-certificates}

Fix a gain threshold $\tau>0$, an upper bound $U$ on the singleton values that occur,
and a constant $C>1$. The algorithm maintains an ordered list $H$ of accepted
generations, called the \emph{history}, and vertex potentials $\phi_v\ge0$, initially
zero. The potentials are determined by the history. For a candidate generation $e$
with a \emph{score} $a_e$, put
\[
 g_e=a_e-\sum_{v\in e}\phi_v .
\]
The candidate is \emph{eligible} if
\begin{equation}\label{eq:od-accept}
 a_e\ge C\sum_{v\in e}\phi_v\qquad\text{and}\qquad g_e\ge\tau .
\end{equation}
To \emph{accept} an eligible candidate, append it to $H$, record $a_e$ and its
\emph{gain} $g_e$, and increase $\phi_v$ by $g_e/b_v$ for every $v\in e$. The
reduced gain $g_e$ plays the role of the dual increase in~\cite{LW}.

The score of $e$ is computed against the current history $P$, called the
\emph{prefix} of $e$. Let $P^{\mathrm{live}}$ be the set of generations in $P$ that are
active at the time the score is computed. Every score used by the algorithm will
satisfy
\begin{equation}\label{eq:od-sandwich}
 f(e\mid P)\le a_e\le f(e\mid P^{\mathrm{live}}).
\end{equation}
Since $P^{\mathrm{live}}\subseteq P$, submodularity makes this interval nonempty. The
lower bound is about the conceptual history and is not computed. The upper bound
is a legal query.

Write $W=\sum_{e\in H}g_e$ for the total accepted gain, let $H^{\mathrm{live}}$ be the
set of active generations in $H$, and let $G=\sum_{e\in H^{\mathrm{live}}}g_e$ be the
surviving gain. The first certificate bounds the optimum by $W$.

\begin{lemma}[Upper certificate]\label{lem:od-upper}
Let $K\ge1$ bound the cardinality of every feasible set. Suppose that every active
generation $e\notin H$ satisfies $f(e\mid H)\le C\sum_{v\in e}\phi_v+\tau$ for the
current potentials. Then
\[
 \OPT_t\le\Bigl(pC+\frac{C}{C-1}\Bigr)W+K\tau .
\]
\end{lemma}
\begin{proof}
Every generation in $H$ raises $\sum_vb_v\phi_v$ by $|e|g_e\le pg_e$, so
$\sum_vb_v\phi_v\le pW$. When $e$ is accepted, \eqref{eq:od-accept} gives
$a_e=g_e+\sum_{v\in e}\phi_v\le g_e+a_e/C$, hence $a_e\le Cg_e/(C-1)$. Telescoping
along $H$ and using the lower bound in~\eqref{eq:od-sandwich},
\[
 f(H)=\sum_{e\in H}f(e\mid P_e)\le\sum_{e\in H}a_e\le\frac{C}{C-1}W,
\]
where $P_e$ is the prefix of $e$. Let $O\subseteq E_t$ be an optimal feasible set and
identify its members with their active generations. Monotonicity and submodularity
give
\[
 f(O)\le f(H)+\sum_{e\in O\setminus H}f(e\mid H)
 \le\frac{C}{C-1}W+C\sum_{e\in O}\sum_{v\in e}\phi_v+|O|\tau .
\]
A vertex $v$ lies in at most $b_v$ members of $O$, so the double sum is at most
$\sum_vb_v\phi_v\le pW$. Finally $|O|\le K$.
\end{proof}

The second certificate is a feasible set of value at least $G$. It is extracted by
the reverse greedy rule of Levin and Wajc~\cite{LW}: scan $H^{\mathrm{live}}$ from
the most recent acceptance to the earliest, and select a generation if each of its
vertices $v$ lies in fewer than $b_v$ generations selected so far.

\begin{lemma}[Surviving extraction]\label{lem:od-extract}
Reverse greedy on $H^{\mathrm{live}}$ returns a feasible set $M$ of active
generations with
\[
 f(M)\ge\sum_{e\in M}a_e\ge G .
\]
\end{lemma}
\begin{proof}
For the second inequality, consider a skipped generation $e'$. Some vertex $v\in e'$
already lies in $b_v$ selected generations. Each of them was scanned before $e'$ and
hence accepted after $e'$. Give each of them the share $g_{e'}/b_v$. Fix a selected
$e$ and a vertex $v\in e$. The shares that $e$ receives through $v$ come from distinct
generations containing $v$ that were accepted before $e$, so they sum to at most the
potential of $v$ just before $e$ was accepted. Hence the shares received by $e$ total
at most $\sum_{v\in e}\phi_v$ at its acceptance, which equals $a_e-g_e$. Summing over
selected generations, $\sum_{e\in M}a_e$ is at least the total gain of the selected
and skipped generations, which is $G$.

For the first inequality, list $M=\{e_1,\dots,e_k\}$ in the order of $H$. When the
score of $e_j$ was computed, each $e_i$ with $i<j$ had already been accepted. It is
active now, so it was active then, since inactivity is permanent. Thus
$\{e_1,\dots,e_{j-1}\}\subseteq P_{e_j}^{\mathrm{live}}$, and the upper bound
in~\eqref{eq:od-sandwich} and submodularity give
$a_{e_j}\le f(e_j\mid\{e_1,\dots,e_{j-1}\})$. Summing over $j$ gives
$f(M)\ge\sum_ja_{e_j}$. Distinct active generations belong to distinct elements, so
$M$ projects to a feasible set of the same value.
\end{proof}

The rest of the section maintains a history that satisfies the hypothesis of
Lemma~\ref{lem:od-upper} at every time and has $\Ex{G}$ close to $\Ex{W}$.

\subsection{Active-only filtering}\label{sec:od-filtering}

The historical marginal $f(e\mid P)$ may involve inactive generations and cannot be
queried. The algorithm therefore stores, for each candidate, a numerical upper bound
on it. A number $u_e$ is a \emph{cap valid for a prefix $P$} if $u_e\ge f(e\mid P)$.
The singleton value $f(\{e\})$ is valid for every prefix. To \emph{refresh} a cap
against the current prefix $P$, set
\[
 a_e=\min\{u_e,\ f(e\mid P^{\mathrm{live}})\},
\]
which uses two legal queries, and store $a_e$ as the new cap. Both arguments of the
minimum are at least $f(e\mid P)$, so the result satisfies~\eqref{eq:od-sandwich}
and is again a valid cap for $P$. A cap valid for $P$ is valid for every extension
of $P$ by diminishing returns, and deleting elements does not change $P$ as a
sequence of generations. A cap must be discarded, however, when the prefix supporting
it is discarded. For example, if two disjoint elements cover the same unit feature
and the first is accepted, the second may receive the cap zero. If a reconstruction
later removes the first from the history, that cap is no longer valid. Conversely,
replacing a cap by a fresh live marginal when only the live part of the prefix has
changed could increase it, which would break the analysis of
Section~\ref{sec:od-queries}.

When a prefix is extended, refreshed caps and gains do not increase and potentials
do not decrease. Hence a candidate that is ineligible for a prefix, as certified by a
valid cap, stays ineligible for every extension: its refreshed cap there is no
larger, and the right sides of~\eqref{eq:od-accept} are no smaller. Such a certificate implies
the hypothesis of Lemma~\ref{lem:od-upper}: if $u_e$ is valid for $P\subseteq H$ and
$e$ fails~\eqref{eq:od-accept} with score $u_e$, then
$f(e\mid H)\le u_e<C\sum_{v\in e}\phi_v^P+\tau\le C\sum_{v\in e}\phi_v+\tau$, where
$\phi^P$ are the potentials after $P$.

\paragraph{Ranks.}
The \emph{rank} of a candidate is zero if it is ineligible and
$1+\lfloor\log_2(g_e/\tau)\rfloor$ otherwise. All gains are at most $U$, so positive
ranks are at most $J=1+\lfloor\log_2(U/\tau)\rfloor$. A candidate of positive rank $r$
has gain in $[2^{r-1}\tau,2^r\tau)$. Ranks are computed from caps and can only decrease
as the prefix grows. Accepted candidates leave all later candidate populations.

\subsection{Random batches}\label{sec:od-batch}

A \emph{layer} receives a prefix $P$ and a set of input records, each a candidate
generation with a cap valid for $P$. It accepts a batch $Q$ of candidates and passes
the remaining eligible candidates to the next layer. Within a layer, candidates of
the same rank are processed together as a \emph{bucket}. A bucket of rank $r$ has
\emph{lower boundary} $a=2^{r-1}\tau$, so all its candidates initially have gain in
$[a,2a)$. While the bucket is processed, a member is \emph{viable} if it has not yet
been processed, is eligible, and has current gain at least $a$. Viability can only be
lost.

The procedure \textsc{BuildLayer} in Algorithm~\ref{alg:od-build} processes each
bucket by exposing a random permutation in geometrically growing segments, stopping
once at most half of the bucket remains viable. The procedure works on a copy of the
caps, called working caps. The immutable pre-batch records are kept for later
reconstruction. All external updates are suspended while it runs.

\begin{algorithm}[!htbp]
\caption{Construction of one layer}\label{alg:od-build}
\centering
\begin{minipage}{0.97\linewidth}
\textit{Input:} a prefix $P$ with its potentials, input records with caps valid for
$P$, the rank bound $J$, and independent random bits for this layer.
\begin{pseudolines}
\codeline{0}{Refresh each input record against $P$. Discard inactive and ineligible records. Save the remaining population $E$ and its caps as immutable pre-batch records.}
\codeline{0}{Partition $E$ by rank. Save every bucket of size at least $|E|/(2J)$, called a \emph{large} bucket, with its lower boundary. Set $Q\gets\varnothing$ and copy the caps of $E$ to working caps.}
\codeline{0}{\textbf{for} each large bucket $B$, in decreasing order of rank, with $b=|B|$ \textbf{do}}
\codeline{1}{Refresh the working caps in $B$ against $P+Q$. \textbf{if} at most $b/2$ members are viable \textbf{then} continue with the next bucket.}
\codeline{1}{Draw a uniformly random permutation of $B$. The checkpoints are the positions $\min\{2^j,\lceil b/2\rceil\}$ for $j=0,1,\dots$.}
\codeline{1}{\label{line:od-reveal}Reveal the entries up to the next checkpoint. For each entry, refresh its working cap against $P+Q$ and, if it is viable, accept it into $Q$. Mark the entry processed in either case.}
\codeline{1}{\textbf{if} the checkpoint is $\lceil b/2\rceil$ \textbf{then} continue with the next bucket.}
\codeline{1}{Refresh the unprocessed members of $B$. \textbf{if} at most $b/2$ are viable \textbf{then} continue with the next bucket; \textbf{else} go to line~\ref{line:od-reveal}.}
\codeline{0}{Refresh every unaccepted member of $E$ against $P+Q$, and pass the eligible ones with their working caps to the next layer.}
\codeline{0}{\textbf{return} the pre-batch records, the large buckets, the batch $Q$, and the input of the next layer, with empty insertion buffer and zero counters.}
\end{pseudolines}
\end{minipage}
\end{algorithm}

A scan may tighten the working cap of an unprocessed candidate, but it cannot change
its current score: refreshing twice against the same prefix returns the same minimum.
Therefore the viability of every unprocessed member is a function of the current
prefix alone, and the random permutation is independent of everything the procedure
has computed before the next entry is revealed. A member that was not processed in
its own bucket is not discarded. It moves to the next layer if it is still eligible,
possibly at a smaller rank. This is needed for the completeness of the filtering.

The next lemma is the reason for the stopping rule. Its deletion set is fixed before
the permutation is drawn; Lemma~\ref{lem:od-autonomy} shows that the deletions present
at a fixed time have this property.

\begin{lemma}[Deleted gain in a batch]\label{lem:od-batch}
Let $B$ be a large bucket of size $b$, let $0<\delta\le1/2$, and let $D\subseteq B$ be a
set of size at most $\delta b$ that is independent of the permutation of $B$. Let
$W_B$ be the total gain accepted from $B$ and $W_{B,D}$ the part accepted from $D$.
Then $\Ex{W_{B,D}}\le16\delta\,\Ex{W_B}$. Processing $B$ uses
$O(b\log(b+1))$ value queries.
\end{lemma}
\begin{proof}
If the initial scan skips $B$, both sides are zero. Otherwise, let $r$ be the first
position after which at most $b/2$ members are viable, or $\lceil b/2\rceil$ if there
is no such position before that, and let $s$ be the position at which the procedure
stops. Viability can only be lost, so the procedure stops at the first checkpoint at
or after $r$, and checkpoints at least double. Hence $r\le s\le2r$.

Before position $r$, more than $b/2$ of at most $b$ unprocessed members are viable.
Given the revealed entries, the next entry is uniform among the unprocessed members,
so it is viable, and hence accepted, with probability more than $1/2$. The event
that position $k$ is reached before $r$ is determined by the first $k-1$ entries, so
summing these conditional probabilities shows that the number $A$ of accepted members
satisfies $\Ex{A}\ge\Ex{r}/2\ge\Ex{s}/4$.

Every revealed position is at most $\lceil b/2\rceil$, so at least $b/2$ members are
unprocessed before it is drawn. Hence the drawn member lies in $D$ with conditional
probability at most $\delta b/(b/2)=2\delta$, and the expected number of positions
up to $s$ that draw from $D$ is at most $2\delta\Ex{s}$. Every accepted member is
viable, so its gain lies in $[a,2a)$. Therefore
\[
 \Ex{W_{B,D}}\le2a\cdot2\delta\,\Ex{s}\le16a\delta\,\Ex{A}\le16\delta\,\Ex{W_B}.
\]
There are $O(\log(b+1))$ checkpoints, each followed by a scan of $O(b)$ queries.
\end{proof}

\begin{lemma}[Rank decrease]\label{lem:od-rank}
Let $E$ be the population of a layer and $m=|E|$. Assign to each member its rank
after the layer has been processed, with rank zero for accepted members. Then the
sum of ranks decreases by at least $m/4$ during the processing.
\end{lemma}
\begin{proof}
There are at most $J$ buckets that are not large, each with fewer than $m/(2J)$
members, so large buckets contain more than $m/2$ members. In each large bucket at
least half the members lose at least one rank. If the bucket is skipped or stops at
a scan, at least half its members are processed or not viable. A processed member is
either accepted, giving rank zero, or was not viable when revealed. A member that is
not viable has lost its original rank. If the bucket stops at the final checkpoint,
at least $b/2$ members are processed. Ranks never increase later, and the large
buckets are disjoint.
\end{proof}

\begin{remark}
The scans are necessary. Suppose a bucket instead processed exactly half of its
members in random order. Take $b=q^2$ disjoint elements of singleton value one under a
coverage function: $b-q$ of them cover one common feature and $q$ cover private
features. One common element is accepted, and then the other common elements have
gain zero, while about $q/2$ private elements are accepted. Deleting the $q$ private
elements removes about a $q/(q+2)$ fraction of the accepted gain, although they form
only a $1/q$ fraction of the bucket. With the scans, the bucket stops at the first
checkpoint after the common element is accepted.
\end{remark}

\subsection{The dynamic hierarchy}\label{sec:od-hierarchy}

The algorithm maintains a sequence of layers $1,2,\dots$. Layer $i$ stores its
immutable pre-batch population $E_i$ with caps, its large buckets, its batch $Q_i$,
and an insertion buffer $A_i$. Its prefix $P_i^-=Q_1Q_2\cdots Q_{i-1}$ is the
concatenation of the earlier batches, and $P_i^+=P_i^-Q_i$. The history is the
concatenation of all batches. The last layer is an empty \emph{sentinel}. The input
of layer $i+1$ consists of the records passed on by layer $i$, with their working
caps after layer $i$ was processed. A layer never overwrites the pre-batch caps of an
earlier layer.

Fix $\delta\in(0,1/2]$ and put $\theta=1/(8J)$. A layer is \emph{violated} if one of
the following fails:
\begin{align*}
 |A_i|&\le\theta|E_i|,\\
 |E_i\setminus E_t|&\le\theta|E_i|,\\
 |B\setminus E_t|&\le\delta|B|\quad\text{for every large bucket }B\text{ of layer }i.
\end{align*}
Here $E_t$ is identified with its set of active generations. The buffer $A_i$ counts
every qualifying insertion since the layer was built, including those deleted later.
The update procedures are given in Algorithm~\ref{alg:od-updates}.

\begin{algorithm}[!htbp]
\caption{Updates at one numerical scale}\label{alg:od-updates}
\centering
\begin{minipage}{0.97\linewidth}
\begin{pseudolines}
\codephase{Rebuild$(i)$}
\codeline{0}{Save the active records of $E_i\cup A_i$ with their pre-batch caps, and the prefix $P_i^-$.}
\codeline{0}{Discard layer $i$ and all later layers, with their batches, counters, and caps. Restore the potentials of $P_i^-$.}
\codeline{0}{Run \textsc{BuildLayer} on $P_i^-$ and the saved records, then on the next prefix and the records it passes on, and so on until the input filters to empty. Then install an empty sentinel.}
\codephase{Insert$(e)$}
\codeline{0}{Create a new active generation of $e$ with cap $f(\{e\})$.}
\codeline{0}{\textbf{for} $i=1,2,\dots$ up to the sentinel \textbf{do}}
\codeline{1}{Refresh the cap against $P_i^-$. \textbf{if} it is ineligible \textbf{then} stop; \textbf{else} append the record to $A_i$.}
\codeline{0}{\textbf{if} some layer is violated \textbf{then} call $\textsc{Rebuild}$ at the earliest violated layer.}
\codephase{Delete$(e)$}
\codeline{0}{Mark the active generation of $e$ inactive. Update the deletion counters of every population $E_i$ and large bucket containing it. Leave the history and the potentials unchanged.}
\codeline{0}{\textbf{if} some layer is violated \textbf{then} call $\textsc{Rebuild}$ at the earliest violated layer.}
\end{pseudolines}
\end{minipage}
\end{algorithm}

A sentinel has $E_i=\varnothing$, so one buffered insertion violates it, and it is
rebuilt at once. One rebuild per update suffices. All layers before the earliest
violated one satisfy their conditions and are unchanged, and every newly built layer
has zero counters and an empty buffer, because its population consists of active
generations. A reinserted element is a new generation and never decreases an old
counter. Restoring potentials and assembling query arguments from the stored
records need no value queries.

\paragraph{Invariants.}
At the end of every update, every layer $i$, including the sentinel, satisfies the
following.
\begin{enumerate}[label=(I\arabic*)]
\item Every pre-batch cap of layer $i$ is valid for $P_i^-$. Every accepted score
satisfies~\eqref{eq:od-sandwich} with respect to its prefix.
\item Every active generation outside $P_i^-$ that is neither in $E_i$ nor in $A_i$
has a valid ineligibility certificate for some prefix of $P_i^-$.
\item Each member of $E_{i+1}$ is a member of $E_i$ whose cap is at most its final
working cap in the construction of layer $i$, or a member of $A_i$.
\item The population $E_i$ and the large buckets are fixed during the lifetime of the
layer, $A_i$ contains the qualifying insertions since its construction, and the
deletion counters count the inactive members of $E_i$ and of each large bucket.
\end{enumerate}

\begin{lemma}[Invariants]\label{lem:od-invariants}
The invariants (I1)--(I4) hold at the end of every update.
\end{lemma}
\begin{proof}
Initially there is only an empty sentinel. Consider a construction of layer $i$ on
prefix $P_i^-$ from records with caps valid for $P_i^-$. Refreshing preserves validity,
and each accepted score is a refreshed cap at the moment of acceptance, so (I1) holds.
A discarded ineligible record is certified for the current prefix, which is a prefix
of $P_i^-$ or of a later prefix of the new layers. Passing records to the next layer
with their working caps gives (I3), and the new counters are zero, giving (I4). By
induction over the layers of the new suffix, every active generation in the input of
the reconstruction is accepted, certified, or handed on, and the procedure ends with
an empty input and a sentinel.

If layer $i$ is rebuilt, $P_i^-$ is unchanged. An active generation outside $P_i^-$
that is not in the saved records was, by (I2), already certified for a prefix of
$P_i^-$; it need not be recovered. A generation rejected by the discarded batch $Q_i$
but not certified before it is among the saved records, and the saved caps are valid
for $P_i^-$ by (I1). Certificates produced inside the discarded suffix are not used.
Hence (I1)--(I4) hold for the new suffix. For (I3) at the parent $i-1$, every member of
the new $E_i$ came from the old $E_i$, which satisfied (I3), or from the old $A_i$. A
record enters $A_i$ only after passing the test at layer $i-1$, which appends it to
$A_{i-1}$, and the parent has existed throughout. Caps have not increased.

For an insertion, the inherited cap $f(\{e\})$ is valid for every prefix. The prefixes
$P_1^-,P_2^-,\dots$ are successive extensions, so each refreshed cap is valid for the
next prefix. A failed test certifies ineligibility for that prefix and all later ones,
which gives (I2). A successful test stores a valid cap in $A_i$, and no pre-batch record
is modified. A deletion changes no prefix, cap, or certificate. Thus (I1)--(I4) hold
before the trigger check, and the reconstruction argument above completes the
induction.
\end{proof}

\begin{lemma}[Completeness]\label{lem:od-complete}
At the end of every update, every active generation $e\notin H$ satisfies
$f(e\mid H)\le C\sum_{v\in e}\phi_v+\tau$.
\end{lemma}
\begin{proof}
Apply (I2) to the sentinel, whose prefix is $H$ and whose population and buffer are
empty. The certificate for a prefix of $H$ implies the inequality, as shown in
Section~\ref{sec:od-filtering}.
\end{proof}

The ranks used below are those at the construction of the current layers, computed
from the immutable caps, and not the ranks of fresh live marginals, which can grow
after deletions. They are therefore functions of the stored data.

\paragraph{The probability space.}
Fix the update sequence and the scale. Give each depth $i\ge1$ and each incarnation
number $k\ge1$ an independent random tape $U_{i,k}$, which supplies the permutations
of the $k$th layer built at depth $i$, in chronological order, with a separate
sub-tape for each of its buckets in processing order. The whole execution is a
function of these tapes. Let $\mathcal F_{i-1}$ be generated by the tapes at depths
less than $i$.

\begin{lemma}[Layer autonomy]\label{lem:od-autonomy}
For every depth $i$, the times at which layers are built and destroyed at depth $i$,
their populations, their large buckets, and their counters are
$\mathcal F_{i-1}$-measurable.
\end{lemma}
\begin{proof}
Proceed chronologically. A layer at depth $i$ is destroyed either by a rebuild at an
earlier depth or because it is violated itself. Triggers of later layers never
destroy it, because only the earliest violated layer is rebuilt. Its input at
construction is either produced by layers at earlier depths or, if it is itself
rebuilt, consists of its own pre-batch records and buffer, refreshed against
$P_i^-$; none of these depend on its own batch. Its buffer receives exactly the
insertions that pass the tests against $P_1^-,\dots,P_i^-$, which are determined by
earlier depths. Its deletion counters depend only on its fixed population, its fixed
buckets, and the update sequence. At depth one all of this is determined by the
update sequence alone.
\end{proof}

\begin{lemma}[Surviving gain]\label{lem:od-loss}
At every fixed time, $\Ex{G}\ge(1-16\delta)\Ex{W}$.
\end{lemma}
\begin{proof}
Every inactive generation of $H$ was accepted from a large bucket $B$ of a current
layer and lies in $D_B=B\setminus E_t$, so $W-G=\sum_BW_{B,D_B}$. Fix a depth $i$ and
condition on $\mathcal F_{i-1}$. By Lemma~\ref{lem:od-autonomy}, the incarnation $k$
alive at time $t$, its buckets, and the sets $D_B$ are fixed, and $|D_B|\le\delta|B|$
because the layer is not violated. The tape $U_{i,k}$ still has its original law.
Condition further on the sub-tapes of the buckets processed before $B$. Then $B$
starts from a fixed state and uses a fresh permutation, so Lemma~\ref{lem:od-batch}
gives $\Ex{W_{B,D_B}}\le16\delta\Ex{W_B}$ conditionally, including when $B$ is
skipped. Summing over buckets and depths, a finite sum by the depth bound of
Section~\ref{sec:od-queries}, proves $\Ex{W-G}\le16\delta\Ex{W}$.
\end{proof}

\subsection{Query accounting}\label{sec:od-queries}

Fix a scale. Let $m_{\max}=(n+1)^p$, which bounds the number of possible elements and
hence the size of every population of active generations. Write $m_i=|E_i|$ and let
$\Psi_i$ be the sum of the ranks of the members of $E_i$ at the construction of layer
$i$, so $m_i\le\Psi_i\le Jm_i$.

\begin{lemma}[Depth and suffix size]\label{lem:od-depth}
At the end of every update, $\Psi_{i+1}\le\Psi_i-m_i/8\le(1-1/(8J))\Psi_i$ for every
nonempty layer $i$. Consequently there are at most $D_\ell=2+8J\ln(Jm_{\max})$ layers,
including the sentinel, and $\sum_{j\ge i}m_j\le8Jm_i$.
\end{lemma}
\begin{proof}
By (I3), $E_{i+1}$ consists of members of $E_i$ with caps at most their final working
caps in layer $i$, and members of $A_i$. The rank of a member is determined by its
cap and the prefix $P_{i+1}^-=P_i^+$, so by Lemma~\ref{lem:od-rank} the first group
contributes at most $\Psi_i-m_i/4$. This holds also after the child has been rebuilt,
since caps never increase. The buffer has $|A_i|\le\theta m_i$ members of rank at most
$J$, contributing at most $m_i/8$. Since $\Psi_1\le Jm_{\max}$ and $\Psi_i\ge1$ for a
nonempty layer, the number of nonempty layers is at most $1+8J\ln(Jm_{\max})$.
Finally $m_j\le8(\Psi_j-\Psi_{j+1})$, and the sum telescopes to at most
$8\Psi_i\le8Jm_i$.
\end{proof}

Rebuilding layer $i$ starts from at most $(1+\theta)m_i+1$ records, the extra record
being the insertion that caused the violation. By Lemma~\ref{lem:od-depth} applied to
the new suffix, its layers have total population $O(J(m_i+1))$. By
Lemma~\ref{lem:od-batch}, constructing a layer with population $m$ and input size
$m'$ uses $O(m'+m\log(m+1))$ queries, and the input of each layer is at most the
population of the previous one. A rebuild therefore uses
$O(J(m_i+1)\log(m_{\max}+2))$ queries. Discarding the old suffix needs none.

\begin{lemma}[Amortized queries per scale]\label{lem:od-amortized}
Put $\chi=\min\{\theta,\delta/(2J)\}$. On every execution, $T_s$ updates delivered to
one scale use
\[
 O\bigl(T_sD_\ell J\chi^{-1}\log(m_{\max}+2)\bigr)
\]
value queries.
\end{lemma}
\begin{proof}
An insertion makes at most two queries at each of at most $D_\ell$ layers it visits;
a deletion makes no query outside rebuilds. A rebuild of a layer with $m_i=0$ is a
sentinel rebuild caused by one insertion, and its cost $O(J\log(m_{\max}+2))$ is
charged to that insertion. For $m_i\ge1$, choose one violated condition. If it is the
buffer condition or the population condition, more than $\theta m_i$ insertions or
deletions since the construction of the layer are responsible. If it is a bucket
condition, more than $\delta|B|\ge\delta m_i/(2J)$ deletions of members of the large
bucket $B$ are responsible. Charge the cost of the rebuild evenly to these more than
$\chi m_i$ responsible updates, giving $O(J\chi^{-1}\log(m_{\max}+2))$ per update.
Layers destroyed by an earlier rebuild receive no charge: their replacement is
part of that rebuild's cost.

For a fixed depth, successive layers have disjoint lifetimes, the update that
triggers a rebuild belonging to the old layer, so each update is charged at most once
per depth. There are at most $D_\ell$ depths.
\end{proof}

\subsection{Numerical scales and proof of Theorem~\ref{thm:od-main}}\label{sec:od-proof}

Let $R=p+1+2\sqrt p$, $C=1+1/\sqrt p$, $K=(n+1)^p$, and $\delta=\varepsilon/(32(R+1))$.
Then
\[
 pC+\frac{C}{C-1}=(p+\sqrt p)+(\sqrt p+1)=R .
\]
For every integer $\ell$, let $L=2^\ell$ and $\tau_L=\varepsilon L/(4(R+1)K)$. The
scale $L$ runs the hierarchy above with $\tau=\tau_L$ and $U=2L$ on the active
elements with singleton value in $[\tau_L,2L]$. An element belongs to
$O(\log(K/\varepsilon))=O(p\Lambda)$ scales. Each insertion queries $f(\{e\})$ once
and stores it, so the scales of an element are known at its deletion. Elements with
$f(\{e\})=0$ are never used. Only scales with active elements are stored; creating
a scale installs an empty sentinel and needs no queries. The algorithm keeps the
largest active singleton value $s_{\max}$, without queries. If $s_{\max}=0$ then
$\OPT_t=0$ and the empty set is returned. Otherwise the \emph{selected} scale is the
one with $L\le s_{\max}<2L$, which is deterministic for a fixed update sequence.
The maintained set $M_t$ is the reverse greedy extraction of
Lemma~\ref{lem:od-extract} at the selected scale.

\begin{proof}[Proof of Theorem~\ref{thm:od-main}]
At the selected scale, every active element has singleton value at most
$s_{\max}<2L$. An active element outside that scale has $f(e\mid H)\le f(\{e\})<\tau_L$.
Together with Lemma~\ref{lem:od-complete}, every active generation outside $H$
satisfies the hypothesis of Lemma~\ref{lem:od-upper}. Every feasible set consists of
distinct possible elements, so $K$ bounds its cardinality, and
$K\tau_L=\varepsilon L/(4(R+1))\le\varepsilon\OPT_t/(4(R+1))$ because every singleton
is feasible. Lemmas~\ref{lem:od-extract}, \ref{lem:od-loss}, and~\ref{lem:od-upper}
give
\[
 \Ex{f(M_t)}\ge\Ex{G}\ge(1-16\delta)\Ex{W}
 \ge\Bigl(1-\frac{\varepsilon}{2(R+1)}\Bigr)\Bigl(1-\frac{\varepsilon}{4(R+1)}\Bigr)\frac{\OPT_t}{R}.
\]
The product of the two factors is at least $1-3\varepsilon/(4(R+1))\ge1-\varepsilon/(R+\varepsilon)$,
since $R+\varepsilon\le R+1$. Hence $\Ex{f(M_t)}\ge\OPT_t/(R+\varepsilon)$.

For the query bound, $J=1+\lfloor\log_2(8(R+1)K/\varepsilon)\rfloor=O(p\Lambda)$,
$\log(m_{\max}+2)=O(p\Lambda)$, $D_\ell=O(J\log(Jm_{\max}))=O(p^2\Lambda^2)$, and
$\chi^{-1}=\max\{8J,2J/\delta\}=O(p^2\Lambda/\varepsilon)$. By
Lemma~\ref{lem:od-amortized}, an update delivered to a scale is charged
$O(p^6\varepsilon^{-1}\Lambda^5)$ queries in the amortized sense. Each update is
delivered to $O(p\Lambda)$ scales, so the first $T$ updates use
$O(p^7T\varepsilon^{-1}\Lambda^6)$ queries on every execution, including the singleton
queries.

Reporting scans the history of the selected scale backward, skipping inactive
generations and maintaining a counter for each vertex. It uses no value queries.
If $b\equiv1$, an accepted generation containing $v$ satisfies
$g_e\ge(C-1)\sum_{u\in e}\phi_u\ge(C-1)\phi_v$ by~\eqref{eq:od-accept}, so it
multiplies a positive $\phi_v$ by at least $C$. After the first such acceptance
$\phi_v\ge\tau_L$, and before each later one $C\phi_v\le a_e\le2L$. Thus $v$ lies in
at most $1+\log_C(2L/\tau_L)=O_p(\Lambda)$ generations of the history, the history has
$O_p(n\Lambda)$ generations, and the scan takes $O_p(n\Lambda)$ operations.
\end{proof}

For general capacities, an accepted generation raises $\phi_v$ only by a factor
$1+(C-1)/b_v$, so the reporting time is not bounded in this way.

\begin{remark}[Storage]
At one scale, the populations of the layers of a suffix total at most $8J$ times the
population of its first layer by Lemma~\ref{lem:od-depth}. The first population
contains at most a $\theta$ fraction of inactive generations, and the buffers and
batches are bounded by the populations. Summing over the $O(p\Lambda)$ scales of each
active element, the algorithm stores $O_p(n+(m_t+1)\Lambda^2)$ words, where $m_t=|E_t|$.
Deleted generations are kept only while a stored record refers to them.
\end{remark}

\end{document}